\pdfoutput=1
\input{glyphtounicode}
\documentclass[a4paper,11pt,fleqn]{article}

\renewcommand{\baselinestretch}{1.1}

\usepackage{graphicx}
\usepackage[longnamesfirst]{natbib}
\usepackage{amsmath}
\usepackage{amssymb}
\usepackage{amsthm}
\usepackage{array}
\usepackage{arydshln}
\usepackage{bigstrut}
\usepackage{fancyhdr}
\usepackage{lscape}
\usepackage{mathtools}  

\usepackage{etoc}

\etocstandardlines
\etocstandarddisplaystyle
\makeatletter
\renewcommand{\@pnumwidth}{2.4em}
\renewcommand{\@tocrmarg}{3.4em}
\makeatother

\usepackage{algorithm}
\usepackage{algpseudocode}

\algrenewcommand\algorithmicindent{1.1em}

\usepackage{tikz}
\usetikzlibrary{shapes.geometric}

\newcommand{\tr}{\operatorname{tr}}
\newcommand{\diag}{\operatorname{diag}}
\newcommand{\VEC}{\operatorname{vec}}
\newcommand{\VECH}{\operatorname{vech}}
\newcommand{\VECB}{\operatorname{vecb}}
\newcommand{\argmin}{\operatorname{argmin}}
\newcommand{\rank}{\operatorname{rank}}
\newcommand{\Var}{\operatorname{Var}}
\newcommand{\Cov}{\operatorname{Cov}}
\newcommand{\dif}{\textup{\texttt{d}}}
\newcommand{\eps}{\varepsilon}
\newcommand{\NI}{\noindent}
\newcommand{\NN}{\nonumber}

\def\bm#1{\mbox{$\mathbf{#1}$}}
\def\bmg#1{\mbox{\boldmath $#1$}}

\newtheorem{definition}{Definition}

\newtheorem{lemma}{Lemma}
\newtheorem{lemmaS}{Lemma}

\newtheorem{theorem}{Theorem}
\newtheorem{theoremS}{Theorem}

\newtheorem{corollaryS}{Corollary}

\newtheorem{proposition}{Proposition}
\newtheorem{propositionS}{Proposition}

\newtheorem{remark}{Remark}

\newtheorem{remarkS}{Remark}

\newtheorem{assumptionERR}{Assumption}

\newtheorem{assumptionERRG}{Assumption}

\newtheorem{assumptionX}{Assumption}

\newtheorem{assumptionXG}{Assumption}

\newtheorem{assumptionXK}{Assumption}

\newtheorem{assumptionW}{Assumption}

\newtheorem{assumptionWG}{Assumption}

\newtheorem{assumptionYINI}{Assumption}

\newtheorem{assumptionYINIG}{Assumption}

\newtheorem{assumptionXINIG}{Assumption}

\newtheorem{assumptionCSA}{Assumption}

\newtheorem{assumptionRKXE}{Assumption}

\newtheorem{assumptionRKXEG}{Assumption}

\newtheorem{assumptionRKXEGG}{Assumption}

\newtheorem{assumptionIDNX}{Assumption}

\newtheorem{assumptionIDNYXW}{Assumption}

\newtheorem{assumptionJAC}{Assumption}

\newtheorem{assumptionMAID}{Assumption}

\newtheorem{assumptionVARID}{Assumption}

\newtheorem{assumptionAR}{Assumption}

\newtheorem{assumptionOBS}{Assumption}

\makeatletter
\newcommand{\zsym}[2]{\@ifnextchar_{\zsym@sub{#1}{#2}}{\zsym@tail{#1}{#2}{}}}
\def\zsym@sub#1#2_#3{\zsym@tail{#1}{#2}{#3}}
\def\zsym@tail#1#2#3{\@ifnextchar'{\zsym@prime{#1}{#2}{#3}}{\@ifnextchar^{\zsym@sup{#1}{#2}{#3}}{\zsym@out{#1}{#2}{#3}}}}
\def\zsym@prime#1#2#3'{\zsym@out{#1}{#2\prime}{#3}}
\def\zsym@sup#1#2#3^#4{\zsym@out{#1}{#2#4}{#3}}
\def\zsym@out#1#2#3{\ifx\relax#3\relax #1^{#2}\else #1^{#2}_{#3}\fi}
\makeatother
\newcommand{\Ft}{\zsym{\widetilde{\bm{F}}}{0}}
\newcommand{\ft}{\zsym{\widetilde{\bm{f}}}{0}}
\newcommand{\Pz}{\zsym{\bmg{\Pi}}{0}}

\title{\textbf{\Large{A Covariance Structure Approach to Identification and Estimation in Short Linear Panel Regressions with Dynamics, Endogeneity, and Interactive Fixed Effects}}\footnote{ We are grateful to Peter Bentler, J\"{o}rg Breitung, In Choi, Michael Fan, Qu Feng, Chirok Han, Yu-Chin Hsu, Hiroyuki Kasahara, Sebastian Kripfganz, Ryo Okui, Wenjie Wang, Boyan Yin and the participants of conferences at University of York, Korea University and Singapore Management University and seminars at Xiamen, Exeter, Fukuoka, Keio and Nanyang Technological Universities. Hayakawa acknowledges financial support from the Grant-in-Aid for Scientific Research (KAKENHI 17K03660, 17KK0070,  20H01484, 20K20760, 24K04820) provided by the JSPS, and Yamagata acknowledges financial support from the Grant-in-Aid for Scientific Research (KAKENHI 15H05728, 18K01545, 20H01484, 25H00544, 25K00625, 25K05036) provided by the JSPS. Part of this paper was written while Hayakawa was visiting the University of York, whose hospitality is gratefully acknowledged.}
}

\author{Kazuhiko Hayakawa \\ Department of Economics, \\ Hiroshima University \and Takashi Yamagata  \\ DERS,  University of York \& \\ Tohoku University }

\usepackage{hyperref}
\hypersetup{%
	colorlinks=true,%
	linkcolor=blue,
	citecolor=blue,
}
\makeatletter
\newcommand*{\thmanchor}{\Hy@raisedlink{\hyper@anchorstart{\@currentHref}\hyper@anchorend}}
\makeatother

\date{\today}

\begin{document}

\allowdisplaybreaks 
 
\maketitle

\begin{center}
\end{center}

\begin{abstract}
We study identification and estimation in short linear panel regression models that allow for dynamics, endogenous regressors, and interactive fixed effects. We show that the structural parameters are locally identified using only second-moment information on the dependent and explanatory variables, even in the presence of endogeneity. Our approach is based on the covariance structure of the observed variables, and neither identification nor estimation requires instruments to be selected or constructed. Instead, the restrictions on the variances and covariances of the dependent and explanatory variables are used jointly, including the restriction that the regressors are uncorrelated with future innovations, which underlies IV and GMM estimators. We also show that the parameters that determine the covariances between the regressors and the error term in the last few periods are not identified, and we resolve this problem by an innocuous reparametrization. Building on this identification result, we propose a quasi-maximum likelihood estimator that exploits these second-moment restrictions and derive its asymptotic properties. Monte Carlo simulations illustrate the finite-sample performance of the proposed approach.

\end{abstract}



\newpage

{\setbox0\vbox{\tableofcontents}} 

\newpage

\etocdepthtag.toc{mtmain}
\section{Introduction} \label{sec1}

The use of panel data is now standard in empirical research across economics and related social sciences. Among the many available specifications, linear panel regression models remain a central workhorse. This paper studies short linear panel regression models, where the time dimension $T$ is small relative to the cross-sectional dimension $N$, and focuses on the fundamental issue of identification in the presence of endogeneity.

A prevailing view in the panel data literature is that identification of regression coefficients with endogenous regressors requires instrumental variables. This logic underlies much of the methodological development for both static and dynamic panel models. This paper shows that the researcher does not need to select or construct instruments. Even in the presence of endogenous regressors, the structural parameters can be locally identified using only second-moment information on the dependent and explanatory variables, and they can be estimated directly from these second moments.

To motivate the contribution, consider the canonical static panel regression model with additive individual and time effects,\footnote{ In Section~\ref{app:related} in the appendix, we provide a detailed review of the related literature and compare our approach with existing methods.}
\begin{eqnarray}
 y_{it} = \mu_{t} + \bmg{\beta}' \bm{x}_{it} + \eta_i + \zeta_{it},
 \qquad (i=1,\ldots,N;\; t=1,\ldots,T),
 \label{eq001}
\end{eqnarray}
where $\bmg{\beta}$ and $\bm{x}_{it}$ are $K_x \times 1$, $\eta_i$ and $\mu_{t}$ denote individual and time effects, and $\zeta_{it}$ is an idiosyncratic error term. When $\bm{x}_{it}$ is strictly exogenous, the fixed effects (FE) estimator is consistent, and so is the random effects (RE) estimator if $\bm{x}_{it}$ is also uncorrelated with $\eta_i$ \citep{Baltagi_2013, Hsiao_2014}. If strict exogeneity fails, however, FE and RE estimators become inconsistent, and identification and estimation are typically pursued using instrumental variables (IV) or generalized method of moments (GMM) estimators \citep[][Chap.~11]{Wooldridge_2010}.

The identification challenge becomes particularly salient in dynamic panel data models, where a lagged dependent variable enters as a regressor,
\begin{eqnarray}
 y_{it} = \mu_{t} + \alpha y_{i,t-1} + \bmg{\beta}' \bm{x}_{it} + \eta_i + v_{it},
 \qquad (i=1,\ldots,N;\; t=1,\ldots,T).
 \label{eq002}
\end{eqnarray}
Because $y_{i,t-1}$ is not strictly exogenous, conventional FE and RE estimators are inconsistent \citep{Nickell_1981}. A large literature therefore develops IV and GMM estimators for dynamic panels, including \citet{Anderson_Hsiao_1981}, \citet{Holtz-Eakin_Newey_Rosen_1988}, \citet{Arellano_Bond_1991}, \citet{Arellano_Bover_1995}, and \citet{Blundell_Bond_1998}, among many others. While these approaches accommodate predetermined (weakly exogenous) or endogenous regressors, they rely on the availability and strength of instruments, raising well-known concerns about weak or many instruments \citep{Bun_Windmeijer_2010, Hayakawa_Qi_2020OBES}.

Recent work extends these models to allow for interactive fixed effects, where unobserved heterogeneity enters multiplicatively,
\begin{eqnarray}
 y_{it} = \mu_{t} + \bmg{\beta}' \bm{x}_{it} + \bmg{\eta}_i' \bm{f}_t + \zeta_{it},
 \qquad (i=1,\ldots,N;\; t=1,\ldots,T),
 \label{eq003}
\end{eqnarray}
with $\bm{f}_t$ and $\bmg{\eta}_i$ denoting unobserved factors and loadings. Because standard transformations such as the within transformation and first-differencing no longer eliminate unobserved heterogeneity, identification and estimation are more challenging than in additive models. Existing approaches include GMM estimators \citep{Ahn_Lee_Schmidt_2001, Ahn_Lee_Schmidt_2013}, likelihood-based methods \citep{Bollen_Brand_2010}, and adaptations of the common correlated effects (CCE) estimator of \citet{Pesaran_2006}, which  was originally proposed for large $T$ panels, to short panels \citep{Westerlund_Petrova_Norkute_2019, Brown_Schmidt_Wooldridge_2026}. Most of these methods impose strict exogeneity of regressors or rely on instrumental variables.

The dynamic counterpart with interactive fixed effects,
\begin{eqnarray}
 y_{it} = \mu_{t} + \alpha y_{i,t-1} + \bmg{\beta}' \bm{x}_{it} + \bmg{\eta}_i' \bm{f}_t + v_{it},
 \qquad (i=1,\ldots,N;\; t=1,\ldots,T),
 \label{eq004}
\end{eqnarray}
has likewise been studied using GMM, likelihood, or bias-corrected approaches \citep[see][for a review]{Juodis_Sarafidis_2018}. For example, \citet*{Hayakawa_Pesaran_Smith_2023JAE} propose a transformed quasi-maximum likelihood estimator for this model with strictly exogenous regressors. \citet{Juodis_Sarafidis_2022} allow for endogenous regressors in this setting, but their estimator relies on instruments, with the unobserved factors approximated by observed proxies. Again, identification in the presence of endogeneity is typically tied to the use of instruments.

This paper studies short linear panel regression models that allow simultaneously for dynamics, endogenous regressors, interactive fixed effects and a serially correlated idiosyncratic error. We show that all of these features can be accommodated jointly within covariance structure analysis (CSA) \citep[e.g.,][]{Browne_1974}, which identifies and estimates model parameters from the restrictions that the model places on the variances and covariances of the observed variables. In panel data econometrics, the use of such restrictions goes back to the minimum distance approach of \citet{Chamberlain_1982,Chamberlain_1984}, in which the individual effects are random variables that may be arbitrarily correlated with the regressors. We treat the individual effects and the factor loadings in the same way. Unlike IV and GMM estimators, CSA does not require instruments to be selected or constructed. This does not mean that it uses information unrelated to these estimators. It exploits the same information that underlies these estimators, namely that the regressors are uncorrelated with future innovations, together with the covariance structure of the error term, and CSA uses all of this information jointly (see Section \ref{sec_IVGMM} in the appendix). This information enters as zero restrictions on the parameters of the covariance structure, so that the strictly exogenous, predetermined and endogenous cases differ only in the set of innovations with which the regressors are uncorrelated. Additive fixed effects are the special case of interactive fixed effects with a single factor equal to one. The same estimator therefore applies whether the regressors are strictly exogenous, predetermined or endogenous, and whether the fixed effects are additive or interactive.

The key idea is to model the error term rather than to eliminate it. We parametrize the covariance structure of the error term, which consists of a factor component and a moving average component, and also treat the covariances between the regressors and the error term as additional parameters. The variance of the error term and its covariances with the regressors then admit two representations. The first is the model-implied form, which is a function of all these parameters. It embodies the factor and moving average structure and the zero restrictions described above, but it involves no data. The second is the residual form, which is obtained by replacing the unobserved error term with the residual for a candidate value of the regression coefficients. It is computed from that value and the second moments of the observed variables, but it embodies no restriction of the model. The two forms agree at the true parameter values, and the coefficients are determined by requiring them to agree. The identifying information therefore comes from the restrictions embodied in the model-implied form. Because the covariances between the regressors and the error term are estimated as parameters, the resulting estimator has a built-in correction for endogeneity. In the simple regression model, the estimator is expressed as a generalized least squares (GLS) estimator, which is inconsistent under endogeneity, minus a term that removes the bias due to the correlation between the regressor and the error term. The estimator can thus be viewed as a bias-corrected GLS estimator (Section \ref{sec5}).

The contributions of this paper are threefold. First, we establish local identification of all model parameters for a broad class of short panel models, which includes static and dynamic models with strictly exogenous, predetermined or endogenous regressors and with additive or interactive fixed effects. The conditions are stated separately for the parameters of the error term, for the covariances between the regressors and the error term, and for the regression coefficients, and the condition for the regression coefficients is necessary as well as sufficient given the other two. Second, we show that an identification problem specific to this setting arises. The parameters that determine the covariances between the regressor and the composite error term in the last $m$ periods, where $m$ is the number of factors, are not identified. This problem arises when the regressors are endogenous, or when they are predetermined and there are two or more factors. It does not arise when the regressors are strictly exogenous, as in the model of \citet{Bollen_Brand_2010}, or when they are predetermined and there is only one factor, which may be observed or estimated (Section \ref{sec_ZERO} in the appendix). The latter case includes the model of \citet{Moral-Benito_2013}, in which the individual effects are additive. We show that this problem is resolved by an innocuous reparametrization, which imposes no restriction on the model. Third, we propose a quasi-maximum likelihood (QML) estimator and derive its asymptotic properties under large $N$ and fixed $T$. Because the covariance parameters enter the model-implied covariance matrix linearly given the remaining parameters, they can be concentrated out without a numerical search, which makes the estimator fast to compute despite the high dimension of the parameter vector.

This paper is most closely related to likelihood-based approaches to panel data models, which, like our approach, do not require instruments. \citet{Bollen_Brand_2010} formulate a linear panel regression model with interactive fixed effects within CSA, but they assume that the regressors are strictly exogenous. \citet{Moral-Benito_2013} proposes a likelihood-based estimator for dynamic panels with predetermined regressors, and \citet{Allison_Williams_Benito_2017} implement a closely related maximum likelihood estimator within the structural equation modeling (SEM) framework. \citet{Bai_2013} proposes a factor analytical method for dynamic panels. The last three studies consider additive fixed effects. The likelihood-based estimators of \citet*{Hsiao_Pesaran_Tahmiscioglu_2002} and \citet{Bai_2024} also assume that the regressors are strictly exogenous or predetermined. What is new in this paper is that identification without instruments extends to regressors that are contemporaneously correlated with the error term, in the presence of interactive fixed effects and a serially correlated error. A detailed comparison with existing approaches is provided in Section~\ref{app:related} in the appendix.

Monte Carlo simulations show that the proposed estimator performs well in finite samples and that, in some designs, its standard deviation and root mean squared error are about half those of GMM estimators. We also illustrate the method by estimating a production function with the same data set as \citet{Blundell_Bond_2000}. Applied to the static model with a serially correlated error, the proposed estimator gives estimates close to their system GMM estimates without transforming the model into a dynamic form.

The rest of this paper is organized as follows. Section \ref{sec2} introduces the baseline model and derives its covariance structure. Section \ref{sec3} establishes identification, including the identification problem specific to our setting and its resolution. Section \ref{sec4} extends the results to a dynamic model with a time-invariant regressor. Section \ref{sec5} discusses estimation and inference. Section \ref{sec6} reports Monte Carlo simulations, Section \ref{sec_empirical} presents the empirical illustration, and Section \ref{sec7} concludes. All proofs are provided in the appendix.

Throughout the paper, let $\dim(\bm{a})$ denote the dimension of a vector $\bm{a}$. We also use the superscript ``0" to denote the true parameter values. For example, $\bmg{\theta}^0$ denotes the true value of $\bmg{\theta}$.

\section{Model and covariance structure} \label{sec2}
\subsection{Model}

We consider the following static linear panel regression model with individual-specific loadings on observed factors of a general form, interactive fixed effects with unobserved factors, and a serially correlated error\footnote{This model will be generalized to include a lagged dependent variable and a time-invariant regressor in Section \ref{sec4}.  }
\begin{align}
 y_{it} &= \mu_{t}^{0} + \beta^{0} x_{it} + \eps_{it}, \qquad\left(i=1,...,N; t=1,...,T\right) \label{eq1} \\
\eps _{it} &= \bm{f}_{obs,t}^{\prime }\bmg{\kappa}_{i}+\bm{f}_{est,t}^{0\prime }\bmg{\lambda }_{i}+ \zeta_{it}, \label{eq2} \\
\zeta_{it} &= v_{it}+ \psi_{1}^{0} v_{i,t-1}+\cdots + \psi_{t-1}^{0} v_{i1}, \label{eq_zeta}
\end{align}
where the scalar regressor $x_{it}$ is either strictly exogenous, predetermined (weakly exogenous), or endogenous.\footnote{We focus on the simple regression model for ease of exposition. Models with multiple regressors are discussed in Section \ref{sec_GEN} in the appendix. } $\bm{f}_{obs,t}$ and $\bmg{\kappa}_{i}$ denote $m_{obs} \times 1$ vectors of observed factors and their loadings, $\bm{f}_{est,t}$ and $\bmg{\lambda }_{i}$ denote $m_{est}\times 1$ vectors of unobserved factors and their loadings, and $\mu_{t}^{0}$ denotes the time effects. We refer to $\eps_{it}$ as the composite error term, or simply the error term, to $\zeta_{it}$ as the idiosyncratic error, and to $v_{it}$ as the innovations. Note that $E\left( \bmg{\kappa }_{i}\right) =E\left( \bmg{\lambda }_{i}\right) =\bm{0}$ since a nonzero mean is absorbed into the time effects $\mu_{t}^{0}$. We treat $\bm{f}_{est,t}$ as a vector of nonrandom parameters to be estimated.

The idiosyncratic error $\zeta_{it}$ follows a moving average process of order $t-1$, MA($t-1$), which is possible because $T$ is fixed. An AR or ARMA process that starts at $t=1$ can be written in this form with exponentially decaying $\psi_j$, whereas (\ref{eq_zeta}) leaves $\psi_j$ unrestricted (Section \ref{sec_serial_AR} in the appendix). Imposing $\psi_j = 0$ for $j > q$ gives an MA($q$) process with fewer parameters. Specification (\ref{eq_zeta}) is more restrictive than the fixed effects model, which allows an arbitrary form of serial correlation and heteroskedasticity. Some restriction of this kind is needed for identification when $x_{it}$ is predetermined or endogenous, although it exposes the estimator to misspecification. When $x_{it}$ is strictly exogenous, the restriction can be removed (Section \ref{sec_serial} in the appendix).

The innovations $v_{it}$ in (\ref{eq_zeta}) are serially uncorrelated (Assumption \ref{assERR}(i) below). The regressor is uncorrelated with the future innovations, that is, $x_{it}$ is uncorrelated with $v_{is}$ for $s > t$ (Assumption \ref{assX}(ii) below). It may still be correlated with $\zeta_{is}$ for $s > t$, because $\zeta_{is}$ depends on $v_{i1},...,v_{is}$.

We assume that the observations are generated by the model (\ref{eq1})--(\ref{eq_zeta}) at the true parameter values. Equations (\ref{eq1})--(\ref{eq_zeta}) therefore describe the data generating process, and every parameter appearing in them is a true value and is written with the superscript $0$. The parameters $\beta$, $\bm{f}_{est,t}$ and $\psi_j$ also appear in the model-implied covariance matrices introduced below. There they are free arguments that can take any value in the parameter space, and they are written without the superscript $0$. 

Note that, depending on which factors are included, the composite error term $\eps_{it}$ covers the following three typical cases:
\begin{align*}
\eps_{it}^{(1)} &= \kappa_{i}+ \zeta_{it}, \\
\eps_{it}^{(2)} &= \bm{f}_{est,t}^{0\prime }\bmg{\lambda }_{i} + \zeta_{it}, \\
\eps_{it}^{(3)} &= \kappa_{i}+\bm{f}_{est,t}^{0\prime }\bmg{\lambda }_{i} + \zeta_{it}.
\end{align*}
The composite error $\eps_{it}^{(1)}$ is the standard two-way fixed effects specification \citep[e.g.][]{Baltagi_2013,Hsiao_2014}. The form $\eps_{it}^{(2)}$ has a factor structure and is often called {\it interactive fixed effects} \citep{Bai_2009} or {\it time-varying fixed effects} \citep*{Ahn_Lee_Schmidt_2001,Ahn_Lee_Schmidt_2013}. The form $\eps_{it}^{(3)}$ explicitly accounts for time-invariant fixed effects $\kappa_i$ in addition to interactive fixed effects $\bm{f}_{est,t}^{0\prime }\bmg{\lambda }_{i}$ \citep*{Hayakawa_Pesaran_Smith_2023JAE}. Moreover, our specification allows for a general form of $\bm{f}_{obs,t}$ as long as they are observed (and satisfy certain conditions given below). For instance, whereas it is assumed that $\bm{f}_{obs,t}=1,(t=1,...,T)$ in the conventional FE model, our approach can include observed global variables such as GDP, that is, $\bm{f}_{obs,t}=GDP_t$. Alternatively, $\bm{f}_{obs,t}$ can also be a time trend or a nonlinear function of time, such as a trigonometric function. Note that the conventional FE estimator becomes inconsistent in these cases because the within transformation does not wipe out the fixed effects. Other empirically relevant specifications for $\eps_{it}$ are provided in Section \ref{sec_ERR} in the appendix.

The proposed approach can be used to analyze many empirical models. These include the conventional fixed effects model with strictly exogenous regressors, a model with endogenous regressors where endogeneity is caused by simultaneity, and a model with feedback from the dependent variable to the regressor, where the regressor depends on the previous value of the dependent variable (i.e., a predetermined regressor). Detailed explanations of several empirical models, including both static and dynamic models, are provided in Section \ref{sec_example} in the appendix. 

\subsection{Covariance structure analysis} \label{sec_csa}
We use covariance structure analysis (CSA), which exploits the restrictions that the model places on the second moments of the observables. CSA does not require instruments to be selected or constructed. This is an advantage when the regressors are endogenous and unobserved effects are present, because the choice of suitable instruments is then often difficult. Let $\bm{z}_i$ be the vector of observations and $\bmg{\theta}$ the vector of all parameters, given explicitly in Sections \ref{sec_main} and \ref{sec4}. In CSA, three matrices play an important role. The first is the \emph{model-implied covariance matrix} $\bm{H}_{zz}(\bmg{\theta})$, derived in Section \ref{sec_cov}. It is a matrix-valued function on the parameter space $\bmg{\Theta}$ that involves no data. It is the covariance matrix that $\bm{z}_i$ would have if the data were generated by the model with the parameters set equal to $\bmg{\theta}$. We call the function $\bm{H}_{zz}(\bmg{\theta})$ the \emph{covariance structure} of the model. The second is the population covariance matrix of the observables, $\bmg{\Sigma}_{zz}^{0} = \Var(\bm{z}_i)$. It involves no parameter. The third is the sample covariance matrix $\bm{S}_N$, which is a consistent estimator of $\bmg{\Sigma}_{zz}^{0}$. The model links the first two at the true value $\bmg{\theta}^{0}$,
\begin{equation}
\bmg{\Sigma}_{zz}^{0} = \bm{H}_{zz}(\bmg{\theta}^{0}), \label{truth_link_zz}
\end{equation}
which follows from the assumptions on the data generating process (Sections \ref{sec_assum}, \ref{sec_cov} and \ref{sec4}) and is the only point at which the function $\bm{H}_{zz}$ meets the data.

Identification, the subject of Sections \ref{sec3} and \ref{sec4}, concerns the population. The question is whether, with $\bmg{\Sigma}_{zz}^{0}$ known, $\bmg{\theta}^{0}$ is the only solution of $\bm{H}_{zz}(\bmg{\theta}) = \bmg{\Sigma}_{zz}^{0}$. If another value $\bmg{\theta}^{1} \neq \bmg{\theta}^{0}$ also satisfied $\bm{H}_{zz}(\bmg{\theta}^{1}) = \bmg{\Sigma}_{zz}^{0}$, the observables would have the same covariance matrix under $\bmg{\theta}^{1}$ as under $\bmg{\theta}^{0}$, and their second moments could not tell which of the two is the true value. Since $\bm{H}_{zz}$ is nonlinear, we consider local identification, that is, uniqueness in a neighborhood of $\bmg{\theta}^{0}$ (Section \ref{sec_main}). Estimation, the subject of Section \ref{sec5}, replaces $\bmg{\Sigma}_{zz}^{0}$ by $\bm{S}_N$ and minimizes a discrepancy between $\bm{H}_{zz}(\bmg{\theta})$ and $\bm{S}_N$ over a neighborhood of $\bmg{\theta}^{0}$. Since $\bm{S}_N \overset{p}{\rightarrow} \bmg{\Sigma}_{zz}^{0}$, the consistency of the estimator follows from local identification.

\subsection{Assumptions on the error term and the regressor} \label{sec_assum}
We first write the model in vector form and then state the assumptions on the error term and on the regressor. Specifically, the model given in (\ref{eq1})--(\ref{eq_zeta}) can be written in vector form as follows:
\begin{align}
  \bm{y}_{i} &= \bmg{\mu}^{0} + \beta^{0} \bm{x}_{i} + \bmg{\eps}_{i}, \qquad \left(i=1,...,N \right) \label{eqV1} \\
  \bmg{\eps}_{i} &= \bm{F}_{obs} \bmg{\kappa}_{i} + \bm{F}_{est}^{0} \bmg{\lambda }_{i}+ \bmg{\zeta}_{i} = \bm{F}^{0} \bmg{\eta}_i + \bmg{\Pi}^{0} \bm{v}_i,  \label{eqV2} \\
 \bmg{\zeta}_{i} &= \bmg{\Pi}^{0} \bm{v}_i   \label{eqV3}
 \end{align}
 where $\bm{y}_i=(y_{i1},...,y_{iT})'$, $\bm{x}_i=(x_{i1},...,x_{iT})'$, $\bmg{\eps}_i=(\eps_{i1},...,\eps_{iT})'$,  $\bm{F}_{obs}=(\bm{f}_{obs,1},...,\bm{f}_{obs,T})',(T \times m_{obs})$,  $\bm{F}_{est}=(\bm{f}_{est,1},...,\bm{f}_{est,T})',(T \times m_{est})$, $\bm{F}=(\bm{F}_{obs}, \bm{F}_{est})=(\bm{f}_1,...,\bm{f}_T)',(T \times m)$, $\bm{f}_t=(\bm{f}_{obs,t}',\bm{f}_{est,t}^{\prime})'$, $\bmg{\eta}_i=(\bmg{\kappa}_i', \bmg{\lambda}_i')'$,  $\bmg{\zeta}_i=(\zeta_{i1},...,\zeta_{iT})'$,  $\bm{v}_i=(v_{i1},...,v_{iT})'$,  $\bmg{\mu}=(\mu_{1},...,\mu_{T})'$, 
\begin{eqnarray}
\underset{(T \times T)}{\bmg{\Pi}(\bmg{\psi})} = (\bmg{\pi}_1,...,\bmg{\pi}_T) = \left[  \begin{array}{cccccc}
  1 &  &  &  &   \bm{0} \\
  \psi_{1} & 1 &  &  &    \\
  \psi_{2} & \psi_1 & 1 &  &  \\
  \vdots & \ddots  &  \ddots & \ddots  &  \\
  \psi_{T-1} &   \cdots  & \psi_{2} & \psi_1 & 1
  \end{array}
\right], \label{eqPi}
\end{eqnarray}
$m=m_{obs}+m_{est}$, and $\bmg{\pi}_t$ denotes the $t$th column of $\bmg{\Pi}$. Equation (\ref{eqPi}) defines $\bmg{\Pi}(\bmg{\psi})$ as a matrix-valued function of a generic argument $\bmg{\psi}=(\psi_1,...,\psi_{T-1})'$, while $\bmg{\Pi}^{0} \equiv \bmg{\Pi}(\bmg{\psi}^{0})$ and $\bm{F}^{0} \equiv (\bm{F}_{obs},\bm{F}_{est}^{0})$ in (\ref{eqV2})--(\ref{eqV3}) are the true values that generate the data. Where no confusion arises we write $\bmg{\Pi}$ and $\bm{F}$ for $\bmg{\Pi}(\bmg{\psi})$ and $\bm{F}(\bmg{\phi}) = (\bm{F}_{obs}, \bm{F}_{est}(\bmg{\phi}))$, where $\bmg{\phi}$ is the vector of the free elements of $\bm{F}_{est}$ introduced in the normalization below. We make the following assumptions on the data generating process, and hence on the true values:

\begin{assumptionERR} \label{assERR} \thmanchor
\begin{itemize}
\setlength{\itemsep}{0.0cm}
\item[(i)] The innovation $v_{it}$ in $\zeta_{it}$ is independent over $i$ with $E(v_{it})=0$ and finite fourth moments, and satisfies
\begin{eqnarray*}
\Cov\left( v_{is},v_{it}\right) &=&
\begin{dcases}
\ 0 & s \neq t \\
\sigma_{vv,t}^{0} & s=t
\end{dcases}
,\text{ \ \ \ \ \ }\left( s,t=1,...,T\right) ,
\end{eqnarray*}
where $\sigma_{vv,t}^{0}>0$ for $t=1,...,T$.

\item[(ii)] The unobserved individual effects $\bmg{\eta}_i=(\bmg{\kappa}_i', \bmg{\lambda}_i')',(m \times 1)$, are independent over $i$ with $E(\bmg{\eta}_i)=\bm{0}$, $\Var(\bmg{\eta}_i)=\bmg{\Sigma}_{\eta \eta}^{0}$ and finite fourth moments where
\begin{eqnarray*}
\underset{(m \times m)}{\bmg{\Sigma}_{\eta \eta}^{0}} = \left[
\begin{array}{cc}
\bmg{\Sigma}_{\kappa \kappa}^{0} & \bmg{\Sigma}_{\kappa \lambda}^{0} \\
\bmg{\Sigma}_{\lambda \kappa}^{0} & \bmg{\Sigma}_{\lambda \lambda}^{0}
\end{array}
\right] = \left[
\begin{array}{cc}
\Var(\bmg{\kappa}_i) & \Cov(\bmg{\kappa}_i, \bmg{\lambda}_i) \\
 \Cov(\bmg{\lambda}_i, \bmg{\kappa}_i) & \Var(\bmg{\lambda}_i)
\end{array}
\right]
\end{eqnarray*}
with $\bmg{\Sigma}_{\eta \eta}^{0}$, $\bmg{\Sigma}_{\kappa \kappa}^{0}$ and $\bmg{\Sigma}_{\lambda \lambda}^{0}$ being positive definite.  We also assume that $\bmg{\eta}_i$ is uncorrelated with $v_{it}$, i.e., $\Cov(v_{it},\bmg{\eta}_i)=\bm{0}$ for all $i$ and $t$.

\end{itemize}

\end{assumptionERR}
Note that the matrix expression of Assumption \ref{assERR}(i) is given by
\begin{eqnarray}
\Var(\bm{v}_i)= \underset{(T \times T)}{\bmg{\Sigma}_{vv}^{0}}=\diag(\sigma_{vv,1}^{0},...,\sigma_{vv,T}^{0}).
\end{eqnarray}

\begin{remark}{\normalfont 
Assumption \ref{assERR}(i) allows for time-series heteroskedasticity. Although it is possible to allow for cross-sectional heteroskedasticity, we assume no cross-sectional heteroskedasticity to simplify notation.  Assumption \ref{assERR}(ii) is standard in the literature.
}\end{remark}

For the time-varying regressor $x_{it}$, we make the following assumption:
\begin{assumptionX}\label{assX} \thmanchor  {\normalfont 
\begin{itemize}
\setlength{\itemsep}{0.0cm}
\item[(i)]   $\bm{x}_{i}$ has the following decomposition:
\begin{equation*}
\bm{x}_{i} = \bmg{\mu }_{x}^{0} +\bmg{\xi }_{x,i},
\end{equation*}
where $E\left( \bm{x}_{i} \right) =\bmg{\mu }_{x}^{0}$ and $\bmg{\xi }_{x,i}$ is a random vector that is independent over $i$ with $E(\bmg{\xi}_{x,i})=\bm{0}$ and finite fourth moments. We also let $\Var\left( \bm{x}_{i} \right) =E\left( \bmg{\xi }_{x,i}\bmg{\xi }_{x,i}^{\prime }\right) =\bmg{\Sigma }_{xx}^{0}$ where $\bmg{\Sigma }_{xx}^{0}$ is an unrestricted symmetric positive definite matrix.

\item[(ii)]  The regressor $x_{it}$ is endogenous in the sense that
\begin{eqnarray*}
\Cov\left( {x}_{it},v_{is}\right) &=&
\begin{cases}
{\sigma }_{x_{t}v_{s}}^{0} &  1 \le s \le t \le T    \\
 0 & \text{otherwise}
\end{cases}
.
\end{eqnarray*}

\item[(iii)]  The regressor ${x}_{it}$ is allowed to be correlated with $\bmg{\eta}_i$ such that $\Cov\left( {x}_{it},\bmg{\eta}_{i} \right) =\bmg{\sigma }_{x_t\eta}^{0\prime}$ where $\bmg{\sigma }_{x_t\eta}^{0\prime} = \left( \bmg{\sigma }_{x_t\kappa}^{0 \prime}, \bmg{\sigma }_{x_t\lambda}^{0 \prime} \right) = \left( \Cov \left( {x}_{it}, \bmg{\kappa}_{i} \right), \Cov\left( {x}_{it}, \bmg{\lambda}_{i} \right) \right)$.

\end{itemize}

}\end{assumptionX}

\bigskip

Note that the matrix expressions of Assumption \ref{assX}(ii) and (iii) are given by
\begin{eqnarray}
\Cov(\bm{x}_i, \bm{v}_i) &=& \underset{(T \times T)}{\bmg{\Sigma}_{xv}^{0}} = \left[
\begin{array}{cccc}
\sigma_{x_1v_1}^{0} & 0 & \cdots & 0  \\
\sigma_{x_2v_1}^{0} & \sigma_{x_2v_2}^{0} &  \ddots  & \vdots  \\
\vdots & \ddots  & \ddots & 0  \\
\sigma_{x_Tv_1}^{0} & \cdots & \sigma_{x_T v_{T-1}}^{0}  &  \sigma_{x_T v_T}^{0}
\end{array}
\right], \notag \\
\Cov(\bm{x}_i, \bmg{\eta}_i) &=& \underset{(T \times m)}{\bmg{\Sigma}_{x \eta}^{0}} = \left[
\begin{array}{c}
\bmg{\sigma}_{x_1 \eta}^{0\prime} \\
\vdots \\
\bmg{\sigma}_{x_T \eta}^{0\prime}
\end{array}
\right]. \notag
\end{eqnarray}

\begin{remark}{\normalfont 
The decomposition in Assumption \ref{assX}(i) holds by construction. Assumption \ref{assX}(ii) allows $x_{it}$ to be correlated with the current and past innovations $v_{it},v_{i,t-1},...,v_{i1}$, but not with the future innovations $v_{i,t+1},...,v_{iT}$. We focus on the endogenous case here, since the strictly exogenous and predetermined cases are special cases of it that are obtained by imposing zero restrictions on $\sigma_{x_t v_s}^0$. The details of these cases are provided in Sections \ref{sec_ZERO} and \ref{sec_GEN} in the appendix. 
 Assumption \ref{assX}(iii) allows $x_{it}$ to be correlated with the unobserved individual effects $\bmg{\kappa}_{i}$ and $\bmg{\lambda}_{i}$ in an unrestricted way. In this sense, the individual effects are treated as in the standard fixed effects model, and the model may also be called a correlated random effects model.

}\end{remark}

\paragraph{Normalization of the factor structure} \label{sec_norm}
In our setup, since $\bmg{\kappa}_i$, $\bmg{\lambda}_i$ and $\bm{f}_{est,t}$ are unobserved, an indeterminacy problem arises. This is the standard indeterminacy of factor models, and it is resolved by a normalization. If $\bm{F}_{obs}\bmg{\kappa}_i$ is absent in $\bmg{\eps}_i$, we need to impose $m_{est}^2$ restrictions for identification since $\bm{F}_{est}\bmg{\lambda}_i$ can be written as $\bm{F}_{est} \bmg{\lambda}_i=(\bm{F}_{est} \bm{C}^{-1})(\bm{C}\bmg{\lambda}_i)=\bm{F}_{est}^{*} \bmg{\lambda}_i^*$ for any $m_{est} \times m_{est}$ invertible matrix $\bm{C}$. However, as pointed out by \citet*{Bai_Li_Lu_2016}, when observed factors $\bm{F}_{obs}$ are included, $m_{est}^2$ restrictions are not sufficient for identification. Indeed, as demonstrated by \citet*{Bai_Li_Lu_2016}, there are observationally equivalent models for $\bmg{\eps}_i$:
\begin{eqnarray*}
\bmg{\eps}_i &=& \bm{F}_{obs} \underbrace{(\bmg{\kappa}_i + \bm{C}_2 \bmg{\lambda}_i )}_{{\bmg{\kappa}_i^*}} +  \underbrace{(\bm{F}_{est} \bm{C}_1-\bm{F}_{obs}\bm{C}_2 \bm{C}_1)}_{{\bm{F}_{est}^{*}}} \underbrace{(\bm{C}_1^{-1}\bmg{\lambda}_i)}_{{\bmg{\lambda}_i^*}} + \bmg{\zeta}_i \\
&=& \bm{F}_{obs} \bmg{\kappa}_i^* +  \bm{F}_{est}^{*} \bmg{\lambda}_i^* + \bmg{\zeta}_i = \bmg{\eps}_i^*
\end{eqnarray*}
where $\bm{C}_1$ denotes any $m_{est} \times m_{est}$ invertible matrix and $\bm{C}_2$ denotes any $m_{obs} \times m_{est}$ matrix. This indicates that $m_{est}^2+m_{est}m_{obs}$ restrictions need to be imposed in total. Thus, compared with the case where $\bm{F}_{obs}$ is absent, we need to impose additional $m_{est}m_{obs}$ restrictions when both observed and unobserved factors are present. Whereas there are several ways to impose $m_{est}^2+m_{est}m_{obs}$ restrictions as argued by \citet*{Bai_Li_Lu_2016}, we consider the following restrictions
\begin{eqnarray*}
\bm{F}_{est}(\bmg{\phi})=\left[
\begin{array}{c}
\bmg{\Phi} \\
\bm{I}_{m_{est}}
\end{array}
\right], \quad \text{and} \quad \bmg{\Sigma}_{\lambda \kappa}=\bmg{\Sigma}_{\kappa \lambda}' = \bm{0}_{m_{est} \times m_{obs}}
\end{eqnarray*}
where $\bmg{\Phi}$ is $(T-m_{est}) \times m_{est}$ and $\bmg{\phi}=\VEC[\bmg{\Phi}]$. The true factor matrix in (\ref{eqV2}) is $\bm{F}_{est}^{0}=\bm{F}_{est}(\bmg{\phi}^{0})$. This normalization presumes that the bottom $m_{est} \times m_{est}$ block of the unobserved factor matrix before normalization is nonsingular. Without loss of generality, we take the data generating process to be written in this normalized form, so that the true values also satisfy $\bmg{\Sigma}_{\kappa\lambda}^{0} = \bm{0}$, that is, $\bmg{\Sigma}_{\eta\eta}^{0}$ in Assumption \ref{assERR}(ii) is block diagonal as in (\ref{Sig_eta}) below. This restriction corresponds to the restriction `IRc' in \citet*{Bai_Li_Lu_2016}.  Although there are alternative forms of restrictions, we employ this particular form because it simplifies the theoretical analysis.  Also, note that imposing $m_{est}^2$ restrictions that the bottom $m_{est} \times m_{est}$ block is $\bm{I}_{m_{est}}$ is also used in the GMM approach by \citet*{Ahn_Lee_Schmidt_2013}. Under the first restriction, the free parameters of $\bm{F}_{est}$ are the elements of $\bmg{\Phi}$, and under the second restriction, $\bmg{\Sigma}_{\eta \eta}$ becomes
\begin{eqnarray}
  \bmg{\Sigma}_{\eta \eta} = \left[
    \begin{array}{cc}
      \bmg{\Sigma}_{\kappa \kappa} & \bm{0} \\ 
      \bm{0} & \bmg{\Sigma}_{\lambda \lambda} \\ 
    \end{array}
  \right]. \label{Sig_eta}
\end{eqnarray}

\subsection{Covariance structure of the model} \label{sec_cov}

We now derive the covariance structure of the model (\ref{eq1})--(\ref{eq_zeta}) (or (\ref{eqV1})--(\ref{eqV3}) in vector form), that is, the function $\bm{H}_{zz}(\bmg{\theta})$ of Section \ref{sec_csa}, and verify that it satisfies (\ref{truth_link_zz}) under Assumptions \ref{assERR} and \ref{assX}.

To define the model-implied covariance matrices, we first introduce the parameter vectors:  
\begin{align*}
\bmg{\varphi} &= \left( \bmg{\psi}', \bmg{\phi}' \right)', & \bmg{\psi} &=\left( \psi_1,...,\psi_{T-1} \right)', & \bmg{\phi} &= \VEC \left[ \bmg{\Phi} \right],  \\
\bmg{\sigma}_{\eps \eps} &= \left( \bmg{\sigma}_{vv}',\bmg{\sigma}_{\eta \eta}' \right)', & 
\bmg{\sigma}_{vv} &=\left( \sigma_{vv,1},...,\sigma_{vv,T} \right)', &  \bmg{\sigma}_{\eta \eta} &= \left( \VECH(\bmg{\Sigma}_{\kappa \kappa})', \VECH(\bmg{\Sigma}_{\lambda \lambda})' \right)', \\
\bmg{\sigma}_{xx} &= \VECH \left[ \bmg{\Sigma}_{xx} \right],
\end{align*}
and
\begin{equation}
\bmg{\sigma}_{x \eps} = \left( \bmg{\sigma}_{x_1 \eps}',...,\bmg{\sigma}_{x_T \eps}' \right)', \qquad \underset{((m+t) \times 1)}{\bmg{\sigma}_{x_t \eps}} = \left( \bmg{\sigma}_{x_t \eta}', \sigma_{x_tv_1},..., \sigma_{x_tv_t} \right)', \qquad (t=1,...,T). \label{sig_x_eps}
\end{equation}
We then define the matrix-valued functions $\bm{H}_{yy}$, $\bm{H}_{yx}$ and $\bm{H}_{xx}$ of these arguments by
\begin{eqnarray}
\underset{(T \times T)}{\bm{H}_{yy}}(\beta, \bmg{\varphi},\bmg{\sigma}_{\eps \eps}, \bmg{\sigma}_{x \eps}, \bmg{\sigma}_{xx}) &=&   \bm{H}_{\eps \eps}(\bmg{\varphi}, \bmg{\sigma}_{\eps \eps}) + \beta \bm{H}_{x\eps} (\bmg{\varphi}, \bmg{\sigma}_{x\eps}) + \beta \bm{H}_{x\eps}' (\bmg{\varphi}, \bmg{\sigma}_{x\eps}) + \beta^2  \bm{H}_{xx}(\bmg{\sigma}_{xx}), \notag  \\ 
\underset{(T \times T)}{\bm{H}_{yx}}(\beta, \bmg{\varphi}, \bmg{\sigma}_{x \eps}, \bmg{\sigma}_{xx}) &=&  \bm{H}_{x\eps}' (\bmg{\varphi}, \bmg{\sigma}_{x\eps}) + \beta  \bm{H}_{xx}(\bmg{\sigma}_{xx}), \notag  \\ 
\underset{(T \times T)}{\bm{H}_{xx}}(\bmg{\sigma}_{xx}) &=&  \bmg{\Sigma}_{xx} \label{H_xx}
\end{eqnarray}
where 
\begin{align}
\underset{(T \times T)}{\bm{H}_{\eps \eps}} (\bmg{\varphi}, \bmg{\sigma}_{\eps \eps}) &=  \bm{F} \bmg{\Sigma}_{\eta \eta} \bm{F}' + \bmg{\Pi} \bmg{\Sigma}_{vv}\bmg{\Pi}',  \label{H_eps_eps_E} \\
\underset{(T \times T)}{\bm{H}_{x\eps}} (\bmg{\varphi}, \bmg{\sigma}_{x \eps}) &= \bmg{\Sigma}_{x \eta} \bm{F}' + \bmg{\Sigma}_{xv} \bmg{\Pi}' = \left[
\begin{array}{ccc}
\bm{h}_{x_1 \eps}(\bmg{\varphi}, \bmg{\sigma}_{x_1 \eps}) & \cdots & \bm{h}_{x_T \eps}(\bmg{\varphi}, \bmg{\sigma}_{x_T \eps})
\end{array}
\right]' \label{H_x_eps_E} 
\end{align}
with
\begin{align}
\underset{(T \times 1)}{\bm{h}_{x_t \eps}}(\bmg{\varphi}, \bmg{\sigma}_{x_t \eps}) &= \bm{F} \bmg{\sigma}_{x_t \eta} + \sigma_{x_tv_1} \bmg{\pi}_1 + \cdots + \sigma_{x_tv_t} \bmg{\pi}_t \notag \\
&= \bm{C}_{x_t \eps}(\bmg{\varphi}) \bmg{\sigma}_{x_t \eps}, \qquad \qquad \quad (t=1,...,T)  \label{def_h} \\
\underset{(T \times (m+t))}{\bm{C}_{x_t \eps}(\bmg{\varphi})} &= \left[
\begin{array}{cccc}
\bm{F} & \bmg{\pi}_1 & \cdots & \bmg{\pi}_t
\end{array}
\right], \qquad (t=1,...,T).  \label{C_sig}
\end{align}
Note that $\bmg{\Sigma}_{xx}$ in (\ref{H_xx}) is a free argument, with $\bmg{\sigma}_{xx} = \VECH[\bmg{\Sigma}_{xx}]$, and not $\Var(\bm{x}_i)$. The two coincide only at the true value.

The functions $\bm{H}_{yy}$, $\bm{H}_{yx}$ and $\bm{H}_{xx}$, and the functions $\bm{H}_{\eps\eps}$ and $\bm{H}_{x\eps}$ from which they are built, are model-implied covariance matrices in the sense of Section \ref{sec_csa}, that is, matrix-valued functions of their arguments that involve no data. They are linked to the data only at the true value. Assumptions \ref{assERR} and \ref{assX} imply that
\begin{align}
\Var\left( \bmg{\eps}_{i}\right) &= \bm{H}_{\eps \eps}\left( \bmg{\varphi}^{0}, \bmg{\sigma}_{\eps \eps}^{0}\right), &
\Cov\left( \bm{x}_{i}, \bmg{\eps}_{i}\right) &= \bm{H}_{x \eps}\left( \bmg{\varphi}^{0}, \bmg{\sigma}_{x \eps}^{0}\right), &
\Var\left( \bm{x}_{i}\right) &= \bm{H}_{xx}\left( \bmg{\sigma}_{xx}^{0}\right). \label{truth_link}
\end{align}
Equations (\ref{H_eps_eps_E})--(\ref{C_sig}) define functions that can be evaluated at any point of the parameter space. Equation (\ref{truth_link}) states that, evaluated at the true value, they give the actual covariance matrices of the observables and the error term. Since $\bm{y}_i = \bmg{\mu}^{0} + \beta^{0}\bm{x}_i + \bmg{\eps}_i$ by (\ref{eqV1}), it follows from (\ref{truth_link}) that $\Var(\bm{y}_i) = \bm{H}_{yy}(\beta^{0}, \bmg{\varphi}^{0}, \bmg{\sigma}_{\eps\eps}^{0}, \bmg{\sigma}_{x\eps}^{0}, \bmg{\sigma}_{xx}^{0})$ and $\Cov(\bm{y}_i, \bm{x}_i) = \bm{H}_{yx}(\beta^{0}, \bmg{\varphi}^{0}, \bmg{\sigma}_{x\eps}^{0}, \bmg{\sigma}_{xx}^{0})$. Hence (\ref{truth_link_zz}) holds for $\bm{z}_i = (\bm{y}_i', \bm{x}_i')'$, where $\bm{H}_{zz}(\bmg{\theta})$ is the $2T \times 2T$ matrix with diagonal blocks $\bm{H}_{yy}$ and $\bm{H}_{xx}$ and off-diagonal blocks $\bm{H}_{yx}$ and $\bm{H}_{yx}'$. The parameter vector $\bmg{\theta}$ and the final form of $\bm{H}_{zz}(\bmg{\theta})$, which uses the reparametrization of Section \ref{sec_H_xeps}, are given in (\ref{H_zz1}).

We denote the parameter space by $\bmg{\Theta}$. We assume that, at every $\bmg{\theta} \in \bmg{\Theta}$, the variance parameters are positive and finite, that is, $\bmg{\Sigma}_{\kappa\kappa}$ and $\bmg{\Sigma}_{\lambda\lambda}$ are positive definite and $0<\sigma_{vv,t}< \infty$ for $t=1,...,T$, and $\bm{H}_{zz}(\bmg{\theta})$ is positive definite, and that $\bmg{\theta}^{0}$ is an interior point of $\bmg{\Theta}$.

\section{Identification} \label{sec3}
In this section, we study identification of the true parameter value $\bmg{\theta}^{0}$. We proceed in two steps. In Section \ref{sec_H_xeps}, we treat $\bmg{\varphi}$ as known and ask whether the covariance parameters $\bmg{\sigma}_{x\eps}$ can be recovered from $\bm{H}_{x\eps}(\bmg{\varphi},\bmg{\sigma}_{x\eps})$. This is where an identification problem specific to our setting arises, and we resolve it by a reparametrization. In Section \ref{sec_main}, we then establish identification of the whole parameter vector. The identification of $(\bmg{\varphi},\bmg{\sigma}_{\eps\eps})$ from $\bm{H}_{\eps \eps}(\bmg{\varphi},\bmg{\sigma}_{\eps\eps})$ depends on the specification of the error term only. It is ensured in Section \ref{sec_main} by a high-level assumption, and more primitive conditions are given in the appendix. Throughout, the information on $\beta$ comes from two sources. The first is the restriction that $\Var(\bmg{\eps}_i)$ has the factor and moving average structure of $\bm{H}_{\eps\eps}$, which standard IV and GMM estimators do not use. The second is the restriction that $x_{it}$ is uncorrelated with the future innovations $v_{is}$, $s > t$, which is contained in $\Cov(\bm{x}_i, \bmg{\eps}_i)$ and underlies IV and GMM estimators. We make the role of each source explicit below.

\subsection{Identification of $\bmg{\sigma}_{x\eps}$ from $\bm{H}_{x\eps}(\bmg{\varphi}, \bmg{\sigma}_{x\eps})$} \label{sec_H_xeps}
To study the identification of $\bmg{\sigma}_{x\eps}$ from $\bm{H}_{x\eps}(\bmg{\varphi}, \bmg{\sigma}_{x\eps})$, we make the following assumption:
\begin{assumptionRKXE} \label{assRK2}
The $T \times T$ matrix $\left[ \bm{F}^{0}, \bmg{\pi}_1^{0},...,\bmg{\pi}_{T-m}^{0} \right]$ has full rank, where $\bmg{\pi}_t^{0}$ is the $t$th column of $\bmg{\Pi}^{0}$.

\end{assumptionRKXE}

\begin{remark}{\normalfont 
Assumption \ref{assRK2} restricts the relationship between the factor matrix $\bm{F}^{0}$ and the moving average structure through $\bmg{\pi}_1^{0},...,\bmg{\pi}_{T-m}^{0}$. It ensures that a change in the covariances between the regressor and the individual effects cannot be offset by a change in the covariances between the regressor and $v_{is}$. 
For more details, see Section \ref{sec_REM_RK12} in the appendix.

}\end{remark}

The following proposition concerns the identification of $\bmg{\sigma}_{x_t\eps}$ from $\bm{h}_{x_t \eps}(\bmg{\varphi}, \bmg{\sigma}_{x_t \eps})$, whose transpose is the $t$th row of $\bm{H}_{x\eps}(\bmg{\varphi}, \bmg{\sigma}_{x\eps})$.

\begin{proposition} \label{prop2} \thmanchor
\begin{itemize}
\setlength{\itemsep}{0.0cm}
\item[(a)] Let Assumption \ref{assRK2} hold. Then, for $t=1,...,T-m$ and $\bmg{\sigma}_{x_t\eps} \neq \bmg{\sigma}_{x_t\eps}^{0}$, we have $\bm{h}_{x_t \eps}(\bmg{\varphi}^{0},\bmg{\sigma}_{x_t\eps}) \neq$ $\bm{h}_{x_t \eps}(\bmg{\varphi}^{0}, \bmg{\sigma}_{x_t\eps}^{0})$.
\item[(b)] For $t=T-m+1,...,T$ and any $\bmg{\varphi}$, there exists $\bmg{\sigma}_{x_t\eps} \neq \bmg{\sigma}_{x_t\eps}^{0}$ such that $\bm{h}_{x_t \eps}(\bmg{\varphi}, \bmg{\sigma}_{x_t\eps}) = \bm{h}_{x_t \eps}(\bmg{\varphi}, \bmg{\sigma}_{x_t\eps}^{0})$.
\end{itemize}

\end{proposition}
The proof is provided in Section \ref{proof_prop2} in the appendix.

\begin{remark}{\normalfont 
This proposition indicates that, once $\bmg{\varphi}^{0}$ is known, $\bmg{\sigma}_{x_1\eps}^0,...,\bmg{\sigma}_{x_{T-m}\eps}^0$ are determined by $\bm{h}_{x_t \eps}(\bmg{\varphi}^{0},\bmg{\sigma}_{x_t\eps}^{0}), (t=1,...,T-m)$, but $\bmg{\sigma}_{x_{T-m+1}\eps}^0,...,\bmg{\sigma}_{x_{T}\eps}^0$ are not determined, even when $\bmg{\varphi}^{0}$ is known. The identification problem thus arises in the last $m$ periods, $t=T-m+1,...,T$.

}\end{remark}

\subsubsection{Source of the identification problem}
To address this identification problem, we first examine why it arises. For this purpose, we provide the following lemma.
\begin{lemma} \label{lem1}
Let us consider $\bm{H}_{x \eps}(\bmg{\varphi}, \bmg{\sigma}_{x \eps})$ given by (\ref{H_x_eps_E}). 
\begin{itemize}
\item[(a)] We have
\begin{eqnarray*}
\VEC \left[ \bm{H}_{x \eps}'(\bmg{\varphi}, \bmg{\sigma}_{x \eps}) \right] &=& \left[
\begin{array}{c}
\bm{h}_{x_1 \eps}(\bmg{\varphi},\bmg{\sigma}_{x_1 \eps}) \\
\vdots \\
\bm{h}_{x_T \eps}(\bmg{\varphi},\bmg{\sigma}_{x_T \eps})
\end{array}
\right] = \bm{C}_{x \eps}(\bmg{\varphi}) \bmg{\sigma}_{x \eps}  
\end{eqnarray*}
where $\bm{C}_{x \eps}(\bmg{\varphi}) = \diag \left[  \bm{C}_{x_1 \eps}(\bmg{\varphi}),  \cdots,  \bm{C}_{x_T \eps}(\bmg{\varphi}) \right]$, and $\bm{h}_{x_t \eps}(\bmg{\varphi}, \bmg{\sigma}_{x_t \eps})$, $\bm{C}_{x_t \eps}(\bmg{\varphi})$ and $\bmg{\sigma}_{x \eps}$ are defined in (\ref{def_h}), (\ref{C_sig}), and (\ref{sig_x_eps}), respectively.

\item[(b)] For $t=1,...,T-m$, $\bm{C}_{x_t \eps}(\bmg{\varphi}^{0})$ has full column rank under Assumption \ref{assRK2}. However, for $t=T-m+1,...,T$, $\bm{C}_{x_t \eps}(\bmg{\varphi})$ does not have full column rank for any $\bmg{\varphi}$ because its number of columns, $m+t$, exceeds its number of rows, $T$.
\item[(c)] We have
\begin{eqnarray*}
\rank \left[ \bm{C}_{x \eps}(\bmg{\varphi}) \right] \le \dim(\bmg{\sigma}_{x \eps}) - \frac{m(m+1)}{2}.
\end{eqnarray*}

\end{itemize}

\end{lemma}
The proof is provided in Section \ref{proof_lemma1} in the appendix.

\bigskip

To see why the identification problem arises, suppose that $\bmg{\varphi} = \bmg{\varphi}^{0}$ is known and that the value of $\bm{H}_{x \eps}(\bmg{\varphi}, \bmg{\sigma}_{x \eps})$ is known. Then, from (\ref{def_h}), we have
\begin{eqnarray*}
\bm{h}_{x_1 \eps}(\bmg{\varphi}, \bmg{\sigma}_{x_1 \eps}) &=& \bm{C}_{x_1 \eps}(\bmg{\varphi}) \bmg{\sigma}_{x_1 \eps}, \\
&\vdots & \\
\bm{h}_{x_{T-m} \eps}(\bmg{\varphi}, \bmg{\sigma}_{x_{T-m} \eps}) &=& \bm{C}_{x_{T-m} \eps}(\bmg{\varphi}) \bmg{\sigma}_{x_{T-m} \eps}, \\
\bm{h}_{x_{T-m+1} \eps}(\bmg{\varphi}, \bmg{\sigma}_{x_{T-m+1} \eps}) &=& \bm{C}_{x_{T-m+1} \eps}(\bmg{\varphi}) \bmg{\sigma}_{x_{T-m+1} \eps}, \\
&\vdots & \\
\bm{h}_{x_{T} \eps}(\bmg{\varphi}, \bmg{\sigma}_{x_{T} \eps}) &=& \bm{C}_{x_{T} \eps}(\bmg{\varphi}) \bmg{\sigma}_{x_{T} \eps}. 
\end{eqnarray*}
Since $\bm{C}_{x_t \eps}(\bmg{\varphi})$, a $T \times (m+t)$ matrix, has full column rank for $t=1,...,T-m$ under Assumption \ref{assRK2} by Lemma \ref{lem1}(b), $\bmg{\sigma}_{x_{1} \eps}, \cdots, \bmg{\sigma}_{x_{T-m} \eps}$ are identified as
\begin{equation*}
\bmg{\sigma}_{x_{t} \eps}=\left( \bm{C}_{x_{t} \eps}^{\prime }(\bmg{\varphi}) \bm{C}_{x_{t} \eps}(\bmg{\varphi}) \right)^{-1} \bm{C}_{x_{t} \eps}^{\prime } (\bmg{\varphi})\bm{h}_{x_t \eps}(\bmg{\varphi}, \bmg{\sigma}_{x_t \eps}), \qquad (t=1,...,T-m),
\end{equation*}
which is Proposition \ref{prop2}(a).

However, in the last $m$ equations with $t=T-m+1,...,T$, since $\bm{C}_{x_{t} \eps}(\bmg{\varphi})$ is a $T \times (T+q_t)$ matrix with $q_t=t-(T-m) \ge 1$, it does not have full column rank (Lemma \ref{lem1}(b)), and therefore,  $\bmg{\sigma}_{x_{T-m+1}\eps},...,\bmg{\sigma}_{x_{T}\eps}$ are not identified (Proposition \ref{prop2}(b)).
   The intuition behind this result can be explained as follows. Suppose that, for a given $\bmg{\varphi}$, the value of the $T \times 1$ vector $\bm{h}_{x_t \eps}(\bmg{\varphi}, \bmg{\sigma}_{x_t\eps})$ is known for $t=T-m+1,...,T$. The $(T+q_t) \times 1$ unknown parameter vector $\bmg{\sigma}_{x_t\eps}$ enters the model-implied covariance matrices only through $\bm{h}_{x_t \eps}(\bmg{\varphi}, \bmg{\sigma}_{x_t\eps})$. However, $\bm{h}_{x_t \eps}(\bmg{\varphi}, \bmg{\sigma}_{x_t\eps})$ has only $T$ elements, which is not sufficient to identify $T+q_t$ parameters. Also, note that $\sum_{t=T-m+1}^T q_t = m(m+1)/2$, which is identical to the degree of rank reduction in Lemma \ref{lem1}(c).

\subsubsection{How to address the identification problem}
Identification fails because there are more parameters than covariances, so that the number of parameters must be reduced. There are two ways to do this. The first is to impose zero restrictions, and the second is to reparametrize the model. Because imposing zero restrictions could result in model misspecification, we focus on reparametrization here.\footnote{Let us consider the case with $m=1$. In this case, the identification problem arises in the last period $t=T$, that is, in $\bm{h}_{x_T \eps}(\bmg{\varphi}, \bmg{\sigma}_{x_T \eps})$, where $\bmg{\sigma}_{x_T \eps} = (\sigma_{x_T \eta}, \sigma_{x_Tv_1},...,\sigma_{x_Tv_T})'$ is $(T+1) \times 1$. 
If we assume $\sigma_{x_{T}v_{1}}^0=0$, then the number of parameters in $\bm{h}_{x_{T}\eps}\left( \bmg{\varphi},\bmg{\sigma}_{x_{T}\eps}\right)$ is reduced to $T$, which is identical to the number of equations, and they are identified under a rank condition analogous to Assumption \ref{assRK2} (Assumption \ref{assRKXEG} in Section \ref{sec_ZERO} in the appendix). Although assuming $\sigma _{x_{T}v_{1}}^0=0$ might be plausible for moderate $T$, we cannot rule out the possibility that $\Cov(x_{iT},v_{i1})=\sigma_{x_Tv_1}^0 \neq 0$. In such cases, an incorrect assumption will be made and may result in inconsistency.} For details on imposing zero restrictions, see Section \ref{sec_ZERO} in the appendix.

\paragraph{Reparametrization}
Because the identification problem arises in the last $m$ periods, $t=T-m+1,...,T$, we focus on these periods. Specifically, for $t=T-m+1,...,T$, we rewrite $\bm{h}_{x_{t}\eps}\left( \bmg{\varphi}, \bmg{\sigma}_{x_{t}\eps} \right)$ as follows
\begin{eqnarray}
\underset{(T \times 1)}{\bm{h}_{x_{t}\eps}}\left( \bmg{\varphi}, \bmg{\sigma}_{x_{t}\eps} \right) = \bm{F} \bmg{\sigma}_{x_{t}\eta} +  \sigma_{x_tv_1} \bmg{\pi}_1 + \cdots + \sigma_{x_tv_t} \bmg{\pi}_t = \underset{(T \times 1)}{\bmg{\vartheta}_{x_{t}\eps}} = \left( \vartheta_{x_t \eps_1}, \vartheta_{x_t \eps_2},..., \vartheta_{x_t \eps_T} \right)' \label{eq_repara}
\end{eqnarray}
where  $\bmg{\vartheta}_{x_{t}\eps}$ is the new $T \times 1$ parameter vector to be estimated, whose true value has elements $\vartheta_{x_t \eps_s}^{0}=\Cov(x_{it},\eps_{is})$. 
Note that $\bmg{\sigma}_{x_{t}\eps}$ is a $(T+q_t) \times 1$ vector with $q_t \ge 1$ whereas $\bmg{\vartheta}_{x_{t}\eps}$ is a $T \times 1$ vector. Hence, this reparametrization reduces the number of parameters by $q_t$.
Because the elements of $\bmg{\sigma}_{x_{t}\eps}$, namely $\bmg{\sigma}_{x_{t}\eta}$ and $\sigma_{x_tv_s}$, $(s=1,...,t)$, cannot be identified separately, we do not try to identify them. Instead, we estimate their linear combinations in (\ref{eq_repara}), that is, the covariances between $x_{it}$ and $\eps_{i1},...,\eps_{iT}$, as new parameters. 
Importantly, this reparametrization is innocuous because it does not impose any additional restrictions on the model, but simply reflects the fact that certain parameters are not separately identified. In addition, note that this reparametrization needs to be applied only for the last $m$ periods, $t=T-m+1,...,T$, since  $\bmg{\sigma}_{x_t \eps}$ in the first $T-m$ periods ($t=1,...,T-m$) are identified.

\bigskip

With the reparametrization (\ref{eq_repara}), equation (\ref{def_h}) can be written as 
\begin{eqnarray*}
\bm{h}_{x_t \eps}(\bmg{\varphi},\bmg{\omega}_{x_t \eps}) = \bmg{\Gamma}_{x_t \eps} (\bmg{\varphi}) \bmg{\omega}_{x_t \eps}
\end{eqnarray*}
where
\begin{eqnarray}
\bmg{\Gamma}_{x_t \eps}(\bmg{\varphi}) &=& \left\{
\begin{array}{cl}
\bm{C}_{x_t \eps}(\bmg{\varphi}) = \left[ 
\begin{array}{cccc}
\bm{F} & \bmg{\pi}_1 & \cdots & \bmg{\pi}_{t}
\end{array}
 \right] & (t=1,...,T-m)  \\
\bm{I}_T & (t=T-m+1,...,T)
\end{array}
\right., \label{C_xeps_star} \\
 \bmg{\omega}_{x_t \eps} &=& \left\{
\begin{array}{cll}
\underset{((m+t) \times 1)}{\bmg{\sigma}_{x_t \eps}} &= \left( \bmg{\sigma}_{x_t \eta}', \sigma_{x_tv_1},...,\sigma_{x_t v_t} \right)' & (t=1,...,T-m) \\
\underset{(T \times 1)}{\bmg{\vartheta}_{x_t \eps}} &= \left( \vartheta_{x_t \eps_1}, \vartheta_{x_t \eps_2},...,\vartheta_{x_t \eps_T} \right)' &  (t=T-m+1,...,T)  
\end{array}
\right.. \notag
\end{eqnarray}
The model-implied covariance matrix $\bm{H}_{x \eps }(\bmg{\varphi}, \bmg{\sigma}_{x \eps})$ with this reparametrization can be written as 
\begin{eqnarray}
\bm{H}_{x \eps}^{\star}(\bmg{\varphi}, \bmg{\omega}_{x\eps}) &=& \left[
\begin{array}{c}
\dot{\bmg{\Sigma}}_{x\eta} \bm{F}' + \dot{\bmg{\Sigma}}_{xv} \bmg{\Pi}'  \\  \hdashline
\ddot{\bmg{\Sigma}}_{x \eps }
\end{array}
\right] \notag \\
&=& \bigl[ \bm{h}_{x_1 \eps}(\bmg{\varphi}, \bmg{\sigma}_{x_1 \eps}), \ldots, \bm{h}_{x_{T-m} \eps}(\bmg{\varphi}, \bmg{\sigma}_{x_{T-m} \eps}), \bmg{\vartheta}_{x_{T-m+1} \eps}, \ldots, \bmg{\vartheta}_{x_T \eps} \bigr]' \label{H_x_eps_star}
\end{eqnarray}
where 
\begin{eqnarray}
\bmg{\omega}_{x\eps} &=& \left( \dot{\bmg{\sigma}}_{x\eps}', \bmg{\vartheta}_{x\eps}' \right)', \quad \dot{\bmg{\sigma}}_{x\eps}=\left( \bmg{\sigma}_{x_1 \eps}',...,\bmg{\sigma}_{x_{T-m} \eps}' \right)', \quad  \bmg{\vartheta}_{x\eps} = \left( \bmg{\vartheta}_{x_{T-m+1} \eps}',...,\bmg{\vartheta}_{x_{T} \eps}' \right)', \label{sig_xeps_star}
\end{eqnarray}
and $\dot{\bmg{\Sigma }}_{x \eta }$ and $\dot{\bmg{\Sigma }}_{x v }$ are the first $(T-m)$ rows of $\bmg{\Sigma }_{x \eta }$ and $\bmg{\Sigma }_{x v}$, respectively, and $\ddot{\bmg{\Sigma}}_{x \eps }$ is the $m \times T$ unrestricted matrix whose rows are $\bmg{\vartheta}_{x_t\eps}^{\prime}$, $t=T-m+1,...,T$. By construction, $\bm{H}_{x \eps}^{\star}(\bmg{\varphi}, \bmg{\omega}_{x\eps}) = \bm{H}_{x \eps}(\bmg{\varphi}, \bmg{\sigma}_{x \eps})$ whenever $\bmg{\vartheta}_{x_t \eps} = \bm{h}_{x_t \eps}(\bmg{\varphi}, \bmg{\sigma}_{x_t \eps})$ for $t=T-m+1,...,T$, as in (\ref{eq_repara}). 

\

The following lemma is the basis for determining $\bmg{\omega}_{x \eps}^{0}$ once $\bmg{\varphi}^{0}$ is known.

\begin{lemma} \label{lem2}
Consider the reparametrized model-implied covariance matrix $\bm{H}_{x \eps}^{\star} (\bmg{\varphi}, \bmg{\omega}_{x \eps})$ given in (\ref{H_x_eps_star}). 
\begin{itemize}
\item[(a)] We have
\begin{eqnarray*}
\VEC \left[ \bm{H}_{x \eps}^{\star \prime}(\bmg{\varphi}, \bmg{\omega}_{x \eps}) \right] &=& \bmg{\Gamma}_{x \eps} (\bmg{\varphi}) \bmg{\omega}_{x \eps}  
\end{eqnarray*}
where $\bmg{\Gamma}_{x \eps}(\bmg{\varphi}) =  \diag \left[ \bmg{\Gamma}_{x_1 \eps} (\bmg{\varphi}),  \cdots,  \bmg{\Gamma}_{x_{T} \eps} (\bmg{\varphi}) \right] =  \diag \left[  \bm{C}_{x_1 \eps}(\bmg{\varphi}),  \cdots,  \bm{C}_{x_{T-m} \eps}(\bmg{\varphi}), \bm{I}_T, \cdots, \bm{I}_T \right]$ and $\bmg{\omega}_{x \eps}$ is defined in (\ref{sig_xeps_star}).

\item[(b)] Under Assumption \ref{assRK2}, $\bmg{\Gamma}_{x \eps}(\bmg{\varphi}^{0})$ has full column rank.

\end{itemize}

\end{lemma}
The proof is provided in Section \ref{proof_lemma2} in the appendix.

\begin{proposition} \label{prop3}
Let Assumption \ref{assRK2} hold. Then, for $\bmg{\omega}_{x\eps} \neq \bmg{\omega}_{x\eps}^{0}$, we have $\bm{H}_{x \eps}^{\star}(\bmg{\varphi}^{0}, \bmg{\omega}_{x \eps}) \neq \bm{H}_{x \eps}^{\star}(\bmg{\varphi}^{0}, \bmg{\omega}_{x \eps}^{0})$.

\end{proposition}
The proof is provided in Section \ref{proof_prop3} in the appendix.

\begin{remark}{\normalfont 
This proposition indicates that, once $\bmg{\varphi}^{0}$ is known, $\bmg{\omega}_{x\eps}^{0}$ is determined by $\bm{H}_{x \eps}^{\star}$.

}\end{remark}

The modified expressions of $\bm{H}_{yy}$ and $\bm{H}_{yx}$ with the reparametrized $\bm{H}_{x\eps}$ are given by 
\begin{align}
\bm{H}_{yy}^{\star}(\beta, \bmg{\varphi},\bmg{\sigma}_{\eps \eps},\bmg{\omega}_{x \eps}, \bmg{\sigma}_{xx}) &=   \bm{H}_{\eps \eps}(\bmg{\varphi}, \bmg{\sigma}_{\eps \eps}) + \beta \bm{H}_{x\eps}^{\star} (\bmg{\varphi}, \bmg{\omega}_{x\eps}) + \beta \bm{H}_{x\eps}^{\star \prime} (\bmg{\varphi}, \bmg{\omega}_{x\eps}) +  \beta^2  \bm{H}_{xx}(\bmg{\sigma}_{xx}), \notag \\ \label{H_yy_star} \\ 
\bm{H}_{yx}^{\star}(\beta, \bmg{\varphi}, \bmg{\omega}_{x \eps}, \bmg{\sigma}_{xx}) &=  \bm{H}_{x\eps}^{\star \prime} (\bmg{\varphi}, \bmg{\omega}_{x\eps}) + \beta  \bm{H}_{xx}(\bmg{\sigma}_{xx})   \label{H_yx_star}
\end{align}
where $\bm{H}_{\eps \eps}(\bmg{\varphi}, \bmg{\sigma}_{\eps \eps})$ and $\bm{H}_{x\eps}^{\star} (\bmg{\varphi}, \bmg{\omega}_{x\eps})$ are given by (\ref{H_eps_eps_E}) and (\ref{H_x_eps_star}), respectively.

\subsection{Main result} \label{sec_main}
Having investigated $\bm{H}_{x\eps}^{\star}$ in Section \ref{sec_H_xeps}, we now consider the identification of the whole parameter vector, which includes the main structural parameter $\beta$. The key point is that the second moments involving the error term admit \emph{two} distinct representations, and that $\beta$ is determined by requiring them to agree.

The first is the \emph{model-implied form}. It consists of the model-implied covariance matrices $\bm{H}_{\eps\eps}(\bmg{\varphi},\bmg{\sigma}_{\eps\eps})$ and $\bm{H}_{x \eps}^{\star}(\bmg{\varphi},\bmg{\omega}_{x\eps})$, which are built from the structure (\ref{eqV2}) of the error term and from the covariances between the regressor and the error term, and do not involve $\beta$.

The second is the \emph{residual form}. For a candidate value $\beta$, define the residual $\bmg{\eps}_i(\beta) = \bm{y}_i - \bmg{\mu}^{0} - \beta \bm{x}_i$, which is a linear combination of observables and carries none of the structure (\ref{eqV2}). By (\ref{eqV1}), we have
\begin{equation}
\bmg{\eps}_i(\beta) = \bmg{\eps}_i + \left( \beta^{0} - \beta \right) \bm{x}_i, \label{resid_decomp_static}
\end{equation}
which makes explicit that the residual coincides with the structural error $\bmg{\eps}_i$ in (\ref{eqV1}) only at the true value, $\bmg{\eps}_i(\beta^{0}) = \bmg{\eps}_i$, and that, when $\beta$ deviates from $\beta^{0}$, the two differ by a term proportional to the regressor. The residual forms themselves are computed from the second moments of observables, as follows. For a symmetric $2T \times 2T$ matrix $\bmg{\Sigma}_{zz}$ with $\bmg{\sigma}_{zz} = \VECH[\bmg{\Sigma}_{zz}]$, partitioned conformably with $\bm{z}_i = (\bm{y}_i', \bm{x}_i')'$ so that its diagonal blocks are $\bmg{\Sigma}_{yy}$ and $\bmg{\Sigma}_{xx}$ and its lower-left block is $\bmg{\Sigma}_{xy}$, define the matrix-valued functions
\begin{align}
\underset{(T \times T)}{\bm{R}_{\eps \eps}}(\beta \, ; \bmg{\sigma}_{zz}) &= \bmg{\Sigma}_{yy} - \beta \left( \bmg{\Sigma}_{xy} + \bmg{\Sigma}_{xy}' \right) + \beta^2 \bmg{\Sigma}_{xx}, \label{R_eps_eps} \\
\underset{(T \times T)}{\bm{R}_{x \eps}}(\beta \, ; \bmg{\sigma}_{zz}) &= \bmg{\Sigma}_{xy} - \beta \bmg{\Sigma}_{xx}, \label{R_x_eps}
\end{align}
where $\bmg{\Sigma}_{yy}$, $\bmg{\Sigma}_{xy}$ and $\bmg{\Sigma}_{xx}$ denote the blocks of the argument $\bmg{\Sigma}_{zz}$. The semicolon separates the structural parameter $\beta$, which is to be solved for, from the moment vector, which is taken as given. In particular, $\bmg{\Sigma}_{xx}$ here is not the argument of $\bm{H}_{xx}$. These functions are linked to the data when they are evaluated at the population second moments $\bmg{\sigma}_{zz}^{0} = \VECH[\Var(\bm{z}_i)]$, whose blocks are $\bmg{\Sigma}_{yy}^{0} = \Var(\bm{y}_i)$, $\bmg{\Sigma}_{xy}^{0} = \Cov(\bm{x}_i, \bm{y}_i)$ and $\bmg{\Sigma}_{xx}^{0} = \Var(\bm{x}_i)$. Since $\bmg{\eps}_i(\beta) = \bm{y}_i - \bmg{\mu}^{0} - \beta \bm{x}_i$, its variance and its covariance with $\bm{x}_i$ are
\begin{eqnarray*}
\Var\left( \bmg{\eps}_i(\beta) \right) &=& \bmg{\Sigma}_{yy}^{0} - \beta \left( \bmg{\Sigma}_{xy}^{0} + \bmg{\Sigma}_{xy}^{0\prime} \right) + \beta^2 \bmg{\Sigma}_{xx}^{0}, \\
\Cov\left( \bm{x}_i, \bmg{\eps}_i(\beta) \right) &=& \bmg{\Sigma}_{xy}^{0} - \beta \bmg{\Sigma}_{xx}^{0}.
\end{eqnarray*}
The right-hand sides are (\ref{R_eps_eps}) and (\ref{R_x_eps}) evaluated at $\bmg{\sigma}_{zz}^{0}$. Hence, for every $\beta$, we have
\begin{equation}
\bm{R}_{\eps \eps}(\beta \, ; \bmg{\sigma}_{zz}^{0}) = \Var\left( \bmg{\eps}_i(\beta) \right), \qquad \bm{R}_{x \eps}(\beta \, ; \bmg{\sigma}_{zz}^{0}) = \Cov\left( \bm{x}_i, \bmg{\eps}_i(\beta) \right). \label{R_data}
\end{equation}

The residual form thus differs from the model-implied form in two respects. The model-implied form $\bm{H}$ is a function of the parameters that involves no data, and it is linked to the data only at the true value through (\ref{truth_link}). The residual form $\bm{R}$ is a function of $\beta$ that is linked to the data for every $\beta$ through (\ref{R_data}), but it embodies no restriction from the structure (\ref{eqV2}).
In the identification analysis, the moment vector is $\bmg{\sigma}_{zz}^{0}$, which consists only of second moments of the observables. It is therefore directly identified from the data and may be treated as known, so that $\beta$ is the only unknown in $\bm{R}_{\eps \eps}(\beta \, ; \bmg{\sigma}_{zz}^{0})$ and $\bm{R}_{x \eps}(\beta \, ; \bmg{\sigma}_{zz}^{0})$.

Since $\bmg{\eps}_i(\beta^{0}) = \bmg{\eps}_i$ by (\ref{resid_decomp_static}), it follows from (\ref{truth_link}), (\ref{eq_repara}) and (\ref{R_data}) that the two representations agree at the true value,
\begin{equation}
\begin{aligned}
\bm{H}_{\eps \eps}\left( \bmg{\varphi}^{0},\bmg{\sigma}_{\eps\eps}^{0}\right) &= \Var(\bmg{\eps}_i) = \bm{R}_{\eps \eps}\left( \beta^{0} \, ; \bmg{\sigma}_{zz}^{0}\right), \\
\bm{H}_{x \eps}^{\star}\left( \bmg{\varphi}^{0},\bmg{\omega}_{x\eps}^{0}\right) &= \Cov(\bm{x}_i, \bmg{\eps}_i) = \bm{R}_{x \eps}\left( \beta^{0} \, ; \bmg{\sigma}_{zz}^{0}\right),
\end{aligned}
\label{two_forms_agree}
\end{equation}
and the identification question is whether they can agree anywhere else.

Let $\bmg{\theta} = ( \beta, \bmg{\varphi}', \bmg{\sigma}_{\eps \eps}', \bmg{\omega}_{x \eps}^{\prime}, \bmg{\sigma}_{xx}' )'$, with true value $\bmg{\theta}^{0}$, and let
\begin{eqnarray}
\bm{H}_{zz}(\bmg{\theta}) = \left[
\begin{array}{cc}
\bm{H}_{yy}^{\star}(\bmg{\theta}) & \bm{H}_{yx}^{\star}(\bmg{\theta}) \\
\bm{H}_{yx}^{\star \prime}(\bmg{\theta}) & \bm{H}_{xx}(\bmg{\theta})
\end{array}
\right] \label{H_zz1}
\end{eqnarray}
be the model-implied covariance matrix of $\bm{z}_i = (\bm{y}_i', \bm{x}_i')'$, where $\bm{H}_{yy}^{\star}$, $\bm{H}_{yx}^{\star}$ and $\bm{H}_{xx}$ are given by (\ref{H_yy_star}), (\ref{H_yx_star}) and (\ref{H_xx}). Then, for any $\bmg{\theta}$, $\bm{H}_{zz}(\bmg{\theta}) = \bmg{\Sigma}_{zz}^{0}$ holds if and only if $\bmg{\Sigma}_{xx} = \bmg{\Sigma}_{xx}^{0}$ and the two forms agree, that is, $\bm{H}_{\eps \eps}(\bmg{\varphi},\bmg{\sigma}_{\eps\eps}) = \bm{R}_{\eps \eps}(\beta \, ; \bmg{\sigma}_{zz}^{0})$ and $\bm{H}_{x \eps}^{\star}(\bmg{\varphi},\bmg{\omega}_{x\eps}) = \bm{R}_{x \eps}(\beta \, ; \bmg{\sigma}_{zz}^{0})$. The comparison of the two forms therefore captures all the information in the second moments. We say that $\bmg{\theta}^{0}$ is \emph{locally identified} if there is a neighborhood $\mathcal{U}$ of $\bmg{\theta}^{0}$ in which $\bmg{\theta}^{0}$ is the only solution of $\bm{H}_{zz}(\bmg{\theta}) = \bmg{\Sigma}_{zz}^{0}$.

We now give conditions for local identification. Since $\bmg{\Sigma}_{xx} = \bmg{\Sigma}_{xx}^{0}$ determines $\bmg{\sigma}_{xx}$, three groups of parameters remain to be determined, namely the parameters of the error term, the covariances between the regressor and the error term, and $\beta$. In addition to Assumptions \ref{assERR} and \ref{assX}, we make one assumption for each group. The first is a high-level assumption on the error term.

\begin{assumptionJAC} \label{assJAC}
The Jacobian matrix $\partial \VECH [ \bm{H}_{\eps\eps}(\bmg{\varphi},\bmg{\sigma}_{\eps\eps}) ] / \partial ( \bmg{\varphi}', \bmg{\sigma}_{\eps\eps}' )$, evaluated at $( \bmg{\varphi}^{0}, \bmg{\sigma}_{\eps\eps}^{0} )$, has full column rank.
\end{assumptionJAC}

\begin{remark}{\normalfont
Assumption \ref{assJAC} is a high-level condition. It depends on the specification of the error term only, since $\bm{H}_{\eps \eps}$ does not depend on how $\bm{x}_i$ is related to $\bmg{\eps}_i$. 
Section \ref{secC.2} in the appendix discusses various specifications of the error term and gives more primitive conditions for Assumption \ref{assJAC}. 

}\end{remark}

The second is Assumption \ref{assRK2}, under which $\bmg{\Gamma}_{x \eps}(\bmg{\varphi}^{0})$ has full column rank by Lemma \ref{lem2}(b), so that $\bmg{\omega}_{x\eps}$ is determined from $\bm{H}_{x \eps}^{\star}$ once $\bmg{\varphi}$ is known (Proposition \ref{prop3}). The third concerns $\beta$.

\begin{assumptionIDNX} \label{assIDN-X}
There is a neighborhood $\mathcal{N}$ of $( \beta^{0}, \bmg{\varphi}^{0\prime}, \bmg{\sigma}_{\eps\eps}^{0\prime}, \bmg{\omega}_{x\eps}^{0\prime} )'$ in which there exists no $( \beta, \bmg{\varphi}', \bmg{\sigma}_{\eps\eps}', \bmg{\omega}_{x\eps}' )'$ with $\beta \neq \beta^{0}$ that satisfies both of the following equations,
\begin{align}
\bm{H}_{\eps \eps}(\bmg{\varphi},\bmg{\sigma}_{\eps\eps}) &= \bm{R}_{\eps \eps}(\beta \, ; \bmg{\sigma}_{zz}^{0}), \label{IDNX1} \\
\bm{H}_{x \eps}^{\star}(\bmg{\varphi},\bmg{\omega}_{x\eps}) &= \bm{R}_{x \eps}(\beta \, ; \bmg{\sigma}_{zz}^{0}). \label{IDNX2}
\end{align}
\end{assumptionIDNX}

To see what Assumption \ref{assIDN-X} requires, write $\bmg{\theta} = ( \beta, \bmg{\theta}_{-\beta}' )'$, where $\bmg{\theta}_{-\beta}$ denotes the parameters other than $\beta$. Suppose that, for a small $b \neq 0$, there is a value $\bmg{\theta}_{-\beta}^{1} = ( \bmg{\varphi}^{1\prime}, \bmg{\sigma}_{\eps\eps}^{1\prime}, \bmg{\omega}_{x\eps}^{1\prime}, \bmg{\sigma}_{xx}^{1\prime} )'$ near $\bmg{\theta}_{-\beta}^{0}$ that satisfies $\bm{H}_{zz}(\beta^{0}+b, \bmg{\theta}_{-\beta}^{1}) = \bmg{\Sigma}_{zz}^{0}$. Then the second moments of the observables cannot tell whether the true value of $\beta$ is $\beta^{0}$ or $\beta^{0}+b$, meaning that $\beta^{0}$ is not identified. Assumption \ref{assIDN-X} rules out such a value $\bmg{\theta}_{-\beta}^{1}$ for any small $b \neq 0$. By the equivalence stated after (\ref{H_zz1}), $\bm{H}_{zz}(\beta^{0}+b, \bmg{\theta}_{-\beta}^{1}) = \bmg{\Sigma}_{zz}^{0}$ holds if and only if $\bmg{\sigma}_{xx}^{1} = \bmg{\sigma}_{xx}^{0}$ and the following two equations hold jointly:
\begin{align}
\bm{H}_{\eps \eps}(\bmg{\varphi}^{1},\bmg{\sigma}_{\eps\eps}^{1}) &= \bm{R}_{\eps \eps}(\beta^{0}+b \, ; \bmg{\sigma}_{zz}^{0}), \label{agree_alt_var} \\*
\bm{H}_{x \eps}^{\star}(\bmg{\varphi}^{1},\bmg{\omega}_{x\eps}^{1}) &= \bm{R}_{x \eps}(\beta^{0}+b \, ; \bmg{\sigma}_{zz}^{0}). \label{agree_alt_cov}
\end{align}
Equations (\ref{agree_alt_var}) and (\ref{agree_alt_cov}) are (\ref{IDNX1}) and (\ref{IDNX2}) evaluated at $( \beta^{0}+b, \bmg{\varphi}^{1\prime}, \bmg{\sigma}_{\eps\eps}^{1\prime}, \bmg{\omega}_{x\eps}^{1\prime} )'$. The condition $\bmg{\sigma}_{xx}^{1} = \bmg{\sigma}_{xx}^{0}$ does not involve $\beta$, and this is why $\bmg{\sigma}_{xx}$ does not appear in Assumption \ref{assIDN-X}. For $b = 0$, (\ref{agree_alt_var}) and (\ref{agree_alt_cov}) hold with $\bmg{\theta}_{-\beta}^{1} = \bmg{\theta}_{-\beta}^{0}$ by (\ref{two_forms_agree}). For $b \neq 0$, moving $\beta$ from $\beta^{0}$ to $\beta^{0}+b$ changes the residual forms on their right-hand sides. The two equations then hold jointly if and only if moving $\bmg{\theta}_{-\beta}$ from $\bmg{\theta}_{-\beta}^{0}$ to $\bmg{\theta}_{-\beta}^{1}$ changes the model-implied forms on their left-hand sides by exactly the same amounts. In other words, Assumption \ref{assIDN-X} requires that the parameters $\bmg{\theta}_{-\beta}$ cannot absorb the changes that moving $\beta$ causes in the variance of the residual and in its covariances with the regressor.

To examine under what circumstances the parameters $\bmg{\theta}_{-\beta}$ can absorb the changes that moving $\beta$ causes in the residual forms, we write the changes in both forms explicitly. Subtracting (\ref{two_forms_agree}) from (\ref{agree_alt_var}) and (\ref{agree_alt_cov}), we see that (\ref{agree_alt_var}) and (\ref{agree_alt_cov}) hold if and only if $\bmg{\varphi}^{1}$, $\bmg{\sigma}_{\eps\eps}^{1}$ and $\bmg{\omega}_{x\eps}^{1}$ satisfy both of the following equations,
\begin{align}
\bm{H}_{\eps \eps}(\bmg{\varphi}^{1},\bmg{\sigma}_{\eps\eps}^{1}) - \bm{H}_{\eps \eps}(\bmg{\varphi}^{0},\bmg{\sigma}_{\eps\eps}^{0}) &= \bm{R}_{\eps \eps}(\beta^{0}+b \, ; \bmg{\sigma}_{zz}^{0}) - \bm{R}_{\eps \eps}(\beta^{0} \, ; \bmg{\sigma}_{zz}^{0}) \notag \\*
&= - b \left\{ \Cov(\bm{x}_i, \bmg{\eps}_i) + \Cov(\bm{x}_i, \bmg{\eps}_i)' \right\} + b^{2} \, \bmg{\Sigma}_{xx}^{0}, \label{resid_shift_var} \\*
\bm{H}_{x \eps}^{\star}(\bmg{\varphi}^{1},\bmg{\omega}_{x\eps}^{1}) - \bm{H}_{x \eps}^{\star}(\bmg{\varphi}^{0},\bmg{\omega}_{x\eps}^{0}) &= \bm{R}_{x \eps}(\beta^{0}+b \, ; \bmg{\sigma}_{zz}^{0}) - \bm{R}_{x \eps}(\beta^{0} \, ; \bmg{\sigma}_{zz}^{0}) = - b \, \bmg{\Sigma}_{xx}^{0}. \label{resid_shift_cov}
\end{align}
The left-hand sides are the changes in the model-implied forms when their parameters are moved from the true values to $\bmg{\varphi}^{1}$, $\bmg{\sigma}_{\eps\eps}^{1}$ and $\bmg{\omega}_{x\eps}^{1}$. The middle expressions are the changes in the residual forms when $\beta$ is moved from $\beta^{0}$ to $\beta^{0}+b$. By (\ref{resid_decomp_static}), this move changes the residual by $-b \, \bm{x}_i$, so that, by (\ref{R_data}), the changes in the residual forms are given by the last expressions, which depend only on $b$ and on the second moments at the true value. If, for a small $b \neq 0$, there are $\bmg{\varphi}^{1}$, $\bmg{\sigma}_{\eps\eps}^{1}$ and $\bmg{\omega}_{x\eps}^{1}$ near the true values that satisfy both (\ref{resid_shift_var}) and (\ref{resid_shift_cov}), the parameters $\bmg{\theta}_{-\beta}$ absorb the changes in the residual forms. Then $( \beta^{0}+b, \bmg{\varphi}^{1\prime}, \bmg{\sigma}_{\eps\eps}^{1\prime}, \bmg{\omega}_{x\eps}^{1\prime} )'$ satisfies both (\ref{IDNX1}) and (\ref{IDNX2}), and $\beta^{0}$ is not identified. Assumption \ref{assIDN-X} states that, for any small $b \neq 0$, (\ref{resid_shift_var}) and (\ref{resid_shift_cov}) have no common solution $(\bmg{\varphi}^{1}, \bmg{\sigma}_{\eps\eps}^{1}, \bmg{\omega}_{x\eps}^{1})$ near the true value. To identify $\beta^{0}$, we thus need conditions under which the two equations have no common solution. A sufficient condition is that, for each small $b \neq 0$, one of (\ref{resid_shift_var}) and (\ref{resid_shift_cov}) has no solution near the true value.

Equations (\ref{resid_shift_var}) and (\ref{resid_shift_cov}) also show how the two sources of information on $\beta$ described at the beginning of Section \ref{sec3} are used. In (\ref{resid_shift_var}), the change in the variance of the residual has to be matched by a change in $\bm{H}_{\eps\eps}$, which can change only in ways that preserve the factor and moving average structure of the error term. In (\ref{resid_shift_cov}), the change in the covariances of the residual with the regressor has to be matched by a change in $\bm{H}_{x\eps}^{\star}$, which can change only in ways that keep $x_{it}$ uncorrelated with the future innovations. Each of these restrictions can therefore prevent the change caused by moving $\beta$ from being absorbed.

To illustrate when the parameters $\bmg{\theta}_{-\beta}$ can absorb the changes in the residual forms, consider additive effects with serially uncorrelated idiosyncratic errors, $\eps_{it} = \kappa_i + v_{it}$. In this setting, Assumption \ref{assIDN-X} holds if and only if at least one of the following conditions holds (Section \ref{sec_assIDN-X_add} in the appendix).\par
\begin{samepage}
\begin{itemize}
\setlength{\itemsep}{0.0cm}
\item[(a)] $\Cov(x_{it}, \eps_{is}) + \Cov(x_{is}, \eps_{it})$ does not take the same value for all $t \neq s$.
\item[(b)] $\Cov(x_{it}, x_{is})$ does not take the same value for all $t \neq s$.
\item[(c)] $\Cov(x_{it}, \Delta x_{is}) \neq 0$ for some $t$ and $s \ge t+2$.
\end{itemize}
\end{samepage}
If (a) or (b) holds, (\ref{resid_shift_var}) has no solution near the true value for any small $b \neq 0$, so that the change in the variance of the residual cannot be absorbed. If (c) holds, (\ref{resid_shift_cov}) has no solution for any $b \neq 0$, so that the change in the covariances of the residual with the regressor cannot be absorbed. Since Assumptions \ref{assJAC} and \ref{assRK2} also hold in this setting, and Assumption \ref{assIDN-X} is necessary for local identification as shown above, $\bmg{\theta}^{0}$ is locally identified if and only if at least one of (a)--(c) holds (Theorem~\ref{thm1} below). Conditions (a) and (b) come from the structure of the error term, which standard IV and GMM estimators do not use. Condition (c) is the relevance condition of the first-differenced GMM estimator with $x_{it}$ as an instrument for $\Delta \eps_{is}$. In particular, $\beta^{0}$ is locally identified even when (c) fails, as long as (a) or (b) holds.

The explicit conditions (a)--(c) are available because, in this setting, $\bm{F} = \bmg{\iota}_T$ is known and the error term has no moving average part, so that $\bmg{\varphi}$ is absent and (\ref{resid_shift_var}) and (\ref{resid_shift_cov}) have no parameter in common. With estimated factors or a moving average error, by contrast, $\bmg{\varphi}^{1}$ enters the left-hand sides of both (\ref{resid_shift_var}) and (\ref{resid_shift_cov}). The two equations then share a parameter and cannot be examined separately, so that Assumption \ref{assIDN-X} does not reduce to explicit conditions of this kind. The two sources, however, play the same roles.

\begin{remark}{\normalfont
Assumption \ref{assIDN-X} is closely related to IV and GMM estimators. Section \ref{sec_IVGMM} in the appendix shows that the moment conditions of IV and GMM estimators are contained in (\ref{IDNX1}) and (\ref{IDNX2}) for the static model, and in the corresponding equations (\ref{IDNYXW1}) and (\ref{IDNYXW2}) for the dynamic model of Section \ref{sec4}.
}\end{remark}

\begin{theorem} \label{thm1}
Suppose that the observations are generated by (\ref{eq1})--(\ref{eq_zeta}) (or (\ref{eqV1})--(\ref{eqV3}) in vector form) and that Assumptions \ref{assERR}, \ref{assX}, \ref{assJAC}, \ref{assRK2} and \ref{assIDN-X} hold, where the model-implied covariance matrices $\bm{H}_{yy}^{\star}$, $\bm{H}_{yx}^{\star}$ and $\bm{H}_{xx}$ are given by (\ref{H_yy_star}), (\ref{H_yx_star}) and (\ref{H_xx}), respectively. Then, $\bmg{\theta}^{0}$ is locally identified.
\end{theorem}

The proof is provided in Section \ref{proof_thm1} in the appendix.

\begin{remark}{\normalfont
Theorem \ref{thm1} does not assume that the Jacobian matrix $\bm{G}_0 = \partial \bm{h}_{zz}(\bmg{\theta}^{0})/\partial \bmg{\theta}'$, with $\bm{h}_{zz}(\bmg{\theta}) = \VECH[\bm{H}_{zz}(\bmg{\theta})]$, has full column rank. Full column rank of $\bm{G}_0$ is sufficient for local identification \citep{Rothenberg_1971}, but it is not necessary. The assumptions of Theorem \ref{thm1} have two further advantages. First, Assumption \ref{assIDN-X} is necessary for local identification (see the discussion following Assumption \ref{assIDN-X}, and Section \ref{sec_assIDN-X_nec} in the appendix), and, given Assumptions \ref{assJAC} and \ref{assRK2}, it is also sufficient (Theorem \ref{thm1}). Second, the three assumptions concern separate groups of parameters, namely the parameters of the error term (Assumption \ref{assJAC}), the covariances between the regressor and the error term (Assumption \ref{assRK2}) and $\beta$ (Assumption \ref{assIDN-X}). When local identification fails, they therefore show which group of parameters is responsible. Full column rank of $\bm{G}_0$ is needed for a different purpose, namely for the $\sqrt{N}$-consistency and asymptotic normality of the estimator, and it is imposed as Assumption \ref{assCSA}(ii) in Section \ref{sec5}.
}\end{remark}

\begin{remark}{\normalfont
In two special cases, we strengthen the local identification result to global identification, that is, to the result that $\bmg{\theta}^{0}$ is the only solution of $\bm{H}_{zz}(\bmg{\theta}) = \bmg{\Sigma}_{zz}^{0}$ in the whole parameter space $\bmg{\Theta}$. In both cases, all factors are observed, that is, $\bm{F} = \bm{F}_{obs}$. In the first case, $x_{it}$ is strictly exogenous and $\Var(\bmg{\eps}_i)$ is left unrestricted. Then $\bmg{\theta}^{0}$ is globally identified (Proposition \ref{prop_exo} in the appendix). In the second case, $x_{it}$ is endogenous and the idiosyncratic errors are serially uncorrelated, so that $\bmg{\eps}_{i} = \bm{F}_{obs} \bmg{\kappa}_i + \bm{v}_i$. Assumption \ref{assIDN-X} can then be replaced by an explicit rank condition, which is sufficient for it (Section \ref{sec_assIDN-X_obs} in the appendix) and generalizes the relevance condition of the instruments in IV and GMM estimators (Section \ref{sec_IVGMM} in the appendix). Under this condition and a further rank condition, $\bmg{\theta}^{0}$ is globally identified (Proposition \ref{prop_obs} in the appendix, and Section \ref{sec_assIDN-YXW_obs} for the dynamic model). With estimated factors or a moving average error, only local identification is established.
}\end{remark}

\section{Extension of the model}\label{sec4}
In this section, we consider an extension of the model given in (\ref{eq1}). Among the many possible extensions, we focus on a dynamic model with time-varying and time-invariant regressors. Other model specifications, such as a static model with multiple time-varying and time-invariant regressors or a dynamic model with higher-order lagged dependent variables and lagged regressors, are discussed in Section \ref{sec_GEN} in the appendix.

\subsection{Model}
Consider the following model
\begin{eqnarray}
  y_{it} = \mu_{t}^{0} + \alpha^{0} y_{i,t-1}+ \beta^{0} x_{it}  + \gamma^{0} w_{i} + \eps_{it},  \qquad \left(i=1,...,N; t=1,...,T \right) \label{model_yx}
\end{eqnarray}
where $\eps_{it}$ is given by (\ref{eq2}). As in Section \ref{sec2}, (\ref{model_yx}) describes the data generating process, so its coefficients are true values. In vector form, this model can be written as
\begin{eqnarray*}
\bm{y}_i = \bmg{\mu}^{0} + \mathcal{X}_i \bmg{\delta}^{0} + \bmg{\eps}_i, \qquad (i=1,...,N)
\end{eqnarray*}
where $\bm{y}_i=(y_{i1},...,y_{iT})'$, $\mathcal{X}_i = \left( \bm{y}_{i,-1}, \bm{x}_i, w_i \bmg{\iota}_T \right), (T \times 3)$, $\bm{y}_{i,-1}= \left( y_{i0},y_{i1},...,y_{i,T-1} \right)'$,  $ \bm{x}_{i}= \left( x_{i1},...,x_{iT} \right)'$, $\bmg{\iota}_T=(1,...,1)'$, $\bmg{\delta} = \left( \alpha,\beta, \gamma \right)'$ with true value $\bmg{\delta}^{0}$,  $\bmg{\eps}_i=(\eps_{i1},...,\eps_{iT})'$ and $\bmg{\mu}= \left( \mu_{1},...,\mu_{T} \right)'$. As before, the residual evaluated at a candidate $\bmg{\delta}$ is $\bmg{\eps}_i(\bmg{\delta}) = \bm{y}_i - \bmg{\mu}^{0} - \mathcal{X}_i \bmg{\delta}$, so that 
\begin{equation}
\bmg{\eps}_i(\bmg{\delta}) = \bmg{\eps}_i + \mathcal{X}_i \left( \bmg{\delta}^{0}-\bmg{\delta} \right), \label{resid_decomp}
\end{equation}
which makes explicit that the residual equals the structural error only at $\bmg{\delta}=\bmg{\delta}^{0}$. This equation is the counterpart of (\ref{resid_decomp_static}) in Section \ref{sec_main}. When $\bmg{\delta}$ deviates from $\bmg{\delta}^{0}$, the residual differs from the structural error by $\mathcal{X}_i ( \bmg{\delta}^{0}-\bmg{\delta} )$, which involves the regressors and is not part of the structure (\ref{eqV2}). This is why the model-implied and residual forms of the second moments involving the error term must be distinguished, as they are in Assumption \ref{assIDN-YXW} below.

\subsection{Assumptions}

For this model, we make the following assumptions on the data generating process, in addition to Assumptions \ref{assERR} and \ref{assX}:

\begin{assumptionYINI} \label{assINI-Y}
We assume that $y_{i0} = y_{i,ini}$ can be decomposed as
\begin{eqnarray*}
y_{i,ini} = \mu_{y_{ini}}^{0} + \xi_{y_{ini},i},
\end{eqnarray*}
where $E\left( y_{i,ini} \right) = \mu_{y_{ini}}^{0}$, and $\xi_{y_{ini},i}$ is independent over $i$ with $E(\xi _{y_{ini},i})=0$, $\Var ( \xi_{y_{ini},i} ) =\sigma_{y_{ini}y_{ini}}^{0}>0$, and finite fourth moments. We also assume that
\begin{eqnarray*}
\Cov(y_{i,ini},v_{it}) &=& 0, \qquad (t=1,...,T), \\*
\Cov(y_{i,ini},\bmg{\eta}_i) &=& \underset{\left( 1 \times m \right) }{\bmg{\sigma}_{y_{ini} \eta}^{0\prime}} .
\end{eqnarray*}
\end{assumptionYINI}

\begin{remark}{\normalfont 
In dynamic panel data models with a small number of time periods, initial conditions play an important role. For instance, the system GMM estimator of \citet{Arellano_Bover_1995} and \citet{Blundell_Bond_1998} imposes the strong assumption that the initial conditions satisfy mean-stationarity. However, such a strong assumption is not necessary in our approach. The weaker assumption on the initial conditions, Assumption \ref{assINI-Y}, is one of the advantages of our method over the system GMM estimator.

}\end{remark}

We make the following assumption on the time-invariant regressor $w_i$.
\begin{assumptionW} \label{assW}
(i) For the time-invariant regressor $w_{i}$, we assume
\begin{eqnarray*}
w_{i} = {\mu }_{w}^{0}+{\xi }_{w,i}
\end{eqnarray*}
where $E\left( {w}_{i}\right) = {\mu }_{w}^{0}$ and ${\xi }_{w,i}$ is independent over $i$ with $E(\xi _{w,i})=0$, $\Var ( \xi_{w,i} ) =\sigma_{ww}^{0}>0$, and finite fourth moments. We also assume that
\begin{eqnarray*}
\Cov({w}_{i},v_{it}) &=& {0}, \ \ (t=1,...,T), \\
\Cov({w}_{i},\bmg{\eta}_i) &=& \underset{\left( 1 \times m \right) }{\bmg{\sigma}_{w\eta}^{0 \prime}}.
\end{eqnarray*}
(ii) The $T \times (m+1)$ matrix $[\bm{F}^{0}, \bmg{\iota}_T]$ has full column rank $m+1$.

\end{assumptionW}

\begin{remark}{\normalfont 
 Assumption \ref{assW}(i) states that the time-invariant regressor can be decomposed into a deterministic part and a stochastic part and is allowed to be correlated with $\bmg{\eta}_i$. For the identification of $\gamma$, Assumption \ref{assW}(ii) excludes the case where $\bmg{\iota}_T$ is a linear combination of the columns of $\bm{F}^{0}$, for instance $\eps_{it}=\kappa_i + \zeta_{it}$. See Section \ref{sec_REM_W} in the appendix for the details of Assumption \ref{assW}(ii).

}\end{remark}

\begin{remark} \label{Rem11}{\normalfont 
Under the assumption $\bmg{\sigma}_{w\eta}^0=\bm{0}$ of the conventional RE estimator, $\gamma$ can be identified even when both the time-invariant regressor and the individual effects are included. The same result holds in our approach. That is, if $\bmg{\sigma}_{w\eta}^0=\bm{0}$ is known and imposed, so that $\bmg{\sigma}_{w\eta}$ is not estimated, $\gamma$ is identified without Assumption \ref{assW}(ii).\footnote{A heuristic explanation is as follows. Consider, for simplicity, the static model with $\alpha=0$, and let $\bmg{\sigma}_{xw}^0 = \Cov(\bm{x}_i, w_i)$. Note that $\Cov(\bm{y}_i, w_i) = \beta^{0} \bmg{\sigma}_{xw}^0 + \gamma^{0} \bmg{\iota}_T \sigma_{ww}^0 +  \bm{F}^{0}\bmg{\sigma}_{w \eta}^0 = \left[ \bmg{\sigma}_{xw}^0, \bmg{\iota}_T, \bm{F}^{0} \right] \left[
\begin{array}{c}
\beta^{0} \\
\gamma^{0} \sigma_{ww}^0 \\
\bmg{\sigma}_{w\eta}^0
\end{array}
\right]$. 
Thus, if $\left[ \bmg{\sigma}_{xw}^0, \bmg{\iota}_T, \bm{F}^{0} \right]$ has full column rank, where Assumption \ref{assW}(ii) is necessary, $\beta$, $\gamma$ and $\bmg{\sigma}_{w\eta}$ are identified. If Assumption \ref{assW}(ii) is not made, $\left[ \bmg{\sigma}_{xw}^0, \bmg{\iota}_T, \bm{F}^{0} \right]$ can be rank deficient and $\gamma$ and $\bmg{\sigma}_{w\eta}$ will not be identified. However, if $\bmg{\sigma}_{w\eta}^0=\bm{0}$ is known and imposed, so that $\bmg{\sigma}_{w\eta}$ is not estimated, we have $\Cov(\bm{y}_i, w_i) = \beta^{0} \bmg{\sigma}_{xw}^0 + \gamma^{0} \bmg{\iota}_T \sigma_{ww}^0  = \left[ \bmg{\sigma}_{xw}^0, \bmg{\iota}_T \right] \left[
\begin{array}{c}
\beta^{0} \\
\gamma^{0} \sigma_{ww}^0 
\end{array}
\right]$ 
and hence $\beta$ and $\gamma$ are identified from $\Cov(\bm{y}_i, w_i)$ alone without Assumption \ref{assW}(ii) if $\left[ \bmg{\sigma}_{xw}^0, \bmg{\iota}_T \right]$ has full column rank. If $\beta$ is identified from the other second moments, $\gamma$ is identified from $\Cov(\bm{y}_i, w_i)$ since $\sigma_{ww}^0 > 0$.}
 In particular, $\gamma$ is identified even when $\bmg{\eps}_i = \bmg{\iota}_T \kappa_i + \bmg{\Pi} \bm{v}_i$. 
}\end{remark}

\begin{remark}{\normalfont 
Our approach differs from conventional estimators in how the assumptions on the regressors are used. Conventional estimators apply one transformation to the whole equation and, when needed, use instruments that depend on the types of the regressors. The FE estimator applies the within transformation, which allows all regressors to be correlated with $\kappa_i$ but removes the time-invariant regressors together with $\kappa_i$. The RE estimator requires all regressors to be uncorrelated with $\kappa_i$. The estimator of \citet{Hausman_Taylor_1981} allows some regressors to be correlated with $\kappa_i$ and uses the others as instruments, so that the coefficients of the time-invariant regressors can also be estimated. However, it requires all regressors to be strictly exogenous. When some regressors are predetermined or endogenous, another estimator with other instruments, such as a GMM estimator, is needed. In our approach, the assumptions on each regressor enter only as zero restrictions on its covariances with the individual effects and with the innovations. For each regressor separately, we can specify whether it is strictly exogenous, predetermined or endogenous, and whether it is correlated with the individual effects, as in the FE estimator, or uncorrelated with them, as in the RE estimator. Changing the specification of a regressor changes only the corresponding zero restrictions, and the estimator itself is unchanged. For example, consider the static model with $\bmg{\eps}_i = \bmg{\iota}_T \kappa_i + \bmg{\Pi} \bm{v}_i$, in which $x_{it}$ is correlated with $\kappa_i$ but $w_i$ is not. The FE estimator cannot estimate $\gamma$, and the RE estimator is inconsistent. The estimator of \citet{Hausman_Taylor_1981} is designed for this case, provided that $x_{it}$ is strictly exogenous. Our approach covers this case by imposing $\bmg{\sigma}_{w\eta} = \bm{0}$ (Remark \ref{Rem11}), and it applies without modification when $x_{it}$ is predetermined or endogenous. Models with multiple regressors are discussed in Section \ref{sec_GEN} in the appendix.

}\end{remark}

\subsection{Covariance structure and its identification} \label{sec_cov_dyn}
Let $\bm{z}_i = (\bm{y}_i',\bm{z}_{2i}')',(p \times 1)$, where $\bm{z}_{2i}= \left( y_{i0}, \bm{x}_i', w_i \right)',(p_2 \times 1)$, $p=p_1+p_2$, $p_1=T$ and $p_2 = T+2$. Then, under Assumptions \ref{assX}, \ref{assINI-Y} and \ref{assW}, the model (\ref{model_yx}) can be written as $\bm{B}(\bmg{\delta}^{0})\bm{z}_i = \bmg{\mu}_z^{0}+ \bm{u}_i$, where $\bm{B}(\bmg{\delta})$ is the matrix-valued function
\begin{eqnarray*}
\underset{(p \times p)}{\bm{B}(\bmg{\delta})} = \left[
\begin{array}{cc}
\bm{B}_{11}({\alpha}) & \bm{B}_{12}(\bmg{\delta}) \\
\bm{0}_{p_2 \times T} & \bm{I}_{p_2}
\end{array}
\right]
\end{eqnarray*}
with
\begin{eqnarray*}
\underset{\left( T \times T \right) }{\bm{B}_{11}(\alpha)} &=& \left[ 
\begin{array}{cccc}
1 &  &    & \bm{0} \\ 
-\alpha & 1 &  &   \\ 
  & \ddots  & \ddots  &   \\ 
\bm{0} &   & -\alpha & 1  
\end{array}
\right], \quad \underset{\left( T \times p_2 \right) }{\bm{B}_{12}(\bmg{\delta})} = \left[ 
\begin{array}{ccc}
\bm{B}_{12}^{\alpha}({\alpha}) & \bm{B}_{12}^{\beta}({\beta}) & \bm{B}_{12}^{\gamma}({\gamma})
\end{array}
 \right], \\ 
\underset{\left( T \times 1 \right) }{\bm{B}_{12}^{\alpha}({\alpha})} &=& \left[
\begin{array}{c}
-\alpha \\
0 \\
\vdots \\
0
\end{array}
\right], \quad  \underset{\left( T \times T \right) }{\bm{B}_{12}^{\beta}({\beta})} =  \left[
\begin{array}{cccc}
 -\beta &   0 & \cdots & 0  \\
 0 & \ddots &  \ddots  & \vdots  \\
 \vdots & \ddots & \ddots  & 0  \\
 0 & \cdots & 0 & -\beta   \\
\end{array}
\right] , \quad  \underset{\left( T \times 1 \right) }{\bm{B}_{12}^{\gamma}({\gamma})} = -\gamma \bmg{\iota}_T, 
\end{eqnarray*}
$\bmg{\mu}_z^{0}=\left( \bmg{\mu}^{0\prime}, \bmg{\mu}_{z_2}^{0\prime} \right)'$, $\bmg{\mu}_{z_2}^{0}=\left( \mu_{y_{ini}}^{0}, \bmg{\mu}_x^{0\prime}, \mu_w^{0} \right)'$, $\bm{u}_i = \left( \bmg{\eps}_i', \bmg{\xi}_{z_2,i}' \right)'$ and $\bmg{\xi}_{z_2,i} = \left( \xi_{y_{ini},i}, \bmg{\xi}_{x,i}', \xi_{w,i} \right)'$.

Since the identification problem of $\bm{H}_{x \eps}$, which is investigated in Section \ref{sec_H_xeps}, also arises in the current model, we employ the reparametrized form $\bm{H}_{x\eps}^{\star}(\bmg{\varphi},\bmg{\omega}_{x \eps})$ given in (\ref{H_x_eps_star}). We define the model-implied covariance matrices for the blocks of $\bm{z}_i = (\bm{y}_i', \bm{z}_{2i}')'$ by
\begin{align}
\underset{(T \times T)}{\bm{H}_{yy}}\left( \bmg{\delta}, \bmg{\varphi}, \bmg{\sigma}_{\eps \eps}, \bmg{\sigma}_{z_2 \eps}, \bmg{\sigma}_{z_2 z_2} \right)  &=\bm{B}_{11}^{-1}(\alpha) \bm{H}_{\eps  \eps }(\bmg{\varphi}, \bmg{\sigma}_{\eps \eps}) \left( \bm{B}_{11}^{-1}(\alpha) \right)^{\prime } \notag \\*
&\phantom{{}={}} -\bm{B}_{11}^{-1}(\alpha) \bm{H}_{z_{2}\eps}^{ \prime}\left( \bmg{\varphi}, \bmg{\sigma}_{z_2 \eps} \right)  \bm{B}_{12}^{\prime }(\bmg{\delta}) \left( \bm{B}_{11}^{-1}(\alpha) \right)^{\prime } \notag \\*
&\phantom{{}={}} -\bm{B}_{11}^{-1}(\alpha) \bm{B}_{12}(\bmg{\delta})  \bm{H}_{z_{2}\eps} \left( \bmg{\varphi}, \bmg{\sigma}_{z_2 \eps} \right) \left( \bm{B}_{11}^{-1}(\alpha) \right)^{\prime } \label{H_yy_YXW} \\*
&\phantom{{}={}} + \bm{B}_{11}^{-1}(\alpha) \bm{B}_{12}(\bmg{\delta}) \bmg{\Sigma}_{z_2z_2} \bm{B}_{12}^{\prime } (\bmg{\delta})\left( \bm{B}_{11}^{-1}(\alpha) \right)^{\prime },  \notag  \\*
\underset{(T \times (T+2))}{\bm{H}_{y z_{2}} }\left(\bmg{\delta}, \bmg{\varphi}, \bmg{\sigma}_{z_2 \eps}, \bmg{\sigma}_{z_2 z_2} \right) %
 &=  \bm{B}_{11}^{-1}(\alpha) \left[ \bm{H}_{z_{2}\eps}^{ \prime}\left( \bmg{\varphi}, \bmg{\sigma}_{z_2 \eps} \right) - \bm{B}_{12}(\bmg{\delta}) \bmg{\Sigma}_{z_2z_2} \right],   \label{H_yz2_YXW} \\*
\bm{H}_{z_2z_2} (\bmg{\sigma}_{z_2z_2}) &= \bmg{\Sigma}_{z_2z_2}  \label{H_z2z2_YXW}
\end{align}
where 
\begin{eqnarray}
\underset{(T \times (T+2))}{\bm{H}_{z_2 \eps}^{ \prime}} \left( \bmg{\varphi}, \bmg{\sigma}_{z_2 \eps} \right) &=& 
\left[
\begin{array}{ccc}
\bm{h}_{y_{ini} \eps}(\bmg{\phi},\bmg{\sigma}_{y_{ini} \eta})  & \bm{H}_{x \eps}^{\star \prime}(\bmg{\varphi},\bmg{\omega}_{x \eps}) & \bm{h}_{w \eps}(\bmg{\phi},\bmg{\sigma}_{w \eta})
\end{array}
\right] \notag \\
&=& \left[
\begin{array}{ccc}
\bm{F} \bmg{\sigma}_{y_{ini} \eta}  & \bm{H}_{x \eps}^{\star \prime}(\bmg{\varphi},\bmg{\omega}_{x \eps}) & \bm{F} \bmg{\sigma}_{w \eta} 
\end{array}
\right], \label{H_z2_eps_star} \\
\bmg{\sigma}_{z_2 \eps} &=& \left( \bmg{\sigma}_{y_{ini} \eta}',  \bmg{\omega}_{x \eps}^{ \prime}, \bmg{\sigma}_{w \eta}' \right)', \notag
\end{eqnarray}
$\bmg{\omega}_{x \eps}$ is defined in (\ref{sig_xeps_star}), and  $\bmg{\Sigma}_{z_2 z_2}$ is an unrestricted symmetric positive definite $p_2 \times p_2$ matrix with $\bmg{\sigma}_{z_2z_2} = \VECH [\bmg{\Sigma}_{z_2z_2}]$. Note that $\bm{h}_{y_{ini} \eps}^{\prime}(\bmg{\phi},\bmg{\sigma}_{y_{ini} \eta})$ and $\bm{h}_{w \eps}^{\prime}(\bmg{\phi},\bmg{\sigma}_{w \eta})$ correspond to $\Cov(y_{i,ini}, \bmg{\eps}_i)$ and $\Cov(w_{i}, \bmg{\eps}_i)$, respectively. They depend on $\bmg{\varphi}$ only through the factor parameters $\bmg{\phi}$, because $y_{i0}$ and $w_i$ are uncorrelated with $\bm{v}_i$.

\

To show that $\bmg{\sigma}_{z_2 \eps}$ is determined from $\bm{H}_{z_2 \eps}(\bmg{\varphi}, \bmg{\sigma}_{z_2 \eps})$, we provide the following lemma.
\begin{lemma}  \label{lem3}
Consider $\bm{H}_{z_2 \eps}(\bmg{\varphi}, \bmg{\sigma}_{z_2 \eps})$ given by (\ref{H_z2_eps_star}). 
\begin{itemize}
\item[(a)] We have
\begin{eqnarray*}
\VEC \left[ \bm{H}_{z_2 \eps}^{\prime}(\bmg{\varphi}, \bmg{\sigma}_{z_2 \eps} ) \right] = \bm{C}_{z_2 \eps}(\bmg{\varphi}) \bmg{\sigma}_{z_2 \eps}  
\end{eqnarray*}
where $\bm{C}_{z_2 \eps}(\bmg{\varphi}) = \diag \left[ \bm{F}, \bmg{\Gamma}_{x \eps}(\bmg{\varphi}), \bm{F} \right] =  \diag \left[ \bm{F}, \bm{C}_{x_1 \eps}(\bmg{\varphi}),  \cdots,  \bm{C}_{x_{T-m} \eps}(\bmg{\varphi}),\bm{I}_T, \cdots, \bm{I}_T, \bm{F} \right]$, and $\bmg{\Gamma}_{x \eps}(\bmg{\varphi})$ and $\bm{C}_{x_t \eps}(\bmg{\varphi}),(t=1,...,T-m)$ are defined in Lemma \ref{lem2}(a) and (\ref{C_sig}), respectively.

\item[(b)] Under Assumption \ref{assRK2}, $\bm{C}_{z_2 \eps}(\bmg{\varphi}^{0})$ has full column rank.

\end{itemize}

\end{lemma}
The proof is provided in Section \ref{proof_lemma3} in the appendix.

\begin{proposition} \label{prop4}
Let Assumption \ref{assRK2} hold. Then, for $\bmg{\sigma}_{z_2 \eps} \neq \bmg{\sigma}_{z_2 \eps}^{0}$, we have $\bm{H}_{z_2 \eps} (\bmg{\varphi}^{0}, \bmg{\sigma}_{z_2 \eps}) \neq \bm{H}_{z_2 \eps} (\bmg{\varphi}^{0}, \bmg{\sigma}_{z_2 \eps}^{0})$.

\end{proposition}
The proof is provided in Section \ref{proof_prop4} in the appendix.

\begin{remark}\normalfont{
This result shows that the identification problem of Section \ref{sec_H_xeps} concerns only the covariances between the time-varying regressor and the error term. It is not affected by the lagged dependent variable or by the time-invariant regressor. The reparametrization is therefore applied only to $\bm{H}_{x \eps}$, and $\bm{h}_{y_{ini} \eps}(\bmg{\phi},\bmg{\sigma}_{y_{ini} \eta})$ and $\bm{h}_{w \eps}(\bmg{\phi},\bmg{\sigma}_{w \eta})$ are left unchanged.

}\end{remark}

The identification of the whole parameter vector proceeds exactly as in Section \ref{sec3}. The second moments involving the error term again admit a model-implied form and a residual form, and $\bmg{\delta}$ is determined by requiring the two to agree. The model-implied form consists of $\bm{H}_{\eps\eps}(\bmg{\varphi},\bmg{\sigma}_{\eps\eps})$ and $\bm{H}_{z_2 \eps}(\bmg{\varphi}, \bmg{\sigma}_{z_2 \eps})$ of (\ref{H_z2_eps_star}). For the residual form, take a candidate $\bmg{\delta}$ and use the residual $\bmg{\eps}_i(\bmg{\delta})$ of (\ref{resid_decomp}). Let $\bm{B}_{1}(\bmg{\delta}) = [ \bm{B}_{11}(\alpha), \bm{B}_{12}(\bmg{\delta}) ]$ be the first $T$ rows of $\bm{B}(\bmg{\delta})$, so that $\bm{B}_{1}(\bmg{\delta}) \bm{z}_i = \bm{y}_i - \mathcal{X}_i \bmg{\delta}$ for any $\bmg{\delta}$. For a symmetric $p \times p$ matrix $\bmg{\Sigma}_{zz}$ with $\bmg{\sigma}_{zz} = \VECH[\bmg{\Sigma}_{zz}]$, define the matrix-valued functions
\begin{align}
\underset{(T \times T)}{\bm{R}_{\eps \eps}}(\bmg{\delta} \, ; \bmg{\sigma}_{zz}) &= \bm{B}_{1}(\bmg{\delta}) \bmg{\Sigma}_{zz} \bm{B}_{1}'(\bmg{\delta}), \label{R_eps_eps_dyn} \\*
\underset{((T+2) \times T)}{\bm{R}_{z_2 \eps}}(\bmg{\delta} \, ; \bmg{\sigma}_{zz}) &= \left[ \bm{0}_{p_2 \times T}, \bm{I}_{p_2} \right] \bmg{\Sigma}_{zz} \bm{B}_{1}'(\bmg{\delta}). \label{R_z2_eps}
\end{align}
Evaluated at the population second moments $\bmg{\sigma}_{zz}^{0} = \VECH[\Var(\bm{z}_i)]$, they are the covariance matrices of the residual. For every $\bmg{\delta}$, we have $\bm{R}_{\eps \eps}(\bmg{\delta} \, ; \bmg{\sigma}_{zz}^{0}) = \Var(\bmg{\eps}_i(\bmg{\delta}))$ and
\begin{eqnarray*}
\bm{R}_{z_2 \eps}(\bmg{\delta} \, ; \bmg{\sigma}_{zz}^{0}) = \Cov\left( \bm{z}_{2i}, \bmg{\eps}_i(\bmg{\delta}) \right) = \bmg{\Sigma}_{z_2 y}^{0} - \delta_1 \bmg{\Sigma}_{z_2 \mathcal{X}_1}^{0} - \delta_2 \bmg{\Sigma}_{z_2 \mathcal{X}_2}^{0} - \delta_3 \bmg{\Sigma}_{z_2 \mathcal{X}_3}^{0},
\end{eqnarray*}
where $\bmg{\Sigma}_{z_2 y}^{0} = \Cov(\bm{z}_{2i},\bm{y}_i)$ and $\bmg{\Sigma}_{z_2 \mathcal{X}_k}^{0} = \Cov(\bm{z}_{2i}, \mathcal{X}_{k,i})$, $(k=1,2,3)$, with $\mathcal{X}_{k,i}$ the $k$th column of $\mathcal{X}_i$. The two forms agree at the true value,
\begin{eqnarray*}
\bm{H}_{\eps\eps}(\bmg{\varphi}^{0},\bmg{\sigma}_{\eps\eps}^{0}) = \bm{R}_{\eps \eps}(\bmg{\delta}^{0} \, ; \bmg{\sigma}_{zz}^{0}), \qquad \bm{H}_{z_2 \eps}(\bmg{\varphi}^{0}, \bmg{\sigma}_{z_2 \eps}^{0}) = \bm{R}_{z_2 \eps}(\bmg{\delta}^{0} \, ; \bmg{\sigma}_{zz}^{0}),
\end{eqnarray*}
and the question is again whether they can agree elsewhere.

In this model, the parameter vector is $\bmg{\theta} = ( \bmg{\delta}^{\prime },\bmg{\varphi}', \bmg{\sigma}_{\eps \eps }', \bmg{\sigma}_{z_2 \eps}^{ \prime  }, \bmg{\sigma}_{z_2 z_2 }' )^{\prime }$, and the model-implied covariance matrix of $\bm{z}_i$ is
\begin{eqnarray}
\bm{H}_{zz}(\bmg{\theta}) = \left[
\begin{array}{cc}
\bm{H}_{yy}(\bmg{\theta}) & \bm{H}_{yz_2}(\bmg{\theta}) \\
\bm{H}_{yz_2}'(\bmg{\theta}) & \bm{H}_{z_2z_2}(\bmg{\theta})
\end{array}
\right]  \label{H_zz2}
\end{eqnarray}
with the blocks given in (\ref{H_yy_YXW})--(\ref{H_z2z2_YXW}). Since $\bm{B}(\bmg{\delta})$ is nonsingular, $\bm{H}_{zz}(\bmg{\theta})$ equals $\bmg{\Sigma}_{zz}^{0} = \Var(\bm{z}_i)$ if and only if $\bm{B}(\bmg{\delta}) \bm{H}_{zz}(\bmg{\theta}) \bm{B}(\bmg{\delta})' = \bm{B}(\bmg{\delta}) \bmg{\Sigma}_{zz}^{0} \bm{B}(\bmg{\delta})'$. By (\ref{H_yy_YXW})--(\ref{H_z2z2_YXW}), the left-hand side is the model-implied covariance matrix of $(\bmg{\eps}_i', \bm{z}_{2i}')'$, whose blocks are $\bm{H}_{\eps\eps}$, $\bm{H}_{z_2 \eps}$ and $\bmg{\Sigma}_{z_2z_2}$, and the right-hand side is the covariance matrix of $(\bmg{\eps}_i(\bmg{\delta})', \bm{z}_{2i}')'$, whose blocks are $\bm{R}_{\eps \eps}(\bmg{\delta} \, ; \bmg{\sigma}_{zz}^{0})$, $\bm{R}_{z_2 \eps}(\bmg{\delta} \, ; \bmg{\sigma}_{zz}^{0})$ and $\bmg{\Sigma}_{z_2z_2}^{0}$. Hence $\bm{H}_{zz}(\bmg{\theta}) = \bmg{\Sigma}_{zz}^{0}$ holds if and only if $\bmg{\Sigma}_{z_2z_2} = \bmg{\Sigma}_{z_2z_2}^{0}$ and the two forms agree.

Local identification is defined as in Section \ref{sec_main}. Assumptions \ref{assJAC} and \ref{assRK2} are used without change. Assumption \ref{assJAC} concerns $\bm{H}_{\eps \eps}$, which does not depend on the regressors. Under Assumption \ref{assRK2}, $\bm{C}_{z_2 \eps}(\bmg{\varphi}^{0})$ has full column rank by Lemma \ref{lem3}(b), so that $\bmg{\sigma}_{z_2\eps}$ is determined from $\bm{H}_{z_2 \eps}$ once $\bmg{\varphi}$ is known (Proposition \ref{prop4}). In place of Assumption \ref{assIDN-X}, we make the following assumption on $\bmg{\delta}$.

\begin{assumptionIDNYXW} \label{assIDN-YXW}
There is a neighborhood $\mathcal{N}$ of $( \bmg{\delta}^{0\prime}, \bmg{\varphi}^{0\prime}, \bmg{\sigma}_{\eps\eps}^{0\prime}, \bmg{\sigma}_{z_2\eps}^{0\prime} )'$ in which there exists no $( \bmg{\delta}', \bmg{\varphi}', \bmg{\sigma}_{\eps\eps}', \bmg{\sigma}_{z_2\eps}' )'$ with $\bmg{\delta} \neq \bmg{\delta}^{0}$ that satisfies both of the following equations,
\begin{align}
\bm{H}_{\eps \eps}(\bmg{\varphi},\bmg{\sigma}_{\eps\eps}) &= \bm{R}_{\eps \eps}(\bmg{\delta} \, ; \bmg{\sigma}_{zz}^{0}), \label{IDNYXW1} \\
\bm{H}_{z_2 \eps}(\bmg{\varphi},\bmg{\sigma}_{z_2\eps}) &= \bm{R}_{z_2 \eps}(\bmg{\delta} \, ; \bmg{\sigma}_{zz}^{0}). \label{IDNYXW2}
\end{align}
\end{assumptionIDNYXW}

The information on $\bmg{\delta}$ comes from the same two sources as in Section \ref{sec_main}, with (\ref{IDNYXW1}) and (\ref{IDNYXW2}) in place of (\ref{IDNX1}) and (\ref{IDNX2}). The factor and moving average structure of $\Var(\bmg{\eps}_i(\bmg{\delta}))$ in (\ref{IDNYXW1}) carries information on all the elements of $\bmg{\delta}$, because $\bmg{\eps}_i(\bmg{\delta})$ depends on all of them. For $\beta$, as in Section \ref{sec_main}, the two sources are this structure and the zero covariances between $x_{it}$ and the future innovations in (\ref{IDNYXW2}). For $\alpha$, GMM estimators such as that of \citet{Arellano_Bond_1991} use the initial observation $y_{i0}$ and the later observations $y_{i1},...,y_{i,T-2}$ as instruments. For $y_{i0}$, (\ref{IDNYXW2}) contains the restriction that it is uncorrelated with $v_{i1},...,v_{iT}$. The later observations are not in $\bm{z}_{2i}$, so that (\ref{IDNYXW2}) does not contain their moment conditions directly. However, for any $\bmg{\delta}$, repeated substitution using the definition of the residual expresses each $y_{is}$, apart from a constant, as a linear combination of $y_{i0}$, $x_{i1},...,x_{is}$ and $w_i$, which are elements of $\bm{z}_{2i}$, and the residuals $\eps_{i1}(\bmg{\delta}),...,\eps_{is}(\bmg{\delta})$. Their moment conditions therefore follow from (\ref{IDNYXW2}), which concerns the covariances between $\bm{z}_{2i}$ and the residual, together with (\ref{IDNYXW1}), which concerns the covariances among the residuals. The nonlinear moment conditions of \citet{Ahn_Schmidt_1995} follow from (\ref{IDNYXW1}) alone (Section \ref{sec_IVGMM} in the appendix). For $\gamma$, Assumption \ref{assW}(ii) is needed, as explained in the following remark.

\begin{remark} \label{rem_IDNYXW_W}{\normalfont
Assumption \ref{assIDN-YXW} reduces to Assumption \ref{assIDN-X} when $\alpha$ and $\gamma$ are absent, and it is again necessary for local identification (Section \ref{sec_assIDN-YXW_nec} in the appendix). Assumption \ref{assIDN-YXW} also implies Assumption \ref{assW}(ii). If Assumption \ref{assW}(ii) fails, that is, if $\bmg{\iota}_T$ is a linear combination of the columns of $\bm{F}^{0}$, as when $\eps_{it} = \kappa_i + \zeta_{it}$, a change in $\gamma$ can be absorbed by a change in the individual effects, so that Assumption \ref{assIDN-YXW} fails (Section \ref{sec_REM_W} in the appendix). We nevertheless state Assumption \ref{assW}(ii) separately in Theorem \ref{thm2}, because it shows explicitly what is needed for the identification of $\gamma$.

}\end{remark}

\begin{theorem}  \label{thm2}
Suppose that the observations are generated by (\ref{model_yx}) and that Assumptions \ref{assERR}, \ref{assX}, \ref{assINI-Y}, \ref{assW}, \ref{assJAC}, \ref{assRK2} and \ref{assIDN-YXW} hold, where the model-implied covariance matrices are given in (\ref{H_yy_YXW}), (\ref{H_yz2_YXW}) and (\ref{H_z2z2_YXW}). Then, $\bmg{\theta}^{0}$ is locally identified.
\end{theorem}
The proof is provided in Section \ref{proof_thm2} in the appendix.

\bigskip

\section{Estimation, testing and practical issues} \label{sec5}
Having established identification in the previous sections, we now consider estimation of and inference about $\bmg{\theta}^{0}$ based on the quasi-maximum likelihood (QML) estimator.

\subsection{Quasi-maximum likelihood (QML) estimator}
In the previous sections, both static and dynamic models were considered. Because both models (and more general models) can be estimated in a unified way, we consider a general framework that includes the aforementioned models as  special cases. Specifically, suppose that the $p \times 1$ vectors of observations $\bm{z}_i$, $(i=1,...,N)$, are independent and identically distributed with an unrestricted mean and $\Var(\bm{z}_i) = \bm{H}_{zz}(\bmg{\theta}^{0})$, where the elements of $\bm{z}_i$ and the form of $\bm{H}_{zz}(\bmg{\theta})$ differ across models, and $\bmg{\theta}^{0}$ is the true value of a $\dim(\bmg{\theta}) \times 1$ unknown parameter vector $\bmg{\theta}$. 
For the static model (\ref{eq1})--(\ref{eq_zeta}), $\bm{z}_i=(\bm{y}_i',\bm{x}_i')'$ and $\bm{H}_{zz}(\bmg{\theta})$ is given by (\ref{H_zz1}) with $\bmg{\theta}=( \beta, \bmg{\varphi}', \bmg{\sigma}_{\eps \eps}', \bmg{\omega}_{x\eps}', \bmg{\sigma}_{xx}' )'$. For the dynamic model (\ref{model_yx}), we have $\bm{z}_i=(\bm{y}_i', \bm{z}_{2i}')'$ with $\bm{z}_{2i} = ( y_{i0}, \bm{x}_i',w_i )'$, and $\bm{H}_{zz}(\bmg{\theta})$ is given by (\ref{H_zz2}) with $\bmg{\theta} = ( \bmg{\delta}',\bmg{\varphi}', \bmg{\sigma}_{\eps \eps }', \bmg{\sigma}_{z_2 \eps}', \bmg{\sigma}_{z_2 z_2 }' )'$.

\bigskip
Let $\bm{S}_N = \frac{1}{N} \sum_{i=1}^N (\bm{z}_i-\bar{\bm{z}})(\bm{z}_i-\bar{\bm{z}})'$, with $\bar{\bm{z}}=N^{-1} \sum_{i=1}^N \bm{z}_i$, be the sample covariance matrix, let $\bm{s}_{i}=\VECH [ (\bm{z}_i-\bar{\bm{z}})(\bm{z}_i-\bar{\bm{z}})' ]$, and let $\bm{h}_{zz}(\bmg{\theta})=\VECH [ \bm{H}_{zz}(\bmg{\theta}) ]$. We estimate $\bmg{\theta}^{0}$ by the QML estimator\footnote{An alternative is the minimum distance (MD) estimator, which minimizes a quadratic form in $\bar{\bm{s}}_{N}-\bm{h}_{zz}(\bmg{\theta})$, where $\bar{\bm{s}}_{N} = \VECH [ \bm{S}_N ] = N^{-1} \sum_{i=1}^N \bm{s}_i$. With an appropriate weighting matrix, for example $\bmg{\Psi}(\bmg{\theta})$ of Theorem \ref{thm3}, it has the same asymptotic distribution as $\widehat{\bmg{\theta}}_{ML}$. We do not consider it in this paper, because the QML estimator is faster to compute, as explained below, and performed better in our preliminary simulations. When $\bm{z}_i$ is not normally distributed, the MD estimator with the optimal weighting matrix $\bmg{\Omega}_0^{-1}$, where $\bmg{\Omega}_0$ is given in Assumption \ref{assCSA}(iii) below, is asymptotically at least as efficient as $\widehat{\bmg{\theta}}_{ML}$, and in general strictly more efficient. It is the asymptotically distribution-free estimator of \citet{Browne_1984}. Its weighting matrix, however, is a $p(p+1)/2 \times p(p+1)/2$ matrix of fourth moments, whose dimension may be large relative to $N$ even for moderate $T$, and estimating it causes a substantial small-sample bias \citep{Altonji_Segal_1996}.}
\begin{align}
\widehat{\bmg{\theta}}_{ML} &= \mathop{\argmin}_{{\theta} \in \mathcal{K}} F_{ML}(\bmg{\theta}), \label{eq18b}  \\
F_{ML}(\bmg{\theta}) &= \log \left\vert \bm{H}_{zz}(\bmg{\theta}) \right\vert + \tr \left[ \bm{S}_{N} \bm{H}_{zz}^{-1}(\bmg{\theta}) \right] - \log \left\vert \bm{S}_{N} \right\vert - p, \label{eq_MLQ}
\end{align}
where $\mathcal{K}$ is a compact neighborhood of $\bmg{\theta}^{0}$, specified in Assumption \ref{assCSA} below. We assume that $\bm{S}_N$ is positive definite, so that $F_{ML}(\bmg{\theta})$ is well defined. Up to an additive constant and the factor $-N/2$, $F_{ML}(\bmg{\theta})$ is the Gaussian log likelihood of $\bm{z}_1,...,\bm{z}_N$, so that $\widehat{\bmg{\theta}}_{ML}$ is the maximum likelihood estimator when $\bm{z}_i$ is normally distributed. Normality is used only to motivate the criterion. Because $F_{ML}$ depends on the data only through $\bm{S}_N$, which converges to $\bm{H}_{zz}(\bmg{\theta}^{0})$, $\widehat{\bmg{\theta}}_{ML}$ is consistent and asymptotically normal without normality, as Theorem \ref{thm3} below shows. The two terms subtracted in (\ref{eq_MLQ}) do not affect the minimizer. They normalize $F_{ML}$ so that $F_{ML}(\bmg{\theta}) \ge 0$ with equality if and only if $\bm{H}_{zz}(\bmg{\theta}) = \bm{S}_{N}$. 

A practical reason for working with (\ref{eq_MLQ}) is computational. The parameter vector $\bmg{\theta}$ is high-dimensional, but for given $(\bmg{\delta}, \bmg{\varphi})$, with $\bmg{\delta}$ replaced by $\beta$ in the static model, $\bm{H}_{zz}(\bmg{\theta})$ is linear in the covariance parameters. The covariance parameters can therefore be concentrated out without a numerical search, partly in closed form and partly by iterating generalized least squares formulas. The numerical search is thus carried out over $(\bmg{\delta}, \bmg{\varphi})$ alone, and the cost of one evaluation of (\ref{eq_MLQ}) does not grow with $N$ once the sample moments have been formed.\footnote{In the empirical application of Section \ref{sec_empirical}, where $\dim(\bmg{\theta}) = 277$ and the numerical search is over 7 parameters, one computation of the estimator for column (4) of Table \ref{tbl_emp_v2}, including the standard errors, takes about 5 seconds in MATLAB R2025b on a workstation with an Intel Xeon Gold 6230 processor.} The algorithm is described in Section \ref{sec_algo} in the appendix.

\begin{remark}{\normalfont \label{rem_betaFOC}
The novel feature of our approach is that, because the parameters are estimated from the covariance structure as a whole rather than from moment conditions constructed with selected instruments, we do not need to use instrumental variables even in the presence of endogeneity. The structure of the estimator shows how endogeneity is handled. Consider the simple regression model of Section \ref{sec2}, and let $\widetilde{\bm{x}}_i = \bm{x}_i - \bar{\bm{x}}$ and $\widetilde{\bm{y}}_i = \bm{y}_i - \bar{\bm{y}}$. At the QML estimate, the first-order condition for $\beta$ gives exactly\footnote{The derivation is given in Section \ref{sec_betaFOC} in the appendix.}
\begin{eqnarray*}
 \widehat{\beta}_{ML} = \underset{
\begin{array}{c}
\text{{\small Inconsistent GLS estimator} } \\
\text{{\small with weight} }\bm{V}^{-1}
\end{array}
}{\underbrace{ \small{ \frac{\frac{1}{N}\sum_{i=1}^{N} \widetilde{\bm{x}}_{i}^{\prime }\bm{V}^{-1} \widetilde{\bm{y}}_{i} }{\frac{1}{N}\sum_{i=1}^{N} \widetilde{\bm{x}}_{i}^{\prime }\bm{V}^{-1} \widetilde{\bm{x}}_{i} }} }  }-\underset{
\begin{array}{c}
\text{{\small Correction for the correlation}} \\
\text{{\small between }} \bm{x}_i \text{{\small \ and }} \bmg{\eps}_i
\end{array}
}{\underbrace{\frac{\frac{1}{N}\sum_{i=1}^{N} \widetilde{\bm{x}}_{i}^{\prime }\bm{V}^{-1} \bm{C} \widetilde{\bm{x}}_{i} }{\frac{1}{N}\sum_{i=1}^{N} \widetilde{\bm{x}}_{i}^{\prime }\bm{V}^{-1} \widetilde{\bm{x}}_{i} }}}
\end{eqnarray*}
where $\bm{C} = \bm{H}_{x\eps}^{\prime} \bm{H}_{xx}^{-1}$ and $\bm{V} = \bm{H}_{\eps \eps }-\bm{H}_{x\eps}^{\prime} \bm{H}_{xx}^{-1}\bm{H}_{x\eps }$, with $\bm{H}_{x\eps}$ standing for $\bm{H}_{x\eps}^{\star}$ in (\ref{H_x_eps_star}), are evaluated at the estimates of the other parameters. The first term is in general inconsistent because $\bm{x}_i$ is correlated with $\bmg{\eps}_i$. The numerator of the second term converges to $E [ \bm{x}_{i}^{\prime }\bm{V}^{-1}\bmg{\eps }_{i} ]$, so that the second term removes the resulting bias (see Section \ref{sec_betaFOC} in the appendix). The proposed QML estimator can thus be viewed as a bias-corrected GLS estimator, in which the correction for endogeneity is built in. The correction is possible because $\bm{H}_{x\eps}$, which consists of $\Cov(x_{it},\bmg{\eta}_{i})$ and $\Cov(x_{it},v_{is})$, is estimated. It is determined by the data only because of the restrictions on $\bm{H}_{x\eps}$ and $\bm{H}_{\eps\eps}$, in particular the zero covariances between $x_{it}$ and the future $v_{is}$.  
}\end{remark}

\subsection{Asymptotic properties} \label{sec_asymp}

To derive the asymptotic properties of $\widehat{\bmg{\theta}}_{ML}$, we impose the following standard regularity conditions used in the literature \citep{Browne_1974,Chamberlain_1984}.

\begin{assumptionCSA}\label{assCSA} \normalfont{
(i) $\mathcal{K}$ in (\ref{eq18b}) is a compact neighborhood of $\bmg{\theta}^{0}$ contained in a neighborhood $\mathcal{U} \subset \bmg{\Theta}$ of $\bmg{\theta}^{0}$ in which $\bmg{\theta}^{0}$ is the only solution of $\bm{H}_{zz}(\bmg{\theta}) = \bmg{\Sigma}_{zz}^{0}$. \\
(ii) $\bm{G}_0 = \partial \bm{h}_{zz}(\bmg{\theta}^0)/\partial \bmg{\theta}'$ has full column rank. \\
(iii) The following central limit theorem holds:
\begin{eqnarray*}
\frac{1}{\sqrt{N}} \sum_{i=1}^N(\bm{s}_i-\bm{h}_{zz} (\bmg{\theta}^{0})) \mathop{\to}^d N(\bm{0},\bmg{\Omega}_0).
\end{eqnarray*}

}\end{assumptionCSA}

\begin{remark}{\normalfont
Under the assumptions of Theorem \ref{thm1} or \ref{thm2}, a neighborhood $\mathcal{U}$ as in (i) exists, and it can be taken inside $\bmg{\Theta}$ because $\bmg{\theta}^{0}$ is an interior point of $\bmg{\Theta}$ (Section \ref{sec_cov}). Condition (ii) is a high-level assumption. It is not implied by the assumptions of Theorems \ref{thm1} and \ref{thm2}, which ensure that $\bmg{\theta}^{0}$ is locally identified but not that $\bm{G}_0$ has full column rank, and it is needed for the $\sqrt{N}$-consistency of the estimator and for $\bm{G}_0^{\prime }\bmg{\Psi}_0 \bm{G}_0$ in the asymptotic variance below to be nonsingular. Condition (ii) implies Assumption \ref{assIDN-X}, but not conversely. For the model of Section \ref{sec4}, the same holds with Assumption \ref{assIDN-YXW} in place of Assumption \ref{assIDN-X}. The details, including a primitive sufficient condition for the case in which all factors are observed, are given in Section \ref{sec_assCSA} in the appendix.
}\end{remark}

\

The asymptotic properties of the QML estimator are provided in the following theorem.

\begin{theorem}
\label{thm3} Suppose that the assumptions of Theorem \ref{thm1} or \ref{thm2} and Assumption \ref{assCSA} hold. Then, the QML estimator is consistent as $N \to \infty$ with $T$ fixed:
\begin{eqnarray*}
\widehat{\bmg{\theta}}_{ML}  \overset{p}{\longrightarrow }\bmg{\theta}^{0}.
\end{eqnarray*}
The asymptotic distribution of the QML estimator is given by
\begin{eqnarray*}
\sqrt{N}\left( \widehat{\bmg{\theta}}_{ML} -\bmg{\theta}^{0} \right) \overset{d}{\longrightarrow }N\left( \bm{0},\bm{V}_{\theta} \right),
\end{eqnarray*}
where 
\begin{eqnarray*}
\bm{V}_{\theta}  &=& \left( \bm{G}_0^{\prime }\bmg{\Psi}_0 \bm{G}_0\right)^{-1}\bm{G}_0^{\prime }\bmg{\Psi}_0 \bmg{\Omega}_0 \bmg{\Psi}_0 \bm{G}_0\left( \bm{G}_0^{\prime }\bmg{\Psi}_0 \bm{G}_0 \right)^{-1},
\end{eqnarray*}
$\bm{G}_0 = \bm{G}(\bmg{\theta}^{0})=\partial \bm{h}_{zz}(\bmg{\theta}^0)/\partial \bmg{\theta}'$ and $\bmg{\Psi}_0 = \bmg{\Psi}(\bmg{\theta}^{0})$ with
\begin{eqnarray}
\bmg{\Psi} \left( \bmg{\theta} \right) = \frac{1}{2}\mathbb{D}_{p}^{\prime }\left( \bm{H}_{zz}^{-1} \left( \bmg{\theta} \right) \otimes \bm{H}_{zz}^{-1} \left( \bmg{\theta} \right)  \right) \mathbb{D}_{p}, \label{eq_W0}
\end{eqnarray}
and $\mathbb{D}_{p}$ is the duplication matrix such that $\VEC [ \bm{A} ] = \mathbb{D}_{p} \VECH [ \bm{A} ]$ for a symmetric $p \times p$ matrix $\bm{A}$. When $\bm{z}_i$ is normally distributed, $\bmg{\Omega}_0 = \bmg{\Psi}_0^{-1}$ and $\bm{V}_{\theta}$ reduces to $( \bm{G}_0^{\prime }\bmg{\Psi}_0 \bm{G}_0 )^{-1}$.

\end{theorem}

\begin{remark}{\normalfont 
This result follows from standard arguments for extremum estimators \citep[Theorems 2.1 and 3.1]{Newey_McFadden_1994}, as in \citet{Browne_1974} and \citet{Chamberlain_1984}. Since $F_{ML}$ depends on the data only through $\bm{S}_N \overset{p}{\rightarrow} \bmg{\Sigma}_{zz}^{0}$, and its limit, obtained by replacing $\bm{S}_N$ with $\bmg{\Sigma}_{zz}^{0}$, is uniquely minimized on $\mathcal{K}$ at $\bmg{\theta}^{0}$ by Assumption \ref{assCSA}(i), $\widehat{\bmg{\theta}}_{ML}$ is consistent. The gradient of $F_{ML}$ is $2 \bm{G}(\bmg{\theta})' \bmg{\Psi}(\bmg{\theta}) \{ \bm{h}_{zz}(\bmg{\theta}) - \VECH [ \bm{S}_N ] \}$ with $\bm{G}(\bmg{\theta}) = \partial \bm{h}_{zz}(\bmg{\theta})/\partial \bmg{\theta}'$, and the asymptotic distribution follows from an expansion of the first-order condition around $\bmg{\theta}^{0}$ and Assumptions \ref{assCSA}(ii) and (iii). Normality affects only the asymptotic variance. When $\bm{z}_i$ is normally distributed, $\widehat{\bmg{\theta}}_{ML}$ is asymptotically efficient because it exploits all the information in the second moments. The explicit form of $\bm{G}(\bmg{\theta})$, which is needed to estimate $\bm{V}_{\theta}$, is given in Section \ref{sec_JAC} in the appendix, and the estimator of $\bm{V}_{\theta}$ is given in Section \ref{sec_se} in the appendix.

}\end{remark}

\subsection{Practical issues}
Several practical issues arise when using the proposed estimator, and they are discussed in Section \ref{sec_practical} in the appendix. These include (i) a unified procedure for specifying and estimating the model (Section \ref{sec_unified}), (ii) the estimation of the number of factors (Section \ref{sec_IC}), (iii) the goodness-of-fit test (Section \ref{sec_GoF}), (iv) missing values (Section \ref{missing}), (v) the computation of the QML estimator with a large number of parameters (Section \ref{sec_algo}), and (vi) the computation of the standard errors (Section \ref{sec_se}).

\section{Monte Carlo simulation} \label{sec6}
In this section, we conduct a Monte Carlo simulation to investigate the finite sample properties of the proposed estimator in a dynamic panel data model. Simulation studies for static models and additional results for dynamic panel models are provided in Section \ref{sec_MC} in the appendix. 

\

Let us consider the following dynamic panel model with a time-invariant regressor:
\begin{eqnarray*}
 y_{it} &=& \mu _{t}+\alpha y_{i,t-1}+\beta x_{it}+\gamma w_{i}+\eps_{it}, \\
\eps_{it} &=& \bm{f}_{est,t}^{\prime }\bmg{\lambda }_{i}+v_{it}
\end{eqnarray*}
where $x_{it}$ is either endogenous or strictly exogenous.  We assume that $m_{est}^0 \in \{1,2 \}$ is known, and the estimation of $m_{est}$ is discussed in Section \ref{sec63}. Since the parameters in the data generating process below are the true values, we omit the superscript $0$ in this section for notational simplicity, except for the true number of factors $m_{est}^{0}$ and the covariance parameters $\sigma_{vv,t}^{0}$ of the model.

\subsection{Data generating process}
We consider the following data generating process, where $\bm{f}_t = \bm{f}_{est,t}$ and $\bmg{\eta}_i = \bmg{\lambda}_i$ since no observed factors are included:
\begin{align}
y_{it} &=\mu _{t}+\alpha y_{i,t-1}+\beta x_{it}+\gamma w_{i}+\bm{f}_{t}^{\prime }\bmg{\eta }_{i}+v_{it},\text{ \ \ \ \ \ \ \ \ \ }(t=1,...,T), \label{data_y} \\
x_{it} &=\mu _{x,t}+\rho x_{i,t-1}+\tau_{x,\eta }\bm{f}_{t}^{\prime }\bmg{\eta }_{i}+\tau_{x,v}v_{it}+r_{it},  \label{data_x}  \\
w_{i} &=\mu _{w}+\tau_{w,\eta }\bmg{\iota }_{m}^{\prime }\bmg{\eta }_{i}+s_{i} \label{DGP_w}
\end{align}
where $E(v_{it})=0$, $\Var\left( v_{it} \right) =\sigma_{v,it}^{2}$, $\Cov\left( v_{it},v_{js}\right) =0$ for $(i,t) \neq (j,s)$, $E(r_{it})=0$, $\Var(r_{it})=\sigma_r^2$ and $\Cov(r_{it},r_{js})=0$ for $(i,t) \neq (j,s)$, $E(s_i)=0$, $\Var(s_i)=\sigma_s^2$ and $\Cov(s_i,s_j)=0$ for $i \neq j$. 

For parameter values, we consider $(\alpha,\beta,\gamma)=(0.2,0.8,0.8),(0.8,0.2,0.2)$, $\rho=0.8$, $\tau_{x,\eta}=\tau_{w,\eta}=0.3$, $\sigma_{v,it}^2=\varsigma_i \varpi_t, \ \varsigma_i \sim \mathcal{U}(0.5,1.5), \ \varpi_{t}=0.5+\frac{t-1}{T-1}$.  For $\tau_{x,v}$, which controls the exogeneity of $x_{it}$, we set $\tau_{x,v}=0.3$ for the endogenous case and $\tau_{x,v}=0$ for the strictly exogenous case. The variance of $v_{it}$ varies across individuals through $\varsigma_i$, which is not allowed in Assumption \ref{assERR}(i). The values $\varsigma_1,...,\varsigma_N$ are drawn once, kept fixed across replications and recentered to have mean one. The observations $\bm{z}_i$ are then independent but not identically distributed. The average of $\Var(\bm{z}_i)$ over $i$ has the covariance structure of Section \ref{sec_cov_dyn} with $\sigma_{vv,t}^{0} = \varpi_t$, so that this design also examines the robustness of the estimator to cross-sectional heteroskedasticity. In addition, $\bm{z}_i$ is generated from a skewed non-normal distribution with excess kurtosis, which is constructed from chi-square random variables. Details are given in Section \ref{apdxE} in the appendix. 

For the specification of $\bm{f}_{est,t}$, let $\dot{\bm{F}}_{est}= \left( \dot{\bm{f}}_{est,1},...,\dot{\bm{f}}_{est,T} \right)'$ where $\dot{\bm{f}}_{est,t} = \left( \dot{f}_{1t},\dot{f}_{2t} \right)'$ with $\dot{f}_{1t} = \left| (t/T)-(T+1)/(2T) \right|$ and $\dot{f}_{2t} = -0.1 \sin \left(5 \pi (t/T) \right)$. Let $f_{est,1t}$ and $f_{est,2t}$ be the $t$th elements of the first and second principal components of $\dot{\bm{F}}_{est}$, normalized so that $\bm{F}_{est}'\bm{F}_{est}=(T-1)\bm{I}_{m_{est}}$. This normalization is used only to generate the data. The estimation uses the normalization of Section \ref{sec_norm}, and the two normalizations give the same covariance matrix of the observables. We set $f_{est,t}=f_{est,1t}$ when $m_{est}=1$ and $\bm{f}_{est,t} = \left( f_{est,1t},f_{est,2t} \right)'$ when $m_{est}=2$.  This ensures the variance  $\frac{1}{T} \sum_{t=1}^T \Var \left( \bm{f}_{est,t}'\bmg{\eta}_i \right)=\frac{1}{T} \tr \left( \bm{F}_{est}\bmg{\Sigma}_{\eta \eta}\bm{F}_{est}' \right)=\frac{(T-1)}{T} \tr \left( \bmg{\Sigma}_{\eta \eta} \right)$ does not depend on the specification of $\bm{F}_{est}$. Without loss of generality, we set $\mu_{t}=0$, $\mu_{x,t}=0$ and $\mu_w=0$. Details regarding the generation of data and initial conditions are provided in Section \ref{apdxE} in the appendix. 

The values of $\Var(r_{it})=\sigma_r^2$ and $\Var(s_{i})=\sigma_s^2$ are chosen in terms of signal-to-noise ratio (SNR): 
\begin{eqnarray*}
SNR = \frac{\frac{1}{NT}\sum_{t=1}^{T}\sum_{i=1}^{N}\left(\Var\left( y_{it} | \bmg{\eta }_{i}\right) -\Var\left( v_{it}\right)\right)}{\frac{1}{NT}\sum_{t=1}^{T}\sum_{i=1}^{N}\Var\left( v_{it} \right)} 
\end{eqnarray*}
where we set $SNR=6$. Explicit formulas for $\sigma_r^2$ and $\sigma_s^2$ in terms of SNR are given in Section \ref{apdxE} in the appendix, where two further constants, $VR$ and $RS$, are defined. We set $VR=1$, which fixes the variance of the individual effects relative to that of the other components, and $RS=0.5$, which divides the remaining variance equally between $r_{it}$ and $s_i$. Sample sizes are $T=7$ and $N=200, 500,1000$. We report the means (Mean), standard deviations (SD), root mean squared errors (RMSE), and empirical sizes of the $t$-tests at the 5$\%$ significance level, based on 2,000 replications. The $t$-tests use robust standard errors computed from the sandwich form of $\bm{V}_{\theta}$ in Theorem \ref{thm3}, since $\bm{z}_i$ is not normally distributed. Empirical sizes based on the percentile-$t$ bootstrap with $B=399$ replications, denoted by Size(B), are also reported for $N=200$ and $500$.

 We compare five estimators. The first is the proposed QML estimator of Section \ref{sec5}, denoted ``ML.''\footnote{The MATLAB code that implements the ML estimator is available from the authors upon request.} It is computed with $\psi_1 = \cdots = \psi_{T-1} = 0$ imposed, since $v_{it}$ is serially uncorrelated in (\ref{data_y}). The GMM estimators below also rely on the absence of serial correlation in $v_{it}$. The numerical optimization for the ML estimator is started from the OLS estimates of the model, which are inconsistent. The remaining four estimators are the one- and two-step GMM estimators proposed by \citet*{Ahn_Lee_Schmidt_2013} with different choices of instruments. The one- and two-step GMM estimators that use at most the three most recent lagged variables as instruments are denoted as ``GMM1a" and ``GMM2a," respectively, and those that use all lagged variables as instruments are denoted as ``GMM1b" and ``GMM2b," respectively.  To save space, we report the results of ``ML," ``GMM1a," and ``GMM2a" with endogenous $x_{it}$. The complete simulation results are provided in Section \ref{sec_MC_dynamic} in the appendix.

\subsection{Results}
 The simulation results are provided in Tables \ref{tbl_dynamic_est1} and \ref{tbl_dynamic_detail1}. Table \ref{tbl_dynamic_est1} reports the results associated with $\alpha$, $\beta$ and $\gamma$ for all designs with endogenous $x_{it}$, and Table \ref{tbl_dynamic_detail1} reports the detailed simulation results for the case with $T=7$, $N=500$, $m_{est}=1$ and $(\alpha,\beta,\gamma)=(0.8,0.2,0.2)$ for the endogenous case.

Let us consider Table \ref{tbl_dynamic_est1}. The ML estimator is almost unbiased in all designs, and its standard deviations and RMSEs are small. Since the numerical optimization is started from inconsistent OLS estimates, these results also suggest that the objective function is well behaved in a region around the true value that is wide enough to contain such starting values. Section \ref{sec_MC_profile} in the appendix confirms this for the static model by plotting the profile objective function of $\beta$. The empirical sizes based on the asymptotic distribution are distorted upward when $N=200$, ranging from 9.5\% to 15.3\%, and they decrease toward 5\% as $N$ increases, ranging from 5.1\% to 6.7\% when $N=1000$. The percentile-$t$ bootstrap largely removes this distortion, with sizes between 3.4\% and 5.6\% for $N=200$ and $500$.

The GMM estimators are biased when $N=200$, particularly when $\alpha=0.8$, and the bias remains visible for $N=1000$ when $\alpha=0.8$ and $m_{est}=2$. Turning to inference, the $t$-tests based on the two-step GMM estimator (GMM2a) have upward size distortions in all designs. For the one-step GMM estimator (GMM1a), the size distortions are similar to those of the ML $t$-tests based on the asymptotic distribution when $(\alpha,\beta,\gamma)=(0.2,0.8,0.8)$, and smaller when, in addition, $m_{est}=2$. When $\alpha=0.8$, however, the GMM1a $t$-tests have large size distortions, and their empirical sizes reach 36.8\%.

Compared with the GMM estimators, the ML estimator has a smaller bias in all designs and a smaller RMSE in all cases. The gains are largest when $m_{est}=2$, where the SD and RMSE of the ML estimator are often about half those of the GMM estimators. When $(\alpha,\beta,\gamma)=(0.8,0.2,0.2)$, $m_{est}=1$ and $N=200$, the three estimators have similar standard deviations, and the advantage of the ML estimator comes mainly from its smaller bias. To summarize, the ML estimator performs better than the GMM estimators in terms of bias and RMSE, and, combined with the percentile-$t$ bootstrap, it also gives accurate inference.

Next, let us consider Table \ref{tbl_dynamic_detail1} where detailed simulation results are reported. From the table, we find that all the parameters are estimated with little bias, and the inference is accurate for most parameters. Among the parameters, $\Cov(x_{it},v_{it})$, $(t=1,...,6)$, is of interest because it determines whether the regressor is endogenous. For $t=7$, it is not separately identified and is absorbed into the reparametrized covariance $\bmg{\vartheta}_{x_T \eps}$, since $m=1$ (Section \ref{sec_H_xeps}). From the table, we find that the bias for these parameters is small, and the empirical sizes are close to 5$\%$. This suggests that these estimates can be used in practice to examine whether the regressor is endogenous. 

In the designs above, $v_{it}$ is serially uncorrelated. Since the model of Section \ref{sec4} allows for dynamics and serially correlated errors at the same time, we also conduct an experiment that has both, in which $v_{it}$ in (\ref{data_y}) is replaced by $\zeta_{it}$ in (\ref{eq_zeta}) with an MA(1) or MA(2) process. The design and the results are given in Section \ref{sec_MC_dynamic_MA} in the appendix. The results with the MA(1) process, and those with the MA(2) process and a strictly exogenous $x_{it}$, are qualitatively similar to the results without serial correlation. With the MA(2) process and an endogenous $x_{it}$, the ML estimator of $\beta$ is biased toward zero and has a large standard deviation when $N=200$. However, the bias, the standard deviation and the size distortion decrease as $N$ increases, and the bias is negligible when $N=1000$.

\subsection{Estimation of the number of factors}\label{sec63}
This subsection examines how well the number of factors $m_{est}$ is estimated by the information criteria AIC, BIC and HQIC, which are briefly discussed in Section \ref{sec_IC} in the appendix. 

We consider the following dynamic panel model:
\begin{eqnarray}
 y_{it} &=& \mu_{t}+\alpha y_{i,t-1}+\beta x_{it}+\eps_{it}, \notag \\
\eps_{it} &=& \kappa_i + \bm{f}_{est,t}'\bmg{\lambda}_i + v_{it} \label{eps2}
\end{eqnarray}
The true number of factors is $m_{est}^0 \in \{ 0,1,2 \}$. When $m_{est}^0=0$, the model becomes the standard fixed effects dynamic panel data model. The number of factors is selected from the candidates $m_{est} \in \{ 0,1,2 \}$. The data are generated as in (\ref{data_y}) and (\ref{data_x}) except that $\gamma w_i$ is dropped from (\ref{data_y}), and $\eps_{it}$ is now given by (\ref{eps2}). Accordingly, we have $\bm{f}_t = (1, \bm{f}_{est,t}^{\prime})^{\prime}$ and $\bmg{\eta}_i = (\kappa_i, \bmg{\lambda}_i^{\prime})^{\prime}$ in (\ref{data_x}), so that $x_{it}$ is correlated with both $\kappa_i$ and $\bmg{\lambda}_i$. Since this design has no time-invariant regressor, we set $RS=1$. 

The simulation results are presented in Table \ref{tbl_dynamic_IC1}. The entries are the frequencies (in percent) with which each information criterion selects the true number of factors. BIC and HQIC perform well in most cases, whereas AIC selects the true number of factors in about half of the replications or fewer when $m_{est}^0 \in \{0,1\}$, which is consistent with its tendency to overfit. An exception to the good performance of BIC and HQIC is the case with $\alpha=0.8$ and small $N$. When $N=200$, BIC tends to choose a smaller number of factors, and it selects the true number in 61.3\% of the replications when $m_{est}^0=1$ and in 4.9\% when $m_{est}^0=2$. HQIC is also affected when $m_{est}^0=2$, and it selects the true number in 44.3\% of the replications. When $N=500$ and $m_{est}^0=2$, BIC still selects the true number in only 47.4\% of the replications. As $N$ increases, both criteria improve, and for $N=1000$ they select the true number of factors in more than 90\% of the replications in all cases.

\section{Empirical illustration} \label{sec_empirical}

We illustrate the proposed estimator with the Cobb--Douglas production function using the same data set as \citet{Blundell_Bond_2000}. Our framework estimates the production function in its \emph{static} form while allowing for endogenous inputs, a serially correlated idiosyncratic error and firm-specific responses to common factors. It therefore does not require the model to be transformed into a dynamic form.

\subsection{Model and data}

We consider
\begin{align}
y_{it} &= \mu_{t} + \beta_L l_{it} + \beta_K k_{it} + \omega_{it},  \label{eq_CD_v2} \\*
\omega_{it} &= \bmg{\kappa}_i' \bm{f}_{obs,t} + \bmg{\lambda}_i' \bm{f}_{est,t} + \zeta_{it},
\label{eq_omega_v2}
\end{align}
where $\mu_{t}$ denotes the time effects, $y_{it}$, $l_{it}$ and $k_{it}$ are the logarithms of output, labor and capital, and $\omega_{it}$ is a productivity shock that firms observe when they choose their inputs, so that $l_{it}$ and $k_{it}$ are endogenous. The loadings $\bmg{\kappa}_i$ and $\bmg{\lambda}_i$ are firm specific. The idiosyncratic error $\zeta_{it}$ follows the moving average process (\ref{eq_zeta}) truncated at lag $L_{MA}$, that is, $\psi_j = 0$ for $j > L_{MA}$, as described in Section \ref{sec2}.

\citet{Blundell_Bond_2000} instead assume that $\omega_{it} = \kappa_i + \zeta_{it}$, that is, $f_{obs,t} = 1$ and $m_{est} = 0$, and that the idiosyncratic error follows an AR(1) process, $\zeta_{it} = \rho \zeta_{i,t-1} + e_{it}$. Substituting this into (\ref{eq_CD_v2}) gives the autoregressive distributed lag model ARDL$(1,1,1)$,
\begin{eqnarray}
y_{it} = \rho y_{i,t-1} + \pi_{L0} l_{it} + \pi_{L1} l_{i,t-1} + \pi_{K0} k_{it} + \pi_{K1} k_{i,t-1} + \eta_i^{*} + \gamma_t^{*} + e_{it}, \label{eq_ARDL}
\end{eqnarray}
where $\eta_i^{*}$ and $\gamma_t^{*}$ are individual and time effects. The coefficients satisfy the common factor restrictions $\pi_{L1} = -\rho \pi_{L0}$ and $\pi_{K1} = -\rho \pi_{K0}$, with $\beta_L = \pi_{L0}$ and $\beta_K = \pi_{K0}$. \citet{Blundell_Bond_2000} estimate (\ref{eq_ARDL}) by the first-differenced (DIF) and system (SYS) GMM estimators. They then impose the common factor restrictions by minimum distance and test them. Our approach does not require this transformation, but we also estimate (\ref{eq_ARDL}) with the proposed estimator for comparison. In this estimation, $e_{it}$ is allowed to follow an MA(1) process, in line with the instruments dated $t-3$ and earlier used by \citet{Blundell_Bond_2000}.

We use the same balanced panel as \citet{Blundell_Bond_2000}, which consists of $N=509$ US manufacturing companies observed over $T=8$ years, 1982--89.

\subsection{Specification} \label{sec_emp_spec}

The inputs $l_{it}$ and $k_{it}$ are treated as endogenous. Let $p_t$ be the relative price of energy, measured by the logarithm of the ratio of the producer price index for fuels and related products and power (PPIENG) to the GDP deflator. We set the order of the moving average process to $L_{MA}=5$ and take
\begin{eqnarray}
\bm{f}_{obs,t} = \left( 1,\ t/T,\ (t/T)^2,\ p_t \right)', \qquad (t=1,...,T), \qquad m_{obs}=4, \qquad m_{est}=0,
\label{eq_Fobs_v2}
\end{eqnarray}
which are selected by BIC and HQIC among the candidate specifications of the common factors and the lag order. The first element of $\bm{f}_{obs,t}$ carries the firm effect, so that the specification nests the usual fixed effects model while allowing the responses to the trend and to the relative price of energy to be heterogeneous across firms. In Table \ref{tbl_emp_v2}, $\bm{F}_4$ denotes the $T \times 4$ matrix whose $t$th row is $\bm{f}_{obs,t}'$, and $\bm{F}_5$ denotes $\bm{F}_4$ augmented with a column of $p_{t-1}$. The latter is used in the ARDL form, because applying the same transformation to (\ref{eq_omega_v2}) gives $\bmg{\kappa}_i' ( \bm{f}_{obs,t} - \rho \bm{f}_{obs,t-1} )$ in place of $\eta_i^{*}$ in (\ref{eq_ARDL}), and the only new component of $\bm{f}_{obs,t-1}$ is $p_{t-1}$.  

\subsection{Results}

Table \ref{tbl_emp_v2} reports the estimates. Columns (1)--(3) are static benchmarks that include time effects but do not account for the endogeneity of the inputs. Column (1) is the pooled OLS estimator, and columns (2) and (3) are fixed effects (FE) estimators that remove $\bmg{\kappa}_i' \bm{f}_{obs,t}$ by applying $\bm{M}_{F} = \bm{I}_T - \bm{F}_{obs}(\bm{F}_{obs}'\bm{F}_{obs})^{-1}\bm{F}_{obs}'$ to the observations of each firm, with $\bm{F}_{obs} = \bmg{\iota}_T$ and $\bm{F}_{obs} = \bm{F}_4$, respectively. Column (4) is the proposed estimator of the static model. Columns (5)--(7) are estimates of the ARDL model (\ref{eq_ARDL}) by the proposed estimator and by the first-differenced and system GMM estimators, where $\beta_L$, $\beta_K$ and $\rho$ are recovered by minimum distance under the common factor restrictions.\footnote{In the table, the CRS test is the Wald test of the null hypothesis of constant returns to scale, $\beta_L + \beta_K = 1$, and its statistic is asymptotically $\chi_1^2$. The COMFAC test is the test of the common factor restrictions $\pi_{L1} = -\rho \pi_{L0}$ and $\pi_{K1} = -\rho \pi_{K0}$ in (\ref{eq_ARDL}). As in \citet{Blundell_Bond_2000}, it is the minimum distance test, and its statistic is asymptotically $\chi_2^2$.}

The static benchmarks show the well-known downward bias of the FE estimates of the capital coefficient. The estimate of $\beta_K$ falls from $0.432$ in column (1) to $0.233$ and $0.141$ in columns (2) and (3), and constant returns to scale are rejected by both FE estimators. The proposed estimator in column (4) gives $\widehat{\beta}_L = 0.536$ $(0.117)$ and $\widehat{\beta}_K = 0.396$ $(0.138)$, and constant returns to scale are not rejected ($p=0.443$). The goodness-of-fit test of Section \ref{sec_GoF} in the appendix does not reject the model ($p=0.501$), and the RMSEA, GFI and AGFI indicate a good fit.\footnote{The RMSEA (root mean square error of approximation), GFI (goodness of fit index) and AGFI (adjusted goodness of fit index) are measures of fit that are widely used in covariance structure analysis. They summarize the discrepancy between the sample covariance matrix and the estimated model-implied covariance matrix, and the AGFI adjusts the GFI for the number of parameters. A value close to zero for the RMSEA and values close to one for the GFI and AGFI indicate a good fit.} These estimates are close to the system GMM estimates in column (7), $\widehat{\beta}_L = 0.479$ and $\widehat{\beta}_K = 0.492$, which \citet{Blundell_Bond_2000} regard as their preferred results. The static specification thus gives results close to the system GMM estimates without transforming the model into a dynamic form and without assuming an autoregressive error. The first-differenced GMM estimates in column (6), by contrast, give a small capital coefficient and reject constant returns to scale.

The estimates of the ARDL model by the proposed estimator in column (5) are much less informative. The standard errors of $\widehat{\beta}_L$ and $\widehat{\beta}_K$ are more than twice those of column (4), neither elasticity is significant at the 5$\%$ level, and the 95$\%$ confidence interval for $\rho$, $[0.21, 1.23]$, is wide and contains a unit root. Moreover, the COMFAC test is conditional on the ARDL$(1,1,1)$ representation, so that not rejecting the common factor restrictions in columns (5)--(7) does not establish that the error is AR(1). The static specification avoids this issue, because the moving average error in (\ref{eq_omega_v2}) does not impose an autoregressive structure on the error.

\section{Conclusion} \label{sec7}
This paper develops a unified framework for identification and estimation in short panel data models that allow for endogenous regressors, dynamics and interactive fixed effects. Even in such settings, the structural parameters can be locally identified using only second-moment information on the dependent and explanatory variables, without requiring the researcher to select or construct instruments.

Our approach models the error term rather than eliminating it. It exploits the same information that underlies IV and GMM estimators, namely that the regressors are uncorrelated with future innovations, together with the covariance structure of the error term implied by the model, and uses all of this information jointly (see Section \ref{sec_IVGMM} in the appendix). Unlike conventional IV and GMM estimators, however, it does not require the researcher to select instruments.

Building on the identification results, we propose a quasi-maximum likelihood estimator and establish its asymptotic properties. The framework accommodates a wide class of models without requiring customized estimation strategies for different model specifications. Monte Carlo simulations show that the proposed estimator performs well in finite samples. Its bias is negligible in most cases considered, and its RMSE is smaller than those of the GMM estimators. In an application to a production function estimated with the same data set as \citet{Blundell_Bond_2000}, the proposed estimator applied to the static model with a serially correlated error gives estimates close to their system GMM estimates without transforming the model into a dynamic form.

\section*{Statement on the use of AI tools}
In preparing this paper, the authors used Claude (Anthropic), a generative AI tool, to assist with coding the Monte Carlo simulations, checking the proofs and proofreading the text. The authors checked all the output of the tool and take full responsibility for the content of the paper.

\

\renewcommand{\baselinestretch}{0.9}  %

\renewcommand{\baselinestretch}{1.0}  %

\begin{table}[htbp]
  \centering
  \caption{Simulation results for a dynamic model with an endogenous regressor ($T=7$)}
\scriptsize
    \begin{tabular}{cccccccccccc}
    \multicolumn{12}{c}{ } \bigstrut[b]\\
    \hline
     & \multicolumn{3}{c}{$\alpha$} &       & \multicolumn{3}{c}{$\beta$} &       & \multicolumn{3}{c}{$\gamma$} \bigstrut\\
\cline{2-4}\cline{6-8}\cline{10-12}          & ML  & GMM1a  & GMM2a  &       & ML  & GMM1a  & GMM2a  &       & ML  & GMM1a  & GMM2a \bigstrut\\
    \hline
          &       &       &       &       &       &       &       &       &       &       &  \bigstrut[t]\\
    \multicolumn{12}{c}{$(\alpha, \beta, \gamma)=(0.2, 0.8, 0.8), \ m_{est}=1$} \bigstrut[b]\\
    \hline
          & \multicolumn{11}{c}{$N=200$} \bigstrut\\
    \hline
    Mean  & 0.195  & 0.174  & 0.178  &       & 0.807  & 0.836  & 0.829  &       & 0.804  & 0.824  & 0.822  \bigstrut[t]\\
    SD    & 0.051  & 0.071  & 0.063  &       & 0.077  & 0.096  & 0.083  &       & 0.060  & 0.083  & 0.071  \\
    RMSE  & 0.051  & 0.076  & 0.067  &       & 0.078  & 0.103  & 0.087  &       & 0.060  & 0.086  & 0.074  \\
    Size  & 11.5  & 9.7   & 23.3  &       & 12.5  & 9.4   & 21.6  &       & 11.0  & 8.9   & 21.6  \\
    Size(B) & 3.8   & $-$   & $-$   &       & 3.8   & $-$   & $-$   &       & 4.5   & $-$   & $-$ \bigstrut[b]\\
    \hline
          & \multicolumn{11}{c}{$N=500$} \bigstrut\\
    \hline
    Mean  & 0.199  & 0.187  & 0.190  &       & 0.802  & 0.817  & 0.812  &       & 0.801  & 0.812  & 0.809  \bigstrut[t]\\
    SD    & 0.030  & 0.050  & 0.040  &       & 0.046  & 0.066  & 0.052  &       & 0.037  & 0.057  & 0.045  \\
    RMSE  & 0.031  & 0.052  & 0.041  &       & 0.046  & 0.068  & 0.054  &       & 0.037  & 0.058  & 0.045  \\
    Size  & 7.1   & 7.2   & 12.6  &       & 8.0   & 6.8   & 11.8  &       & 7.0   & 7.0   & 11.5  \\
    Size(B) & 4.0   & $-$   & $-$   &       & 4.0   & $-$   & $-$   &       & 4.1   & $-$   & $-$ \bigstrut[b]\\
    \hline
          & \multicolumn{11}{c}{$N=1000$} \bigstrut\\
    \hline
    Mean  & 0.198  & 0.193  & 0.194  &       & 0.802  & 0.809  & 0.808  &       & 0.802  & 0.807  & 0.806  \bigstrut[t]\\
    SD    & 0.022  & 0.037  & 0.029  &       & 0.032  & 0.049  & 0.038  &       & 0.027  & 0.042  & 0.032  \\
    RMSE  & 0.022  & 0.038  & 0.030  &       & 0.033  & 0.050  & 0.039  &       & 0.027  & 0.043  & 0.033  \\
    Size  & 6.2   & 7.0   & 9.7   &       & 6.5   & 6.6   & 9.3   &       & 6.7   & 7.1   & 9.1  \bigstrut[b]\\
    \hline
          &       &       &       &       &       &       &       &       &       &       &  \bigstrut[t]\\
    \multicolumn{12}{c}{$(\alpha, \beta, \gamma)=(0.2, 0.8, 0.8), \ m_{est}=2$} \bigstrut[b]\\
    \hline
          & \multicolumn{11}{c}{$N=200$} \bigstrut\\
    \hline
    Mean  & 0.200  & 0.196  & 0.188  &       & 0.799  & 0.802  & 0.812  &       & 0.800  & 0.809  & 0.816  \bigstrut[t]\\
    SD    & 0.058  & 0.107  & 0.110  &       & 0.089  & 0.139  & 0.139  &       & 0.067  & 0.118  & 0.119  \\
    RMSE  & 0.058  & 0.107  & 0.111  &       & 0.089  & 0.139  & 0.140  &       & 0.067  & 0.118  & 0.120  \\
    Size  & 11.8  & 5.2   & 17.5  &       & 11.9  & 5.1   & 16.2  &       & 11.7  & 6.0   & 17.6  \\
    Size(B) & 4.2   & $-$   & $-$   &       & 3.4   & $-$   & $-$   &       & 4.5   & $-$   & $-$ \bigstrut[b]\\
    \hline
          & \multicolumn{11}{c}{$N=500$} \bigstrut\\
    \hline
    Mean  & 0.198  & 0.197  & 0.191  &       & 0.802  & 0.803  & 0.809  &       & 0.802  & 0.806  & 0.810  \bigstrut[t]\\
    SD    & 0.034  & 0.074  & 0.074  &       & 0.052  & 0.096  & 0.092  &       & 0.041  & 0.080  & 0.078  \\
    RMSE  & 0.034  & 0.074  & 0.074  &       & 0.052  & 0.096  & 0.093  &       & 0.041  & 0.080  & 0.079  \\
    Size  & 7.2   & 3.8   & 10.5  &       & 7.4   & 3.4   & 9.6   &       & 7.7   & 4.3   & 11.0  \\
    Size(B) & 4.5   & $-$   & $-$   &       & 4.3   & $-$   & $-$   &       & 5.5   & $-$   & $-$ \bigstrut[b]\\
    \hline
          & \multicolumn{11}{c}{$N=1000$} \bigstrut\\
    \hline
    Mean  & 0.200  & 0.198  & 0.196  &       & 0.800  & 0.802  & 0.804  &       & 0.801  & 0.804  & 0.805  \bigstrut[t]\\
    SD    & 0.025  & 0.060  & 0.058  &       & 0.037  & 0.078  & 0.073  &       & 0.030  & 0.065  & 0.061  \\
    RMSE  & 0.025  & 0.060  & 0.058  &       & 0.037  & 0.078  & 0.073  &       & 0.030  & 0.065  & 0.061  \\
    Size  & 5.8   & 5.4   & 9.5   &       & 6.2   & 5.1   & 8.9   &       & 5.8   & 5.8   & 8.8  \bigstrut[b]\\
    \hline
    \end{tabular}%
  \label{tbl_dynamic_est1}%
\end{table}%

\begin{table}[htbp]
  \centering
\vspace{-10mm}
{Table \ref{tbl_dynamic_est1} (cont.) Simulation results for a dynamic model with an endogenous regressor ($T=7$) }

\scriptsize
    \begin{tabular}{cccccccccccc}
    \multicolumn{12}{c}{ } \bigstrut[b]\\
    \hline
     & \multicolumn{3}{c}{$\alpha$} &       & \multicolumn{3}{c}{$\beta$} &       & \multicolumn{3}{c}{$\gamma$} \bigstrut\\
\cline{2-4}\cline{6-8}\cline{10-12}          & ML    & GMM1a  & GMM2a  &       & ML    & GMM1a  & GMM2a  &       & ML    & GMM1a  & GMM2a \bigstrut\\
    \hline
          &       &       &       &       &       &       &       &       &       &       &  \bigstrut[t]\\
    \multicolumn{12}{c}{$(\alpha, \beta, \gamma)=(0.8, 0.2, 0.2), \ m_{est}=1$} \bigstrut[b]\\
    \hline
          & \multicolumn{11}{c}{$N=200$} \bigstrut\\
    \hline
    Mean  & 0.795  & 0.764  & 0.773  &       & 0.203  & 0.233  & 0.221  &       & 0.206  & 0.235  & 0.226  \bigstrut[t]\\
    SD    & 0.034  & 0.038  & 0.038  &       & 0.042  & 0.042  & 0.038  &       & 0.043  & 0.052  & 0.049  \\
    RMSE  & 0.034  & 0.053  & 0.046  &       & 0.042  & 0.053  & 0.044  &       & 0.043  & 0.063  & 0.055  \\
    Size  & 10.6  & 22.4  & 32.5  &       & 10.3  & 17.5  & 24.6  &       & 9.5   & 14.7  & 24.5  \\
    Size(B) & 3.7   & $-$   & $-$   &       & 3.8   & $-$   & $-$   &       & 5.6   & $-$   & $-$ \bigstrut[b]\\
    \hline
          & \multicolumn{11}{c}{$N=500$} \bigstrut\\
    \hline
    Mean  & 0.798  & 0.785  & 0.790  &       & 0.202  & 0.215  & 0.208  &       & 0.203  & 0.214  & 0.209  \bigstrut[t]\\
    SD    & 0.020  & 0.026  & 0.024  &       & 0.024  & 0.028  & 0.024  &       & 0.026  & 0.035  & 0.030  \\
    RMSE  & 0.020  & 0.030  & 0.026  &       & 0.024  & 0.032  & 0.025  &       & 0.026  & 0.038  & 0.032  \\
    Size  & 7.4   & 11.7  & 16.0  &       & 6.2   & 9.8   & 12.8  &       & 6.3   & 8.7   & 12.8  \\
    Size(B) & 4.2   & $-$   & $-$   &       & 3.5   & $-$   & $-$   &       & 4.5   & $-$   & $-$ \bigstrut[b]\\
    \hline
          & \multicolumn{11}{c}{$N=1000$} \bigstrut\\
    \hline
    Mean  & 0.799  & 0.792  & 0.795  &       & 0.201  & 0.208  & 0.204  &       & 0.201  & 0.209  & 0.205  \bigstrut[t]\\
    SD    & 0.013  & 0.019  & 0.017  &       & 0.017  & 0.021  & 0.018  &       & 0.018  & 0.026  & 0.022  \\
    RMSE  & 0.013  & 0.021  & 0.018  &       & 0.017  & 0.023  & 0.018  &       & 0.018  & 0.027  & 0.022  \\
    Size  & 5.2   & 8.5   & 10.7  &       & 6.5   & 8.3   & 9.5   &       & 5.1   & 7.1   & 9.6  \bigstrut[b]\\
    \hline
          &       &       &       &       &       &       &       &       &       &       &  \bigstrut[t]\\
    \multicolumn{12}{c}{$(\alpha, \beta, \gamma)=(0.8, 0.2, 0.2), \ m_{est}=2$} \bigstrut[b]\\
    \hline
          & \multicolumn{11}{c}{$N=200$} \bigstrut\\
    \hline
    Mean  & 0.796  & 0.708  & 0.715  &       & 0.201  & 0.257  & 0.248  &       & 0.204  & 0.298  & 0.290  \bigstrut[t]\\
    SD    & 0.042  & 0.079  & 0.085  &       & 0.054  & 0.062  & 0.063  &       & 0.052  & 0.108  & 0.224  \\
    RMSE  & 0.043  & 0.122  & 0.121  &       & 0.054  & 0.084  & 0.080  &       & 0.052  & 0.145  & 0.242  \\
    Size  & 15.3  & 36.8  & 47.6  &       & 14.4  & 21.7  & 31.1  &       & 11.8  & 19.2  & 32.7  \\
    Size(B) & 5.2   & $-$   & $-$   &       & 3.8   & $-$   & $-$   &       & 5.6   & $-$   & $-$ \bigstrut[b]\\
    \hline
          & \multicolumn{11}{c}{$N=500$} \bigstrut\\
    \hline
    Mean  & 0.799  & 0.745  & 0.750  &       & 0.201  & 0.240  & 0.234  &       & 0.201  & 0.263  & 0.259  \bigstrut[t]\\
    SD    & 0.022  & 0.050  & 0.050  &       & 0.029  & 0.040  & 0.037  &       & 0.029  & 0.061  & 0.064  \\
    RMSE  & 0.022  & 0.075  & 0.071  &       & 0.029  & 0.057  & 0.050  &       & 0.029  & 0.088  & 0.087  \\
    Size  & 8.5   & 25.3  & 33.9  &       & 8.4   & 22.9  & 27.2  &       & 7.7   & 20.7  & 29.8  \\
    Size(B) & 4.2   & $-$   & $-$   &       & 4.7   & $-$   & $-$   &       & 4.6   & $-$   & $-$ \bigstrut[b]\\
    \hline
          & \multicolumn{11}{c}{$N=1000$} \bigstrut\\
    \hline
    Mean  & 0.799  & 0.768  & 0.771  &       & 0.201  & 0.226  & 0.222  &       & 0.201  & 0.239  & 0.237  \bigstrut[t]\\
    SD    & 0.015  & 0.034  & 0.033  &       & 0.019  & 0.029  & 0.027  &       & 0.020  & 0.042  & 0.041  \\
    RMSE  & 0.015  & 0.047  & 0.044  &       & 0.019  & 0.039  & 0.035  &       & 0.020  & 0.057  & 0.055  \\
    Size  & 6.4   & 16.3  & 22.1  &       & 5.8   & 17.5  & 22.0  &       & 6.0   & 14.3  & 21.3  \bigstrut[b]\\
    \hline
    \end{tabular}%
\end{table}%

\begin{table}[htbp]
  \caption{Detailed simulation results of the ML estimator for a dynamic model with an endogenous regressor  ($T=7$, $N=500$, $m_{est}=1$, $(\alpha, \beta, \gamma)=(0.8, 0.2, 0.2)$)}
\scriptsize
\hspace{-15mm}
    \begin{tabular}{crrrrrrrcrrrrrc}
    \multicolumn{15}{c}{} \bigstrut[b]\\
    \hline
    Parameter & \multicolumn{1}{c}{ True} & \multicolumn{1}{c}{Mean} & \multicolumn{1}{c}{SD} & \multicolumn{1}{c}{RMSE} & \multicolumn{1}{c}{Size} & \multicolumn{1}{c}{Size(B)} &       & Parameter & \multicolumn{1}{c}{ True} & \multicolumn{1}{c}{Mean} & \multicolumn{1}{c}{SD} & \multicolumn{1}{c}{RMSE} & \multicolumn{1}{c}{Size} & Size(B) \bigstrut\\
\cline{1-7}\cline{9-15}    $\alpha$ & 0.80  & 0.798  & 0.020  & 0.020  & 7.4   & \multicolumn{1}{c}{4.2 } &       & $\Cov(x_{i1}, v_{i1})$ & 0.15  & 0.148  & 0.124  & 0.124  & 5.3   & 5.4  \bigstrut[t]\\
    $\beta$ & 0.20  & 0.202  & 0.024  & 0.024  & 6.2   & \multicolumn{1}{c}{3.5 } &       & $\Cov(x_{i2}, v_{i2})$ & 0.20  & 0.195  & 0.070  & 0.070  & 6.2   & 6.2  \\
    $\gamma$ & 0.20  & 0.203  & 0.026  & 0.026  & 6.3   & \multicolumn{1}{c}{4.5 } &       & $\Cov(x_{i3}, v_{i3})$ & 0.25  & 0.247  & 0.075  & 0.076  & 6.3   & 6.8  \\
    $\phi_1$ & 1.03  & 1.052  & 0.181  & 0.182  & 5.5   & \multicolumn{1}{c}{5.6 } &       & $\Cov(x_{i4}, v_{i4})$ & 0.30  & 0.294  & 0.117  & 0.117  & 6.0   & 6.4  \\
    $\phi_2$ & 0.18  & 0.195  & 0.157  & 0.157  & 6.3   & \multicolumn{1}{c}{6.0 } &       & $\Cov(x_{i5}, v_{i5})$ & 0.35  & 0.341  & 0.104  & 0.104  & 6.1   & 5.9  \\
    $\phi_3$ & -0.54  & -0.539  & 0.174  & 0.174  & 7.8   & \multicolumn{1}{c}{7.0 } &       & $\Cov(x_{i6}, v_{i6})$ & 0.40  & 0.395  & 0.095  & 0.095  & 7.7   & 6.4  \\
    $\phi_4$ & -1.32  & -1.327  & 0.219  & 0.219  & 6.5   & \multicolumn{1}{c}{5.4 } &       & $\Cov(x_{i2}, v_{i1})$ & 0.12  & 0.118  & 0.126  & 0.126  & 6.1   & 5.7  \\
    $\phi_5$ & -0.60  & -0.602  & 0.141  & 0.141  & 6.6   & \multicolumn{1}{c}{6.0 } &       & $\Cov(x_{i3}, v_{i2})$ & 0.16  & 0.155  & 0.079  & 0.079  & 5.3   & 5.9  \\
    $\phi_6$ & 0.25  & 0.257  & 0.121  & 0.121  & 7.0   & \multicolumn{1}{c}{6.8 } &       & $\Cov(x_{i4}, v_{i3})$ & 0.20  & 0.196  & 0.092  & 0.092  & 5.4   & 6.9  \\
    $\Var(v_{i1})$ & 0.50  & 0.496  & 0.063  & 0.063  & 7.7   & \multicolumn{1}{c}{6.2 } &       & $\Cov(x_{i5}, v_{i4})$ & 0.24  & 0.226  & 0.166  & 0.167  & 5.9   & 6.6  \\
    $\Var(v_{i2})$ & 0.67  & 0.659  & 0.068  & 0.069  & 9.0   & \multicolumn{1}{c}{6.4 } &       & $\Cov(x_{i6}, v_{i5})$ & 0.28  & 0.269  & 0.127  & 0.127  & 6.8   & 6.3  \\
    $\Var(v_{i3})$ & 0.83  & 0.828  & 0.094  & 0.094  & 8.7   & \multicolumn{1}{c}{6.2 } &       & $\Cov(x_{i3}, v_{i1})$ & 0.10  & 0.091  & 0.128  & 0.128  & 6.2   & 6.1  \\
    $\Var(v_{i4})$ & 1.00  & 0.994  & 0.122  & 0.123  & 8.8   & \multicolumn{1}{c}{6.8 } &       & $\Cov(x_{i4}, v_{i2})$ & 0.13  & 0.124  & 0.085  & 0.085  & 4.4   & 5.9  \\
    $\Var(v_{i5})$ & 1.17  & 1.157  & 0.130  & 0.130  & 9.9   & \multicolumn{1}{c}{7.2 } &       & $\Cov(x_{i5}, v_{i3})$ & 0.16  & 0.154  & 0.110  & 0.110  & 6.9   & 7.7  \\
    $\Var(v_{i6})$ & 1.33  & 1.322  & 0.144  & 0.145  & 8.7   & \multicolumn{1}{c}{6.4 } &       & $\Cov(x_{i6}, v_{i4})$ & 0.19  & 0.175  & 0.197  & 0.197  & 5.8   & 7.1  \\
    $\Var(v_{i7})$ & 1.50  & 1.488  & 0.188  & 0.189  & 10.9  & \multicolumn{1}{c}{7.6 } &       & $\Cov(x_{i4}, v_{i1})$ & 0.08  & 0.074  & 0.136  & 0.136  & 6.2   & 7.6  \\
    $\Var(\lambda_i)$ & 0.41  & 0.413  & 0.107  & 0.108  & 6.9   & \multicolumn{1}{c}{4.7 } &       & $\Cov(x_{i5}, v_{i2})$ & 0.10  & 0.098  & 0.088  & 0.088  & 5.0   & 5.9  \\
    $\Cov(y_{i0}, \lambda_i)$ & 2.82  & 2.824  & 0.444  & 0.444  & 6.8   & \multicolumn{1}{c}{6.0 } &       & $\Cov(x_{i6}, v_{i3})$ & 0.13  & 0.121  & 0.120  & 0.121  & 5.6   & 6.9  \\
    $\Cov(x_{i1}, \lambda_i)$ & 0.63  & 0.625  & 0.138  & 0.138  & 6.2   & \multicolumn{1}{c}{4.8 } &       & $\Cov(x_{i5}, v_{i1})$ & 0.06  & 0.065  & 0.141  & 0.141  & 6.5   & 8.1  \\
    $\Cov(x_{i2}, \lambda_i)$ & 0.52  & 0.523  & 0.134  & 0.134  & 6.9   & \multicolumn{1}{c}{5.2 } &       & $\Cov(x_{i6}, v_{i2})$ & 0.08  & 0.080  & 0.090  & 0.090  & 4.7   & 6.4  \\
    $\Cov(x_{i3}, \lambda_i)$ & 0.35  & 0.353  & 0.123  & 0.123  & 6.3   & \multicolumn{1}{c}{6.2 } &       & $\Cov(x_{i6}, v_{i1})$ & 0.05  & 0.058  & 0.148  & 0.148  & 6.2   & 8.6  \\
    $\Cov(x_{i4}, \lambda_i)$ & 0.12  & 0.119  & 0.122  & 0.122  & 5.8   & \multicolumn{1}{c}{7.2 } &       & $\Cov(x_{i7}, \eps_{i1})$ & 0.21  & 0.205  & 0.116  & 0.116  & 4.2   & 6.3  \\
    $\Cov(x_{i5}, \lambda_i)$ & 0.02  & 0.017  & 0.136  & 0.136  & 5.9   & \multicolumn{1}{c}{7.5 } &       & $\Cov(x_{i7}, \eps_{i2})$ & 0.09  & 0.094  & 0.088  & 0.088  & 5.4   & 6.5  \\
    $\Cov(x_{i6}, \lambda_i)$ & 0.05  & 0.038  & 0.146  & 0.146  & 5.6   & \multicolumn{1}{c}{7.4 } &       & $\Cov(x_{i7}, \eps_{i3})$ & 0.01  & 0.014  & 0.108  & 0.108  & 5.0   & 7.3  \\
          &       &       &       &       &       &       &       & $\Cov(x_{i7}, \eps_{i4})$ & -0.06  & -0.061  & 0.152  & 0.152  & 4.8   & 6.8  \\
          &       &       &       &       &       &       &       & $\Cov(x_{i7}, \eps_{i5})$ & 0.13  & 0.125  & 0.121  & 0.121  & 5.9   & 7.0  \\
          &       &       &       &       &       &       &       & $\Cov(x_{i7}, \eps_{i6})$ & 0.36  & 0.355  & 0.114  & 0.114  & 7.0   & 7.2  \\
          &       &       &       &       &       &       &       & $\Cov(x_{i7}, \eps_{i7})$ & 0.61  & 0.599  & 0.167  & 0.167  & 6.4   & 6.0  \\
          &       &       &       &       &       &       &       & $\Cov(w_{i}, \lambda_i)$ & 0.11  & 0.105  & 0.065  & 0.065  & 4.9   & 6.7  \bigstrut[b]\\
    \hline
    \end{tabular}%
  \label{tbl_dynamic_detail1}%
\end{table}%

\bigskip

\begin{table}[htbp]
\vspace{-7mm}
  \centering
  \caption{Simulation results for the estimation of the number of factors in a dynamic model with an endogenous regressor ($T=7$)}
\scriptsize
    \begin{tabular}{cccccccccccc}
    \multicolumn{12}{c}{Frequency at which the correct $m_{est}^0$ is estimated (endogenous)} \bigstrut[b]\\
    \hline
          & \multicolumn{3}{c}{$m_{est}^0=0$} &       & \multicolumn{3}{c}{$m_{est}^0=1$} &       & \multicolumn{3}{c}{$m_{est}^0=2$} \bigstrut\\
\cline{2-4}\cline{6-8}\cline{10-12}    $N$   & AIC   & BIC   & HQIC  &       & AIC   & BIC   & HQIC  &       & AIC   & BIC   & HQIC \bigstrut\\
    \hline
          & \multicolumn{11}{c}{$T=7, \   \alpha=0.2 $} \bigstrut\\
    \hline
    200   & 38.8  & 99.1  & 91.7  &       & 51.4  & 99.2  & 93.6  &       & 100.0  & 99.8  & 100.0  \bigstrut[t]\\
    500   & 38.5  & 99.6  & 95.3  &       & 49.0  & 99.9  & 95.1  &       & 100.0  & 100.0  & 100.0  \\
    1000  & 38.0  & 99.8  & 97.0  &       & 48.6  & 99.8  & 96.8  &       & 100.0  & 100.0  & 100.0  \bigstrut[b]\\
    \hline
          & \multicolumn{11}{c}{$T=7, \   \alpha=0.8 $} \bigstrut\\
    \hline
    200   & 33.0  & 98.5  & 86.5  &       & 50.1  & 61.3  & 86.8  &       & 88.6  & 4.9   & 44.3  \bigstrut[t]\\
    500   & 29.7  & 99.4  & 90.6  &       & 41.8  & 99.1  & 93.2  &       & 99.7  & 47.4  & 92.1  \\
    1000  & 28.5  & 99.7  & 92.9  &       & 39.5  & 99.8  & 94.5  &       & 100.0  & 94.6  & 99.9  \bigstrut[b]\\
    \hline
    \end{tabular}%
  \label{tbl_dynamic_IC1}%
\end{table}%

\begin{table}[htbp]
  \caption{Estimation results of Cobb--Douglas production function}
\footnotesize
\label{tbl_emp_v2}
    \begin{tabular}{p{8.91em}lllllll}
    \multicolumn{8}{c}{} \bigstrut[b]\\
    \hline
   \multicolumn{1}{c}{ } & \multicolumn{1}{c}{(1)} & \multicolumn{1}{c}{(2)} & \multicolumn{1}{c}{(3)} & \multicolumn{1}{c}{(4)} & \multicolumn{1}{c}{(5)} & \multicolumn{1}{c}{(6)} & \multicolumn{1}{c}{(7)} \bigstrut[t]\\
    \multicolumn{1}{c}{Estimator} & \multicolumn{1}{c}{OLS} & \multicolumn{1}{c}{FE} & \multicolumn{1}{c}{FE} & \multicolumn{1}{c}{ML} & \multicolumn{1}{c}{ML} & \multicolumn{1}{c}{DIF-GMM} & \multicolumn{1}{c}{SYS-GMM} \\
    \multicolumn{1}{c}{Model} & \multicolumn{1}{c}{Static } & \multicolumn{1}{c}{Static } & \multicolumn{1}{c}{Static } & \multicolumn{1}{c}{Static } & \multicolumn{1}{c}{ARDL} & \multicolumn{1}{c}{ARDL} & \multicolumn{1}{c}{ARDL} \\
    \multicolumn{1}{c}{$\bm{F}_{obs}$} & \multicolumn{1}{c}{$-$} & \multicolumn{1}{c}{$\bmg{\iota}_T$} & \multicolumn{1}{c}{$\bm{F}_4$} & \multicolumn{1}{c}{$\bm{F}_4$} & \multicolumn{1}{c}{$\bm{F}_5$} & \multicolumn{1}{c}{$\bmg{\iota}_T$} & \multicolumn{1}{c}{$\bmg{\iota}_T$} \bigstrut[b]\\
    \hline
    \multicolumn{1}{c}{$\beta_L$} & \multicolumn{1}{c}{0.558 } & \multicolumn{1}{c}{0.654 } & \multicolumn{1}{c}{0.400 } & \multicolumn{1}{c}{0.536} & \multicolumn{1}{c}{0.204} & \multicolumn{1}{c}{0.515 } & \multicolumn{1}{c}{0.479 } \bigstrut[t]\\
    \multicolumn{1}{c}{} & \multicolumn{1}{c}{(0.031)} & \multicolumn{1}{c}{(0.030)} & \multicolumn{1}{c}{(0.037)} & \multicolumn{1}{c}{(0.117)} & \multicolumn{1}{c}{(0.274)} & \multicolumn{1}{c}{(0.099)} & \multicolumn{1}{c}{(0.098)} \\
    \multicolumn{1}{c}{$\beta_K$} & \multicolumn{1}{c}{0.432 } & \multicolumn{1}{c}{0.233 } & \multicolumn{1}{c}{0.141 } & \multicolumn{1}{c}{0.396} & \multicolumn{1}{c}{0.594} & \multicolumn{1}{c}{0.225 } & \multicolumn{1}{c}{0.492 } \\
    \multicolumn{1}{c}{} & \multicolumn{1}{c}{(0.027)} & \multicolumn{1}{c}{(0.030)} & \multicolumn{1}{c}{(0.043)} & \multicolumn{1}{c}{(0.138)} & \multicolumn{1}{c}{(0.315)} & \multicolumn{1}{c}{(0.126)} & \multicolumn{1}{c}{(0.074)} \\
    \multicolumn{1}{c}{$\beta_L+\beta_K$} & \multicolumn{1}{c}{0.990 } & \multicolumn{1}{c}{0.887 } & \multicolumn{1}{c}{0.541 } & \multicolumn{1}{c}{0.932} & \multicolumn{1}{c}{0.798} & \multicolumn{1}{c}{0.740 } & \multicolumn{1}{c}{0.971 } \\
    \multicolumn{1}{c}{} & \multicolumn{1}{c}{(0.008)} & \multicolumn{1}{c}{(0.026)} & \multicolumn{1}{c}{(0.040)} & \multicolumn{1}{c}{(0.089)} & \multicolumn{1}{c}{(0.371)} & \multicolumn{1}{c}{$-$} & \multicolumn{1}{c}{$-$} \\
    \multicolumn{1}{c}{CRS test} & \multicolumn{1}{c}{[0.208]} & \multicolumn{1}{c}{[0.000]} & \multicolumn{1}{c}{[0.000]} & \multicolumn{1}{c}{[0.443]} & \multicolumn{1}{c}{[0.586]} & \multicolumn{1}{c}{[0.006]} & \multicolumn{1}{c}{[0.641]} \bigstrut[b]\\
    \hline
    \multicolumn{1}{c}{$\rho$} & \multicolumn{1}{c}{$-$} & \multicolumn{1}{c}{$-$} & \multicolumn{1}{c}{$-$} & \multicolumn{1}{c}{$-$} & \multicolumn{1}{c}{0.722} & \multicolumn{1}{c}{0.448 } & \multicolumn{1}{c}{0.565 } \bigstrut[t]\\
    \multicolumn{1}{c}{} & \multicolumn{1}{c}{$-$} & \multicolumn{1}{c}{$-$} & \multicolumn{1}{c}{$-$} & \multicolumn{1}{c}{$-$} & \multicolumn{1}{c}{(0.260)} & \multicolumn{1}{c}{(0.073)} & \multicolumn{1}{c}{(0.078)} \\
    \multicolumn{1}{c}{COMFAC test} & \multicolumn{1}{c}{$-$} & \multicolumn{1}{c}{$-$} & \multicolumn{1}{c}{$-$} & \multicolumn{1}{c}{$-$} & \multicolumn{1}{c}{[0.811]} & \multicolumn{1}{c}{[0.711]} & \multicolumn{1}{c}{[0.772]} \\
    \hline
    \multicolumn{1}{c}{Goodness-of-fit test} & \multicolumn{1}{c}{$-$} & \multicolumn{1}{c}{$-$} & \multicolumn{1}{c}{$-$} & \multicolumn{1}{c}{22.315} & \multicolumn{1}{c}{3.041} & \multicolumn{1}{c}{$-$} & \multicolumn{1}{c}{$-$} \\
    \multicolumn{1}{c}{d.f.} & \multicolumn{1}{c}{$-$} & \multicolumn{1}{c}{$-$} & \multicolumn{1}{c}{$-$} & \multicolumn{1}{c}{23} & \multicolumn{1}{c}{8} & \multicolumn{1}{c}{$-$} & \multicolumn{1}{c}{$-$} \\
    \multicolumn{1}{c}{p-value} & \multicolumn{1}{c}{$-$} & \multicolumn{1}{c}{$-$} & \multicolumn{1}{c}{$-$} & \multicolumn{1}{c}{[0.501]} & \multicolumn{1}{c}{[0.932]} & \multicolumn{1}{c}{$-$} & \multicolumn{1}{c}{$-$} \\
    \multicolumn{1}{c}{} &       &       &       &       &       &       &  \\
    \multicolumn{1}{c}{RMSEA} & \multicolumn{1}{c}{$-$} & \multicolumn{1}{c}{$-$} & \multicolumn{1}{c}{$-$} & \multicolumn{1}{c}{0.000 } & \multicolumn{1}{c}{0.000 } & \multicolumn{1}{c}{$-$} & \multicolumn{1}{c}{$-$} \\
    \multicolumn{1}{c}{GFI} & \multicolumn{1}{c}{$-$} & \multicolumn{1}{c}{$-$} & \multicolumn{1}{c}{$-$} & \multicolumn{1}{c}{0.994 } & \multicolumn{1}{c}{0.999 } & \multicolumn{1}{c}{$-$} & \multicolumn{1}{c}{$-$} \\
    \multicolumn{1}{c}{AGFI} & \multicolumn{1}{c}{$-$} & \multicolumn{1}{c}{$-$} & \multicolumn{1}{c}{$-$} & \multicolumn{1}{c}{0.921 } & \multicolumn{1}{c}{0.975 } & \multicolumn{1}{c}{$-$} & \multicolumn{1}{c}{$-$} \\
    \multicolumn{1}{c}{} &       &       &       &       &       &       &  \\
    \multicolumn{1}{c}{AIC} & \multicolumn{1}{c}{$-$} & \multicolumn{1}{c}{$-$} & \multicolumn{1}{c}{$-$} & \multicolumn{1}{c}{-29335.1} & \multicolumn{1}{c}{-29338.6 } & \multicolumn{1}{c}{$-$} & \multicolumn{1}{c}{$-$} \\
    \multicolumn{1}{c}{BIC} & \multicolumn{1}{c}{$-$} & \multicolumn{1}{c}{$-$} & \multicolumn{1}{c}{$-$} & \multicolumn{1}{c}{-28162.7} & \multicolumn{1}{c}{-28102.7 } & \multicolumn{1}{c}{$-$} & \multicolumn{1}{c}{$-$} \\
    \multicolumn{1}{c}{HQIC} & \multicolumn{1}{c}{$-$} & \multicolumn{1}{c}{$-$} & \multicolumn{1}{c}{$-$} & \multicolumn{1}{c}{-28870.3} & \multicolumn{1}{c}{-28848.6 } & \multicolumn{1}{c}{$-$} & \multicolumn{1}{c}{$-$} \bigstrut[b]\\
    \hline
    \multicolumn{8}{l}{} \bigstrut[t]\\
        \end{tabular} \\
{\footnotesize \NI Notes: $N=509$ US manufacturing companies, 1982--89. Standard errors in parentheses, clustered at the firm level in columns (1)--(3). $p$-values in brackets. Columns (1)--(3) include time effects. $\bmg{\iota}_T=(1,...,1)'$ and $\bm{F}_4$ is the $T \times 4$ matrix whose $t$th row is $\bm{f}_{obs,t}'$ in (\ref{eq_Fobs_v2}), and $\bm{F}_5$ adds a column of $p_{t-1}$ to it. Columns (5)--(7) are estimated in ARDL$(1,1,1)$ form, and the reported $\beta_L$, $\beta_K$ and $\rho$ are recovered from the ARDL coefficients by minimum distance under the common factor restrictions. In column (5), the error term $e_{it}$ follows an MA(1) process. COMFAC denotes the p-value of the test of those restrictions.  Columns (6) and (7) are taken from Table III of \citet{Blundell_Bond_2000} with instruments dated $t-3$ and earlier. The goodness-of-fit test of columns (4) and (5) is the statistic $J^{rob}$ corrected for non-normality (Section \ref{sec_GoF} in the appendix).}  \\

\end{table}%

\newpage

\clearpage

\renewcommand{\baselinestretch}{1.1}  %

\newpage
\appendix
\etocdepthtag.toc{mtappendix}

\setcounter{equation}{0}
\renewcommand{\theequation}{S.\arabic{equation}}

\setcounter{page}{1}
\renewcommand{\thepage}{S.\arabic{page}}

\setcounter{table}{0}
\renewcommand{\thetable}{S.\arabic{table}}
\renewcommand{\theHtable}{S.\arabic{table}}
\setcounter{figure}{0}
\renewcommand{\thefigure}{S.\arabic{figure}}
\renewcommand{\theHfigure}{S.\arabic{figure}}
\pagestyle{fancy}
\rhead{}
\renewcommand{\sectionmark}[1]{\markboth{}{\thesection\hskip 1em\relax #1}}
\markboth{}{}

\renewcommand{\arraystretch}{1.2}
\begin{center}
\begin{tabular}{c}

\textbf{\Large{Supplement to}} \\
\vspace{-3mm}  \\
\textbf{\Large{A Covariance Structure Approach to Identification}} \\ 
\textbf{\Large{and Estimation in Short Linear Panel Regressions with}} \\
\textbf{\Large{Dynamics, Endogeneity, and Interactive Fixed Effects}} 
\end{tabular}
\end{center}

\renewcommand{\arraystretch}{1.0}

\bigskip

\begin{center}
\begin{tabular}{cc}
Kazuhiko Hayakawa & Takashi Yamagata \\
Department of Economics, & DERS,  University of York \& \\
Hiroshima University & Tohoku University
\end{tabular}

\bigskip

December 2026

\end{center}

\bigskip

\etocsettagdepth{mtmain}{none}
\etocsettagdepth{mtappendix}{subsection}
\etocsettagdepth{mtproofs}{subsubsection}
\etocsettocstyle{\section*{\contentsname}}{}
\tableofcontents
\newpage

\bigskip
\bigskip
\bigskip

\paragraph{Notation}
In the appendix, we use the following notation.

\begin{itemize}
\setlength{\itemsep}{0.0cm}
\item For a symmetric $p \times p$ matrix $\bm{A}$, we define the duplication matrix $\mathbb{D}_{p}$ such that $\VEC \left[ \bm{A} \right] =\mathbb{D}_{p} \VECH \left[ \bm{A} \right]$ where we also have $\VECH \left[ \bm{A} \right] =\mathbb{D}_{p}^{+} \VEC \left[ \bm{A} \right]$ and $\mathbb{D}_{p}^{+} =\left( \mathbb{D}_{p}^{\prime }\mathbb{D}_{p}\right)^{-1}\mathbb{D}_{p}^{\prime }$.
\item For a $p \times q$ matrix $\bm{B}$, we define the commutation matrix  $\mathbb{K}_{p,q}$ such that $\VEC \left[ \bm{B}^{\prime } \right] =\mathbb{K}_{p,q}\VEC \left[ \bm{B} \right]$ and $\VEC \left[ \bm{B} \right] =\mathbb{K}_{q,p} \VEC \left[ \bm{B}^{\prime} \right]$ where $\mathbb{K}_{p,p}\mathbb{D}_{p} = \mathbb{D}_{p}$ and $\mathbb{K}_{p,q}^{\prime } = \mathbb{K}_{p,q}^{-1}=\mathbb{K}_{q,p}$ hold.
\item $\bm{i}_t$ is a $T \times 1$ vector whose $t$th element is one and zero otherwise.
\item For a symmetric $p \times p$ matrix $\bm{H}$ partitioned as
\begin{equation*}
\bm{H} = \left[ \begin{array}{cc} \bm{H}_{11} & \bm{H}_{12} \\ \bm{H}_{12}^{\prime } & \bm{H}_{22} \end{array} \right],
\end{equation*}
where $\bm{H}_{11}$ is a symmetric $p_{1} \times p_{1}$ matrix, $\bm{H}_{12}$ is $p_{1} \times p_{2}$, and $\bm{H}_{22}$ is a symmetric $p_{2} \times p_{2}$ matrix with $p=p_1+p_2$, we define the $\VECB$ operator by
\begin{equation*}
\VECB [ \bm{H} ] = ( \VECH [ \bm{H}_{11} ]', \VEC [ \bm{H}_{12} ]', \VECH [ \bm{H}_{22} ]' )'.
\end{equation*}
Since $\VECH [ \bm{H} ]$ and $\VECB [ \bm{H} ]$ consist of the same elements in different orders, they are related by
\begin{equation}
\VECH \left[ \bm{H} \right] =\mathbb{Q}_{p_{1},p_{2}} \VECB \left[ \bm{H} \right], \label{def_vecb}
\end{equation}
where $\mathbb{Q}_{p_{1},p_{2}}$ is a permutation matrix, and hence nonsingular, given by
\begin{equation}
\mathbb{Q}_{p_{1},p_{2}}=\mathbb{D}_{p}^{+}\left[ 
\begin{array}{cc}
\mathbb{K}_{p_{1},p} & \bm{0} \\ 
\bm{0} & \mathbb{K}_{p_{2},p}
\end{array}
\right] \left[ 
\begin{array}{ccc}
\mathbb{D}_{p_{1}} & \bm{0} & \bm{0} \\ 
\bm{0} & \bm{I}_{p_{1}p_{2}} & \bm{0} \\ 
\bm{0} & \mathbb{K}_{p_{1},p_{2}} & \bm{0} \\ 
\bm{0} & \bm{0} & \mathbb{D}_{p_{2}}
\end{array}
\right]. \label{defRR}
\end{equation}
The derivation of (\ref{defRR}) is given in Section \ref{apdxA}.

\end{itemize}

\renewcommand{\baselinestretch}{1.1}  %

\newpage

\newpage

\section{Related literature: model-by-model comparison}\label{app:related}

This section provides a detailed comparison between existing approaches and the method proposed in this paper, organized around four canonical panel regression models. This classification clarifies which features are accommodated by existing methods and how the proposed approach extends the literature from a user-oriented perspective.

The literature on panel linear regression models can be broadly classified along three dimensions, namely (i) whether the model is static or dynamic, (ii) whether the regressors are strictly exogenous, predetermined or endogenous, and (iii) whether unobserved heterogeneity enters additively or through interactive fixed effects. Most existing studies focus on only a subset of these features. Consequently, the choice of an estimation method in empirical practice depends crucially on which assumptions are imposed.

The approach proposed in this paper differs in scope and perspective. Rather than developing an estimator for a specific model under specific exogeneity assumptions, we propose a unified and fairly general framework that can accommodate dynamics, endogeneity and interactive fixed effects simultaneously. Identification is achieved by exploiting restrictions on second moments without selecting or constructing instruments, which allows the same estimation strategy to be applied across a broad class of short panel regression models. The detailed comparisons in this section clarify how this framework relates to, and extends, existing approaches. Throughout this section, $\zeta_{it}$ denotes the idiosyncratic error term, which follows the MA process (\ref{eq_zeta}) in our approach, and $\eps_{it} = \bm{f}_{obs,t}'\bmg{\kappa}_i + \bm{f}_{est,t}'\bmg{\lambda}_i + \zeta_{it}$ denotes the composite error term as in (\ref{eq2}).

\subsection{Model I: Static panel regression with additive fixed effects}

Consider the canonical static panel regression model with additive individual and time effects,
\begin{equation}
y_{it} = \mu_{t} + \bmg{\beta}' \bm{x}_{it} + \bmg{\gamma}' \bm{w}_i + \kappa_i + \zeta_{it},\qquad (i=1,\dots,N,\; t=1,\dots,T). \label{eq:model1}
\end{equation}

\paragraph{Existing approaches.}
The fixed effects (FE) and random effects (RE) estimators are the standard methods for this model \citep{Baltagi_2013, Hsiao_2014}. The FE estimator eliminates the individual effect $\kappa_i$ by the within transformation and is consistent under the assumption that $\bm{x}_{it}$ is strictly exogenous. The FE estimator allows arbitrary correlation between $\bm{x}_{it}$ and $\kappa_i$, but $\bmg{\gamma}$ cannot be estimated since all time-invariant regressors are removed by the within transformation. The RE estimator retains the time-invariant regressors $\bm{w}_i$ but requires the strong assumptions $\Cov(\bm{x}_{it},\kappa_i)=\bm{0}$ and $\Cov(\bm{w}_{i},\kappa_i)=\bm{0}$. When only some of the regressors are correlated with $\kappa_i$, the estimator of \citet{Hausman_Taylor_1981} estimates $\bmg{\gamma}$ by using the strictly exogenous regressors that are uncorrelated with $\kappa_i$ as instruments. The FE and RE estimators remain consistent under arbitrary serial correlation and heteroskedasticity of $\zeta_{it}$, and valid inference is based on robust standard errors.

When strict exogeneity fails, for example, when $\bm{x}_{it}$ is predetermined or endogenous, instrumental variables or GMM estimators are typically employed to restore consistency \citep[][Chap.~11]{Wooldridge_2010}. Such estimators, for example, the fixed effects instrumental variables (FEIV) estimator, rely on instruments and may suffer from weak or many instruments problems. Also, finding valid instruments is often challenging.

\paragraph{Relation to our approach.}
In contrast to the FE, RE and IV/GMM estimators, the CSA-based approach adopted in this paper does not rely on differencing, within transformations or instruments. Instead, identification is achieved by exploiting restrictions on the joint second moments of $(y_{it},\bm{x}_{it},\bm{w}_i)$. This allows time-invariant regressors to be included and permits regressor-by-regressor correlation patterns with the individual effects. To illustrate this, consider the static panel model with two time-varying regressors and one time-invariant regressor,
\begin{equation*}
y_{it} = \mu_{t} + \beta^{(1)} x_{it}^{(1)} + \beta^{(2)} x_{it}^{(2)} + \gamma w_i + \kappa_i + \zeta_{it}.
\end{equation*}
Suppose that both $x_{it}^{(1)}$ and $x_{it}^{(2)}$ are strictly exogenous with $\Cov(x_{it}^{(1)}, \kappa_i) \neq 0$ and $\Cov(x_{it}^{(2)}, \kappa_i) = 0$. Since $x_{it}^{(1)}$ is correlated with $\kappa_i$, the RE estimator is inconsistent, and although the FE estimator is consistent, it cannot estimate $\gamma$. When $\Cov(w_i, \kappa_i) = 0$, $\gamma$ can be estimated by the estimator of \citet{Hausman_Taylor_1981}. When $\Cov(w_i, \kappa_i) \neq 0$, the estimator of \citet{Hausman_Taylor_1981} requires that $x_{it}^{(2)}$ be correlated with $w_i$ so that it can serve as an instrument for $w_i$. In our approach, Assumption \ref{assW}(ii) fails in this specification, so that $\gamma$ is not identified without zero restrictions on the covariances with $\kappa_i$ (Section \ref{sec_REM_W}). Examples of zero restrictions that remove the indeterminacy shown there are $\Cov(w_i, \kappa_i) = 0$ and, when $x_{it}^{(2)}$ is correlated with $w_i$, $\Cov(x_{it}^{(2)}, \kappa_i) = 0$, which is the restriction used by \citet{Hausman_Taylor_1981}. If $\kappa_i + \zeta_{it}$ is replaced with $\kappa_i f_{obs,t} + \zeta_{it}$ with a time-varying $f_{obs,t}$, then Assumption \ref{assW}(ii) is satisfied, and $\gamma$ can be identified in our approach even when $\Cov(w_i, \kappa_i) \neq 0$ under the conditions of Theorem \ref{thm3_GEN}. This specification using  $f_{obs,t}$ is not covered by the FE, RE and \citet{Hausman_Taylor_1981} estimators.

When $x_{it}^{(1)}$ is endogenous and $x_{it}^{(2)}$ is strictly exogenous, we need to use the FEIV estimator for consistent estimation. Thus, depending on the exogeneity of the regressors, we need to change the estimation method, for example, from FE to FEIV. In contrast to these conventional methods, our approach can specify for each regressor whether it is strictly exogenous, predetermined or endogenous, and it provides consistent estimates of $\beta^{(1)}$ and $\beta^{(2)}$, and of $\gamma$ when $f_{obs,t}$ is time varying as discussed above, without instrumental variables, which are often difficult to find and may cause weak and/or many instruments problems. Hence, our approach has advantages in implementation and flexibility.

Regarding serial correlation, we assume that $\zeta_{it}$ follows the MA process in (\ref{eq_zeta}). The FE and RE estimators with robust standard errors allow for arbitrary serial correlation. In contrast, the proposed estimator uses the MA structure, and it is not robust to other forms of serial correlation. A restriction on the serial correlation such as the MA structure is needed for identification when the regressors are predetermined or endogenous (Section \ref{sec_serial}). When the regressors are strictly exogenous, it is not needed. $\Var(\bmg{\eps}_i)$ can then be left unrestricted, and the resulting specification is not more restrictive than that of the FE estimator (Section \ref{sec_serial_exo}). At the same time, the MA specification is less restrictive than the commonly used AR(1) error term, because the MA coefficients are not required to decay exponentially (Section \ref{sec_serial_AR}).

\subsection{Model II: Dynamic panel regression with additive fixed effects}
Dynamic panel models extend Model I by including lagged dependent variables,
\begin{equation}
y_{it} = \mu_{t} + \alpha y_{i,t-1} + \bmg{\beta}' \bm{x}_{it} + \kappa_i + \zeta_{it}. \label{eq:model2}
\end{equation}

\paragraph{Existing approaches.}
Since $y_{i,t-1}$ is not strictly exogenous, the FE estimator is inconsistent in short panels \citep{Nickell_1981}. For consistent estimation, several estimators have been proposed in the literature. These include IV/GMM, ML, bias-corrected FE and minimum distance (MD) estimators.

IV/GMM estimators include those of \citet{Anderson_Hsiao_1981}, \citet{Arellano_Bond_1991}, \citet{Arellano_Bover_1995} and \citet{Blundell_Bond_1998}. Among them, the first-difference GMM estimator of \citet{Arellano_Bond_1991} and the system GMM estimator of \citet{Arellano_Bover_1995} and \citet{Blundell_Bond_1998} are the most widely used. Note that the consistency of the system GMM estimator relies on the mean-stationarity assumption of the initial conditions, which is restrictive in practice. These IV/GMM estimators can accommodate predetermined or endogenous regressors but require careful instrument selection. They may also suffer from the weak instruments problem caused by the underlying parameters, such as the autoregressive parameter or the variance ratio of the individual effect to the error \citep{Bun_Windmeijer_2010, Hayakawa_Qi_2020OBES}.

\paragraph{ML, bias-corrected FE and MD estimators.}
 ML estimators have been proposed by \citet{Hsiao_Pesaran_Tahmiscioglu_2002}, \citet{Moral-Benito_2013}, \citet{Hayakawa_Pesaran_2015JoE} and \citet{Dhaene_Jochmans_2016}. \citet*{Hsiao_Pesaran_Tahmiscioglu_2002} and \citet{Hayakawa_Pesaran_2015JoE} propose the ML estimator for the first-difference model with strictly exogenous regressors. \citet{Moral-Benito_2013} proposes the ML estimator for the level model with predetermined time-varying regressors and time-invariant regressors. \citet{Allison_Williams_Benito_2017} and \citet{Moral-Benito_Allison_Williams_2019} show that such ML estimators with predetermined regressors can be implemented in the SEM framework. \citet{Dhaene_Jochmans_2016} propose an adjusted profile likelihood estimator, which centers the profile score, for the level model with strictly exogenous regressors. \citet{Bai_2013} proposes a factor analytical method for dynamic panel models with individual effects, time effects and heteroskedastic errors, and shows that the estimator is consistent for fixed $T$ and has no asymptotic bias for large $T$. The exposition focuses on the AR(1) model without regressors, and extensions to predetermined and strictly exogenous regressors are also discussed. \citet{Bun_Carree_2005} and \citet{Breitung_Kripfganz_Hayakawa_2022EcoSta} propose estimators that correct for the bias of the FE estimator for the model with strictly exogenous regressors. \citet{Chamberlain_1982,Chamberlain_1984} develops the minimum distance approach in which the restrictions implied by a panel data model on the second moments of the observed variables are imposed in the estimation. Our approach is closely related to this approach in that it does not rely on instrumental variables.

\paragraph{Relation to our approach.}
The approach proposed in this paper differs from the IV/GMM and bias-corrected FE estimators in the following respects. Identification requires neither the selection of instruments nor bias corrections to existing estimators. It uses the same zero covariances between the regressors and future innovations as IV and GMM estimators, but through the covariance structure as a whole (Section \ref{sec_IVGMM}). Even in the presence of endogeneity, structural parameters can be locally identified using only second-moment information of dependent and explanatory variables.\footnote{In the first-difference and system GMM estimators, lagged variables are typically used as instruments, and external instruments are rarely used. In this sense, these GMM estimators also use only second-moment information of dependent and explanatory variables. However, when implementing the GMM estimators, it is necessary to select appropriate instruments. In contrast, although our CSA approach also uses information from second moments for estimation, it does not use instrumental variables, and thus no instrument selection is required. This is a key difference between GMM and our CSA approach.
} Compared with the ML estimators of \citet{Moral-Benito_2013}, \citet{Allison_Williams_Benito_2017} and \citet{Moral-Benito_Allison_Williams_2019}, which allow for predetermined regressors, our approach also allows for endogenous regressors that are contemporaneously correlated with the error term, MA-type serial correlation in $\zeta_{it}$ and interactive fixed effects. In addition, the initial condition $y_{i0}$ may be arbitrarily correlated with the individual effects (Assumption \ref{assINI-Y}), whereas the system GMM estimator relies on the mean-stationarity assumption.

\subsection{Model III: Static panel regression with interactive fixed effects}
More recent studies allow for interactive fixed effects of the form
\begin{eqnarray}
y_{it} &=& \mu_{t} + \bmg{\beta}' \bm{x}_{it} +  \eps_{it}, \label{eq:model3} \\
\eps_{it} &=& \bmg{\kappa}_i' \bm{f}_{obs,t} + \bmg{\lambda}_i' \bm{f}_{est,t} + \zeta_{it}. \notag
\end{eqnarray}

\paragraph{Existing approaches.}
\citet*{Ahn_Lee_Schmidt_2001} propose GMM estimators for the model (\ref{eq:model3}) with strictly exogenous regressors, $\mu_{t}=0$ and $\eps_{it} = \lambda_i f_{est,t} + \zeta_{it}$, where $\bmg{\zeta}_{i}=(\zeta_{i1},...,\zeta_{iT})'$ has zero mean and an unrestricted covariance matrix. \citet*{Ahn_Lee_Schmidt_2013} extend them to $\eps_{it} = \bmg{\lambda}_i' \bm{f}_{est,t} + \zeta_{it}$ with multiple factors and to weakly exogenous (predetermined) regressors. \citet*{Westerlund_Petrova_Norkute_2019} and \citet*{Brown_Schmidt_Wooldridge_2026} extend the common correlated effects (CCE) estimator of \citet{Pesaran_2006} to the short panel model (\ref{eq:model3}) under strict exogeneity of $\bm{x}_{it}$ and additional factor structure assumptions on the regressors. \citet{Higgins_2025} proposes a modification of the PC estimator of \citet{Bai_2009} that is consistent for fixed $T$ and large $N$ for the model (\ref{eq:model3}) with strictly exogenous regressors, $\mu_{t}=0$ and $\eps_{it} = \bmg{\lambda}_i' \bm{f}_{est,t} + \zeta_{it}$. \citet{Breitung_Hansen_2021} compare the GMM, PC and CCE estimators from a unified perspective.

Yet another approach, which is closely related to ours, is that of \citet{Bollen_Brand_2010}. They consider the model (\ref{eq:model3}) with strictly exogenous $\bm{x}_{it}$, an additional time-invariant regressor $\bm{w}_i$, $\mu_{t}=0$ and $\eps_{it} = {\lambda}_i {f}_{est,t} + \zeta_{it}$ ($m_{est}=1$), where $\zeta_{it}$ is serially uncorrelated. They demonstrate that such a model can be cast in a SEM framework and estimated by the ML estimator. However, the theoretical properties of the ML estimator are not discussed in \citet{Bollen_Brand_2010}.

\paragraph{Relation to our approach.}
In terms of model specification, our approach can include time-invariant regressors $\bm{w}_i$ and observed global factors $\bm{f}_{obs,t}$, as discussed in Sections \ref{sec2} and \ref{sec4}. To the best of our knowledge, a model that combines them with interactive fixed effects and endogenous regressors has not been studied in the literature. Regarding the serial correlation of the error term, our approach imposes a somewhat stronger assumption than the GMM estimators when the regressors are predetermined or endogenous, in that our error term follows an MA process. When the regressors are strictly exogenous, as assumed for the PC and CCE estimators, $\Var(\bmg{\eps}_i)$ can be left unrestricted (Section \ref{sec_serial_exo}). The CCE approach is more restrictive than our approach in that it assumes strict exogeneity and a particular factor structure on the regressors. Relative to \citet{Bollen_Brand_2010}, our specification allows for endogenous regressors, multiple observed and unobserved factors ($\bm{f}_{obs,t}$ and $\bm{f}_{est,t}$) and serially correlated errors. Allowing for endogenous regressors is not straightforward in this framework, because some of the parameters that determine the covariances between the regressors and the error term are not identified without the reparametrization discussed in Section \ref{sec3}. Note that, even in the presence of endogeneity, identification in our approach is achieved without relying on instrumental variables.

\subsection{Model IV: Dynamic panel regression with interactive fixed effects}
The most general of the four models combines dynamics and interactive fixed effects as follows:
\begin{eqnarray}
y_{it} &=& \mu_{t} + \alpha y_{i,t-1} + \bmg{\beta}' \bm{x}_{it} + \eps_{it}, \label{eq:model4} \\
\eps_{it} &=& \bmg{\kappa}_i' \bm{f}_{obs,t} + \bmg{\lambda}_i' \bm{f}_{est,t} + \zeta_{it}. \notag
\end{eqnarray}

\paragraph{Existing approaches.}
Several estimators have been proposed for this model. \citet*{Holtz-Eakin_Newey_Rosen_1988}, \citet{Hayakawa_2012JJSS}, \citet{Robertson_Sarafidis_2015} and \citet{Juodis_Sarafidis_2022} propose GMM estimators in which instrumental variables are used. \citet*{Holtz-Eakin_Newey_Rosen_1988} consider a VAR model with $\eps_{it} = {\lambda}_i {f}_{est,t} + \zeta_{it}$ ($m_{est}=1$). \citet{Hayakawa_2012JJSS}, \citet{Robertson_Sarafidis_2015} and \citet{Juodis_Sarafidis_2022} consider the model (\ref{eq:model4}) with $\mu_{t}=0$ and $\eps_{it} = \bmg{\lambda}_i' \bm{f}_{est,t} + \zeta_{it}$.

As alternatives to the GMM estimators, \citet{DeVos_Everaert_2021} propose the bias-corrected CCE estimator for the model (\ref{eq:model4}) with $\mu_{t}=0$ and $\eps_{it} = \kappa_i + \bmg{\lambda}_i' \bm{f}_{est,t} + \zeta_{it}$ ($f_{obs,t}=1$ and $m_{obs}=1$), and \citet*{Hayakawa_Pesaran_Smith_2023JAE} propose the transformed QML estimator for the model (\ref{eq:model4}) with $\eps_{it} = \kappa_i + \bmg{\lambda}_i' \bm{f}_{est,t} + \zeta_{it}$ ($f_{obs,t}=1$ and $m_{obs}=1$). Both papers consider the first-order dynamic panel data model with strictly exogenous regressors and assume that the regressors have a particular factor structure. \citet{Bollen_Brand_2010} consider the model (\ref{eq:model4}) with strictly exogenous $\bm{x}_{it}$, an additional time-invariant regressor $\bm{w}_i$, $\mu_{t}=0$ and $\eps_{it} = {\lambda}_i {f}_{est,t} + \zeta_{it}$ ($m_{est}=1$), and propose the ML estimator, which can be implemented within the SEM framework.

Other papers that study models related to (\ref{eq:model4}) are \citet{Bai_2024} and \citet{Bai_Mones_2025}. \citet{Bai_2024} considers the dynamic panel model with regressors and $\eps_{it} = \bmg{\lambda}_i' \bm{f}_{est,t} + \zeta_{it}$, where the factor component may be correlated with the regressors, and studies the quasi-FIML estimator for both fixed and large $T$. \citet{Bai_Mones_2025} investigate the global identification of the parameters from the first two moments in the AR(1) specification with $\eps_{it} = \bmg{\lambda}_i' \bm{f}_{est,t} + \zeta_{it}$ under the small-$T$ and large-$N$ framework.\footnote{It should be noted that the setup of \citet{Bai_Mones_2025} differs from that of this paper. In our setup, $\bm{f}_{est,t}$ is a nonrandom parameter and $\bmg{\lambda}_i$ is a random variable. In contrast, \citet{Bai_Mones_2025} allow $\bmg{\lambda}_i$ to be random or nonrandom, and they assume that $\bm{f}_{est,t}$ is a random variable. Thus, a direct comparison between \citet{Bai_Mones_2025} and this paper is not straightforward since the underlying assumptions are different.}

\paragraph{Relation to our approach.}
In terms of model specification, our approach is more general than the existing papers in several respects. It allows for higher-order lagged dependent variables, time-invariant regressors $\bm{w}_i$, observed global factors $\bm{f}_{obs,t}$ and MA-type serial correlation in $\zeta_{it}$ as in (\ref{eq_zeta}), as discussed in Sections \ref{sec4} and \ref{sec_GEN}. Moreover, even when $\bm{x}_{it}$ is endogenous, our approach does not rely on instrumental variables since identification is achieved through restrictions on the second moments of the dependent and explanatory variables.

\subsection{Summary}

Across the four canonical models, existing approaches typically accommodate only some of dynamics, endogeneity and interactive fixed effects, or accommodate them jointly only through instruments that have to be selected, and model-specific solutions have been proposed. The contribution of this paper is to provide a unified framework that accommodates all four models within a single estimation strategy and to demonstrate that local identification can be achieved from the second moments without selecting or constructing instruments.

\newpage

\section{Addressing the identification problem: zero restrictions} \label{sec_ZERO}
In Section \ref{sec3} in the main body, it is demonstrated that an identification problem occurs in $\bm{H}_{x \eps}(\bmg{\varphi}, \bmg{\sigma}_{x \eps})$, which is the model-implied covariance matrix corresponding to $\Cov(\bm{x}_i, \bmg{\eps}_i)$, and a simple solution is proposed. In this section, we consider another approach to address the identification problem, namely, imposing zero restrictions to reduce the number of parameters. We also extend the results to strictly exogenous and predetermined regressors. 

Let us consider the same model considered in Sections \ref{sec2} and \ref{sec3}, which is given by
\begin{eqnarray*}
\bm{y}_i &=& \bmg{\mu}^{0} + \beta^{0} \bm{x}_i + \bmg{\eps}_i, \\
\bmg{\eps}_i &=& \bm{F}^{0} \bmg{\eta}_i + \bmg{\Pi}^{0} \bm{v}_i.
\end{eqnarray*}
As in the main body, parameters carry the superscript $0$ where the data generating process or an assumption about it is stated, and appear without it as arguments of the model-implied matrices. In this section, instead of Assumption \ref{assX}, we make the following more general assumption.

\begin{assumptionXG}\label{assXG} \thmanchor  {\normalfont 
\begin{itemize}
\setlength{\itemsep}{0.0cm}
\item[(i)]   $\bm{x}_{i}$ has the following decomposition:
\begin{equation*}
\bm{x}_{i} = \bmg{\mu }_{x}^{0} +\bmg{\xi }_{x,i},
\end{equation*}
where $E\left( \bm{x}_{i} \right) =\bmg{\mu }_{x}^{0}$ and $\bmg{\xi }_{x,i}$ is a random vector that is independent over $i$ with $E(\bmg{\xi}_{x,i})=\bm{0}$ and finite fourth moments. We also let $\Var\left( \bm{x}_{i} \right) =E\left( \bmg{\xi }_{x,i}\bmg{\xi }_{x,i}^{\prime }\right) =\bmg{\Sigma }_{xx}^{0}$ where $\bmg{\Sigma }_{xx}^{0}$ is an unrestricted symmetric positive definite matrix.

\item[(ii)] The regressor $x_{it}$ is strictly exogenous, predetermined (weakly exogenous) or endogenous, defined as follows:
\begin{eqnarray*}
\text{Strictly exogenous:} \quad \Cov\left( {x}_{it},v_{is} \right) &=&{0} ,\text{ \ \ \ \ \ } (s,t=1,...,T) \notag \\
\text{Predetermined:} \hspace{10mm} \Cov\left( {x}_{it},v_{is} \right) &=& \left\{
\begin{tabular}{ccl}
${\sigma }_{x_{t}v_{s}}^{0}$ & $1 \le t-s \le T-r-1 $ \\
${0}$ & \text{otherwise}
\end{tabular}
\right. ,\notag \\
\text{Endogenous:} \hspace{14mm} \Cov\left( {x}_{it},v_{is} \right) &=& \left\{
\begin{tabular}{ccl}
${\sigma }_{x_{t}v_{s}}^{0}$ & $ 0 \le t-s \le T-r-1 $ &  \\
${0}$ & \text{otherwise}  &  \\ 
\end{tabular}
\right., \notag \\ 
\end{eqnarray*}
where the value of $r$ is chosen by the user with $0 \le r \le T-2$ for the predetermined case and $0 \le r \le T-1$ for the endogenous case. 

\item[(iii)]  The regressor ${x}_{it}$ is allowed to be correlated with $\bmg{\eta}_i$ such that $\Cov\left( {x}_{it},\bmg{\eta}_{i} \right) =\bmg{\sigma }_{x_t\eta}^{0\prime}$ where $\bmg{\sigma }_{x_t\eta}^{0\prime} = \left( \bmg{\sigma }_{x_t\kappa}^{0 \prime}, \bmg{\sigma }_{x_t\lambda}^{0 \prime} \right) = \left( \Cov \left( {x}_{it}, \bmg{\kappa}_{i} \right), \Cov\left( {x}_{it}, \bmg{\lambda}_{i} \right) \right)$.

\end{itemize}

}\end{assumptionXG}

\bigskip

Assumptions \ref{assXG}(i) and (iii) are identical to Assumptions \ref{assX}(i) and (iii). Assumption \ref{assXG}(ii) generalizes Assumption \ref{assX}(ii) to empirically relevant situations where the regressor is allowed to be either endogenous, predetermined or strictly exogenous. Furthermore, it is more flexible in that we can impose the zero restrictions $\Cov(x_{it},v_{is})=0$ for $t-s \ge T-r$, that is, on the $r$ subdiagonals of $\Cov(\bm{x}_i,\bm{v}_i)$ farthest from the main diagonal. Note that Assumption \ref{assX}(ii) in the main body corresponds to the case with an endogenous regressor and $r=0$.  

\bigskip

Note that Assumption \ref{assXG}(ii) can be expressed in matrix form as follows:
\begin{eqnarray}
 \Cov(\bm{x}_i, \bm{v}_i) = \bmg{\Sigma}_{xv}^{0} =
\begin{cases}
\bmg{\Sigma}_{xv}^{exo} & \text{Strictly exogenous} \\
\bmg{\Sigma}_{xv}^{pre1} & \text{Predetermined} \\
\bmg{\Sigma}_{xv}^{endo1} & \text{Endogenous} \\
\end{cases}
\end{eqnarray}
where the matrices on the right-hand side are evaluated at the true values $\sigma_{x_tv_s}^{0}$. They are displayed below for a generic value of $\sigma_{x_tv_s}$, which is the form in which they enter the model-implied covariance matrices:
\begin{eqnarray}
\underset{(T\times T)}{\bmg{\Sigma }_{x v}^{exo}} &=& \bm{0}_{T \times T}, \\
\underset{(T\times T)}{\bmg{\Sigma }_{x v}^{pre1}} &=&\left[ 
\begin{array}{ccccc:c}
 0 & 0 & \cdots & \cdots & 0 & 0 \\ \hdashline
{\sigma }_{x_{2}v_{1}} & {0} & \cdots & \cdots & 0 & {0} \\ 
\vdots & \ddots & \ddots & & \vdots  & 0 \\ 
{\sigma }_{x_{T-r}v_{1}} & \ddots & {\sigma }_{x_{T-r}v_{T-r-1}} & 0 & \vdots  & \vdots \\ 
\vdots & \ddots & \ddots & \ddots & \ddots  & \vdots \\ 
{0} & \cdots & {\sigma }_{x_{T}v_{r+1}} & \cdots & {\sigma }_{x_{T}v_{T-1}}  & 0
\end{array}
\right] = \left[
\begin{array}{c}
\bm{0} \\ \hdashline
\bmg{\sigma}_{x_2v}^{pre \prime} \\
\bmg{\sigma}_{x_3v}^{pre \prime} \\
\vdots \\
\bmg{\sigma}_{x_Tv}^{pre \prime} 
\end{array}
\right] \\
&=& \left[ 
\begin{array}{c:c}
\bm{0}_{1 \times (T-1) } & 0 \\ \hdashline
\underset{((T-1) \times (T-1))}{\bmg{\Sigma }_{x v,21}^{pre1}} & \bm{0}_{(T-1) \times 1}
\end{array}
\right], \notag \\
\underset{(T\times T)}{\bmg{\Sigma }_{x v}^{endo1}}&=&\left[ 
\begin{array}{cccccc}
{\sigma }_{x_{1}v_{1}} & {0} & \cdots & \cdots & \cdots & {0} \\ 
{\sigma }_{x_{2} v_{1}} & {\sigma }_{x_{2}v_{2}} & \cdots  & \cdots & \cdots & {0} \\ 
\vdots & \ddots & \ddots & & & \vdots \\ 
{\sigma }_{x_{T-r}v_{1}} & \ddots & \ddots & \ddots &  & \vdots \\ 
\vdots & \ddots & \ddots & \ddots & \ddots & {0} \\ 
{0} & \cdots & {\sigma }_{x_{T}v_{r+1}} & \cdots & \cdots & {\sigma }_{x_{T}v_{T}}
\end{array}
\right] = \left[
\begin{array}{c}
\bmg{\sigma}_{x_1v}^{endo \prime} \\
\bmg{\sigma}_{x_2v}^{endo \prime} \\
\vdots \\
\bmg{\sigma}_{x_Tv}^{endo \prime} 
\end{array}
\right].   
\end{eqnarray}

\

The following (\ref{eq_r3}) illustrates the case with an endogenous regressor with $r=0,1,2,3$ for $T=4$. Let $\bmg{\Sigma}_{xv}^{endo1}$ be a $4 \times 4$ matrix whose $(t,s)$th element is $\Cov(x_{it},v_{is})$ as above. The case with $r=0$ imposes no zero restriction in (\ref{eq_r3}) below. The case with $r=1$ imposes one zero restriction $\Cov(x_{i4},v_{i1})=\sigma_{x_4v_1}^{0}=0$ (pink square). The case with $r=2$ imposes zero restrictions on the two subdiagonals farthest from the main diagonal, that is, $\Cov(x_{i4},v_{i1})=0$ (pink square) and $\Cov(x_{i3},v_{i1})=\Cov(x_{i4},v_{i2})=0$ (blue circle). When $r=3$, zero restrictions are imposed on all three subdiagonals (pink square, blue circle and yellow pentagon). Hence, a larger value of $r$ imposes more zero restrictions. When $r=T-1=3$, which is the maximum value of $r$ for the endogenous case, $x_{it}$ and $v_{it}$ are only contemporaneously correlated and $x_{it}$ and $v_{is}$ are not intertemporally correlated.  Thus, $r$ is the number of subdiagonals, counted from the one farthest from the main diagonal, whose elements are restricted to zero.

Note that imposing zero restrictions may be reasonable when $T$ is moderately large, since $x_{it}$ and $v_{is}$ are likely to be only weakly correlated when $t-s$ is large. However, when $T$ is small, it may not be preferable to impose zero restrictions because $x_{it}$ and $v_{is}$ may be strongly correlated, and imposing zero restrictions could result in misspecification of the model. 

\begin{eqnarray}
\bmg{\Sigma }_{xv}^{endo1}= \left\{
\begin{array}{cccc}
&(r=0) & (r=1) & \\
 & \left[
\begin{array}{cccc}
{\sigma }_{x_{1}v_{1}} & {0} &  {0}  &  0  \\ 
{\sigma }_{x_{2}v_{1}} & {\sigma }_{x_{2}v_{2}} &  {0} & 0 \\ 
{\sigma }_{x_{3}v_{1}} & {\sigma }_{x_{3}v_{2}} &  {\sigma }_{x_{3}v_{3}} & 0 \\
{\sigma }_{x_{4}v_{1}} & {\sigma }_{x_{4}v_{2}} &  {\sigma }_{x_{4}v_{3}}  &  {\sigma }_{x_{4}v_{4}}
\end{array}
\right], & \left[
\begin{array}{cccc}
{\sigma }_{x_{1}v_{1}} & {0} &  {0}  &  0  \\ 
{\sigma }_{x_{2}v_{1}} & {\sigma }_{x_{2}v_{2}} &  {0} & 0 \\ 
{\sigma }_{x_{3}v_{1}} & {\sigma }_{x_{3}v_{2}} &  {\sigma }_{x_{3}v_{3}} & 0 \\
\tikz[baseline=(n.base)] \node[draw,rectangle,fill=pink, minimum size=0.6cm](n){0}; & {\sigma }_{x_{4}v_{2}} &  {\sigma }_{x_{4}v_{3}}  &  {\sigma }_{x_{4}v_{4}}
\end{array}
\right], \\
&  &  \mathop{\underbrace{ \  \ }_{ r=1 }} \hspace{38mm} \ & \\
&(r=2) & (r=3) &  \\
 & \left[
\begin{array}{cccc}
{\sigma }_{x_{1}v_{1}} & {0} &  {0}  &  0  \\ 
{\sigma }_{x_{2}v_{1}} & {\sigma }_{x_{2}v_{2}} &  {0} & 0 \\ 
 \tikz[baseline=(n.base)] \node[draw,circle,fill=cyan, minimum size=0.5cm](n){0};  & {\sigma }_{x_{3}v_{2}} &  {\sigma }_{x_{3}v_{3}} & 0 \\
\tikz[baseline=(n.base)] \node[draw,rectangle,fill=pink, minimum size=0.6cm](n){0}; &  \tikz[baseline=(n.base)] \node[draw,circle,fill=cyan, minimum size=0.5cm](n){0};   &  {\sigma }_{x_{4}v_{3}}  &  {\sigma }_{x_{4}v_{4}}
\end{array}
\right] & \left[
\begin{array}{cccc}
{\sigma }_{x_{1}v_{1}} & {0} &  {0}  &  0  \\ 
\tikz[baseline=(n.base)] \node[draw,regular polygon,regular polygon sides=5,fill=yellow, minimum size](n) {\footnotesize{0}}; & {\sigma }_{x_{2}v_{2}} &  {0} & 0 \\ 
\tikz[baseline=(n.base)] \node[draw,circle,fill=cyan, minimum size=0.6cm](n){0};   &  \tikz[baseline=(n.base)] \node[draw,regular polygon,regular polygon sides=5,fill=yellow, minimum size](n) {\footnotesize{0}};  &  {\sigma }_{x_{3}v_{3}} & 0 \\
\tikz[baseline=(n.base)] \node[draw,rectangle,fill=pink, minimum size=0.6cm](n){0}; &  \tikz[baseline=(n.base)] \node[draw,circle,fill=cyan, minimum size=0.5cm](n){0};  & \tikz[baseline=(n.base)] \node[draw,regular polygon,regular polygon sides=5,fill=yellow, minimum size](n) {\footnotesize{0}};  &  {\sigma }_{x_{4}v_{4}}
\end{array}
\right] \\
& \mathop{\underbrace{ \   \hspace{22mm} \ }_{ r=2 }} \hspace{25mm} \ &  \mathop{\underbrace{ \ \hspace{30mm} \ }_{ r=3 }} \hspace{12mm} \ &
\end{array} \label{eq_r3}
\right. .
\end{eqnarray}

\

Because the number of factors $m$ and the exogeneity assumption made in Assumption \ref{assXG} play an important role when investigating the identification of $\bmg{\sigma}_{x \eps}$ from $\bm{H}_{x \eps}(\bmg{\varphi}, \bmg{\sigma}_{x \eps})$, we consider the following five cases separately:
\begin{eqnarray}
\begin{array}{ll}
\text{Case {\bf Exo}:} & \text{$x_{it}$ is strictly exogenous with $m \ge 1$.} \\
\text{Case {\bf Pre-A}:} & 
\begin{array}{l}
\text{$x_{it}$ is predetermined with (i) $m = 1$ and $0 \le r \le T-2$} \\
  \text{or (ii) $m \ge 2$ and $m-1 \le r \le T-2$.}
\end{array}
 \\
\text{Case {\bf Pre-B}:} & \text{$x_{it}$ is predetermined with $m \ge 2$ and $0 \le r \le m-2$.} \\
\text{Case {\bf Endo-A}:} & \text{$x_{it}$ is endogenous with $m \ge 1$ and $m \le r \le T-1$.} \\
\text{Case {\bf Endo-B}:} & \text{$x_{it}$ is endogenous with $m \ge 1$ and $0 \le r \le m-1$.} \\
\end{array} \label{cases}
\end{eqnarray}

The cases Pre-A/Pre-B and Endo-A/Endo-B are determined in terms of $m$ and $r$. For a given $m$, Cases Pre-B and Endo-B have fewer zero restrictions, and hence more parameters, than Cases Pre-A and Endo-A. The boundaries between Cases Pre-A and Pre-B and between Cases Endo-A and Endo-B can be understood by counting unknowns in each row of $\Cov(\bm{x}_i,\bmg{\eps}_i)$. The $t$th row consists of the $T$ covariances $\Cov(x_{it},\eps_{is}), (s=1,...,T)$. Given $\bmg{\varphi}$, they depend on the $m$ covariances between $x_{it}$ and $\bmg{\eta}_i$ and on the nonzero covariances between $x_{it}$ and $\bm{v}_i$. The last row has the largest number of unknowns. When $x_{it}$ is endogenous, the last row contains $r$ zero restrictions, $\Cov(x_{iT},v_{is})=0$ for $s=1,...,r$, and hence $m+T-r$ unknowns. When $x_{it}$ is predetermined, $\Cov(x_{iT},v_{iT})=0$ also holds, so that the last row contains $r+1$ zero restrictions and $m+T-r-1$ unknowns. The unknowns can be determined from $T$ covariances only if their number does not exceed $T$, that is, only if the number of zero restrictions in the last row is at least the number of factors $m$. This gives $r \ge m$ in the endogenous case and $r \ge m-1$ in the predetermined case, which are exactly Cases Endo-A and Pre-A.

\

Let us consider the following  model-implied covariances corresponding to $\Cov(\bm{x}_i, \bmg{\eps}_i)$:
\begin{eqnarray}
\underset{(T \times T)}{\bm{H}_{x \eps }} \left( \bmg{\varphi}, \bmg{\sigma}_{x \eps} \right) =  
\begin{dcases}
\bm{H}_{x \eps }^{exo} \left( \bmg{\varphi}, \bmg{\sigma}_{x \eps}^{exo} \right) = \bmg{\Sigma}_{x \eta}\bm{F}'  & \\
\bm{H}_{x \eps }^{pre1} \left( \bmg{\varphi}, \bmg{\sigma}_{x \eps}^{pre1} \right) = \bmg{\Sigma}_{x \eta}\bm{F}' + \bmg{\Sigma}_{x v}^{pre1} \bmg{\Pi}' &  \\
\bm{H}_{x \eps }^{pre2} \left( \bmg{\varphi}, \bmg{\sigma}_{x \eps}^{pre2} \right) = \bmg{\Sigma}_{x \eta}^{pre2}\bm{F}' + \bmg{\Sigma}_{x v}^{pre2} \bmg{\Pi}' + \bmg{\Sigma}_{x \eps}^{pre2} &  \\
\bm{H}_{x \eps }^{endo1} \left( \bmg{\varphi}, \bmg{\sigma}_{x \eps}^{endo1} \right) = \bmg{\Sigma}_{x \eta}\bm{F}' + \bmg{\Sigma}_{xv}^{endo1} \bmg{\Pi}' &  \\
\bm{H}_{x \eps }^{endo2} \left( \bmg{\varphi}, \bmg{\sigma}_{x \eps}^{endo2} \right) = \bmg{\Sigma}_{x \eta}^{ endo2}\bm{F}' + \bmg{\Sigma}_{xv}^{endo2} \bmg{\Pi}'  + \bmg{\Sigma}_{x \eps}^{endo2} & 
\end{dcases},  \label{H_xepsK} 
\end{eqnarray}
where
\begin{eqnarray}
\underset{(T\times m)}{\bmg{\Sigma}_{x \eta}} &=& \left[
\begin{array}{c}
\bmg{\sigma}_{x_1 \eta}' \\
\vdots \\
\bmg{\sigma}_{x_T \eta}' 
\end{array}
\right], \notag \\
\underset{\left( T\times T\right) }{\bmg{\Sigma}_{x v}^{pre2}} &=&  \left[ 
\begin{array}{cccc:ccc}
0 & 0 & \cdots &  0 & 0 &  \cdots & 0 \\ \hdashline
\sigma_{x_{2} v_1} & 0 &  \cdots & 0 & 0 &  \cdots & 0 \\ 
\vdots & \ddots  & \ddots & \vdots & \vdots &   & \vdots \\ 
\vdots & \ddots  & \ddots & 0 & \vdots &  \vdots  & \vdots \\ 
\sigma_{x_{T-m+1} v_1} &   & \cdots & \sigma_{x_{T-m+1} v_{T-m}} & 0 &  \cdots  & 0 \\ \hdashline
0 & \cdots &  \cdots & 0 & 0 &  \cdots & 0 \\ 
\vdots &  &    & \vdots & \vdots & \ddots & \vdots \\ 
0 & \cdots &  \cdots & 0 & 0 &  \cdots & 0
\end{array}
\right]  = \left[
\begin{array}{c}
\bm{0} \\ \hdashline
\bmg{\sigma}_{x_2v}^{pre \prime} \\
\vdots \\
\bmg{\sigma}_{x_{T-m+1}v}^{pre \prime} \\ \hdashline
\bm{0} \\
\vdots \\
\bm{0} 
\end{array}
\right] \notag  \\
&=&  \left[ 
\begin{array}{c:c}
\bm{0}_{1 \times (T-m)} & \bm{0}_{1 \times m}  \\ \hdashline
\underset{((T-m) \times (T-m))}{\bmg{\Sigma }_{x v,21}^{pre2}} & \bm{0}_{(T-m) \times m }  \\ \hdashline
\bm{0}_{(m-1) \times (T-m)} & \bm{0}_{(m-1) \times m }
\end{array}
\right], \notag \\
 \underset{(T \times m)}{\bmg{\Sigma}_{x \eta}^{pre2}} &=& \left[ 
\begin{array}{c}
{\dot{\bmg{\Sigma}}_{x \eta}^{pre2}} \\ 
\bm{0}_{(m-1) \times m} 
\end{array}
\right], \qquad \qquad
 \underset{(T \times T)}{\bmg{\Sigma}_{x \eps}^{pre2}} = \left[ 
\begin{array}{c}
\bm{0}_{(T-m+1) \times T} \\
{\ddot{\bmg{\Sigma}}_{x \eps}^{pre2}} 
\end{array}
\right], \notag \\
\underset{((T-m+1) \times m)}{\dot{\bmg{\Sigma}}_{x \eta}^{pre2}} &=&  \left[
\begin{array}{c}
\bmg{\sigma}_{x_1\eta}' \\ 
\vdots \\
\bmg{\sigma}_{x_{T-m+1}\eta}' \\ 
\end{array}
\right], \qquad \underset{((m-1) \times T)}{\ddot{\bmg{\Sigma}}_{x \eps}^{pre2}} = \left[
\begin{array}{c}
\bmg{\vartheta}_{x_{T-m+2}\eps}' \\
\vdots \\
\bmg{\vartheta}_{x_{T}\eps}'
\end{array}
\right], \notag
\end{eqnarray}
\begin{eqnarray}
\underset{\left( T\times T\right) }{\bmg{\Sigma}_{x v}^{endo2}} &=& \left[ 
\begin{array}{cccc:ccc}
\sigma_{x_{1}v_1} & 0 &  \cdots & 0 & 0 & \cdots & 0 \\ 
\vdots & \ddots &  \ddots & \vdots & \vdots &  & \vdots \\ 
\vdots & \ddots &  \ddots & 0 & \vdots &  & \vdots \\ 
\sigma_{x_{T-m}v_1}  & \cdots & \cdots & \sigma_{x_{T-m} v_{T-m}} & 0 & \cdots & 0 \\ \hdashline
0 & \cdots & \cdots  & 0 & 0 & \cdots & 0 \\ 
\vdots &  &    &  \vdots &  \vdots &  & \vdots \\ 
0 & \cdots  & \cdots & 0 & 0 & \cdots & 0
\end{array}
\right]   = \left[
\begin{array}{c}
\bmg{\sigma}_{x_1v}^{endo \prime} \\
\bmg{\sigma}_{x_2v}^{endo \prime} \\
\vdots \\
\bmg{\sigma}_{x_{T-m}v}^{endo \prime} \\ \hdashline
\bm{0} \\
\vdots \\
\bm{0} 
\end{array}
\right] \notag \\
&=& \left[ 
\begin{array}{c:c}
\underset{((T-m) \times (T-m))}{\bmg{\Sigma}_{xv,11}^{endo2}} & \bm{0}_{\left( T-m\right) \times m} \\ \hdashline
\bm{0}_{m \times (T-m)} & \bm{0}_{m \times m}
\end{array}
\right], \notag \\ %
\underset{(T \times m)}{\bmg{\Sigma}_{x \eta}^{endo2 }} &=& \left[ 
\begin{array}{c}
{\dot{\bmg{\Sigma }}_{x \eta}^{endo2}} \\
\bm{0}_{m \times m} 
\end{array}
\right], \qquad \qquad 
\underset{(T \times T)}{\bmg{\Sigma}_{x \eps}^{endo2 }} = \left[ 
\begin{array}{c}
\bm{0}_{(T-m) \times T} \\
{\ddot{\bmg{\Sigma }}_{x \eps}^{endo2}} 
\end{array}
\right], \notag \\
\underset{((T-m) \times m)}{\dot{\bmg{\Sigma}}_{x \eta}^{endo2}} &=&  \left[
\begin{array}{c}
\bmg{\sigma}_{x_1\eta}' \\ 
\vdots \\
\bmg{\sigma}_{x_{T-m}\eta}' \\ 
\end{array}
\right], \qquad \qquad  \underset{(m \times T)}{\ddot{\bmg{\Sigma}}_{x \eps}^{endo2}} = \left[
\begin{array}{c}
\bmg{\vartheta}_{x_{T-m+1}\eps}' \\
\vdots \\
\bmg{\vartheta}_{x_{T}\eps}'
\end{array}
\right]. \notag
\end{eqnarray}
The parameter vectors $\bmg{\sigma}_{x \eps}^{exo}$, $\bmg{\sigma}_{x \eps}^{pre1}$, $\bmg{\sigma}_{x \eps}^{pre2}$, $\bmg{\sigma}_{x \eps}^{endo1}$ and $\bmg{\sigma}_{x \eps}^{endo2}$ are defined in Lemma \ref{lem3_PRE} below. In Cases Pre-B and Endo-B, $\bm{H}_{x \eps }^{pre2}$ and $\bm{H}_{x \eps }^{endo2}$ do not depend on $r$. The zero restrictions of Assumption \ref{assXG}(ii) concern only the rows $t \ge T-r+1$. In the reparametrization, the last $m-1$ rows in Case Pre-B and the last $m$ rows in Case Endo-B are replaced by unrestricted vectors. Since $r \le m-2$ in Case Pre-B and $r \le m-1$ in Case Endo-B, all the rows with zero restrictions are among these replaced rows. These rows have more unknowns than covariances even with the zero restrictions, as discussed above, so that the zero restrictions generally do not restrict the covariances in these rows. Hence, the reparametrization generally loses no information.

The model of the main body corresponds to Case Endo-B with $r=0$. In this case, $\bm{H}_{x \eps }^{endo1}$ and $\bm{H}_{x \eps }^{endo2}$ are $\bm{H}_{x\eps}$ in (\ref{H_x_eps_E}) and $\bm{H}_{x\eps}^{\star}$ in (\ref{H_x_eps_star}), and $\bmg{\sigma}_{x \eps}^{endo1}$ and $\bmg{\sigma}_{x\eps}^{endo2}$ are $\bmg{\sigma}_{x \eps}$ in (\ref{sig_x_eps}) and $\bmg{\omega}_{x \eps}$ in (\ref{sig_xeps_star}). For notational simplicity, we omit $\star$ from the reparametrized forms in this section. 

\begin{lemmaS}  \label{lem3_PRE} 
Let us consider $\bm{H}_{x \eps}^j (\bmg{\varphi},\bmg{\sigma}_{x \eps}^j), (j=exo,pre1,pre2,endo1,endo2)$ defined in (\ref{H_xepsK}). Then, we have the following results.
\begin{itemize}  
\item[(a)]We have
\begin{eqnarray*}
\VEC \left[ \bm{H}_{x \eps}^{exo \prime}\left( \bmg{\varphi},  \bmg{\sigma}_{x \eps}^{exo} \right) \right]  =   \bm{C}_{x\eps}^{exo}(\bmg{\varphi})  \bmg{\sigma}_{x \eps}^{exo}, 
\end{eqnarray*}
where
\begin{eqnarray*}
{\bm{C}_{x\eps}^{exo}(\bmg{\varphi})}  &=& \diag \left[ \bm{C}_{x_1 \eps}^{exo}(\bmg{\varphi}),...,\bm{C}_{x_T \eps}^{exo}(\bmg{\varphi}) \right] = \left( \bm{I}_{T} \otimes \bm{F} \right),     \\
\bm{C}_{x_{t} \eps}^{exo}(\bmg{\varphi}) &=& \bm{F}, \quad (t=1,...,T), \\
\bmg{\sigma}_{x\eps}^{exo} &=& \left[ \bmg{\sigma}_{x_1\eps}^{exo \prime},...,\bmg{\sigma}_{x_T \eps}^{exo \prime} \right]', \\
\bmg{\sigma}_{x_t \eps}^{exo} &=& \bmg{\sigma}_{x_t \eta}, \quad (t=1,...,T). 
\end{eqnarray*}

\item[(b)] We have
\begin{eqnarray*}
\VEC \left[ \bm{H}_{x \eps}^{pre1 \prime} \left( \bmg{\varphi},  \bmg{\sigma}_{x \eps}^{pre1} \right) \right] =  \bm{C}_{x\eps}^{pre1}(\bmg{\varphi})  \bmg{\sigma}_{x \eps}^{pre1} 
\end{eqnarray*}
where
\begin{eqnarray*}
{\bm{C}_{x\eps }^{pre1}(\bmg{\varphi})}  &=& \diag \left[ \bm{C}_{x_1 \eps}^{pre1}(\bmg{\varphi}),...,\bm{C}_{x_T \eps}^{pre1}(\bmg{\varphi}) \right],    \\
\bm{C}_{x_t \eps}^{pre1}(\bmg{\varphi}) &=& \left\{
\begin{array}{cl}
\underset{(T \times m)}{\bm{F}} &  (t=1) \\
\underset{(T \times (m+t-1) )}{\left[ \bm{F}, \bmg{\pi}_1,...,\bmg{\pi}_{t-1} \right]} &  (t=2,...,T-r) \\
\underset{(T \times (m+T-r-1) )}{\left[ \bm{F}, \bmg{\pi}_{t-(T-r)+1},...,\bmg{\pi}_{t-1} \right]} & (t=T-r+1,...,T) \\
\end{array}
\right. , \\
\bmg{\sigma}_{x\eps}^{pre1} &=& \left[ \bmg{\sigma}_{x_1\eps}^{pre1 \prime},...,\bmg{\sigma}_{x_T \eps}^{pre1 \prime} \right]', \\
\bmg{\sigma}_{x_t \eps}^{pre1} &=&
\left\{
\begin{array}{cl}
\underset{(m \times 1)}{\bmg{\sigma}_{x_1 \eta}}  & (t=1) \\
\underset{((m+t-1) \times 1)}{\left( \bmg{\sigma}_{x_t \eta}', \sigma_{x_tv_1},...,\sigma_{x_t v_{t-1}} \right)'}  & (t=2,...,T-r) \\
\underset{((m+T-r-1) \times 1)}{\left( \bmg{\sigma}_{x_t \eta}', \sigma_{x_t v_{t-(T-r)+1}},...,\sigma_{x_t v_{t-1}} \right)'}  &   (t=T-r+1,...,T)
\end{array}
\right. . \\
\end{eqnarray*}

\item[(c)] We have
\begin{eqnarray*}
\VEC \left[ \bm{H}_{x \eps}^{pre2 \prime}\left( \bmg{\varphi},  \bmg{\sigma}_{x \eps}^{pre2} \right) \right]  = \bm{C}_{x\eps}^{pre2}(\bmg{\varphi})  \bmg{\sigma}_{x \eps}^{pre2}, 
\end{eqnarray*}
where
\begin{eqnarray*}
{\bm{C}_{x \eps}^{pre2}(\bmg{\varphi})} &=&  \diag \left[ \bm{C}_{x_1 \eps}^{pre2}(\bmg{\varphi}),...,\bm{C}_{x_T \eps}^{pre2}(\bmg{\varphi}) \right],   \\
\bm{C}_{x_t \eps}^{pre2}(\bmg{\varphi}) &=& \left\{
\begin{array}{cl}
\underset{(T \times m)}{\bm{F}} & (t=1) \\
\underset{(T \times (m+t-1))}{\left[ \bm{F}, \bmg{\pi}_1,...,\bmg{\pi}_{t-1} \right]} & (t=2,...,T-m+1) \\
  \bm{I}_T &  (t=T-m+2,...,T) 
\end{array}
\right. , \\
 \bmg{\sigma}_{x\eps}^{pre2} &=& \left[ \bmg{\sigma}_{x_1\eps}^{pre2 \prime},...,\bmg{\sigma}_{x_T \eps}^{pre2 \prime} \right]' ,\\
\bmg{\sigma}_{x_t \eps}^{pre2} &=& 
\left\{
\begin{array}{cl}
\underset{(m \times 1)}{\bmg{\sigma}_{x_1 \eta}}  & (t=1) \\
\underset{((m+t-1) \times 1)}{\left( \bmg{\sigma}_{x_t \eta}', \sigma_{x_tv_1},...,\sigma_{x_t v_{t-1}} \right)'}  & (t=2,...,T-m+1) \\
\bmg{\vartheta}_{x_t \eps} = \underset{(T \times 1)}{\left( \vartheta_{x_t \eps_1}, \vartheta_{x_t\eps_2},...,\vartheta_{x_t \eps_T} \right)'}  & (t=T-m+2,...,T)
\end{array}
\right. . \\
\end{eqnarray*}

\item[(d)] We have
\begin{eqnarray*}
\VEC \left[\bm{H}_{x \eps}^{endo1 \prime}\left( \bmg{\varphi},  \bmg{\sigma}_{x \eps}^{endo1} \right) \right] = \bm{C}_{x\eps}^{endo1}(\bmg{\varphi}) \bmg{\sigma}_{x \eps}^{endo1}
\end{eqnarray*}
where 
\begin{eqnarray*}
{\bm{C}_{x\eps }^{endo1}(\bmg{\varphi})}  &=& \diag \left[ \bm{C}_{x_1 \eps}^{endo1}(\bmg{\varphi}),...,\bm{C}_{x_T \eps}^{endo1}(\bmg{\varphi}) \right] ,   \\
\bm{C}_{x_t \eps}^{endo1}(\bmg{\varphi}) &=& 
\left\{
\begin{array}{cl}
\underset{(T \times (m+t))}{\left[ \bm{F}, \bmg{\pi}_1,...,\bmg{\pi}_t \right]} & (t=1,...,T-r) \\
\underset{(T \times (m+T-r) )}{\left[ \bm{F}, \bmg{\pi}_{t-(T-r)+1},...,\bmg{\pi}_t \right]} & (t=T-r+1,...,T) 
\end{array} 
\right. , \\
\qquad \bmg{\sigma}_{x\eps}^{endo1} &=& \left[ \bmg{\sigma}_{x_1\eps}^{endo1 \prime},...,\bmg{\sigma}_{x_T \eps}^{endo1 \prime} \right]', \\
\bmg{\sigma}_{x_t \eps}^{endo1} &=& 
\left\{
\begin{array}{ll}
\underset{((m+t) \times 1)}{\left( \bmg{\sigma}_{x_t \eta}', \sigma_{x_tv_1},...,\sigma_{x_t v_t} \right)'}  & (t=1,...,T-r) \\
\underset{((m+T-r) \times 1)}{\left( \bmg{\sigma}_{x_t \eta}', \sigma_{x_t v_{t-(T-r)+1}},...,\sigma_{x_t v_t} \right)'}  & (t=T-r+1,...,T)
\end{array}
\right. . \\
\end{eqnarray*}

\item[(e)] We have
\begin{eqnarray*}
\VEC \left[\bm{H}_{x \eps}^{endo2 \prime}\left( \bmg{\varphi},  \bmg{\sigma}_{x \eps}^{endo2} \right) \right] = \bm{C}_{x\eps}^{endo2}(\bmg{\varphi}) \bmg{\sigma}_{x \eps}^{endo2},
\end{eqnarray*}
where
\begin{eqnarray*}
{\bm{C}_{x \eps}^{endo2}(\bmg{\varphi})} &=&  \diag \left[ \bm{C}_{x_1 \eps}^{endo2} (\bmg{\varphi}),...,\bm{C}_{x_T \eps}^{endo2}(\bmg{\varphi}) \right], \qquad   \\
\bm{C}_{x_t \eps}^{endo2}(\bmg{\varphi}) &=& \left\{
\begin{array}{cl}
\underset{(T \times (m+t))}{\left[ \bm{F}, \bmg{\pi}_1,...,\bmg{\pi}_t \right]}  &  (t=1,...,T-m) \\
 \bm{I}_T   & (t=T-m+1,...,T)
\end{array}
\right. , \\
\bmg{\sigma}_{x\eps}^{endo2} &=& \left[ \bmg{\sigma}_{x_1\eps}^{endo2 \prime},...,\bmg{\sigma}_{x_T \eps}^{endo2 \prime} \right]', \\
\bmg{\sigma}_{x_t \eps}^{endo2} &=& 
\left\{
\begin{array}{ll}
\underset{((m+t) \times 1)}{\left( \bmg{\sigma}_{x_t \eta}', \sigma_{x_tv_1},...,\sigma_{x_t v_t} \right)'}  & (t=1,...,T-m) \\
\bmg{\vartheta}_{x_t \eps} = \underset{(T \times 1)}{\left( \vartheta_{x_t \eps_1}, \vartheta_{x_t\eps_2},...,\vartheta_{x_t \eps_{T}} \right)'}  & (t=T-m+1,...,T)
\end{array}
\right. . 
\end{eqnarray*}

\end{itemize}

\end{lemmaS}
The proof is provided in Section \ref{proof_lem3_PRE}.

\bigskip

 Note that ${\bm{C}_{x \eps}^{endo2}(\bmg{\varphi})}$ is identical to $\bmg{\Gamma}_{x \eps}(\bmg{\varphi})$ in the main body (Lemma \ref{lem2}). In addition, Lemmas \ref{lem1}(a) and \ref{lem2}(a) in the main body correspond to Lemma \ref{lem3_PRE}(d) and (e) with $r=0$, respectively.

\bigskip

The following assumption generalizes Assumption \ref{assRK2} in the main body.

\begin{assumptionRKXEG} \label{assRKXEG} \

Let $\bm{F}^{0} = \left( \bm{F}_{obs}, \bm{F}_{est}^{0} \right)$ and let $\bmg{\pi}_t^{0}$ be the $t$th column of $\bmg{\Pi}^{0}$.
\begin{itemize}
\item[(a)] In Case Exo, assume that $\bm{F}^{0}$ has full column rank.

\item[(b)] In Case Pre-A, assume that (i) the $T \times (m+t-1)$ matrix $\left[ \bm{F}^{0}, \bmg{\pi}_1^{0},...,\bmg{\pi}_{t-1}^{0} \right]$ has full column rank for $t=2,...,T-r$ and (ii) the $T \times (m+T-r-1)$ matrix $\left[ \bm{F}^{0}, \bmg{\pi}_{t-(T-r)+1}^{0},...,\bmg{\pi}_{t-1}^{0} \right]$ has full column rank for $t=T-r+1,...,T$ (this condition is vacuous when $r=0$).

\item[(c)] In Case Pre-B, assume that the $T \times T$ matrix $\left[ \bm{F}^{0}, \bmg{\pi}_1^{0},...,\bmg{\pi}_{T-m}^{0} \right]$ has full rank.

\item[(d)] In Case Endo-A, assume that (i) the $T \times (m+t)$ matrix $\left[ \bm{F}^{0}, \bmg{\pi}_1^{0},...,\bmg{\pi}_t^{0} \right]$ has full column rank for $t=1,...,T-r$ and (ii) the $T \times (m+T-r)$ matrix $\left[ \bm{F}^{0}, \bmg{\pi}_{t-(T-r)+1}^{0},...,\bmg{\pi}_t^{0} \right]$ has full column rank for $t=T-r+1,...,T$.

\item[(e)] In Case Endo-B, assume that the $T \times T$ matrix $\left[ \bm{F}^{0}, \bmg{\pi}_1^{0},...,\bmg{\pi}_{T-m}^{0} \right]$ has full rank.

\end{itemize}
\end{assumptionRKXEG}

Note that Assumption \ref{assRK2} in the main body corresponds to Assumption \ref{assRKXEG}(e).

\

The following lemma provides the rank of $\bm{C}_{x \eps}^j (\bmg{\varphi}),(j=exo, pre1, pre2, endo1, endo2)$ given in Lemma \ref{lem3_PRE}.

\begin{lemmaS} \label{lem4_PRE}
\ 

\begin{itemize}
\setlength{\itemsep}{0.1cm}
\item[(a)] In Case Exo, under Assumption \ref{assRKXEG}(a), $\bm{C}_{x\eps}^{exo} (\bmg{\varphi}^{0})$ has full column rank.

\item[(b)] In Case Pre-A, under Assumption \ref{assRKXEG}(b), $\bm{C}_{x\eps}^{pre1} (\bmg{\varphi}^{0})$ has full column rank.  

\item[(c)] In Case Pre-B, $\bm{C}_{x\eps}^{pre1} (\bmg{\varphi})$ is rank deficient for any $\bmg{\varphi}$, and its rank satisfies 
\begin{eqnarray*}
\rank \left[ \bm{C}_{x\eps}^{pre1} (\bmg{\varphi}) \right] \le \dim(\bmg{\sigma}_{x \eps}^{pre1})- \left( \frac{m(m-1)}{2} - \frac{r(r+1)}{2} \right).  
\end{eqnarray*}
   
\item[(d)] In Case Pre-B, under Assumption \ref{assRKXEG}(c), $\bm{C}_{x\eps}^{pre2}(\bmg{\varphi}^{0})$ has full column rank.

\item[(e)] In Case Endo-A, under Assumption \ref{assRKXEG}(d), $\bm{C}_{x\eps}^{endo1} (\bmg{\varphi}^{0})$ has full column rank. 

\item[(f)] In Case Endo-B, $\bm{C}_{x\eps}^{endo1} (\bmg{\varphi})$ is rank deficient for any $\bmg{\varphi}$, and its rank satisfies 
\begin{eqnarray*}
\rank \left[ \bm{C}_{x\eps}^{endo1} (\bmg{\varphi}) \right] \le \dim(\bmg{\sigma}_{x \eps}^{endo1}) - \left( \frac{m(m+1)}{2} - \frac{r(r+1)}{2} \right) .
\end{eqnarray*}  

\item[(g)] In Case Endo-B, under Assumption \ref{assRKXEG}(e), $\bm{C}_{x\eps}^{endo2}(\bmg{\varphi}^{0})$ has full column rank.

\end{itemize}

\end{lemmaS}

The proof is provided in Section \ref{proof_lem4_PRE}. 

\bigskip 

Note that  Lemmas \ref{lem1}(c) and \ref{lem2}(b) in the main body correspond to Lemma \ref{lem4_PRE}(f) and (g) with $r=0$, respectively.

\bigskip

For $j=exo, pre1, pre2, endo1, endo2$, let us define the model-implied covariance matrix that corresponds to $\Var(\bm{z}_i)$ where $\bm{z}_i=(\bm{y}_i', \bm{x}_i')'$ as follows:
\begin{eqnarray*}
\bm{H}_{zz}^{j}(\beta, \bmg{\varphi},\bmg{\sigma}_{\eps \eps},\bmg{\sigma}_{x \eps}^j, \bmg{\sigma}_{xx}) &=& \bm{H}_{zz}^{j} (\bmg{\theta}^j) =  \left[
\begin{array}{cc}
\bm{H}_{yy}^{j}(\beta, \bmg{\varphi},\bmg{\sigma}_{\eps \eps},\bmg{\sigma}_{x \eps}^j, \bmg{\sigma}_{xx}) & \bm{H}_{yx}^{j}(\beta, \bmg{\varphi}, \bmg{\sigma}_{x \eps}^j, \bmg{\sigma}_{xx}) \\
\bm{H}_{yx}^{j \prime}(\beta, \bmg{\varphi}, \bmg{\sigma}_{x \eps}^j, \bmg{\sigma}_{xx}) & \bm{H}_{xx}(\bmg{\sigma}_{xx})
\end{array}
\right], 
\end{eqnarray*}
where
\begin{eqnarray*}
\bm{H}_{yy}^{j}(\beta, \bmg{\varphi},\bmg{\sigma}_{\eps \eps},\bmg{\sigma}_{x \eps}^j, \bmg{\sigma}_{xx}) &=&   \bm{H}_{\eps \eps}(\bmg{\varphi}, \bmg{\sigma}_{\eps \eps}) + \beta \bm{H}_{x\eps}^{j} (\bmg{\varphi}, \bmg{\sigma}_{x\eps}^j) + \beta \bm{H}_{x\eps}^{j \prime} (\bmg{\varphi}, \bmg{\sigma}_{x\eps}^j) + \beta^2  \bm{H}_{xx}(\bmg{\sigma}_{xx}) ,  \\ 
\bm{H}_{yx}^{j}(\beta, \bmg{\varphi}, \bmg{\sigma}_{x \eps}^j, \bmg{\sigma}_{xx}) &=&  \bm{H}_{x\eps}^{j \prime} (\bmg{\varphi}, \bmg{\sigma}_{x\eps}^j)  +  \beta \bm{H}_{xx}(\bmg{\sigma}_{xx})
\end{eqnarray*}
and let $\bmg{\theta}^{j,0}$ be the true value of $\bmg{\theta}^j = \left( \beta, \bmg{\varphi}', \bmg{\sigma}_{\eps \eps}', \bmg{\sigma}_{x \eps}^{j \prime}, \bmg{\sigma}_{xx}' \right)'$. For $j=pre2$ and $endo2$, the true value of $\bmg{\vartheta}_{x_t \eps}$ is $\bmg{\vartheta}_{x_t \eps}^{0} = ( \Cov(x_{it},\eps_{i1}),...,\Cov(x_{it},\eps_{iT}) )'$, as in the main body.

\

\begin{theoremS} \label{thm1_PRE}
Let Assumptions \ref{assERR}, \ref{assXG}, \ref{assJAC} and \ref{assIDN-X} hold. Then, we have the following results.
\begin{itemize}
\item[(a)] In Case Exo, under Assumption \ref{assRKXEG}(a), $\bmg{\theta}^{exo,0}$ is locally identified.

\item[(b)] In Case Pre-A, under Assumption \ref{assRKXEG}(b), $\bmg{\theta}^{pre1,0}$ is locally identified.

\item[(c)] In Case Pre-B, $\bmg{\theta}^{pre1,0}$ is not locally identified.

\item[(d)] In Case Pre-B, under Assumption \ref{assRKXEG}(c), $\bmg{\theta}^{pre2,0}$ is locally identified.

\item[(e)] In Case Endo-A, under Assumption \ref{assRKXEG}(d), $\bmg{\theta}^{endo1,0}$ is locally identified.

\item[(f)] In Case Endo-B, $\bmg{\theta}^{endo1,0}$ is not locally identified.

\item[(g)] In Case Endo-B, under Assumption \ref{assRKXEG}(e), $\bmg{\theta}^{endo2,0}$ is locally identified.

\end{itemize}
\end{theoremS}
The proof is provided in Section \ref{proof_thm1_PRE}. 

\bigskip 

Note that Theorem \ref{thm1} in the main body corresponds to Theorem \ref{thm1_PRE}(g) with $r=0$. Theorem \ref{thm1_PRE}(f) with $r=0$ is the failure of identification described in the main body, which arises because the last $m$ rows of $\bm{H}_{x\eps}$ do not determine $\bmg{\sigma}_{x_t \eps}$ (Proposition \ref{prop2}(b)). In each case, Assumption \ref{assIDN-X} is understood with $\bm{H}_{x\eps}^{\star}(\bmg{\varphi},\bmg{\omega}_{x\eps})$ replaced by the corresponding matrix $\bm{H}_{x\eps}^{j}(\bmg{\varphi},\bmg{\sigma}_{x\eps}^{j})$.

\newpage

\section{Specification of the error term} \label{sec_ERR}
The specification of the error term $\eps_{it}$ plays an important role in empirical studies. In the main body, we considered the general form with both observed and unobserved factors and a serially correlated idiosyncratic error term. However, in practice, one may want to include, for example, only observed factors, and in such a case, the required assumption for identification will differ. In this section, we consider various forms of $\eps_{it}$ and provide the assumptions required for identification.  

Specifically, let us consider the same model considered in Sections \ref{sec2} and \ref{sec3}
\begin{eqnarray*}
 y_{it} = \mu_{t}^{0} + \beta^{0} x_{it} + \eps_{it}, \qquad \left( i=1,...,N; t=1,...,T \right) 
\end{eqnarray*}
where $x_{it}$ is either strictly exogenous, predetermined, or endogenous (Assumption \ref{assXG}), and the composite error term ${\eps}_{it}$ is either of the following:
\begin{eqnarray}
\eps_{it} &=& 
\begin{cases}
 \ {\eps}_{it}^{A} = {\kappa}_i + v_{it}  \\
 \ {\eps}_{it}^{B} = \bm{f}_{obs,t}' \bmg{\kappa}_i + v_{it}   \\
 \ {\eps}_{it}^{C} = \bm{f}_{obs,t}' \bmg{\kappa}_i +  \zeta_{it}   \\
 \ {\eps}_{it}^{D} = \bm{f}_{est,t}^{0\prime} \bmg{\lambda}_i + v_{it}   \\
 \ {\eps}_{it}^{E} = \bm{f}_{est,t}^{0\prime} \bmg{\lambda}_i + \zeta_{it}   \\
 \ {\eps}_{it}^{F} =  \bm{f}_{obs,t}' \bmg{\kappa}_i + \bm{f}_{est,t}^{0\prime} \bmg{\lambda}_i + v_{it}  \\ 
 \ {\eps}_{it}^{G} =  \bm{f}_{obs,t}' \bmg{\kappa}_i + \bm{f}_{est,t}^{0\prime} \bmg{\lambda}_i + \zeta_{it}   
\end{cases} \label{eps_ex} \\
\zeta_{it} &=&  v_{it}+ \psi_{1}^{0} v_{i,t-1} + \cdots + \psi_{t-1}^{0} v_{i1},
\end{eqnarray}
${\eps}_{it}^{A}$ corresponds to the conventional two-way fixed effects. ${\eps}_{it}^{B}$ and ${\eps}_{it}^{C}$ are generalizations of ${\eps}_{it}^{A}$ so that a time-varying pattern of fixed effects can be incorporated. For instance, we can use an observed global variable such as GDP for $\bm{f}_{obs,t}$. ${\eps}_{it}^{D}$ and ${\eps}_{it}^{E}$ allow for unknown interactive effects $\bm{f}_{est,t}^{0\prime} \bmg{\lambda}_i$. ${\eps}_{it}^{F}$ and ${\eps}_{it}^{G}$ allow for both observed global variables $\bm{f}_{obs,t}$ and  unknown interactive effects $\bm{f}_{est,t}^{0\prime} \bmg{\lambda}_i$. 
The idiosyncratic error is serially uncorrelated in ${\eps}_{it}^{j},(j=A,B,D,F)$, while it is serially correlated in ${\eps}_{it}^{j},(j=C,E,G)$.

In vector form, the model can be written as 
\begin{eqnarray}
\bm{y}_i = \bmg{\mu}^{0} + \beta^{0} \bm{x}_i + \bmg{\eps}_i, \label{model_S}
\end{eqnarray}
where $\bmg{\eps}_i= (\eps_{i1},...,\eps_{iT})'$ can be written as 
\begin{eqnarray}
\bmg{\eps}_{i} &=& 
\begin{cases}
 \ \bmg{\eps}_{i}^{A} = \bmg{\iota}_T \kappa_i + \bm{v}_{i}  \\
 \ \bmg{\eps}_{i}^{B} = \bm{F}_{obs} \bmg{\kappa}_i + \bm{v}_{i}   \\
 \ \bmg{\eps}_{i}^{C} = \bm{F}_{obs} \bmg{\kappa}_i +  \bmg{\Pi}^{0} \bm{v}_{i}   \\
 \ \bmg{\eps}_{i}^{D} = \bm{F}_{est}^{0} \bmg{\lambda}_i + \bm{v}_{i}   \\
 \ \bmg{\eps}_{i}^{E} = \bm{F}_{est}^{0} \bmg{\lambda}_i + \bmg{\Pi}^{0} \bm{v}_{i}   \\
 \ \bmg{\eps}_{i}^{F} =  \bm{F}_{obs} \bmg{\kappa}_i + \bm{F}_{est}^{0} \bmg{\lambda}_i +  \bm{v}_{i}  \\ 
 \ \bmg{\eps}_{i}^{G} =  \bm{F}_{obs} \bmg{\kappa}_i + \bm{F}_{est}^{0} \bmg{\lambda}_i + \bmg{\Pi}^{0} \bm{v}_{i}  
\end{cases} \label{eps_S}
\end{eqnarray}
and $\bm{F}_{obs}=(\bm{f}_{obs,1},...,\bm{f}_{obs,T})',(T \times m_{obs})$,  $\bm{F}_{est}=\bm{F}_{est}(\bmg{\phi})=(\bm{f}_{est,1},...,\bm{f}_{est,T})',(T \times m_{est})$, $\bm{F}=(\bm{F}_{obs}, \bm{F}_{est})=(\bm{f}_1,...,\bm{f}_T)',(T \times m)$, $\bm{f}_t=(\bm{f}_{obs,t}',\bm{f}_{est,t}^{\prime})'$,  $m=m_{obs}+m_{est}$, $\bmg{\eta}_i = \left( \bmg{\kappa}_i', \bmg{\lambda}_i' \right)'$,  $\bmg{\zeta}_i=(\zeta_{i1},...,\zeta_{iT})'= \bmg{\Pi}^{0} \bm{v}_i $,  $\bm{v}_i=(v_{i1},...,v_{iT})'$, and 
\begin{eqnarray*}
\underset{(T \times T)}{\bmg{\Pi}} = {\bmg{\Pi}}(\bmg{\psi}) = \left[  \begin{array}{cccccc}
  1 &  &  &  &   \bm{0} \\ 
  \psi_{1} & 1 &  &  &    \\ 
  \psi_{2} & \psi_1 & 1 &  &  \\ 
  \vdots & \ddots  &  \ddots & \ddots  &  \\ 
  \psi_{T-1} &   \cdots  & \psi_{2} & \psi_1 & 1
  \end{array}
\right].
\end{eqnarray*}
As in the main body, $\bmg{\Pi}^{0} = \bmg{\Pi}(\bmg{\psi}^{0})$ and $\bm{F}_{est}^{0} = \bm{F}_{est}(\bmg{\phi}^{0})$ are the true values that generate the data, and the unobserved factors are normalized as in Section \ref{sec_norm}, that is, $\bm{F}_{est}(\bmg{\phi}) = [ \bmg{\Phi}', \bm{I}_{m_{est}} ]'$ and, for $\eps_{it}^{F}$ and $\eps_{it}^{G}$, $\bmg{\Sigma}_{\kappa\lambda}^{0} = \bm{0}$.

\

We make the following assumption for $\eps_{it}$, which, like Assumption \ref{assERR}, concerns the data generating process and hence the true values. 

\begin{assumptionERRG} \label{assERRG} \thmanchor
\begin{itemize}
\setlength{\itemsep}{0.0cm}
\item[(i)] The innovation $v_{it}$ is independent over $i$ with $E(v_{it})=0$ and finite fourth moments, and satisfies
\begin{eqnarray*}
\Cov\left( v_{is},v_{it}\right) &=&
\begin{dcases}
\ 0 & s \neq t \\ 
\sigma_{vv,t}^{0} & s=t
\end{dcases}
,\text{ \ \ \ \ \ }\left( s,t=1,...,T \right) ,
\end{eqnarray*}
where $\sigma_{vv,t}^{0}>0$ for $t=1,...,T$.

\item[(ii)] Let $\bmg{\eta}_i$ denote the vector of the individual effects that appear in $\eps_{it}$, that is, $\bmg{\eta}_i = \kappa_i$ for $\eps_{it}^{A}$, $\bmg{\eta}_i = \bmg{\kappa}_i$ for $\eps_{it}^{B}$ and $\eps_{it}^{C}$, $\bmg{\eta}_i = \bmg{\lambda}_i$ for $\eps_{it}^{D}$ and $\eps_{it}^{E}$, and $\bmg{\eta}_i = (\bmg{\kappa}_i', \bmg{\lambda}_i')'$ for $\eps_{it}^{F}$ and $\eps_{it}^{G}$. Then, $\bmg{\eta}_i$ is independent over $i$ with $E(\bmg{\eta}_i)=\bm{0}$, $\Var(\bmg{\eta}_i)=\bmg{\Sigma}_{\eta \eta}^{0}$ and finite fourth moments, and it is uncorrelated with $v_{it}$, that is, $\Cov(v_{it},\bmg{\eta}_i)=\bm{0}$ for all $i$ and $t$. For $\eps_{it}^{A}$ to $\eps_{it}^{E}$, $\bmg{\Sigma}_{\eta \eta}^{0}$ is positive definite and is denoted by ${\sigma}_{\kappa \kappa}^{0}$, $\bmg{\Sigma}_{\kappa \kappa}^{0}$ or $\bmg{\Sigma}_{\lambda \lambda}^{0}$. For $\eps_{it}^{F}$ and $\eps_{it}^{G}$, we write
\begin{eqnarray*}
\underset{(m \times m)}{\bmg{\Sigma}_{\eta \eta}^{0}} = \left[
\begin{array}{cc}
\bmg{\Sigma}_{\kappa \kappa}^{0} & \bmg{\Sigma}_{\kappa \lambda}^{0} \\
\bmg{\Sigma}_{\lambda \kappa}^{0} & \bmg{\Sigma}_{\lambda \lambda}^{0}
\end{array}
\right] = \left[
\begin{array}{cc}
\Var(\bmg{\kappa}_i) & \Cov(\bmg{\kappa}_i, \bmg{\lambda}_i) \\
 \Cov(\bmg{\lambda}_i, \bmg{\kappa}_i) & \Var(\bmg{\lambda}_i)
\end{array}
\right]
\end{eqnarray*}
with $\bmg{\Sigma}_{\kappa \kappa}^{0}$ and $\bmg{\Sigma}_{\lambda \lambda}^{0}$ being positive definite and $\bmg{\Sigma}_{\kappa\lambda}^{0} = \bm{0}$ by the normalization of Section \ref{sec_norm}.

\end{itemize}

\end{assumptionERRG}

\newpage
\subsection{Covariance structure of the error term} \label{secC1}
The model-implied covariance matrix corresponding to $\Var(\bmg{\eps}_i)$ is given by
\begin{eqnarray}
\underset{(T \times T)}{\bm{H}_{\eps \eps }}(\bmg{\theta}_{\eps \eps}) =  
 \begin{cases}
 \sigma_{\kappa \kappa } \bmg{\iota}_T \bmg{\iota}_T' + \bmg{\Sigma }_{vv},  &  \text{for  $\eps_{it}=\eps_{it}^A$} \\
 \bm{F}_{obs} \bmg{\Sigma }_{\kappa \kappa } \bm{F}_{obs}^{\prime }   + \bmg{\Sigma }_{vv},  &  \text{for  $\eps_{it}=\eps_{it}^B$} \\
 \bm{F}_{obs} \bmg{\Sigma }_{\kappa \kappa } \bm{F}_{obs}^{\prime }  + \bmg{\Pi} \bmg{\Sigma }_{vv} \bmg{\Pi}',  &  \text{for  $\eps_{it}=\eps_{it}^C$} \\
 \bm{F}_{est} \bmg{\Sigma }_{\lambda \lambda } \bm{F}_{est}^{\prime } + \bmg{\Sigma }_{vv} ,  &  \text{for  $\eps_{it}=\eps_{it}^D$} \\
 \bm{F}_{est} \bmg{\Sigma }_{\lambda \lambda } \bm{F}_{est}^{\prime } + \bmg{\Pi} \bmg{\Sigma }_{vv} \bmg{\Pi}',  &  \text{for  $\eps_{it}=\eps_{it}^E$} \\
 \bm{F}_{obs} \bmg{\Sigma }_{\kappa \kappa } \bm{F}_{obs}^{\prime }  + \bm{F}_{est} \bmg{\Sigma }_{\lambda \lambda } \bm{F}_{est}^{\prime } + \bmg{\Sigma }_{vv},  &  \text{for  $\eps_{it}=\eps_{it}^F$} \\
 \bm{F}_{obs} \bmg{\Sigma }_{\kappa \kappa } \bm{F}_{obs}^{\prime }  + \bm{F}_{est} \bmg{\Sigma }_{\lambda \lambda } \bm{F}_{est}^{\prime } + \bmg{\Pi} \bmg{\Sigma }_{vv} \bmg{\Pi}',  &  \text{for  $\eps_{it}=\eps_{it}^G$} 
\end{cases}  \label{eps_var}
\end{eqnarray}
where
\begin{eqnarray}
\begin{cases}
\begin{array}{llll}
\bmg{\theta}_{\eps \eps}= \bmg{\sigma}_{\eps \eps}, &  & \bmg{\sigma}_{\eps \eps} = \left( \bmg{\sigma}_{vv}', {\sigma}_{\kappa \kappa} \right)' &  \text{for  $\eps_{it}=\eps_{it}^A$}  \\
\bmg{\theta}_{\eps \eps}= \bmg{\sigma}_{\eps \eps}, &   &  \bmg{\sigma}_{\eps \eps} = \left( \bmg{\sigma}_{vv}', \bmg{\sigma}_{\kappa \kappa}' \right)' &  \text{for  $\eps_{it}=\eps_{it}^B$}  \\
\bmg{\theta}_{\eps \eps}= \left( \bmg{\varphi}', \bmg{\sigma}_{\eps \eps}' \right)', &  \bmg{\varphi} =  \bmg{\psi},  &  \bmg{\sigma}_{\eps \eps} = \left( \bmg{\sigma}_{vv}', \bmg{\sigma}_{\kappa \kappa}' \right)' &  \text{for  $\eps_{it}=\eps_{it}^C$}  \\
\bmg{\theta}_{\eps \eps}= \left( \bmg{\varphi}', \bmg{\sigma}_{\eps \eps}' \right)', &  \bmg{\varphi} =   \bmg{\phi}, &  \bmg{\sigma}_{\eps \eps} = \left( \bmg{\sigma}_{vv}', \bmg{\sigma}_{\lambda \lambda}' \right)' &  \text{for  $\eps_{it}=\eps_{it}^D$}  \\
\bmg{\theta}_{\eps \eps}= \left( \bmg{\varphi}', \bmg{\sigma}_{\eps \eps}' \right)', &  \bmg{\varphi} = \left( \bmg{\psi}', \bmg{\phi}' \right)', &  \bmg{\sigma}_{\eps \eps} = \left( \bmg{\sigma}_{vv}', \bmg{\sigma}_{\lambda \lambda}' \right)' &  \text{for  $\eps_{it}=\eps_{it}^E$}  \\
\bmg{\theta}_{\eps \eps}= \left( \bmg{\varphi}', \bmg{\sigma}_{\eps \eps}' \right)', &  \bmg{\varphi} =  \bmg{\phi}, & \bmg{\sigma}_{\eps \eps} = \left( \bmg{\sigma}_{vv}', \bmg{\sigma}_{\kappa \kappa}', \bmg{\sigma}_{\lambda \lambda}' \right)' &  \text{for  $\eps_{it}=\eps_{it}^F$}  \\
\bmg{\theta}_{\eps \eps}= \left( \bmg{\varphi}', \bmg{\sigma}_{\eps \eps}' \right)', &  \bmg{\varphi} =  \left( \bmg{\psi}', \bmg{\phi}' \right)', & \bmg{\sigma}_{\eps \eps} = \left( \bmg{\sigma}_{vv}', \bmg{\sigma}_{\kappa \kappa}', \bmg{\sigma}_{\lambda \lambda}' \right)' &  \text{for  $\eps_{it}=\eps_{it}^G$}  
\end{array}
\end{cases} \label{sig_eps_eps}
\end{eqnarray}
$\bmg{\sigma}_{vv} = \left( \sigma_{vv,1},...,\sigma_{vv,T} \right)'$, 
$\bmg{\sigma}_{\kappa \kappa} = \VECH \left[ \bmg{\Sigma}_{\kappa \kappa} \right]$ and  $\bmg{\sigma}_{\lambda \lambda} = \VECH \left[ \bmg{\Sigma}_{\lambda \lambda} \right]$.

\bigskip

The next proposition demonstrates that the vectorized expression of $\bm{H}_{\eps \eps}(\bmg{\theta}_{\eps \eps})$  can be written in a linear form. 
\begin{propositionS} \label{prop2_GEN}
Let us consider the error structure given in (\ref{eps_ex}), which has the covariance structure given by (\ref{eps_var}). Then, we have
\begin{eqnarray*}
\bm{h}_{\eps \eps}(\bmg{\theta}_{\eps \eps})  = \VECH \left[\bm{H}_{\eps \eps}(\bmg{\varphi}, \bmg{\sigma}_{\eps \eps}) \right] =  \bm{C}_{\eps \eps}(\bmg{\varphi}) \bmg{\sigma}_{\eps \eps}
\end{eqnarray*}
where 
\begin{eqnarray}
\bm{C}_{\eps \eps} \left( \bmg{\varphi} \right) = 
\begin{cases}
\begin{array}{ll}
\mathbb{D}_{T}^{+}  \left[ 
\begin{array}{cc}
 \mathbb{V}_{T}, & \left( \bmg{\iota}_{T} \otimes \bmg{\iota}_{T} \right) 
\end{array}
\right] & \text{for  $\eps_{it}=\eps_{it}^A$} \\
\mathbb{D}_{T}^{+}  \left[ 
\begin{array}{cc}
 \mathbb{V}_{T}, & \left( \bm{F}_{obs}\otimes \bm{F}_{obs}\right) \mathbb{D}_{m_{obs}} 
\end{array}
\right] & \text{for  $\eps_{it}=\eps_{it}^B$} \\
\mathbb{D}_{T}^{+}  \left[ 
\begin{array}{cc}
\left( \bmg{\Pi} \otimes \bmg{\Pi}  \right) \mathbb{V}_{T}, & \left( \bm{F}_{obs}\otimes \bm{F}_{obs}\right) \mathbb{D}_{m_{obs}} 
\end{array}
\right] & \text{for  $\eps_{it}=\eps_{it}^C$} \\
\mathbb{D}_{T}^{+}  \left[ 
\begin{array}{cc}
 \mathbb{V}_{T}, & \left( \bm{F}_{est}\otimes \bm{F}_{est}\right) \mathbb{D}_{m_{est}}
\end{array}
\right] & \text{for  $\eps_{it}=\eps_{it}^D$} \\
\mathbb{D}_{T}^{+}  \left[ 
\begin{array}{ccc}
\left( \bmg{\Pi} \otimes \bmg{\Pi}  \right) \mathbb{V}_{T}, & \left( \bm{F}_{est}\otimes \bm{F}_{est}\right) \mathbb{D}_{m_{est}}
\end{array}
\right] & \text{for  $\eps_{it}=\eps_{it}^E$} \\
\mathbb{D}_{T}^{+}  \left[ 
\begin{array}{ccc}
 \mathbb{V}_{T}, & \left( \bm{F}_{obs}\otimes \bm{F}_{obs}\right) \mathbb{D}_{m_{obs}}, & \left( \bm{F}_{est}\otimes \bm{F}_{est}\right) \mathbb{D}_{m_{est}}
\end{array}
\right] & \text{for  $\eps_{it}=\eps_{it}^F$} \\
\mathbb{D}_{T}^{+}  \left[ 
\begin{array}{ccc}
\left( \bmg{\Pi} \otimes \bmg{\Pi}  \right) \mathbb{V}_{T}, & \left( \bm{F}_{obs}\otimes \bm{F}_{obs}\right) \mathbb{D}_{m_{obs}}, & \left( \bm{F}_{est}\otimes \bm{F}_{est}\right) \mathbb{D}_{m_{est}}
\end{array}
\right] & \text{for  $\eps_{it}=\eps_{it}^G$} 
\end{array}, 
\end{cases} \notag \\
 \hspace{-20mm} \label{eqC_epseps} 
\end{eqnarray}
$\bmg{\sigma}_{\eps \eps}$ is defined in (\ref{sig_eps_eps}), and $\mathbb{V}_T=\diag(\bm{i}_1, \bm{i}_2,...,\bm{i}_T)$ with $\bm{i}_t$ being the $t$th column of $\bm{I}_T$. 

\end{propositionS}

\subsection{Identification of $\bmg{\theta}_{\eps \eps}$} \label{secC.2}
To investigate the identification of $\bmg{\theta}_{\eps \eps}$ from $\bm{H}_{\eps \eps}(\bmg{\theta}_{\eps \eps})$, let us define 
\begin{eqnarray}
\underset{ \left( \frac{T(T+1)}{2} \times \dim({\theta}_{\eps \eps}) \right)}{\bm{D}_{\eps \eps}^{{\theta}_{\eps \eps}}(\bmg{\theta}_{\eps \eps} )} &=&   \frac{\partial \bm{h}_{\eps \eps}(\bmg{\theta}_{\eps \eps} )}{\partial \bmg{\theta}_{\eps \eps}' } \notag \\
&=& {\small 
\begin{cases}
\left[
\begin{array}{cc}
   \dfrac{\partial \bm{h}_{\eps \eps}(\bmg{\theta}_{\eps \eps} )}{\partial \bmg{\sigma}_{vv}' }   &  \dfrac{\partial \bm{h}_{\eps \eps}(\bmg{\theta}_{\eps \eps} )}{\partial {\sigma}_{\kappa \kappa} }  
\end{array}
\right]   & \text{ for $\eps_{it} = \eps_{it}^A$} \\[3mm]
\left[
\begin{array}{cc}
\dfrac{\partial \bm{h}_{\eps \eps}(\bmg{\theta}_{\eps \eps} )}{\partial \bmg{\sigma}_{vv}' }   &  \dfrac{\partial \bm{h}_{\eps \eps}(\bmg{\theta}_{\eps \eps} )}{\partial \bmg{\sigma}_{\kappa \kappa}' }  
\end{array}
\right]   & \text{ for $\eps_{it} = \eps_{it}^B$} \\[3mm]
\left[
\begin{array}{ccc}
 \dfrac{\partial \bm{h}_{\eps \eps}(\bmg{\theta}_{\eps \eps} )}{\partial \bmg{\psi}' }  & \dfrac{\partial \bm{h}_{\eps \eps}(\bmg{\theta}_{\eps \eps} )}{\partial \bmg{\sigma}_{vv}' }   &  \dfrac{\partial \bm{h}_{\eps \eps}(\bmg{\theta}_{\eps \eps} )}{\partial \bmg{\sigma}_{\kappa \kappa}' }  
\end{array}
\right]  & \text{ for $\eps_{it} = \eps_{it}^C$} \\[3mm]
\left[
\begin{array}{cccc}
  \dfrac{\partial \bm{h}_{\eps \eps}(\bmg{\theta}_{\eps \eps} )}{\partial \bmg{\phi}' }  &  \dfrac{\partial \bm{h}_{\eps \eps}(\bmg{\theta}_{\eps \eps} )}{\partial \bmg{\sigma}_{vv}' }   &   \dfrac{\partial \bm{h}_{\eps \eps}(\bmg{\theta}_{\eps \eps} )}{\partial \bmg{\sigma}_{\lambda \lambda}' } 
\end{array}
\right]   & \text{ for $\eps_{it} = \eps_{it}^D$} \\[3mm]
\left[
\begin{array}{cccc}
 \dfrac{\partial \bm{h}_{\eps \eps}(\bmg{\theta}_{\eps \eps} )}{\partial \bmg{\psi}' }  &  \dfrac{\partial \bm{h}_{\eps \eps}(\bmg{\theta}_{\eps \eps} )}{\partial \bmg{\phi}' }  &  \dfrac{\partial \bm{h}_{\eps \eps}(\bmg{\theta}_{\eps \eps} )}{\partial \bmg{\sigma}_{vv}' }    &  \dfrac{\partial \bm{h}_{\eps \eps}(\bmg{\theta}_{\eps \eps} )}{\partial \bmg{\sigma}_{\lambda \lambda}' } 
\end{array}
\right]   & \text{ for $\eps_{it} = \eps_{it}^E$} \\[3mm]
\left[
\begin{array}{cccc}
  \dfrac{\partial \bm{h}_{\eps \eps}(\bmg{\theta}_{\eps \eps} )}{\partial \bmg{\phi}' }  &  \dfrac{\partial \bm{h}_{\eps \eps}(\bmg{\theta}_{\eps \eps} )}{\partial \bmg{\sigma}_{vv}' }   &  \dfrac{\partial \bm{h}_{\eps \eps}(\bmg{\theta}_{\eps \eps} )}{\partial \bmg{\sigma}_{\kappa \kappa}' }   &  \dfrac{\partial \bm{h}_{\eps \eps}(\bmg{\theta}_{\eps \eps} )}{\partial \bmg{\sigma}_{\lambda \lambda}' } 
\end{array}
\right]  & \text{ for $\eps_{it} = \eps_{it}^F$} \\[3mm]
\left[
\begin{array}{ccccc}
 \dfrac{\partial \bm{h}_{\eps \eps}(\bmg{\theta}_{\eps \eps} )}{\partial \bmg{\psi}' }  &  \dfrac{\partial \bm{h}_{\eps \eps}(\bmg{\theta}_{\eps \eps} )}{\partial \bmg{\phi}' }  &  \dfrac{\partial \bm{h}_{\eps \eps}(\bmg{\theta}_{\eps \eps} )}{\partial \bmg{\sigma}_{vv}' }   &  \dfrac{\partial \bm{h}_{\eps \eps}(\bmg{\theta}_{\eps \eps} )}{\partial \bmg{\sigma}_{\kappa \kappa}' }   &  \dfrac{\partial \bm{h}_{\eps \eps}(\bmg{\theta}_{\eps \eps} )}{\partial \bmg{\sigma}_{\lambda \lambda}' } 
\end{array}
\right]  & \text{ for $\eps_{it} = \eps_{it}^G$} \\
\end{cases} } \notag \\ \label{D_eps_eps}
\end{eqnarray}

To demonstrate identification, we show that $\bm{D}_{\eps \eps}^{{\theta}_{\eps \eps}^{0}} = \bm{D}_{\eps \eps}^{{\theta}_{\eps \eps}}(\bmg{\theta}_{\eps \eps}^{0})$ has full column rank. 
For this, we first consider the most general specification $\eps_{it} = \eps_{it}^{G}$, and then consider the remaining specifications later. 

The differential of $\bm{H}_{\eps \eps}$ at the true value  is defined as
\begin{eqnarray}
\dif \bm{H}_{\eps \eps} = \sum_{r=1}^{\dim({\theta}_{\eps \eps})} \left( \dif \theta_r \right) \left. \frac{\partial \bm{H}_{\eps \eps}(\bmg{\theta}_{\eps \eps})}{\partial \theta_r} \right|_{\bmg{\theta}_{\eps \eps}=\bmg{\theta}_{\eps \eps}^{0}}, \label{dHdef}
\end{eqnarray}
where $\dif \theta_r$ is the $r$th element of an \textit{increment} vector defined as
\begin{eqnarray*}
\dif \bmg{\theta}_{\eps \eps} = \left( \dif \bmg{\psi}', \dif \bmg{\phi}', \dif \bmg{\sigma}_{vv}', \dif \bmg{\sigma}_{\kappa \kappa}', \dif \bmg{\sigma}_{\lambda \lambda}' \right)'.
\end{eqnarray*}
Note that $\dif \theta_r$ is the amount by which the $r$th parameter is moved from its true value $\theta_r^{0}$.

Since the $r$th column of $\bm{D}_{\eps \eps}^{{\theta}_{\eps \eps}^{0}}$ is $\VECH [ \partial \bm{H}_{\eps \eps}/\partial \theta_r ]$ evaluated at the true value, (\ref{dHdef}) gives
\begin{eqnarray*}
\bm{D}_{\eps \eps}^{{\theta}_{\eps \eps}^{0}}\dif \bmg{\theta}_{\eps \eps} = \VECH \left[ \dif \bm{H}_{\eps \eps} \right].
\end{eqnarray*} 
Thus the increment $\dif \bmg{\theta}_{\eps \eps}$ plays the role of the weights in a linear combination of the columns of $\bm{D}_{\eps \eps}^{{\theta}_{\eps \eps}^{0}}$. Full column rank of $\bm{D}_{\eps \eps}^{{\theta}_{\eps \eps}^{0}}$ therefore means the following.
\begin{eqnarray}
\textbf{Statement 1.} \qquad \dif \bm{H}_{\eps \eps} = \bm{0} \ \text{ holds only when } \ \dif \bmg{\theta}_{\eps \eps} = \bm{0}. \label{fullrank}
\end{eqnarray}
Note that $\bm{D}_{\eps \eps}^{{\theta}_{\eps \eps}^{0}}$ is the Jacobian matrix of Assumption \ref{assJAC} in the main body. Since Statement 1 is not easy to verify directly, we reformulate it to obtain easily interpretable assumptions. The main difference between $\eps_{it}^G$ and the conventional factor specification $\eps_{it}^F$ is whether the idiosyncratic error is serially correlated or not, in other words, whether its covariance matrix is diagonal or not. To utilize the results of conventional factor models in the literature, we first consider the assumption under which $\dif \bmg{\psi} = \bm{0}$ is derived. Once the serial correlation part is accounted for, the resulting covariance matrix resembles the conventional factor model and existing results such as the condition of \citet{Anderson_Rubin_1956} (see below) can be utilized to show identification.   

To derive the assumption that ensures $\dif \bmg{\psi} = \bm{0}$, recall that
\begin{eqnarray}
\bm{H}_{\eps \eps}(\bmg{\theta}_{\eps \eps}) = \bm{H}_{cc} + \bmg{\Pi} \bmg{\Sigma}_{vv} \bmg{\Pi}',
\end{eqnarray}
where
\begin{eqnarray}
\bm{H}_{cc} = \bm{H}_{cc}( \bmg{\phi}, \bmg{\sigma}_{\kappa \kappa}, \bmg{\sigma}_{\lambda \lambda})  =\bm{F}_{obs} \bmg{\Sigma }_{\kappa \kappa } \bm{F}_{obs}^{\prime } + \bm{F}_{est} \bmg{\Sigma }_{\lambda \lambda } \bm{F}_{est}^{\prime } \label{Ftilde}
\end{eqnarray}
is the covariance matrix of the common component. Let $\Pz = \bmg{\Pi}(\bmg{\psi}^{0})$ denote the value of $\bmg{\Pi}$ at the true value. We remove the moving average part by the fixed nonsingular matrix $(\Pz)^{-1}$. Specifically, let us define
\begin{eqnarray*}
\bm{C} = \bm{C}( \bmg{\phi}, \bmg{\sigma}_{\kappa \kappa}, \bmg{\sigma}_{\lambda \lambda}) = (\Pz)^{-1} \bm{H}_{cc}  (\Pz)^{-1 \prime} = \{ C_{ts} \}_{t,s=1,...,T}
\end{eqnarray*}
and
\begin{eqnarray}
\bmg{\Omega} &=& \bmg{\Omega}(\bmg{\psi},\bmg{\sigma}_{vv}) = (\Pz)^{-1} \left( \bmg{\Pi} \bmg{\Sigma}_{vv} \bmg{\Pi}^{\prime} \right) (\Pz)^{-1 \prime} \NN \\
 &=& \left( \bm{I}_T + \bmg{\Gamma} \right) \bmg{\Sigma}_{vv} \left( \bm{I}_T + \bmg{\Gamma} \right)^{\prime}, \label{CplusOmega}
\end{eqnarray}
where\footnote{Both $\Pz$ and $\bmg{\Pi}(\bmg{\psi})$ are lower triangular Toeplitz matrices, that is, lower triangular matrices whose elements are constant along each diagonal, and so is $(\Pz)^{-1}$ by Lemma \ref{lemS_MA}(a). The product of two lower triangular Toeplitz matrices is again a lower triangular Toeplitz matrix.}
\begin{eqnarray}
\bmg{\Gamma} &=& \bmg{\Gamma}(\bmg{\psi}) = (\Pz)^{-1} \bmg{\Pi}(\bmg{\psi}) - \bm{I}_T = \left[  \begin{array}{ccccc}
  0 &  &  &  &   \bm{0} \\
  \gamma_{1} & 0 &  &  &    \\
  \gamma_{2} & \gamma_1 & 0 &  &  \\
  \vdots & \ddots  &  \ddots & \ddots  &  \\
  \gamma_{T-1} &   \cdots  & \gamma_{2} & \gamma_1 & 0
  \end{array}
\right]. \label{defGamma}
\end{eqnarray}
Note that $\bmg{\Gamma} = \bm{0}$ when $\bmg{\psi}=\bmg{\psi}^0$. 
Thus $\bm{C}$ and $\bmg{\Omega}$ are the covariance matrices of the common component and of the idiosyncratic part after the moving average part is removed. Using these, we have
\begin{eqnarray}
\bm{H}_{\eps \eps}^{\dag} (\bmg{\theta}_{\eps \eps}) = (\Pz)^{-1} \bm{H}_{\eps \eps}(\bmg{\theta}_{\eps \eps}) (\Pz)^{-1 \prime} = \bm{C} + \bmg{\Omega}. \label{HCO}
\end{eqnarray}
As displayed in (\ref{defGamma}), $\bmg{\Gamma}$ is strictly lower triangular and all the elements on its $k$th subdiagonal are equal to a common parameter $\gamma_k$, $(k=1,...,T-1)$, so that its $(t,s)$ element is $\gamma_{t-s}$ for $t>s$ and $\bmg{\Gamma}$ is determined by $\bmg{\gamma}=\left( \gamma_1,...,\gamma_{T-1} \right)'$. 

Equivalently, we have $\bmg{\Pi}(\bmg{\psi}) = \Pz \left( \bm{I}_T + \bmg{\Gamma}(\bmg{\psi}) \right)$, so that $\bm{I}_T + \bmg{\Gamma}(\bmg{\psi})$ is the moving average operator of a candidate value $\bmg{\psi}$ \textit{relative to} that of the true value. Filtering the error $\bmg{\Pi}(\bmg{\psi}) \bm{v}_i$ by $(\Pz)^{-1}$ leaves $\left( \bm{I}_T + \bmg{\Gamma}(\bmg{\psi}) \right) \bm{v}_i$, whose $t$th element is $v_{it} + \sum_{k=1}^{t-1} \gamma_k v_{i,t-k}$. Thus $\gamma_k$ measures the discrepancy between $\bmg{\psi}$ and $\bmg{\psi}^{0}$ at lag $k$. It is zero for every $k$ exactly when $\bmg{\psi}=\bmg{\psi}^{0}$, in which case the filter removes the moving average part completely and leaves $\bm{v}_i$.

The differential of $\bm{C}$ is given by
\begin{eqnarray}
\dif \bm{C} = (\Pz)^{-1} \left( \dif \bm{H}_{cc} \right) (\Pz)^{-1 \prime} = \left\{ \dif C_{ts} \right\}_{t,s=1,...,T}, \label{dC}
\end{eqnarray}
where
\begin{eqnarray}
\dif \bm{H}_{cc} = \bm{F}_{obs} \left( \dif \bmg{\Sigma }_{\kappa \kappa } \right) \bm{F}_{obs}^{\prime} + \left( \dif \bm{F}_{est} \right) \bmg{\Sigma}_{\lambda \lambda}^{0} \bm{F}_{est}^{0 \prime} + \bm{F}_{est}^{0} \bmg{\Sigma}_{\lambda \lambda}^{0} \left( \dif \bm{F}_{est} \right)^{\prime} + \bm{F}_{est}^{0} \left( \dif \bmg{\Sigma}_{\lambda \lambda} \right) \bm{F}_{est}^{0 \prime}, \label{dG}
\end{eqnarray}
where $\dif \bm{F}_{est} = \left[ \left( \dif \bmg{\Phi} \right)^{\prime}, \bm{0} \right]^{\prime}$ is the differential of $\bm{F}_{est}(\bmg{\phi})$. 
Note that $\dif \bm{C}$ involves the increments $\left( \dif \bmg{\phi},  \dif \bmg{\sigma}_{\kappa \kappa}, \dif \bmg{\sigma}_{\lambda \lambda} \right)$ of the parameters of the common component only.

Next, let us consider the differential of $\bmg{\Omega}$. Differentiating (\ref{CplusOmega}) at the true value with $\bmg{\psi}=\bmg{\psi}^0$, which implies $\bmg{\Gamma}=\bm{0}$, gives
\begin{eqnarray}
\dif \bmg{\Omega} = \left( \dif \bmg{\Gamma} \right) \bmg{\Sigma}_{vv}^{0} + \bmg{\Sigma}_{vv}^{0} \left( \dif \bmg{\Gamma} \right)^{\prime} + \dif \bmg{\Sigma}_{vv} = \left\{ \dif \Omega_{ts} \right\}_{t,s=1,...,T}.  \label{dOmega}
\end{eqnarray}
Since $\dif \bmg{\Gamma}$ is strictly lower triangular with $(t,s)$ element $\dif \gamma_{t-s}$ for $t>s$, and $\bmg{\Sigma}_{vv}^{0}$ and $\dif \bmg{\Sigma}_{vv}$ are diagonal, we have
\begin{eqnarray}
\dif \Omega_{ts} = \left\{
\begin{array}{cl}
\left( \dif \gamma_{t-s} \right) \sigma_{vv,s}^{0} & (t>s) \\
\dif \sigma_{vv,t} & (t=s) \\
\left( \dif \gamma_{s-t} \right) \sigma_{vv,t}^{0} & (t<s)
\end{array}
\right. .
\end{eqnarray}
It is worth noting that the moving average increments $\dif \gamma_j,(j=1,...,T-1)$ affect only the elements off the diagonal and the idiosyncratic variance increments $\dif \sigma_{vv,t},(t=1,...,T)$ appear only on the diagonal. This separation is a consequence of evaluating at the true value and of choosing the transformation $(\Pz)^{-1}$ accordingly.

The differential of (\ref{HCO}) at the true value  is then given by
\begin{eqnarray*}
\dif \bm{H}_{\eps \eps}^{\dag} = (\Pz)^{-1} \left( \dif \bm{H}_{\eps \eps} \right) (\Pz)^{-1 \prime} = \dif \bm{C} + \dif \bmg{\Omega} = \left\{ \dif C_{ts} + \dif \Omega_{ts} \right\}_{t,s=1,...,T},
\end{eqnarray*}
where $\dif \bm{C}$ and $\dif \bmg{\Omega}$ are given in (\ref{dC}) and (\ref{dOmega}).  Also, note that among $\dif \bmg{\theta}_{\eps \eps}$, $\dif \bm{C}$ involves only $\left( \dif \bmg{\phi}, \dif \bmg{\sigma}_{\kappa \kappa}, \dif \bmg{\sigma}_{\lambda \lambda} \right)$, and $\dif \bmg{\Omega}$ involves only $\left( \dif \bmg{\psi}, \dif \bmg{\sigma}_{vv} \right)$ and there is no overlap between $\dif \bm{C}$ and $\dif \bmg{\Omega}$.
Therefore, Statement 1 can be rewritten as
\begin{eqnarray}
 \textbf{Statement 2.} && \dif \bm{H}_{\eps \eps}^{\dag} =  (\Pz)^{-1} \left( \dif \bm{H}_{\eps \eps} \right) (\Pz)^{-1 \prime} = \dif \bm{C} + \dif \bmg{\Omega} = \bm{0} \NN \\
 \hspace{5mm} && \text{holds only when } \ \left( \dif \bmg{\phi}', \dif \bmg{\sigma}_{\kappa \kappa}', \dif \bmg{\sigma}_{\lambda \lambda}' \right)' = \bm{0} \ \text{ and } \ \left( \dif \bmg{\psi}', \dif \bmg{\sigma}_{vv}' \right)' = \bm{0}. \label{offset}
\end{eqnarray}

If $\left( \dif \bmg{\phi}', \dif \bmg{\sigma}_{\kappa \kappa}', \dif \bmg{\sigma}_{\lambda \lambda}' \right)' = \bm{0}$  and $\left( \dif \bmg{\psi}', \dif \bmg{\sigma}_{vv}' \right)' = \bm{0}$ hold, then, we have $\dif \bm{C} = \bm{0}$ and  $\dif \bmg{\Omega} = \bm{0}$ and Statement 2 straightforwardly holds. However, we cannot rule out the case $\dif \bm{C} + \dif \bmg{\Omega} = \bm{0}$ with  $\dif \bm{C} \neq \bm{0}$ and $\dif \bmg{\Omega} \neq \bm{0}$ for some $t$ and $s$. More precisely,  $\dif C_{ts} + \dif \Omega_{ts} ={0}$ may hold with $\dif C_{ts} \neq 0$ and $\dif \Omega_{ts} \neq 0$.
Thus, to establish Statement 2, such cancellation needs to be ruled out. For this, we make two assumptions. The first assumption focuses on the elements below the diagonal and associated with the serial correlation part $\dif \bmg{\gamma}$.  The second assumption is associated with the common component.

\medskip
\noindent
Suppose that $\dif \bm{H}_{\eps \eps}^{\dag} = \dif \bm{C} + \dif \bmg{\Omega} = \bm{0}$ and consider the elements below the diagonal,
\begin{eqnarray}
\dif C_{ts} + \left( \dif \gamma_{t-s} \right) \sigma_{vv,s}^{0} = 0, \qquad 1 \le s < t \le T. \label{eqC_ts}
\end{eqnarray}
The idiosyncratic variances $\dif \sigma_{vv,t}$ do not appear in these equations, since they enter $\dif \bmg{\Omega}$ on the diagonal only. The unknowns are the increments of the parameters of the common component in $\dif C_{ts}$ and $\dif \bmg{\gamma}$. The first assumption states that (\ref{eqC_ts}) cannot hold for all $s$ and $t$ with $1 \le s < t \le T$ unless $\dif \bmg{\gamma} = \bm{0}$.

\begin{assumptionMAID} \label{assMAID}
There exists no increment $\dif \bmg{\theta}_{\eps \eps}$ with $\dif \bmg{\gamma} \neq \bm{0}$ such that $\dif C_{ts} + \dif \Omega_{ts} = 0$ for all $s$ and $t$ with $1 \le s < t \le T$.
\end{assumptionMAID}

\noindent

Assumption \ref{assMAID} is imposed only on  $\dif \bmg{\gamma}$. Since the idiosyncratic variances $ \sigma_{vv,s}^{0}$ are positive, $\dif \bmg{\gamma} \neq \bm{0}$ implies that $\dif \Omega_{ts} = \left( \dif \gamma_{t-s} \right) \sigma_{vv,s}^{0} \neq 0$ for some $t>s$. Hence, when the equations hold, it also implies that $\dif C_{ts} \neq 0$ for the same $(t,s)$.

We now use Assumption \ref{assMAID} to simplify Statement 2. Let $\dif \bmg{\theta}_{\eps \eps}$ be an increment with $\dif \bm{H}_{\eps \eps}^{\dag} = \bm{0}$, as supposed above. The elements of $\dif \bm{H}_{\eps \eps}^{\dag}$ below the diagonal then satisfy (\ref{eqC_ts}), so that Assumption \ref{assMAID} gives $\dif \bmg{\gamma} = \bm{0}$. Since $\dif \bmg{\gamma} = \bm{A} \dif \bmg{\psi}$ with the nonsingular matrix $\bm{A}$ of Lemma \ref{lemS_MA}(c), this means $\dif \bmg{\psi} = \bm{0}$. Hence every increment with $\dif \bm{H}_{\eps \eps}^{\dag} = \bm{0}$ has $\dif \bmg{\psi} = \bm{0}$, and it suffices to consider increments with $\dif \bmg{\psi} = \bm{0}$. For such an increment, we have $\dif \bmg{\gamma} = \bm{0}$, so that $\dif \bmg{\Gamma} = \bm{0}$ and $\dif \bmg{\Omega} = \dif \bmg{\Sigma}_{vv}$ by (\ref{dOmega}). Therefore we have
\begin{eqnarray}
\dif \bm{H}_{\eps \eps}^{\dag} =   \dif \bm{C} + \dif \bmg{\Sigma}_{vv} = \left\{
\begin{array}{cc}
\left\{ \dif C_{tt} + \dif {\sigma}_{vv,t} \right\} & s=t  \\
\left\{ \dif C_{ts}  \right\}&  s \neq t
\end{array}
\right.
\end{eqnarray}
where $\dif \bm{C}$ involves $\left( \dif \bmg{\phi}, \dif \bmg{\sigma}_{\kappa \kappa}, \dif \bmg{\sigma}_{\lambda \lambda} \right)$ and $\dif \bmg{\Sigma}_{vv}$ involves only $\dif \bmg{\sigma}_{vv}$.
Thus, under Assumption \ref{assMAID}, Statement 2 reduces to the following statement on the increments with $\dif \bmg{\psi} = \bm{0}$.
\begin{eqnarray}
 \textbf{Statement 3.} && \text{For an increment with } \dif \bmg{\psi} = \bm{0}, \ \dif \bm{C} + \dif \bmg{\Sigma}_{vv} = \bm{0}  \NN \\
 \hspace{5mm} && \text{holds only when } \ \left( \dif \bmg{\phi}', \dif \bmg{\sigma}_{\kappa \kappa}', \dif \bmg{\sigma}_{\lambda \lambda}' \right)' = \bm{0} \ \text{ and } \, \dif \bmg{\sigma}_{vv} = \bm{0}.
\end{eqnarray}
 Since $\dif \bmg{\Sigma}_{vv}$ is diagonal, the non-diagonal elements of $\dif \bm{C} + \dif \bmg{\Sigma}_{vv}=\bm{0}$ give $\dif C_{ts} = 0$ for all $s \neq t$, ensuring that $\dif \bm{C}$ is diagonal. As in the previous case, we may have $\dif C_{tt} + \dif {\sigma}_{vv,t} =0$ with $\dif C_{tt} \neq 0$ and $\dif {\sigma}_{vv,t} \neq 0$ for $t=1,...,T$, which does not meet Statement 3. The second assumption excludes this.
\begin{assumptionVARID} \label{assVARID}
There exists no increment $\dif \bmg{\theta}_{\eps \eps}$ such that $\dif \bm{C}$ is diagonal and different from $\bm{0}$.
\end{assumptionVARID}
Under this assumption, we obtain $\dif \bm{C} = \bm{0}$ and $\dif \bmg{\Sigma}_{vv} = \bm{0}$, and hence $\dif \bm{H}_{cc} = \bm{0}$ by (\ref{dC}). Then, using Lemma \ref{lemS_A}, which requires $\bm{F}^{0}$ to have full column rank, we have $\left( \dif \bmg{\phi}, \dif \bmg{\sigma}_{\kappa \kappa}, \dif \bmg{\sigma}_{\lambda \lambda} \right)=\bm{0}$. Sufficient conditions that ensure Assumption \ref{assVARID} are provided below. 

\bigskip

The following theorem provides the identification result for the general specification $\eps_{it}=\eps_{it}^{G}$.

\begin{theoremS} \label{thm1_GEN}
Let us consider $\bm{H}_{\eps \eps}(\bmg{\theta}_{\eps \eps})$ given in (\ref{eps_var}) for $\eps_{it}=\eps_{it}^{G}$, where its Jacobian matrix $\bm{D}_{\eps \eps}^{{\theta}_{\eps \eps}}(\bmg{\theta}_{\eps \eps})$ is given in (\ref{D_eps_eps}), and let Assumption \ref{assERRG} hold. Suppose that $\bm{F}^{0}=\left[ \bm{F}_{obs}, \bm{F}_{est}(\bmg{\phi}^{0}) \right]$ has full column rank. Then, $\bm{D}_{\eps \eps}^{{\theta}_{\eps \eps}^{0}} = \bm{D}_{\eps \eps}^{{\theta}_{\eps \eps}}(\bmg{\theta}_{\eps \eps}^{0})$ has full column rank if and only if Assumptions \ref{assMAID} and \ref{assVARID} hold.
\end{theoremS}
The proof is given in Section \ref{proof_thm1_GEN}. 

\bigskip

Given the full column rank of $\bm{F}^{0}$, Assumptions \ref{assMAID} and \ref{assVARID} are thus not only sufficient but also necessary. If either of them fails, the idiosyncratic variances, which enter $\dif \bm{H}_{\eps \eps}^{\dag}$ on the diagonal only, can be chosen so as to cancel the diagonal elements, and this yields a nonzero increment with $\dif \bm{H}_{\eps \eps} = \bm{0}$.

\begin{remarkS}{\normalfont \label{rem_MAID}
There are cases in which Assumption \ref{assMAID} fails when the lag order of the moving average part is $T-1$. Suppose that $\bmg{\iota}_T$ is a column of $\bm{F}_{obs}$, as in the specification with additive individual effects, and that the idiosyncratic errors are serially uncorrelated and homoskedastic in the first $T-1$ periods, that is, $\bmg{\psi}^{0} = \bm{0}$ and $\sigma_{vv,1}^{0} = \cdots = \sigma_{vv,T-1}^{0} = \sigma_{v}^{2}$. Then $\bmg{\Pi}^{0} = \bm{I}_T$, so that $\dif \gamma_j = \dif \psi_j$. Consider the increment that changes the variance of the element of $\bmg{\kappa}_i$ corresponding to $\bmg{\iota}_T$ by $c \neq 0$ and leaves the other parameters of the common component unchanged, so that $\dif \bm{C} = c \, \bmg{\iota}_T \bmg{\iota}_T'$. The remaining elements of this increment are $\dif \psi_j = -c/\sigma_{v}^{2}$ for $j=1,...,T-1$ and $\dif \sigma_{vv,t} = -c$ for $t=1,...,T$. Since $\dif \gamma_j = -c/\sigma_{v}^{2}$ for all $j$ and $\sigma_{vv,s}^{0} = \sigma_{v}^{2}$ for $s \le T-1$, (\ref{dOmega}) gives
\begin{equation*}
\dif \Omega_{ts} = \left\{ \begin{array}{cl} -(c/\sigma_{v}^{2}) \, \sigma_{vv,s}^{0} = -c & (t>s) \\ \dif \sigma_{vv,t} = -c & (t=s) \\ -(c/\sigma_{v}^{2}) \, \sigma_{vv,t}^{0} = -c & (t<s) \end{array} \right.,
\end{equation*}
that is, $\dif \bmg{\Omega} = -c \, \bmg{\iota}_T \bmg{\iota}_T'$. Hence $\dif \bm{H}_{\eps \eps}^{\dag} = \dif \bm{C} + \dif \bmg{\Omega} = \bm{0}$ although $\dif \bmg{\gamma} \neq \bm{0}$, so that Assumption \ref{assMAID} fails and $\bm{D}_{\eps \eps}^{{\theta}_{\eps \eps}^{0}}$ does not have full column rank. Since $\dif \bm{H}_{\eps \eps}^{\dag}$ is the first-order change in $\bm{H}_{\eps \eps}^{\dag}$, a change in the variance of the individual effects is thus offset, to first order, by a moving average process whose coefficients are all equal to $-c/\sigma_{v}^{2}$, together with a change of $-c$ in the idiosyncratic variances. This case can be excluded by truncating the moving average part at a lag $q \le T-2$, that is, by imposing $\psi_j = 0$ for $j > q$. Then the $(T,1)$ element of $\dif \bmg{\Omega}$ is zero, so that the $(T,1)$ element of $\dif \bm{C} + \dif \bmg{\Omega} = \bm{0}$ gives $\dif C_{T1} = c = 0$. Hence, when $\bmg{\iota}_T$ is a column of $\bm{F}_{obs}$ and the idiosyncratic errors may be serially uncorrelated, the lag order of the moving average part should be smaller than $T-1$.
}\end{remarkS}

\begin{remarkS}{\normalfont \label{rem_MAID2}
The failure of Assumption \ref{assMAID} in Remark \ref{rem_MAID} does not mean that $\bmg{\theta}_{\eps \eps}^{0}$, and hence $\bmg{\theta}^{0}$, is not identified. In fact, $\bmg{\theta}_{\eps \eps}^{0}$ is locally identified from $\bm{H}_{\eps \eps}$. The increment in Remark \ref{rem_MAID} does not contradict this identification, because it keeps $\bm{H}_{\eps \eps}$ unchanged only to first order. When $\bmg{\theta}_{\eps \eps}$ moves from $\bmg{\theta}_{\eps \eps}^{0}$ in the direction of this increment, the first-order change in $\bm{H}_{\eps \eps}$ is zero, but the second-order change is not. The identification of $\bmg{\theta}_{\eps \eps}^{0}$ therefore cannot be established from $\bm{D}_{\eps \eps}^{{\theta}_{\eps \eps}^{0}}$, which describes only the first-order change in $\bm{H}_{\eps \eps}$, but follows from the terms up to second order. We show this for $\eps_{it} = \kappa_i + \zeta_{it}$ with $T = 3$, for which $\bm{H}_{\eps \eps}(\bmg{\theta}_{\eps \eps}) = \sigma_{\kappa\kappa} \bmg{\iota}_3 \bmg{\iota}_3' + \bmg{\Pi} \bmg{\Sigma}_{vv} \bmg{\Pi}'$ with
\begin{equation*}
\bmg{\Pi} = \left[ \begin{array}{ccc} 1 & 0 & 0 \\ \psi_1 & 1 & 0 \\ \psi_2 & \psi_1 & 1 \end{array} \right].
\end{equation*}
For $T > 3$, the same argument applies to the first three periods. As in Remark \ref{rem_MAID}, we have $\bmg{\Pi}^{0} = \bm{I}_3$, so that $\bm{H}_{\eps \eps}(\bmg{\theta}_{\eps \eps}^{0}) = \sigma_{\kappa\kappa}^{0} \bmg{\iota}_3 \bmg{\iota}_3' + \bmg{\Sigma}_{vv}^{0}$ with $\bmg{\Sigma}_{vv}^{0} = \diag(\sigma_{v}^{2}, \sigma_{v}^{2}, \sigma_{vv,3}^{0})$. Suppose that the variance of $\kappa_i$ changes from $\sigma_{\kappa\kappa}^{0}$ to $\sigma_{\kappa\kappa}^{0} + c$. Then $\bm{H}_{\eps \eps}(\bmg{\theta}_{\eps \eps}) = \bm{H}_{\eps \eps}(\bmg{\theta}_{\eps \eps}^{0})$ holds if and only if $(\sigma_{\kappa\kappa}^{0} + c) \bmg{\iota}_3 \bmg{\iota}_3' + \bmg{\Pi} \bmg{\Sigma}_{vv} \bmg{\Pi}' = \sigma_{\kappa\kappa}^{0} \bmg{\iota}_3 \bmg{\iota}_3' + \bmg{\Sigma}_{vv}^{0}$, that is,
\begin{equation*}
\bmg{\Pi} \bmg{\Sigma}_{vv} \bmg{\Pi}' = \bmg{\Sigma}_{vv}^{0} - c \, \bmg{\iota}_3 \bmg{\iota}_3' = \left[ \begin{array}{ccc} \sigma_{v}^{2} - c & -c & -c \\ -c & \sigma_{v}^{2} - c & -c \\ -c & -c & \sigma_{vv,3}^{0} - c \end{array} \right].
\end{equation*}
Since $\bmg{\Pi}$ is lower triangular with unit diagonal and $\bmg{\Sigma}_{vv}$ is diagonal, the left-hand side is an $\mathrm{LDL}'$ decomposition of the right-hand side. This decomposition is unique because the right-hand side is positive definite for small $c$, so that $\bmg{\Pi}$ must equal
\begin{equation*}
\bm{L}(c) = \left[ \begin{array}{ccc} 1 & 0 & 0 \\ -\dfrac{c}{\sigma_{v}^{2} - c} & 1 & 0 \\ -\dfrac{c}{\sigma_{v}^{2} - c} & -\dfrac{c}{\sigma_{v}^{2} - 2c} & 1 \end{array} \right].
\end{equation*}
The $(2,1)$ and $(3,2)$ elements of $\bmg{\Pi}$ are both $\psi_1$, whereas those of $\bm{L}(c)$ differ unless $c = 0$. Hence $c = 0$, and the same uniqueness gives $\bmg{\Pi} = \bm{I}_3$ and $\bmg{\Sigma}_{vv} = \bmg{\Sigma}_{vv}^{0}$, that is, $\bmg{\theta}_{\eps \eps} = \bmg{\theta}_{\eps \eps}^{0}$. The proof of Theorem \ref{thm2_PRE}, which follows that of Theorem \ref{thm1} in Section \ref{proof_thm1}, uses Assumption \ref{assJAC} only through Lemma \ref{lemI_loc}, to obtain this result. Therefore, the proof goes through with this result in place of Assumption \ref{assJAC}, so that $\bmg{\theta}^{0}$ is locally identified under the remaining assumptions of Theorem \ref{thm2_PRE}.

To see why the increment in Remark \ref{rem_MAID} keeps $\bm{H}_{\eps \eps}$ unchanged only to first order, we expand the $(2,1)$ and $(3,2)$ elements of $\bm{L}(c)$ in $c$. They agree to first order,
\begin{equation*}
-\frac{c}{\sigma_{v}^{2} - c} = -\frac{c}{\sigma_{v}^{2}} - \frac{c^{2}}{\sigma_{v}^{4}} + O(c^{3}), \qquad -\frac{c}{\sigma_{v}^{2} - 2c} = -\frac{c}{\sigma_{v}^{2}} - \frac{2c^{2}}{\sigma_{v}^{4}} + O(c^{3}),
\end{equation*}
and their common first-order term $-c/\sigma_{v}^{2}$ is the increment $\dif \psi_1$ in Remark \ref{rem_MAID}. They differ at second order. Thus $\bmg{\theta}_{\eps \eps}^{0}$ is identified from the terms up to second order, but not from the first-order terms alone, and hence $\bm{D}_{\eps \eps}^{{\theta}_{\eps \eps}^{0}}$ does not have full column rank. This rank deficiency matters for the asymptotic distribution, since Theorem \ref{thm3} requires Assumption \ref{assJAC}, that is, the full column rank of $\bm{D}_{\eps \eps}^{{\theta}_{\eps \eps}^{0}}$. The truncation recommended in Remark \ref{rem_MAID} is therefore needed for the asymptotic distribution, not for identification.
}\end{remarkS}

\bigskip

Both assumptions are stated in terms of increments. For Assumption \ref{assVARID}, sufficient conditions that involve the factor matrix only are given next.

\subsubsection{A sufficient condition for Assumption \ref{assVARID}} \label{sec_varid}

Assumption \ref{assVARID} is stated in terms of the differential $\dif \bm{C}$, and is therefore not easy to check directly. The following condition, which involves the factor matrix only, is sufficient for it and can be verified by inspecting a single matrix. It is stated in terms of the factor matrix after the moving average part has been removed,
\begin{eqnarray}
\Ft = \left[ \Ft_{obs}, \Ft_{est} \right] = (\Pz)^{-1} \bm{F}^{0}, \qquad \Ft_{obs} = (\Pz)^{-1} \bm{F}_{obs}, \qquad \Ft_{est} = (\Pz)^{-1} \bm{F}_{est}(\bmg{\phi}^{0}), \label{Ftdef}
\end{eqnarray}
which is the factor matrix of the transformed error, since $(\Pz)^{-1}\bmg{\eps}_i = \Ft \bmg{\eta}_i + \bm{v}_i$ at the true value. In the factor analysis model for $(\Pz)^{-1}\bmg{\eps}_i$, the $T$ periods play the role of the observed variables, so that $\Ft$ plays the role of the loading matrix.

We first provide the definition of {\it row deletion condition}.
\begin{definition}
Let us say that a $T \times m$ matrix $\bm{A}$ satisfies the \textit{row deletion condition} if, for every $t=1,...,T$, there exist two disjoint sets $\mathcal{A}_t$ and $\mathcal{B}_t$ of $m$ rows each, neither containing the $t$th row, such that the $m \times m$ matrices $\bm{A}_{\mathcal{A}_t}$ and $\bm{A}_{\mathcal{B}_t}$ formed from these rows are nonsingular.
\end{definition}

\begin{assumptionAR} \label{assAR}
 We assume that the matrix $\Ft$ of (\ref{Ftdef}) satisfies the row deletion condition.
\end{assumptionAR}

\bigskip

\noindent
This is the row deletion condition of \citet[Theorem 5.1]{Anderson_Rubin_1956}. It is sufficient but not necessary for Assumption \ref{assVARID}, and it requires $T \ge 2m+1$, where $m$ is the number of columns of $\Ft$. 
By Lemma \ref{lemS_VAR}(a), Assumption \ref{assAR} implies Assumption \ref{assVARID} and the full column rank of $\bm{F}^{0}$, so that, by Theorem \ref{thm1_GEN}, Assumptions \ref{assAR} and \ref{assMAID} together are sufficient for the full column rank of $\bm{D}_{\eps \eps}^{{\theta}_{\eps \eps}^{0}}$.

When there are no estimated factors, so that $\dif \bm{C} = \Ft_{obs} \left( \dif \bmg{\Sigma }_{\kappa \kappa } \right) \Ft_{obs}^{\prime}$ from (\ref{dG}) and (\ref{dC}), the following weaker condition is sufficient (Lemma \ref{lemS_VAR}(b)). In particular, it does not require $T \ge 2m_{obs}+1$. 

\begin{assumptionOBS} \label{assOBS}
The $T \times (m_{obs}+1)$ matrix $\left[ \bm{F}_{obs}, \bmg{\pi}_t^{0} \right]$ has full column rank for all $t=1,...,T$, where $\bmg{\pi}_t^{0}$ is the $t$th column of $\bmg{\Pi}^0$.
\end{assumptionOBS}
Note that this assumption implies that $\bm{F}_{obs}$ has full column rank.

\bigskip

\noindent
\subsubsection{Other specifications of the error term} \label{sec_cases}

Each of the remaining six specifications is obtained from $\eps_{it}^{G}$ by deleting a group of parameters, hence corresponding columns of $\bm{D}_{\eps \eps}^{{\theta}_{\eps \eps}^{0}}$. The sufficiency part of Theorem \ref{thm1_GEN} therefore remains valid for them, since deleting columns preserves full column rank. However, the required conditions become stronger than necessary. First, when the idiosyncratic errors are serially uncorrelated, Assumption \ref{assMAID} is not needed since $\dif \bmg{\Gamma}=\bm{0}$.  Second, when there are no estimated factors, Assumption \ref{assAR} can be replaced by the weaker Assumption \ref{assOBS}. In each specification, $\Ft$ reduces to the columns that correspond to the factors actually present. The resulting conditions are collected in the following corollary.

\begin{corollaryS} \label{cor_cases}
Let Assumption \ref{assERRG} hold. Then, $\bm{D}_{\eps \eps}^{{\theta}_{\eps \eps}^{0}}$ has full column rank under the following conditions.
\begin{itemize}
\item[(a)] For $\eps_{it}=\eps_{it}^{A}$, $T \ge 2$.
\item[(b)] For $\eps_{it}=\eps_{it}^{B}$, Assumption \ref{assOBS} with $\bmg{\pi}_t^{0}=\bm{i}_t$, that is, $\left[ \bm{F}_{obs}, \bm{i}_t \right]$ has full column rank for $t=1,...,T$.
\item[(c)] For $\eps_{it}=\eps_{it}^{C}$, Assumptions \ref{assOBS} and \ref{assMAID}.
\item[(d)] For $\eps_{it}=\eps_{it}^{D}$, Assumption \ref{assAR} with $\Ft = \bm{F}_{est}^{0}$.
\item[(e)] For $\eps_{it}=\eps_{it}^{E}$, Assumption \ref{assAR} with $\Ft = \Ft_{est}$, and Assumption \ref{assMAID}.
\item[(f)] For $\eps_{it}=\eps_{it}^{F}$, Assumption \ref{assAR} with $\Ft = \left[ \bm{F}_{obs}, \bm{F}_{est}^{0} \right]$.
\item[(g)] For $\eps_{it}=\eps_{it}^{G}$, Assumption \ref{assAR} with $\Ft = (\Pz)^{-1} \bm{F}^{0}$ as in (\ref{Ftdef}), and Assumption \ref{assMAID}.
\end{itemize}
\end{corollaryS}
The proof is given in Section \ref{proof_cor_cases}.

\bigskip

Since $\bm{D}_{\eps \eps}^{{\theta}_{\eps \eps}^{0}}$ has $T(T+1)/2$ rows and $\dim(\bmg{\theta}_{\eps \eps})$ columns, its full column rank requires the order condition $\dim(\bmg{\theta}_{\eps \eps}) \le T(T+1)/2$. With a moving average part, this condition is not implied by Assumption \ref{assAR}. For example, for $\eps_{it}^{E}$ with $m_{est}=1$, we have $\dim(\bmg{\theta}_{\eps \eps}) = 3T-1$, so that $T \ge 5$ is required, whereas Assumption \ref{assAR} requires only $T \ge 3$. When the order condition fails, Assumption \ref{assMAID} fails under Assumption \ref{assAR}.

\bigskip

\subsection{Identification of $\bmg{\theta}^0$}
The rank condition of Section \ref{sec_ZERO} is adapted to the specifications of $\eps_{it}$ as follows.
\begin{assumptionRKXEGG} \label{assRKXEGG}
Assumption \ref{assRKXEG} holds with $\bm{F}^{0}$ and $\bmg{\Pi}^{0}$ of the specification of $\eps_{it}$ at hand, that is, with $\bm{F}^{0} = \bmg{\iota}_T$ for $\eps_{it}^{A}$, $\bm{F}^{0} = \bm{F}_{obs}$ for $\eps_{it}^{B}$ and $\eps_{it}^{C}$, $\bm{F}^{0} = \bm{F}_{est}^{0}$ for $\eps_{it}^{D}$ and $\eps_{it}^{E}$, and $\bm{F}^{0} = [ \bm{F}_{obs}, \bm{F}_{est}^{0} ]$ for $\eps_{it}^{F}$ and $\eps_{it}^{G}$, and with $\bmg{\Pi}^{0} = \bm{I}_T$ for $\eps_{it}^{A}$, $\eps_{it}^{B}$, $\eps_{it}^{D}$ and $\eps_{it}^{F}$. Here, $m$ denotes the number of columns of $\bm{F}^{0}$, and the cases in (\ref{cases}) are defined with this $m$.
\end{assumptionRKXEGG}

\begin{theoremS} \label{thm2_PRE}
Let us consider the model given by (\ref{model_S}) with errors given by (\ref{eps_S}). Let $\bmg{\theta}^0$ be the true value of $\bmg{\theta}^{j}$ of Section \ref{sec_ZERO}, with $j=exo$, $pre1$, $pre2$, $endo1$ and $endo2$ in Cases Exo, Pre-A, Pre-B, Endo-A and Endo-B, respectively, and with $\bmg{\theta}_{\eps\eps}$ given in (\ref{sig_eps_eps}) for the specification of $\eps_{it}$ at hand. Let Assumptions \ref{assERRG}, \ref{assXG}, \ref{assJAC}, \ref{assRKXEGG} and \ref{assIDN-X} hold. Then, $\bmg{\theta}^{0}$ is locally identified.
\end{theoremS}
In Theorem \ref{thm2_PRE}, as in Theorem \ref{thm1_PRE}, Assumption \ref{assIDN-X} is understood with $\bm{H}_{x\eps}^{\star}(\bmg{\varphi},\bmg{\omega}_{x\eps})$ in (\ref{IDNX2}) replaced by the matrix $\bm{H}_{x\eps}^{j}(\bmg{\varphi},\bmg{\sigma}_{x\eps}^{j})$ of the case at hand. For each specification of $\eps_{it}$, Assumption \ref{assJAC} holds under the conditions of Corollary \ref{cor_cases}. The proof follows that of Theorem \ref{thm1} in Section \ref{proof_thm1}, with the same replacement. The coefficient matrix $\bm{C}_{x\eps}^{j}(\bmg{\varphi})$ of Lemma \ref{lem3_PRE}, which plays the role of $\bmg{\Gamma}_{x\eps}(\bmg{\varphi})$ in that proof, has full column rank under Assumption \ref{assRKXEGG}, and Lemma \ref{lemI_mom} holds with the same replacement and the same proof. 

\newpage

\newpage
\section{General model} \label{sec_GEN}

\subsection{General model specification and examples}
Let us consider the following linear regression model
\begin{eqnarray}
y_{it} &=& \mu_{t}^{0} + \sum_{\ell=1}^{L_y} \alpha_\ell^{0} y_{i,t-\ell}+ \sum_{\ell=0}^{L_1} \beta_{\ell}^{(1)0} x_{i,t-\ell}^{(1)} + \cdots + \sum_{\ell=0}^{L_{K_x}} \beta_{\ell}^{(K_x)0} x_{i,t-\ell}^{(K_x)}  \label{model_general}  \\
 &&  \hspace{40mm} + \gamma^{(1)0} w_i^{(1)} + \cdots + \gamma^{(K_w)0} w_i^{(K_w)} +\eps_{it} \qquad \left(i=1,...,N; t=1,...,T \right) \notag
 \end{eqnarray}
where $y_{i,t-\ell},(\ell=1,...,L_y)$ is the lagged dependent variable, $x_{i,t-\ell}^{(k)}, (k=1,...,K_x, \ell=0,...,L_{k})$ are the time-varying regressors, $\bm{w}_i = \left( w_{i}^{(1)},...,w_{i}^{(K_w)} \right)'$ are the time-invariant regressors and $\eps_{it}$ is given by (\ref{eps_ex}). As in the main body, (\ref{model_general}) describes the data generating process, so its coefficients are true values and carry the superscript $0$.

Many empirically relevant models can be obtained as special cases of (\ref{model_general}). The following models are examples obtained from (\ref{model_general}):
\begin{eqnarray*}
\text{(Static model 1)} &&  y_{it} = \mu_{t}^{0} + \beta^{(1)0} x_{it}^{(1)} + \beta^{(2)0} x_{it}^{(2)} + \eps_{it}, \\
\text{(Static model 2)} &&  y_{it} = \mu_{t}^{0} + \beta^{(1)0} x_{it}^{(1)} + \beta^{(2)0} x_{it}^{(2)} + \gamma^{(1)0} w_{i}^{(1)} + \gamma^{(2)0} w_{i}^{(2)}  + \eps_{it}, \\
\text{(Static model 3)} &&  y_{it} = \mu_{t}^{0} + \beta_{0}^{(1)0} x_{it}^{(1)} + \beta_{1}^{(1)0} x_{i,t-1}^{(1)} +\beta_{0}^{(2)0} x_{it}^{(2)} + \beta_{1}^{(2)0} x_{i,t-1}^{(2)} +   \eps_{it}, \\
\text{(Static model 4)} && y_{it} = \mu_{t}^{0} + \beta_{0}^{(1)0} x_{it}^{(1)} + \beta_{1}^{(1)0} x_{i,t-1}^{(1)} + \beta_{0}^{(2)0} x_{it}^{(2)} + \beta_{1}^{(2)0} x_{i,t-1}^{(2)} + \gamma^{(1)0} w_{i}^{(1)}+ \gamma^{(2)0} w_{i}^{(2)} +  \eps_{it}, \\
\text{(Dynamic model 1)} &&  y_{it} = \mu_{t}^{0} + \alpha_1^{0} y_{i,t-1} + \beta^{(1)0} x_{it}^{(1)} +  \beta^{(2)0} x_{it}^{(2)} + \eps_{it}, \\
\text{(Dynamic model 2)} &&  y_{it} = \mu_{t}^{0} + \alpha_1^{0} y_{i,t-1} + \alpha_2^{0} y_{i,t-2} + \beta^{(1)0} x_{it}^{(1)} + \gamma^{(1)0} w_{i}^{(1)} +  \eps_{it}, \\
\text{(Dynamic model 3)} &&  y_{it} = \mu_{t}^{0} + \alpha_1^{0} y_{i,t-1}  + \beta_0^{(1)0} x_{it}^{(1)}  + \beta_1^{(1)0} x_{i,t-1}^{(1)} +\beta_0^{(2)0} x_{it}^{(2)}  + \beta_1^{(2)0} x_{i,t-1}^{(2)} +  \eps_{it}, \\
\text{(Dynamic model 4)} && y_{it} = \mu_{t}^{0} + \sum_{\ell=1}^{L_y} \alpha_\ell^{0} y_{i,t-\ell}+ \sum_{\ell=0}^{L_1} \beta_{\ell}^{(1)0} x_{i,t-\ell}^{(1)} + \sum_{\ell=0}^{L_{2}} \beta_{\ell}^{(2)0} x_{i,t-\ell}^{(2)}+\bmg{\gamma }^{0\prime }\bm{w}_{i}+\eps_{it}.
\end{eqnarray*}
These illustrative examples are investigated in detail in Section \ref{sec_EXA}. In addition, several empirical models that can be analyzed using the proposed method are provided in Section \ref{sec_example}.

\

For later use, we rewrite the model in vector form as follows:
\begin{eqnarray}
\bm{y}_i = \bmg{\mu}^{0} + \mathcal{X}_i \bmg{\delta}^{0} + \bmg{\eps}_i, \qquad (i=1,...,N) \label{model_calX}
\end{eqnarray}
where $\bm{y}_i=(y_{i1},...,y_{iT})'$, $\bmg{\mu}=\left( \mu_{1},...,\mu_{T} \right)' $, $\bmg{\eps}_i=(\eps_{i1},...,\eps_{iT})'$, \\ $\mathcal{X}_i = \left( \bm{y}_{i,-1},...,\bm{y}_{i,-L_y}, \bm{x}_{i}^{(1)}, \bm{x}_{i,-1}^{(1)},...,\bm{x}_{i,-L_1}^{(1)},..., \ \bm{x}_{i}^{(K_x)}, \bm{x}_{i,-1}^{(K_x)},...,\bm{x}_{i,-L_{K_x}}^{(K_x)}, \bmg{\iota}_T \bm{w}_i'  \right)$, \\
 $\bm{y}_{i,-\ell}=(y_{i,1-\ell},...,y_{i,T-\ell})', (\ell=1,...,L_y)$,  $\bm{x}_{i}^{(k)}= \left( x_{i1}^{(k)},...,x_{iT}^{(k)} \right)', (k=1,...,K_x)$,  $\bm{x}_{i,-\ell}^{(k)} = \left( x_{i,1-\ell}^{(k)},...,x_{i,T-\ell}^{(k)} \right)',(k=1,...,K_x, \ell=1,...,L_k)$, $\bmg{\iota}_T=(1,...,1)'$,  and $\bmg{\delta} = \left( \bmg{\alpha}^{\prime} , \bmg{\beta}^{\prime}, \bmg{\gamma}^{\prime} \right)' $ with $\bmg{\alpha}= \left( \alpha_1,...,\alpha_{L_y} \right)'$, $\bmg{\beta} = \left( \bmg{\beta}^{(1)\dag \prime},...,\bmg{\beta}^{(K_x)\dag  \prime} \right)'$, $\bmg{\beta}^{(k)\dag}= \left( \beta_{0}^{(k)},\beta_{1}^{(k)},...,\beta_{L_k}^{(k)} \right)', (k=1,...,K_x)$, whose true value is $\bmg{\delta}^{0}$. As in the main body, the residual evaluated at a candidate $\bmg{\delta}$ is $\bmg{\eps}_i(\bmg{\delta}) = \bm{y}_i - \bmg{\mu}^{0} - \mathcal{X}_i \bmg{\delta} = \bmg{\eps}_i + \mathcal{X}_i ( \bmg{\delta}^{0}-\bmg{\delta} )$, which coincides with $\bmg{\eps}_i$ only at $\bmg{\delta}=\bmg{\delta}^{0}$. Note that $\mathcal{X}_i$ is a $T \times K_{\mathcal{X}}$ matrix with $K_{\mathcal{X}} = L_y + K_x + \sum_{k=1}^{K_x}L_k+K_w$.

\subsection{Assumptions and preliminary results} \label{secD2}
We provide assumptions and preliminary results associated with the model given by (\ref{model_general}) or (\ref{model_calX}). 

\subsubsection{Assumptions}
We make the following assumptions: 

\begin{assumptionXK} \label{assXK} \thmanchor
\begin{itemize}
\setlength{\itemsep}{0.0cm}
\item[(i)]   For each $k=1,...,K_x$,  $\bm{x}_{i}^{(k)} = \left( x_{i1}^{(k)},...,x_{iT}^{(k)} \right)', (T \times 1)$ has the following decomposition:
\begin{equation*}
\underset{(T \times 1)}{\bm{x}_{i}^{(k)}} = \bmg{\mu }_{x}^{(k)0} +\bmg{\xi }_{x,i}^{(k)}, \qquad (k=1,...,K_x)
\end{equation*}
where $E\left( \bm{x}_{i}^{(k)} \right) =\bmg{\mu}_{x}^{(k)0}$ and $\bmg{\xi}_{x,i}^{(k)}$ is a random vector that is independent over $i$ with $E \left( \bmg{\xi}_{x,i}^{(k)} \right)=\bm{0}$ and finite fourth moments. We also let $\Cov \left( \bm{x}_{i}^{(k)}, \bm{x}_{i}^{(l)} \right) =E\left( \bmg{\xi }_{x,i}^{(k)}\bmg{\xi }_{x,i}^{(l)\prime }\right) =\bmg{\Sigma }_{x^{(k)} x^{(l)}}^{0}, (k,l=1,...,K_x)$.

\item[(ii)]  For each $k=1,...,K_x$, the $k$th regressor $x_{it}^{(k)}$ is strictly exogenous, predetermined or endogenous, defined as follows: 
\begin{eqnarray*}
\text{Strictly exogenous:} \quad \Cov\left( {x}_{it}^{(k)},v_{is} \right) &=&{0} ,\text{ \ \ \ \ \ } (s,t=1,...,T) \notag \\
\text{Predetermined:} \hspace{10mm} \Cov\left( {x}_{it}^{(k)}, v_{is} \right) &=& \left\{ 
\begin{tabular}{ccl}
${\sigma }_{x_{t}v_{s}}^{(k)0}$ & $1 \le t-s \le T-r^{(k)}-1 $ &  \\
${0}$ & \text{otherwise} 
\end{tabular}
\right. ,\notag \\ 
\text{Endogenous:} \hspace{14mm} \Cov\left( {x}_{it}^{(k)}, v_{is} \right) &=& \left\{ 
\begin{tabular}{ccl}
${\sigma }_{x_{t}v_{s}}^{(k)0}$ & $ 0 \le t-s \le T- r^{(k)} -1 $ &  \\
${0}$ & \text{otherwise}  &  \\ 
\end{tabular}
\right., \notag \\ 
\end{eqnarray*}

where $r^{(k)}$ is chosen by the user as in Assumption \ref{assXG}(ii).

\item[(iii)]  The regressor $\bm{x}_{i}^{(k)}$ is allowed to be correlated with $\bmg{\eta}_i$  such that 
\begin{eqnarray*}
 \Cov \left( \bm{x}_{i}^{(k)}, \bmg{\eta}_{i} \right) &=&  \underset{(T \times m)}{\bmg{\Sigma}_{x\eta}^{(k)0}}  = \left[ \begin{array}{cc}
{\bmg{\Sigma}_{x \kappa}^{(k)0}}, & {\bmg{\Sigma}_{x\lambda}^{(k)0}}
\end{array}
 \right] = \left[  
\begin{array}{cc}
\Cov \left( \bm{x}_{i}^{(k)}, \bmg{\kappa}_{i} \right), &  \Cov \left( \bm{x}_{i}^{(k)}, \bmg{\lambda}_{i} \right)
\end{array}
 \right].  
\end{eqnarray*}

\end{itemize}

\end{assumptionXK}

\begin{assumptionYINIG} \label{assYINIG}
Assume that the initial conditions $\bm{y}_{i,ini}=(y_{i,-L_y+1},...,y_{i,-1},y_{i0})',(L_y \times 1)$ have the following form
\begin{eqnarray*}
\underset{(L_y \times 1)}{\bm{y}_{i,ini}} = \bmg{\mu}_{y_{ini}}^{0} + \bmg{\xi}_{y_{ini},i},
\end{eqnarray*}
where $E\left( \bm{y}_{i,ini} \right) = \bmg{\mu}_{y_{ini}}^{0}$, and $\bmg{\xi}_{y_{ini},i}$ is independent over $i$ with $E(\bmg{\xi}_{y_{ini},i}) = \bm{0}$ and finite fourth moments, and
\begin{eqnarray*}
\Cov(\bm{y}_{i,ini},v_{it}) &=& \bm{0}, \qquad (t=1,...,T), \\
\Cov(\bm{y}_{i,ini},\bmg{\eta}_i) &=& \underset{\left( L_y \times m \right) }{\bmg{\Sigma}_{y_{ini} \eta}^{0}}  = \left[ \begin{array}{cc}
{\bmg{\Sigma}_{y_{ini} \kappa}^{0}}, & {\bmg{\Sigma}_{y_{ini}\lambda}^{0}}
\end{array}
 \right] = \left[  
\begin{array}{cc}
\Cov(\bm{y}_{i,ini},\bmg{\kappa}_{i}), &  \Cov(\bm{y}_{i,ini},\bmg{\lambda}_{i})
\end{array}
 \right].  
\end{eqnarray*}
\end{assumptionYINIG}

\begin{assumptionXINIG} \label{assXINIG}
Assume that the initial conditions $\bm{x}_{i,ini}^{(k)} = \left(x_{i,-L_k+1}^{(k)},...,x_{i0}^{(k)} \right)', (L_k \times 1)$ have the following form
\begin{eqnarray*}
\underset{(L_k \times 1)}{\bm{x}_{i,ini}^{(k)}} = \bmg{\mu}_{x_{ini}}^{(k)0} + \bmg{\xi}_{x_{ini},i}^{(k)}, \qquad (k=1,...,K_x)
\end{eqnarray*}
where $E \left( \bm{x}_{i,ini}^{(k)} \right)= \bmg{\mu}_{x_{ini}}^{(k)0}$ and $\bmg{\xi}_{x_{ini},i}^{(k)}$ is independent over $i$ with $E \left( \bmg{\xi}_{x_{ini},i}^{(k)} \right) = \bm{0}$ and finite fourth moments, and
 \begin{eqnarray*}
 \Cov \left( \bm{x}_{i,ini}^{(k)},v_{it} \right) &=& \bm{0}, \qquad (t=1,...,T), \\
 \Cov \left( \bm{x}_{i,ini}^{(k)},\bmg{\eta}_{i} \right) &=&  \underset{(L_k \times m)}{\bmg{\Sigma}_{x_{ini}\eta}^{(k)0}}  = \left[ \begin{array}{cc}
\bmg{\Sigma}_{x_{ini} \kappa}^{(k)0}, & \bmg{\Sigma}_{x_{ini}\lambda}^{(k)0}
\end{array}
 \right] = \left[  
\begin{array}{cc}
\Cov \left( \bm{x}_{i,ini}^{(k)}, \bmg{\kappa}_{i} \right), &  \Cov \left( \bm{x}_{i,ini}^{(k)}, \bmg{\lambda}_{i} \right)
\end{array}
 \right].  
\end{eqnarray*}
\end{assumptionXINIG}

\bigskip

\begin{assumptionWG} \label{assWG} \thmanchor
\begin{itemize}
\setlength{\itemsep}{0.0cm}
\item[(i)] The time-invariant regressor $\bm{w}_{i} = \left( w_{i}^{(1)},...,w_{i}^{(K_w)} \right)'$ has the following decomposition:
\begin{eqnarray*}
\underset{(K_w \times 1)}{\bm{w}_{i}} = \bmg{\mu }_{w}^{0} + \bmg{\xi }_{w,i}\text{, \ \ \ \ \  }
\end{eqnarray*}
where $E\left( \bm{w}_{i}\right) =\bmg{\mu }_{w}^{0}$ and $\bmg{\xi }_{w,i}$ is independent over $i$ with $E(\bmg{\xi }_{w,i})=\bm{0}$ and finite fourth moments. We also assume that
\begin{eqnarray*}
\Cov(\bm{w}_{i},v_{it}) &=& \bm{0}, \ \ (t=1,...,T), \\
\Cov(\bm{w}_{i},\bmg{\eta}_i) &=& \underset{\left( K_w \times m \right) }{\bmg{\Sigma}_{w\eta}^{0}}  = \left[ \begin{array}{cc}
{\bmg{\Sigma}_{w \kappa}^{0}}, & {\bmg{\Sigma}_{w\lambda}^{0}}
\end{array}
 \right] = \left[  
\begin{array}{cc}
\Cov(\bm{w}_{i},\bmg{\kappa}_{i}), &  \Cov(\bm{w}_{i},\bmg{\lambda}_{i})
\end{array}
 \right].
\end{eqnarray*}

\item[(ii)] The $T \times (m+1)$ matrix $[\bm{F}^{0}, \bmg{\iota}_T]$ has full column rank $m+1$.

\end{itemize}

\end{assumptionWG}

\bigskip

Let us define a vector of observations $\bm{z}_i,(p \times 1)$ such that $\bm{z}_i=(\bm{z}_{1i}', \bm{z}_{2i}')'=(\bm{y}_{i}', \bm{z}_{2i}')'$ where $\bm{z}_{2i},(p_2 \times 1)$ includes distinct elements of $\mathcal{X}_i$ excluding those included in $\bm{y}_i$. In the model (\ref{model_general}), $\bm{z}_{2i}$ can be written as $\bm{z}_{2i}=\left( \bm{y}_{i,ini}', \widetilde{\bm{x}}_{i}^{(1)\prime}, \cdots, \widetilde{\bm{x}}_{i}^{(K_x)\prime}, \bm{w}_{i}^{\prime }\right)^{\prime }$ with $\widetilde{\bm{x}}_{i}^{(k)}=\left( \bm{x}_{i,ini}^{(k)\prime},\bm{x}_{i}^{(k)\prime} \right)'((T+L_k) \times 1), (k=1,...,K_x)$. Then, under Assumptions \ref{assXK}, \ref{assYINIG}, \ref{assXINIG} and \ref{assWG}(i),  $\bm{z}_{2i}$ can be decomposed such that 
\begin{eqnarray}
\bm{z}_{2i} = \bmg{\mu}_{z_2}^{0} + \bmg{\xi}_{z_2,i} \label{decomp_z2}
\end{eqnarray}
where $E(\bm{z}_{2i})=\bmg{\mu}_{z_2}^{0} = \left( \bmg{\mu}_{y_{ini}}^{0\prime}, \bmg{\mu}_{\widetilde{x}}^{(1)0\prime },..., \bmg{\mu}_{\widetilde{x}}^{(K_x)0\prime }, \bmg{\mu }_{w}^{0\prime }\right)^{\prime }$ and $\bmg{\xi}_{z_2,i}= \left( \bmg{\xi}_{y_{ini},i}', \bmg{\xi }_{\widetilde{x},i}^{(1) \prime},...,\bmg{\xi }_{\widetilde{x},i}^{(K_x) \prime}, \bmg{\xi }_{w,i}' \right)'$ is the random component of $\bm{z}_{2i}$ with  $\bmg{\mu}_{\widetilde{x}}^{(k)0} = \left( \bmg{\mu}_{x_{ini}}^{(k)0\prime},\bmg{\mu}_{x}^{(k)0\prime} \right)'$ and $\bmg{\xi }_{\widetilde{x},i}^{(k)} = \left( \bmg{\xi }_{x_{ini},i}^{(k) \prime}, \bmg{\xi }_{x,i}^{(k) \prime} \right)'$ for $k=1,...,K_x$. 

\bigskip

As in Section \ref{sec_cov}, the parameter space is such that $\bm{H}_{zz}(\bmg{\theta})$ is positive definite, so that, in particular, $\Var(\bm{z}_{2i})$ is positive definite.

\subsubsection{Latent expression of the model}
Using (\ref{decomp_z2}) under Assumptions \ref{assXK}, \ref{assYINIG}, \ref{assXINIG} and \ref{assWG}(i), the model (\ref{model_calX}) can be equivalently written as 
\begin{equation}
\bm{B}(\bmg{\delta}^{0}) \bm{z}_{i} = \bmg{\mu}_z^{0} + \bm{u}_{i} \label{Bz2}
\end{equation}
where  $\bmg{\mu}_z^{0} = \left( \bmg{\mu}^{0\prime}, \bmg{\mu}_{z_{2}}^{0\prime} \right)^{\prime }$, $\bm{u}_{i}= \left( \bmg{\eps }_{i}', \bmg{\xi }_{z_2,i}' \right)'$. The coefficient matrix $\bm{B}(\bmg{\delta})$, a matrix-valued function of a generic $\bmg{\delta}$, is given by
\begin{eqnarray}
\underset{(p \times p)}{\bm{B}(\bmg{\delta})} = \left[
\begin{array}{cc}
\underset{\left( T\times T\right) }{\bm{B}_{11}(\bmg{\alpha}) } & \underset{\left( T \times p_2 \right) }{\bm{B}_{12}(\bmg{\delta})} \\
\bm{0}_{p_2 \times T} & \bm{I}_{p_2}
\end{array}
\right] = \left[
\begin{array}{c}
\underset{\left( T \times p \right) }{\bm{B}_{1}(\bmg{\delta})} \\
\underset{\left( p_2 \times p\right) }{\bm{B}_{2}}
\end{array}
\right] \label{defB}
\end{eqnarray}
where
\begin{eqnarray*}
  \underset{\left( T\times T\right) }{\bm{B}_{11}(\bmg{\alpha}) } &=&\left[ 
  \begin{array}{cccccc}
  1 &  &  &  &  & \bm{0} \\ 
  -\alpha_{1} & 1 &  &  &  &  \\ 
  \vdots  & \ddots  & \ddots  &  &  &  \\ 
  -\alpha_{L_y} & \cdots  & -\alpha_{1} & 1 &  &  \\ 
  & \ddots  &  &  & \ddots  &  \\ 
  \bm{0} &  & -\alpha_{L_y} & \cdots  & -\alpha_{1} & 1
  \end{array}
  \right], \\
\underset{\left( T \times p_2 \right) }{\bm{B}_{12}(\bmg{\delta})} &=&  
  \left[
\begin{array}{ccc}
\bm{B}_{12}^{\alpha}(\bmg{\alpha}) & \bm{B}_{12}^{\beta}(\bmg{\beta}) & \bm{B}_{12}^{\gamma} (\bmg{\gamma})
\end{array}
\right]  
\end{eqnarray*}
with
\begin{eqnarray*}
  \underset{\left( T \times L_y\right) }{\bm{B}_{12}^{\alpha  }(\bmg{\alpha})} &=& \left[ 
  \begin{array}{cccc}
  -\alpha_{L_y} & -\alpha_{L_y-1} & \cdots  & -\alpha_{1} \\ 
  0 & -\alpha_{L_y} & \cdots  & -\alpha_{2} \\ 
  \vdots  & \ddots  & \ddots  & \vdots  \\ 
  0 & \cdots  & 0 & -\alpha_{L_y} \\
  \vdots &&& \vdots \\
  0 & \cdots && 0 
  \end{array}
  \right], \\
  \underset{\left( T \times p_x \right) }{\bm{B}_{12}^{\beta}(\bmg{\beta})} &=& \left[ \bm{B}_{12}^{\beta^{(1)}},...,  \bm{B}_{12}^{\beta^{(K_x)}} \right], \quad   \underset{\left( T \times (T+L_k) \right) }{\bm{B}_{12}^{\beta^{(k)}}} = \left[ 
  \begin{array}{ccccc}
  -\beta_{L_k}^{(k)} & \cdots & -\beta_{0}^{(k)}  & & \bm{0} \\ 
    & \ddots  & &  \ddots  &   \\ 
  \bm{0} & & -\beta_{L_k}^{(k)} & \cdots & -\beta_{0}^{(k)}   \\ 
  \end{array}
  \right], \quad (k=1,...,K_x) \\ 
 \underset{(T \times K_w)}{\bm{B}_{12}^{\gamma}(\bmg{\gamma})} &=& -(\bmg{\iota}_T \otimes \bmg{\gamma}^{\prime}) 
\end{eqnarray*}
and $p=T+p_2$, $p_2 = L_y + p_x + K_w$, $p_x = \sum_{k=1}^{K_x}(T+L_k)$. We also have
\begin{align}
& \bm{B}_{11}(\bmg{\alpha}^{0}) \bm{y}_{i} + \bm{B}_{12}(\bmg{\delta}^{0}) \bm{z}_{2i} = \bmg{\mu}^{0} + \bmg{\eps}_{i}, \label{eqS26} \\
& \bm{B}_{1}(\bmg{\delta}) \bm{z}_{i} = \bm{y}_i - \mathcal{X}_i \bmg{\delta} = \bmg{\mu}^{0} + \bmg{\eps}_i(\bmg{\delta}), \label{eqS26b}
\end{align}
where (\ref{eqS26b}) holds for any $\bmg{\delta}$.

\subsubsection{Covariance structure of the model}
Let us define the following model-implied covariance matrices:
\begin{eqnarray}
\underset{(L_y \times T)}{\bm{H}_{y_{ini}\eps}}(\bmg{\varphi}, \bmg{\sigma}_{y_{ini} \eta}) &=& \bmg{\Sigma }_{y_{ini}\eta } \bm{F}^{\prime }, \notag \\
\underset{(L_k \times T)}{\bm{H}_{x_{ini}\eps}^{(k)}}(\bmg{\varphi}, \bmg{\sigma}_{x_{ini} \eta}^{(k)}) &=& \bmg{\Sigma }_{x_{ini}\eta }^{(k)} \bm{F}^{\prime }, \quad (k=1,...,K_x), \notag \\ 
\underset{(p_x \times T)}{\bm{H}_{\widetilde{x} \eps}}(\bmg{\varphi}, \bmg{\sigma}_{\widetilde{x} \eps}) &=&   \left[
\begin{array}{c}
\bm{H}_{\widetilde{x} \eps}^{(1)} \left( \bmg{\varphi}, \bmg{\sigma}_{\widetilde{x} \eps}^{(1)} \right) \\
\vdots \\
\bm{H}_{\widetilde{x} \eps}^{(K_x)} \left( \bmg{\varphi}, \bmg{\sigma}_{\widetilde{x} \eps}^{(K_x)} \right) 
\end{array}
\right], \notag \\
\underset{((T+L_k) \times T)}{\bm{H}_{\widetilde{x} \eps}^{(k)}(\bmg{\varphi}, \bmg{\sigma}_{\widetilde{x} \eps}^{(k)})} &=& \left\{
\begin{array}{cl}
\bm{H}_{x\varepsilon }^{(k)} \left( \bmg{\varphi}, \bmg{\sigma}_{x \eps}^{(k)} \right) & \text{for } L_k=0 \\
\left[ 
\begin{array}{c}
\bm{H}_{x_{ini}\eps}^{(k)} \left( \bmg{\varphi}, \bmg{\sigma}_{x_{ini} \eta}^{(k)} \right) \\ 
\bm{H}_{x\varepsilon }^{(k)} \left( \bmg{\varphi}, \bmg{\sigma}_{x \eps}^{(k)} \right)
\end{array}
\right] & \text{for }  L_k \ge 1
\end{array}
\right. ,    \quad (k=1,...,K_x),  \notag \\
\underset{(T \times T)}{\bm{H}_{x \eps }^{(k)}} \left( \bmg{\varphi}, \bmg{\sigma}_{x \eps}^{(k)} \right) &=&  
\begin{dcases}
\bm{H}_{x \eps }^{exo(k)} \left( \bmg{\varphi}, \bmg{\sigma}_{x \eps}^{exo(k)} \right) = \bmg{\Sigma}_{x \eta}^{(k)}\bm{F}'  & \text{for Case Exo} \\
\bm{H}_{x \eps }^{pre1(k)} \left( \bmg{\varphi}, \bmg{\sigma}_{x \eps}^{pre1(k)} \right) = \bmg{\Sigma}_{x \eta}^{(k)}\bm{F}' + \bmg{\Sigma}_{x v}^{pre1(k)} \bmg{\Pi}' & \text{for Case Pre-A} \\
\bm{H}_{x \eps }^{pre2(k)} \left( \bmg{\varphi}, \bmg{\sigma}_{x \eps}^{pre2(k)} \right) = \bmg{\Sigma}_{x \eta}^{pre2(k)}\bm{F}' + \bmg{\Sigma}_{x v}^{pre2(k)} \bmg{\Pi}' + \bmg{\Sigma}_{x \eps}^{pre2(k)} & \text{for Case Pre-B} \\
\bm{H}_{x \eps }^{endo1(k)} \left( \bmg{\varphi}, \bmg{\sigma}_{x \eps}^{endo1(k)} \right) = \bmg{\Sigma}_{x \eta}^{(k)}\bm{F}' + \bmg{\Sigma}_{xv}^{endo1(k)} \bmg{\Pi}' & \text{for Case Endo-A} \\
\bm{H}_{x \eps }^{endo2(k)} \left( \bmg{\varphi}, \bmg{\sigma}_{x \eps}^{endo2(k)} \right) = \bmg{\Sigma}_{x \eta}^{endo2(k)}\bm{F}' + \bmg{\Sigma}_{xv}^{endo2(k)} \bmg{\Pi}'  + \bmg{\Sigma}_{x \eps}^{endo2(k)} & \text{for Case Endo-B}
\end{dcases}  \notag \\
&& \label{H_xepsK2} \\
\underset{(K_w \times T)}{\bm{H}_{w\eps }}(\bmg{\varphi}, \bmg{\sigma}_{w \eta}) &=&  \bmg{\Sigma }_{w\eta }\bm{F}^{\prime },  \notag
\end{eqnarray}
where ``Case" is determined for each $k$ by (\ref{cases}) with $r=r^{(k)}$, 
\begin{eqnarray*}
\underset{(T\times T)}{\bmg{\Sigma }_{x v}^{pre1(k)}} &=&\left[ 
\begin{array}{ccccc:c}
 0 & 0 & \cdots & \cdots & 0 & 0 \\ \hdashline
{\sigma }_{x_{2}v_{1}}^{(k)} & {0} & \cdots & \cdots & {0} & {0} \\ 
\vdots & \ddots & \ddots & & \vdots  & 0 \\ 
{\sigma }_{x_{T-r^{(k)}}v_{1}}^{(k)} & \ddots & \ddots & \ddots & \vdots  & 0 \\ 
\vdots & \ddots & \ddots & \ddots & {0}  & 0 \\ 
{0} & \cdots & {\sigma }_{x_{T}v_{r^{(k)}+1}}^{(k)} & \cdots & {\sigma }_{x_{T}v_{T-1}}^{(k)}  & 0
\end{array}
\right] = \left[ 
\begin{array}{c:c}
\bm{0}_{1 \times (T-1) } & 0 \\ \hdashline
\bmg{\Sigma }_{x v,21}^{pre1(k)} & \bm{0}_{(T-1) \times 1}
\end{array}
\right], \notag \\
\underset{\left( T\times T\right) }{\bmg{\Sigma}_{x v}^{pre2(k)}} &=&  \left[ 
\begin{array}{ccccc:ccc}
0 & 0 & \cdots & \cdots & 0 & 0 &  \cdots & 0 \\ \hdashline
\sigma_{x_{2} v_1}^{(k)} & 0 & \cdots & \cdots & 0 & 0 &  \cdots & 0 \\ 
\vdots & \ddots & \ddots & \ddots & \vdots & \vdots &   & \vdots \\ 
\vdots & \ddots & \ddots & \ddots & \vdots & \vdots &   & \vdots \\ 
\vdots & \ddots & \ddots & \ddots & 0 & \vdots &  \vdots  & \vdots \\ 
\sigma_{x_{T-m+1} v_1}^{(k)} & \cdots &  & \cdots & \sigma_{x_{T-m+1} v_{T-m}}^{(k)} & 0 &  \cdots  & 0 \\ \hdashline
0 & \cdots & \cdots & \cdots & 0 & 0 &  \cdots & 0 \\ 
\vdots &  &  &  &  &   \vdots & \ddots & \vdots \\ 
0 & \cdots & \cdots & \cdots & 0 & 0 &  \cdots & 0
\end{array}
\right] \notag \\
&=& \left[ 
\begin{array}{c:c}
\bm{0}_{1 \times (T-m)} & \bm{0}_{1 \times m}  \\ \hdashline
\bmg{\Sigma }_{x v,21}^{pre2(k)} & \bm{0}_{( T-m) \times m}  \\ \hdashline
\bm{0}_{(m-1) \times (T-m)} & \bm{0}_{(m-1) \times m}
\end{array}
\right], \\
 \underset{(T \times m)}{\bmg{\Sigma}_{x \eta}^{pre2(k)}} &=& \left[ 
\begin{array}{c}
\dot{\bmg{\Sigma}}_{x \eta}^{pre2(k)} \\
\bm{0}_{(m-1) \times m} 
\end{array}
\right], \qquad \qquad
 \underset{(T \times T)}{\bmg{\Sigma}_{x \eps}^{pre2(k)}} = \left[ 
\begin{array}{c}
\bm{0}_{(T-m+1) \times T} \\
\ddot{\bmg{\Sigma}}_{x \eps}^{pre2(k)} 
\end{array}
\right], \notag \\
\underset{((T-m+1) \times m)}{\dot{\bmg{\Sigma}}_{x \eta}^{pre2(k)}} &=&  \left[
\begin{array}{c}
\bmg{\sigma}_{x_1\eta}^{(k) \prime} \\ 
\vdots \\
\bmg{\sigma}_{x_{T-m+1}\eta}^{(k) \prime} \\ 
\end{array}
\right], \hspace{13mm} \underset{((m-1) \times T)}{\ddot{\bmg{\Sigma}}_{x \eps}^{pre2(k)}} = \left[
\begin{array}{c}
\bmg{\vartheta}_{x_{T-m+2}\eps}^{(k) \prime} \\
\vdots \\
\bmg{\vartheta}_{x_{T}\eps}^{(k) \prime}
\end{array}
\right], \notag
\end{eqnarray*}

\begin{eqnarray*}
\underset{(T\times T)}{\bmg{\Sigma }_{x v}^{endo1(k)}}&=&\left[ 
\begin{array}{cccccc}
{\sigma }_{x_{1}v_{1}}^{(k)} & {0} & \cdots & \cdots & \cdots & {0} \\ 
{\sigma }_{x_{2} v_{1}}^{(k)} & {\sigma }_{x_{2}v_{2}}^{(k)} & \cdots  & \cdots & \cdots & {0} \\ 
\vdots & \ddots & \ddots & & & \vdots \\ 
{\sigma }_{x_{T-r^{(k)}}v_{1}}^{(k)} & \ddots & \ddots & \ddots & \vdots & \vdots \\ 
\vdots & \ddots & \ddots & \ddots & \ddots & {0} \\ 
{0} & \cdots & {\sigma }_{x_{T}v_{r^{(k)}+1}}^{(k)} & \cdots & \cdots & {\sigma }_{x_{T}v_{T}}^{(k)}
\end{array}
\right], \\
\underset{\left( T\times T\right) }{\bmg{\Sigma}_{x v}^{endo2(k)}} &=& \left[ 
\begin{array}{ccccc:ccc}
\sigma_{x_{1}v_1}^{(k)} & 0 & \cdots & \cdots & 0 & 0 & \cdots & 0 \\ 
\vdots & \ddots & \ddots & \ddots & \vdots & \vdots &  & \vdots \\ 
\vdots & \ddots & \ddots & \ddots & \vdots & \vdots &  & \vdots \\ 
\vdots & \ddots & \ddots & \ddots & 0 & \vdots &  & \vdots \\ 
\sigma_{x_{T-m}v_1}^{(k)} & \cdots & \cdots & \cdots & \sigma_{x_{T-m} v_{T-m}}^{(k)} & 0 & \cdots & 0 \\ \hdashline
0 & \cdots & \cdots & \cdots & 0 & 0 & \cdots & 0 \\ 
\vdots &  &  &  &  \vdots &  \vdots &  & \vdots \\ 
0 & \cdots & \cdots & \cdots & 0 & 0 & \cdots & 0
\end{array}
\right]  = \left[ 
\begin{array}{c:c}
\bmg{\Sigma}_{xv,11}^{endo2(k)} & \bm{0}_{\left( T-m\right) \times m} \\ \hdashline
\bm{0}_{m \times (T-m)} & \bm{0}_{m \times m}
\end{array}
\right], \\
\underset{(T \times m)}{\bmg{\Sigma}_{x \eta}^{endo2(k) }} &=& \left[ 
\begin{array}{c}
\dot{\bmg{\Sigma }}_{x \eta}^{endo2(k)} \\
\bm{0}_{m \times m} 
\end{array}
\right], \qquad \qquad 
\underset{(T \times T)}{\bmg{\Sigma}_{x \eps}^{endo2(k) }} = \left[ 
\begin{array}{c}
\bm{0}_{(T-m) \times T} \\
\ddot{\bmg{\Sigma }}_{x \eps}^{endo2(k)} 
\end{array}
\right], \\
\underset{((T-m) \times m)}{\dot{\bmg{\Sigma}}_{x \eta}^{endo2(k)}} &=&  \left[
\begin{array}{c}
\bmg{\sigma}_{x_1\eta}^{(k) \prime} \\ 
\vdots \\
\bmg{\sigma}_{x_{T-m}\eta}^{(k) \prime} \\ 
\end{array}
\right], \qquad \qquad  \underset{(m \times T)}{\ddot{\bmg{\Sigma}}_{x \eps}^{endo2(k)}} = \left[
\begin{array}{c}
\bmg{\vartheta}_{x_{T-m+1}\eps}^{(k) \prime} \\
\vdots \\
\bmg{\vartheta}_{x_{T}\eps}^{(k) \prime}
\end{array}
\right].
\end{eqnarray*}

The model-implied covariance matrices corresponding to the model (\ref{model_general}) are given in Proposition \ref{prop1_GEN} with $\bm{H}_{z_2 \eps}$ given by
\begin{eqnarray}
\underset{(p_2 \times T)}{\bm{H}_{z_2 \eps}}\left( \bmg{\varphi}, \bmg{\sigma}_{z_2 \eps} \right) =  \left[
\begin{array}{c}
\bm{H}_{y_{ini} \eps } \left( \bmg{\varphi},  \bmg{\sigma}_{y_{ini} \eta} \right)  \\
\bm{H}_{\widetilde{x} \eps}^{(1)} \left(  \bmg{\varphi}, \bmg{\sigma}_{\widetilde{x} \eps}^{(1)} \right) \\
\vdots \\
\bm{H}_{\widetilde{x} \eps}^{(K_x)} \left( \bmg{\varphi},  \bmg{\sigma}_{\widetilde{x} \eps}^{(K_x)} \right) \\
\bm{H}_{w \eps} \left( \bmg{\varphi}, \bmg{\sigma}_{w \eta} \right) 
\end{array}
\right]. \label{def_Hz2eps}
\end{eqnarray}
The parameter vector $\bmg{\theta}$ is defined as
\begin{eqnarray}
\bmg{\theta} &=& \left(\bmg{\delta}', \bmg{\varphi}', \bmg{\sigma}_{\eps\eps }',  \bmg{\sigma }_{z_2\eps }^{\prime }, \bmg{\sigma}_{z_2z_2}' \right)^{\prime } = \left(\bmg{\theta}_{1}', \bmg{\theta}_{2}^{\prime} \right)^{\prime }, \notag \\
\bmg{\theta}_{1} &=& \left( \bmg{\delta}^{\prime }, \bmg{\varphi}' \right)^{\prime }, \qquad \bmg{\theta}_{2} = \left( \bmg{\sigma}_{\eps \eps }', \bmg{\sigma}_{z_2 \eps }^{ \prime}, \bmg{\sigma}_{z_2 z_2 }' \right)' \label{def_theta12}
\end{eqnarray}
where $\bmg{\delta}= \left( \bmg{\alpha}', \bmg{\beta}', \bmg{\gamma}' \right)'$, $\bmg{\varphi} = \left( \bmg{\psi}',\bmg{\phi}' \right)'$, $\bmg{\sigma}_{\eps\eps }=\left( \bmg{\sigma}_{vv}',\bmg{\sigma}_{\kappa \kappa}', \bmg{\sigma}_{\lambda \lambda}' \right)'$ and $\bmg{\sigma}_{z_2z_2} = \VECH \left[ \bmg{\Sigma}_{z_2z_2} \right]$, and $\bmg{\sigma}_{z_2\eps} = \left( \bmg{\sigma}_{y_{ini} \eta}', \bmg{\sigma}_{\widetilde{x}\eps}^{(1) \prime},...,\bmg{\sigma}_{\widetilde{x}\eps}^{(K_x) \prime}, \bmg{\sigma}_{w \eta}' \right)'$
 with $\bmg{\sigma}_{y_{ini}\eta}=\VEC \left[ \bmg{\Sigma}_{y_{ini}\eta}' \right]$, $\bmg{\sigma}_{w\eta}=\VEC \left[ \bmg{\Sigma}_{w\eta}' \right]$, $\bmg{\sigma}_{x_{ini}\eta}^{(k)}=\VEC [ \bmg{\Sigma}_{x_{ini}\eta}^{(k)\prime} ]$,    
\begin{eqnarray}
\bmg{\sigma}_{\widetilde{x} \eps}^{(k)} &=& \left( \bmg{\sigma}_{x_{ini} \eta}^{(k) \prime}, \bmg{\sigma}_{x  \eps}^{(k) \prime} \right)', \qquad (k=1,...,K_x)  \notag  \\
\bmg{\sigma}_{x  \eps}^{(k)} &=& \left\{  
\begin{array}{ll}
  \bmg{\sigma}_{x \eps}^{exo(k)}   &  \mbox{for Case Exo} \\
  \bmg{\sigma}_{x \eps}^{pre1(k)} & \mbox{for Case Pre-A} \\
  \bmg{\sigma}_{x \eps}^{pre2(k)}   & \mbox{for Case Pre-B} \\
  \bmg{\sigma}_{x \eps}^{endo1(k)}  & \mbox{for Case Endo-A} \\
  \bmg{\sigma}_{x \eps}^{endo2(k)}  & \mbox{for Case Endo-B} 
\end{array}
\right. , \quad  (k=1,...,K_x)   \label{sig_xkeps2}
\end{eqnarray}
and $\bmg{\sigma}_{x \eps}^{j (k)},(j=exo,pre1,pre2,endo1,endo2)$ are defined in the same way as $\bmg{\sigma}_{x \eps}^{j}$ in Lemma \ref{lem3_PRE}, with $r=r^{(k)}$. The expressions of $\bmg{\varphi}$ and $\bmg{\sigma}_{\eps\eps}$ above are for $\eps_{it}=\eps_{it}^{G}$. For the other specifications in (\ref{eps_ex}), they are given in (\ref{sig_eps_eps}).

\bigskip

The model-implied covariance matrix of $\bm{z}_i$ is given in the following proposition.
\begin{propositionS} \label{prop1_GEN}
The model-implied covariance matrix corresponding to $\Var(\bm{z}_i)$ for the model (\ref{model_calX}) or (\ref{Bz2}) is given by
\begin{eqnarray}
 \underset{(p \times p)}{\bm{H}_{zz}}(\bmg{\theta}) &=& \bm{B}(\bmg{\delta})^{-1} \bm{H}_{uu}(\bmg{\theta}_{uu}) \left( \bm{B}(\bmg{\delta})^{-1 } \right)' \notag \\ 
  &=& \left[ 
  \begin{array}{c:c}
  \bm{H}_{yy}(\bmg{\theta}) & \bm{H}_{y z_{2}}(\bmg{\theta}_{yz_2}) \\ 
  \bm{H}_{yz_{2}}^{\prime}(\bmg{\theta}_{yz_2}) & \bm{H}_{z_{2}z_{2}}(\bmg{\sigma}_{z_2z_2})
  \end{array}
  \right] =\left[ 
  \begin{array}{c:c}
  \bm{H}_{zy}(\bmg{\theta}) & \bm{H}_{zz_{2}}(\bmg{\theta}_{yz_2})
  \end{array}
  \right], \notag  \\
  \underset{(p \times p)}{\bm{B}(\bmg{\delta})}^{-1} &=& \left[ 
  \begin{array}{cc}
  \bm{B}_{11}^{-1}(\bmg{\alpha}) & -\bm{B}_{11}^{-1}(\bmg{\alpha}) \bm{B}_{12}(\bmg{\delta}) \\ 
  \bm{0}_{p_2 \times T} & \bm{I}_{p_{2}}
  \end{array}
  \right],  \notag \\
  \underset{(p \times p)}{\bm{H}_{uu}}(\bmg{\theta}_{uu}) &=& \left[ 
  \begin{array}{cc}
  \bm{H}_{\eps \eps }(\bmg{\theta}_{\eps \eps}) & \bm{H}_{z_{2}\eps }'(\bmg{\theta}_{z_2 \eps}) \\ 
  \bm{H}_{z_{2}\eps }(\bmg{\theta}_{z_2 \eps}) & \bm{H}_{z_{2}z_{2}}(\bmg{\sigma}_{z_2 z_2})
  \end{array}
  \right]  \label{Sig_uu_10}
  \end{eqnarray}
  where
 \begin{align}
 \underset{(T \times T)}{\bm{H}_{yy}}(\bmg{\theta}) &= \bm{B}_{11}^{-1}(\bmg{\alpha}) \bm{H}_{\eps  \eps } (\bmg{\theta}_{\eps \eps}) \left( \bm{B}_{11}^{-1}(\bmg{\alpha}) \right)^{\prime } \notag \\*
& -\bm{B}_{11}^{-1}(\bmg{\alpha}) \bm{H}_{ z_{2}\eps }' (\bmg{\theta}_{z_2 \eps}) \bm{B}_{12}(\bmg{\delta})^{\prime }\left( \bm{B}_{11}^{-1} (\bmg{\alpha}) \right)^{\prime }-\bm{B}_{11}^{-1}(\bmg{\alpha})  \bm{B}_{12}(\bmg{\delta}) \bm{H}_{z_{2}\eps }  (\bmg{\theta}_{z_2 \eps}) \left( \bm{B}_{11}^{-1}(\bmg{\alpha}) \right)^{\prime } \notag \\*
& +\bm{B}_{11}^{-1} (\bmg{\alpha}) \bm{B}_{12}(\bmg{\delta}) \bm{H}_{z_{2}z_{2}} (\bmg{\sigma}_{z_2 z_2}) \bm{B}_{12}(\bmg{\delta})^{\prime }\left( \bm{B}_{11}^{-1} (\bmg{\alpha}) \right)^{\prime }, \label{Hyy_10} \\
  \underset{(T \times p_2)}{\bm{H}_{y z_{2}}}(\bmg{\theta}_{yz_2}) &=  \bm{B}_{11}^{-1} (\bmg{\alpha}) \bm{H}_{z_{2}\eps }' (\bmg{\theta}_{z_2 \eps}) -  \bm{B}_{11}^{-1} (\bmg{\alpha}) \bm{B}_{12}(\bmg{\delta}) \bm{H}_{z_{2}z_{2}} (\bmg{\sigma}_{z_2 z_2}) \notag \\
&=  \bm{B}_{11}^{-1} (\bmg{\alpha}) \left[ \bm{H}_{z_{2} \eps}' (\bmg{\theta}_{z_2 \eps}) - \bm{B}_{12}(\bmg{\delta}) \bm{H}_{z_{2}z_{2}} (\bmg{\sigma}_{z_2 z_2}) \right],  \label{Hyz2_10} \\
  \underset{(p_2 \times p_2)}{\bm{H}_{z_2z_2}} (\bmg{\sigma}_{z_2 z_2}) &= \bmg{\Sigma}_{z_2z_2}, \label{Hz2z2_10}
\end{align}
where $\bmg{\theta} = ( \bmg{\theta}_1', \bmg{\theta}_2' )'$ is defined in (\ref{def_theta12}) and 
\begin{eqnarray*}
\bmg{\theta}_{uu} &=& \left(  \bmg{\varphi}', \bmg{\sigma}_{\eps \eps}',\bmg{\sigma}_{z_2 \eps}^{ \prime}, \bmg{\sigma}_{z_2z_2}'  \right)', \qquad \bmg{\theta}_{y z_2} = \left( \bmg{\delta}', \bmg{\varphi}', \bmg{\sigma}_{z_2 \eps}^{ \prime},  \bmg{\sigma}_{z_2z_2}' \right)' \\
\bmg{\theta}_{\eps \eps} &=& \left( \bmg{\varphi}', \bmg{\sigma}_{\eps \eps}' \right)', \hspace{28mm} \bmg{\theta}_{z_2 \eps}  = \left( \bmg{\varphi}', \bmg{\sigma}_{z_2 \eps}^{ \prime} \right)'.
\end{eqnarray*}
$\bm{H}_{\eps \eps }(\bmg{\theta}_{\eps \eps})$ is the model-implied covariance matrix corresponding to $\Var(\bmg{\eps}_i)$ given in (\ref{eps_var}) and $\bm{H}_{z_2 \eps}(\bmg{\theta}_{z_2 \eps}),(p_2 \times T)$ is the model-implied covariance matrix corresponding to $\Cov(\bm{z}_{2i}, \bmg{\eps}_i)$ given in (\ref{def_Hz2eps}). 

\end{propositionS} 
The proof is provided in Section \ref{proof_prop1_GEN}.

\bigskip

For a candidate value $\bmg{\delta}$, the residual $\bmg{\eps}_i(\bmg{\delta}) = \bm{B}_1(\bmg{\delta}) \bm{z}_i - \bmg{\mu}^{0}$ in (\ref{eqS26b}) has the second moments
\begin{eqnarray}
\bm{R}_{\eps \eps}(\bmg{\delta} \, ; \bmg{\sigma}_{zz}^{0}) = \bm{B}_1(\bmg{\delta}) \bmg{\Sigma}_{zz}^{0} \bm{B}_1(\bmg{\delta})', \qquad \bm{R}_{z_2 \eps}(\bmg{\delta} \, ; \bmg{\sigma}_{zz}^{0}) = \bm{B}_2 \bmg{\Sigma}_{zz}^{0} \bm{B}_1(\bmg{\delta})', \label{R_GEN}
\end{eqnarray}
which are the residual forms of $\Var(\bmg{\eps}_i)$ and $\Cov(\bm{z}_{2i}, \bmg{\eps}_i)$ for the general model, as in Section \ref{sec4} in the main body.

\subsection{Main result} \label{secD3}
We obtain the following  result.
\begin{theoremS} \label{thm3_GEN}
Let us consider the model given by (\ref{model_general}) or (\ref{model_calX}) and let Assumptions \ref{assERRG}, \ref{assXK}, \ref{assYINIG}, \ref{assXINIG}, \ref{assWG}, \ref{assJAC}, \ref{assRKXEGG} and \ref{assIDN-YXW} hold, where Assumption \ref{assRKXEGG} is imposed on each regressor $x_{it}^{(k)}$ according to its case in (\ref{cases}) with $r = r^{(k)}$, and Assumption \ref{assIDN-YXW} is understood with $\bmg{\delta}$ and $\bm{H}_{z_2\eps}$ of the model (\ref{model_calX}) and with $\bm{R}_{\eps\eps}$ and $\bm{R}_{z_2\eps}$ given in (\ref{R_GEN}). Then,  $\bmg{\theta}^{0}$ is locally identified.

\end{theoremS}
The proof is provided in Section \ref{proof_thm3_GEN}.  

\newpage
\subsection{Illustration with specific models} \label{sec_EXA}
In Sections \ref{secD2} and \ref{secD3}, we considered a general model specification. To better understand the results, we consider several empirically relevant models in this subsection. These include four static models and four dynamic models.  Derivations in this section are omitted because the results are easily obtained from the results of Sections \ref{secD2} and \ref{secD3}. 

\

In the following, we use Proposition \ref{prop1_GEN} and assume that $\eps_{it}$ is given by (\ref{eps_ex}). The assumptions in the corollaries below are understood as in Theorem \ref{thm3_GEN}. Also, note that $\bm{u}_i = \left( \bmg{\eps}_i', \bmg{\xi}_{z_2,i}' \right)'$. The linear expression and the Jacobian matrix of the covariance structure of each model are obtained from Section \ref{sec_JAC_GEN}, with $\bm{B}_{11}$ and $\bm{B}_{12}$ given in its latent expression and with the diagonal blocks of $\bm{C}_{z_2\eps}(\bmg{\varphi})$ in (\ref{C_z2eps}) determined by the blocks of $\bm{H}_{z_2\eps}$ given in its covariance structure.

\subsubsection{Static model 1}
Consider the following model
\begin{eqnarray}
 y_{it} = \mu_{t}^{0} + \beta^{(1)0} x_{it}^{(1)} + \beta^{(2)0} x_{it}^{(2)} + \eps_{it}, \hspace{20mm} (i=1,...,N; t=1,...,T). \label{model_stat1}
\end{eqnarray}
In vector form, this model can be written as $\bm{y}_i = \bmg{\mu}^{0} + \mathcal{X}_i \bmg{\delta}^{0} + \bmg{\eps}_i$ where $\mathcal{X}_i = \left( \bm{x}_{i}^{(1)}, \bm{x}_{i}^{(2)} \right)$, $\bm{x}_{i}^{(k)} = \left( x_{i1}^{(k)},...,x_{iT}^{(k)} \right)'$ and $\bmg{\delta} = \left( \beta^{(1)}, \beta^{(2)} \right)'$. 

\paragraph{Latent expression}
The model (\ref{model_stat1}) can also be written as $\bm{B}(\bmg{\delta}^{0})\bm{z}_i = \bmg{\mu}_z^{0}+ \bm{u}_i$ where
\begin{eqnarray}
 \bm{B}_{11} = \bm{I}_T, \quad \bm{B}_{12}(\bmg{\delta}) =  \left[
\begin{array}{cc}
-\beta^{(1)} \bm{I}_T & -\beta^{(2)} \bm{I}_T  
\end{array}
\right]  \label{B_stat1}
\end{eqnarray}
and $\bm{z}_{2i}= \left( \bm{x}_{i}^{(1)\prime}, \bm{x}_{i}^{(2)\prime} \right)'$.

\paragraph{Covariance structure}
The model-implied covariance matrix of $\bm{z}_i$ for the model (\ref{model_stat1}) is given by Proposition \ref{prop1_GEN} with
\begin{eqnarray*}
\bm{H}_{z_2 \eps} \left( \bmg{\varphi}, \bmg{\sigma}_{z_2 \eps} \right) = \left[
\begin{array}{c}
\bm{H}_{x\eps}^{(1)} \left( \bmg{\varphi}, \bmg{\sigma}_{x\eps}^{(1)} \right) \\
\bm{H}_{x\eps}^{(2)} \left( \bmg{\varphi}, \bmg{\sigma}_{x\eps}^{(2)} \right) 
\end{array}
\right]
\end{eqnarray*}
where $\bmg{\sigma}_{z_2 \eps} = \left( \bmg{\sigma}_{x\eps}^{(1) \prime}, \bmg{\sigma}_{x\eps}^{(2) \prime} \right)'$. 

\paragraph{Identification result}
We obtain the following  result.
\begin{corollaryS}
Let us consider the model given by (\ref{model_stat1}) and let Assumptions   \ref{assERRG},  \ref{assXK}, \ref{assJAC}, \ref{assRKXEGG} and \ref{assIDN-YXW} hold. Then, $\bmg{\theta}^{0}$ is locally identified.

\end{corollaryS}

\subsubsection{Static model 2}
Consider the following model
\begin{eqnarray}
 y_{it} &=& \mu_{t}^{0} + \beta^{(1)0} x_{it}^{(1)} + \beta^{(2)0} x_{it}^{(2)} + \gamma^{(1)0} w_{i}^{(1)} + \gamma^{(2)0} w_{i}^{(2)}  + \eps_{it},  \label{model_stat2} \\
&& \hspace{75mm} (i=1,...,N; t=1,...,T).  \notag
\end{eqnarray}
In vector form, this model can be written as $\bm{y}_i = \bmg{\mu}^{0} + \mathcal{X}_i \bmg{\delta}^{0} + \bmg{\eps}_i$, where $\mathcal{X}_i = \left( \bm{x}_{i}^{(1)}, \bm{x}_{i}^{(2)}, w_{i}^{(1)} \bmg{\iota}_T,  w_{i}^{(2)} \bmg{\iota}_T \right)$, $\bm{x}_{i}^{(k)} = \left( x_{i1}^{(k)},...,x_{iT}^{(k)} \right)'$ and $\bmg{\delta}=\left( \beta^{(1)}, \beta^{(2)}, \gamma^{(1)}, \gamma^{(2)} \right)'$. 

\paragraph{Latent expression}
The model (\ref{model_stat2}) can also be written as $\bm{B}(\bmg{\delta}^{0})\bm{z}_i = \bmg{\mu}_z^{0}+ \bm{u}_i$ where
\begin{eqnarray}
 \bm{B}_{11} = \bm{I}_T, \quad \bm{B}_{12}(\bmg{\delta}) =  \left[
\begin{array}{cccc}
-\beta^{(1)} \bm{I}_T & -\beta^{(2)} \bm{I}_T & -\gamma^{(1)} \bmg{\iota}_T  & -\gamma^{(2)} \bmg{\iota}_T 
\end{array}
\right]   \label{B_stat2}
\end{eqnarray}
and $\bm{z}_{2i}= \left( \bm{x}_{i}^{(1)\prime}, \bm{x}_{i}^{(2)\prime}, w_{i}^{(1)}, w_{i}^{(2)}  \right)'$.

\paragraph{Covariance structure}
The model-implied covariance matrix of $\bm{z}_i$ for the model (\ref{model_stat2}) is given by Proposition \ref{prop1_GEN} with
\begin{eqnarray*}
\bm{H}_{z_2 \eps} \left( \bmg{\varphi}, \bmg{\sigma}_{z_2 \eps} \right) = \left[
\begin{array}{c}
\bm{H}_{x\eps}^{(1)} \left( \bmg{\varphi},  \bmg{\sigma}_{x\eps}^{(1)} \right) \\
\bm{H}_{x\eps}^{(2)} \left( \bmg{\varphi}, \bmg{\sigma}_{x\eps}^{(2)} \right) \\
\bm{H}_{w\eps} \left( \bmg{\varphi}, \bmg{\sigma}_{w\eta} \right) \\
\end{array}
\right]
\end{eqnarray*}
where $\bmg{\sigma}_{z_2 \eps} = \left( \bmg{\sigma}_{x\eps}^{(1) \prime}, \bmg{\sigma}_{x\eps}^{(2) \prime}, \bmg{\sigma}_{w\eta}' \right)'$. 

\paragraph{Identification result}
We obtain the following  result.
\begin{corollaryS}
Let us consider the model given by (\ref{model_stat2}) and let Assumptions   \ref{assERRG},  \ref{assXK},  \ref{assWG}, \ref{assJAC}, \ref{assRKXEGG} and \ref{assIDN-YXW} hold. Then,  $\bmg{\theta}^{0}$ is locally identified.

\end{corollaryS}

\subsubsection{Static model 3}
Consider the following model 
\begin{eqnarray}
 y_{it} &=& \mu_{t}^{0} + \beta_{0}^{(1)0} x_{it}^{(1)} + \beta_{1}^{(1)0} x_{i,t-1}^{(1)} +\beta_{0}^{(2)0} x_{it}^{(2)} + \beta_{1}^{(2)0} x_{i,t-1}^{(2)} +   \eps_{it}, \quad (i=1,...,N; t=1,...,T). \notag  \\ \label{model_stat3}
\end{eqnarray}
In vector form, this model can be written as $\bm{y}_i = \bmg{\mu}^{0} + \mathcal{X}_i \bmg{\delta}^{0} + \bmg{\eps}_i$ where $\mathcal{X}_i = \left( \bm{x}_{i}^{(1)}, \bm{x}_{i,-1}^{(1)}, \bm{x}_{i}^{(2)}, \bm{x}_{i,-1}^{(2)} \right)$, $\bm{x}_{i}^{(k)} = \left( x_{i1}^{(k)},...,x_{iT}^{(k)} \right)', (k=1,2)$, $\bm{x}_{i,-1}^{(k)} = \left( x_{i0}^{(k)},...,x_{i,T-1}^{(k)} \right)'$, and $\bmg{\delta} = \left( \beta_{0}^{(1)}, \beta_{1}^{(1)}, \beta_0^{(2)}, \beta_{1}^{(2)} \right)'$. 

\paragraph{Latent expression}
The model (\ref{model_stat3}) can be written as $\bm{B}(\bmg{\delta}^{0})\bm{z}_i = \bmg{\mu}_z^{0}+ \bm{u}_i$ where
\begin{eqnarray}
 \bm{B}_{11} &=& \bm{I}_T, \quad \bm{B}_{12}(\bmg{\delta}) = \bm{B}_{12}^{\beta}(\bmg{\beta}), \label{B_stat3} \\
\bm{B}_{12}^{\beta}(\bmg{\beta}) &=&   \left[ 
 \begin{array}{cccc:cccc}
 -\beta_{1}^{(1)} &  -\beta_{0}^{(1)}  & & \bm{0} & -\beta_{1}^{(2)} & -\beta_{0}^{(2)} & & \bm{0}  \\ 
   & \ddots  &   \ddots  & & & \ddots  & \ddots &  \\ 
 \bm{0} & & -\beta_{1}^{(1)} &  -\beta_{0}^{(1)} & \bm{0} & & -\beta_{1}^{(2)} & -\beta_{0}^{(2)}  
 \end{array}
 \right], \notag 
\end{eqnarray}
and  $\bm{z}_{2i}=\left( x_{i,ini}^{(1)}, \bm{x}_{i}^{(1)\prime} , x_{i,ini}^{(2)}, \bm{x}_{i}^{(2)\prime } \right)'$ and ${x}_{i,ini}^{(k)}=x_{i0}^{(k)}, (k=1,2)$.

\paragraph{Covariance structure}
The model-implied covariance matrix of $\bm{z}_i$ for the model (\ref{model_stat3}) is given by Proposition \ref{prop1_GEN} with
\begin{eqnarray*}
\bm{H}_{z_2 \eps}\left( \bmg{\varphi}, \bmg{\sigma}_{z_2 \eps} \right) = \left[
\begin{array}{c}
\bm{H}_{x_{ini} \eps}^{(1)} \left( \bmg{\varphi}, \bmg{\sigma}_{x_{ini} \eta}^{(1)} \right)  \\
\bm{H}_{x \eps}^{(1)} \left( \bmg{\varphi}, \bmg{\sigma}_{x \eps}^{(1)} \right) \\ \hdashline\noalign{\vskip 3pt}
\bm{H}_{x_{ini} \eps}^{(2)} \left( \bmg{\varphi}, \bmg{\sigma}_{x_{ini} \eta}^{(2)} \right)  \\
\bm{H}_{x \eps}^{(2)} \left( \bmg{\varphi}, \bmg{\sigma}_{x \eps}^{(2)} \right) 
\end{array}
\right]. 
\end{eqnarray*}
where  $\bmg{\sigma}_{z_2 \eps}= \left( \bmg{\sigma}_{x_{ini}\eta}^{(1)\prime},  \bmg{\sigma}_{x\eps}^{(1) \prime}, \bmg{\sigma}_{x_{ini}\eta}^{(2)\prime},   \bmg{\sigma}_{x\eps}^{(2) \prime} \right)'$.

\paragraph{Identification result}
We obtain the following  result.
\begin{corollaryS}
Let us consider the model given by (\ref{model_stat3}) and let Assumptions   \ref{assERRG},  \ref{assXK}, \ref{assJAC}, \ref{assRKXEGG}, \ref{assXINIG} and \ref{assIDN-YXW} hold. Then,  $\bmg{\theta}^{0}$ is locally identified.

\end{corollaryS}

\subsubsection{Static model 4}
Consider the following model 
\begin{eqnarray}
 y_{it} &=& \mu_{t}^{0} + \beta_{0}^{(1)0} x_{it}^{(1)} + \beta_{1}^{(1)0} x_{i,t-1}^{(1)} + \beta_{0}^{(2)0} x_{it}^{(2)} + \beta_{1}^{(2)0} x_{i,t-1}^{(2)} + \gamma^{(1)0} w_{i}^{(1)}+ \gamma^{(2)0} w_{i}^{(2)} +  \eps_{it}, \notag \\ 
&& \hspace{75mm} (i=1,...,N; t=1,...,T). \label{model_stat4}
\end{eqnarray}
In vector form, this model can be written as $\bm{y}_i = \bmg{\mu}^{0} + \mathcal{X}_i \bmg{\delta}^{0} + \bmg{\eps}_i$ where \\
$\mathcal{X}_i = \left( \bm{x}_{i}^{(1)}, \bm{x}_{i,-1}^{(1)}, \bm{x}_{i}^{(2)}, \bm{x}_{i,-1}^{(2)}, w_{i}^{(1)} \bmg{\iota}_T, w_{i}^{(2)} \bmg{\iota}_T  \right)$, $\bm{x}_{i}^{(k)} = \left( x_{i1}^{(k)},...,x_{iT}^{(k)} \right)', (k=1,2)$, $\bm{x}_{i,-1}^{(k)} = \left( x_{i0}^{(k)},...,x_{i,T-1}^{(k)} \right)'$, and $\bmg{\delta} = \left( \beta_{0}^{(1)}, \beta_{1}^{(1)}, \beta_{0}^{(2)}, \beta_{1}^{(2)}, \gamma^{(1)}, \gamma^{(2)} \right)'$. 

\paragraph{Latent expression}
The model (\ref{model_stat4}) can be written as $\bm{B}(\bmg{\delta}^{0})\bm{z}_i = \bmg{\mu}_z^{0}+ \bm{u}_i$ where
\begin{eqnarray}
 \bm{B}_{11} &=& \bm{I}_T, \quad \bm{B}_{12}(\bmg{\delta}) = \left[ 
\begin{array}{cc}
\bm{B}_{12}^{\beta}(\bmg{\beta}) & \bm{B}_{12}^{\gamma}(\bmg{\gamma})
\end{array}
 \right], \label{B_stat4} \\
\bm{B}_{12}^{\beta}(\bmg{\beta}) &=&   \left[ 
 \begin{array}{cccc:cccc}
 -\beta_{1}^{(1)} &  -\beta_{0}^{(1)}  & & \bm{0} & -\beta_{1}^{(2)} & -\beta_{0}^{(2)} & & \bm{0}  \\ 
   & \ddots  &   \ddots  & & & \ddots  & \ddots &  \\ 
 \bm{0} & & -\beta_{1}^{(1)} &  -\beta_{0}^{(1)} & \bm{0} & & -\beta_{1}^{(2)} & -\beta_{0}^{(2)}  
 \end{array}
 \right], \notag \\
  \bm{B}_{12}^{\gamma}(\bmg{\gamma}) &=& \left[
\begin{array}{cc}
-\gamma^{(1)} \bmg{\iota}_T & -\gamma^{(2)} \bmg{\iota}_T
\end{array}
\right] \notag
\end{eqnarray}
and $\bm{z}_{2i} = \left( x_{i,ini}^{(1)}, \bm{x}_{i}^{(1) \prime}, x_{i,ini}^{(2)}, \bm{x}_{i}^{(2) \prime}, w_i^{(1)}, w_i^{(2)} \right)'$ and ${x}_{i,ini}^{(k)}=x_{i0}^{(k)}, (k=1,2)$.

\paragraph{Covariance structure}
The model-implied covariance matrix of $\bm{z}_i=(\bm{y}_i',\bm{z}_{2i}')'$ for the model (\ref{model_stat4}) is given by Proposition \ref{prop1_GEN} with
\begin{eqnarray*}
\bm{H}_{z_2 \eps}\left( \bmg{\varphi}, \bmg{\sigma}_{z_2 \eps} \right) = \left[
\begin{array}{c}
\bm{H}_{x_{ini} \eps}^{(1)} \left( \bmg{\varphi}, \bmg{\sigma}_{x_{ini} \eta}^{(1)} \right)  \\
\bm{H}_{x \eps}^{(1)} \left( \bmg{\varphi}, \bmg{\sigma}_{x \eps}^{(1)} \right) \\ \hdashline\noalign{\vskip 3pt}
\bm{H}_{x_{ini} \eps}^{(2)} \left( \bmg{\varphi}, \bmg{\sigma}_{x_{ini} \eta}^{(2)} \right)  \\
\bm{H}_{x \eps}^{(2)} \left( \bmg{\varphi}, \bmg{\sigma}_{x \eps}^{(2)} \right) \\ \hdashline
\bm{H}_{w \eps} \left( \bmg{\varphi}, \bmg{\sigma}_{w \eta} \right)  
\end{array}
\right], 
\end{eqnarray*}
where  $\bmg{\sigma}_{z_2 \eps}= \left( \bmg{\sigma}_{x_{ini}\eta}^{(1) \prime},  \bmg{\sigma}_{x \eps}^{(1) \prime}, \bmg{\sigma}_{x_{ini}\eta}^{(2) \prime},  \bmg{\sigma}_{x\eps}^{(2) \prime}, \bmg{\sigma}_{w\eta}' \right)'$.

\paragraph{Identification result}
We obtain the following  result.
\begin{corollaryS}
Let us consider the model given by (\ref{model_stat4}) and let Assumptions   \ref{assERRG},  \ref{assXK},  \ref{assWG}, \ref{assJAC}, \ref{assRKXEGG}, \ref{assXINIG} and \ref{assIDN-YXW} hold. Then,  $\bmg{\theta}^{0}$ is locally identified.

\end{corollaryS}

\subsubsection{Dynamic model 1}
Consider the following model
\begin{eqnarray}
 y_{it} = \mu_{t}^{0} + \alpha_1^{0} y_{i,t-1} + \beta^{(1)0} x_{it}^{(1)} +  \beta^{(2)0} x_{it}^{(2)} + \eps_{it}, \hspace{15mm} (i=1,...,N; t=1,...,T). \label{model_dyn1}
\end{eqnarray}
In vector form, this model can be written as $\bm{y}_i = \bmg{\mu}^{0} + \mathcal{X}_i \bmg{\delta}^{0} + \bmg{\eps}_i$ where  $\mathcal{X}_i = \left( \bm{y}_{i,-1}, \bm{x}_{i}^{(1)}, \bm{x}_{i}^{(2)}  \right)$, $\bm{y}_{i,-1} = \left( y_{i0},...,y_{i,T-1} \right)'$, $\bm{x}_{i}^{(k)} = \left( x_{i1}^{(k)},...,x_{iT}^{(k)} \right)'$ and $\bmg{\delta} = \left( \alpha_1, \beta^{(1)}, \beta^{(2)} \right)'$. 

\paragraph{Latent expression}
The model (\ref{model_dyn1}) can be written as $\bm{B}(\bmg{\delta}^{0})\bm{z}_i = \bmg{\mu}_z^{0} + \bm{u}_i$ where
\begin{eqnarray}
 \bm{B}_{11}(\alpha_1) &=& \left[ 
\begin{array}{cccc}
1 &  &    & \bm{0} \\ 
-\alpha_1 & 1 &  &   \\ 
  & \ddots  & \ddots  &   \\ 
\bm{0} &   & -\alpha_1 & 1  
\end{array}%
\right], \quad \bm{B}_{12}(\bmg{\delta}) = \left[ 
\begin{array}{cc}
\bm{B}_{12}^{\alpha} (\alpha_1) & \bm{B}_{12}^{\beta}(\bmg{\beta})
\end{array}
\right], \quad \label{B_dyn1} \\
\bm{B}_{12}^{\alpha}(\alpha_1) &=& \left[
\begin{array}{c}
-\alpha_1 \\
0 \\
\vdots \\
0
\end{array}
\right],\quad  \bm{B}_{12}^{\beta}(\bmg{\beta}) =   \left[ 
  \begin{array}{ccc:ccc}
  -\beta^{(1)} &     & \bm{0} & -\beta^{(2)} & & \bm{0} \\ 
    & \ddots  &     & & \ddots &  \\ 
  \bm{0} & & -\beta^{(1)} &  \bm{0} & & -\beta^{(2)}   \\ 
  \end{array}
  \right], \notag
\end{eqnarray}
and $\bm{z}_{2i}= \left( y_{i,ini},  \bm{x}_{i}^{(1)\prime}, \bm{x}_{i}^{(2)\prime} \right)'$, $y_{i,ini}=y_{i0}$.

\paragraph{Covariance structure}
The model-implied covariance matrix of $\bm{z}_i=(\bm{y}_i',\bm{z}_{2i}')'$ for the model (\ref{model_dyn1}) is given by Proposition \ref{prop1_GEN} with
\begin{eqnarray*}
\bm{H}_{z_2 \eps}\left( \bmg{\varphi}, \bmg{\sigma}_{z_2 \eps} \right) =  \left[
\begin{array}{c}
\bm{H}_{y_{ini} \eps} \left( \bmg{\varphi}, \bmg{\sigma}_{y_{ini} \eta} \right)  \\ \hdashline\noalign{\vskip 3pt}
\bm{H}_{x \eps}^{(1)} \left( \bmg{\varphi}, \bmg{\sigma}_{x \eps}^{(1)} \right) \\ \hdashline\noalign{\vskip 3pt}
\bm{H}_{x \eps}^{(2)} \left( \bmg{\varphi}, \bmg{\sigma}_{x \eps}^{(2)} \right) 
\end{array}
\right], 
\end{eqnarray*}
where $\bmg{\sigma}_{z_2 \eps}= \left( \bmg{\sigma}_{y_{ini}\eta}',  \bmg{\sigma}_{x\eps}^{(1) \prime},  \bmg{\sigma}_{x\eps}^{(2) \prime} \right)'$.

\paragraph{Identification result}
We obtain the following  result.
\begin{corollaryS}
Let us consider the model given by (\ref{model_dyn1}) and let Assumptions   \ref{assERRG},  \ref{assXK}, \ref{assJAC}, \ref{assRKXEGG}, \ref{assYINIG} and \ref{assIDN-YXW} hold. Then, $\bmg{\theta}^{0}$ is locally identified.

\end{corollaryS}

\subsubsection{Dynamic model 2}
Consider the following model
\begin{eqnarray}
 y_{it} &=& \mu_{t}^{0} + \alpha_1^{0} y_{i,t-1} + \alpha_2^{0} y_{i,t-2} + \beta^{(1)0} x_{it}^{(1)} + \gamma^{(1)0} w_{i}^{(1)} +  \eps_{it}, \hspace{15mm} (i=1,...,N; t=1,...,T). \notag \\
&&  \label{model_dyn2}
\end{eqnarray}
In vector form, this model can be written as $\bm{y}_i = \bmg{\mu}^{0} + \mathcal{X}_i \bmg{\delta}^{0} + \bmg{\eps}_i$, where
\begin{eqnarray*}
\mathcal{X}_i = \left( \bm{y}_{i,-1}, \bm{y}_{i,-2}, \bm{x}_{i}^{(1)}, w_i^{(1)} \bmg{\iota}_T \right), \qquad \bmg{\delta}=\left( \alpha_1, \alpha_2, \beta^{(1)}, \gamma^{(1)} \right)',
\end{eqnarray*}
$\bm{y}_{i,-1}=(y_{i0},...,y_{i,T-1})'$, $\bm{y}_{i,-2}=(y_{i,-1},y_{i0},...,y_{i,T-2})'$ and $\bm{x}_{i}^{(1)}= \left( x_{i1}^{(1)},...,x_{iT}^{(1)} \right)'$. 

\paragraph{Latent expression}
The model (\ref{model_dyn2}) can be written as $\bm{B}(\bmg{\delta}^{0})\bm{z}_i = \bmg{\mu}_z^{0}+ \bm{u}_i$ where
\begin{eqnarray}
 \bm{B}_{11}(\bmg{\alpha}) &=& \left[ 
  \begin{array}{ccccc}
    1 &  &  &    & \bm{0} \\ 
    -\alpha_{1} & 1 &  &    &  \\ 
    -\alpha_{2} &  -\alpha_{1} & 1 &  &  \\ 
    & \ddots  &  \ddots  & \ddots  &  \\ 
    \bm{0} &    & -\alpha_{2}  & -\alpha_{1} & 1
    \end{array}
  \right], \quad \bm{B}_{12}(\bmg{\delta}) = \left[ 
\begin{array}{ccc}
\bm{B}_{12}^{\alpha}(\bmg{\alpha}) & \bm{B}_{12}^{\beta}(\beta^{(1)}) & \bm{B}_{12}^{\gamma}(\gamma^{(1)})
\end{array}
 \right], \notag \\ \label{B_dyn2} \\ 
\bm{B}_{12}^{\alpha }(\bmg{\alpha}) &=& \left[ 
  \begin{array}{cc}
  -\alpha_{2}   & -\alpha_{1} \\ 
  0  & -\alpha_{2} \\ 
  0  &  0  \\ 
  \vdots & \vdots \\
  0 &  0 
  \end{array}
  \right], \quad  \bm{B}_{12}^{\beta}(\beta^{(1)}) =  \left[
\begin{array}{cccc}
 -\beta^{(1)} &  0 & \cdots & 0  \\
 0 & \ddots &   \ddots & \vdots  \\
 \vdots & \ddots  &  \ddots  & 0  \\
 0 & \cdots & 0 & -\beta^{(1)}   \\
\end{array}
\right] , \quad  \bm{B}_{12}^{\gamma}(\gamma^{(1)}) = -\gamma^{(1)} \bmg{\iota}_T \notag
\end{eqnarray}
with $\bm{z}_{2i}=\left( \bm{y}_{i,ini}', \bm{x}_{i}^{(1)\prime}, w_i^{(1)} \right)'$ and  $\bm{y}_{i,ini}= \left( y_{i,-1}, y_{i0} \right)'$.

\paragraph{Covariance structure}
The model-implied covariance matrix of $\bm{z}_i=(\bm{y}_i',\bm{z}_{2i}')'$ for the model (\ref{model_dyn2}) is given by Proposition \ref{prop1_GEN} with
\begin{eqnarray*}
\bm{H}_{z_2 \eps}\left( \bmg{\varphi}, \bmg{\sigma}_{z_2 \eps} \right) =   \left[
\begin{array}{c}
\bm{H}_{y_{ini} \eps} \left( \bmg{\varphi}, \bmg{\sigma}_{y_{ini} \eta} \right)  \\
\bm{H}_{x \eps}^{(1)} \left( \bmg{\varphi}, \bmg{\sigma}_{x \eps}^{(1)} \right) \\
\bm{H}_{w \eps} \left( \bmg{\varphi}, \bmg{\sigma}_{w \eta} \right)
\end{array}
\right], 
\end{eqnarray*}
where $\bmg{\sigma}_{z_2 \eps}= \left( \bmg{\sigma}_{y_{ini}\eta}', \bmg{\sigma}_{x\eps}^{(1) \prime},  \bmg{\sigma}_{w\eta}' \right)'$.

\paragraph{Identification result}
We obtain the following  result.
\begin{corollaryS}
Let us consider the model given by (\ref{model_dyn2}) and let Assumptions   \ref{assERRG},  \ref{assXK}, \ref{assWG}, \ref{assJAC}, \ref{assRKXEGG}, \ref{assYINIG} and \ref{assIDN-YXW} hold. Then,  $\bmg{\theta}^{0}$ is locally identified.

\end{corollaryS}

\subsubsection{Dynamic model 3}
Consider the following model
\begin{eqnarray}
 y_{it} &=& \mu_{t}^{0} + \alpha_1^{0} y_{i,t-1}  + \beta_0^{(1)0} x_{it}^{(1)}  + \beta_1^{(1)0} x_{i,t-1}^{(1)} +\beta_0^{(2)0} x_{it}^{(2)}  + \beta_1^{(2)0} x_{i,t-1}^{(2)} +  \eps_{it}, \label{model_dyn3}  \\
&& \hspace{70mm} (i=1,...,N; t=1,...,T). \notag
\end{eqnarray}
In vector form, this model can be written as $\bm{y}_i = \bmg{\mu}^{0} + \mathcal{X}_i \bmg{\delta}^{0} + \bmg{\eps}_i$ where $\mathcal{X}_i = \left( \bm{y}_{i,-1}, \bm{x}_{i}^{(1)}, \bm{x}_{i,-1}^{(1)}, \bm{x}_{i}^{(2)}, \bm{x}_{i,-1}^{(2)} \right)$, $\bm{y}_{i,-1} = \left( y_{i0},...,y_{i,T-1} \right)'$, $\bm{x}_{i}^{(k)}= \left( x_{i1}^{(k)},...,x_{iT}^{(k)} \right)'$, $\bm{x}_{i,-1}^{(k)} = \left( x_{i0}^{(k)},...,x_{i,T-1}^{(k)} \right)', (k=1,2)$, and $\bmg{\delta}=\left( \alpha_1, \beta_{0}^{(1)}, \beta_{1}^{(1)}, \beta_{0}^{(2)} , \beta_{1}^{(2)} \right)'$. 

\paragraph{Latent expression}
The model (\ref{model_dyn3}) can be written as $\bm{B}(\bmg{\delta}^{0})\bm{z}_i = \bmg{\mu}_z^{0} + \bm{u}_i$ where
\begin{eqnarray}
 \bm{B}_{11}(\alpha_1) &=& \left[ 
\begin{array}{cccc}
1 &  &    & \bm{0} \\ 
-\alpha_1 & 1 &  &   \\ 
  & \ddots  & \ddots  &   \\ 
\bm{0} &   & -\alpha_1 & 1  
\end{array}%
\right], \quad \bm{B}_{12}(\bmg{\delta}) = \left[ 
\begin{array}{cc}
\bm{B}_{12}^{\alpha} ({\alpha}_1) & \bm{B}_{12}^{\beta}(\bmg{\beta})
\end{array}
\right], \label{B_dyn3} \\
\bm{B}_{12}^{\alpha}({\alpha}_1) &=& \left[
\begin{array}{c}
-\alpha_1 \\
0 \\
\vdots \\
0
\end{array}
\right],\quad  \bm{B}_{12}^{\beta}(\bmg{\beta}) =   \left[ 
  \begin{array}{cccc:cccc}
  -\beta_{1}^{(1)} &  -\beta_{0}^{(1)}  & & \bm{0} & -\beta_{1}^{(2)} & -\beta_{0}^{(2)} & & \bm{0} \\ 
    & \ddots  &   \ddots  &  & & \ddots &  \ddots &  \\ 
  \bm{0} & & -\beta_{1}^{(1)} &  -\beta_{0}^{(1)} & \bm{0} & & -\beta_{1}^{(2)}  & -\beta_{0}^{(2)}   \\ 
  \end{array}
  \right] \notag 
\end{eqnarray}
and $\bm{z}_{2i}= \left( {y}_{i,ini}, x_{i,ini}^{(1)}, \bm{x}_{i}^{(1) \prime}, x_{i,ini}^{(2)},  \bm{x}_{i}^{(2) \prime} \right)'$, $y_{i,ini}=y_{i0}$, and $x_{i,ini}^{(k)}=x_{i0}^{(k)},(k=1,2)$.

\paragraph{Covariance structure}
The model-implied covariance matrix of $\bm{z}_i=(\bm{y}_i',\bm{z}_{2i}')'$ for the model (\ref{model_dyn3}) is given by Proposition \ref{prop1_GEN} with
\begin{eqnarray*}
\bm{H}_{z_2 \eps}\left( \bmg{\varphi}, \bmg{\sigma}_{z_2 \eps} \right) =   \left[
\begin{array}{c}
\bm{H}_{y_{ini} \eps} \left( \bmg{\varphi}, \bmg{\sigma}_{y_{ini} \eta} \right)  \\  \hdashline\noalign{\vskip 3pt}
\bm{H}_{x_{ini} \eps}^{(1)} \left( \bmg{\varphi}, \bmg{\sigma}_{x_{ini} \eta}^{(1)} \right)  \\
\bm{H}_{x \eps}^{(1)} \left( \bmg{\varphi}, \bmg{\sigma}_{x \eps}^{(1)} \right) \\ \hdashline\noalign{\vskip 3pt}
\bm{H}_{x_{ini} \eps}^{(2)} \left( \bmg{\varphi}, \bmg{\sigma}_{x_{ini} \eta}^{(2)} \right)  \\
\bm{H}_{x \eps}^{(2)} \left( \bmg{\varphi}, \bmg{\sigma}_{x \eps}^{(2)} \right) 
\end{array}
\right], 
\end{eqnarray*}
where $\bmg{\sigma}_{z_2 \eps}= \left( \bmg{\sigma}_{y_{ini}\eta}',  \bmg{\sigma}_{x_{ini}\eta}^{(1) \prime},  \bmg{\sigma}_{x\eps}^{(1) \prime},  \bmg{\sigma}_{x_{ini}\eta}^{(2) \prime},  \bmg{\sigma}_{x\eps}^{(2) \prime} \right)'$.

\paragraph{Identification result}
We obtain the following  result.
\begin{corollaryS}
Let us consider the model given by (\ref{model_dyn3}) and let Assumptions   \ref{assERRG},  \ref{assXK}, \ref{assJAC}, \ref{assRKXEGG}, \ref{assYINIG}, \ref{assXINIG} and \ref{assIDN-YXW} hold. Then,  $\bmg{\theta}^{0}$ is locally identified.

\end{corollaryS}

\subsubsection{Dynamic model 4}
Let us consider the following linear regression model
\begin{eqnarray}
y_{it} &=& \mu_{t}^{0} + \sum_{\ell=1}^{L_y} \alpha_\ell^{0} y_{i,t-\ell}+ \sum_{\ell=0}^{L_1} \beta_{\ell}^{(1)0} x_{i,t-\ell}^{(1)} + \sum_{\ell=0}^{L_{2}} \beta_{\ell}^{(2)0} x_{i,t-\ell}^{(2)}+\bmg{\gamma }^{0\prime }\bm{w}_{i}+\eps_{it},  \label{model_dyn4} \\
 &&  \hspace{90mm} \left(i=1,...,N; t=1,...,T \right) \notag 
 \end{eqnarray}
where $y_{i,t-\ell},(\ell=1,...,L_y)$ is the lagged dependent variable, $x_{i,t-\ell}^{(k)}, (k=1,2, \ell=0,...,L_{k})$ are the time-varying regressors and $\bm{w}_i=\left( w_{i}^{(1)},...,w_{i}^{(K_w)} \right)'$ are the time-invariant regressors.

This model can be written as $\bm{y}_i = \bmg{\mu}^{0} + \mathcal{X}_i \bmg{\delta}^{0} + \bmg{\eps}_i$ where \\ $\mathcal{X}_i = \left( \bm{y}_{i,-1},...,\bm{y}_{i,-L_y},\bm{x}_{i}^{(1)}, \bm{x}_{i,-1}^{(1)},...,\bm{x}_{i,-L_1}^{(1)}, \bm{x}_{i}^{(2)}, \bm{x}_{i,-1}^{(2)},...,\bm{x}_{i,-L_{2}}^{(2)}, w_{i}^{(1)} \bmg{\iota}_T,...,w_{i}^{(K_w)} \bmg{\iota}_T   \right)$, \\
 $\bm{y}_{i,-\ell} = \left( y_{i,1-\ell},...,y_{i,T-\ell} \right)', (\ell=1,...,L_y)$,  $\bm{x}_{i}^{(k)} = \left( x_{i1}^{(k)},...,x_{iT}^{(k)} \right)', (k=1,2)$,  $\bm{x}_{i,-\ell}^{(k)} = \left( x_{i,1-\ell}^{(k)},...,x_{i,T-\ell}^{(k)} \right)',(k=1,2, \ell=1,...,L_k)$, and $\bmg{\delta} = \left( \bmg{\alpha}^{\prime} , \bmg{\beta}^{\prime}, \bmg{\gamma}^{\prime} \right)' $ with $\bmg{\alpha}= \left( \alpha_1,...,\alpha_{L_y} \right)'$, $\bmg{\beta} = \left( \bmg{\beta}^{(1)\dag  \prime},\bmg{\beta}^{(2) \dag  \prime} \right)^{\prime}$, with $\bmg{\beta}^{(k)\dag }= \left( \beta_{0}^{(k)},\beta_{1}^{(k)},...,\beta_{L_k}^{(k)} \right)', (k=1,2)$. Note that $\mathcal{X}_i$ is a $T \times K_{\mathcal{X}}$ matrix with $K_{\mathcal{X}} = L_y + \sum_{k=1}^{2}(1+L_k)+K_w$.

\paragraph{Latent expression}
Under Assumptions \ref{assYINIG}, \ref{assXK}, \ref{assXINIG} and \ref{assWG}(i), the model (\ref{model_dyn4}) can be written as $\bm{B}(\bmg{\delta}^{0}) \bm{z}_{i} = \bmg{\mu}_z^{0} + \bm{u}_{i}$, where $\bm{B}(\bmg{\delta})$ is given in (\ref{defB}) with $K_x=2$ and
\begin{eqnarray*}
\bm{z}_{2i}= \left( \bm{y}_{i,ini}', \bm{x}_{i,ini}^{(1) \prime}, \bm{x}_{i}^{(1) \prime}, \bm{x}_{i,ini}^{(2)\prime},  \bm{x}_{i}^{(2) \prime}, \bm{w}_i^{\prime} \right)'
\end{eqnarray*}
with $\bm{y}_{i,ini}=\left(y_{i,-L_y+1},..., y_{i0} \right)'$ and $\bm{x}_{i,ini}^{(k)}=\left( x_{i,-L_k+1}^{(k)},...,x_{i0}^{(k)} \right)',(k=1,2)$.

\paragraph{Covariance structure}

The model-implied covariance matrix of $\bm{z}_i$ corresponding to the model (\ref{model_dyn4}) is given in Proposition \ref{prop1_GEN} with 
\begin{eqnarray*}
\underset{(p_2 \times T)}{\bm{H}_{z_2 \eps}}\left( \bmg{\varphi}, \bmg{\sigma}_{z_2 \eps} \right) =  \left[
\begin{array}{c}
\bm{H}_{y_{ini} \eps } \left(\bmg{\varphi},  \bmg{\sigma}_{y_{ini} \eta} \right)  \\  \hdashline\noalign{\vskip 3pt}
\bm{H}_{x_{ini} \eps}^{(1)} \left(\bmg{\varphi},  \bmg{\sigma}_{x_{ini} \eta}^{(1)} \right) \\
\bm{H}_{x \eps}^{(1)} \left(\bmg{\varphi},  \bmg{\sigma}_{x \eps}^{(1)} \right) \\
\bm{H}_{x_{ini} \eps}^{(2)} \left(\bmg{\varphi},  \bmg{\sigma}_{x_{ini} \eta}^{(2)} \right) \\ 
\bm{H}_{x \eps}^{(2)} \left(\bmg{\varphi},  \bmg{\sigma}_{x \eps}^{(2)} \right) \\  \hdashline
\bm{H}_{w \eps} \left(\bmg{\varphi},  \bmg{\sigma}_{w \eta} \right) 
\end{array}
\right],
\end{eqnarray*}
where $\bmg{\sigma}_{z_2 \eps } = \left( \bmg{\sigma}_{y_{ini}\eta}', \bmg{\sigma}_{x_{ini} \eta}^{(1) \prime}, \bmg{\sigma}_{x  \eps}^{(1) \prime}, \bmg{\sigma}_{x_{ini} \eta}^{(2) \prime}, \bmg{\sigma}_{x  \eps}^{(2) \prime}, \bmg{\sigma}_{w\eta}' \right)'$ with $\bmg{\sigma}_{y_{ini}\eta}=\VEC \left[ \bmg{\Sigma}_{y_{ini}\eta}' \right]$, $\bmg{\sigma}_{w\eta}=\VEC \left[ \bmg{\Sigma}_{w\eta}' \right]$.

\paragraph{Identification result}
We obtain the following  result.
\begin{corollaryS}
Let us consider the model given by (\ref{model_dyn4}) and let Assumptions   \ref{assERRG},  \ref{assXK},  \ref{assWG}, \ref{assJAC}, \ref{assRKXEGG}, \ref{assYINIG}, \ref{assXINIG} and \ref{assIDN-YXW} hold. Then,  $\bmg{\theta}^{0}$ is locally identified.

\end{corollaryS}

\newpage

\newpage

\section{Examples of empirical models} \label{sec_example}
In this section, we provide examples of empirical models to which the proposed CSA approach can be applied. In particular, we pay special attention to cases with endogeneity or feedback, as the proposed method is expected to be especially useful in these cases. 

Leading situations where endogeneity arises are models with simultaneity and  measurement errors in the regressors \citep{Wooldridge_2010}. For empirical examples in economics where endogeneity is discussed, see, e.g., \citet{Beck_Levine_Loayza_2000}, \citet{Levine_Loayza_Beck_2000} and \citet{Beck_Levine_2004}. For those in finance, see, e.g., \citet{Bhagat_Bolton_2008}, \citet{Wintoki_Linck_Netter_2012}, and \citet{Roberts_Whited_2013}.

Although the endogeneity problem has been one of the central issues in econometrics, it has recently been recognized in other disciplines that accounting for endogeneity is important. These include political science \citep{Green_Palmquist_1990,Wawro_2002}, marketing research \citep{Rossi_2014, Germann_Ebbes_Grewal_2015, Ullah_Akhtar_Zaefarian_2018, Papies_Ebbes_Heerde_2017, Rutz_Watson_2019}, management \citep{Bliese_Schepker_Essman_Ployhart_2020, Hill_Johnson_Greco_OBoyle_Walter_2021, Li_Ding_Hu_Wan_2021}, sociology \citep{Bollen_Brand_2010, Leszczensky_Wolbring_2022} and so on. Thus, dealing with endogeneity in panel regression models is important for many disciplines in the social sciences. The proposed method is expected to be applied in these fields and is not restricted to economics and finance. 

\

To investigate the applicability of the proposed CSA approach, we use the following terminology for square matrices. A \textit{lower triangular matrix} is a matrix whose elements above the main diagonal are all zero, that is, its $(t,s)$ element is zero whenever $t<s$. A \textit{strictly lower triangular matrix} is a lower triangular matrix whose diagonal elements are also all zero, that is, its $(t,s)$ element is zero whenever $t \le s$. A \textit{lower triangular Toeplitz matrix} is a lower triangular matrix whose elements are constant along each diagonal, that is, its $(t,s)$ element depends only on $t-s$. Note that $\bmg{\Sigma}_{xv}^{endo1}$ and $\bmg{\Sigma}_{xv}^{endo2}$ are lower triangular matrices, $\bmg{\Sigma}_{xv}^{pre1}$ and $\bmg{\Sigma}_{xv}^{pre2}$ are strictly lower triangular matrices, and $\bmg{\Pi}$ defined in (\ref{eqPi}) is a lower triangular Toeplitz matrix with ones on the main diagonal. A diagonal matrix is lower triangular, and the product of two lower triangular matrices is again lower triangular. These facts are used repeatedly below.

\bigskip

Whether the proposed CSA approach can be applied or not can be investigated by checking that (i) the variance of $\bmg{\eps}_i=(\eps_{i1},...,\eps_{iT})'$ can be written in the form $\Var(\bmg{\eps}_i)=\bm{F}\bmg{\Sigma}_{\eta\eta} \bm{F}'+\bmg{\Pi} \bmg{\Sigma}_{vv} \bmg{\Pi}'$, (ii) the covariance between $\bm{x}_{i}=(x_{i1},...,x_{iT})'$ and $\bmg{\eps}_i$ can be written in the form $\Cov(\bm{x}_{i},\bmg{\eps}_i)=\bmg{\Sigma}_{x \eta} \bm{F}'+ \bmg{\Sigma}_{xv} \bmg{\Pi}'$ where $\bmg{\Pi}$ is a lower triangular Toeplitz matrix with ones on the main diagonal and $\bmg{\Sigma}_{xv}$ is either a lower triangular, strictly lower triangular or zero matrix depending on the exogeneity assumption of $x_{it}$, and (iii) the covariances between $\bmg{\eps}_i$ and the other variables in $\bm{z}_{2i}$, such as the initial conditions and the time-invariant regressors, can be written in the form $\Cov(\bm{y}_{i,ini},\bmg{\eps}_i) = \bmg{\Sigma}_{y_{ini}\eta}\bm{F}'$ and $\Cov(\bm{w}_{i},\bmg{\eps}_i) = \bmg{\Sigma}_{w\eta}\bm{F}'$, that is, these variables are correlated with $\bmg{\eps}_i$ only through $\bmg{\eta}_i$ and are uncorrelated with $\bm{v}_i$. Condition (i) corresponds to Assumption \ref{assERRG}, and conditions (ii) and (iii) correspond to Assumptions \ref{assXK}, \ref{assYINIG}, \ref{assXINIG} and \ref{assWG}(i) in Section \ref{sec_GEN}. No other condition needs to be checked, because the remaining variances and covariances, such as $\Var(\bm{x}_i)$ and $\Cov(\bm{x}_i,\bm{w}_i)$, are left unrestricted in the model-implied covariance matrix.

The examples below only check whether the data generating process satisfies conditions (i)--(iii). All parameters in this section are therefore true values, and for notational simplicity we omit the superscript $0$, writing, e.g., $\beta$ instead of $\beta^{0}$ and $\bmg{\Pi}$ instead of $\bmg{\Pi}^{0}$.

\subsubsection*{Example 1: Static model with simultaneity}
Let us consider a static model with simultaneity.  There are potentially many empirical examples in which there is simultaneity in the model.\footnote{In the applied research in economics, political science and other related fields, it has been a common practice to use the lagged regressor to address or mitigate the simultaneity or reverse causality problem. 
However, as demonstrated by \citet{Reed_2015} and \citet{Bellemare_Masaki_Pepinsky_2017}, such a strategy does not address the simultaneity problem.  } Specifically, let us consider the following model
\begin{align}
y_{it} &= \mu_{t} + \beta x_{it}+\bm{f}_{t}^{\prime }\bmg{\eta }_{i}+\zeta_{it}, \label{simul1} \\
x_{it} &= \mu_{x,t} + \tau y_{it} + \bm{f}_{x,t}^{\prime }\bmg{\eta}_{x,i}+r_{it}, \label{simul2} \\
\zeta_{it} &= v_{it} + \psi_1 v_{i,t-1}+ \cdots + \psi_{t-1}v_{i1} \notag
\end{align}
where $\mu_{t}$ and $\mu_{x,t}$ are the time effects for the models of $y_{it}$ and $x_{it}$, and we assume that $v_{it}$ and $\bmg{\eta}_i$ satisfy Assumption \ref{assERRG}. $\bmg{\eta}_{i}$ and $\bmg{\eta}_{x,i}$ are allowed to be arbitrarily correlated. We also assume that $\bmg{\eta}_{x,i}$ is uncorrelated with $v_{it}$, that is, $\Cov(\bmg{\eta}_{x,i}, v_{it}) = \bm{0}$ for all $t$, and that $r_{it}$ has an arbitrary form of heteroskedasticity and serial correlation and may be correlated with $\bmg{\eta}_i$ and $\bmg{\eta}_{x,i}$, with 
\begin{eqnarray*}
\Cov(r_{it},v_{is})=
\begin{dcases}
\sigma_{r_t v_s} & t \ge s \\
 \ 0 & \text{otherwise} 
\end{dcases}.
\end{eqnarray*}

In this model, there is simultaneity between $y$ and $x$. Even when $\tau=0$, there is still endogeneity because $v_{it}$ and $r_{it}$ are allowed to be contemporaneously correlated. Note that the specification of $x_{it}$ given in (\ref{simul2}) is not required for implementing the CSA approach. This specification is just used to illustrate the endogeneity problem.

In a vector expression, the above models can be written as
\begin{align}
\bm{y}_i &= \bmg{\mu} + \beta \bm{x}_i + \bmg{\eps}_i, \label{simul1b} \\
\bm{x}_i &= \bmg{\mu}_{x} + \tau \bm{y}_i + \bm{F}_{x} \bmg{\eta}_{x,i} + \bm{r}_i, \label{simul2b} \\
\bmg{\eps}_i &= \bm{F} \bmg{\eta}_{i} + \bmg{\Pi} \bm{v}_i \notag
\end{align}
where $\bm{y}_i=(y_{i1},...,y_{iT})'$, $\bm{x}_i=(x_{i1},...,x_{iT})'$, $\bm{r}_i=(r_{i1},...,r_{iT})'$, $\bmg{\mu}=(\mu_{1},...,\mu_{T})'$, $\bm{F}=(\bm{f}_1,...,\bm{f}_T)'$, $\bm{F}_x=(\bm{f}_{x,1},...,\bm{f}_{x,T})'$ and $\bmg{\Pi}$ is defined in (\ref{eqPi}). 

By substituting (\ref{simul1b}) into (\ref{simul2b}),  the expression for $\bm{x}_{i}$ can be written as
\begin{eqnarray*}
\bm{x}_i = \frac{1}{(1-\tau \beta)} \left( \bmg{\mu}_x+\tau \bmg{\mu} + \tau \bm{F} \bmg{\eta}_i + \bm{F}_x \bmg{\eta}_{x,i} + \tau \bmg{\Pi} \bm{v}_i + \bm{r}_i  \right)
\end{eqnarray*}
where $\tau \beta \neq 1$ is assumed. Using this, we have
\begin{eqnarray*}
\Cov(\bm{x}_i, \bmg{\eps}_i) = \frac{1}{(1-\tau \beta)} \left[ \tau \bm{F} \bmg{\Sigma}_{\eta\eta} + \bm{F}_xE(\bmg{\eta}_{x,i}\bmg{\eta}_i') + E(\bm{r}_i \bmg{\eta}_i') \right]\bm{F}' + \frac{1}{(1-\tau \beta)} \left[ \tau \bmg{\Pi} E(\bm{v}_i \bm{v}_i') + E(\bm{r}_i \bm{v}_i') \right] \bmg{\Pi}'.
\end{eqnarray*}
The first term can be written as $\bmg{\Sigma}_{x\eta}\bm{F}'$ with $\bmg{\Sigma}_{x\eta}=\frac{1}{(1-\tau \beta)}\left[ \tau \bm{F} \bmg{\Sigma}_{\eta\eta} + \bm{F}_xE(\bmg{\eta}_{x,i}\bmg{\eta}_i') + E(\bm{r}_i \bmg{\eta}_i') \right]$ since $\bmg{\Sigma}_{x\eta}$ is unrestricted and can have arbitrary form. Also since both $\bmg{\Pi} E(\bm{v}_i \bm{v}_i') $ and $E(\bm{r}_i \bm{v}_i')$ are lower triangular matrices under the assumptions, the second term can be written as $\bmg{\Sigma}_{xv}^{endo1} \bmg{\Pi}'$ with $\bmg{\Sigma}_{xv}^{endo1}=\frac{1}{(1-\tau \beta)} \left[ \tau \bmg{\Pi} E(\bm{v}_i \bm{v}_i') + E(\bm{r}_i \bm{v}_i') \right]$. Hence, $\Cov(\bm{x}_i, \bmg{\eps}_i)$ can be written in the form $\Cov(\bm{x}_i, \bmg{\eps}_i)=\bmg{\Sigma}_{x\eta}\bm{F}'+\bmg{\Sigma}_{xv}^{endo1} \bmg{\Pi}'$. Finally, since $\Var(\bmg{\eps}_i) = \bm{F} \bmg{\Sigma}_{\eta\eta}\bm{F}' + \bmg{\Pi} \bmg{\Sigma}_{vv} \bmg{\Pi}'$, the model (\ref{simul1}) with the specification of $x_{it}$ given by (\ref{simul2}) can be estimated by the CSA approach.

\subsubsection*{Example 2: Dynamic model with simultaneity} 
Let us consider a dynamic model with simultaneity. Such a model is considered by, say, \citet{Green_Palmquist_1990}. Specifically, let us consider the following model
\begin{align}
y_{it} &= \mu_{t} + \alpha y_{i,t-1} + \beta x_{it}+\bm{f}_{t}^{\prime }\bmg{\eta }_{i}+\zeta_{it}, \label{ex2_y} \\
x_{it} &= \mu_{x,t}  + \rho x_{i,t-1} + \tau y_{it} + \bm{f}_{x,t}^{\prime }\bmg{\eta}_{x,i}+r_{it},  \label{ex2_x} \\
\zeta_{it} &= v_{it} + \psi_1 v_{i,t-1}+ \cdots + \psi_{t-1}v_{i1} \notag
\end{align}
where $\mu_{t}$ and $\mu_{x,t}$ are the time effects for the models of $y$ and $x$. We make the same assumptions as those in Example 1. In addition, for the initial conditions $y_{i0}$ and $x_{i0}$, we assume that Assumptions \ref{assYINIG} and \ref{assXINIG} hold. 

In a vector expression, the above models can be written as
\begin{align}
\bm{y}_i &= \bmg{\mu} + \alpha \bm{y}_{i,-1} + \beta \bm{x}_i + \bmg{\eps}_i, \label{simul1c} \\
\bm{x}_i &= \bmg{\mu}_{x} + \rho \bm{x}_{i,-1} + \tau \bm{y}_i  + \bm{F}_{x} \bmg{\eta}_{x,i} + \bm{r}_i, \label{simul2c} \\
\bmg{\eps}_i &= \bm{F} \bmg{\eta}_{i} + \bmg{\Pi} \bm{v}_i \notag
\end{align}
where $\bm{y}_{i,-1}=(y_{i0},...,y_{i,T-1})'$, $\bm{x}_{i,-1}=(x_{i0},...,x_{i,T-1})'$ and the definition of the remaining variables are the same as those used in Example 1.

By substituting (\ref{simul1c}) into (\ref{simul2c}),  the expression for $\bm{x}_{i}$ can be written as
\begin{eqnarray*}
\bm{x}_i = \frac{1}{(1-\tau \beta)} \left( \bmg{\mu}_x + \tau \bmg{\mu} + \rho \bm{x}_{i,-1} + \tau \alpha \bm{y}_{i,-1} + \tau \bm{F} \bmg{\eta}_i + \bm{F}_x \bmg{\eta}_{x,i} + \tau \bmg{\Pi} \bm{v}_i + \bm{r}_i  \right).
\end{eqnarray*}
Using this, we have
\begin{eqnarray*}
\Cov(\bm{x}_i, \bmg{\eps}_i) &=& \frac{1}{(1-\tau \beta)} \left[ \rho E(\bm{x}_{i,-1}\bmg{\eta}_i')+ \tau \alpha E(\bm{y}_{i,-1}\bmg{\eta}_i') + \tau \bm{F} \bmg{\Sigma}_{\eta\eta} + \bm{F}_xE(\bmg{\eta}_{x,i}\bmg{\eta}_i') + E(\bm{r}_i \bmg{\eta}_i') \right] \bm{F}' \notag \\
&& + \frac{1}{(1-\tau \beta)} \left[ \rho E(\bm{x}_{i,-1}\bm{v}_i') + \tau \alpha E(\bm{y}_{i,-1}\bm{v}_i')  + \tau \bmg{\Pi} E(\bm{v}_i \bm{v}_i') + E(\bm{r}_i \bm{v}_i') \right] \bmg{\Pi}', \notag
\end{eqnarray*}
where $\tau \beta \neq 1$ is assumed. The first term can be written as $\bmg{\Sigma}_{x\eta}\bm{F}'$ with \\
$\bmg{\Sigma}_{x\eta}=\frac{1}{(1-\tau \beta)} \left[ \rho E(\bm{x}_{i,-1}\bmg{\eta}_i')+ \tau \alpha E(\bm{y}_{i,-1}\bmg{\eta}_i') + \tau \bm{F} \bmg{\Sigma}_{\eta\eta} + \bm{F}_xE(\bmg{\eta}_{x,i}\bmg{\eta}_i') + E(\bm{r}_i \bmg{\eta}_i') \right]$ since $\bmg{\Sigma}_{x\eta}$ is unrestricted and can have arbitrary form. Also since both $\bmg{\Pi} E(\bm{v}_i \bm{v}_i') $ and $E(\bm{r}_i \bm{v}_i')$ are lower triangular matrices and both $E(\bm{y}_{i,-1}\bm{v}_i')$ and $E(\bm{x}_{i,-1}\bm{v}_i')$ are strictly lower triangular matrices, because $y_{i,t-1}$ and $x_{i,t-1}$ depend only on the initial conditions, the individual effects, $v_{i1},...,v_{i,t-1}$ and $r_{i1},...,r_{i,t-1}$ (only on the initial conditions and the individual effects when $t=1$), which are uncorrelated with $v_{it},...,v_{iT}$ under the assumptions, the second term can be written as $\bmg{\Sigma}_{xv}^{endo1} \bmg{\Pi}'$ with \\
$\bmg{\Sigma}_{xv}^{endo1}=\frac{1}{(1-\tau \beta)} \left[ \rho E(\bm{x}_{i,-1}\bm{v}_i') + \tau \alpha E(\bm{y}_{i,-1}\bm{v}_i')  + \tau \bmg{\Pi} E(\bm{v}_i \bm{v}_i') + E(\bm{r}_i \bm{v}_i') \right]$. Hence, $\Cov(\bm{x}_i, \bmg{\eps}_i)$ can be written in the form $\Cov(\bm{x}_i, \bmg{\eps}_i)=\bmg{\Sigma}_{x\eta}\bm{F}'+\bmg{\Sigma}_{xv}^{endo1} \bmg{\Pi}'$. In addition, Assumption \ref{assYINIG} gives $\Cov(y_{i0},\bmg{\eps}_i) = \Cov(y_{i0},\bmg{\eta}_i)\bm{F}'$, so that condition (iii) holds for the initial condition. Finally, since $\Var(\bmg{\eps}_i) = \bm{F} \bmg{\Sigma}_{\eta\eta}\bm{F}' + \bmg{\Pi} \bmg{\Sigma}_{vv} \bmg{\Pi}'$, the model (\ref{ex2_y}) with the specification of $x_{it}$ given by (\ref{ex2_x}) can be estimated by the CSA approach.

\subsubsection*{Example 3: Static model with feedback} 
Let us consider a static model with feedback. Specifically, let us consider the following model
\begin{align}
y_{it} &= \mu_{t} + \beta x_{it}+\bm{f}_{t}^{\prime }\bmg{\eta }_{i}+\zeta_{it}, \label{ex3_y} \\
x_{it} &= \mu_{x,t} + \tau y_{i,t-1}  + \bm{f}_{x,t}^{\prime }\bmg{\eta}_{x,i}+r_{it}, \label{ex3_x} \\
\zeta_{it} &= v_{it} + \psi_1 v_{i,t-1}+ \cdots + \psi_{t-1}v_{i1}. \notag
\end{align}
In this model, there is feedback from $y_{i,t-1}$ to the future value $x_{it}$. An empirical example of such a case is a model where $y_{i,t-1}$ is the sales of the previous year and $x_{it}$ is the R\&D expenditure of the current year. Since the R\&D expenditure is considered to be determined by the sales of the previous year, there will be feedback from $y_{i,t-1}$ to $x_{it}$.

We make the same assumptions as in Example 1, except for $\Cov(r_{it},v_{is})$. In addition, since $y_{i0}$ enters $x_{i1}$ through (\ref{ex3_x}), we assume that $y_{i0}$ satisfies Assumption \ref{assYINIG}, so that $\Cov(y_{i0},v_{is})=0$ for all $s$. Specifically, we assume either
\begin{eqnarray}
\Cov(r_{it},v_{is})=
\begin{dcases}
\sigma_{r_t v_s} & t > s \\
 \ 0 & \text{otherwise} 
\end{dcases} \label{Cov_rv1}
\end{eqnarray}
or
\begin{eqnarray}
\Cov(r_{it},v_{is})=
\begin{dcases}
\sigma_{r_t v_s} & t \ge s \\
 \ 0 & \text{otherwise} 
\end{dcases}.\label{Cov_rv2}
\end{eqnarray}
The difference between these two assumptions is whether the contemporaneous correlation is allowed or not. Note that the $T \times T$ matrix $\Cov(\bm{r}_i,\bm{v}_i)$ becomes a strictly lower triangular matrix and a lower triangular matrix for cases (\ref{Cov_rv1}) and (\ref{Cov_rv2}), respectively.

In a vector expression, the above models can be written as
\begin{eqnarray*}
\bm{y}_i &=& \bmg{\mu} +  \beta \bm{x}_i + \bmg{\eps}_i,  \\
\bm{x}_i &=& \bmg{\mu}_{x} + \tau \bm{y}_{i,-1} + \bm{F}_{x} \bmg{\eta}_{x,i} + \bm{r}_i, \\
\bmg{\eps}_i &=& \bm{F} \bmg{\eta}_{i} + \bmg{\Pi} \bm{v}_i,
\end{eqnarray*}
where the definitions of the variables are the same as those given in Examples 1 and 2.

Using this, we have
\begin{eqnarray*}
\Cov(\bm{x}_i, \bmg{\eps}_i) = \left[ \tau E(\bm{y}_{i,-1}\bmg{\eta}_i') + \bm{F}_x E(\bmg{\eta}_{x,i} \bmg{\eta}_i') + E(\bm{r}_i \bmg{\eta}_i') \right] \bm{F}'  + \left[ \tau E(\bm{y}_{i,-1}\bm{v}_i')  + E(\bm{r}_i \bm{v}_i') \right] \bmg{\Pi}'.
\end{eqnarray*}
The first term can be written as $\bmg{\Sigma}_{x\eta}\bm{F}'$ with $\bmg{\Sigma}_{x\eta}=\left[ \tau E(\bm{y}_{i,-1}\bmg{\eta}_i') + \bm{F}_x E(\bmg{\eta}_{x,i} \bmg{\eta}_i') + E(\bm{r}_i \bmg{\eta}_i') \right]$ since $\bmg{\Sigma}_{x\eta}$ is unrestricted and can have arbitrary form. If (\ref{Cov_rv1}) is assumed, the second term can be written as $\bmg{\Sigma}_{xv}^{pre1} \bmg{\Pi}'$ with $\bmg{\Sigma}_{xv}^{pre1}=\left[ \tau E(\bm{y}_{i,-1}\bm{v}_i')  + E(\bm{r}_i \bm{v}_i') \right]$ since both $E(\bm{y}_{i,-1}\bm{v}_i')$ and $E(\bm{r}_i \bm{v}_i')$ are strictly lower triangular, the former by Assumption \ref{assYINIG}. Instead, if (\ref{Cov_rv2}) is assumed, the second term can be written as $\bmg{\Sigma}_{xv}^{endo1} \bmg{\Pi}'$ with $\bmg{\Sigma}_{xv}^{endo1}=\left[ \tau E(\bm{y}_{i,-1}\bm{v}_i')  + E(\bm{r}_i \bm{v}_i') \right]$ since $E(\bm{r}_i \bm{v}_i')$ is lower triangular. Finally, since $\Var(\bmg{\eps}_i) = \bm{F} \bmg{\Sigma}_{\eta\eta}\bm{F}' + \bmg{\Pi} \bmg{\Sigma}_{vv} \bmg{\Pi}'$, the model (\ref{ex3_y}) with the specification of $x_{it}$ given by (\ref{ex3_x}) can be estimated by the CSA approach.

\subsubsection*{Example 4: Models with measurement error}
As the fourth example, we consider a measurement error or errors-in-variables model. In the literature, many studies consider panel regression models with measurement errors. These include \citet{Griliches_Hausman_1986}, \citet{Wansbeek_2001}, \citet{Erickson_Whited_2012}, \citet{Erickson_Jiang_Whited_2014}, and so on. We consider cases with and without serial correlations separately.

\paragraph{Model without serial correlation} Let us consider the following errors-in-variables model
\begin{align}
y_{it} &= \mu _{t} + \alpha y_{i,t-1} + \beta x_{it}^*+\bm{f}_{t}^{\prime } \bmg{\eta }_{i}+ u_{it}, \label{eq_EIV10} \\
x_{it} &= x_{it}^{\ast }+ e_{it}. \label{eq_EIV20}
\end{align}
While the true model is given by (\ref{eq_EIV10}) with the true regressor $x_{it}^*$, we only observe $x_{it}$ contaminated with measurement error $e_{it}$ as in (\ref{eq_EIV20}).

 We assume that the idiosyncratic error term $u_{it}$ is uncorrelated with $\bmg{\eta}_i$ and satisfies $E\left( u_{it}\right) =0$, $\Var\left( u_{it}\right) = \sigma_{uu,t}$, and $\Cov\left( u_{it}, u_{is} \right) = 0$ for $t\neq s$ and the measurement error $e_{it}$ satisfies $E\left( e_{it}\right) =0$, $\Var\left( e_{it}\right) = \sigma_{ee,t}$, and $\Cov\left( e_{it}, e_{is} \right) = 0$ for $t\neq s$. For the relationship between other variables, we assume $E(e_{it} \bmg{\eta}_i)=\bm{0}$ and 
\begin{eqnarray*}
\Cov\left( x_{it}^{\ast }, u_{is} \right) &=&
\begin{dcases}
\sigma_{x_t^* u_s} &  t \ge s \\
\quad 0 & t<s
\end{dcases}
, \qquad 
\Cov\left( x_{it}^{\ast }, e_{is}\right) =
\begin{dcases}
\sigma_{x_t^* e_s} & t \ge s \\
\quad 0 & t<s 
\end{dcases}
, \\
 \Cov\left( e_{it}, u_{is} \right) &=&
\begin{dcases}
\sigma_{e_t u_t} &  t = s \\
\quad 0 & \text{otherwise}
\end{dcases}
.
\end{eqnarray*}
Thus, $e_{it}$ is allowed to be correlated with the contemporaneous $x_{it}^{\ast }$. This allows the measurement error $e_{it}$ to be a function of $x_{it}^{\ast}$. Hence, a nonclassical measurement error is allowed. The true regressor $x_{it}^{\ast }$ can be endogenous and a contemporaneous correlation between the measurement error $e_{it}$ and the true error term $u_{it}$ is also allowed. Note that these assumptions are substantially weaker than those used in the literature where the measurement error $e_{it}$ is typically assumed to be uncorrelated with $x_{it}^{\ast }$.
Also, note that $\Cov(\bm{x}_i^*,\bm{u}_i)=E(\bm{x}_i^*\bm{u}_i')$ and $\Cov(\bm{x}_i^*,\bm{e}_i)=E(\bm{x}_i^*\bm{e}_i')$ are lower triangular matrices and $\Cov(\bm{e}_i,\bm{u}_i)=E(\bm{e}_i\bm{u}_i')=\bmg{\Sigma}_{eu}$ and $\Var(\bm{e}_i)=E(\bm{e}_i\bm{e}_i')=\bmg{\Sigma}_{ee}$ are diagonal matrices under the assumptions. For the initial condition, we assume that $y_{i0}$ is uncorrelated with $u_{it}$ and $e_{it}$ for $t=1,...,T$, while it may be correlated with $\bmg{\eta}_i$. 

In vector form, the above models can be written as
\begin{eqnarray*}
\bm{y}_i &=& \bmg{\mu} + \alpha \bm{y}_{i,-1} + \beta \bm{x}_i^* + \bm{F} \bmg{\eta}_{i} + \bm{u}_{i}, \\
\bm{x}_i &=& \bm{x}_i^* + \bm{e}_{i}.
\end{eqnarray*}
The model to be estimated is given by
\begin{eqnarray*}
\bm{y}_i &=& \bmg{\mu} + \alpha \bm{y}_{i,-1} + \beta \bm{x}_i + \bmg{\eps}_i, \\
\bmg{\eps}_i &=& \bm{F} \bmg{\eta}_{i} + \bm{u}_{i} - \beta  \bm{e}_{i}.
\end{eqnarray*}
Using this, we have 
\begin{eqnarray*}
\Cov(\bm{x}_i, \bmg{\eps}_i) &=& E(\bm{x}_i^*\bmg{\eta}_i')\bm{F}'  + E\left( \bm{x}_{i}\bm{u}_{i}^{\prime }\right) - \beta E\left( \bm{x}_{i}\bm{e}_{i}^{\prime }\right)  \\
&=& E(\bm{x}_i^*\bmg{\eta}_i')\bm{F}'  + \left[ E\left( \bm{x}_{i}^{\ast }\bm{u}_{i}^{\prime }\right) + E\left( \bm{e}_{i}\bm{u}_{i}^{\prime }\right) \right] -\beta \left[ E\left( \bm{x}_{i}^{\ast }\bm{e}_{i}^{\prime }\right) + E\left( \bm{e}_{i}\bm{e}_{i}^{\prime }\right) \right]  \\
&=& \bmg{\Sigma}_{x \eta} \bm{F}' + \bm{A}_y  -\beta  \bm{A}_x  
\end{eqnarray*}
where $\bmg{\Sigma}_{x \eta} = E(\bm{x}_i^{\ast} \bmg{\eta}_i')$, $\bm{A}_y = E(\bm{x}_i^{\ast} \bm{u}_i') + E(\bm{e}_i \bm{u}_i')$ and $\bm{A}_x = E(\bm{x}_i^{\ast} \bm{e}_i') + \bmg{\Sigma}_{ee}$,
and 
\begin{eqnarray*}
\Var(\bmg{\eps}_i) &=& \bm{F} \bmg{\Sigma}_{\eta \eta}\bm{F}' + \bm{V}_1, \\
\bm{V}_1 &=&  \bmg{\Sigma}_{uu}  + \beta^2  \bmg{\Sigma}_{ee}  - \beta (\bmg{\Sigma}_{eu} + \bmg{\Sigma}_{eu}').
\end{eqnarray*}
Since $\bm{A}_y  -\beta  \bm{A}_x $ is a lower triangular matrix, it can be written as $\bmg{\Sigma}_{xv}^{endo1}\bmg{\Pi}'$ with $\bmg{\Sigma}_{xv}^{endo1}=\bm{A}_y  -\beta  \bm{A}_x$, $r=0$ and $\bmg{\Pi}=\bm{I}_T$. Similarly,  since $\bm{V}_1$ is a diagonal matrix, it can be written as $\bmg{\Pi}\bmg{\Sigma}_{vv} \bmg{\Pi}'$ with $\bmg{\Sigma}_{vv}=\bm{V}_1$ and $\bmg{\Pi}=\bm{I}_T$. Assumption \ref{assERRG}(i) then requires the diagonal elements $\Var(u_{it} - \beta e_{it})$ of $\bm{V}_1$ to be positive, which holds unless $u_{it} - \beta e_{it} = 0$ with probability one. Moreover, since $\bmg{\eps}_i = \bm{F}\bmg{\eta}_i + \bm{u}_i - \beta\bm{e}_i$, the assumption on $y_{i0}$ above gives $\Cov(y_{i0},\bmg{\eps}_i) = \Cov(y_{i0},\bmg{\eta}_i)\bm{F}'$, so that condition (iii) holds. Hence, the model in (\ref{eq_EIV10}) with the specification of $x_{it}$ given by (\ref{eq_EIV20}) can be estimated using the CSA approach. As in the other examples, the identification of $\beta$ still requires Assumption \ref{assIDN-X} (or \ref{assIDN-YXW}). For instance, when $\bm{F} = \bmg{\iota}_T$ and $x_{it}^{\ast} = a_i + \xi_{it}$ with $\xi_{it}$ independent over $t$ and of $a_i$ and $y_{i0}$, and with $e_{it}$ uncorrelated with $\xi_{is}$ for $s > t$, $\Cov(x_{it}, x_{is})$ is the same for all $s > t$, and the rank condition in Section \ref{sec_assIDN-YXW_obs} (Section \ref{sec_assIDN-X_obs} when $\alpha = 0$) fails, as in the classical errors-in-variables problem.

\paragraph{Model with serial correlation}
Next, let us consider a model with serially correlated errors and serially correlated measurement errors.
\begin{align}
y_{it} &= \mu _{t} + \alpha y_{i,t-1} + \beta x_{it}^*+\bm{f}_{t}^{\prime } \bmg{\eta }_{i}+ \zeta_{it}, \label{eq_EIV1} \\
x_{it} &= x_{it}^{\ast }+ r_{it}, \label{eq_EIV2} 
\end{align}
where
\begin{align}
\zeta_{it} &= u_{it}+ \psi_{1} u_{i,t-1}+\cdots + \psi_{t-1} u_{i1}, \notag \\
r_{it} &= e_{it}+ \varpi_{1} e_{i,t-1}+\cdots + \varpi_{t-1} e_{i1}. \notag
\end{align}
In vector form, the above model can be written as
\begin{eqnarray*}
\bm{y}_i &=& \bmg{\mu} + \alpha \bm{y}_{i,-1} + \beta \bm{x}_i^* + \bm{F} \bmg{\eta}_{i} + \bmg{\Pi}_{y} \bm{u}_{i}, \\
\bm{x}_i &=& \bm{x}_i^* + \bmg{\Pi}_x \bm{e}_{i}.
\end{eqnarray*}
where $\bmg{\Pi}_y = \bmg{\Pi}(\bmg{\psi})$ and $\bmg{\Pi}_x = \bmg{\Pi}(\bmg{\varpi})$ with $\bmg{\varpi} = (\varpi_1,...,\varpi_{T-1})'$ are defined as in (\ref{eqPi}). We make the same assumptions on $u_{it}$, $e_{it}$, $x_{it}^{\ast}$ and $y_{i0}$ as above.
The model to be estimated is given by
\begin{eqnarray*}
\bm{y}_i &=&  \bmg{\mu} + \alpha \bm{y}_{i,-1} + \beta \bm{x}_i + \bmg{\eps}_i, \\
\bmg{\eps}_i &=& \bm{F} \bmg{\eta}_{i} + \bmg{\Pi}_{y} \bm{u}_{i} - \beta \bmg{\Pi}_x \bm{e}_{i}.
\end{eqnarray*}
Using this, we have 
\begin{eqnarray*}
\Cov(\bm{x}_i, \bmg{\eps}_i) &=& E(\bm{x}_i^*\bmg{\eta}_i')\bm{F}'  + E\left( \bm{x}_{i}\bm{u}_{i}^{\prime }\right) \bmg{\Pi }_{y}^{\prime}-\beta E\left( \bm{x}_{i}\bm{e}_{i}^{\prime }\right) \bmg{\Pi }_{x}^{\prime } \\
&=& E(\bm{x}_i^*\bmg{\eta}_i')\bm{F}'  + \left[ E\left( \bm{x}_{i}^{\ast }\bm{u}_{i}^{\prime }\right) +\bmg{\Pi }_{x} E\left( \bm{e}_{i}\bm{u}_{i}^{\prime }\right) \right] \bmg{\Pi }_{y}^{\prime }-\beta \left[ E\left( \bm{x}_{i}^{\ast }\bm{e}_{i}^{\prime }\right) +\bmg{\Pi }_{x}E\left( \bm{e}_{i}\bm{e}_{i}^{\prime }\right) \right] \bmg{\Pi }_{x}^{\prime } \\
&=& \bmg{\Sigma}_{x \eta} \bm{F}' + \bm{A}_y \bmg{\Pi }_{y}^{\prime } -\beta \bm{A}_x \bmg{\Pi }_{x}^{\prime } 
\end{eqnarray*}
where $\bmg{\Sigma}_{x \eta} = E(\bm{x}_i^{\ast} \bmg{\eta}_i')$, $\bm{A}_y = E(\bm{x}_i^{\ast} \bm{u}_i') + \bmg{\Pi}_x E(\bm{e}_i \bm{u}_i')$ and $\bm{A}_x = E(\bm{x}_i^{\ast} \bm{e}_i') + \bmg{\Pi}_x \bmg{\Sigma}_{ee}$,
and 
\begin{eqnarray*}
\Var(\bmg{\eps}_i) &=& \bm{F} \bmg{\Sigma}_{\eta \eta}\bm{F}' +  \bm{V}_2, \\
\bm{V}_2 &=& \bmg{\Pi}_y \bmg{\Sigma}_{uu} \bmg{\Pi}_y' + \beta^2 \bmg{\Pi}_x \bmg{\Sigma}_{e e} \bmg{\Pi}_x' - \beta (\bmg{\Pi}_y \bmg{\Sigma}_{eu}' \bmg{\Pi}_x' + \bmg{\Pi}_x \bmg{\Sigma}_{eu} \bmg{\Pi}_y').
\end{eqnarray*}

Since $\bm{A}_y \bmg{\Pi }_{y}^{\prime } -\beta \bm{A}_x \bmg{\Pi }_{x}^{\prime }$ cannot be expressed as $\bmg{\Sigma}_{xv}\bmg{\Pi}'$ and $\bm{V}_2$ cannot be expressed as $\bmg{\Pi} \bmg{\Sigma}_{vv}\bmg{\Pi}'$ in general, the proposed CSA approach cannot be applied to the case with serial correlation. An exception is the case $\bmg{\Pi}_x = \bmg{\Pi}_y = \bmg{\Pi}$, in which the idiosyncratic error and the measurement error have the same moving average coefficients. In this case, we have $\bm{A}_y \bmg{\Pi}_y' - \beta \bm{A}_x \bmg{\Pi}_x' = ( \bm{A}_y - \beta \bm{A}_x ) \bmg{\Pi}'$, where $\bm{A}_y - \beta \bm{A}_x$ is lower triangular, and $\bm{V}_2 = \bmg{\Pi} \{ \bmg{\Sigma}_{uu} + \beta^2 \bmg{\Sigma}_{ee} - \beta ( \bmg{\Sigma}_{eu} + \bmg{\Sigma}_{eu}' ) \} \bmg{\Pi}'$, where the matrix in the braces is diagonal, and its diagonal elements are required to be positive as above. Since condition (iii) holds as before, the CSA approach can be applied in this case.  Estimation and inference for such a model are separately studied in a companion paper \citet{Hayakawa_Yamagata_2022WP}.

\subsubsection*{Example 5: Production function}
Let us consider the estimation of the production function.
 There is a vast literature on the estimation of production functions using panel data. These include \citet{Mundlak_1961}, \citet{Olley_Pakes_1996}, \citet{Levinsohn_Petrin_2003}, \citet{Blundell_Bond_2000}, \citet{Ackerberg_Caves_Frazer_2015}, to name a few.

Let us consider the Cobb-Douglas production function:
\begin{eqnarray}
y_{it} = \beta_L l_{it} + \beta_K k_{it} + \omega_{it} \label{CD1}
\end{eqnarray}
where $y_{it}$ is the log of output, $l_{it}$ is the log of labor input and $k_{it}$ is the log of capital input. $\omega_{it}$ denotes a productivity shock that is unobserved to econometricians, but observed by firms when they choose their inputs. Therefore, $\omega_{it}$ is potentially correlated with $l_{it}$ and $k_{it}$.

We assume that $\omega_{it}$ can be decomposed as follows:
\begin{eqnarray}
\omega_{it} &=& \mu_{t} + \bmg{\kappa}_i'\bm{f}_{obs,t} +  \bmg{\lambda}_i'\bm{f}_{est,t} + \zeta_{it} \label{prod} \\
\zeta_{it} &=& v_{it}+ \psi_{1} v_{i,t-1}+\cdots + \psi_{t-1} v_{i1}, \notag 
\end{eqnarray}
where $\mu_{t}$ denotes the time effects that are common to all firms. The term $\bmg{\kappa}_i'\bm{f}_{obs,t}$ represents firm-specific responses to observed common factors $\bm{f}_{obs,t}$. When $f_{obs,t}=1$, it reduces to a firm-specific effect $\kappa_i$ that is constant over time. The interactive term $\bmg{\lambda}_i'\bm{f}_{est,t}$ denotes the heterogeneous effect of common shocks $\bm{f}_{est,t}$, such as common technology shocks, to all firms, where heterogeneity is allowed through the loading $\bmg{\lambda}_i$. \citet{Blundell_Bond_2000} consider the case of (\ref{prod}) with $f_{obs,t}=1$, without the interactive term $\bmg{\lambda}_i'\bm{f}_{est,t}$ and with an AR(1) idiosyncratic error. Since the moving average process in (\ref{prod}) contains a stationary AR(1) process as a special case (see Section \ref{sec_serial_AR}), this specification for $\omega_{it}$ can be seen as an extension of \citet{Blundell_Bond_2000}. Since firms observe $v_{it}$ when they choose their inputs, $v_{it}$ is potentially correlated with $l_{it}$ and $k_{it}$, which renders them endogenous. Since future shocks are unknown when the inputs are chosen, $l_{it}$ and $k_{it}$ are uncorrelated with $v_{is}$ for $s>t$, as required by Assumption \ref{assXK}(ii).

The models (\ref{CD1}) and (\ref{prod}) can be written as
\begin{eqnarray}
y_{it} = \mu_{t} + \beta_L l_{it} + \beta_K k_{it} + \bmg{\kappa}_i'\bm{f}_{obs,t} + \bmg{\lambda}_i'\bm{f}_{est,t} + \zeta_{it}  \label{CD_x}
\end{eqnarray}
This model is a two-regressor version of the model (\ref{eq1})--(\ref{eq_zeta}). 

Alternatively, if we assume that $\zeta_{it}$ follows an AR(1) process given by $\zeta_{it}=\rho \zeta_{i,t-1}+e_{it}$, using (\ref{prod}), the model (\ref{CD1}) can be written as
\begin{eqnarray}
y_{it} = \widetilde{\mu}_{t} + \rho y_{i,t-1} + \pi_{L0} l_{it} + \pi_{L1} l_{i,t-1} + \pi_{K0} k_{it} + \pi_{K1} k_{i,t-1} + \widetilde{\bmg{\kappa}}_i'\widetilde{\bm{f}}_{obs,t} + \bmg{\lambda}_i'\widetilde{\bm{f}}_{est,t} + e_{it} \label{CD_yx2}
\end{eqnarray}
where $\widetilde{\mu}_{t}=\mu_{t}-\rho \mu_{t-1}$, $\pi_{L0}=\beta_L$, $\pi_{L1}=-\rho \beta_L$, $\pi_{K0}=\beta_K$, $\pi_{K1}=-\rho \beta_K$, $\widetilde{\bmg{\kappa}}_i = (\bmg{\kappa}_i', -\rho\bmg{\kappa}_i')'$, $\widetilde{\bm{f}}_{obs,t} = (\bm{f}_{obs,t}', \bm{f}_{obs,t-1}')'$, $\widetilde{\bm{f}}_{est,t}=\bm{f}_{est,t} - \rho \bm{f}_{est,t-1}$. Since the second subvector of $\widetilde{\bmg{\kappa}}_i$ is $-\rho$ times the first, $\Var(\widetilde{\bmg{\kappa}}_i)$ is singular, and the columns of $(\bm{f}_{obs,t}', \bm{f}_{obs,t-1}')'$ are linearly dependent when $\bm{f}_{obs,t}$ contains deterministic terms. In estimation, we therefore keep only the linearly independent components of $(\bm{f}_{obs,t}', \bm{f}_{obs,t-1}')'$ and leave the covariance matrix of their loadings unrestricted, as in Section \ref{sec_emp_spec}. The coefficients satisfy the common factor restrictions $\pi_{L1}=-\rho \pi_{L0}$ and $\pi_{K1}=-\rho \pi_{K0}$. When $f_{obs,t}=1$, as in \citet{Blundell_Bond_2000}, $\widetilde{\bmg{\kappa}}_i'\widetilde{\bm{f}}_{obs,t}$ reduces to $(1-\rho)\kappa_i$, and without the interactive term, (\ref{CD_yx2}) is the ARDL$(1,1,1)$ model (\ref{eq_ARDL}) of Section \ref{sec_empirical}. This is a dynamic panel data model with endogenous regressors. For this form, the initial conditions $y_{i0}$, $l_{i0}$ and $k_{i0}$ are assumed to satisfy Assumptions \ref{assYINIG} and \ref{assXINIG}. Thus, the Cobb-Douglas production function  can be estimated within our framework, both in the static form (\ref{CD_x}) and in the dynamic form (\ref{CD_yx2}). 

\subsubsection*{Example 6: Partial adjustment model}
Partial adjustment models have been widely used in previous studies. Here, we focus on its use in the recent finance literature associated with measuring the speed of adjustment to the target capital structure \citep{Flannery_Rangan_2006,Lemmon_Roberts_Zender_2008,Huang_Ritter_2009,DeAngelo_Roll_2015,Westerlund_Karabiyik_Narayan_Narayan_2022}.

Suppose that firm $i$ has a target leverage ratio $L_{it}^*$ at $t$. Then, the partial adjustment process can be written as
\begin{eqnarray*}
\Delta L_{it} = \rho (L_{it}^*-L_{i,t-1})+ \zeta_{it}
\end{eqnarray*}
where $\Delta L_{it}=L_{it}-L_{i,t-1}$ and $\zeta_{it}$ is a serially correlated error that follows the moving average process (\ref{eq_zeta}). In this model, $\rho$ denotes the speed of adjustment (SOA) to the target leverage ratio. Since the target leverage ratio $L_{it}^*$ is usually unobservable, we need to specify it. Specifically, we assume that $L_{it}^*=\mu_{t-1}^{*}+\tau X_{i,t-1} + \bm{g}_{t-1}'\bmg{\eta}_i^*$ where $X_{i,t-1}$ denotes the observable time-varying firm characteristic, $\bmg{\eta}_i^*$ denotes the unobservable time-invariant characteristics of the firm and $\bm{g}_{t-1}$ denotes the time-varying factors that multiply them.\footnote{For notational simplicity, we assume a single regressor. However, multiple $x$'s are allowed in practice. Also, although we may use the current variables at $t$ instead of lagged variables at $t-1$ on the right-hand side, we follow the literature and use lagged variables at $t-1$ for the model of $L_{it}^*$.} Then, the above model can be written as
\begin{eqnarray}
L_{it} = \rho \mu_{t-1}^{*}+ (1-\rho) L_{i,t-1} + \rho \tau X_{i,t-1} + \rho \bm{g}_{t-1}'\bmg{\eta}_i^* + \zeta_{it}. \label{eq_L}
\end{eqnarray}
Because the regressor $X_{i,t-1}$ is a lagged variable, this specification is different from the conventional dynamic panel model, where the current value of $X$ appears as a regressor. However, by letting $y_{it}=L_{it}$, $\mu_{t}=\rho \mu_{t-1}^{*}$, $\alpha=1-\rho$, $\beta=\rho \tau$, $x_{it}=X_{i,t-1}$, $\bm{f}_t=\bm{g}_{t-1}$ and $\bmg{\eta}_i = \rho \bmg{\eta}_i^*$, this model can be written as
\begin{eqnarray*}
y_{it} = \mu_{t} + \alpha y_{i,t-1} +  \beta x_{it}+ \bm{f}_t' \bmg{\eta}_i + \zeta_{it}.
\end{eqnarray*}
This is a special case of model (\ref{model_yx}) where the time-invariant regressor $w_i$ is removed. Since $x_{it}=X_{i,t-1}$ is determined at period $t-1$, it is natural to treat it as a predetermined regressor in Assumption \ref{assXK}(ii). We also assume that the initial condition $L_{i0}$ satisfies Assumption \ref{assYINIG}, and that $\zeta_{it}$ starts at $t=1$, so that $L_{i0}$ and $x_{i1} = X_{i0}$ are uncorrelated with $v_{i1},...,v_{iT}$. Hence, the model (\ref{eq_L}) can be estimated using the CSA approach after suitable redefinition of the variables. 

\newpage

\section{Linear expression and Jacobian matrix of the covariance structure} \label{sec_JAC}
This section considers the model of Section \ref{sec3} and the general model of Section \ref{sec_GEN}. We write their parameter vectors as $\bmg{\theta} = ( \bmg{\theta}_1', \bmg{\theta}_2' )'$, where $\bmg{\theta}_1$ consists of the coefficients of the model ($\beta$ in the model of Section \ref{sec3} and $\bmg{\delta}$ in the general model) and the parameters $\bmg{\varphi} = ( \bmg{\psi}', \bmg{\phi}' )'$ of the moving average part and of the estimated factors, and $\bmg{\theta}_2$ consists of the variance and covariance parameters. We give the covariance structure $\bm{h}_{zz}(\bmg{\theta}) = \VECH [ \bm{H}_{zz}(\bmg{\theta}) ]$ as a linear function of $\bmg{\theta}_2$ for given $\bmg{\theta}_1$, and the explicit form of its Jacobian matrix $\bm{G}(\bmg{\theta}) = \partial \bm{h}_{zz}(\bmg{\theta}) / \partial \bmg{\theta}'$. These results are provided for computation. The asymptotic variance $\bm{V}_{\theta}$ in Theorem \ref{thm3} depends on $\bm{G}_0 = \bm{G}(\bmg{\theta}^{0})$, and a consistent estimator of $\bm{V}_{\theta}$ is obtained by replacing $\bm{G}_0$ and $\bmg{\Psi}_0$ with $\bm{G}(\widehat{\bmg{\theta}}_{ML})$ and $\bmg{\Psi}(\widehat{\bmg{\theta}}_{ML})$, and $\bmg{\Omega}_0$ with the sample covariance matrix of $\bm{s}_i$. The Jacobian matrix also gives the explicit form of $\bm{G}_0$ in Assumption \ref{assCSA}(ii), which is examined in Section \ref{sec_assCSA}.

\subsection{Model of Section \ref{sec3}} \label{sec_JAC_main}

\begin{propositionS}[Linear expression] \label{prop1_main}
Let us consider the model given by (\ref{eq1})--(\ref{eq_zeta}) (or (\ref{eqV1})--(\ref{eqV3}) in vector form).  Then, for the model-implied covariance matrix $\bm{H}_{zz}(\bmg{\theta})$ given in (\ref{H_zz1}), we have
\begin{eqnarray*}
\bm{h}_{zz}(\bmg{\theta}) = \VECH \left[\bm{H}_{zz}(\bmg{\theta}_1, \bmg{\theta}_2) \right] = \mathbb{Q}_{T,T}  \bmg{\Upsilon } \left( \beta \right) \bm{C}_{uu} \left( \bmg{\varphi} \right) \bmg{\theta }_{2}
\end{eqnarray*}
where $\mathbb{Q}_{T,T}$ is a nonsingular permutation matrix defined in (\ref{defRR}), and
\begin{eqnarray}
\bmg{\Upsilon }\left( {\beta }\right)  &=&\left[ 
\begin{array}{ccc}
\bm{I}_{T^*}  & 2 \beta \mathbb{D}_{T}^{+}  & \beta^2 \bm{I}_{T^*} \\ 
\bm{0} & \bm{I}_{T^2}  &  \beta \mathbb{D}_{T} \\ 
\bm{0} & \bm{0} & \bm{I}_{T^*}
\end{array}
\right]  \label{Ups_single} \\
\bm{C}_{uu}\left( \bmg{\varphi} \right) &=& \left[ 
\begin{array}{ccc}
\bm{C}_{\eps \eps }\left( \bmg{\varphi} \right)  & \bm{0} & \bm{0} \\ 
\bm{0} & \bmg{\Gamma}_{x\eps }\left( \bmg{\varphi} \right)  & \bm{0} \\ 
\bm{0} & \bm{0} & \bm{I}_{T^*}
\end{array}
\right], \notag
\end{eqnarray}
$\bmg{\theta} = \left( \bmg{\theta}_1', \bmg{\theta}_2' \right)'$, $\bmg{\theta}_1 = \left( \beta, \bmg{\varphi}' \right)'$, $\bmg{\theta}_2 = \left( \bmg{\sigma}_{\eps \eps}', \bmg{\omega}_{x \eps}^{\prime}, \bmg{\sigma}_{xx}' \right)'$, $T^*=T(T+1)/2$, $\bm{C}_{\eps \eps }\left( \bmg{\varphi} \right)$ is defined in (\ref{eqC_epseps}) in Proposition \ref{prop2_GEN} with $\eps_{it}=\eps_{it}^{G}$, and $\bmg{\Gamma}_{x\eps } (\bmg{\varphi})$ is defined in Lemma \ref{lem2}(a).
\end{propositionS}
The proof is provided in Section \ref{proof_prop1_main}.  

\begin{propositionS}[Jacobian matrix] \label{prop2_main}
Let us consider the model given by (\ref{eq1})--(\ref{eq_zeta}) (or (\ref{eqV1})--(\ref{eqV3}) in vector form). Then, the Jacobian matrix associated with $\bm{h}_{zz}(\bmg{\theta})=\VECH \left[ \bm{H}_{zz}(\bmg{\theta}) \right]$ defined in (\ref{H_zz1}) is given by
\begin{eqnarray*}
\bm{G} \left( \bmg{\theta} \right)  = \frac{\partial \bm{h}_{zz} \left( \bmg{\theta} \right) }{\partial \bmg{\theta}^{\prime }} = \mathbb{Q}_{T,T} \bmg{\Upsilon }\left( \beta \right) \bm{D}\left(  \bmg{\theta} \right)  
\end{eqnarray*}
where $\mathbb{Q}_{T,T}$ is a nonsingular permutation matrix defined in (\ref{defRR}), $\bmg{\Upsilon }\left( {\beta }\right)$ is defined in (\ref{Ups_single})  and 
\begin{eqnarray*}
\bm{D} \left(  \bmg{\theta} \right)  = \left[ 
\begin{array}{cccc}
2 \mathbb{D}_{T}^{+}  \bm{h}_{x\eps }^{\star} \left( \bmg{\varphi},\bmg{\omega}_{x\eps}\right)  &  \bm{D}_{\eps \eps }^{\theta_{\eps \eps} }\left(  \bmg{\theta}_{\eps \eps} \right)  & \bm{0} & \bm{0} \\ 
\VEC \left[ \bmg{\Sigma}_{xx} \right] & \bm{D}_{x \eps}^{\theta_{\eps \eps} }\left(  \bmg{\theta}_{x \eps} \right)  & \bmg{\Gamma}_{x \eps }\left(  \bmg{\varphi} \right) & \bm{0} \\ 
\bm{0} & \bm{0} &  \bm{0} & \bm{I}_{T^*}
\end{array}
\right] \notag
\end{eqnarray*}
where $\bm{h}_{x\eps }^{\star} \left( \bmg{\varphi},\bmg{\omega}_{x\eps}\right) = \VEC \left[ \bm{H}_{x\eps }^{\star \prime} \left( \bmg{\varphi},\bmg{\omega}_{x\eps}\right) \right]$ with $\bm{H}_{x\eps }^{\star} \left( \bmg{\varphi},\bmg{\omega}_{x\eps}\right)$ defined in (\ref{H_x_eps_star}),
\begin{eqnarray*}
\bm{D}_{\eps \eps}^{{\theta}_{\eps \eps}}(\bmg{\theta}_{\eps \eps} ) &=& \left[
\begin{array}{cc:c}
 \dfrac{\partial \bm{h}_{\eps \eps}(\bmg{\theta}_{\eps \eps} )}{\partial \bmg{\psi}' }  &  \dfrac{\partial \bm{h}_{\eps \eps}(\bmg{\theta}_{\eps \eps} )}{\partial \bmg{\phi}' }  &  \dfrac{\partial \bm{h}_{\eps \eps}(\bmg{\theta}_{\eps \eps} )}{\partial \bmg{\sigma}_{\eps \eps}' } 
\end{array}
\right] \\
&=&  \left[
\begin{array}{c:c}
 \dfrac{\partial \bm{h}_{\eps \eps}(\bmg{\theta}_{\eps \eps} )}{\partial \bmg{\varphi}' }   &  \dfrac{\partial \bm{h}_{\eps \eps}(\bmg{\theta}_{\eps \eps} )}{\partial \bmg{\sigma}_{\eps \eps}' } 
\end{array}
\right] =   \left[
\begin{array}{c:c}
\bm{D}_{\eps \eps}^{\varphi}(\bmg{\theta}_{\eps \eps} )  & \bm{D}_{\eps \eps}^{{\sigma}_{\eps \eps}}(\bmg{\theta}_{\eps \eps} )
\end{array}
\right], \\
 \bm{D}_{x\eps}^{\theta_{\eps \eps} }\left(  \bmg{\theta}_{x \eps} \right) &=&  \left[
\begin{array}{cc:c}
 \dfrac{\partial \bm{h}_{x \eps}^{\star} (\bmg{\theta}_{x \eps} )}{\partial \bmg{\psi}' }  &  \dfrac{\partial \bm{h}_{x \eps}^{\star} (\bmg{\theta}_{x \eps} )}{\partial \bmg{\phi}' }  &  \dfrac{\partial \bm{h}_{x \eps}^{\star} (\bmg{\theta}_{x \eps} )}{\partial \bmg{\sigma}_{\eps \eps}' } 
\end{array}
\right] =   \left[
\begin{array}{c:c}
 \dfrac{\partial \bm{h}_{x \eps}^{\star} (\bmg{\theta}_{x \eps} )}{\partial \bmg{\varphi}' }   &  \bm{0}
\end{array}
\right]  =   \left[
\begin{array}{c:c}
 \bm{D}_{x\eps}^{\varphi }\left(  \bmg{\theta}_{x \eps} \right)    &  \bm{0}
\end{array}
\right] 
\end{eqnarray*}
$\bmg{\theta}_{\eps \eps} = \left( \bmg{\varphi}', \bmg{\sigma}_{\eps \eps}' \right)'$, $\bmg{\theta}_{x \eps} = \left( \bmg{\varphi}', \bmg{\omega}_{x \eps}' \right)'$, 
$\bm{h}_{\eps \eps}(\bmg{\theta}_{\eps \eps}) = \VECH \left[ \bm{H}_{\eps \eps}(\bmg{\theta}_{\eps \eps}) \right]$,  $\bmg{\Gamma}_{x\eps }\left(  \bmg{\varphi} \right)$ is defined in Lemma \ref{lem2}(a) and $T^*=T(T+1)/2$.

\end{propositionS} 
The proof is provided in Section \ref{proof_prop2_main}.

\subsection{General model} \label{sec_JAC_GEN}
We consider the general model (\ref{model_calX}) or (\ref{Bz2}) of Section \ref{sec_GEN}, whose model-implied covariance matrix is given in Proposition \ref{prop1_GEN}.

\begin{propositionS}[Linear expression] \label{prop3_GEN}

Let us consider the model given by (\ref{model_calX}) or (\ref{Bz2}), which has the covariance structure given in Proposition \ref{prop1_GEN}. Then, we have
\begin{eqnarray*}
\bm{h}_{zz}(\bmg{\theta}) = \VECH \left[\bm{H}_{zz}(\bmg{\theta}_1, \bmg{\theta}_2) \right] = \mathbb{Q}_{T,p_2}  \bmg{\Upsilon } \left( \bmg{\delta} \right) \bm{C}_{uu} \left( \bmg{\varphi} \right) \bmg{\theta }_{2}
\end{eqnarray*}
where $\mathbb{Q}_{T,p_2}$ is a nonsingular permutation matrix defined in (\ref{defRR}), and
\begin{eqnarray}
\bmg{\Upsilon }\left( \bmg{\delta }\right)  &=&\left[ 
\begin{array}{ccc}
\mathbb{D}_{T}^{+}\left( \bm{B}_{11}^{-1}\otimes \bm{B}_{11}^{-1}\right) \mathbb{D}_{T} & -2\mathbb{D}_{T}^{+}\left( \bm{B}_{11}^{-1}\bm{B}_{12}\otimes \bm{B}_{11}^{-1}\right)  & \mathbb{D}_{T}^{+}\left( \bm{B}_{11}^{-1}\bm{B}_{12}\otimes \bm{B}_{11}^{-1}\bm{B}_{12}\right) \mathbb{D}_{p_{2}} \\ 
\bm{0} & \left( \bm{I}_{p_{2}}\otimes \bm{B}_{11}^{-1}\right)  & -\left( \bm{I}_{p_{2}} \otimes \bm{B}_{11}^{-1}\bm{B}_{12} \right) \mathbb{D}_{p_{2}} \\ 
\bm{0} & \bm{0} & \bm{I}_{p_2^*}
\end{array}
\right], \notag \\ \label{eqUps} \\
\bm{C}_{uu}\left( \bmg{\varphi} \right) &=& \left[ 
\begin{array}{ccc}
\bm{C}_{\eps \eps }\left( \bmg{\varphi} \right)  & \bm{0} & \bm{0} \\ 
\bm{0} & \bm{C}_{z_{2}\eps }\left( \bmg{\varphi} \right)  & \bm{0} \\ 
\bm{0} & \bm{0} & \bm{I}_{p_2^*}
\end{array}
\right] \notag
\end{eqnarray}
$\bmg{\theta}_1$ and $\bmg{\theta}_2$ are defined in (\ref{def_theta12}), $p_2^*=p_2(p_2+1)/2$,  $\bm{C}_{\eps \eps }\left( \bmg{\varphi} \right)$ is defined in (\ref{eqC_epseps}) in Proposition \ref{prop2_GEN}, and $\bm{C}_{z_{2}\eps } (\bmg{\varphi})$ satisfies $\VEC \left[ \bm{H}_{z_2 \eps}' (\bmg{\varphi}, \bmg{\sigma}_{z_2 \eps}) \right] = \bm{C}_{z_{2}\eps } (\bmg{\varphi}) \bmg{\sigma}_{z_2 \eps}$ and is given in (\ref{C_z2eps}) below.

\end{propositionS}

The proof is provided in Section \ref{proof_prop3_GEN}.

\

The matrix $\bm{C}_{z_2\eps}(\bmg{\varphi})$ in Proposition \ref{prop3_GEN} is obtained as follows. For $k=1,...,K_x$, let $\bm{C}_{x\eps}^{(k)}\left( \bmg{\varphi} \right)$ be defined by
\begin{eqnarray}
\bm{C}_{x\eps}^{(k)}\left( \bmg{\varphi} \right) = 
\begin{cases}
\bm{C}_{x\eps}^{exo} \left( \bmg{\varphi} \right) & \text{for Case Exo} \\
\bm{C}_{x\eps}^{pre1} \left( \bmg{\varphi} \right) & \text{for Case Pre-A} \\
\bm{C}_{x\eps}^{pre2} \left( \bmg{\varphi} \right) & \text{for Case Pre-B} \\
\bm{C}_{x\eps}^{endo1} \left( \bmg{\varphi} \right) & \text{for Case Endo-A} \\
\bm{C}_{x\eps}^{endo2} \left( \bmg{\varphi} \right) & \text{for Case Endo-B} \\
\end{cases} \label{C_x_eps}
\end{eqnarray}
where ``Case'' is determined for each $k$ by (\ref{cases}) with $r=r^{(k)}$, and $\bm{C}_{x\eps}^{j} \left( \bmg{\varphi} \right)$ for $j=exo$, $pre1$, $pre2$, $endo1$ and $endo2$ is defined in Lemma \ref{lem3_PRE} with $r=r^{(k)}$. Then we have
\begin{eqnarray}
\bm{C}_{z_2\eps}(\bmg{\varphi}) &=& \diag \left[  \left( \bm{I}_{L_y} \otimes \bm{F} \right), \ \bm{C}_{\widetilde{x}\eps}^{(1)}(\bmg{\varphi}), \ ..., \ \bm{C}_{\widetilde{x}\eps}^{(K_x)}(\bmg{\varphi}), \ \left( \bm{I}_{K_w} \otimes \bm{F} \right) \right], \label{C_z2eps} \\
\bm{C}_{\widetilde{x}\eps}^{(k)}(\bmg{\varphi}) &=& \begin{cases}
\bm{C}_{x\eps}^{(k)}(\bmg{\varphi}) & \text{for } L_k = 0 \\
\diag \left[ \left( \bm{I}_{L_k} \otimes \bm{F} \right), \ \bm{C}_{x\eps}^{(k)}(\bmg{\varphi}) \right] & \text{for } L_k \ge 1
\end{cases}, \quad (k=1,...,K_x), \notag
\end{eqnarray}
where the first block is absent when $L_y = 0$ and the last block is absent when $K_w = 0$. The diagonal blocks of $\bm{C}_{z_2\eps}(\bmg{\varphi})$ correspond to the blocks of $\bm{H}_{z_2\eps}$ in (\ref{def_Hz2eps}). The derivation is provided in Section \ref{proof_C_z2eps}.

\

The Jacobian matrix of $\bm{h}_{zz}(\bmg{\theta})$ is given in the following proposition.

\begin{propositionS}[Jacobian matrix] \label{prop4_GEN}
Let us consider the model given by (\ref{model_calX}) or (\ref{Bz2}). Then, the Jacobian matrix of $\bm{h}_{zz}(\bmg{\theta})$ with respect to $\bmg{\theta}$ is given by
\begin{eqnarray*}
\bm{G} \left( \bmg{\theta} \right) = \frac{\partial \bm{h}_{zz} \left( \bmg{\theta} \right) }{\partial \bmg{\theta}^{\prime }} = \mathbb{Q}_{T,p_2} \bmg{\Upsilon }\left( \bmg{\delta }\right) \bm{D} \left(  \bmg{\theta} \right)  
\end{eqnarray*}
where $\mathbb{Q}_{T,p_2}$ is a nonsingular permutation matrix defined in (\ref{defRR}), $\bmg{\Upsilon }\left( \bmg{\delta }\right)$ is defined in (\ref{eqUps}), and $\bm{D} \left(  \bmg{\theta} \right)$ is given by  
\begin{eqnarray*}
\bm{D} \left(  \bmg{\theta} \right)  = \left[ 
\begin{array}{cccc}
\bm{D}_{\eps \eps }^{\delta  }\left(  \bmg{\theta} \right) & \bm{D}_{\eps \eps }^{\theta_{\eps \eps} }\left(  \bmg{\theta}_{\eps \eps}  \right) &   \bm{0} & \bm{0} \\ 
\bm{D}_{z_2 \eps }^{\delta  }\left(  \bmg{\theta} \right) & \bm{D}_{z_{2}\eps}^{\theta_{\eps \eps} }\left(  \bmg{\theta}_{z_2 \eps} \right)  & \bm{C}_{z_{2}\eps } \left(  \bmg{\varphi} \right) & \bm{0} \\ 
\bm{0} & \bm{0} & \bm{0}  & \bm{I}_{p_2^*}
\end{array}
\right]
\end{eqnarray*}
where
\begin{eqnarray*}
\bm{D}_{\eps \eps }^{\delta  } \left(  \bmg{\theta} \right) &=& -2\mathbb{D}_{T}^{+}
\left[
\begin{array}{ccc}
 \VEC \left[ \left( \dfrac{ \partial \bm{B}_{1}(\bmg{\delta})}{\partial \delta_1} \right)  \bm{H}_{z\eps }\left(  \bmg{\theta} \right)  \right]  & \cdots & \VEC \left[ \left( \dfrac{ \partial \bm{B}_{1}(\bmg{\delta})}{\partial \delta_{K_{\mathcal{X}}}} \right) \bm{H}_{z\eps} \left(  \bmg{\theta} \right)  \right]
\end{array}
\right], \notag \\
\bm{D}_{z_2 \eps }^{\delta  } \left(  \bmg{\theta} \right) &=& - \left[
\begin{array}{ccc}
 \VEC \left[ \left( \dfrac{ \partial \bm{B}_{1}(\bmg{\delta})}{\partial \delta_1} \right) \bm{H}_{zz_2 }\left(  \bmg{\theta} \right)  \right]  & \cdots & \VEC \left[  \left( \dfrac{ \partial \bm{B}_{1}(\bmg{\delta})}{\partial \delta_{K_{\mathcal{X}}}} \right)   \bm{H}_{zz_2} \left(  \bmg{\theta} \right)  \right]
\end{array}
\right], \notag \\
\bm{D}_{\eps \eps}^{{\theta}_{\eps \eps}}(\bmg{\theta}_{\eps \eps} ) &=& \left[
\begin{array}{cc:c}
 \dfrac{\partial \bm{h}_{\eps \eps}(\bmg{\theta}_{\eps \eps} )}{\partial \bmg{\psi}' }  &  \dfrac{\partial \bm{h}_{\eps \eps}(\bmg{\theta}_{\eps \eps} )}{\partial \bmg{\phi}' }  &  \dfrac{\partial \bm{h}_{\eps \eps}(\bmg{\theta}_{\eps \eps} )}{\partial \bmg{\sigma}_{\eps \eps}' } 
\end{array}
\right] \\
&=&  \left[
\begin{array}{c:c}
 \dfrac{\partial \bm{h}_{\eps \eps}(\bmg{\theta}_{\eps \eps} )}{\partial \bmg{\varphi}' }   &  \dfrac{\partial \bm{h}_{\eps \eps}(\bmg{\theta}_{\eps \eps} )}{\partial \bmg{\sigma}_{\eps \eps}' } 
\end{array}
\right] =   \left[
\begin{array}{c:c}
\bm{D}_{\eps \eps}^{\varphi}(\bmg{\theta}_{\eps \eps} )  & \bm{D}_{\eps \eps}^{{\sigma}_{\eps \eps}}(\bmg{\theta}_{\eps \eps} )
\end{array}
\right], \\
\bm{D}_{z_{2}\eps}^{\theta_{\eps \eps}  }\left(  \bmg{\theta}_{z_{2}\eps} \right)  &=& \left[
\begin{array}{cc:c}
 \dfrac{\partial \VEC \left[  \bm{H}_{z_2 \eps }^{ \prime} \right]}{\partial \bmg{\psi}'} & \dfrac{\partial \VEC \left[  \bm{H}_{z_2 \eps }^{ \prime} \right]}{\partial \bmg{\phi}'}  & \dfrac{\partial \VEC \left[  \bm{H}_{z_2 \eps }^{ \prime} \right]}{\partial \bmg{\sigma}_{\eps \eps}'} 
\end{array}
\right] =  \left[
\begin{array}{c:c}
\bm{D}_{z_2 \eps}^{\varphi }(\bmg{\theta}_{z_{2}\eps}) & \bm{0}  
\end{array}
\right],  \notag \\
\bm{D}_{z_2 \eps}^{\varphi }(\bmg{\theta}_{z_2 \eps}) &=&  \left[
\begin{array}{cc}
 \dfrac{\partial \VEC \left[  \bm{H}_{z_2 \eps }^{ \prime} \right]}{\partial \bmg{\psi}'} & \dfrac{\partial \VEC \left[  \bm{H}_{z_2 \eps }^{ \prime} \right]}{\partial \bmg{\phi}'}  
\end{array}
\right] =  \left[
\begin{array}{cc}
\bm{D}_{z_2 \eps}^{\psi }(\bmg{\theta}_{z_2 \eps})  & \bm{D}_{z_2 \eps}^{\phi }(\bmg{\theta}_{z_2 \eps})  
\end{array}
\right],  \notag \\
\bm{H}_{z \eps} (\bmg{\theta}) &=& \left[
\begin{array}{c}
\bm{H}_{y \eps} (\bmg{\theta}) \\
\bm{H}_{z_2 \eps} (\bmg{\theta}) 
\end{array}
\right] = \bm{H}_{z z} (\bmg{\theta}) \bm{B}_1'(\bmg{\delta}), \\
\bm{H}_{z z_2} (\bmg{\theta}) &=& \left[
\begin{array}{c}
\bm{H}_{y z_2} (\bmg{\theta}) \\
\bm{H}_{z_2 z_2} (\bmg{\theta}) 
\end{array}
\right], \\
 \left( \dfrac{ \partial \bm{B}_{1}(\bmg{\delta})}{\partial \delta_{k}} \right) \bm{H}_{z \eps }\left(  \bmg{\theta} \right) &=&  \left( \dfrac{ \partial \bm{B}_{11}(\bmg{\alpha})}{\partial \delta_{k}} \right)  \bm{H}_{y\eps }\left(  \bmg{\theta} \right) +   \left( \dfrac{ \partial \bm{B}_{12}(\bmg{\delta})}{\partial \delta_{k}} \right)  \bm{H}_{z_2 \eps }\left(  \bmg{\theta} \right), \quad (k=1,...,K_{\mathcal{X}})  \\
 \left( \dfrac{ \partial \bm{B}_{1}(\bmg{\delta})}{\partial \delta_{k}} \right)  \bm{H}_{zz_2 }\left(  \bmg{\theta} \right) &=&  \left( \dfrac{ \partial \bm{B}_{11}(\bmg{\alpha})}{\partial \delta_{k}} \right)  \bm{H}_{yz_2 }\left(  \bmg{\theta} \right) +   \left( \dfrac{ \partial \bm{B}_{12}(\bmg{\delta})}{\partial \delta_{k}} \right)  \bm{H}_{z_2 z_2 }\left(  \bmg{\theta} \right) , \quad (k=1,...,K_{\mathcal{X}}) 
\end{eqnarray*}
 and $\bm{C}_{z_{2}\eps }\left( \bmg{\varphi} \right)$ is given in (\ref{C_z2eps}). 

\end{propositionS}
The proof is provided in Section \ref{proof_prop4_GEN}.

\bigskip

\begin{remarkS}\normalfont{
Two remarks on Propositions \ref{prop1_main}--\ref{prop4_GEN} are in order. First, $\bmg{\Upsilon}(\bmg{\delta})$ is block upper triangular, and its diagonal blocks $\mathbb{D}_{T}^{+}(\bm{B}_{11}^{-1}\otimes \bm{B}_{11}^{-1})\mathbb{D}_{T}$, $\bm{I}_{p_2}\otimes \bm{B}_{11}^{-1}$ and $\bm{I}_{p_2^*}$ are nonsingular. The inverse of the first block is $\mathbb{D}_{T}^{+}(\bm{B}_{11}\otimes \bm{B}_{11})\mathbb{D}_{T}$ \citep[][Exercise~11.31(b)]{Abadir_Magnus_2005}. Since $\mathbb{Q}_{T,p_2}$ is also nonsingular, $\bm{G}(\bmg{\theta})$ has full column rank if and only if $\bm{D}(\bmg{\theta})$ has full column rank. The same holds for Proposition \ref{prop2_main}, where $\bmg{\Upsilon}(\beta)$ is block upper triangular with identity matrices on the diagonal. This fact is used in Section \ref{sec_assCSA}. Second, the model of Section \ref{sec3} is the special case of the general model with $\bm{z}_{2i} = \bm{x}_i$, $\bm{B}_{11} = \bm{I}_T$ and $\bm{B}_{12} = -\beta \bm{I}_T$. Substituting these into (\ref{eqUps}) gives (\ref{Ups_single}), so that Propositions \ref{prop1_main} and \ref{prop2_main} are special cases of Propositions \ref{prop3_GEN} and \ref{prop4_GEN}.
}\end{remarkS}

\

The blocks of $\bm{D}(\bmg{\theta})$ in Propositions \ref{prop2_main} and \ref{prop4_GEN} that involve derivatives with respect to $\bmg{\varphi} = ( \bmg{\psi}', \bmg{\phi}' )'$ have explicit forms. Let $\bm{J}_j$ be the $T \times T$ matrix with ones on the $j$th subdiagonal and zeros elsewhere, as in Section \ref{sec_prelim_MA}, so that $\bmg{\Pi} = \bm{I}_T + \sum_{j=1}^{T-1} \psi_j \bm{J}_j$, and let $\mathbb{S}_{\phi} = \bm{I}_{m_{est}} \otimes [ \bm{I}_{T-m_{est}}, \bm{0}_{(T-m_{est}) \times m_{est}} ]'$, so that $\VEC [ \dif \bm{F}_{est} ] = \mathbb{S}_{\phi} \dif \bmg{\phi}$ under the normalization of Section \ref{sec_norm}. For the general model, write
\begin{equation*}
\bm{H}_{z_2\eps}(\bmg{\varphi}, \bmg{\sigma}_{z_2\eps}) = \bmg{\Sigma}_{z_2\kappa} \bm{F}_{obs}' + \bmg{\Sigma}_{z_2\lambda} \bm{F}_{est}' + \bmg{\Sigma}_{z_2 v} \bmg{\Pi}' + \bmg{\Sigma}_{z_2\eps}^{\vartheta},
\end{equation*}
where the $p_2 \times m_{obs}$, $p_2 \times m_{est}$, $p_2 \times T$ and $p_2 \times T$ matrices on the right collect the elements of $\bmg{\sigma}_{z_2\eps}$, with zeros in the places restricted to zero, and $\bmg{\Sigma}_{z_2\eps}^{\vartheta}$ contains the reparametrized rows $\bmg{\vartheta}_{x_t\eps}^{(k)\prime}$. The corresponding rows of $\bmg{\Sigma}_{z_2\kappa}$, $\bmg{\Sigma}_{z_2\lambda}$ and $\bmg{\Sigma}_{z_2 v}$ are zero. These matrices and $\bmg{\Sigma}_{vv}$ and $\bmg{\Sigma}_{\lambda\lambda}$ do not depend on $\bmg{\varphi}$. Using $\dif ( \bm{A} \bm{M} \bm{A}' ) = (\dif \bm{A}) \bm{M} \bm{A}' + \bm{A} \bm{M} (\dif \bm{A})'$ for a matrix $\bm{M}$ that does not depend on $\bmg{\varphi}$, $\mathbb{D}_{T}^{+}\mathbb{K}_{T,T} = \mathbb{D}_{T}^{+}$ and Lemma \ref{lemS1}(a), we obtain
\begin{align*}
\frac{\partial \bm{h}_{\eps\eps}}{\partial \psi_j} &= 2 \mathbb{D}_{T}^{+} \VEC [ \bm{J}_j \bmg{\Sigma}_{vv} \bmg{\Pi}' ], & \frac{\partial \VEC [ \bm{H}_{z_2\eps}' ]}{\partial \psi_j} &= \VEC [ \bm{J}_j \bmg{\Sigma}_{z_2 v}' ], \qquad (j=1,...,T-1), \\
\frac{\partial \bm{h}_{\eps\eps}}{\partial \bmg{\phi}'} &= 2 \mathbb{D}_{T}^{+} ( \bm{F}_{est} \bmg{\Sigma}_{\lambda\lambda} \otimes \bm{I}_T ) \mathbb{S}_{\phi}, & \frac{\partial \VEC [ \bm{H}_{z_2\eps}' ]}{\partial \bmg{\phi}'} &= ( \bmg{\Sigma}_{z_2\lambda} \otimes \bm{I}_T ) \mathbb{S}_{\phi},
\end{align*}
which give the $j$th columns of $\bm{D}_{\eps\eps}^{\psi}$ and $\bm{D}_{z_2\eps}^{\psi}$, as well as $\bm{D}_{\eps\eps}^{\phi}$ and $\bm{D}_{z_2\eps}^{\phi}$. For the model of Section \ref{sec3}, the same expressions with $\bm{z}_{2i}$ replaced by $\bm{x}_i$ give $\bm{D}_{x\eps}^{\varphi}(\bmg{\theta}_{x\eps}) = [ \partial \bm{h}_{x\eps}^{\star}(\bmg{\theta}_{x\eps}) / \partial \bmg{\psi}', \partial \bm{h}_{x\eps}^{\star}(\bmg{\theta}_{x\eps}) / \partial \bmg{\phi}' ]$, where the last $m$ rows of $\bmg{\Sigma}_{x\lambda}$ and $\bmg{\Sigma}_{xv}$ are set to zero, because the corresponding rows of $\bm{H}_{x\eps}^{\star}$ are the free parameters $\bmg{\vartheta}_{x_t\eps}'$. When $m_{est} = 0$ or the idiosyncratic error is serially uncorrelated, the corresponding blocks are absent.

\newpage

\section{Practical issues} \label{sec_practical}
In this section, we discuss some practical issues which users might encounter.

\subsection{A unified procedure} \label{sec_unified}

Although the model (\ref{model_general}) includes many empirically relevant models, all of them can be estimated in a unified way simply by choosing the model specification. Specifically, our estimation procedure proceeds as follows.
\begin{itemize}
\setlength{\itemsep}{0.0cm}
\item[(i)] Choose whether to include the lagged dependent variables $y_{i,t-\ell}$, $(\ell=1,...,L_y)$. If they are included, specify the lag length $L_y$.
\item[(ii)] For each time-varying regressor $x_{it}^{(k)}$, specify whether it is strictly exogenous, predetermined or endogenous, and determine its lag length $L_k$ and, for a predetermined or endogenous regressor, the value of $r^{(k)}$ in Assumption \ref{assXK}(ii), that is, the number of subdiagonals of $\Cov(\bm{x}_{i}^{(k)}, \bm{v}_{i})$ farthest from the main diagonal on which zero restrictions are imposed. Also specify whether it is correlated with the individual effects, as in the FE estimator, or uncorrelated with them, as in the RE estimator. The latter adds zero restrictions on its covariances with $\bmg{\eta}_i$.
\item[(iii)] Choose whether to include the time-invariant regressors $\bm{w}_i$. If they are included, specify for each of them whether it is correlated with the individual effects. When $\bmg{\iota}_T$ is a linear combination of the columns of $\bm{F}$, the coefficient of a time-invariant regressor is identified if the regressor is specified as uncorrelated with the individual effects, even though Assumption \ref{assWG}(ii) fails (Remark \ref{Rem11}).
\item[(iv)] Specify the error term $\eps_{it}$ as in (\ref{eps_ex}), that is, choose whether to include $\bm{f}_{obs,t}$ and $\bm{f}_{est,t}$ and whether the idiosyncratic error is serially correlated. If $\bm{f}_{obs,t}$ is included, specify its value. If $\bm{f}_{est,t}$ is included, specify the number of factors $m_{est}$. If the idiosyncratic error is serially correlated, specify the order $q$ of the moving average process, that is, impose $\psi_{j}=0$ for $j>q$, where $q=T-1$ leaves (\ref{eq_zeta}) unrestricted (Section \ref{sec2}).
\end{itemize}
Once the model is specified in this manner, the form of $\bm{H}_{zz}(\bmg{\theta})$ is derived automatically, and the QML estimator is obtained from (\ref{eq18b}), provided that the order condition $p(p+1)/2 \ge \dim(\bmg{\theta})$ holds. Thus, we do not need to change the estimator depending on the model specification, and we avoid subtle issues, such as the selection of instruments, that arise in GMM estimation. Because specifying the model as above, including the selection of $L_y$, $m_{est}$ and $q$, is also required for other estimators, our estimation procedure involves little more than what is done in practice.    

\subsection{Estimation of the number of factors} \label{sec_IC}
The estimation of the number of factors is an important issue because it affects the consistency and efficiency of the estimator. We choose the number of estimated factors $m_{est}$ by minimizing the information criterion
\begin{eqnarray*}
IC(m_{est}) = N  \cdot \left\{ \log \left\vert \bm{H}_{zz}(\widehat{\bmg{\theta}}_{m_{est}}) \right\vert + \tr \left[ \bm{S}_{N} \bm{H}_{zz}^{-1}(\widehat{\bmg{\theta}}_{m_{est}}) \right] \right\} + c_N \dim(\bmg{\theta}_{m_{est}}),
\end{eqnarray*}
where $\widehat{\bmg{\theta}}_{m_{est}}$ is the QML estimator with $m_{est}$ estimated factors and $\bmg{\theta}_{m_{est}}$ is the corresponding parameter vector. The AIC, BIC and HQIC use $c_N = 2$, $c_N = \log N$ and $c_N = 2.01 \log \log N$, respectively. The first term equals $N \cdot F_{ML}(\widehat{\bmg{\theta}}_{m_{est}})$ in (\ref{eq_MLQ}) up to a term that does not depend on the model.\footnote{The same criteria can also be used to choose the order $q$ of the moving average process (\ref{eq_zeta}), that is, $\psi_{j}=0$ for $j>q$. In this case, $IC$ is minimized jointly over $( m_{est},q) $, where $\widehat{\bmg{\theta}}$ and $\dim ( \bmg{\theta}) $ are those of each candidate pair.}

\subsection{Goodness-of-fit test} \label{sec_GoF}
The covariance structure $\bm{H}_{zz}(\bmg{\theta})$ imposes $df = p(p+1)/2 - \dim(\bmg{\theta})$ restrictions on $\bmg{\Sigma}_{zz}^{0}$. These restrictions can be tested by the goodness-of-fit (GoF) test, which is also called the over-identification test or the chi-square test in the CSA literature. The null hypothesis is that the covariance structure is correctly specified, that is, that $\bmg{\Sigma}_{zz}^{0} = \bm{H}_{zz}(\bmg{\theta})$ holds for some $\bmg{\theta} \in \bmg{\Theta}$. The test statistic is
\begin{equation}
J = N \cdot F_{ML}(\widehat{\bmg{\theta}}_{ML}), \label{J_stat}
\end{equation}
where $F_{ML}$ is given in (\ref{eq_MLQ}). Under the null hypothesis, $J$ is asymptotically equivalent to the reweighted least squares (RLS) statistic of \citet{Browne_1974},
\begin{equation*}
J_{RLS} = N \left[ \bar{\bm{s}}_N - \bm{h}_{zz}(\widehat{\bmg{\theta}}_{ML}) \right]' \bmg{\Psi}(\widehat{\bmg{\theta}}_{ML}) \left[ \bar{\bm{s}}_N - \bm{h}_{zz}(\widehat{\bmg{\theta}}_{ML}) \right] = \frac{N}{2} \tr \left[ \left\{ \left( \bm{S}_{N} - \widehat{\bm{H}}_{zz} \right) \widehat{\bm{H}}_{zz}^{-1} \right\}^{2} \right],
\end{equation*}
where $\bar{\bm{s}}_N = \VECH[\bm{S}_N]$, $\bmg{\Psi}(\bmg{\theta})$ is given in (\ref{eq_W0}) and $\widehat{\bm{H}}_{zz} = \bm{H}_{zz}(\widehat{\bmg{\theta}}_{ML})$. When $\bm{z}_i$ is normally distributed, $J$ and $J_{RLS}$ converge in distribution to $\chi_{df}^2$ \citep{Browne_1974}. Without normality, we have
\begin{equation*}
J \mathop{\longrightarrow}^d \sum_{j=1}^{df} \lambda_j \chi_{1,j}^2,
\end{equation*}
where $\chi_{1,1}^2,...,\chi_{1,df}^2$ are independent $\chi_1^2$ variables and $\lambda_1,...,\lambda_{df}$ are the nonzero eigenvalues of
\begin{equation*}
\bm{V}_{J} = \bm{U}^{1/2} \bmg{\Omega}_0 \bm{U}^{1/2}, \qquad \bm{U} = \bmg{\Psi}_0 - \bmg{\Psi}_0 \bm{G}_0 \left( \bm{G}_0' \bmg{\Psi}_0 \bm{G}_0 \right)^{-1} \bm{G}_0' \bmg{\Psi}_0,
\end{equation*}
with $\bm{G}_0$ and $\bmg{\Psi}_0$ as in Theorem \ref{thm3} and $\bmg{\Omega}_0$ as in Assumption \ref{assCSA}(iii). The same limit holds for $J_{RLS}$. Under normality, we have $\bmg{\Omega}_0 = \bmg{\Psi}_0^{-1}$, so that $\bm{V}_{J}$ is idempotent with rank $df$ and $\lambda_1 = \cdots = \lambda_{df} = 1$.

Without normality, the critical values of $\chi_{df}^2$ cannot be used for $J$ or $J_{RLS}$. Several chi-square approximations have been proposed, e.g., by \citet{Satorra_Bentler_1994} and \citet{Asparouhov_Muthen_2010}. We use the mean- and variance-adjusted statistic of \citet{Asparouhov_Muthen_2010}, applied to $J_{RLS}$,
\begin{equation*}
J^{rob} = J_{RLS} \sqrt{\frac{df}{\widehat{a}_2}} + df - \sqrt{\frac{df \cdot \widehat{a}_1^2}{\widehat{a}_2}},
\end{equation*}
where $\widehat{a}_1$ and $\widehat{a}_2$ are estimators of $a_1 = \tr(\bm{V}_{J})$ and $a_2 = \tr(\bm{V}_{J}^2)$. We use $J_{RLS}$ rather than $J$ because $J$ tends to reject a correct model too often unless $p$ is much smaller than $N$, even under normality, whereas $J_{RLS}$ and its adjusted versions perform better in finite samples \citep{Hayakawa_2019PM}. Since the limiting distribution of $J_{RLS}$ has mean $a_1$ and variance $2a_2$, that of $J^{rob}$ has mean $df$ and variance $2df$, as $\chi_{df}^2$ does, and $J^{rob}$ is compared with the critical values of $\chi_{df}^2$. Under normality, we have $a_1 = a_2 = df$, so that $J^{rob}$ reduces to $J_{RLS}$ asymptotically. Let $\widehat{\bm{U}}$ be $\bm{U}$ with $\bm{G}_0$ and $\bmg{\Psi}_0$ replaced by $\bm{G}(\widehat{\bmg{\theta}}_{ML})$ and $\bmg{\Psi}(\widehat{\bmg{\theta}}_{ML})$, and let $\widehat{c}_{ij} = ( \bm{s}_i - \bar{\bm{s}}_N )' \widehat{\bm{U}} ( \bm{s}_j - \bar{\bm{s}}_N )$. We use $\widehat{a}_1 = (N-1)^{-1} \sum_{i=1}^N \widehat{c}_{ii}$ and
\begin{equation*}
\widehat{a}_2 = \frac{(N-2)(N-1) \sum_{i=1}^N \sum_{j=1}^N \widehat{c}_{ij}^2 - N(N-1) \sum_{i=1}^N \widehat{c}_{ii}^2 + \left( \sum_{i=1}^N \widehat{c}_{ii} \right)^2}{N(N-1)(N-2)(N-3)},
\end{equation*}
which is the corrected estimator of $a_2$ used by \citet{Hayakawa_2019PM}. It reduces the finite-sample bias of the plug-in estimator, which replaces $\bm{U}$ and $\bmg{\Omega}_0$ in $\tr(\bm{V}_{J}^2)$ with $\widehat{\bm{U}}$ and the sample covariance matrix of $\bm{s}_i$. This bias causes size distortions of $J^{rob}$ \citep{Hayakawa_2019PM}. Note that $\widehat{a}_1$ and $\widehat{a}_2$ involve $\widehat{\bm{U}}$ only through $\widehat{c}_{ij}$, so that $\widehat{\bm{U}}^{1/2}$ need not be computed.

Since the null hypothesis requires the model to be exactly correct, the GoF test tends to reject even a minor misspecification when $N$ is large. Its result should therefore be interpreted together with the estimates and other measures of fit, such as the RMSEA, GFI and AGFI, which are widely used in covariance structure analysis.

\subsection{Missing values} \label{missing}
In practice, panel data typically contain missing values. Even in such a case, the proposed estimator can be modified easily. The easiest approach to obtain an empirical covariance matrix from panel data with missing values is to use the so-called listwise deletion (LD) method or pairwise deletion (PD) method.\footnote{For a brief explanation of LD and PD methods, see \citet[][Section 27.3.1]{Cameron_Trivedi_2005}.} However, LD discards every individual with at least one missing value, and it is consistent only when the data are missing completely at random (MCAR), that is, when the probability that a value is missing does not depend on the data. PD uses more of the data, but its covariance matrix need not be positive definite, and the conventional standard errors based on it are biased. Therefore, this paper suggests using the two-stage procedure proposed by \citet{Yuan_Bentler_2000}, which uses all the observed values. Its first stage is consistent under MCAR. Under normality, it is also consistent when the data are missing at random (MAR), that is, when the probability that a value is missing may depend on the observed values but not on the missing values themselves. Without normality, it is in general consistent only under MCAR, which is the assumption under which \citet{Yuan_Bentler_2000} derive the standard errors and test statistics referred to below. In the first stage, we use the maximum likelihood (ML) estimator to obtain an empirical unstructured covariance matrix from unbalanced panel data, which is denoted as $\widetilde{\bm{S}}_{N}$.\footnote{$\widetilde{\bm{S}}_{N}$ is computed using the expectation-maximization (EM) algorithm due to \citet{Dempster_Laird_Rubin_1977}. The details of the computation and asymptotic properties of $\widetilde{\bm{S}}_{N}$ are provided in \citet{Hayakawa_2024EcoSta}. Note that $\widetilde{\bm{S}}_{N}=\bm{S}_N$, i.e., the ML estimator coincides with the sample covariance matrix, when there are no missing values \citep[][pp.~387--388]{Abadir_Magnus_2005}.} Then, in the second stage, we estimate the model exactly in the same way except for replacing $\bm{S}_N$ with $\widetilde{\bm{S}}_{N}$ in (\ref{eq_MLQ}). However, we need to use an alternative expression to compute the standard errors to account for the effect of the first-stage estimation \citep{Yuan_Bentler_2000, Hayakawa_2024EcoSta}. For the same reason, the goodness-of-fit statistics in Section \ref{sec_GoF} must also be modified \citep{Yuan_Bentler_2000}.    

\subsection{Computation of the QML estimator}
\label{sec_algo}

This subsection describes how $\widehat{\bmg{\theta}}_{ML}$ in (\ref{eq18b}) is computed. The parameter vector $\bmg{\theta}$ is high-dimensional, but most of its elements can be obtained without a numerical search. For given $\left( \bmg{\delta },\bmg{\varphi }\right) $, the covariance parameters $\bmg{\sigma }_{\eps \eps }$, $\bmg{\sigma }_{z_{2}\eps }$ and $\bmg{\sigma }_{z_{2}z_{2}}$ require no numerical search (see Lemma \ref{lem_conc} below). For given $\bmg{\sigma }_{\eps \eps }$ and $\bmg{\sigma }_{z_{2}\eps }$, the optimal $\bmg{\sigma }_{z_{2}z_{2}}$ is available in closed form. Since $\bm{H}_{\eps \eps }$ and $\bm{H}_{z_{2}\eps }$ are linear in $\bmg{\sigma }_{\eps \eps }$ and $\bmg{\sigma }_{z_{2}\eps }$, respectively, the first-order conditions for these two parameters take the form of generalized least squares formulas, and $\bmg{\sigma }_{\eps \eps }$ and $\bmg{\sigma }_{z_{2}\eps }$ are obtained by iterating these formulas. The numerical search is thus carried out over $\bmg{\theta }_{1}=\left( \bmg{\delta }^{\prime },\bmg{\varphi }^{\prime }\right) ^{\prime }$ alone. In addition, the data enter only through the $T\times T$ matrix $\bm{S}_{\eps \eps }$, the $p_{2}\times T$ matrix $\bm{S}_{z_{2}\eps }$ and the $p_{2}\times p_{2}$ matrix $\bm{S}_{z_{2}z_{2}}$ in (\ref{A_S_blocks}). Although $\bm{S}_{\eps \eps }( \bmg{\delta })$ and $\bm{S}_{z_{2}\eps }( \bmg{\delta })$ depend on $\bmg{\delta }$, (\ref{A_S_eps_eps}) and (\ref{A_S_z2_eps}) separate the data from $\bmg{\delta }$. They write $\bm{S}_{\eps \eps }( \bmg{\delta })$ and $\bm{S}_{z_{2}\eps }( \bmg{\delta })$ as polynomials in $\bmg{\delta }$ of degree two and one, respectively, whose coefficients are sample moments of the data that do not involve $\bmg{\delta }$. These moments are therefore computed once before the numerical search starts, and $\bm{S}_{\eps \eps }( \bmg{\delta })$ and $\bm{S}_{z_{2}\eps }( \bmg{\delta })$ at each $\bmg{\delta }$ are obtained by combining them with $\bmg{\delta }$. Each evaluation of the criterion then uses only these moments and does not return to the $N$ observations, so that its cost does not grow with $N$.

We use the general model (\ref{model_calX}) of Section \ref{sec_GEN} throughout, which is written as $\bm{B}( \bmg{\delta }^{0}) \bm{z}_{i}=\bmg{\mu }_{z}^{0}+\bm{u}_{i}$ in (\ref{Bz2}) with $\bm{z}_{i}=( \bm{y}_{i}^{\prime },\bm{z}_{2i}^{\prime }) ^{\prime }$ and $\bm{u}_{i}=( \bmg{\eps }_{i}^{\prime },\bmg{\xi }_{z_{2},i}^{\prime }) ^{\prime }$. The models of Sections \ref{sec2} and \ref{sec4} are special cases. For example, we have $\bm{z}_{2i}=( y_{i0},\bm{x}_{i}^{\prime },w_{i}) ^{\prime }$ in the dynamic model of Section \ref{sec4}, and $\bm{z}_{2i}=\bm{x}_{i}$, $\bmg{\delta }=\beta $ and $\mathcal{X}_{i}=\bm{x}_{i}$ in the static model of Section \ref{sec2}. Let $\widetilde{\bm{y}}_{i}=\bm{y}_{i}-\bar{\bm{y}}$, $\widetilde{\mathcal{X}}_{i}=\mathcal{X}_{i}-\bar{\mathcal{X}}$ and $\widetilde{\bm{z}}_{2i}=\bm{z}_{2i}-\bar{\bm{z}}_{2}$ denote the deviations from the sample means, where $\bar{\bm{z}}=( \bar{\bm{y}}^{\prime },\bar{\bm{z}}_{2}^{\prime }) ^{\prime }$ is the sample mean in Section \ref{sec5} and $\bar{\mathcal{X}}=N^{-1}\sum_{i=1}^{N}\mathcal{X}_{i}$. All sample moment matrices below are computed from these deviations with the denominator $N$, as is $\bm{S}_{N}$ in Section \ref{sec5}.

\subsubsection{Two sets of moment matrices}

The computation uses two kinds of matrices, the sample matrices computed from the data and the model-implied matrices determined by the parameters. We define them in turn before giving the formulas.

The \emph{sample} matrices are functions of the data and of $\bmg{\delta }$ alone. Writing $\widetilde{\bmg{\eps }}_{i}\left( \bmg{\delta }\right) =\widetilde{\bm{y}}_{i}-\widetilde{\mathcal{X}}_{i}\bmg{\delta }$ for the deviation of the residual in (\ref{resid_decomp}) from its sample mean, in which $\bmg{\mu}^{0}$ cancels out, let us define
\begin{equation}
\bm{S}_{\eps \eps }\left( \bmg{\delta }\right) =\frac{1}{N}\sum_{i=1}^{N}\widetilde{\bmg{\eps }}_{i}\left( \bmg{\delta }\right) \widetilde{\bmg{\eps }}_{i}^{\prime } \left( \bmg{\delta }\right) ,\text{ \ \ \ }\bm{S}_{z_{2}\eps }\left( \bmg{\delta }\right) =\frac{1}{N}\sum_{i=1}^{N} \widetilde{\bm{z}}_{2i} \widetilde{\bmg{\eps }}_{i}^{\prime } \left( \bmg{\delta }\right) ,\text{ \ \ \ }\bm{S}_{z_{2}z_{2}}=\frac{1}{N}\sum_{i=1}^{N}\widetilde{\bm{z}}_{2i}\widetilde{\bm{z}}_{2i}^{\prime },
\label{A_S_blocks}
\end{equation}%
which are the blocks of $\bm{S}_{uu}\left( \bmg{\delta }\right) =\bm{B}\left( \bmg{\delta }\right) \bm{S}_{N}\bm{B}\left( \bmg{\delta }\right) ^{\prime }$. None of them involves $\bmg{\varphi }$ or $\bmg{\sigma },$ and none of them carries the factor structure.

The \emph{model-implied} matrices are functions of the parameters alone, which are given by
\begin{equation}
\bm{H}_{uu}\left( \bmg{\varphi },\bmg{\sigma }\right) =\left[
\begin{array}{cc}
\bm{H}_{\eps \eps }\left( \bmg{\varphi },\bmg{\sigma }_{\eps \eps }\right)  & \bm{H}_{z_{2}\eps } ^{\prime } \left( \bmg{\varphi },\bmg{\sigma }_{z_{2}\eps }\right) \\
\bm{H}_{z_{2}\eps }\left( \bmg{\varphi },\bmg{\sigma }_{z_{2}\eps }\right)  & \bm{H}_{z_{2}z_{2}}\left( \bmg{\sigma }_{z_{2}z_{2}}\right)
\end{array}%
\right] ,\text{ \ \ \ }\bm{H}_{zz}\left( \bmg{\theta }\right) =\bm{B}\left( \bmg{\delta }\right) ^{-1}\bm{H}_{uu}\left( \bmg{\varphi },\bmg{\sigma }\right) \bm{B}\left( \bmg{\delta }\right) ^{-1\prime },
\label{A_H_uu}
\end{equation}%
where $\bmg{\sigma }=\left( \bmg{\sigma }_{\eps \eps }^{\prime },\bmg{\sigma }_{z_{2}\eps }^{\prime },\bmg{\sigma }_{z_{2}z_{2}}^{\prime }\right) ^{\prime }.$ Note that $\bm{H}_{uu}$ does not depend on $\bmg{\delta }$. The coefficient $\bmg{\delta }$ enters $\bm{H}_{zz}$ only through $\bm{B}\left( \bmg{\delta }\right) .$

Because $\bm{B}\left( \bmg{\delta }\right) $ is block triangular with unit diagonal, we have $\left\vert \bm{B}\left( \bmg{\delta }\right) \right\vert =1,$ and the criterion (\ref{eq_MLQ}) can be written as
\begin{equation}
F_{ML}\left( \bmg{\theta }\right) =\log \left\vert \bm{H}_{uu}\left( \bmg{\varphi },\bmg{\sigma }\right) \right\vert +\tr \left[ \bm{S}_{uu}\left( \bmg{\delta }\right) \bm{H}_{uu}^{-1} \left( \bmg{\varphi },\bmg{\sigma }\right) \right] -\log \left\vert \bm{S}_{N}\right\vert -p.
\label{A_FML_u}
\end{equation}%
This is the form the algorithm exploits. In (\ref{A_FML_u}), $\bmg{\delta }$ appears only on the sample side and $\left( \bmg{\varphi },\bmg{\sigma }\right) $ only on the model side, which is what allows $\bmg{\sigma }$ to be concentrated out with $\bm{S}_{uu}\left( \bmg{\delta }\right) $ held fixed.

Finally, for given $\bmg{\varphi }$ the model-implied blocks are \emph{linear} in the covariance parameters,
\begin{equation}
\VEC \left[ \bm{H}_{\eps \eps }\left( \bmg{\varphi },\bmg{\sigma }_{\eps \eps }\right) \right] =\bar{\bm{C}}_{\eps \eps }\left( \bmg{\varphi }\right) \bmg{\sigma }_{\eps \eps },\text{ \ \ \ \ \ }\VEC \left[ \bm{H}_{z_{2}\eps }^{\prime } \left( \bmg{\varphi },\bmg{\sigma }_{z_{2}\eps }\right) \right] =\bm{C}_{z_{2}\eps }\left( \bmg{\varphi }\right) \bmg{\sigma }_{z_{2}\eps },
\label{A_C}
\end{equation}%
where $\bar{\bm{C}}_{\eps \eps }\left( \bmg{\varphi }\right) = \mathbb{D}_{T} \bm{C}_{\eps \eps }\left( \bmg{\varphi }\right)$ with $\bm{C}_{\eps \eps }\left( \bmg{\varphi }\right)$ given in Proposition \ref{prop2_GEN}, and $\bm{C}_{z_{2}\eps }\left( \bmg{\varphi }\right) $ is given in (\ref{C_z2eps}). Both matrices are built from $\bmg{\Pi }\left( \bmg{\psi }\right) $ and $\bm{F}\left( \bmg{\phi }\right) $ alone and contain no unknown covariance. It is (\ref{A_C}) that turns each concentration step below into a linear system.

\subsubsection{Sample moments as functions of $\bmg{\delta }$}

Since $\widetilde{\bmg{\eps }}_{i}( \bmg{\delta }) =\widetilde{\bm{y}}_{i}-\widetilde{\mathcal{X}}_{i}\bmg{\delta }$, the matrices $\bm{S}_{\eps \eps }( \bmg{\delta })$ and $\bm{S}_{z_{2}\eps }( \bmg{\delta })$ in (\ref{A_S_blocks}) are polynomials in $\bmg{\delta }$ of degree two and one, respectively. Using $\VEC [ \bm{a}\bm{b}^{\prime } ] =\bm{b}\otimes \bm{a}$ for vectors $\bm{a}$ and $\bm{b}$ and $( \bm{A}\otimes \bm{B}) ( \bm{C}\otimes \bm{D}) =\bm{A}\bm{C}\otimes \bm{B}\bm{D}$, which give, for example, $\widetilde{\bm{y}}_{i}\otimes ( \widetilde{\mathcal{X}}_{i}\bmg{\delta }) =( \widetilde{\bm{y}}_{i}\otimes \widetilde{\mathcal{X}}_{i}) \bmg{\delta }$, their vectorizations can be written as
\begin{align}
\VEC \left[ \bm{S}_{\eps \eps }\left( \bmg{\delta }\right) \right] &= \bm{q}_{yy}-\bm{Q}_{y\mathcal{X}}\bmg{\delta }-\bm{Q}_{\mathcal{X}y}\bmg{\delta }+\bm{Q}_{\mathcal{XX}}\left( \bmg{\delta }\otimes \bmg{\delta }\right) ,
\label{A_S_eps_eps} \\
\VEC \left[ \bm{S}_{z_{2}\eps }\left( \bmg{\delta }\right) ^{\prime } \right] &= \bm{q}_{z_{2}y}-\bm{Q}_{z_{2}\mathcal{X}}\bmg{\delta },
\label{A_S_z2_eps}
\end{align}%
where
\begin{align*}
\bm{q}_{yy}&=\frac{1}{N}\sum_{i=1}^{N}\left( \widetilde{\bm{y}}_{i}\otimes \widetilde{\bm{y}}_{i}\right) , & \bm{Q}_{y\mathcal{X}}&=\frac{1}{N}\sum_{i=1}^{N}\left( \widetilde{\bm{y}}_{i}\otimes \widetilde{\mathcal{X}}_{i}\right) , \\
\bm{Q}_{\mathcal{X}y}&=\frac{1}{N}\sum_{i=1}^{N}\left( \widetilde{\mathcal{X}}_{i}\otimes \widetilde{\bm{y}}_{i}\right) , & \bm{Q}_{\mathcal{XX}}&=\frac{1}{N}\sum_{i=1}^{N}\left( \widetilde{\mathcal{X}}_{i}\otimes \widetilde{\mathcal{X}}_{i}\right) , \\
\bm{q}_{z_{2}y}&=\frac{1}{N}\sum_{i=1}^{N}\left( \widetilde{\bm{z}}_{2i}\otimes \widetilde{\bm{y}}_{i}\right) , & \bm{Q}_{z_{2}\mathcal{X}}&=\frac{1}{N}\sum_{i=1}^{N}\left( \widetilde{\bm{z}}_{2i}\otimes \widetilde{\mathcal{X}}_{i}\right) .
\end{align*}%
These are sample moments of the data and do not depend on $\bmg{\delta }$. They are therefore computed once before the optimization starts, and $\bm{S}_{\eps \eps }( \bmg{\delta })$ and $\bm{S}_{z_{2}\eps }( \bmg{\delta })$ at any $\bmg{\delta }$ are obtained from (\ref{A_S_eps_eps}) and (\ref{A_S_z2_eps}) without returning to the $N$ observations.\footnote{In the computation, $\bm{S}_{\eps \eps }(\bmg{\delta })$ and $\bm{S}_{z_{2}\eps }^{\prime }(\bmg{\delta })$ are recovered from these vectors with the MATLAB function \texttt{reshape}, which arranges a vector into a matrix of a given size column by column.}

\subsubsection{Concentrating out the covariance parameters}

For given $\left( \bmg{\delta },\bmg{\varphi }\right) $, the covariance parameters $\bmg{\sigma }$ are concentrated out of (\ref{A_FML_u}) as follows. Let
\begin{equation}
\bm{W}=\bm{H}_{\eps \eps }^{-1}\bm{H}_{z_{2}\eps }^{\prime },\text{ \ \ \ \ \ }\bmg{\Xi }=\left( \bm{H}_{z_{2}z_{2}}-\bm{H}_{z_{2}\eps }\bm{H}_{\eps \eps }^{-1}\bm{H}_{z_{2}\eps }^{\prime }\right) ^{-1},
\label{A_W_Ups}
\end{equation}%
so that $\bmg{\Xi }^{-1}$ is the Schur complement of $\bm{H}_{\eps \eps }$ in $\bm{H}_{uu}$, and define
\begin{align}
\bm{S}_{rr} &= \bm{S}_{z_{2}z_{2}}-\bm{S}_{z_{2}\eps }\bm{W}-\bm{W}^{\prime }\bm{S}_{z_{2}\eps }^{\prime }+\bm{W}^{\prime }\bm{S}_{\eps \eps }\bm{W}, \label{A_Q} \\
\bm{S}_{r\eps } &= \bm{S}_{z_{2}\eps }\left( \bmg{\delta }\right) -\bm{W}^{\prime }\bm{S}_{\eps \eps }\left( \bmg{\delta }\right), \label{A_S_r_eps} \\
\bm{M} &= \bm{H}_{z_{2}\eps }^{\prime }\bm{S}_{rr}^{-1}\bm{S}_{r\eps }+\bm{S}_{r\eps }^{\prime }\bm{S}_{rr}^{-1}\bm{H}_{z_{2}\eps }. \label{A_M}
\end{align}%
The matrix $\bm{S}_{rr}$ is the second-moment matrix of $\widetilde{\bm{z}}_{2i}$ after removing its model-implied projection $\bm{W}^{\prime }\widetilde{\bmg{\eps }}_{i}\left( \bmg{\delta }\right)$ on the residual,\footnote{The matrix $\bm{W}^{\prime }=\bm{H}_{z_{2}\eps }\bm{H}_{\eps \eps }^{-1}$ is the model-implied counterpart of the coefficient matrix $\Cov ( \bm{z}_{2i},\bmg{\eps }_{i} ) \Var ( \bmg{\eps }_{i} ) ^{-1}$ of the linear projection of $\bm{z}_{2i}$ on $\bmg{\eps }_{i}$. Applying it to the residual gives $\bm{r}_{i}^{\ast}=\widetilde{\bm{z}}_{2i}-\bm{W}^{\prime }\widetilde{\bmg{\eps }}_{i}\left( \bmg{\delta }\right)$, and expanding $N^{-1}\sum_{i}\bm{r}_{i}^{\ast}\bm{r}_{i}^{\ast\prime }$ and $N^{-1}\sum_{i}\bm{r}_{i}^{\ast}\widetilde{\bmg{\eps }}_{i}\left( \bmg{\delta }\right) ^{\prime }$ gives (\ref{A_Q}) and (\ref{A_S_r_eps}), respectively. Note that $\bm{r}_{i}^{\ast}$ is a mixed object, since the coefficient $\bm{W}^{\prime }$ comes from the model and the vectors $\widetilde{\bm{z}}_{2i}$ and $\widetilde{\bmg{\eps }}_{i}\left( \bmg{\delta }\right) $ come from the data.} and $\bm{S}_{r\eps }$ is the cross-moment between this residual and $\widetilde{\bmg{\eps }}_{i}\left( \bmg{\delta }\right)$. Formulas (\ref{A_Q}) and (\ref{A_S_r_eps}) are the only places where the sample side and the model side meet.

\begin{lemmaS} \label{lem_conc}
Let $\left( \bmg{\delta },\bmg{\varphi }\right) $ be given, and suppose that $\bm{S}_{N}$ is positive definite.
\begin{itemize}
\setlength{\itemsep}{0.0cm}
\item[(a)] For given $\bmg{\sigma }_{\eps \eps }$ and $\bmg{\sigma }_{z_{2}\eps }$ such that $\bm{H}_{\eps \eps }$ is positive definite, $F_{ML}$ in (\ref{A_FML_u}) is minimized over $\bmg{\sigma }_{z_{2}z_{2}}$ at $\bmg{\Xi }^{-1}=\bm{S}_{rr}$, that is, at
\begin{equation}
\bm{H}_{z_{2}z_{2}}=\bm{S}_{rr}+\bm{H}_{z_{2}\eps }\bm{H}_{\eps \eps }^{-1}\bm{H}_{z_{2}\eps }^{\prime },\text{ \ \ \ \ \ }\bmg{\sigma }_{z_{2}z_{2}}=\VECH \left[ \bm{H}_{z_{2}z_{2}}\right] ,
\label{A_H_z2z2}
\end{equation}%
and the concentrated criterion is
\begin{equation}
F_{ML}^{c}\left( \bmg{\delta },\bmg{\varphi },\bmg{\sigma }_{\eps \eps },\bmg{\sigma }_{z_{2}\eps }\right) =\log \left\vert \bm{H}_{\eps \eps }\right\vert +\tr \left[ \bm{H}_{\eps \eps }^{-1}\bm{S}_{\eps \eps }\left( \bmg{\delta }\right) \right] +\log \left\vert \bm{S}_{rr}\right\vert +\text{const}.
\label{A_FML_c}
\end{equation}

\item[(b)] Suppose, in addition, that $\bm{C}_{z_{2}\eps }$ and $\bar{\bm{C}}_{\eps \eps }$ in (\ref{A_C}) have full column rank. Then, the first-order conditions of $F_{ML}^{c}$ with respect to $\bmg{\sigma }_{z_{2}\eps }$ and $\bmg{\sigma }_{\eps \eps }$ can be written as
\begin{align}
\bmg{\sigma }_{z_{2}\eps } &= \left[ \bm{C}_{z_{2}\eps }^{\prime }\left( \bm{S}_{rr}^{-1}\otimes \bm{H}_{\eps \eps }^{-1}\bm{S}_{\eps \eps }\bm{H}_{\eps \eps }^{-1}\right) \bm{C}_{z_{2}\eps }\right] ^{-1}\bm{C}_{z_{2}\eps }^{\prime }\left( \bm{S}_{rr}^{-1}\otimes \bm{H}_{\eps \eps }^{-1}\right) \VEC \left[ \bm{S}_{z_{2}\eps }^{\prime }\right] , \label{A_sigma_z2eps} \\
\bmg{\sigma }_{\eps \eps } &= \left[ \bar{\bm{C}}_{\eps \eps }^{\prime }\left( \bm{H}_{\eps \eps }^{-1}\otimes \bm{H}_{\eps \eps }^{-1}\right) \bar{\bm{C}}_{\eps \eps }\right] ^{-1}\bar{\bm{C}}_{\eps \eps }^{\prime }\left( \bm{H}_{\eps \eps }^{-1}\otimes \bm{H}_{\eps \eps }^{-1}\right) \VEC \left[ \bm{S}_{\eps \eps }-\bm{M}\right] , \label{A_sigma_epseps}
\end{align}%
respectively, where $\bm{C}_{z_{2}\eps }=\bm{C}_{z_{2}\eps }\left( \bmg{\varphi }\right) $ and $\bar{\bm{C}}_{\eps \eps }=\bar{\bm{C}}_{\eps \eps }\left( \bmg{\varphi }\right) $ are given in (\ref{A_C}).
\end{itemize}
\end{lemmaS}
The proof is provided in Section \ref{proof_lem_conc}.

\bigskip

Both expressions in (b) have the form of a generalized least squares estimator, which is a direct consequence of (\ref{A_C}). Given $\bmg{\varphi }$, the model-implied blocks are linear in the covariance parameters, so that each first-order condition is a linear system. They are not, however, closed-form solutions, since each right-hand side involves $\bm{H}_{\eps \eps }$ and $\bm{H}_{z_{2}\eps }$ through $\bm{W}$, $\bm{S}_{rr}$ and $\bm{M}$, and hence the other parameter vector. Equations (\ref{A_sigma_z2eps}) and (\ref{A_sigma_epseps}), together with (\ref{A_W_Ups})--(\ref{A_M}), therefore form a coupled fixed-point system, which is solved by iterating between (\ref{A_sigma_z2eps}) and (\ref{A_sigma_epseps}).\footnote{In the computation, the Kronecker products in (\ref{A_sigma_z2eps}) and (\ref{A_sigma_epseps}) are never formed. Every such quantity has the form $( \bm{A}\otimes \bm{B}) \bm{C}$ with $\bm{C}=[ \bm{c}_{1},\ldots ,\bm{c}_{q}] $, and the identity $( \bm{A}\otimes \bm{B}) \VEC [ \bm{X}] =\VEC [ \bm{B}\bm{X}\bm{A}^{\prime }] $ gives each column as $\VEC [ \bm{B}\bm{C}_{j}\bm{A}^{\prime }] $, where $\bm{C}_{j}$ is the matrix of conformable size with $\VEC [ \bm{C}_{j}] =\bm{c}_{j}$. This replaces one large Kronecker product by $q$ small matrix products.}

\subsubsection{Starting value for $\bmg{\theta }_{1}$}

Because identification is local, the numerical search over $\bmg{\theta }_{1}$ needs to be started in a neighborhood of $\bmg{\theta }_{1}^{0}$. The starting value is built in two steps, which mirror the structure of the problem. First, $\bmg{\delta }$ is started from an estimator that ignores the covariance structure altogether. Second, $\bmg{\varphi }=( \bmg{\psi }^{\prime },\bmg{\phi }^{\prime }) ^{\prime }$ is started from the residuals that this value of $\bmg{\delta }$ implies. How $\bmg{\varphi }$ enters $\bm{H}_{\eps \eps }$ depends on the specification assumed for the error term (Section \ref{sec_ERR}). We describe the most general case, in which $\bm{F}=[ \bm{F}_{obs},\bm{F}_{est}( \bmg{\phi }) ] $ with $m_{est}\geq 1$ and $\bmg{\Pi }( \bmg{\psi }) \neq \bm{I}_{T}$, so that both $\bmg{\psi }$ and $\bmg{\phi }$ are present. Simpler specifications are discussed in Remark \ref{rem:A_start_theta1}.

\paragraph{The regression coefficient.} The regression coefficient $\bmg{\delta }$ is started from the pooled OLS estimator,
\begin{equation}
\bmg{\delta }^{start}=\widehat{\bmg{\delta }}_{OLS}=\left( \sum_{i=1}^{N}\widetilde{\mathcal{X}}_{i}^{\prime }\widetilde{\mathcal{X}}_{i}\right) ^{-1}\sum_{i=1}^{N}\widetilde{\mathcal{X}}_{i}^{\prime }\widetilde{\bm{y}}_{i}.
\label{A_delta_OLS}
\end{equation}%
This estimator is inconsistent when the regressors are endogenous or correlated with $\bmg{\eta }_{i}$, but it is used only to locate the region in which the search begins. A value supplied by the user, or several of them, may be used instead.

\paragraph{The unobserved factors for a given $\bmg{\psi }$.} With $\bmg{\delta }$ fixed at $\bmg{\delta }^{start}$, the residual moment matrix $\bm{S}_{\eps \eps }( \bmg{\delta }^{start}) $ of (\ref{A_S_eps_eps}) is available. Its model-implied counterpart is $\bm{H}_{\eps \eps }( \bmg{\varphi },\bmg{\sigma }_{\eps \eps }) =\bm{F}_{obs}\bmg{\Sigma }_{\kappa \kappa }\bm{F}_{obs}^{\prime }+\bm{F}_{est}( \bmg{\phi }) \bmg{\Sigma }_{\lambda \lambda }\bm{F}_{est}( \bmg{\phi }) ^{\prime }+\bmg{\Pi }( \bmg{\psi }) \bmg{\Sigma }_{vv}\bmg{\Pi }( \bmg{\psi }) ^{\prime }$. For a given $\bmg{\psi }$, premultiplying by $\bmg{\Pi }( \bmg{\psi }) ^{-1}$ and postmultiplying by its transpose removes the serial correlation,
\begin{equation}
\bm{S}^{\dagger}( \bmg{\psi }) =\bmg{\Pi }( \bmg{\psi }) ^{-1}\bm{S}_{\eps \eps }( \bmg{\delta }^{start}) \bmg{\Pi }( \bmg{\psi }) ^{-1\prime }\approx \bm{F}_{obs}^{\dagger}( \bmg{\psi }) \bmg{\Sigma }_{\kappa \kappa }\bm{F}_{obs}^{\dagger}( \bmg{\psi }) ^{\prime }+\bmg{\Lambda}\bmg{\Lambda}^{\prime }+\bmg{\Sigma }_{vv},
\label{A_whiten}
\end{equation}%
where $\bm{F}_{obs}^{\dagger}( \bmg{\psi }) =\bmg{\Pi }( \bmg{\psi }) ^{-1}\bm{F}_{obs}$ and $\bmg{\Lambda} = \bmg{\Pi }( \bmg{\psi }) ^{-1} \bm{F}_{est}( \bmg{\phi }) \bmg{\Sigma }_{\lambda \lambda }^{1/2}$ is a $T \times m_{est}$ matrix. The approximation reflects that $\bm{S}_{\eps \eps }( \bmg{\delta }^{start})$ is a sample moment matrix evaluated at a starting value. The right-hand side is a factor analysis model in which the $T$ periods play the role of the observed variables, so that the factor matrices $\bm{F}_{obs}^{\dagger}( \bmg{\psi })$ and $\bmg{\Lambda}$ play the role of loadings. It has known loadings $\bm{F}_{obs}^{\dagger}( \bmg{\psi })$, unknown loadings $\bmg{\Lambda}$ and a diagonal matrix $\bmg{\Sigma }_{vv}$ of unique variances. We fit this model to $\bm{S}^{\dagger}( \bmg{\psi })$ with $\bm{F}_{obs}^{\dagger}( \bmg{\psi })$ held fixed, and denote the estimate of $\bmg{\Lambda}$ by $\widehat{\bmg{\Lambda}}( \bmg{\psi })$.

It remains to recover $\bmg{\Phi }$ from $\widehat{\bmg{\Lambda}}( \bmg{\psi })$. The factor analysis model determines $\bmg{\Lambda}$ only up to postmultiplication by an orthogonal matrix, so that $\bmg{\Pi }( \bmg{\psi }) \widehat{\bmg{\Lambda}}( \bmg{\psi })$ estimates $\bm{F}_{est}( \bmg{\phi }) \bm{A}$ for some nonsingular $m_{est} \times m_{est}$ matrix $\bm{A}$. Let $\widetilde{\bm{F}}_{1}( \bmg{\psi })$ and $\widetilde{\bm{F}}_{2}( \bmg{\psi })$ be the first $T-m_{est}$ and the last $m_{est}$ rows of $\bmg{\Pi }( \bmg{\psi }) \widehat{\bmg{\Lambda}}( \bmg{\psi })$. Since $\bm{F}_{est}( \bmg{\phi }) =[ \bmg{\Phi }^{\prime },\bm{I}_{m_{est}}] ^{\prime }$ by the normalization of Section \ref{sec_norm}, the corresponding rows of $\bm{F}_{est}( \bmg{\phi }) \bm{A}$ are $\bmg{\Phi }\bm{A}$ and $\bm{A}$. Hence we have $\widetilde{\bm{F}}_{1}( \bmg{\psi }) \approx \bmg{\Phi }\bm{A}$ and $\widetilde{\bm{F}}_{2}( \bmg{\psi }) \approx \bm{A}$, and we set
\begin{equation}
\bmg{\Phi }( \bmg{\psi }) =\widetilde{\bm{F}}_{1}( \bmg{\psi }) \widetilde{\bm{F}}_{2}( \bmg{\psi }) ^{-1}.
\label{A_Phi_start}
\end{equation}%

\paragraph{The serial correlation parameter.} So far, $\bmg{\psi }$ has been held fixed. Given $\bmg{\psi }$ and $\bmg{\Phi }( \bmg{\psi })$ from the previous step, the only unknowns left in $\bm{H}_{\eps \eps }$ are the variance parameters $\bmg{\sigma }_{\eps \eps }$. For each $\bmg{\psi }$, we set $\bmg{\sigma }_{\eps \eps }$ to the value that brings $\bm{H}_{\eps \eps }$ closest to $\bm{S}_{\eps \eps }( \bmg{\delta }^{start})$, and we then choose the $\bmg{\psi }$ for which this distance is smallest. The distance is measured by the generalized least squares criterion
\begin{equation}
f( \bmg{\psi }) =\min_{{\sigma }_{\eps \eps }}\frac{1}{2}\tr \left[ \left\{ \left( \bm{S}_{\eps \eps }( \bmg{\delta }^{start}) -\bm{H}_{\eps \eps }( \bmg{\psi },\bmg{\phi }( \bmg{\psi }) ,\bmg{\sigma }_{\eps \eps }) \right) \bm{S}_{\eps \eps }^{-1} ( \bmg{\delta }^{start}) \right\} ^{2}\right] ,\text{ \ \ \ }\bmg{\phi }( \bmg{\psi }) =\VEC [ \bmg{\Phi }( \bmg{\psi }) ] .
\label{A_f_start}
\end{equation}%
Since $\bm{H}_{\eps \eps }$ is linear in $\bmg{\sigma }_{\eps \eps }$ by (\ref{A_C}), the minimization in (\ref{A_f_start}) is a generalized least squares problem, and it can be solved explicitly. The minimizer is
\begin{equation}
\widehat{\bmg{\sigma }}_{\eps \eps }( \bmg{\psi }) =\left\{ \bar{\bm{C}}^{\prime }\left( \bm{S}_{\eps \eps }^{-1}\otimes \bm{S}_{\eps \eps }^{-1}\right) \bar{\bm{C}}\right\} ^{-1}\bar{\bm{C}}^{\prime }\VEC \left[ \bm{S}_{\eps \eps }^{-1}\right] ,\text{ \ \ \ }\bar{\bm{C}}=\bar{\bm{C}}_{\eps \eps }( \bmg{\psi },\bmg{\phi }( \bmg{\psi }) ) ,
\label{A_sig_start}
\end{equation}%
with $\bm{S}_{\eps \eps }=\bm{S}_{\eps \eps }( \bmg{\delta }^{start})$ and $\bar{\bm{C}}_{\eps \eps }$ given in (\ref{A_C}), so that
\begin{equation*}
f( \bmg{\psi }) =\frac{1}{2}\tr \left[ \left\{ \left( \bm{S}_{\eps \eps }( \bmg{\delta }^{start}) -\bm{H}_{\eps \eps }( \bmg{\psi },\bmg{\phi }( \bmg{\psi }) ,\widehat{\bmg{\sigma }}_{\eps \eps }( \bmg{\psi }) ) \right) \bm{S}_{\eps \eps }^{-1} ( \bmg{\delta }^{start}) \right\} ^{2}\right] .
\end{equation*} We minimize $f( \bmg{\psi })$ numerically, starting from several initial values including $\bmg{\psi } = \bm{0}$, and denote the minimizer by $\bmg{\psi }^{start}$. The starting value is then given by
\begin{equation}
\bmg{\theta }_{1}^{start}=\left( \bmg{\delta }^{start\prime },\bmg{\psi }^{start\prime },\bmg{\phi }^{start\prime }\right) ^{\prime },\text{ \ \ \ }\bmg{\phi }^{start}=\VEC [ \bmg{\Phi }( \bmg{\psi }^{start}) ] .
\label{A_theta1_start}
\end{equation}

\subsubsection{Algorithm}

Algorithm \ref{alg:ML} collects the steps. Stage 1 computes the starting value (\ref{A_theta1_start}) once. Stage 2 minimizes $F_{ML}$ over $\bmg{\theta }_{1}$ numerically, starting at $\bmg{\theta }_{1}^{start}$, evaluating the criterion at each trial value by the function \textsc{EvalF}, which implements the concentration steps derived above. Because identification is local, the search may be repeated from several starting values, for instance from several user-supplied values of $\bmg{\delta }^{start}$, and the best solution retained.

\bigskip

Two points about the algorithm are worth recording.

\begin{remarkS}[Starting value of $\bmg{\theta }_{1}$ in simpler specifications]
\label{rem:A_start_theta1}\normalfont{
Stage 1 has been described for the most general error term, and it simplifies when either $\bmg{\psi }$ or $\bmg{\phi }$ is absent. When $\bmg{\Pi }=\bm{I}_{T}$, there is no $\bmg{\psi }$ to search over, and a single factor analysis of $\bm{S}_{\eps \eps }( \bmg{\delta }^{start}) $ delivers $\bmg{\phi }^{start}$. When $m_{est}=0$, there is no $\bmg{\phi }$, so that $f( \bmg{\psi })$ in (\ref{A_f_start}) is obtained without the factor analysis step, and only $\bmg{\psi }$ is searched. When $m_{obs}=0$, the factor model (\ref{A_whiten}) has no known loadings. When neither $\bmg{\psi }$ nor $\bmg{\phi }$ is present, we set $\bmg{\theta }_{1}^{start}=\bmg{\delta }^{start}$.}
\end{remarkS}

\begin{remarkS}[Starting values of $\bmg{\sigma }_{\eps \eps }$ and $\bmg{\sigma }_{z_{2}\eps }$ within \textsc{EvalF}]
\label{rem:A_start} \normalfont{
The updates (\ref{A_sigma_z2eps}) and (\ref{A_sigma_epseps}) require $\bm{H}_{\eps \eps }$ and $\bm{H}_{z_{2}\eps }$, which are not available before $\bmg{\sigma }_{\eps \eps }$ and $\bmg{\sigma }_{z_{2}\eps }$ are known. At line \ref{alg:line_startsig}, we therefore replace $\bm{H}_{\eps \eps }$ and $\bm{H}_{z_{2}\eps }$ by $\bm{S}_{\eps \eps }\left( \bmg{\delta }\right) $ and $\bm{S}_{z_{2}\eps }\left( \bmg{\delta }\right) $. Then we have $\bm{S}_{r\eps }=\bm{0}$ and hence $\bm{M}=\bm{0}$, and (\ref{A_sigma_z2eps}) and (\ref{A_sigma_epseps}) give the starting values in closed form. The starting value of $\bmg{\sigma }_{\eps \eps }$ has the same form as (\ref{A_sig_start}).
}\end{remarkS}

\begin{algorithm}[htbp]
\caption{Computation of $\widehat{\bmg{\theta }}_{ML}$}
\label{alg:ML}
\begin{algorithmic}[1]
\Require the data $\{ \widetilde{\bm{y}}_{i},\widetilde{\mathcal{X}}_{i},\widetilde{\bm{z}}_{2i}\} _{i=1}^{N}$ in deviations from the sample means, and the specification of the error term, that is, $\bm{F}_{obs}$, $m_{est}$ and the form of $\bmg{\Pi }( \bmg{\psi }) $
\Ensure $\widehat{\bmg{\theta }}_{ML}$
\Statex \textit{Preliminary: sample moments (computed once)}
\State $\bm{q}_{yy},\bm{Q}_{y\mathcal{X}},\bm{Q}_{\mathcal{X}y},\bm{Q}_{\mathcal{XX}},\bm{q}_{z_{2}y},\bm{Q}_{z_{2}\mathcal{X}}$ below (\ref{A_S_z2_eps}), $\bm{S}_{z_{2}z_{2}}$ in (\ref{A_S_blocks}) and $\bm{S}_{N}\leftarrow $ the data
\Statex \textit{Stage 1: starting value of} $\bmg{\theta }_{1}$ \textit{(computed once)}
\State $\bmg{\delta }^{start}\leftarrow \widehat{\bmg{\delta }}_{OLS}$ of (\ref{A_delta_OLS}),\quad $\bm{S}_{\eps \eps }( \bmg{\delta }^{start}) \leftarrow $ (\ref{A_S_eps_eps})
\ForAll{trial values of $\bmg{\psi }$}
  \State $\bm{S}^{\dagger}( \bmg{\psi }) \leftarrow $ (\ref{A_whiten}),\quad $\widehat{\bmg{\Lambda}}( \bmg{\psi }) \leftarrow $ fit of the factor model (\ref{A_whiten}),\quad $\bmg{\Phi }( \bmg{\psi }) \leftarrow $ (\ref{A_Phi_start})
  \State $f( \bmg{\psi }) \leftarrow $ (\ref{A_f_start})
\EndFor
\State $\bmg{\psi }^{start}\leftarrow $ minimizer of $f$, started from the best trial value,\quad $\bmg{\phi }^{start}\leftarrow \VEC [ \bmg{\Phi }( \bmg{\psi }^{start}) ] $
\State $\bmg{\theta }_{1}^{start}\leftarrow ( \bmg{\delta }^{start\prime },\bmg{\psi }^{start\prime },\bmg{\phi }^{start\prime }) ^{\prime }$

\bigskip

\Statex \textit{Stage 2: minimization of} $F_{ML}$ \textit{over} $\bmg{\theta }_{1}$
\State $\widehat{\bmg{\theta }}_{1}\leftarrow \argmin_{{\theta }_{1}}$ \Call{EvalF}{$\bmg{\theta }_{1}$} numerically, starting at $\bmg{\theta }_{1}^{start}$
\State \Return $\widehat{\bmg{\theta }}_{ML}$, the $\bmg{\theta }$ returned by \Call{EvalF}{$\widehat{\bmg{\theta }}_{1}$}
\Statex
\Function{EvalF}{$\bmg{\theta }_{1}$}\Comment{$F_{ML}$ at a trial value $\bmg{\theta }_{1}=( \bmg{\delta }^{\prime },\bmg{\varphi }^{\prime }) ^{\prime }$ \hspace{50mm} \ }
  \State Build $\bmg{\Pi }\left( \bmg{\psi }\right) ,\bm{F}\left( \bmg{\phi }\right) $ and hence $\bar{\bm{C}}_{\eps \eps }\left( \bmg{\varphi }\right) ,\bm{C}_{z_{2}\eps }\left( \bmg{\varphi }\right) $ of (\ref{A_C})
  \State $\bm{S}_{\eps \eps }\left( \bmg{\delta }\right) ,\bm{S}_{z_{2}\eps }\left( \bmg{\delta }\right) \leftarrow $ (\ref{A_S_eps_eps})--(\ref{A_S_z2_eps})
  \Statex \hspace{\algorithmicindent}\textit{Starting values of} $\bmg{\sigma }$\textit{: replace} $\bm{H}_{\eps \eps }$ \textit{and} $\bm{H}_{z_{2}\eps }$ \textit{by} $\bm{S}_{\eps \eps }\left( \bmg{\delta }\right) $ \textit{and} $\bm{S}_{z_{2}\eps }\left( \bmg{\delta }\right) ,$ \textit{so that} $\bm{M}=\bm{0}$
  \State $\bm{W}\leftarrow \bm{S}_{\eps \eps }^{-1}\bm{S}_{z_{2}\eps }^{\prime },$\quad $\bm{S}_{rr}\leftarrow $ (\ref{A_Q}) \label{alg:line_startsig}
  \State $\bmg{\sigma }_{z_{2}\eps }\leftarrow $ (\ref{A_sigma_z2eps}),\quad $\bmg{\sigma }_{\eps \eps }\leftarrow $ (\ref{A_sigma_epseps})
  \Statex \hspace{\algorithmicindent}\textit{Fixed-point iteration}
  \Repeat
    \State $\bm{H}_{\eps \eps }\leftarrow $ (\ref{A_C}),\quad $\bm{H}_{z_{2}\eps }\leftarrow $ (\ref{A_C}),\quad $\bm{W}\leftarrow \bm{H}_{\eps \eps }^{-1}\bm{H}_{z_{2}\eps }^{\prime },$\quad $\bm{S}_{rr}\leftarrow $ (\ref{A_Q})
    \State $\bmg{\sigma }_{z_{2}\eps }\leftarrow $ (\ref{A_sigma_z2eps})
    \State recompute $\bm{H}_{z_{2}\eps },\bm{W},\bm{S}_{rr}$ at the updated $\bmg{\sigma }_{z_{2}\eps }$
    \State $\bm{S}_{r\eps }\leftarrow $ (\ref{A_S_r_eps}),\quad $\bm{M}\leftarrow $ (\ref{A_M}),\quad $\bmg{\sigma }_{\eps \eps }\leftarrow $ (\ref{A_sigma_epseps})
  \Until{$F_{ML}^{c}$ of (\ref{A_FML_c}) has converged}
  \Statex \hspace{\algorithmicindent}\textit{Recover the remaining block and evaluate}
  \State $\bm{H}_{z_{2}z_{2}},\bmg{\sigma }_{z_{2}z_{2}}\leftarrow $ (\ref{A_H_z2z2}),\quad assemble $\bmg{\theta }=\left( \bmg{\delta }^{\prime },\bmg{\varphi }^{\prime },\bmg{\sigma }_{\eps \eps }^{\prime },\bmg{\sigma }_{z_{2}\eps }^{\prime },\bmg{\sigma }_{z_{2}z_{2}}^{\prime }\right) ^{\prime }$
  \State \Return $F_{ML}\left( \bmg{\theta }\right) $ from (\ref{A_FML_u}) and $\bmg{\theta }$
\EndFunction
\end{algorithmic}
\end{algorithm}

\subsection{Computation of the standard errors} \label{sec_se}
The asymptotic variance $\bm{V}_{\theta}$ in Theorem \ref{thm3} is estimated by
\begin{equation}
\widehat{\bm{V}}_{\theta}=\left( \widehat{\bm{G}}^{\prime }\widehat{\bmg{\Psi}}\widehat{\bm{G}}\right) ^{-1}\widehat{\bm{G}}^{\prime }\widehat{\bmg{\Psi}}\widehat{\bmg{\Omega}}\widehat{\bmg{\Psi}}\widehat{\bm{G}}\left( \widehat{\bm{G}}^{\prime }\widehat{\bmg{\Psi}}\widehat{\bm{G}}\right) ^{-1},
\label{V_theta_hat}
\end{equation}
where $\widehat{\bm{G}}=\bm{G}( \widehat{\bmg{\theta}}_{ML})$, $\widehat{\bmg{\Psi}}=\bmg{\Psi}( \widehat{\bmg{\theta}}_{ML})$ with $\bmg{\Psi}( \bmg{\theta})$ given in (\ref{eq_W0}), and $\widehat{\bmg{\Omega}}=N^{-1}\sum_{i=1}^{N}( \bm{s}_{i}-\bar{\bm{s}}_{N}) ( \bm{s}_{i}-\bar{\bm{s}}_{N}) ^{\prime }$ is the sample covariance matrix of $\bm{s}_{i}$ defined in Section \ref{sec5}. The Jacobian $\widehat{\bm{G}}$ is computed from the explicit expressions in Section \ref{sec_JAC}, so that no numerical differentiation is needed. The standard errors are the square roots of the diagonal elements of $\widehat{\bm{V}}_{\theta}/N$. When $\bm{z}_{i}$ is normally distributed, $\bm{V}_{\theta}$ reduces to $( \bm{G}_{0}^{\prime }\bmg{\Psi}_{0}\bm{G}_{0}) ^{-1}$, which can be estimated by $( \widehat{\bm{G}}^{\prime }\widehat{\bmg{\Psi}}\widehat{\bm{G}}) ^{-1}$. This simpler estimator is not consistent without normality, and hence (\ref{V_theta_hat}) is used throughout.

The matrix $\widehat{\bmg{\Omega}}$ is of order $p( p+1) /2$, which is large even for moderate $T$, but it need not be formed. Let $\bm{g}_{i}=\widehat{\bm{G}}^{\prime }\widehat{\bmg{\Psi}}( \bm{s}_{i}-\bar{\bm{s}}_{N})$. Then we have
\begin{equation*}
\widehat{\bm{G}}^{\prime }\widehat{\bmg{\Psi}}\widehat{\bmg{\Omega}}\widehat{\bmg{\Psi}}\widehat{\bm{G}}=\frac{1}{N}\sum_{i=1}^{N}\bm{g}_{i}\bm{g}_{i}^{\prime },
\end{equation*}
which is a $\dim( \bmg{\theta}) \times \dim( \bmg{\theta})$ matrix. Moreover, since $\mathbb{D}_{p}( \bm{s}_{i}-\bar{\bm{s}}_{N}) =\VEC [ \bm{E}_{i}] $ with $\bm{E}_{i}=( \bm{z}_{i}-\bar{\bm{z}}) ( \bm{z}_{i}-\bar{\bm{z}}) ^{\prime }-\bm{S}_{N}$, the identity $( \bm{A}\otimes \bm{B}) \VEC [ \bm{X}] =\VEC [ \bm{B}\bm{X}\bm{A}^{\prime }] $ gives
\begin{equation*}
\widehat{\bmg{\Psi}}( \bm{s}_{i}-\bar{\bm{s}}_{N}) =\frac{1}{2}\mathbb{D}_{p}^{\prime }\VEC \left[ \widehat{\bm{H}}_{zz}^{-1}\bm{E}_{i}\widehat{\bm{H}}_{zz}^{-1}\right] ,\text{ \ \ \ }\widehat{\bm{H}}_{zz}=\bm{H}_{zz}( \widehat{\bmg{\theta}}_{ML}) ,
\end{equation*}
so that the Kronecker product in (\ref{eq_W0}) is not formed either.

\newpage

\section{Remarks on the model specification and the assumptions} \label{sec_REM}
This section collects remarks on the model of Sections \ref{sec2}--\ref{sec4} and on the assumptions used for identification and estimation. Section \ref{sec_IVGMM} relates the identifying restrictions to the moment conditions of IV and GMM estimators and shows where the information on the parameters comes from. Sections \ref{sec_serial} and \ref{endo_serial} discuss the specification of the error term and of its covariances with the regressor. Sections \ref{sec_REM_RK12}--\ref{sec_assCSA} discuss Assumptions \ref{assRK2}, \ref{assIDN-X}, \ref{assIDN-YXW}, \ref{assW}(ii) and \ref{assCSA}(ii) in turn. The proofs of the propositions in this section are given in Section \ref{sec_proof_H}.

\subsection{Relation to IV and GMM estimators} \label{sec_IVGMM}
The proposed estimator neither constructs nor selects instruments. Its identifying information, however, comes from the same zero covariances that underlie IV and GMM estimators, together with the covariance structure of the error term. We make this precise for (\ref{IDNX1}) and (\ref{IDNX2}) and illustrate it with four examples. In this subsection, all variables are measured as deviations from their means, so that $\bmg{\eps}_i(\beta)$ has mean zero for every $\beta$ and the expectations below are covariances.

Consider (\ref{IDNX2}). By (\ref{R_data}), its right-hand side is $\bm{R}_{x\eps}(\beta \, ; \bmg{\sigma}_{zz}^{0}) = \Cov(\bm{x}_i, \bmg{\eps}_i(\beta))$, and the transpose of its $t$th row is $\Cov(\bmg{\eps}_i(\beta), x_{it})$. In the model-implied form, $x_{it}$ is correlated with $\bmg{\eta}_i$ and with $v_{i1},...,v_{it}$ but not with $v_{is}$ for $s > t$, so that the transpose of the $t$th row of $\bm{H}_{x\eps}^{\star}$ is $\bm{F} \bmg{\sigma}_{x_t \eta} + \sum_{s=1}^{t} \bmg{\pi}_s \sigma_{x_t v_s}$, which is $\bm{C}_{x_t \eps}(\bmg{\varphi}) \bmg{\sigma}_{x_t \eps}$ by Lemma \ref{lem2}(a). Hence, for $t \le T-m$, the $t$th row of (\ref{IDNX2}) states that
\begin{equation}
\Cov\left( \bmg{\eps}_i(\beta), x_{it} \right) = \bm{C}_{x_t \eps}(\bmg{\varphi}) \bmg{\sigma}_{x_t \eps}, \qquad \bm{C}_{x_t \eps}(\bmg{\varphi}) = \left[ \bm{F}, \bmg{\pi}_1, ..., \bmg{\pi}_t \right], \label{IVGMM_row}
\end{equation}
that is, the vector $\Cov(\bmg{\eps}_i(\beta), x_{it})$ lies in the column space of $\bm{C}_{x_t \eps}(\bmg{\varphi})$. The last $m$ rows impose no restriction, because the corresponding blocks of $\bmg{\Gamma}_{x\eps}(\bmg{\varphi})$ are $\bm{I}_T$. The $(T-m)$th row imposes no restriction either, because $\bm{C}_{x_{T-m} \eps}(\bmg{\varphi})$ is a nonsingular $T \times T$ matrix for $\bmg{\varphi}$ near $\bmg{\varphi}^{0}$ under Assumption \ref{assRK2}. For such $\bmg{\varphi}$, the matrix $\bm{C}_{x_t \eps}(\bmg{\varphi})$ has full column rank, because it consists of the first $m+t$ columns of $\bm{C}_{x_{T-m} \eps}(\bmg{\varphi})$. Let $\bm{M}_t(\bmg{\varphi})$ be a $(T-m-t) \times T$ matrix of full row rank such that $\bm{M}_t(\bmg{\varphi}) \bm{C}_{x_t \eps}(\bmg{\varphi}) = \bm{0}$. If (\ref{IVGMM_row}) holds for some $\bmg{\sigma}_{x_t \eps}$, premultiplying it by $\bm{M}_t(\bmg{\varphi})$ gives
\begin{equation}
E\left[ x_{it} \, \bm{M}_t(\bmg{\varphi}) \bmg{\eps}_i(\beta) \right] = \bm{0}, \qquad (t=1,...,T-m-1). \label{IVGMM_mom}
\end{equation}
Since $\bm{M}_t \bm{F} = \bm{0}$ and $\bm{M}_t \bmg{\pi}_s = \bm{0}$ for $s \le t$, the transformed error at the true value is $\bm{M}_t \bmg{\eps}_i = \sum_{s=t+1}^{T} \bm{M}_t \bmg{\pi}_s v_{is}$. The transformation $\bm{M}_t$ thus removes the factors and $v_{i1},...,v_{it}$, and leaves only the future innovations $v_{i,t+1},...,v_{iT}$, which are uncorrelated with $x_{it}$ by Assumption \ref{assX}(ii). Hence (\ref{IVGMM_mom}) is the set of moment conditions that use $x_{it}$ as an instrument for the transformed errors. These moment conditions exist only for $t \le T-m-1$, so that (\ref{IDNX2}) carries information on $\beta$ only if $T \ge m+2$. The examples below give a specific form of $\bm{M}_t$ for each model.

The zero covariances of Assumption \ref{assX}(ii) are therefore the source of the information in (\ref{IDNX2}). Without them, the $t$th row of $\bm{H}_{x\eps}^{\star}$ would contain all of $\bmg{\pi}_1, ..., \bmg{\pi}_T$, which are the columns of the nonsingular matrix $\bmg{\Pi}$. Any $T \times 1$ vector could then be written as a linear combination of $\bm{F}$ and these columns, so that (\ref{IVGMM_row}) would hold for every $\beta$, and (\ref{IDNX2}) would carry no information on $\beta$ (Section \ref{endo_serial}). When $\bm{F}$ and $\bmg{\Pi}$ are known, as in Proposition \ref{prop_obs}, (\ref{IVGMM_mom}) is linear in $\beta$, $\bm{M}_t \Cov(\bm{y}_i, x_{it}) = \beta \bm{M}_t \Cov(\bm{x}_i, x_{it})$, and $\beta$ is determined if and only if $\bm{M}_t \Cov(\bm{x}_i, x_{it}) \neq \bm{0}$ for some $t$. This is the relevance condition of the instruments, and it is the rank condition of Proposition \ref{prop_obs} discussed in Section \ref{sec_assIDN-X_obs}.

Finally, consider (\ref{IDNX1}). Whereas (\ref{IDNX2}) restricts the covariances between the residual and the regressor, (\ref{IDNX1}) restricts the covariance matrix of the residual itself. It requires this matrix to have the factor and moving average structure of $\bm{H}_{\eps\eps}$. This is information that standard IV and GMM estimators do not use.

\paragraph{Example 1: static model with additive effects.} Let $\eps_{it} = \kappa_i + v_{it}$, so that $\bm{F} = \bmg{\iota}_T$, $\bmg{\Pi} = \bm{I}_T$ and $m=1$. Since $\bmg{\pi}_s = \bm{i}_s$, we have $\bm{C}_{x_t \eps} = [ \bmg{\iota}_T, \bm{i}_1, ..., \bm{i}_t ]$. We take $\bm{M}_t$ to be the $(T-t-1) \times T$ matrix whose rows are $( \bm{i}_s - \bm{i}_T )'$ for $s=t+1,...,T-1$. Each row is orthogonal to $\bmg{\iota}_T$ and to $\bm{i}_1,...,\bm{i}_t$, so that $\bm{M}_t \bm{C}_{x_t \eps} = \bm{0}$. With this choice,
\begin{equation*}
\bm{M}_t \bmg{\eps}_i(\beta) = \left( \eps_{i,t+1}(\beta) - \eps_{iT}(\beta), ..., \eps_{i,T-1}(\beta) - \eps_{iT}(\beta) \right)'
\end{equation*}
stacks the deviations from the last period. Hence (\ref{IVGMM_mom}) states that
\begin{equation*}
E\left[ x_{it} \, \eps_{is}(\beta) \right] = E\left[ x_{it} \, \eps_{iT}(\beta) \right], \qquad (s = t+1, ..., T-1; \ t=1,...,T-2),
\end{equation*}
that is, $E[ x_{it} \eps_{is}(\beta) ]$ takes the same value for $s=t+1,...,T$. Since the values are the same, their first differences are zero,
\begin{equation*}
E\left[ x_{it} \, \Delta \eps_{is}(\beta) \right] = 0, \qquad (s = t+2, ..., T; \ t=1,...,T-2).
\end{equation*}
These are the moment conditions of the first-differenced GMM estimator for an endogenous regressor \citep{Arellano_Bond_1991}. If $x_{it}$ is strictly exogenous, it is uncorrelated with $v_{is}$ for all $s$, and $\bm{C}_{x_t \eps} = \bm{F}$ for $t=1,...,T$ (Section \ref{sec_ZERO}). Then (\ref{IVGMM_mom}) holds with $\bm{M}_t$ replaced by $\bm{M} = [ \bm{I}_{T-1}, -\bmg{\iota}_{T-1} ]$ for all $t=1,...,T$, and it states that $E[ x_{it} \eps_{is}(\beta) ]$ takes the same value for $s=1,...,T$, that is,
\begin{equation*}
E\left[ x_{it} \, \Delta \eps_{is}(\beta) \right] = 0, \qquad (s = 2, ..., T; \ t=1,...,T).
\end{equation*}
These are the moment conditions of the first-differenced GMM estimator for a strictly exogenous regressor, in which all of $x_{i1},...,x_{iT}$ are instruments for the first-differenced error of every period. In the static model, (\ref{IDNX2}) thus contains the IV and GMM moment conditions, and (\ref{IDNX1}) adds restrictions on the covariance matrix of the error term.

\paragraph{Example 2: dynamic model with additive effects.} Consider the model of Section \ref{sec4} with $\beta = \gamma = 0$, that is, $y_{it} = \alpha y_{i,t-1} + \kappa_i + v_{it}$, so that $\bm{z}_{2i} = y_{i0}$ and $\eps_{it}(\alpha) = y_{it} - \alpha y_{i,t-1}$ up to a constant. Since $y_{i0}$ is correlated with $\kappa_i$ but not with $v_{i1},...,v_{iT}$, the covariance $\Cov(y_{i0}, \bmg{\eps}_i)$ is $\Cov(y_{i0}, \kappa_i) \bmg{\iota}_T'$, and (\ref{IDNYXW2}) states that $E[ y_{i0} \eps_{it}(\alpha) ]$ takes the same value for $t=1,...,T$. As in Example 1, the first differences are therefore zero,
\begin{equation*}
E\left[ y_{i0} \, \Delta \eps_{it}(\alpha) \right] = 0, \qquad (t=2,...,T),
\end{equation*}
which are the moment conditions of \citet{Arellano_Bond_1991} with $y_{i0}$ as the instrument.

The later observations $y_{i1},...,y_{i,T-2}$ are not in $\bm{z}_{2i}$, and their moment conditions follow from (\ref{IDNYXW1}) and (\ref{IDNYXW2}) together. By backward substitution, we have, for any $\alpha$, $y_{is} = \alpha^{s} y_{i0} + \sum_{r=1}^{s} \alpha^{s-r} \eps_{ir}(\alpha)$ up to a constant, so that
\begin{equation*}
E\left[ y_{is} \, \Delta \eps_{it}(\alpha) \right] = \alpha^{s} E\left[ y_{i0} \, \Delta \eps_{it}(\alpha) \right] + \sum_{r=1}^{s} \alpha^{s-r} E\left[ \eps_{ir}(\alpha) \, \Delta \eps_{it}(\alpha) \right].
\end{equation*}
Equation (\ref{IDNYXW1}) states that $\Var(\bmg{\eps}_i(\alpha))$ has the form $\sigma_{\kappa\kappa} \bmg{\iota}_T \bmg{\iota}_T' + \bmg{\Sigma}_{vv}$ with a diagonal $\bmg{\Sigma}_{vv}$, so that $E[ \eps_{ir}(\alpha) \eps_{it}(\alpha) ] = \sigma_{\kappa\kappa}$ for all $r \neq t$. Hence, for $r \le t-2$, we have
\begin{equation*}
E\left[ \eps_{ir}(\alpha) \, \Delta \eps_{it}(\alpha) \right] = E\left[ \eps_{ir}(\alpha) \, \eps_{it}(\alpha) \right] - E\left[ \eps_{ir}(\alpha) \, \eps_{i,t-1}(\alpha) \right] = \sigma_{\kappa\kappa} - \sigma_{\kappa\kappa} = 0.
\end{equation*}
Now let $s \le t-2$, and consider the two terms on the right-hand side of the expansion of $E[ y_{is} \Delta \eps_{it}(\alpha) ]$ above. The first term, $\alpha^{s} E[ y_{i0} \Delta \eps_{it}(\alpha) ]$, is zero by (\ref{IDNYXW2}). The second term is the sum $\sum_{r=1}^{s} \alpha^{s-r} E[ \eps_{ir}(\alpha) \Delta \eps_{it}(\alpha) ]$, whose indices satisfy $r \le s \le t-2$, so that each of its terms is zero by the result above. Hence we obtain the remaining moment conditions of \citet{Arellano_Bond_1991},
\begin{equation*}
E\left[ y_{is} \, \Delta \eps_{it}(\alpha) \right] = 0, \qquad (s=1,...,t-2; \ t=3,...,T).
\end{equation*}
Since (\ref{IDNYXW1}) gives $E[ \eps_{ir}(\alpha) \eps_{it}(\alpha) ] = \sigma_{\kappa\kappa}$ for all $r \neq t$, the same calculation with $r = T$ gives $E[ \eps_{iT}(\alpha) \Delta \eps_{it}(\alpha) ] = 0$ for $t=2,...,T-1$. These are the $T-2$ nonlinear moment conditions of \citet{Ahn_Schmidt_1995}, and they follow from (\ref{IDNYXW1}) alone.

In the model without regressors, (\ref{IDNYXW2}) and (\ref{IDNYXW1}) thus state that $E[ y_{i0} \eps_{it}(\alpha) ]$ takes the same value for all $t$ and that $E[ \eps_{ir}(\alpha) \eps_{it}(\alpha) ]$ takes the same value for all $r \neq t$. \citet{Ahn_Schmidt_1995} note that these moment conditions are equivalent to the moment conditions derived above, and that they are all the moment conditions implied by the assumptions of this model. The QML estimator and the GMM estimator based on the moment conditions of \citet{Arellano_Bond_1991} and \citet{Ahn_Schmidt_1995} therefore use the same moment conditions, and they differ only in how the moments are weighted.

When the model contains the regressor $x_{it}$ and the time-invariant regressor $w_i$, $\bm{z}_{2i}$ also contains $\bm{x}_i$ and $w_i$. The rows of (\ref{IDNYXW2}) for $\bm{x}_i$ have the same structure as (\ref{IDNX2}), and as in Example 1 they give $E[ x_{it} \Delta \eps_{is}(\bmg{\delta}) ] = 0$ for $s=t+2,...,T$. These moment conditions also hold for $s=t+1$ when $x_{it}$ is predetermined, and for $s=2,...,T$ when $x_{it}$ is strictly exogenous. The argument above still gives the moment conditions for $y_{is}$, because the backward expansion of $y_{is}$ now also contains $\beta x_{ir}$ and $\gamma w_i$, and their covariances with $\Delta \eps_{it}(\bmg{\delta})$ are zero for $r \le s \le t-2$ by (\ref{IDNYXW2}). The resulting moment conditions are those of \citet{Arellano_Bond_1991} with both the lagged dependent variable and the regressor as instruments.

\paragraph{Example 3: static model with interactive effects.} Let $\eps_{it} = \lambda_i f_t + v_{it}$ with $m = m_{est} = 1$ and the normalization $f_T = 1$, so that $\bm{F} = \bm{f} = (f_1,...,f_T)'$ and $\bmg{\Pi} = \bm{I}_T$. Then we have $\bm{C}_{x_t \eps} = [ \bm{f}, \bm{i}_1, ..., \bm{i}_t ]$. We take $\bm{M}_t$ to be the $(T-t-1) \times T$ matrix whose rows are $( \bm{i}_s - f_s \bm{i}_T )'$ for $s=t+1,...,T-1$. As in Example 1, each row is orthogonal to $\bm{i}_1,...,\bm{i}_t$. Since $( \bm{i}_s - f_s \bm{i}_T )' \bm{f} = f_s - f_s f_T = 0$, it is also orthogonal to $\bm{f}$, so that $\bm{M}_t \bm{C}_{x_t \eps} = \bm{0}$. With this choice, $\bm{M}_t \bmg{\eps}_i(\beta)$ stacks the quasi-differences $\eps_{is}(\beta) - f_s \eps_{iT}(\beta)$, which remove the interactive effect because $\lambda_i f_s - f_s \lambda_i f_T = 0$. Hence (\ref{IVGMM_mom}) states that
\begin{equation*}
E\left[ x_{it} \left( \eps_{is}(\beta) - f_s \eps_{iT}(\beta) \right) \right] = 0, \qquad (s=t+1,...,T-1; \ t=1,...,T-2).
\end{equation*}
When $\bm{f} = \bmg{\iota}_T$, these reduce to the moment conditions of Example 1 written with the deviations from the last period. When $x_{it}$ is predetermined, it is also uncorrelated with $v_{it}$, and the same argument gives these moment conditions for $s=t,...,T-1$. They are the single-factor case of the moment conditions of \citet*{Ahn_Lee_Schmidt_2013} for weakly exogenous regressors. When $x_{it}$ is strictly exogenous, $\bm{C}_{x_t \eps} = \bm{f}$ for $t=1,...,T$, and (\ref{IVGMM_mom}) holds with $\bm{M}_t$ replaced by the $(T-1) \times T$ matrix whose rows are $( \bm{i}_s - f_s \bm{i}_T )'$ for $s=1,...,T-1$, that is,
\begin{equation*}
E\left[ x_{it} \left( \eps_{is}(\beta) - f_s \eps_{iT}(\beta) \right) \right] = 0, \qquad (s=1,...,T-1; \ t=1,...,T).
\end{equation*}
These are the moment conditions of \citet*{Ahn_Lee_Schmidt_2001}, written with the normalization $f_T = 1$. Unlike in Example 1, the factor $\bm{f}$ is unknown and enters these moment conditions together with $\beta$. As in Example 1, (\ref{IDNX1}) adds restrictions on the covariance matrix of the error term. In this model, they correspond to the moment conditions that \citet*{Ahn_Lee_Schmidt_2001} derive from the absence of serial correlation.

\paragraph{Example 4: dynamic model with interactive effects.} Let $y_{it} = \alpha y_{i,t-1} + \lambda_i f_t + v_{it}$ with $m = m_{est} = 1$ and the normalization $f_T = 1$, so that $\bm{F} = \bm{f} = (f_1,...,f_T)'$, $\bm{z}_{2i} = y_{i0}$ and $\eps_{it}(\alpha) = y_{it} - \alpha y_{i,t-1}$ up to a constant. As in Example 3, the interactive effect is removed by the quasi-difference $\eps_{it} - f_t \eps_{iT}$, because $\lambda_i f_t - f_t \lambda_i f_T = 0$. Since $y_{i0}$ is correlated with $\lambda_i$ but not with $v_{i1},...,v_{iT}$, the covariance $\Cov(y_{i0}, \bmg{\eps}_i)$ is $\Cov(y_{i0}, \lambda_i) \bm{f}'$, and (\ref{IDNYXW2}) states that $E[ y_{i0} \eps_{it}(\alpha) ]$ is proportional to $f_t$, that is, $E[ y_{i0} \eps_{it}(\alpha) ] = f_t E[ y_{i0} \eps_{iT}(\alpha) ]$ for $t=1,...,T-1$. Hence, we obtain
\begin{equation*}
E\left[ y_{i0} \left( \eps_{it}(\alpha) - f_t \eps_{iT}(\alpha) \right) \right] = 0, \qquad (t=1,...,T-1),
\end{equation*}
so that $y_{i0}$ is an instrument for the quasi-differenced errors. When $\bm{f} = \bmg{\iota}_T$, these reduce to the deviations from the last period in Example 1.

As in Example 2, the moment conditions for the later observations $y_{i1},...,y_{i,T-2}$ require (\ref{IDNYXW1}) as well. Equation (\ref{IDNYXW1}) states that $\Var(\bmg{\eps}_i(\alpha))$ has the form $\sigma_{\lambda\lambda} \bm{f} \bm{f}' + \bmg{\Sigma}_{vv}$ with a diagonal $\bmg{\Sigma}_{vv}$, so that $E[ \eps_{ir}(\alpha) \eps_{it}(\alpha) ] = \sigma_{\lambda\lambda} f_r f_t$ for all $r \neq t$. Hence, for $r < t \le T-1$, we have
\begin{equation*}
E\left[ \eps_{ir}(\alpha) \left( \eps_{it}(\alpha) - f_t \eps_{iT}(\alpha) \right) \right] = \sigma_{\lambda\lambda} f_r f_t - f_t \sigma_{\lambda\lambda} f_r f_T = 0,
\end{equation*}
because $f_T = 1$. Now let $s \le t-1$. By the backward expansion of $y_{is}$ in Example 2, $E[ y_{is} ( \eps_{it}(\alpha) - f_t \eps_{iT}(\alpha) ) ]$ is the sum of two terms. The first term, $\alpha^{s} E[ y_{i0} ( \eps_{it}(\alpha) - f_t \eps_{iT}(\alpha) ) ]$, is zero by (\ref{IDNYXW2}). The second term is the sum $\sum_{r=1}^{s} \alpha^{s-r} E[ \eps_{ir}(\alpha) ( \eps_{it}(\alpha) - f_t \eps_{iT}(\alpha) ) ]$, whose indices satisfy $r \le s < t$, so that each of its terms is zero by the result above. This gives
\begin{equation*}
E\left[ y_{is} \left( \eps_{it}(\alpha) - f_t \eps_{iT}(\alpha) \right) \right] = 0, \qquad (s=0,...,t-1; \ t=1,...,T-1),
\end{equation*}
which are the quasi-differenced moment conditions of \citet*{Holtz-Eakin_Newey_Rosen_1988} and \citet*{Ahn_Lee_Schmidt_2013}. Unlike in Example 2, $y_{i,t-1}$ is also a valid instrument, because the quasi-difference compares period $t$ with period $T$ rather than with period $t-1$.

Equations (\ref{IDNYXW1}) and (\ref{IDNYXW2}) impose more restrictions than the quasi-differenced moment conditions above. To see this, we count the restrictions for given $\alpha$ and $\bm{f}$. Equation (\ref{IDNYXW2}) consists of $T$ equations with one unknown, $\Cov(y_{i0}, \lambda_i)$, and imposes $T-1$ restrictions. Equation (\ref{IDNYXW1}) consists of $T(T+1)/2$ equations with $T+1$ further unknowns, $\sigma_{\lambda\lambda}$ and the diagonal elements of $\bmg{\Sigma}_{vv}$, and imposes $T(T-1)/2 - 1$ restrictions. The total, $T(T+1)/2 - 2$, exceeds the number $T(T-1)/2$ of the quasi-differenced moment conditions by $T-2$. As in Example 2, the $T-2$ additional restrictions follow from (\ref{IDNYXW1}) alone. The restrictions of (\ref{IDNYXW1}) on the off-diagonal elements consist of $E[ \eps_{ir}(\alpha) ( \eps_{it}(\alpha) - f_t \eps_{iT}(\alpha) ) ] = 0$ for $r < t \le T-1$, which were used above, and the $T-2$ moment conditions
\begin{equation*}
E\left[ \eps_{iT}(\alpha) \left( f_{t-1} \eps_{it}(\alpha) - f_t \eps_{i,t-1}(\alpha) \right) \right] = 0, \qquad (t=2,...,T-1).
\end{equation*}
Together, they are the moment conditions that \citet*{Ahn_Lee_Schmidt_2001} derive from the absence of serial correlation, written with the normalization $f_T = 1$, and they reduce to the moment conditions of \citet{Ahn_Schmidt_1995} when $\bm{f} = \bmg{\iota}_T$. In general, however, the factor $\bm{f}$ is unknown and enters the restrictions together with $\alpha$. The restrictions of (\ref{IDNYXW1}) and (\ref{IDNYXW2}) therefore consist of the quasi-differenced moment conditions and the $T-2$ moment conditions above, and the QML estimator uses all of them. Regressors can be added as in Example 2.

\paragraph{Summary.} The four examples show that the restrictions of Assumptions \ref{assIDN-X} and \ref{assIDN-YXW} contain the moment conditions of the corresponding IV and GMM estimators. In static models, these moment conditions are contained in (\ref{IDNX2}). In dynamic models, the initial observation $y_{i0}$ enters as an instrument through (\ref{IDNYXW2}), whereas the later lagged dependent variables enter only when (\ref{IDNYXW1}) is used as well. In all cases, (\ref{IDNX1}) and (\ref{IDNYXW1}) contain further restrictions that standard IV and GMM estimators do not use, such as the moment conditions of \citet{Ahn_Schmidt_1995} in Example 2. The proposed estimator uses all of these restrictions jointly, without constructing or selecting instruments.

\subsection{On serial correlation} \label{sec_serial}
In this subsection, we discuss the specification of the serial correlation of the error term. We first compare it with the FE estimator with robust standard errors, which is consistent when the regressor is strictly exogenous, and show that the restriction on the serial correlation is not needed for identification in this case. We then explain why it is needed when the regressor is predetermined or endogenous, where the relevant comparison is with GMM estimators. Finally, we relate it to AR and ARMA processes. 

Consider the static model $y_{it} = \mu_{t}^{0} + \beta^{0} x_{it} + \eps_{it}$ with $\eps_{it} = \kappa_i + \zeta_{it}$, where $\bmg{\zeta}_i = (\zeta_{i1},...,\zeta_{iT})' = \bmg{\Pi}^{0} \bm{v}_i$ follows (\ref{eq_zeta}) with $\bmg{\Pi}(\bmg{\psi})$ given in (\ref{eqPi}). Then the covariance matrix of $\bmg{\zeta}_i$ is
\begin{equation*}
\Var(\bmg{\zeta}_i) = \bmg{\Pi}^{0} \bmg{\Sigma}_{vv}^{0} \bmg{\Pi}^{0\prime},
\end{equation*}
where $\bmg{\Sigma}_{vv} = \diag [ \sigma_{vv,1},...,\sigma_{vv,T} ]$. This covariance matrix has $q_{CSA} = T + (T-1)$ parameters, $\sigma_{vv,1},...,\sigma_{vv,T}$ and $\psi_1,...,\psi_{T-1}$.

In practice, the FE estimator is typically used with robust standard errors, which allow for an arbitrary form of serial correlation and heteroskedasticity \citep{Arellano_1987}. In this sense, the conventional practice assumes $\Var(\bmg{\zeta}_i) = \bmg{\Omega}_{\zeta\zeta}$, where $\bmg{\Omega}_{\zeta\zeta}$ is an unrestricted symmetric positive definite $T \times T$ matrix with $q_{FE} = T(T+1)/2 = T + T(T-1)/2$ distinct elements.

Both specifications allow for heteroskedasticity over time through $T$ parameters, and the difference between $q_{FE}$ and $q_{CSA}$ comes from the serial correlation. The FE estimator leaves the $T(T-1)/2$ covariances $\Cov(\zeta_{it}, \zeta_{is})$, $s \neq t$, unrestricted. The CSA approach cannot do so when the individual effects $\kappa_i$ are present, because the order condition then fails. To see this, consider the lower triangular matrix
\begin{eqnarray*}
\underset{(T \times T)}{\bmg{\Pi}^*}= \left[  
\begin{array}{cccccc}
  1 &  &  &  &   \bm{0} \\ 
  \psi_{21} & 1 &  &  &    \\ 
  \psi_{31} & \psi_{32} & 1 &  &  \\ 
  \vdots & \ddots  &  \ddots & \ddots  &  \\ 
  \psi_{T1} &   \cdots  & \psi_{T,T-2} & \psi_{T,T-1} & 1
  \end{array}
\right].
\end{eqnarray*}
Since $\bmg{\Pi}^*$ includes $T(T-1)/2$ parameters, $\bmg{\Pi}^* \bmg{\Sigma}_{vv} \bmg{\Pi}^{* \prime}$ has $T(T+1)/2$ parameters, and using $\bmg{\Pi}^*$ instead of $\bmg{\Pi}$ is equivalent to using $\bmg{\Omega}_{\zeta \zeta}$. With the individual effects, however, there is an additional parameter $\Var(\kappa_i)$. With $\bmg{\Pi}^*$, $\bm{H}_{\eps\eps}$ then has $T(T+1)/2+1$ parameters, which exceeds the number $T(T+1)/2$ of its distinct elements. The Jacobian matrix of $\VECH[\bm{H}_{\eps\eps}]$ then cannot have full column rank, and Assumption \ref{assJAC} fails. 

\subsubsection{Strictly exogenous regressors} \label{sec_serial_exo}
Whether the restriction matters depends on the exogeneity of the regressor. When $x_{it}$ is strictly exogenous, we have $\Cov(x_{it}, v_{is}) = 0$ for all $t$ and $s$, so that $\bmg{\Pi}$ does not appear in $\bm{H}_{x\eps}$ and enters only $\bm{H}_{\eps\eps}$. The individual effects and the serial correlation then need not be separated in the variance, and $\bm{H}_{\eps\eps}$ can be replaced by an unrestricted symmetric $T \times T$ matrix $\bmg{\Omega}_{\eps\eps}$, which absorbs $\Var(\kappa_i) \bmg{\iota}_T \bmg{\iota}_T'$. More generally, let $\bmg{\eps}_i = \bm{F}_{obs} \bmg{\kappa}_i + \bmg{\zeta}_i$, and let $\bmg{\Sigma}_{x\kappa} = \Cov(\bm{x}_i, \bmg{\kappa}_i)$, which is a $T \times m_{obs}$ matrix. Since $x_{it}$ is strictly exogenous, we have $\Cov(x_{it}, \zeta_{is}) = 0$ for all $t$ and $s$, so that $\Cov(\bm{x}_i, \bmg{\eps}_i) = \bmg{\Sigma}_{x\kappa} \bm{F}_{obs}'$. We therefore specify the model-implied forms as
\begin{equation*}
\bm{H}_{\eps\eps}(\bmg{\theta}) = \bmg{\Omega}_{\eps\eps}, \qquad \bm{H}_{x\eps}(\bmg{\theta}) = \bmg{\Sigma}_{x\kappa} \bm{F}_{obs}',
\end{equation*}
where $\bmg{\Omega}_{\eps\eps}$ is an unrestricted symmetric positive definite $T \times T$ matrix, and the parameter vector is $\bmg{\theta} = ( \beta, \VECH[\bmg{\Omega}_{\eps\eps}]', \VEC[\bmg{\Sigma}_{x\kappa}]', \bmg{\sigma}_{xx}' )'$. Since $\bmg{\Omega}_{\eps\eps}$ is unrestricted, (\ref{IDNX1}) with $\bm{H}_{\eps\eps}$ replaced by $\bmg{\Omega}_{\eps\eps}$ only determines $\bmg{\Omega}_{\eps\eps}$. The parameter $\beta$ is determined by (\ref{IDNX2}) with $\bm{H}_{x\eps}^{\star}$ replaced by $\bmg{\Sigma}_{x\kappa} \bm{F}_{obs}'$, which reads
\begin{equation*}
\bmg{\Sigma}_{xy}^{0} - \beta \bmg{\Sigma}_{xx}^{0} = \bmg{\Sigma}_{x\kappa} \bm{F}_{obs}'.
\end{equation*}
The following proposition shows that this equation has the unique solution $\beta = \beta^{0}$ and $\bmg{\Sigma}_{x\kappa} = \bmg{\Sigma}_{x\kappa}^{0}$, and that $\bmg{\theta}^{0}$ is globally identified under this specification.

\begin{propositionS} \label{prop_exo}
Let $x_{it}$ be strictly exogenous and $\bmg{\eps}_i = \bm{F}_{obs} \bmg{\kappa}_i + \bmg{\zeta}_i$, where $\bm{F}_{obs}$ has full column rank and $m_{obs} < T$, and let the model-implied forms be $\bm{H}_{\eps\eps}(\bmg{\theta}) = \bmg{\Omega}_{\eps\eps}$, with $\bmg{\Omega}_{\eps\eps}$ unrestricted, and $\bm{H}_{x\eps}(\bmg{\theta}) = \bmg{\Sigma}_{x\kappa} \bm{F}_{obs}'$. Then $\bmg{\theta}^{0}$ is globally identified, that is, $\bmg{\theta}^{0}$ is the only $\bmg{\theta}$ with $\bm{H}_{zz}(\bmg{\theta}) = \bm{H}_{zz}(\bmg{\theta}^{0})$.
\end{propositionS}

The proof is given in Section \ref{proof_prop_exo}.

\bigskip

Let $\bm{M}_{F} = \bm{I}_T - \bm{F}_{obs}(\bm{F}_{obs}'\bm{F}_{obs})^{-1}\bm{F}_{obs}'$. The proof uses $\bmg{\Sigma}_{xx}^{0}$ only through $\bm{M}_{F} \bmg{\Sigma}_{xx}^{0} \neq \bm{0}$, which holds because $\bmg{\Sigma}_{xx}^{0}$ is positive definite and $\bm{M}_{F} \neq \bm{0}$ when $m_{obs} < T$. This condition states that $\bm{x}_i$ has a nonzero variance after the factors in $\bm{F}_{obs}$ are projected out, since $\Var(\bm{M}_{F} \bm{x}_i) = \bm{M}_{F} \bmg{\Sigma}_{xx}^{0} \bm{M}_{F}$ is zero if and only if $\bm{M}_{F} \bmg{\Sigma}_{xx}^{0}$ is zero. This is the identification condition of the FE estimator that applies $\bm{M}_{F}$ to the observations. For $\bm{F}_{obs} = \bmg{\iota}_T$, $\bm{M}_{F}$ is the within transformation matrix, and the condition is that $x_{it} - \bar{x}_i$ has a nonzero variance for some $t$, where $\bar{x}_i = T^{-1} \sum_{s=1}^{T} x_{is}$. When $m_{obs} = T$, $\bm{F}_{obs}$ is nonsingular, so that $\bmg{\Sigma}_{x\kappa} \bm{F}_{obs}'$ can be any $T \times T$ matrix, and $\Cov(\bm{x}_i, \bmg{\eps}_i)$ carries no information on $\beta$ (Section \ref{endo_serial}).

The information on $\beta$ is thus the same as that used by the FE estimator. To see this, let $\bm{F}_{obs} = \bmg{\iota}_T$, so that $\eps_{is} = \kappa_i + \zeta_{is}$. Under strict exogeneity, $x_{it}$ is uncorrelated with $\zeta_{is}$ for all $s$, and hence $\Cov(x_{it}, \eps_{is}) = \Cov(x_{it}, \kappa_i)$ takes the same value for all $s=1,...,T$. The $t$th row of (\ref{IDNX2}) imposes the same restriction on the residual. That is, it requires $\Cov(x_{it}, \eps_{is}(\beta))$ to take the same value for all $s=1,...,T$, but it leaves the common value free, since $\Cov(x_{it}, \kappa_i)$ is an unknown parameter. Now let $\beta = \beta^{0} + b$. Since $\eps_{is}(\beta^{0}+b) = \eps_{is} - b \, x_{is}$, we have
\begin{equation*}
\Cov\left( x_{it}, \eps_{is}(\beta^{0}+b) \right) = \Cov(x_{it}, \kappa_i) - b \, \Cov(x_{it}, x_{is}), \qquad s=1,...,T.
\end{equation*}
The value $\beta^{0}+b$ therefore satisfies the $t$th row of (\ref{IDNX2}) if and only if the right-hand side takes the same value for all $s$. This holds for $b = 0$. If, for some $b \neq 0$, this held for every $t$, the value $\beta^{0}+b$ would satisfy (\ref{IDNX2}) as well as $\beta^{0}$, and $\beta$ would not be identified. For $b \neq 0$, however, the right-hand side takes the same value for all $s$ if and only if $\Cov(x_{it}, x_{is})$ does. Hence, if $\Cov(x_{it}, x_{is})$ is not constant over $s=1,...,T$ for some $t$, the $t$th row of (\ref{IDNX2}) holds only for $b = 0$, so that $\beta^{0}$ is the only value of $\beta$ that satisfies (\ref{IDNX2}), and $\beta$ is identified. This condition holds because $\bmg{\Sigma}_{xx}^{0}$ is positive definite and hence not proportional to $\bmg{\iota}_T \bmg{\iota}_T'$. For example, if $x_{it} = a_i + e_{it}$ with $e_{it}$ independent over $t$ and of $a_i$, then $\Cov(x_{it}, x_{is}) = \Var(a_i)$ for $s \neq t$ and $\Var(a_i) + \Var(e_{it})$ for $s = t$, and $\beta$ is identified from the variation in $e_{it}$, as in the FE estimator. The same information appears in Example 1 of Section \ref{sec_IVGMM} as the moment conditions $E[ x_{it} \Delta \eps_{is}(\beta) ] = 0$ for all $s$ and $t$.

When some factors are estimated, the variance of $\bmg{\eps}_i$ can still be left unrestricted, provided that its covariance with $\bm{x}_i$ is specified with the factor structure. Let $\bmg{\eps}_i = \bm{F} \bmg{\eta}_i + \bmg{\zeta}_i$ with $\bm{F} = [ \bm{F}_{obs}, \bm{F}_{est}(\bmg{\phi}) ]$, and let $\bmg{\Sigma}_{x\eta} = \Cov(\bm{x}_i, \bmg{\eta}_i)$. We then specify the model-implied forms as $\bm{H}_{\eps\eps}(\bmg{\theta}) = \bmg{\Omega}_{\eps\eps}$, with $\bmg{\Omega}_{\eps\eps}$ unrestricted, and $\bm{H}_{x\eps}(\bmg{\theta}) = \bmg{\Sigma}_{x\eta} \bm{F}'$. The parameter $\beta$ is still determined by (\ref{IDNX2}), because $\bmg{\Sigma}_{x\eta}^{0} \bm{F}^{0\prime} - b \bmg{\Sigma}_{xx}^{0}$ is nonsingular for small $b \neq 0$, whereas $\bmg{\Sigma}_{x\eta} \bm{F}'$ has rank at most $m < T$. The estimated factors appear only in $\bm{H}_{x\eps}(\bmg{\theta})$, and they are identified only if $\bmg{\Sigma}_{x\eta}$ has full column rank, that is, if the covariances of $\bm{x}_i$ with the elements of $\bmg{\eta}_i$ are linearly independent. In particular, the loadings of each estimated factor must be correlated with $\bm{x}_i$. A factor whose loadings are uncorrelated with $\bm{x}_i$ does not appear in $\Cov(\bm{x}_i, \bmg{\eps}_i)$, and it need not be specified, because it is absorbed into $\bmg{\Omega}_{\eps\eps}$. The factor structure of $\Cov(\bm{x}_i, \bmg{\eps}_i)$, however, cannot be dropped, since an unrestricted $\Cov(\bm{x}_i, \bmg{\eps}_i)$ carries no information on $\beta$ (Section \ref{endo_serial}).

The specification of this subsection, which leaves $\Var(\bmg{\eps}_i) = \bmg{\Omega}_{\eps\eps}$ unrestricted and sets $\Cov(\bm{x}_i, \bmg{\eps}_i) = \bmg{\Sigma}_{x\eta} \bm{F}'$, uses the same information as the FE estimator, namely the strict exogeneity of $x_{it}$ and the factor structure of $\Cov(\bm{x}_i, \bmg{\eps}_i)$, and it is not more restrictive than the FE estimator. It corresponds to the minimum distance approach of \citet{Chamberlain_1982,Chamberlain_1984} and to the GLS estimator of \citet{Kiefer_1980} for fixed effects models with an arbitrary intertemporal covariance.

\subsubsection{Predetermined and endogenous regressors}
When $x_{it}$ is predetermined or endogenous, and in dynamic models, the FE estimator is inconsistent. The relevant comparison is then with GMM estimators such as the first-differenced GMM estimator of \citet{Arellano_Bond_1991}.

Both approaches use the fact that $x_{it}$ is uncorrelated with future errors, but they use different errors. The GMM estimator uses the zero covariances between $x_{it}$ and the future $\zeta_{is}$, $s > t$. These are lost when $\zeta_{it}$ is serially correlated, because $\zeta_{is}$ then contains past shocks $v_{i1},...,v_{it}$, which may be correlated with $x_{it}$. The GMM estimator therefore assumes that $\zeta_{it}$ is serially uncorrelated, or, if it follows an MA($q$) process with a known $q$, it uses only the instruments lagged by more than $q$ periods.

The CSA approach uses the zero covariances between $x_{it}$ and the future innovations $v_{is}$, $s > t$, where $\zeta_{it}$ is the moving average of $v_{it}$ in (\ref{eq_zeta}) (Section \ref{sec_IVGMM}). These remain valid when $\zeta_{it}$ is serially correlated. They enter through (\ref{IDNX2}), in which $\bm{H}_{x\eps} = \bmg{\Sigma}_{x\eta} \bm{F}' + \bmg{\Sigma}_{xv} \bmg{\Pi}'$. Since $\bmg{\Pi}$ appears in (\ref{IDNX2}), it must be identified, and $\Var(\bmg{\eps}_i)$ cannot be left unrestricted as in the strictly exogenous case. The matrix $\bmg{\Pi}$ is identified mainly from the covariance structure of $\bmg{\eps}_i$ in (\ref{IDNX1}), which the GMM estimator does not use. This is why the CSA approach can allow for serial correlation. The identification of $\bmg{\Pi}$ together with $\Var(\kappa_i)$, however, requires a restriction on $\bmg{\Pi}$.

There are several ways to impose such a restriction. Recall that, with the lower triangular $\bmg{\Pi}^*$ above, $\zeta_{it}$ has an arbitrary covariance matrix, but $\bmg{\Pi}^*$ cannot be identified together with $\Var(\kappa_i)$. When $\eps_{it} = \kappa_i + \zeta_{it}$, $\bm{H}_{\eps\eps}$ then has $T(T+1)/2+1$ parameters, which exceeds the number of its distinct elements by one, so that a single restriction on $\bmg{\Pi}^*$, for example $\psi_{T-1,1}=\psi_{T,2}$, suffices for the order condition. With more factors, as in (\ref{eq2}), $\Var \left( \bm{f}_{obs,t}'\bmg{\kappa}_i + \bm{f}_{est,t}'\bmg{\lambda}_i \right)$ contains more parameters, and more restrictions are needed. A simple way to impose them is to set the elements on each subdiagonal of $\bmg{\Pi}^*$ equal, $\psi_{21} = \cdots = \psi_{T,T-1}$, $\psi_{31} = \cdots = \psi_{T,T-2}$, ..., $\psi_{T-1,1}=\psi_{T,2}$, which gives $\bmg{\Pi}$ in (\ref{eqPi}) and the specification (\ref{eq_zeta}). It allows for serial correlation of any order up to $T-1$, but it requires the moving average coefficients to be the same in all periods. One could leave some subdiagonals unrestricted when only a few restrictions are needed, but we use (\ref{eq_zeta}) because it is simple and commonly used in the literature. 

One may ask whether this restriction can be avoided by removing the individual effects with the within transformation, as in the FE estimator. The restriction is still needed after the transformation. With $\bm{Q} = \bm{I}_T - T^{-1} \bmg{\iota}_T \bmg{\iota}_T'$, the transformed errors $\bm{Q} \bmg{\eps}_i = \bm{Q} \bmg{\zeta}_i$ do not contain $\kappa_i$, and their covariance matrix is $\bm{Q} \bmg{\Omega}_{\zeta\zeta} \bm{Q}$. Since $\bm{Q} \bmg{\iota}_T = \bm{0}$, this matrix has rank $T-1$ and only $T(T-1)/2$ distinct elements. Before the transformation, $\Var(\bmg{\eps}_i) = \Var(\kappa_i) \bmg{\iota}_T \bmg{\iota}_T' + \bmg{\Omega}_{\zeta\zeta}$ has $T(T+1)/2$ distinct elements, and the number of unknowns in $\Var(\kappa_i)$ and $\bmg{\Omega}_{\zeta\zeta}$, $T(T+1)/2+1$, exceeds it by one. After the transformation, $\bm{Q} \bmg{\Omega}_{\zeta\zeta} \bm{Q}$ has $T(T-1)/2$ distinct elements, and the number of unknowns in $\bmg{\Omega}_{\zeta\zeta}$, $T(T+1)/2$, exceeds it by $T$. The transformation thus removes one unknown, $\Var(\kappa_i)$, but it also removes $T$ second moments.

\subsubsection{Relation to AR and ARMA processes} \label{sec_serial_AR}
The idiosyncratic error $\zeta_{it}$ in (\ref{eq_zeta}) follows a moving average process whose order increases with $t$. This differs from the moving average processes used in time-series analysis, where a fixed lag order is typically used, and it is possible because $T$ is fixed. When the error process starts at $t=1$, an AR or ARMA process can be written as (\ref{eq_zeta}) with $\psi_j$ decaying exponentially, whereas (\ref{eq_zeta}) imposes no such restriction. For example, $\psi_j$ can change linearly. If the process starts before $t=1$, the pre-sample shocks also enter $\bmg{\zeta}_i$. For a stationary AR(1) process $\zeta_{it}=\rho\zeta_{i,t-1}+e_{it}$, they are absorbed into $v_{i1}=\zeta_{i1}$, whose variance may differ from those of $v_{i2},...,v_{iT}$ (Assumption \ref{assERR}(i)), and (\ref{eq_zeta}) holds with $\psi_j^{0}=\rho^j$ and $v_{it}=e_{it}$ for $t \ge 2$. For other processes, such as a stationary MA(1) process, (\ref{eq_zeta}) holds only approximately.

\subsection{On the covariances between the regressor and the error term} \label{endo_serial}
The covariance between the regressor and the idiosyncratic error is given the structure $\bmg{\Sigma}_{xv}\bmg{\Pi}'$ rather than left unrestricted for two reasons. An unrestricted covariance is not identified when individual effects are present, and even when this identification problem is avoided, $\Cov(\bm{x}_i,\bmg{\eps}_i)$ no longer carries information on $\beta$.

Let $x_{it}$ be endogenous, and let $\bmg{\zeta}_i=(\zeta_{i1},...,\zeta_{iT})'$ and $\bmg{\Sigma}_{x \zeta}=\Cov(\bm{x}_i,\bmg{\zeta}_i)$. In the absence of serial correlation, $\bmg{\Pi}=\bm{I}_T$ and $\bmg{\Sigma}_{x \zeta}=\bmg{\Sigma}_{xv}$ is lower triangular, that is, $x_{it}$ is uncorrelated with $\zeta_{is}=v_{is}$ for $s>t$. With serial correlation, $\bmg{\Sigma}_{x \zeta}=\bmg{\Sigma}_{xv}\bmg{\Pi}'$ is no longer lower triangular, and $x_{it}$ is correlated with $\zeta_{is}$ for all $s$ and $t$. One might therefore consider leaving $\bmg{\Sigma}_{x \zeta}$ unrestricted.

To see the problem in detail, let $T=4$ with MA(3) errors and $\bm{F}=\bmg{\iota}_T$, so that $m_{obs}=1$ and $m_{est}=0$. Under the MA structure, $\bmg{\Sigma}_{x \eps}$ is given by
\begin{eqnarray*}
\bmg{\Sigma }_{x\varepsilon } &=&\bmg{\Sigma }_{x\eta }\bm{F}^{\prime }+\bmg{\Sigma }_{xv}\bmg{\Pi }^{\prime }  \\
&=&\left[ 
\begin{array}{cc}
\sigma _{x_{1}\eta }+\sigma _{x_{1}v_{1}} & \sigma _{x_{1}\eta }+\psi_{1}\sigma _{x_{1}v_{1}}  \\ 
\sigma _{x_{2}\eta }+\sigma _{x_{2}v_{1}} & \sigma _{x_{2}\eta }+\sigma_{x_{2}v_{2}}+\psi_{1}\sigma _{x_{2}v_{1}} \\ 
\sigma _{x_{3}\eta }+\sigma _{x_{3}v_{1}} & \sigma _{x_{3}\eta }+\sigma_{x_{3}v_{2}}+\psi_{1}\sigma _{x_{3}v_{1}}  \\ 
\sigma _{x_{4}\eta }+\sigma _{x_{4}v_{1}} & \sigma _{x_{4}\eta }+\sigma_{x_{4}v_{2}}+\psi_{1}\sigma _{x_{4}v_{1}} 
\end{array}
\right. \\
&& \qquad \left. 
\begin{array}{cc}
\sigma _{x_{1}\eta } + \psi_{2}\sigma_{x_{1}v_{1}} & \sigma _{x_{1}\eta } + \psi_{3}\sigma _{x_{1}v_{1}} \\ 
 \sigma _{x_{2}\eta}+\psi_{1}\sigma _{x_{2}v_{2}}+\psi_{2}\sigma _{x_{2}v_{1}} & \sigma_{x_{2}\eta }+\psi_{2}\sigma _{x_{2}v_{2}}+\psi_{3}\sigma_{x_{2}v_{1}} \\ 
 \sigma _{x_{3}\eta }+\sigma_{x_{3}v_{3}}+\psi_{1}\sigma _{x_{3}v_{2}}+\psi_{2}\sigma_{x_{3}v_{1}} & \sigma _{x_{3}\eta }+\psi_{1}\sigma_{x_{3}v_{3}}+\psi_{2}\sigma _{x_{3}v_{2}}+\psi_{3}\sigma_{x_{3}v_{1}} \\ 
 \sigma _{x_{4}\eta }+\sigma_{x_{4}v_{3}}+\psi_{1}\sigma _{x_{4}v_{2}}+\psi_{2}\sigma_{x_{4}v_{1}} & \sigma _{x_{4}\eta }+\sigma _{x_{4}v_{4}}+\psi_{1}\sigma_{x_{4}v_{3}}+\psi_{2}\sigma _{x_{4}v_{2}}+\psi_{3}\sigma_{x_{4}v_{1}}
\end{array}
\right]. 
\end{eqnarray*}
Since $\psi_{1}$, $\psi_2$ and $\psi_3$ are identified from $\bmg{\Sigma}_{\eps \eps}$ rather than from $\bmg{\Sigma}_{x \eps}$, they can be treated as known here. The $t$th row then contains $t+1$ unknown parameters, $\sigma_{x_t \eta}, \sigma_{x_t v_1},...,\sigma_{x_t v_t}$, which do not appear in the other rows, and each row provides four moments. Hence the parameters in the first three rows are identified, and only the last row, which contains five parameters, is not. This is the identification problem of Section \ref{sec_H_xeps} (Proposition \ref{prop2}), and it is resolved by the reparametrization of Section \ref{sec_H_xeps}, or alternatively by the zero restrictions in Section \ref{sec_ZERO}.

By contrast, when $\bmg{\Sigma}_{x \zeta}$ is unrestricted, we have
\begin{eqnarray*}
\bmg{\Sigma }_{x\varepsilon } &=& \bmg{\Sigma }_{x\eta }\bm{F}^{\prime } + \bmg{\Sigma }_{x\zeta } \\
&=&\left[ 
\begin{array}{cccc}
\sigma _{x_{1}\eta }+\sigma _{x_{1}\zeta _{1}} & \sigma _{x_{1}\eta }+\sigma_{x_{1}\zeta _{2}} & \sigma _{x_{1}\eta }+\sigma _{x_{1}\zeta _{3}} & \sigma_{x_{1}\eta }+\sigma _{x_{1}\zeta _{4}} \\ 
\sigma _{x_{2}\eta }+\sigma _{x_{2}\zeta _{1}} & \sigma _{x_{2}\eta }+\sigma_{x_{2}\zeta _{2}} & \sigma _{x_{2}\eta }+\sigma _{x_{2}\zeta _{3}} & \sigma_{x_{2}\eta }+\sigma _{x_{2}\zeta _{4}} \\ 
\sigma _{x_{3}\eta }+\sigma _{x_{3}\zeta _{1}} & \sigma _{x_{3}\eta }+\sigma_{x_{3}\zeta _{2}} & \sigma _{x_{3}\eta }+\sigma _{x_{3}\zeta _{3}} & \sigma_{x_{3}\eta }+\sigma _{x_{3}\zeta _{4}} \\ 
\sigma _{x_{4}\eta }+\sigma _{x_{4}\zeta _{1}} & \sigma _{x_{4}\eta }+\sigma_{x_{4}\zeta _{2}} & \sigma _{x_{4}\eta }+\sigma _{x_{4}\zeta _{3}} & \sigma_{x_{4}\eta }+\sigma _{x_{4}\zeta _{4}}
\end{array}
\right]. 
\end{eqnarray*}
Each row now contains five unknown parameters, for example, $\sigma_{x_1 \eta}, \sigma_{x_1 \zeta_1},...,\sigma_{x_1 \zeta_4}$ in the first row, which do not appear in the other rows, but we have only four moments. Hence the parameters are not identified in any row.

One might then absorb the individual effects and leave the whole matrix $\bmg{\Sigma}_{x \eps} = \{ \sigma_{x_t \eps_s} \}$ unrestricted. This avoids the identification problem above, but $\Cov(\bm{x}_i,\bmg{\eps}_i)$ then carries no information on $\beta$. Indeed, since $\bm{y}_i=\bmg{\mu}+\beta\bm{x}_i+\bmg{\eps}_i$, the true values satisfy $\bmg{\Sigma}_{xy}^{0}=\beta^{0}\bmg{\Sigma}_{xx}^{0}+\bmg{\Sigma}_{x\eps}^{0}$. Now take any $b \neq 0$, and consider $\beta^{1}=\beta^{0}+b$ together with $\bmg{\Sigma}_{x\eps}^{1}=\bmg{\Sigma}_{x\eps}^{0}-b\bmg{\Sigma}_{xx}^{0}$. These values also reproduce $\bmg{\Sigma}_{xy}^{0}$, since
\begin{equation*}
\beta^{1}\bmg{\Sigma}_{xx}^{0}+\bmg{\Sigma}_{x\eps}^{1}=( \beta^{0}+b) \bmg{\Sigma}_{xx}^{0}+( \bmg{\Sigma}_{x\eps}^{0}-b\bmg{\Sigma}_{xx}^{0}) =\beta^{0}\bmg{\Sigma}_{xx}^{0}+\bmg{\Sigma}_{x\eps}^{0}=\bmg{\Sigma}_{xy}^{0}.
\end{equation*}
The change in $\beta$ is thus exactly offset by the change in $\bmg{\Sigma}_{x\eps}$. When $\bmg{\Sigma}_{x\eps}$ is unrestricted, $\bmg{\Sigma}_{x\eps}^{1}$ is an admissible value, and $\bmg{\Sigma}_{xy}$ cannot distinguish $\beta^{0}$ from $\beta^{1}$. The parameter $\beta$ is then determined only by the remaining restrictions on $\Var(\bm{y}_i)$. The same applies to the unrestricted $\bmg{\Sigma}_{x \zeta}$ above, since $\bmg{\Sigma}_{x\eta}\bm{F}'+\bmg{\Sigma}_{x \zeta}$ can be any $T \times T$ matrix.

Thus, some structure on $\bmg{\Sigma}_{x \eps}$ is required. Under the structure $\bmg{\Sigma}_{x \eps}=\bmg{\Sigma}_{x\eta}\bm{F}'+\bmg{\Sigma}_{xv}\bmg{\Pi}'$, $x_{it}$ is uncorrelated with the future $v_{is}$, $s > t$, and the shift $-b\bmg{\Sigma}_{xx}^{0}$ cannot in general be absorbed by a change in $\bmg{\Sigma}_{x\eps}$. These zero covariances are the source of the information on $\beta$ in $\Cov(\bm{x}_i,\bmg{\eps}_i)$, as shown in Section \ref{sec_IVGMM}.

\subsection{On Assumption \ref{assRK2}} \label{sec_REM_RK12}
Without Assumption \ref{assRK2}, $\bmg{\omega}_{x\eps}$ is not determined by $\bm{H}_{x \eps}^{\star}(\bmg{\varphi},\bmg{\omega}_{x\eps})$ even when $\bmg{\varphi}$ is known. Let $\bmg{\Pi}_{(T-m)}^{0} = \left[ \bmg{\pi}_1^{0},...,\bmg{\pi}_{T-m}^{0} \right]$ and suppose that Assumption \ref{assRK2} is violated, so that there exist $\bm{a}$ and $\bm{b} = ( b_1,...,b_{T-m} )'$, not both zero, such that $\bm{F}^{0} \bm{a} + \bmg{\Pi}_{(T-m)}^{0}\bm{b}=\bm{0}$. Note that $\bm{a} \neq \bm{0}$, because the columns of $\bmg{\Pi}_{(T-m)}^{0}$ are linearly independent. Consider the covariances between $x_{i,T-m}$ and $\bmg{\eps}_i$, which form the $(T-m)$th row of $\bm{H}_{x \eps}^{\star}$. We write the transpose of this row as $\bm{h}_{x_{T-m} \eps}(\bmg{\varphi},\bmg{\sigma}_{x_{T-m} \eps})$. Here $\bmg{\sigma}_{x_{T-m} \eps} = ( \bmg{\sigma}_{x_{T-m} \eta}', \bmg{\sigma}_{x_{T-m}v}' )'$ collects the covariances of $x_{i,T-m}$ with the individual effects $\bmg{\eta}_i$ and with the innovations $v_{i1},...,v_{i,T-m}$, so that $\bmg{\sigma}_{x_{T-m}v} = ( \sigma_{x_{T-m}v_1},...,\sigma_{x_{T-m}v_{T-m}} )'$. At $\bmg{\varphi} = \bmg{\varphi}^{0}$, we have
\begin{eqnarray*}
\bm{h}_{x_{T-m} \eps}(\bmg{\varphi}^{0},\bmg{\sigma}_{x_{T-m} \eps}) &=& \bm{F}^{0} \bmg{\sigma}_{x_{T-m} \eta} + \bmg{\Pi}_{(T-m)}^{0} \bmg{\sigma}_{x_{T-m}v}  \\
&=& \bm{F}^{0} \bmg{\sigma}_{x_{T-m} \eta} + \bmg{\Pi}_{(T-m)}^{0} \bmg{\sigma}_{x_{T-m}v} + \left( \bm{F}^{0} \bm{a} + \bmg{\Pi}_{(T-m)}^{0}\bm{b} \right) \\
&=& \bm{F}^{0} (\bmg{\sigma}_{x_{T-m} \eta}+\bm{a}) + \bmg{\Pi}_{(T-m)}^{0} (\bmg{\sigma}_{x_{T-m}v} + \bm{b}) = \bm{h}_{x_{T-m} \eps}(\bmg{\varphi}^{0},\bmg{\sigma}_{x_{T-m} \eps}^*),
\end{eqnarray*}
where $\bmg{\sigma}_{x_{T-m} \eps}^* = ( (\bmg{\sigma}_{x_{T-m} \eta}+\bm{a})', (\bmg{\sigma}_{x_{T-m}v} + \bm{b})' )' \neq \bmg{\sigma}_{x_{T-m} \eps}$. Thus, without Assumption \ref{assRK2}, $\bmg{\sigma}_{x_{T-m} \eps}$ is not determined by $\bm{H}_{x \eps}^{\star}$ even when $\bmg{\varphi}^{0}$ is known, and we have an observationally equivalent model. The $(T-m)$th row is the one in which the violation always matters. A row with $t < T-m$ contains only $\bm{F}$ and $\bmg{\pi}_1,...,\bmg{\pi}_t$, and it is affected only if $b_{t+1} = \cdots = b_{T-m} = 0$. The last $m$ rows are reparametrized and do not contain $\bmg{\Pi}$.

\subsection{On Assumption \ref{assIDN-X}} \label{sec_assIDN-X}
\subsubsection{Necessity of the assumption} \label{sec_assIDN-X_nec}
We first show that Assumption \ref{assIDN-X} is necessary for local identification of $\bmg{\theta}^{0}$. Suppose that the assumption fails. Then every neighborhood of $( \beta^{0}, \bmg{\varphi}^{0\prime}, \bmg{\sigma}_{\eps\eps}^{0\prime}, \bmg{\omega}_{x\eps}^{0\prime} )'$ contains a point $( \beta^{1}, \bmg{\varphi}^{1\prime}, \bmg{\sigma}_{\eps\eps}^{1\prime}, \bmg{\omega}_{x\eps}^{1\prime} )'$ with $\beta^{1} \neq \beta^{0}$ that satisfies (\ref{IDNX1}) and (\ref{IDNX2}). Let $\bmg{\theta}^{1} = ( \beta^{1}, \bmg{\varphi}^{1\prime}, \bmg{\sigma}_{\eps\eps}^{1\prime}, \bmg{\omega}_{x\eps}^{1\prime}, \bmg{\sigma}_{xx}^{0\prime} )'$, which sets $\bmg{\Sigma}_{xx}$ to its true value. Then (i)--(iii) of Lemma \ref{lemI_mom} hold at $\bmg{\theta}^{1}$. Condition (i) holds by construction, (ii) is (\ref{IDNX2}) and (iii) is (\ref{IDNX1}). Hence the lemma gives $\bm{H}_{zz}(\bmg{\theta}^{1}) = \bmg{\Sigma}_{zz}^{0}$. Since $\beta^{1} \neq \beta^{0}$, $\bmg{\theta}^{1}$ differs from $\bmg{\theta}^{0}$, and such points can be found arbitrarily close to $\bmg{\theta}^{0}$. Thus $\bmg{\theta}^{0}$ is not locally identified.

Note that the assumption rules out only solutions with $\beta \neq \beta^{0}$. It does not require the other parameters to be determined by (\ref{IDNX1}) and (\ref{IDNX2}), and their identification is ensured by Assumptions \ref{assJAC} and \ref{assRK2}.

\subsubsection{An explicit rank condition with observed factors} \label{sec_assIDN-X_obs}
Assumption \ref{assIDN-X} can be replaced by an explicit rank condition when the idiosyncratic errors are serially uncorrelated and all factors are observed, that is, when $\bmg{\eps}_i = \bm{F}_{obs} \bmg{\kappa}_i + \bm{v}_i$. Then we have $\bm{F} = \bm{F}_{obs}$ and $\bmg{\pi}_t = \bm{i}_t$, so that the matrix $\bmg{\Gamma}_{x \eps}(\bmg{\varphi})$ of Lemma \ref{lem2} contains no unknown parameter, and we write it as $\bmg{\Gamma}_{x \eps}$. By (\ref{R_x_eps}), (\ref{IDNX2}) is $\bm{H}_{x\eps}^{\star}(\bmg{\omega}_{x\eps}) = \bmg{\Sigma}_{xy}^{0} - \beta \bmg{\Sigma}_{xx}^{0}$, where $\bm{H}_{x\eps}^{\star}$ does not depend on $\bmg{\varphi}$ here. Transposing both sides, taking $\VEC$ and using Lemma \ref{lem2}(a) and the symmetry of $\bmg{\Sigma}_{xx}^{0}$, we have
\begin{equation*}
\bmg{\Gamma}_{x \eps} \bmg{\omega}_{x\eps} = \VEC [ \bmg{\Sigma}_{xy}^{0\prime} ] - \beta \VEC [ \bmg{\Sigma}_{xx}^{0} ].
\end{equation*}
Moving the term in $\beta$ to the left-hand side gives
\begin{eqnarray}
\bm{G}_{x\eps} \left( \begin{array}{c} \beta \\ \bmg{\omega}_{x\eps} \end{array} \right) = \VEC \left[ \bmg{\Sigma}_{xy}^{0\prime} \right], \qquad \bm{G}_{x\eps} = \left[ \VEC \left[ \bmg{\Sigma}_{xx}^{0} \right], \ \bmg{\Gamma}_{x \eps} \right], \label{K_obs}
\end{eqnarray}
which is a system of $T^2$ linear equations in the $1+\dim(\bmg{\omega}_{x\eps})$ unknowns $\beta$ and $\bmg{\omega}_{x\eps}$ with known coefficients. The matrix $\bm{G}_{x\eps}$ is the Jacobian matrix of (\ref{IDNX2}) with respect to $(\beta, \bmg{\omega}_{x\eps}')'$. In this case, (\ref{IDNX2}) is linear in $(\beta, \bmg{\omega}_{x\eps}')'$ with known coefficients, so that its solutions can be characterized directly.

\begin{propositionS} \label{prop_obs}
Let $\bmg{\eps}_i = \bm{F}_{obs} \bmg{\kappa}_i + \bm{v}_i$, so that $\bmg{\theta} = ( \beta, \bmg{\sigma}_{\eps\eps}', \bmg{\omega}_{x\eps}', \bmg{\sigma}_{xx}' )'$ contains no $\bmg{\varphi}$, and suppose that $\bm{G}_{x\eps}$ in (\ref{K_obs}) has full column rank. Then, the following results hold.
\begin{itemize}
\item[(a)] $(\beta^{0}, \bmg{\omega}_{x\eps}^{0\prime})'$ is the only solution of (\ref{K_obs}).
\item[(b)] Assumption \ref{assIDN-X} holds with $\mathcal{N}$ equal to the whole parameter space, and Assumption \ref{assRK2} holds.
\item[(c)] If, in addition, $\left[ \bm{F}_{obs}, \bm{i}_t \right]$ has full column rank for $t=1,...,T$, then $\bmg{\theta}^{0}$ is the only $\bmg{\theta}$ with $\bm{H}_{zz}(\bmg{\theta}) = \bm{H}_{zz}(\bmg{\theta}^{0})$, that is, $\bmg{\theta}^{0}$ is globally identified.
\end{itemize}
\end{propositionS}

The proof is given in Section \ref{proof_prop_obs}.

\bigskip

The full column rank of $\bm{G}_{x\eps}$ assumed in Proposition \ref{prop_obs} has a simple interpretation. Since $\bmg{\Gamma}_{x \eps}$ is block diagonal and its last $m$ blocks are $\bm{I}_T$, $\bm{G}_{x\eps}$ has full column rank if and only if $\bmg{\Gamma}_{x \eps}$ has full column rank and, for some $t \le T-m-1$, the $t$th block of $\VEC [ \bmg{\Sigma}_{xx}^{0} ]$, which is the covariance vector $\Cov(\bm{x}_i, x_{it})$, cannot be written as $\left[ \bm{F}_{obs}, \bm{i}_1, ..., \bm{i}_t \right] \bm{c}$ for any $\bm{c}$.

The condition can also be stated in terms of the changes in the residual forms in Section \ref{sec_main}. Since $\bmg{\varphi}$ is absent here, transposing (\ref{resid_shift_cov}) and taking $\VEC$ as above gives $\bmg{\Gamma}_{x \eps} ( \bmg{\omega}_{x\eps}^{1} - \bmg{\omega}_{x\eps}^{0} ) = - b \VEC [ \bmg{\Sigma}_{xx}^{0} ]$. For a given $b \neq 0$, we ask whether some value $\bmg{\omega}_{x\eps}^{1}$ of $\bmg{\omega}_{x\eps}$ satisfies this equation, that is, whether a change in $\bmg{\omega}_{x\eps}$ can absorb the change in the residual form caused by moving $\beta$ from $\beta^{0}$ to $\beta^{0}+b$. Since the equation is linear in $\bmg{\omega}_{x\eps}^{1}$, such a value exists if and only if $\VEC [ \bmg{\Sigma}_{xx}^{0} ]$ lies in the column space of $\bmg{\Gamma}_{x \eps}$. Given the full column rank of $\bmg{\Gamma}_{x \eps}$, the full column rank of $\bm{G}_{x\eps}$ therefore means that no change in $\bmg{\omega}_{x\eps}$ can absorb the change that moving $\beta$ causes in the covariances of the residual with the regressor. The full column rank of $\bm{G}_{x\eps}$ is sufficient but not necessary for Assumption \ref{assIDN-X}. It uses only (\ref{IDNX2}), whereas (\ref{IDNX1}) also requires $\Var(\bmg{\eps}_i(\beta))$ to have the structure of $\bm{H}_{\eps\eps}$.

When $\bm{F}_{obs} = \bmg{\iota}_T$, so that $\eps_{it} = \kappa_i + v_{it}$, we have $m = 1$, and $\bmg{\Gamma}_{x \eps}$ has full column rank. A vector can then be written as $\left[ \bmg{\iota}_T, \bm{i}_1, ..., \bm{i}_t \right] \bm{c}$ if and only if its last $T-t$ elements are equal. The full column rank of $\bm{G}_{x\eps}$ is therefore equivalent to condition (c) in Section \ref{sec_main}, that is, for some $t$, $\Cov(x_{it}, x_{is})$ does not take the same value for all $s > t$. This is the relevance condition of the first-differenced GMM estimator with $x_{it}$ as an instrument for $\Delta \eps_{is}$ (Example 1 in Section \ref{sec_IVGMM}). Section \ref{sec_assIDN-X_add} shows that, in this case, Assumption \ref{assIDN-X} holds if and only if at least one of conditions (a)--(c) holds. Conditions (a) and (b) come from (\ref{IDNX1}), so that Assumption \ref{assIDN-X} can hold even when $\bm{G}_{x\eps}$ does not have full column rank.

\subsubsection{Necessary and sufficient conditions with additive effects} \label{sec_assIDN-X_add}
This section shows that Assumption \ref{assIDN-X} holds if and only if at least one of conditions (a)--(c) in Section \ref{sec_main} holds. Let $\eps_{it} = \kappa_i + v_{it}$ with serially uncorrelated $v_{it}$, which is the case $\bm{F}_{obs} = \bmg{\iota}_T$ of Section \ref{sec_assIDN-X_obs}. Then $\bmg{\varphi}$ is absent, and the model-implied forms impose only equality restrictions. In $\bm{H}_{\eps\eps}(\bmg{\sigma}_{\eps\eps}) = \sigma_{\kappa\kappa} \bmg{\iota}_T \bmg{\iota}_T' + \bmg{\Sigma}_{vv}$, where $\bmg{\Sigma}_{vv}$ is diagonal, the off-diagonal elements are all equal to $\sigma_{\kappa\kappa}$. In $\bm{H}_{x\eps}^{\star}(\bmg{\omega}_{x\eps})$, which imposes that $x_{it}$ is uncorrelated with $v_{is}$ for $s > t$, the elements of the $t$th row with $s > t$ are all equal to a common value, which is $\Cov(x_{it}, \kappa_i)$ at the true value. All the other elements, namely the diagonal elements of $\bm{H}_{\eps\eps}$ and the elements of $\bm{H}_{x\eps}^{\star}$ with $s \le t$, are free. The left-hand sides of (\ref{resid_shift_var}) and (\ref{resid_shift_cov}) are subject to the same restrictions and are otherwise free, so that each equation has a solution near the true value if and only if its right-hand side satisfies them. For $b \neq 0$, dividing the right-hand sides by $-b$, we find that (\ref{resid_shift_var}) has a solution if and only if
\begin{equation*}
\Cov(x_{it}, \eps_{is}) + \Cov(x_{is}, \eps_{it}) - b \, \Cov(x_{it}, x_{is})
\end{equation*}
takes the same value for all $t \neq s$, and that (\ref{resid_shift_cov}) has a solution if and only if, for each $t$, $\Cov(x_{it}, x_{is})$ takes the same value for all $s > t$, that is, $\Cov(x_{it}, \Delta x_{is}) = 0$ for all $s \ge t+2$. If the displayed expression takes the same value for all $t \neq s$, moving $\beta$ shifts all the off-diagonal elements of $\Var(\bmg{\eps}_i(\beta))$ by the same amount, and the shift is absorbed by a change in $\sigma_{\kappa\kappa}$. Similarly, if $\Cov(x_{it}, x_{is})$ takes the same value for all $s > t$, moving $\beta$ shifts $\Cov(x_{it}, \eps_{is}(\beta))$ by the same amount for all $s > t$, and the shift is absorbed by a change in $\Cov(x_{it}, \kappa_i)$.

If (a) holds, the displayed expression does not take the same value for all $t \neq s$ when $b$ is sufficiently close to zero. If (a) does not hold but (b) does, it does not take the same value for any $b \neq 0$. Thus, if (a) or (b) holds, (\ref{resid_shift_var}) has no solution near the true value for any $b \neq 0$ sufficiently close to zero. If (c) holds, (\ref{resid_shift_cov}) has no solution for any $b \neq 0$. In either case, Assumption \ref{assIDN-X} holds. If none of them holds, both equations have solutions for every small $b$. Since they have no parameter in common, the changes in the residual forms can then be absorbed at the same time, and Assumption \ref{assIDN-X} fails. Assumption \ref{assIDN-X} therefore holds if and only if at least one of (a)--(c) holds. Since Assumptions \ref{assJAC} and \ref{assRK2} hold in this setting, Theorem \ref{thm1} and the necessity of Assumption \ref{assIDN-X} shown in Section \ref{sec_assIDN-X_nec} imply that the same condition is necessary and sufficient for the local identification of $\bmg{\theta}^{0}$. Condition (c) is the full column rank of $\bm{G}_{x\eps}$ in this setting (Section \ref{sec_assIDN-X_obs}). Since $\left[ \bmg{\iota}_T, \bm{i}_t \right]$ also has full column rank for $t=1,...,T$, Proposition \ref{prop_obs} shows that $\bmg{\theta}^{0}$ is even globally identified if (c) holds.

For example, let $x_{it} = 2\kappa_i + v_{it} + u_{it}$, where $\kappa_i$, $v_{it}$ and $u_{it}$ are mutually uncorrelated with unit variances and $u_{it}$ is serially uncorrelated. Then $\Cov(\bm{x}_i, \bmg{\eps}_i) = 2\bmg{\iota}_T\bmg{\iota}_T' + \bm{I}_T$ and $\bmg{\Sigma}_{xx}^{0} = 4\bmg{\iota}_T\bmg{\iota}_T' + 2\bm{I}_T$, so that none of (a)--(c) holds. Indeed, $\bmg{\eps}_i = \bm{x}_i/2 + \bm{e}_i$ with $\bm{e}_i = (\bm{v}_i - \bm{u}_i)/2$ uncorrelated with $\bm{x}_i$, and the second moments determine only $\beta^{0}+1/2$. If instead $x_{it} = \kappa_i + v_{i,t-1} + u_{it}$, where $v_{i0}$ and $u_{i1},...,u_{iT}$ are uncorrelated with each other and with $\kappa_i$ and $\bm{v}_i$, then, for $T \ge 3$, (a) holds but (b) and (c) do not. The residual $\eps_{it}(\beta^{0}+b)$ contains $-b \, v_{i,t-1}$, so that its covariance with the residual of the previous period differs from its covariance with the residual two periods earlier. Hence $\beta^{0}$ is identified although the relevance condition (c) fails.

Conditions (a) and (c) concern the terms proportional to $b$ in (\ref{resid_shift_var}) and (\ref{resid_shift_cov}), and (b) concerns the term in $b^{2}$ in (\ref{resid_shift_var}). If (b) is the only condition that holds, Assumption \ref{assIDN-X} holds, but condition (ii) of Assumption \ref{assCSA} in Section \ref{sec5} fails. For example, let $x_{it} = \sum_{r=1}^{t} u_{ir}$ be a random walk, where $u_{ir}$ has unit variance, is uncorrelated with $\kappa_i$, with $u_{iq}$ for $q \neq r$ and with $v_{is}$ for $s \neq r$, and $\Cov(u_{ir}, v_{ir}) = c$. Then $\Cov(x_{it}, x_{is}) = \min(t,s)$ and $\Cov(x_{it}, \eps_{is}) + \Cov(x_{is}, \eps_{it}) = c$ for all $t \neq s$, so that, for $T \ge 3$, (b) holds but (a) and (c) do not. For $r < t$, the $(r,t)$ element of $\Var(\bmg{\eps}_i(\beta^{0}+b))$ is $\sigma_{\kappa\kappa} - b c + b^{2} r$. The term $-bc$, which is proportional to $b$, is the same for all $r < t$ and is absorbed by a change in $\sigma_{\kappa\kappa}$. Only the term $b^{2} r$, which is of second order in $b$, determines $\beta$. In particular, the $(1,3)$ and $(2,3)$ elements differ by $b^{2}$, which plays the role of $h(b) = b^{2}$ in Remark \ref{rem_CSA} in Section \ref{sec_assCSA}.

\subsection{On Assumption \ref{assIDN-YXW}}  \label{sec_assIDN-YXW}
\subsubsection{Necessity of the assumption} \label{sec_assIDN-YXW_nec}
Like Assumption \ref{assIDN-X}, Assumption \ref{assIDN-YXW} is necessary for local identification of $\bmg{\theta}^{0}$. Suppose that the assumption fails. Then every neighborhood of $( \bmg{\delta}^{0\prime}, \bmg{\varphi}^{0\prime}, \bmg{\sigma}_{\eps\eps}^{0\prime}, \bmg{\sigma}_{z_2\eps}^{0\prime} )'$ contains a point $( \bmg{\delta}^{1\prime}, \bmg{\varphi}^{1\prime}, \bmg{\sigma}_{\eps\eps}^{1\prime}, \bmg{\sigma}_{z_2\eps}^{1\prime} )'$ with $\bmg{\delta}^{1} \neq \bmg{\delta}^{0}$ that satisfies (\ref{IDNYXW1}) and (\ref{IDNYXW2}). Let $\bmg{\theta}^{1} = ( \bmg{\delta}^{1\prime}, \bmg{\varphi}^{1\prime}, \bmg{\sigma}_{\eps\eps}^{1\prime}, \bmg{\sigma}_{z_2\eps}^{1\prime}, \bmg{\sigma}_{z_2z_2}^{0\prime} )'$, which sets $\bmg{\Sigma}_{z_2z_2}$ to its true value. By the equivalence established in Section \ref{sec4}, $\bm{H}_{zz}(\bmg{\theta}) = \bmg{\Sigma}_{zz}^{0}$ holds if and only if $\bmg{\Sigma}_{z_2z_2} = \bmg{\Sigma}_{z_2z_2}^{0}$ and (\ref{IDNYXW1}) and (\ref{IDNYXW2}) hold, so that $\bm{H}_{zz}(\bmg{\theta}^{1}) = \bmg{\Sigma}_{zz}^{0}$. Since $\bmg{\delta}^{1} \neq \bmg{\delta}^{0}$, $\bmg{\theta}^{1}$ differs from $\bmg{\theta}^{0}$, and such points can be found arbitrarily close to $\bmg{\theta}^{0}$. Thus $\bmg{\theta}^{0}$ is not locally identified. As in Section \ref{sec_assIDN-X_nec}, the assumption rules out only solutions with $\bmg{\delta} \neq \bmg{\delta}^{0}$, and the identification of the other parameters is ensured by Assumptions \ref{assJAC} and \ref{assRK2}.

\subsubsection{An explicit rank condition with observed factors} \label{sec_assIDN-YXW_obs}
As in Section \ref{sec_assIDN-X_obs}, Assumption \ref{assIDN-YXW} can be replaced by an explicit rank condition when the idiosyncratic errors are serially uncorrelated and all factors are observed, that is, when $\bmg{\eps}_i = \bm{F}_{obs} \bmg{\kappa}_i + \bm{v}_i$. Then the matrix $\bm{C}_{z_2 \eps}(\bmg{\varphi})$ of Lemma \ref{lem3} contains no unknown parameter, and we write it as $\bm{C}_{z_2 \eps}$. As shown in Section \ref{sec4}, the right-hand side of (\ref{IDNYXW2}) is $\Cov(\bm{z}_{2i}, \bmg{\eps}_i(\bmg{\delta}))$, and (\ref{IDNYXW2}) states that
\begin{equation*}
\bm{H}_{z_2 \eps}(\bmg{\sigma}_{z_2\eps}) = \bmg{\Sigma}_{z_2 y}^{0} - \sum_{k=1}^{3} \delta_k \bmg{\Sigma}_{z_2 \mathcal{X}_k}^{0},
\end{equation*}
where $\mathcal{X}_{k,i}$ is the $k$th column of $\mathcal{X}_i = ( \bm{y}_{i,-1}, \bm{x}_i, w_i \bmg{\iota}_T )$, and $\bm{H}_{z_2 \eps}$ does not depend on $\bmg{\varphi}$ here. Lemma \ref{lem3}(a) expresses the transpose of $\bm{H}_{z_2 \eps}$ in vectorized form, $\VEC [ \bm{H}_{z_2 \eps}'(\bmg{\sigma}_{z_2\eps}) ] = \bm{C}_{z_2 \eps} \bmg{\sigma}_{z_2\eps}$. We therefore transpose both sides and take $\VEC$, which gives
\begin{equation*}
\bm{C}_{z_2 \eps} \bmg{\sigma}_{z_2\eps} = \VEC \left[ \bmg{\Sigma}_{z_2 y}^{0\prime} \right] - \sum_{k=1}^{3} \delta_k \VEC \left[ \bmg{\Sigma}_{z_2 \mathcal{X}_k}^{0\prime} \right].
\end{equation*}
Moving the terms in $\bmg{\delta}$ to the left-hand side gives
\begin{eqnarray*}
\bm{G}_{z_2 \eps} \left( \begin{array}{c} \bmg{\delta} \\ \bmg{\sigma}_{z_2\eps} \end{array} \right) = \VEC \left[ \bmg{\Sigma}_{z_2 y}^{0\prime} \right], \qquad \bm{G}_{z_2 \eps} = \left[ \VEC \left[ \bmg{\Sigma}_{z_2 \mathcal{X}_1}^{0\prime} \right], \ \VEC \left[ \bmg{\Sigma}_{z_2 \mathcal{X}_2}^{0\prime} \right], \ \VEC \left[ \bmg{\Sigma}_{z_2 \mathcal{X}_3}^{0\prime} \right], \ \bm{C}_{z_2 \eps} \right],
\end{eqnarray*}
which is a system of $p_2 T$ linear equations in the $3+\dim(\bmg{\sigma}_{z_2\eps})$ unknowns $\bmg{\delta}$ and $\bmg{\sigma}_{z_2\eps}$ with known coefficients. The matrix $\bm{G}_{z_2 \eps}$ is the Jacobian matrix of (\ref{IDNYXW2}) with respect to $( \bmg{\delta}', \bmg{\sigma}_{z_2\eps}' )'$.

Proposition \ref{prop_obs} carries over with the same proof, with $\beta$, $\bmg{\omega}_{x\eps}$, $\bm{G}_{x\eps}$ and $\bmg{\Gamma}_{x \eps}$ replaced by $\bmg{\delta}$, $\bmg{\sigma}_{z_2\eps}$, $\bm{G}_{z_2 \eps}$ and $\bm{C}_{z_2 \eps}$. That is, if $\bm{G}_{z_2 \eps}$ has full column rank, then (a) $( \bmg{\delta}^{0\prime}, \bmg{\sigma}_{z_2\eps}^{0\prime} )'$ is the only solution of the system above, (b) Assumption \ref{assIDN-YXW} holds with $\mathcal{N}$ equal to the whole parameter space, and Assumption \ref{assRK2} holds, and (c) if, in addition, $\left[ \bm{F}_{obs}, \bm{i}_t \right]$ has full column rank for $t=1,...,T$, $\bmg{\theta}^{0}$ is globally identified.

The full column rank of $\bm{G}_{z_2 \eps}$ has the same interpretation as in Section \ref{sec_assIDN-X_obs}. Let $\bmg{\delta} = \bmg{\delta}^{0} + \bm{b}$ with $\bm{b} = (b_1, b_2, b_3)'$. Then we have
\begin{equation*}
\Cov\left( \bm{z}_{2i}, \bmg{\eps}_i(\bmg{\delta}^{0} + \bm{b}) \right) = \Cov( \bm{z}_{2i}, \bmg{\eps}_i ) - \sum_{k=1}^{3} b_k \bmg{\Sigma}_{z_2 \mathcal{X}_k}^{0}.
\end{equation*}
The change $\bm{b}$ is not detected by (\ref{IDNYXW2}) if the second term can be absorbed by a change in $\bmg{\sigma}_{z_2\eps}$, that is, if $\sum_{k} b_k \VEC [ \bmg{\Sigma}_{z_2 \mathcal{X}_k}^{0\prime} ]$ lies in the column space of $\bm{C}_{z_2 \eps}$. Hence $\bmg{\delta}$ is determined by (\ref{IDNYXW2}) if no nonzero combination of the first three columns of $\bm{G}_{z_2 \eps}$ lies in the column space of $\bm{C}_{z_2 \eps}$, which, together with the full column rank of $\bm{C}_{z_2 \eps}$, is the full column rank of $\bm{G}_{z_2 \eps}$. For example, let $\bm{F}_{obs} = \bmg{\iota}_T$, so that $\eps_{is} = \kappa_i + v_{is}$. For $\alpha$, consider the row of $y_{i0}$ with $b_2 = b_3 = 0$. Since $y_{i0}$ is uncorrelated with $v_{i1},...,v_{iT}$, (\ref{IDNYXW2}) requires $\Cov(y_{i0}, \eps_{is}(\bmg{\delta}))$ to be the same for $s=1,...,T$, and we have
\begin{equation*}
\Cov\left( y_{i0}, \eps_{is}(\bmg{\delta}^{0} + \bm{b}) \right) = \Cov(y_{i0}, \kappa_i) - b_1 \, \Cov(y_{i0}, y_{i,s-1}), \qquad s=1,...,T.
\end{equation*}
Hence $\alpha$ is determined if $\Cov(y_{i0}, y_{i,s-1})$ varies with $s$, which is the relevance condition of $y_{i0}$ as an instrument for $\Delta \eps_{is}$ in the moment conditions of \citet{Arellano_Bond_1991}. For $\gamma$, since $\mathcal{X}_{3,i} = w_i \bmg{\iota}_T$, the term for $\gamma$ is $b_3 \, \Cov(\bm{z}_{2i}, w_i) \bmg{\iota}_T'$. This has the same form as the covariance between $\bm{z}_{2i}$ and the individual effect in $\bm{H}_{z_2 \eps}$, $\Cov(\bm{z}_{2i}, \kappa_i) \bmg{\iota}_T'$, so that a change in $\gamma$ is absorbed by a change in $\Cov(\bm{z}_{2i}, \kappa_i)$, and $\bm{G}_{z_2 \eps}$ does not have full column rank. This is the case excluded by Assumption \ref{assW}(ii), which is discussed in Section \ref{sec_REM_W}.

The full column rank of $\bm{G}_{z_2 \eps}$ is sufficient but not necessary for Assumption \ref{assIDN-YXW}. It uses only (\ref{IDNYXW2}), in which $y_{i0}$ is the only lagged dependent variable. The later observations $y_{i1},...,y_{i,T-2}$ are not in $\bm{z}_{2i}$, and the moment conditions that use them as instruments follow from (\ref{IDNYXW1}) and (\ref{IDNYXW2}) together, as illustrated in Section \ref{sec_IVGMM}.

\subsection{On Assumption \ref{assW}(ii)} \label{sec_REM_W}
Without Assumption \ref{assW}(ii), $\bmg{\gamma}$, $\bmg{\Sigma}_{\eta\eta}$ and $\bmg{\Sigma}_{w \eta}$ are not identified. To see this, consider the model with a single time-varying regressor and $K_w$ time-invariant regressors,
\begin{eqnarray*}
\bm{y}_i = \bmg{\mu}^{0} + \beta^{0} \bm{x}_i + \bmg{\iota}_T \bm{w}_i' \bmg{\gamma}^{0}  + \bm{F}^{0} \bmg{\eta}_i + \bmg{\Pi}^{0} \bm{v}_i.
\end{eqnarray*}
Suppose that Assumption \ref{assW}(ii) is violated, so that there exists $\bm{b}$ such that $\bm{F}^{0}\bm{b} = \bmg{\iota}_T$. Then, for any $K_w \times 1$ vector $\bm{d}$, the component $\bm{p}_i = \bmg{\iota}_T \bm{w}_i' \bmg{\gamma}^{0} + \bm{F}^{0} \bmg{\eta}_i$ of $\bm{y}_i$ can be written as
\begin{eqnarray*}
\bm{p}_i = \bmg{\iota}_T \bm{w}_i' \bmg{\gamma}^{0} + \bm{F}^{0} \bmg{\eta}_i + \left( \bmg{\iota}_T - \bm{F}^{0}\bm{b} \right) \bm{w}_i' \bm{d} = \bmg{\iota}_T \bm{w}_i' \bmg{\gamma}^{*} + \bm{F}^{0} \bmg{\nu}_i,
\end{eqnarray*}
where $\bmg{\gamma}^{*} = \bmg{\gamma}^{0} + \bm{d}$ and $\bmg{\nu}_i = \bmg{\eta}_i - \bm{b} \bm{w}_i' \bm{d}$. The two representations describe the same random vector $\bm{y}_i$. In the second representation, $\bmg{\gamma}^{0}$ is replaced by $\bmg{\gamma}^{*}$ and the individual effect $\bmg{\eta}_i$ by $\bmg{\nu}_i$. The covariances that involve the individual effect change accordingly. In place of $\bmg{\Sigma}_{\eta\eta}^{0}$, $\bmg{\Sigma}_{w\eta}^{0}$ and $\bmg{\Sigma}_{x\eta}^{0}$, they are
\begin{eqnarray*}
\bmg{\Sigma}_{\nu\nu} = \Var(\bmg{\nu}_i) &=& \bmg{\Sigma}_{\eta\eta}^{0} - \bm{b} \bm{d}' \bmg{\Sigma}_{w\eta}^{0} - \bmg{\Sigma}_{w\eta}^{0\prime} \bm{d} \bm{b}' + \left( \bm{d}' \bmg{\Sigma}_{ww}^{0} \bm{d} \right) \bm{b} \bm{b}', \\
\bmg{\Sigma}_{w\nu} = \Cov(\bm{w}_i, \bmg{\nu}_i) &=& \bmg{\Sigma}_{w\eta}^{0} - \bmg{\Sigma}_{ww}^{0} \bm{d} \bm{b}', \\
\bmg{\Sigma}_{x\nu} = \Cov(\bm{x}_i, \bmg{\nu}_i) &=& \bmg{\Sigma}_{x\eta}^{0} - \Cov(\bm{x}_i, \bm{w}_i) \bm{d} \bm{b}'.
\end{eqnarray*}
The other parameters are unchanged, because $\bm{w}_i$ is uncorrelated with $\bm{v}_i$. The corresponding values of the reparametrized parameters $\bmg{\omega}_{x\eps}$ are obtained from $\bmg{\Sigma}_{x\nu}$ in the same way as $\bmg{\omega}_{x\eps}^{0}$ is obtained from $\bmg{\Sigma}_{x\eta}^{0}$. In particular, $\bmg{\vartheta}_{x_t \eps}$ is replaced by $\bmg{\vartheta}_{x_t \eps}^{0} - \bmg{\iota}_T \bm{d}' \Cov(\bm{w}_i, x_{it})$ for $t=T-m+1,...,T$. Hence the true parameter values and the parameter values with $\bmg{\gamma}^{*}$, $\bmg{\Sigma}_{\nu\nu}$, $\bmg{\Sigma}_{w\nu}$ and $\bmg{\Sigma}_{x\nu}$ imply the same second moments of the observed variables. Thus, $\bmg{\gamma}^{0}$, $\bmg{\Sigma}_{\eta\eta}^{0}$ and $\bmg{\Sigma}_{w\eta}^{0}$ are not identified without Assumption \ref{assW}(ii). In general, $\bmg{\Sigma}_{\nu\nu}$ need not satisfy the normalization $\bmg{\Sigma}_{\kappa\lambda} = \bm{0}$ of Section \ref{sec_norm}, for example when $\bm{w}_i$ is correlated with $\bmg{\lambda}_i$. The normalization is then restored by the transformation of Section \ref{sec_norm}, which leaves the second moments of the observed variables unchanged and, when $\bm{d}$ is small, changes $\bm{F}_{est}$ and the covariances that involve the individual effects only slightly. Since $\bm{d}$ can be taken arbitrarily small, such parameter values exist arbitrarily close to the true values, and Assumption \ref{assIDN-YXW} also fails.

\subsection{On Assumption \ref{assCSA}(ii)} \label{sec_assCSA}
Assumption \ref{assCSA}(ii) requires the Jacobian matrix $\bm{G}_0 = \partial \bm{h}_{zz}(\bmg{\theta}^{0})/\partial \bmg{\theta}'$ to have full column rank. In this subsection, we show that, given Assumptions \ref{assJAC} and \ref{assRK2}, this is equivalent to a condition on the direction of $\beta$ alone, which is the first-order counterpart of Assumption \ref{assIDN-X}, and that it holds under a primitive condition when all factors are observed. We give the details for the model of Section \ref{sec3} and then state the corresponding results for the model of Section \ref{sec4}.

\subsubsection{The model of Section \ref{sec3}}
Write $\bmg{\theta} = ( \bmg{\theta}_{\mathrm{IDN}}', \bmg{\sigma}_{xx}' )'$ with $\bmg{\theta}_{\mathrm{IDN}} = ( \beta, \bmg{\theta}_{\eps\eps}', \bmg{\omega}_{x\eps}' )'$ and $\bmg{\theta}_{\eps\eps} = ( \bmg{\varphi}', \bmg{\sigma}_{\eps\eps}' )'$, which is the parameter vector of Section \ref{sec3} with its elements in the order of Proposition \ref{prop2_main}. Then we have $\bm{G}_0 = \bm{G}(\bmg{\theta}^{0}) = \partial \bm{h}_{zz}(\bmg{\theta}^{0}) / \partial \bmg{\theta}'$, where $\bm{h}_{zz}(\bmg{\theta}) = \VECH [ \bm{H}_{zz}(\bmg{\theta}) ]$ with $\bm{H}_{zz}(\bmg{\theta})$ given in (\ref{H_zz1}), and $\bm{G}(\bmg{\theta})$ is given explicitly in Proposition \ref{prop2_main}. We collect (\ref{IDNX1}) and (\ref{IDNX2}) in the $(T^{*}+T^{2}) \times 1$ vector
\begin{eqnarray}
\bm{f}(\bmg{\theta}_{\mathrm{IDN}}) = \left[ \begin{array}{c} \VECH \left[ \bm{H}_{\eps\eps}(\bmg{\varphi},\bmg{\sigma}_{\eps\eps}) - \bm{R}_{\eps\eps}(\beta \, ; \bmg{\sigma}_{zz}^{0}) \right] \\ \VEC \left[ \bm{H}_{x\eps}^{\star\prime}(\bmg{\varphi},\bmg{\omega}_{x\eps}) - \bm{R}_{x\eps}^{\prime}(\beta \, ; \bmg{\sigma}_{zz}^{0}) \right] \end{array} \right], \label{f_idn}
\end{eqnarray}
where $T^{*} = T(T+1)/2$. Equations (\ref{IDNX1}) and (\ref{IDNX2}) are $\bm{f}(\bmg{\theta}_{\mathrm{IDN}}) = \bm{0}$, and $\bm{f}(\bmg{\theta}_{\mathrm{IDN}}^{0}) = \bm{0}$ by (\ref{two_forms_agree}). Let $\bm{D}_{\mathrm{IDN},0} = \partial \bm{f}(\bmg{\theta}_{\mathrm{IDN}}^{0}) / \partial \bmg{\theta}_{\mathrm{IDN}}'$ be the Jacobian matrix of $\bm{f}$ at the true value.

We first compute $\bm{D}_{\mathrm{IDN},0}$. The model-implied forms $\bm{H}_{\eps\eps}$ and $\bm{H}_{x\eps}^{\star}$ depend on $\bmg{\theta}_{\eps\eps}$ and $\bmg{\omega}_{x\eps}$ but not on $\beta$, whereas the residual forms $\bm{R}_{\eps\eps}$ and $\bm{R}_{x\eps}$ depend only on $\beta$. Hence the columns of $\bm{D}_{\mathrm{IDN},0}$ for $\bmg{\theta}_{\eps\eps}$ and $\bmg{\omega}_{x\eps}$ are the derivatives of the model-implied forms, and the column for $\beta$ is minus the derivative of the residual forms. For the model-implied forms, we use the notation of Proposition \ref{prop2_main}. The derivative of $\VECH [ \bm{H}_{\eps\eps}(\bmg{\varphi},\bmg{\sigma}_{\eps\eps}) ]$ with respect to $\bmg{\theta}_{\eps\eps}'$ is $\bm{D}_{\eps\eps}^{\theta_{\eps\eps}}(\bmg{\theta}_{\eps\eps})$, and its value at $\bmg{\theta}_{\eps\eps}^{0}$ is the matrix in Assumption \ref{assJAC}. The derivatives of $\bm{h}_{x\eps}^{\star}(\bmg{\varphi},\bmg{\omega}_{x\eps}) = \VEC [ \bm{H}_{x\eps}^{\star\prime}(\bmg{\varphi},\bmg{\omega}_{x\eps}) ]$ with respect to $\bmg{\varphi}'$, $\bmg{\sigma}_{\eps\eps}'$ and $\bmg{\omega}_{x\eps}'$ are $\bm{D}_{x\eps}^{\varphi}(\bmg{\theta}_{x\eps})$, $\bm{0}$ and $\bmg{\Gamma}_{x\eps}(\bmg{\varphi})$, respectively, where $\bmg{\theta}_{x\eps} = ( \bmg{\varphi}', \bmg{\omega}_{x\eps}' )'$. The last of these follows from Lemma \ref{lem2}(a). For the residual forms, differentiating (\ref{R_eps_eps}) and (\ref{R_x_eps}) with respect to $\beta$, we obtain
\begin{eqnarray*}
\frac{\partial \bm{R}_{\eps\eps}(\beta \, ; \bmg{\sigma}_{zz}^{0})}{\partial \beta} &=& - \left( \bmg{\Sigma}_{xy}^{0} + \bmg{\Sigma}_{xy}^{0\prime} \right) + 2 \beta \bmg{\Sigma}_{xx}^{0} = - \left[ \bm{R}_{x\eps}(\beta \, ; \bmg{\sigma}_{zz}^{0}) + \bm{R}_{x\eps}^{\prime}(\beta \, ; \bmg{\sigma}_{zz}^{0}) \right], \\
\frac{\partial \bm{R}_{x\eps}(\beta \, ; \bmg{\sigma}_{zz}^{0})}{\partial \beta} &=& - \bmg{\Sigma}_{xx}^{0}.
\end{eqnarray*}
At $\beta = \beta^{0}$, $\bm{R}_{x\eps}(\beta^{0} \, ; \bmg{\sigma}_{zz}^{0}) = \bm{H}_{x\eps}^{\star}(\bmg{\varphi}^{0},\bmg{\omega}_{x\eps}^{0}) = \Cov(\bm{x}_i, \bmg{\eps}_i)$ by (\ref{two_forms_agree}). For any $T \times T$ matrix $\bm{A}$, we have $\mathbb{D}_{T}^{+} \VEC [ \bm{A} ] = \mathbb{D}_{T}^{+} \VEC [ \bm{A}' ]$, and hence $\VECH [ \bm{A} + \bm{A}' ] = \mathbb{D}_{T}^{+} \VEC [ \bm{A} + \bm{A}' ] = 2 \mathbb{D}_{T}^{+} \VEC [ \bm{A}' ]$. Applying this with $\bm{A} = \bm{R}_{x\eps}(\beta^{0} \, ; \bmg{\sigma}_{zz}^{0})$, we obtain
\begin{eqnarray*}
- \frac{\partial \VECH [ \bm{R}_{\eps\eps}(\beta^{0} \, ; \bmg{\sigma}_{zz}^{0}) ]}{\partial \beta} = 2 \mathbb{D}_{T}^{+} \bm{h}_{x\eps}^{\star 0}, \qquad - \frac{\partial \VEC [ \bm{R}_{x\eps}^{\prime}(\beta^{0} \, ; \bmg{\sigma}_{zz}^{0}) ]}{\partial \beta} = \VEC [ \bmg{\Sigma}_{xx}^{0} ],
\end{eqnarray*}
where $\bm{h}_{x\eps}^{\star 0} = \bm{h}_{x\eps}^{\star}(\bmg{\varphi}^{0},\bmg{\omega}_{x\eps}^{0}) = \VEC [ \Cov(\bmg{\eps}_i, \bm{x}_i) ]$. Hence, we obtain
\begin{eqnarray}
\bm{D}_{\mathrm{IDN},0} = \left[ \begin{array}{ccc} 2 \mathbb{D}_{T}^{+} \bm{h}_{x\eps}^{\star 0} & \bm{D}_{\eps\eps}^{\theta_{\eps\eps}}(\bmg{\theta}_{\eps\eps}^{0}) & \bm{0} \\ \VEC [ \bmg{\Sigma}_{xx}^{0} ] & \left[ \bm{D}_{x\eps}^{\varphi}(\bmg{\theta}_{x\eps}^{0}), \ \bm{0} \right] & \bmg{\Gamma}_{x\eps}(\bmg{\varphi}^{0}) \end{array} \right]. \label{J0_static}
\end{eqnarray}
This is the upper-left part of the matrix $\bm{D}(\bmg{\theta})$ of Proposition \ref{prop2_main} evaluated at $\bmg{\theta}^{0}$, that is, $\bm{D}(\bmg{\theta}^{0}) = \diag [ \bm{D}_{\mathrm{IDN},0}, \bm{I}_{T^{*}} ]$.

\begin{propositionS} \label{prop_CSA}
Let $\bm{D}_{\mathrm{IDN},0}$ be given by (\ref{J0_static}).
\begin{itemize}
\item[(a)] $\bm{G}_0$ has full column rank if and only if $\bm{D}_{\mathrm{IDN},0}$ has full column rank.
\item[(b)] Let Assumptions \ref{assJAC} and \ref{assRK2} hold. Then $\bm{D}_{\mathrm{IDN},0}$ has full column rank if and only if there exist no vectors $\bm{a} = ( \bm{a}_{\varphi}', \bm{a}_{\sigma}' )'$ and $\bm{b}$, of the same dimensions as $\bmg{\theta}_{\eps\eps} = ( \bmg{\varphi}', \bmg{\sigma}_{\eps\eps}' )'$ and $\bmg{\omega}_{x\eps}$, respectively, such that
\begin{eqnarray}
2 \mathbb{D}_{T}^{+} \bm{h}_{x\eps}^{\star 0} + \bm{D}_{\eps\eps}^{\theta_{\eps\eps}}(\bmg{\theta}_{\eps\eps}^{0}) \bm{a} = \bm{0} \quad \text{and} \quad \VEC [ \bmg{\Sigma}_{xx}^{0} ] + \bm{D}_{x\eps}^{\varphi}(\bmg{\theta}_{x\eps}^{0}) \bm{a}_{\varphi} + \bmg{\Gamma}_{x\eps}(\bmg{\varphi}^{0}) \bm{b} = \bm{0}. \label{eq_CSA_b}
\end{eqnarray}
\item[(c)] If $\bm{D}_{\mathrm{IDN},0}$ has full column rank, then Assumptions \ref{assRK2} and \ref{assIDN-X} hold.
\item[(d)] Let $\bmg{\eps}_i = \bm{F}_{obs} \bmg{\kappa}_i + \bm{v}_i$, and suppose that $\bm{G}_{x\eps}$ in (\ref{K_obs}) has full column rank and that $\left[ \bm{F}_{obs}, \bm{i}_t \right]$ has full column rank for $t=1,...,T$. Then $\bm{G}_0$ has full column rank.
\end{itemize}
\end{propositionS}

The proof is given in Section \ref{proof_prop_CSA}.

\begin{remarkS}{\normalfont \label{rem_CSA}
Proposition \ref{prop_CSA}(b) makes the content of Assumption \ref{assCSA}(ii) explicit. The two equations in (\ref{eq_CSA_b}) correspond to (\ref{IDNX1}) and (\ref{IDNX2}). In the first equation, $-2 \mathbb{D}_{T}^{+} \bm{h}_{x\eps}^{\star 0}$ is the first-order change in $\VECH [ \bm{R}_{\eps\eps} ]$ caused by a unit increase in $\beta$, and $\bm{D}_{\eps\eps}^{\theta_{\eps\eps}}(\bmg{\theta}_{\eps\eps}^{0}) \bm{a}$ is the first-order change in $\VECH [ \bm{H}_{\eps\eps} ]$ caused by the change $\bm{a}$ in $\bmg{\theta}_{\eps\eps}$. Similarly, in the second equation, $-\VEC [ \bmg{\Sigma}_{xx}^{0} ]$ is the first-order change in $\VEC [ \bm{R}_{x\eps}' ]$ caused by a unit increase in $\beta$, and $\bm{D}_{x\eps}^{\varphi}(\bmg{\theta}_{x\eps}^{0}) \bm{a}_{\varphi} + \bmg{\Gamma}_{x\eps}(\bmg{\varphi}^{0}) \bm{b}$ is the first-order change in $\VEC [ \bm{H}_{x\eps}^{\star\prime} ]$ caused by the changes $\bm{a}_{\varphi}$ in $\bmg{\varphi}$ and $\bm{b}$ in $\bmg{\omega}_{x\eps}$. Each equation thus states that the two changes are equal, and (\ref{eq_CSA_b}) states that the change in the residual forms caused by a change in $\beta$ can be reproduced, to first order, by changes in the model-implied forms. Assumption \ref{assCSA}(ii) excludes this. Assumption \ref{assIDN-X} excludes the same with ``to first order'' replaced by ``exactly''. By Proposition \ref{prop_CSA}(c), Assumption \ref{assCSA}(ii) implies Assumption \ref{assIDN-X}, but the converse does not hold, as the last paragraph of this remark illustrates. Assumption \ref{assCSA}(ii) is used for the asymptotic distribution in Section \ref{sec5}, although it is not needed for identification.

Assumption \ref{assCSA}(ii) alone also implies that $\bmg{\theta}^{0}$ is locally identified, by Lemma \ref{lemI_loc} applied to $\bm{h}_{zz}$. Theorem \ref{thm1} is nevertheless stated under Assumptions \ref{assJAC}, \ref{assRK2} and \ref{assIDN-X}, because these assumptions do not involve derivatives with respect to $\beta$ and can be interpreted directly in terms of the two representations. Given Assumptions \ref{assJAC} and \ref{assRK2}, Assumption \ref{assCSA}(ii) adds to them only the requirement that $\beta$ be determined to first order as well.

The relation between Assumption \ref{assCSA}(ii) and Assumption \ref{assIDN-X} is the same as that between the following two properties of a smooth function $h$ of one variable with $h(0) = 0$. The first is $h'(0) \neq 0$. The second is that $b = 0$ is the only solution of $h(b) = 0$ in a neighborhood of $0$. Since $h(0) = 0$, the Taylor expansion of $h$ around $0$ gives the change in $h$ caused by a small change $b$ as
\begin{equation*}
h(b) = h'(0) \, b + \frac{1}{2} h''(0) \, b^{2} + o(b^{2}).
\end{equation*}
If $h'(0) \neq 0$, the first-order term dominates the remaining terms for small $b$, so that $h(b) \neq 0$ for small $b \neq 0$. Hence the first property implies the second. The converse does not hold. For $h(b) = b^{2}$, the first-order term is zero, so that the first property fails. The second-order term, however, is nonzero, and $h(b) = b^{2} > 0$ for $b \neq 0$, so that the second property holds. Assumption \ref{assCSA}(ii) corresponds to the first property, which requires the change to appear in the first-order term. Assumption \ref{assIDN-X} corresponds to the second, which also allows the change to appear first in a higher-order term, as for $h(b) = b^{2}$. The random walk example at the end of Section \ref{sec_assIDN-X_add} is of the second kind, with the change appearing in the second-order term. Remark \ref{rem_MAID2} gives an example of the same kind for $\bmg{\theta}_{\eps\eps}$. There, Assumption \ref{assJAC}, which corresponds to the first property for $\bmg{\theta}_{\eps\eps}$, fails, whereas $\bmg{\theta}_{\eps\eps}^{0}$ is locally identified through the second-order term.
}\end{remarkS} 

\subsubsection{The model of Section \ref{sec4}}
The results obtained above for the model of Section \ref{sec3}, including Proposition \ref{prop_CSA}, carry over to the model of Section \ref{sec4}, with $\bm{B}(\bmg{\delta})$ of that section in place of $\bm{B}(\beta)$ of Section \ref{proof_pre_main}. Write $\bmg{\theta} = ( \bmg{\theta}_{\mathrm{IDN}}', \bmg{\sigma}_{z_2z_2}' )'$ with $\bmg{\theta}_{\mathrm{IDN}} = ( \bmg{\delta}', \bmg{\theta}_{\eps\eps}', \bmg{\sigma}_{z_2\eps}' )'$, which is the parameter vector of Section \ref{sec4} with its elements in the order of Proposition \ref{prop4_GEN}, so that $\bm{G}_0 = \bm{G}(\bmg{\theta}^{0}) = \partial \bm{h}_{zz}(\bmg{\theta}^{0}) / \partial \bmg{\theta}'$ with $\bm{G}(\bmg{\theta})$ given in Proposition \ref{prop4_GEN}. We collect (\ref{IDNYXW1}) and (\ref{IDNYXW2}) in the vector
\begin{eqnarray*}
\bm{f}(\bmg{\theta}_{\mathrm{IDN}}) = \left[ \begin{array}{c} \VECH \left[ \bm{H}_{\eps\eps}(\bmg{\varphi},\bmg{\sigma}_{\eps\eps}) - \bm{R}_{\eps\eps}(\bmg{\delta} \, ; \bmg{\sigma}_{zz}^{0}) \right] \\ \VEC \left[ \bm{H}_{z_2\eps}^{\prime}(\bmg{\varphi},\bmg{\sigma}_{z_2\eps}) - \bm{R}_{z_2\eps}^{\prime}(\bmg{\delta} \, ; \bmg{\sigma}_{zz}^{0}) \right] \end{array} \right].
\end{eqnarray*}
Equations (\ref{IDNYXW1}) and (\ref{IDNYXW2}) are $\bm{f}(\bmg{\theta}_{\mathrm{IDN}}) = \bm{0}$. Let $\bm{D}_{\mathrm{IDN},0} = \partial \bm{f}(\bmg{\theta}_{\mathrm{IDN}}^{0}) / \partial \bmg{\theta}_{\mathrm{IDN}}'$ be the Jacobian matrix of $\bm{f}$ at the true value. Let $\mathcal{X}_{k,i}$ be the $k$th column of $\mathcal{X}_i$, $k=1,2,3$. Since the residual is $\bmg{\eps}_i(\bmg{\delta}) = \bm{y}_i - \bmg{\mu}^{0} - \sum_{k=1}^{3} \delta_k \mathcal{X}_{k,i}$, (\ref{R_eps_eps_dyn}) and (\ref{R_z2_eps}) give
\begin{eqnarray*}
\frac{\partial \bm{R}_{\eps\eps}(\bmg{\delta} \, ; \bmg{\sigma}_{zz}^{0})}{\partial \delta_k} &=& - \left[ \Cov( \bmg{\eps}_i(\bmg{\delta}), \mathcal{X}_{k,i} ) + \Cov( \mathcal{X}_{k,i}, \bmg{\eps}_i(\bmg{\delta}) ) \right], \\
\frac{\partial \bm{R}_{z_2\eps}^{\prime}(\bmg{\delta} \, ; \bmg{\sigma}_{zz}^{0})}{\partial \delta_k} &=& - \bmg{\Sigma}_{z_2 \mathcal{X}_k}^{0\prime}.
\end{eqnarray*}
Since $\bmg{\eps}_i(\bmg{\delta}^{0}) = \bmg{\eps}_i$, the argument used for $\beta$ above shows that the columns of $\bm{D}_{\mathrm{IDN},0}$ for $\bmg{\delta}$ are
\begin{eqnarray*}
\bm{L}_{\eps}^{0} &=& 2 \mathbb{D}_{T}^{+} \left[ \VEC [ \Cov( \bmg{\eps}_i, \mathcal{X}_{1,i} ) ], \ \VEC [ \Cov( \bmg{\eps}_i, \mathcal{X}_{2,i} ) ], \ \VEC [ \Cov( \bmg{\eps}_i, \mathcal{X}_{3,i} ) ] \right], \\
\bm{L}_{z_2}^{0} &=& \left[ \VEC [ \bmg{\Sigma}_{z_2 \mathcal{X}_1}^{0\prime} ], \ \VEC [ \bmg{\Sigma}_{z_2 \mathcal{X}_2}^{0\prime} ], \ \VEC [ \bmg{\Sigma}_{z_2 \mathcal{X}_3}^{0\prime} ] \right]
\end{eqnarray*}
in the first and second block rows, respectively. The columns for $\bmg{\theta}_{\eps\eps}$ and $\bmg{\sigma}_{z_2\eps}$ are obtained as before from Proposition \ref{prop4_GEN} and Lemma \ref{lem3}(a), and we obtain
\begin{eqnarray}
\bm{D}_{\mathrm{IDN},0} = \left[ \begin{array}{ccc} \bm{L}_{\eps}^{0} & \bm{D}_{\eps\eps}^{\theta_{\eps\eps}}(\bmg{\theta}_{\eps\eps}^{0}) & \bm{0} \\ \bm{L}_{z_2}^{0} & \left[ \bm{D}_{z_2\eps}^{\varphi}(\bmg{\theta}_{z_2\eps}^{0}), \ \bm{0} \right] & \bm{C}_{z_2\eps}(\bmg{\varphi}^{0}) \end{array} \right], \label{J0_dyn}
\end{eqnarray}
which is the upper-left part of the matrix $\bm{D}(\bmg{\theta})$ of Proposition \ref{prop4_GEN} evaluated at $\bmg{\theta}^{0}$.

\begin{propositionS} \label{prop_CSA_dyn}
Let $\bm{D}_{\mathrm{IDN},0}$ be given by (\ref{J0_dyn}).
\begin{itemize}
\item[(a)] $\bm{G}_0$ has full column rank if and only if $\bm{D}_{\mathrm{IDN},0}$ has full column rank.
\item[(b)] Let Assumptions \ref{assJAC} and \ref{assRK2} hold. Then $\bm{D}_{\mathrm{IDN},0}$ has full column rank if and only if there exist no vectors $\bm{d} \neq \bm{0}$, $\bm{a} = ( \bm{a}_{\varphi}', \bm{a}_{\sigma}' )'$ and $\bm{b}$, of the same dimensions as $\bmg{\delta}$, $\bmg{\theta}_{\eps\eps}$ and $\bmg{\sigma}_{z_2\eps}$, respectively, such that
\begin{eqnarray*}
\bm{L}_{\eps}^{0} \bm{d} + \bm{D}_{\eps\eps}^{\theta_{\eps\eps}}(\bmg{\theta}_{\eps\eps}^{0}) \bm{a} = \bm{0} \quad \text{and} \quad \bm{L}_{z_2}^{0} \bm{d} + \bm{D}_{z_2\eps}^{\varphi}(\bmg{\theta}_{z_2\eps}^{0}) \bm{a}_{\varphi} + \bm{C}_{z_2\eps}(\bmg{\varphi}^{0}) \bm{b} = \bm{0}.
\end{eqnarray*}
\item[(c)] If $\bm{D}_{\mathrm{IDN},0}$ has full column rank, then Assumptions \ref{assRK2} and \ref{assIDN-YXW} hold.
\item[(d)] Let $\bmg{\eps}_i = \bm{F}_{obs} \bmg{\kappa}_i + \bm{v}_i$, and suppose that the matrix $\bm{G}_{z_2 \eps}$ of Section \ref{sec_assIDN-YXW_obs} has full column rank and that $\left[ \bm{F}_{obs}, \bm{i}_t \right]$ has full column rank for $t=1,...,T$. Then $\bm{G}_0$ has full column rank.
\end{itemize}
\end{propositionS}

The proof is given in Section \ref{proof_prop_CSA_dyn}.

Proposition \ref{prop_CSA_dyn}(b) has the same interpretation as Proposition \ref{prop_CSA}(b) in Remark \ref{rem_CSA}. The vectors $-\bm{L}_{\eps}^{0} \bm{d}$ and $-\bm{L}_{z_2}^{0} \bm{d}$ are the first-order changes in $\VECH [ \bm{R}_{\eps\eps} ]$ and $\VEC [ \bm{R}_{z_2\eps}' ]$ caused by the change $\bm{d}$ in $\bmg{\delta}$, and the remaining terms are the first-order changes in the model-implied forms. Since $\bmg{\delta}$ is a vector, Assumption \ref{assCSA}(ii) requires that no direction $\bm{d} \neq \bm{0}$ of change in $\bmg{\delta}$ can be reproduced in this way.

\newpage

\section{Additional Monte Carlo simulation} \label{sec_MC}
In this section, we provide additional simulation results that are not reported in the main body. Specifically, we consider static and dynamic panel data models, including a dynamic model with serially correlated errors, and we provide details of the simulation design. Since the parameters appearing in the data generating processes below are the true values used to generate the data, we omit the superscript $0$ throughout this section for notational simplicity, except for the true number of factors $m_{est}^{0}$, which is distinguished from its candidate values, and $\bmg{\theta}^{0}$.

\subsection{Static panel data model} \label{sec_MC_static2}
Consider the following static panel data model:
\begin{eqnarray*}
y_{it} &=& \mu_{t}+\beta x_{it} + \eps_{it}, \\
\eps_{it} &=& \bm{f}_{t}^{\prime }\bmg{\eta}_{i}+\zeta_{it}, \\
\zeta_{it} &=& v_{it} + \psi_1 v_{i,t-1} + \cdots + \psi_{t-1} v_{i1}
\end{eqnarray*}
where $x_{it}$ is an endogenous or strictly exogenous scalar regressor.

\subsubsection{Data generating process}
We consider the following data generating process: 
\begin{eqnarray}
y_{it} &=&\mu _{t}+\beta x_{it} +  \bm{f}_{t}^{\prime }\bmg{\eta}_{i} + \zeta_{it},\text{ \ \ \ \ \ \ \ \ \ }(t=1,...,T), \label{DGP_static} \\
x_{it} &=&\mu _{x,t}+\rho x_{i,t-1}+\tau_{x,\eta }\bm{f}_{t}^{\prime }\bmg{\eta}_{i}+\tau_{x,v}v_{it} + r_{it}, \notag \\ 
\zeta_{it} &=& v_{it} + \psi_1 v_{i,t-1} +  \cdots  + \psi_{t-1} v_{i1} \notag 
\end{eqnarray}
where $E(v_{it})=0$, $\Var\left( v_{it} \right) = \sigma_{v,it}^{2}$, $\Cov\left( v_{it},v_{js}\right) =0$ for $(i,t) \neq (j,s)$, $E(r_{it})=0$, $\Var(r_{it})=\sigma_r^2$ and $\Cov(r_{it},r_{js})=0$ for $(i,t) \neq (j,s)$. 

To compute $\bm{f}_{t}$, let $\dot{\bm{F}}= \left( \dot{\bm{f}}_{1},...,\dot{\bm{f}}_{T} \right)'$ where $\dot{\bm{f}}_{t} = \left( \dot{f}_{1t},\dot{f}_{2t} \right)'$ with $\dot{f}_{1t} = \left| (t/T)-(T+1)/(2T) \right|$ and $\dot{f}_{2t} = -0.1 \sin \left(5 \pi (t/T) \right)$. Let $f_{1t}$ and $f_{2t}$ be the $t$th elements of the first and second principal components of $\dot{\bm{F}}$, normalized so that $\bm{F}'\bm{F}=(T-1)\bm{I}_{m}$ with $(f_{1t}, f_{2t})$ being the $t$th row of $\bm{F}$. This ensures that the variance  $\frac{1}{T} \sum_{t=1}^T \Var \left( \bm{f}_{t}'\bmg{\eta}_i \right)=\frac{1}{T} \tr \left( \bm{F} \bmg{\Sigma}_{\eta \eta}\bm{F}' \right)=\frac{(T-1)}{T} \tr \left( \bmg{\Sigma}_{\eta \eta} \right)$ does not depend on the specification of $\bm{F}$.

We consider five cases for $\bm{f}_{t}=\left( \bm{f}_{obs,t}',\bm{f}_{est,t}' \right)'$, namely, $(m_{obs},m_{est})=(1,0),(2,0),(0,1),(0,2),(1,1)$. We set $f_{obs,t}= f_{1t}$ for $(m_{obs}, m_{est}) =(1,0)$, $\bm{f}_{obs,t}= \left( f_{1t}, f_{2t} \right)'$ for  $(m_{obs}, m_{est}) =(2,0)$, $f_{est,t}= f_{1t}$ for  $(m_{obs}, m_{est}) =(0,1)$, $\bm{f}_{est,t}= \left( f_{1t}, f_{2t} \right)'$ for  $(m_{obs}, m_{est}) =(0,2)$, and $f_{obs,t}= f_{1t}$ and $f_{est,t}= f_{2t}$ for  $(m_{obs}, m_{est}) =(1,1)$. 

For parameter values, we set $\beta=1$, $\rho=0.8$, $\tau_{x,\eta}=0.3$, $\sigma_{v,it}^2=\varsigma_i \varpi_t, \ \varsigma_i \sim \mathcal{U}(0.5,1.5), \ \varpi_{t}=0.5+\frac{t-1}{T-1}$.  For $\tau_{x,v}$, which controls the exogeneity of $x_{it}$, we set $\tau_{x,v}=0.3$ for the endogenous case and $\tau_{x,v}=0$ for the strictly exogenous case. The moving average coefficients are those of the fractionally integrated process $(1-L)^{-d}$ with $d=0.3$, that is, $\psi_1=d$ and $\psi_t=\psi_{t-1} (t-1+d)/t$ for $2 \le t \le T-1$, so that the serial correlation decays slowly and extends to all lags.  Without loss of generality, we set $\mu_{t}=0$ and $\mu_{x,t}=0$. Details regarding the generation of data and initial conditions are provided in Section \ref{apdxE}. 
 When $x_{it}$ is endogenous, no zero restriction is imposed on $\Cov(x_{it}, v_{is})$, which corresponds to the case $r=0$ in Section \ref{sec_ZERO}. When $x_{it}$ is strictly exogenous, $\Cov(x_{it}, v_{is}) = 0$ is imposed for all $t$ and $s$. In both cases, the model is estimated with the moving average specification (\ref{eq_zeta}). We obtain $\Var(r_{it})=\sigma_r^2$ from (\ref{sig2_r}) with $SNR=6$, $VR=1$ and $RS=1$, since there is no time-invariant regressor in this design.

For the sample sizes, we consider $T=7$ and $N=200, 500, 1000$. We report the mean, standard deviation (SD), root mean squared error (RMSE) and empirical sizes at the 5$\%$ significance level based on asymptotic theory (Size) and on the percentile-$t$ bootstrap with $B=399$ replications (Size(B)), the latter for $N=200$ and $500$.  The number of replications is 2,000. 

\subsubsection{Results}
The simulation results are provided in Tables \ref{tbl_apdx_static1} and \ref{tbl_apdx_static2}. Table \ref{tbl_apdx_static1} shows that the ML estimator of $\beta$ has little bias in all cases, with the mean between $0.993$ and $1.001$, and that its SD decreases as $N$ increases. The SD is larger when the factors are estimated. For example, with an endogenous regressor and $N=200$, the SD is $0.123$ for $(m_{obs},m_{est})=(0,2)$, compared with $0.022$ for $(1,0)$. The SD is much smaller when $x_{it}$ is strictly exogenous, for example $0.020$ compared with $0.123$ for $(m_{obs},m_{est})=(0,2)$ and $N=200$, and it depends much less on whether the factors are estimated, ranging from $0.014$ to $0.020$ for $N=200$. This is because, under strict exogeneity, $\Cov(x_{it}, \eps_{is})$ is informative about $\beta$ for all $s$, whereas it is informative only for $s > t$ when $x_{it}$ is endogenous (Example 1 of Section \ref{sec_IVGMM}). With regard to inference, the empirical sizes based on the asymptotic results are distorted when $x_{it}$ is endogenous and $N$ is small, ranging from $8.6\%$ to $17.2\%$ for $N=200$, but they approach the nominal level as $N$ increases, and they range from $4.7\%$ to $7.2\%$ for $N=1000$. The bootstrap improves the sizes, which range from $3.6\%$ to $8.4\%$ for $N=200$. When $x_{it}$ is strictly exogenous, the ML estimator performs well in terms of bias, dispersion and accuracy of inference.
 Table \ref{tbl_apdx_static2} provides detailed simulation results for the other parameters. From the table, we find that all the parameters are estimated with little bias, and the inference is accurate for most parameters. When $m_{est}=2$, the estimates of some covariances between $x_{it}$ and $v_{is}$ have large standard deviations.

\subsubsection{Estimation of the number of factors in static models}
We investigate the performance of the estimation of the number of factors based on the AIC, BIC, and HQIC for a static model. For this, we consider $\eps_{it} = \kappa_i + \bm{f}_{est,t}^{\prime }\bmg{\lambda}_{i}+\zeta_{it}$. As in Section \ref{sec63}, we set $\bm{f}_t = (1, \bm{f}_{est,t}^{\prime})^{\prime}$ and $\bmg{\eta}_i = (\kappa_i, \bmg{\lambda}_i^{\prime})^{\prime}$ in the equation for $x_{it}$. We consider the true number of factors with $m_{est}^0 \in \{0,1,2 \}$ with $m_{est}^0=0$ being the standard two-way fixed effects model. The simulation results are presented in Table \ref{tbl_apdx_static5}. From the table, we find that AIC tends to perform poorly when $m_{est}^0=0,1$, since it tends to overestimate the number of factors. Although the performance of BIC and HQIC is comparable in many cases, HQIC tends to perform better than BIC when $x_{it}$ is endogenous and $m_{est}^0=2$, or $m_{est}^0=1$ with $N=200$.  

\subsubsection{Shape of the objective function} \label{sec_MC_profile}
\begin{figure}[htbp]
\centering
\includegraphics[width=0.85\textwidth]{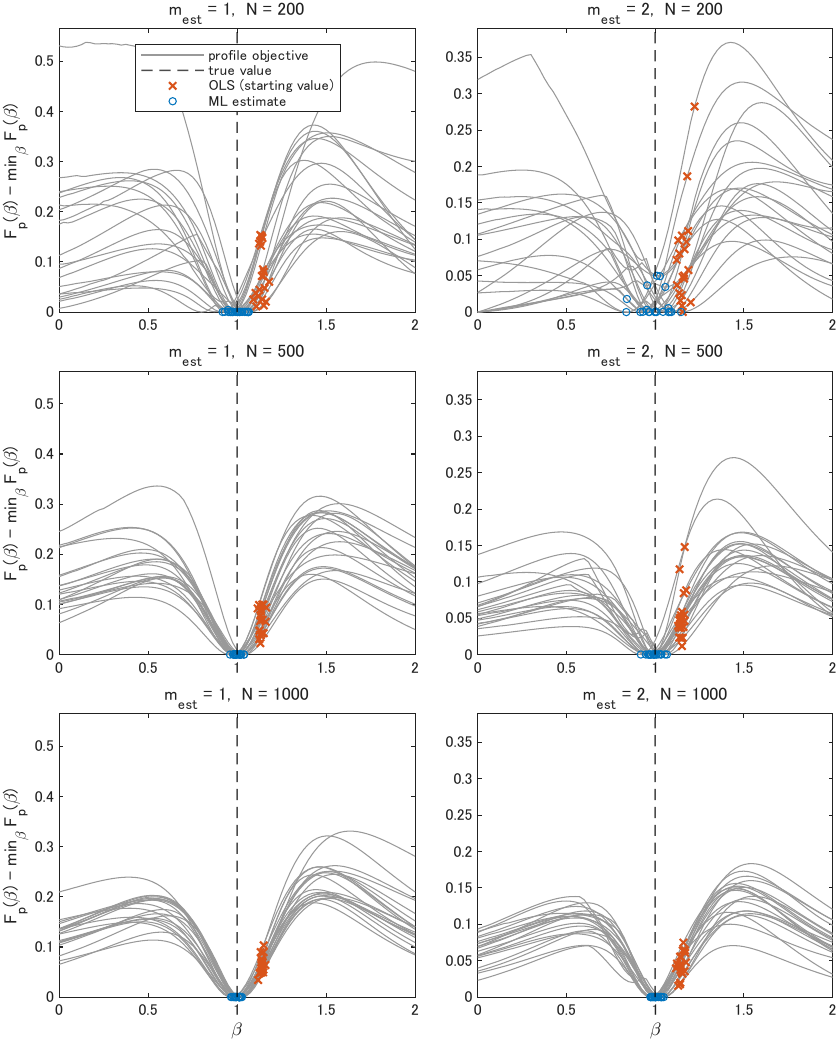}
\caption{Profile objective function of $\beta$ in the static model with an endogenous regressor ($T=7$)}
\label{fig_profile}
\begin{minipage}{\textwidth}
{\footnotesize Notes: Each gray line is $F_p(\beta) - \min_{\beta} F_p(\beta)$ for one of 20 replications, where $F_p(\beta)$ is the profile objective function defined in Section \ref{sec_MC_profile}. The crosses are the OLS estimates, which are used as starting values, and the circles are the ML estimates. The dashed line is the true value $\beta=1$. The design is that of Section \ref{sec_MC_static2} with endogenous $x_{it}$ and $m_{obs}=0$.}
\end{minipage}
\end{figure}

The numerical optimization for the ML estimator is started from the OLS estimate of $\beta$, which is inconsistent when $x_{it}$ is endogenous. To examine whether the optimizer nevertheless reaches the minimum near the true value, we compute the profile objective function of $\beta$,
\begin{equation*}
F_p(\beta) = \min_{{\theta}_{-\beta}} F_{ML}(\beta, \bmg{\theta}_{-\beta}),
\end{equation*}
where $F_{ML}$ is given in (\ref{eq_MLQ}) and $\bmg{\theta}_{-\beta}$ denotes the parameters other than $\beta$. For each fixed value of $\beta$, the covariance parameters are concentrated out as in the estimation algorithm of Section \ref{sec_algo}, and $F_{ML}$ is minimized numerically over the remaining parameters $(\bmg{\psi}, \bmg{\phi})$. The estimator minimizes the same function over $\beta$ as well, so that the minimizer of $F_p(\beta)$ is $\widehat{\beta}_{ML}$. We evaluate $F_p(\beta)$ on a grid of $\beta$ from $0$ to $2$ in steps of $0.025$. At each grid point, the minimization over $(\bmg{\psi}, \bmg{\phi})$ is run from the starting value used by the estimator and from the solutions at the two neighboring grid points, and the smallest value is retained. We use the design of Section \ref{sec_MC_static2} with endogenous $x_{it}$, $(m_{obs}, m_{est}) = (0,1)$ and $(0,2)$, $T=7$ and $N=200, 500, 1000$. Figure \ref{fig_profile} plots $F_p(\beta) - \min_{\beta} F_p(\beta)$ for 20 replications in each case, together with the OLS estimate used as the starting value and the ML estimate obtained from it.

In all cases, $F_p(\beta)$ has a clear valley around the true value $\beta=1$, which extends roughly from $0.5$ to $1.5$ and becomes sharper as $N$ increases. The OLS estimates range from $1.09$ to $1.22$ and lie inside the valley in all replications. The ML estimate, which is computed from the OLS starting value, is at the lowest point of the valley in all replications with $N=500$ and $N=1000$. With $N=200$, it is at the lowest point of the valley in 19 of the 20 replications for $m_{est}=1$ and in 17 for $m_{est}=2$. In the remaining replications, the numerical optimization over $(\bmg{\psi}, \bmg{\phi})$ stops at a local minimum, and $F_p(\beta)$ at the ML estimate exceeds its lowest value in the valley by at most $0.035$. Such local minima may be avoided by using several starting values for $(\bmg{\psi}, \bmg{\phi})$. In addition, for $N=200$ and $m_{est}=2$, $F_p(\beta)$ is lower at the left end of the grid, $\beta=0$, than at the bottom of the valley in six replications. In these replications, the ML estimate stays in the valley, which contains the true value. These results are consistent with the local nature of the identification results and of Theorem \ref{thm3}, and they show that the region around the true value in which the objective function is well behaved is wide enough to contain the inconsistent OLS starting values.

We also compute $F_p(\beta)$ under stronger endogeneity, for $N=200, 500, 1000$ and $m_{est}=1, 2$, with 20 replications in each case and $\beta$ from $-1$ to $4$. We use $(\tau_{x,v}, \tau_{x,\eta})$ equal to $(0.6, 0.6)$ and $(1.0, 1.0)$ with $SNR=6$, and $(0.6, 0.6)$ with $SNR=3$, which gives a larger bias of the OLS estimator. As the endogeneity becomes stronger, the OLS estimate moves away from the true value, but the peak of $F_p(\beta)$ on the right of the valley also moves to the right. The OLS estimates range from $1.11$ to $1.36$, and the OLS estimate is to the left of the peak in all replications. Hence, even under stronger endogeneity, the inconsistent OLS estimate remains in the basin of the valley around the true value, as in the baseline design, so that it can be used as the starting value.

\subsection{Dynamic panel data model} \label{sec_MC_dynamic}
In the main body, we considered the following model
\begin{eqnarray*}
y_{it} = \mu _{t}+\alpha y_{i,t-1}+\beta x_{it}+\gamma w_{i}+\bm{f}_{est,t}^{\prime }\bmg{\lambda}_{i}+v_{it},\text{ \ \ \ \ \ \ \ \ \ }(t=1,...,T), 
\end{eqnarray*}
where $v_{it}$ is serially uncorrelated. The ML estimator is computed with $\psi_1 = \cdots = \psi_{T-1} = 0$ imposed, and the GMM estimators also rely on the absence of serial correlation in $v_{it}$. For this model, we compute the ML and four GMM estimators proposed by \citet*{Ahn_Lee_Schmidt_2013} with two different choices of instruments.  The one- and two-step GMM estimators that use at most the three most recent lagged variables as instruments are denoted as ``GMM1a" and ``GMM2a," respectively, and those that use all lagged variables as instruments are denoted as ``GMM1b" and ``GMM2b," respectively. The parameter values and the sample sizes are the same as those in Section \ref{sec6} of the main body. A dynamic model with serially correlated errors is considered in Section \ref{sec_MC_dynamic_MA}. 

\subsubsection{Data generating process}
The data are generated as follows:
\begin{eqnarray}
y_{it} &=&\mu _{t}+\alpha y_{i,t-1}+\beta x_{it}+\gamma w_{i}+\bm{f}_{est,t}^{\prime }\bmg{\lambda }_{i}+v_{it},\text{ \ \ \ \ \ \ \ \ \ }(t=1,...,T), \label{DGP_dynamic}  \\
x_{it} &=&\mu _{x,t}+\rho x_{i,t-1}+\tau_{x,\eta }\bm{f}_{est,t}^{\prime }\bmg{\lambda }_{i}+\tau_{x,v}v_{it}+r_{it},   \notag \\
w_{i} &=& \mu _{w}+\tau_{w,\eta }\bmg{\iota }_{m}^{\prime }\bmg{\lambda }_{i}+s_{i} \notag 
\end{eqnarray}
where $E(v_{it})=0$, $\Var\left( v_{it} \right) =\sigma_{v,it}^{2}$, $\Cov\left( v_{it},v_{js}\right) =0$ for $(i,t) \neq (j,s)$, $E(r_{it})=0$, $\Var(r_{it})=\sigma_r^2$ and $\Cov(r_{it},r_{js})=0$ for $(i,t) \neq (j,s)$, $E(s_i)=0$, $\Var(s_i)=\sigma_s^2$ and $\Cov(s_i,s_j)=0$ for $i \neq j$. 

\subsubsection{Results}
The complete simulation results for the estimation and inference with endogenous and strictly exogenous regressors are provided in Tables \ref{tbl_apdx_dynamic1}--\ref{tbl_apdx_dynamic6}. 
Since the results for the ML, GMM1a and GMM2a in the endogenous case are already discussed in the main body, we do not repeat them here. For the endogenous case, Tables \ref{tbl_apdx_dynamic1} and \ref{tbl_apdx_dynamic2} show that using all lagged variables as instruments (GMM1b and GMM2b) does not systematically improve on using at most three lags (GMM1a and GMM2a), and which choice is better depends on the design. Nevertheless, the conclusion that the ML outperforms the GMM estimators, as stated in the main body of the text, remains unchanged. Tables \ref{tbl_apdx_dynamic5} and \ref{tbl_apdx_dynamic6} report the results for the other parameters in the endogenous case, and they show that the ML estimator of these parameters also performs very well in terms of bias, dispersion, RMSE and accuracy of inference. The results for $m_{est}=1$ in Table \ref{tbl_apdx_dynamic6} are those of Table \ref{tbl_dynamic_detail1} in the main body. We now consider the case where $x_{it}$ is strictly exogenous (Tables \ref{tbl_apdx_dynamic3} and \ref{tbl_apdx_dynamic4}). The results are qualitatively similar to the endogenous case. Specifically, the ML estimator performs well in terms of bias, dispersion, RMSE and accuracy of inference with the help of the bootstrap when $\alpha=0.8$, and outperforms the GMM estimators.

\subsubsection{Estimation of the number of factors in a dynamic panel model}
To investigate the performance of information criteria to select the number of factors, we have considered the following model in the main body:
\begin{eqnarray*}
 y_{it} &=& \mu_{t}+\alpha y_{i,t-1}+\beta x_{it}+\eps_{it}, \notag \\
\eps_{it} &=& \kappa_i + \bm{f}_{est,t}'\bmg{\lambda}_i + v_{it}. 
\end{eqnarray*}
The complete results including the cases where $x_{it}$ is endogenous and strictly exogenous are provided in Table \ref{tbl_apdx_dynamic7}. The results for strictly exogenous case are qualitatively similar to those with an endogenous case. AIC does not perform well in most cases. BIC and HQIC perform well when $\alpha=0.2$. When $\alpha=0.8$, they tend to underestimate the number of factors for small $N$, in particular BIC with $m_{est}^0=2$ and $N=200, 500$, and HQIC performs better than BIC in these cases. 

\subsection{Dynamic panel data model with serially correlated errors} \label{sec_MC_dynamic_MA}
In Sections \ref{sec_MC_static2} and \ref{sec_MC_dynamic}, only the static model has serially correlated errors. Since the model of Section \ref{sec4} allows for dynamics and serially correlated errors at the same time, we also consider a dynamic model whose idiosyncratic error follows a moving average process.

\subsubsection{Data generating process}
The data are generated as follows:
\begin{eqnarray}
y_{it} &=&\mu _{t}+\alpha y_{i,t-1}+\beta x_{it}+\gamma w_{i}+\bm{f}_{est,t}^{\prime }\bmg{\lambda }_{i}+\zeta_{it},\text{ \ \ \ \ \ \ \ \ \ }(t=1,...,T), \label{DGP_dynamic_MA}  \\
x_{it} &=&\mu _{x,t}+\rho x_{i,t-1}+\tau_{x,\eta }\bm{f}_{est,t}^{\prime }\bmg{\lambda }_{i}+\tau_{x,v}v_{it}+r_{it},   \notag \\
w_{i} &=& \mu _{w}+\tau_{w,\eta }\bmg{\iota }_{m}^{\prime }\bmg{\lambda }_{i}+s_{i}, \notag \\
\zeta_{it} &=& v_{it} + \psi_1 v_{i,t-1} + \cdots + \psi_{t-1} v_{i1} \notag
\end{eqnarray}
where $v_{it}$, $r_{it}$ and $s_i$ are as in (\ref{DGP_dynamic}). We consider two moving average processes, MA(1) with $\psi_1 = 0.7$ and MA(2) with $(\psi_1, \psi_2) = (0.7, 0.5)$, and we set $\psi_j = 0$ for $j > q$, where $q \in \{1,2\}$ is the order of the process. As in (\ref{eq_zeta}), the moving average part starts at $t=1$, so that $\zeta_{it}$ does not depend on innovations before $t=1$. The initial conditions are generated as in Section \ref{apdxE}, where $y_{i0}$ depends on innovations before $t=1$ but not on $v_{i1},...,v_{iT}$, as Assumption \ref{assINI-Y} requires. The parameter values, the factors, the distribution of $\bm{z}_i$ and the sample sizes are the same as in Section \ref{sec6} of the main body. The variances $\sigma_r^2$ and $\sigma_s^2$ are obtained from (\ref{sig2_r}) and (\ref{sig2_s}) with $SNR=6$, $VR=1$ and $RS=0.5$, where the SNR is defined by (\ref{defSNR}), which uses $\Var(\zeta_{it})$ in place of $\Var(v_{it})$.

The ML estimator is computed with $\psi_{q+1} = \cdots = \psi_{T-1} = 0$ imposed, where $q$ is the true order, so that $\psi_1,...,\psi_q$ are estimated together with the other parameters. As in Section \ref{sec6}, the numerical optimization is started from the OLS estimates of $\bmg{\delta}$, and the starting value of $(\psi_1,...,\psi_q)$ is obtained as described in Section \ref{sec_algo}. We do not compute the GMM estimators of \citet*{Ahn_Lee_Schmidt_2013}, since their moment conditions are not valid when $\zeta_{it}$ is serially correlated. As in Section \ref{sec_MC_dynamic}, we consider endogenous and strictly exogenous $x_{it}$ and $m_{est} \in \{1,2\}$, and we report the same statistics as in Section \ref{sec6}, based on 2,000 replications.

\subsubsection{Results}
The simulation results are provided in Tables \ref{tbl_apdx_dynamic_MA1} and \ref{tbl_apdx_dynamic_MA2}. With MA(1) errors, the results are qualitatively similar to those without serial correlation in Tables \ref{tbl_apdx_dynamic1}--\ref{tbl_apdx_dynamic4}. The ML estimator has little bias, and its SD decreases as $N$ increases. The empirical sizes based on the asymptotic distribution range from $6.7\%$ to $17.5\%$ for $N=200$ and from $4.5\%$ to $7.7\%$ for $N=1000$, and the bootstrap gives sizes between $2.9\%$ and $8.2\%$.

With MA(2) errors, the same holds when $x_{it}$ is strictly exogenous. In contrast, a larger $N$ is needed when $x_{it}$ is endogenous. For $N=200$, the ML estimator of $\beta$ is biased toward zero and its SD is large. For example, when $\alpha=0.2$ and $m_{est}=1$, its mean is $0.747$ for the true value $0.8$, and its SD is $0.208$ compared with $0.077$ without serial correlation. The empirical sizes range from $12.2\%$ to $27.6\%$, and those based on the bootstrap range from $6.4\%$ to $11.2\%$. However, these problems become smaller as $N$ increases. For $N=1000$, the bias is at most $0.002$ in absolute value and the empirical sizes range from $5.8\%$ to $9.1\%$, although the SD for $\beta$, which is about $0.05$, is still larger than without serial correlation.

\newpage

\subsection{Details of Monte Carlo design} \label{apdxE}
\subsubsection{Unified expression}
In the Monte Carlo simulation, we considered three data generating processes: a static model with serially correlated errors given in (\ref{DGP_static}), a dynamic model with serially uncorrelated errors given in (\ref{DGP_dynamic}) and a dynamic model with serially correlated errors given in (\ref{DGP_dynamic_MA}). These three designs can be expressed in a unified way as
\begin{eqnarray}
y_{it} &=&\mu _{t}+\alpha y_{i,t-1}+\beta x_{it}+\gamma w_{i}+\bm{f}_{t}^{\prime }\bmg{\eta }_{i}+\zeta_{it},\text{ \ \ \ \ \ \ \ \ \ }(t=1,...,T), \label{DGP_general} \\
x_{it} &=&\mu _{x,t}+\rho x_{i,t-1}+\tau_{x,\eta }\bm{f}_{t}^{\prime }\bmg{\eta }_{i}+\tau_{x,v}v_{it}+r_{it}, \notag   \\
w_{i} &=& \mu _{w}+\tau_{w,\eta }\bmg{\iota }_{m}^{\prime }\bmg{\eta }_{i}+s_{i}, \notag  \\
\zeta_{it} &=& v_{it} + \psi_1 v_{i,t-1} + \cdots + \psi_{t-1} v_{i1}. \notag 
\end{eqnarray}
The static model (\ref{DGP_static}) can be obtained by setting $\alpha=0$ and $\gamma=0$, with $w_i$ excluded from $\bm{z}_i$, and the dynamic model (\ref{DGP_dynamic}) can be obtained by setting $\psi_1=\cdots=\psi_{T-1}=0$ with $\bm{f}_t=\bm{f}_{est,t}$ and $\bmg{\eta}_i=\bmg{\lambda}_i$. The dynamic model (\ref{DGP_dynamic_MA}) can be obtained in the same way, with $\psi_{q+1}=\cdots=\psi_{T-1}=0$ in place of $\psi_1=\cdots=\psi_{T-1}=0$. 

\subsubsection{Data generation}
In covariance structure analysis, multivariate kurtosis of observations $\bm{z}_i$ is an underlying key parameter that controls the deviation from multivariate normality where $\bm{z}_i$ denotes $\bm{z}_i = \left( y_{i1},...,y_{iT},x_{i1},...,x_{iT} \right)'$ for (\ref{DGP_static}) and $\bm{z}_i = \left( y_{i1},...,y_{iT},y_{i0},x_{i1},...,x_{iT},w_i \right)'$ for (\ref{DGP_dynamic}) and (\ref{DGP_dynamic_MA}). However, if data are generated according to the regression form (\ref{DGP_general}), it is difficult to control the multivariate kurtosis of $\bm{z}_{i}$. Hence, we generate data as follows:
\begin{equation*}
\bm{z}_{i} = \bm{H}_{zz,i}^{1/2} \left( \bmg{\theta}^{0} \right)\bm{z}_{i}^{\ast}
\end{equation*}
where $\bm{H}_{zz,i}$ will be given by (\ref{H_zz_i}) below and $\bm{z}_{i}^{\ast}$ is a random vector that determines the distribution of $\bm{z}_i$. Specifically, for generation of $\bm{z}_{i}^{\ast},$ we follow  \citet{Yanagihara_2007} and generate it as $\bm{z}_{i}^{\ast} = \varkappa_{i}\bm{C}_{z^{\ast}}^{\prime}\bm{h}_{i}$, where $\bm{C}_{z^{\ast}}$ is the $(p+1)\times p$ matrix given below, which satisfies $\bm{C}_{z^{\ast}}^{\prime }\bm{C}_{z^{\ast}}=\bm{I}_{p}$, and $\bm{h}_{i}=\left( h_{i1},...,h_{i,p+1}\right)^{\prime }$. For the distribution of $\bm{h}_i$, we consider $\chi^{2}$ distribution as follows:
\begin{eqnarray*}
&&   h_{ij} \sim \left( \chi_{4}^{2} - 4\right) /\sqrt{8},\qquad \varkappa_{i}=\sqrt{6/\chi _{8}^{2}}, \label{eq46} \\
&& \bm{C}_{z^{\ast}} = \left[ 
\begin{array}{c}
\bm{I}_{p} \\ 
\bmg{\iota }_{p}^{\prime }
\end{array}
\right] \left( \bm{I}_{p}+\bmg{\iota }_{p}\bmg{\iota }_{p}^{\prime}\right)^{-1/2},\,\ \left( \kappa _{4}=\frac{4.5p^{2}}{p+1}+\frac{p\left(p+2\right) }{2}\right)   \label{eq47b}
\end{eqnarray*}
where $\kappa _{4}$ denotes the multivariate excess kurtosis, that is, the multivariate kurtosis of \citet{Mardia_1970} minus its value $p(p+2)$ under normality. Since $\varkappa_{i}$ and $\bm{h}_i$ are independent, $E(\varkappa_{i}^2) = 1$ and the elements of $\bm{h}_i$ are independent with mean zero and variance one, we have $E(\bm{z}_{i}^{\ast}) = \bm{0}$ and $\Var(\bm{z}_{i}^{\ast}) = \bm{I}_p$, so that $\Var(\bm{z}_i) = \bm{H}_{zz,i}(\bmg{\theta}^{0})$. The values $\varsigma_1,...,\varsigma_N$ in $\sigma_{v,it}^2 = \varsigma_i \varpi_t$ are drawn once for each design and kept fixed across the replications. They are recentered so that their average over $i$ is one, that is, $\varsigma_i$ is replaced by $\varsigma_i - N^{-1}\sum_{j=1}^{N}\varsigma_j + 1$, so that $\bar{\bmg{\Sigma}}_{vv} = \diag(\varpi_1,...,\varpi_T)$ in (\ref{defSNR}) below.

\subsubsection{VAR expression and initial conditions}
To derive $\bm{H}_{zz,i}$, which is the model-implied covariance matrix of $\bm{z}_i$, note that the model (\ref{DGP_general}) can be written as a panel VAR(1) model as follows 
\begin{eqnarray*}
\left[ 
\begin{array}{c}
y_{it} \\ 
x_{it}
\end{array}
\right] &=& \left[ 
\begin{array}{c}
\mu_{t}+\beta \mu_{x,t} \\ 
\mu_{x,t}
\end{array}
\right] +\left[ 
\begin{array}{cc}
\alpha & \beta \rho \\ 
0 & \rho
\end{array}
\right] \left[ 
\begin{array}{c}
y_{i,t-1} \\ 
x_{i,t-1}
\end{array}
\right] +\left[ 
\begin{array}{c}
\gamma \\ 
0
\end{array}
\right] w_{i} \\
&& \qquad +\left[ 
\begin{array}{c}
 1+\tau_{x,\eta }\beta  \\ 
\tau_{x,\eta }
\end{array}
\right] \bm{f}_{t}^{\prime }\bmg{\eta }_{i}+\left[ 
\begin{array}{c}
\left( 1+\tau_{x,v} \beta \right) v_{it} + \beta r_{it} \\ 
\tau_{x,v}v_{it} + r_{it}
\end{array}
\right] + \left[
\begin{array}{c}
\psi_1 v_{i,t-1} + \cdots + \psi_{t-1} v_{i1} \\
0
\end{array}
\right] .
\end{eqnarray*}
We rewrite this as 
\begin{eqnarray*}
\bm{p}_{it} =\bmg{\mu }_{p,t}+\bm{A} \bm{p}_{i,t-1}+\bm{a}_{\gamma}w_{i}+\bm{G}_{t}\bmg{\eta }_{i}+\bm{e}_{it} 
\end{eqnarray*}
where
\begin{eqnarray*}
\bm{p}_{it} &=& \left[ 
\begin{array}{c}
y_{it} \\ 
x_{it}
\end{array}
\right], \quad \bm{A}=\left[ 
\begin{array}{cc}
\alpha & \beta \rho \\ 
0 & \rho
\end{array}
\right], \quad \bm{a}_{\gamma}=\left[ 
\begin{array}{c}
\gamma \\ 
0 
\end{array}
\right], \quad \bm{G}_{t} = \left[ 
\begin{array}{c}
1+\tau_{x,\eta }\beta \\ 
\tau_{x,\eta }
\end{array}
\right] \bm{f}_{t}^{\prime }=\bmg{\pi }_{\eta }\bm{f}_{t}^{\prime }, \quad  \\
\bm{e}_{it} &=&\left[ 
\begin{array}{c}
\left( 1+\tau_{x,v}\beta \right) v_{it}+\beta r_{it} + \sum_{j=1}^{t-1} \psi_j v_{i,t-j} \\ 
\tau_{x,v}v_{it}  + r_{it}
\end{array}
\right] =\bmg{\pi }_{v}v_{it} +  \bmg{\pi }_{r}r_{it} +  \sum_{j=1}^{t-1}  \bmg{\pi }_{v,j }v_{i,t-j}, \\
\bmg{\pi }_{\eta }&=&\left[ 
\begin{array}{c}
1+\tau_{x,\eta }\beta \\ 
\tau_{x,\eta }
\end{array}
\right], \quad
\bmg{\pi }_{v} =\left[ 
\begin{array}{c}
1+\tau_{x,v}\beta \\ 
\tau_{x,v}
\end{array}
\right] , \text{ \ \ \ }\bmg{\pi }_{r}=\left[ 
\begin{array}{c}
\beta \\ 
1
\end{array}
\right], \quad \bmg{\pi }_{v,j}=\left[ 
\begin{array}{c}
\psi_j \\ 
0
\end{array}
\right], (j=1,...,t-1).
\end{eqnarray*}
Using $w_{i} = \mu _{w}+\tau_{w,\eta }\bmg{\iota }_{m}^{\prime }\bmg{\eta }_{i}+s_{i}$, we have
\begin{eqnarray*}
\bm{p}_{it} &=& \left(\bmg{\mu }_{p,t} + \mu_w \bm{a}_{\gamma} \right) + \bm{A} \bm{p}_{i,t-1} + \left( \bm{G}_{t} +  \tau_{w, \eta} \bm{a}_{\gamma} \bmg{\iota}_m' \right)\bmg{\eta }_{i} + \bm{e}_{it} + \bm{a}_{\gamma} s_i \\
&=& \widetilde{\bmg{\mu}}_{p,t} + \bm{A} \bm{p}_{i,t-1} + \widetilde{\bm{G}}_t \bmg{\eta}_i + \bm{e}_{it} + \bm{a}_{\gamma} s_i
\end{eqnarray*}
where
\begin{eqnarray*}
\widetilde{\bm{G}}_{t} &=& \bm{G}_{t} + \tau_{w,\eta} \bm{a}_{\gamma } \bmg{\iota }_{m}^{\prime } = \bmg{\pi }_{\eta} \bm{f}_{t}^{\prime } + \tau_{w,\eta} \bm{a}_{\gamma } \bmg{\iota }_{m}^{\prime } = \left[ 
\begin{array}{c}
\left( 1+\beta \tau_{x,\eta} \right) \bm{f}_{t}^{\prime }+\gamma \tau_{w,\eta} \bmg{\iota }_{m}^{\prime } \\ 
\tau_{x,\eta} \bm{f}_{t}^{\prime }
\end{array}
\right]. 
\end{eqnarray*}

\bigskip 

Suppose that initial conditions are generated as
\begin{eqnarray}
\bm{p}_{i0} = \left[ 
\begin{array}{c}
y_{i0} \\ 
x_{i0}
\end{array}
\right] &=& \bmg{\mu }_{p_0} + \left( \bm{I}_{2} - \bm{A} \right)^{-1} \bmg{\pi }_{\eta} \bm{f}_{0}^{\prime } \bmg{\eta }_{i} + \left( \bm{I}_{2} - \bm{A} \right)^{-1} \bm{a}_{\gamma} w_i + \bmg{\nu}_{i0} \\
&=&  \widetilde{\bmg{\mu }}_{p_0} + \bm{C}_{p_0}^{\eta}\bmg{\eta }_{i} + \bm{c}_{p_0}^{s} s_{i} + \bmg{\nu}_{i0}  \label{p0}
\end{eqnarray}
where 
\begin{eqnarray*}
\widetilde{\bmg{\mu }}_{p_0} &=& \bmg{\mu }_{p_0} + \left( \bm{I}_{2} - \bm{A} \right)^{-1} \bm{a}_{\gamma} \mu_w, \\
\bm{C}_{p_0}^{\eta} &=&  \left( \bm{I}_{2} - \bm{A} \right)^{-1} \left( \bmg{\pi }_{\eta} \bm{f}_{0}^{\prime } + \tau_{w,\eta} \bm{a}_{\gamma } \bmg{\iota }_{m}^{\prime }  \right) = \left( \bm{I}_{2} - \bm{A} \right)^{-1}  \left[ 
\begin{array}{c}
\left( 1+\beta \tau_{x,\eta} \right) \bm{f}_{0}^{\prime }+\gamma \tau_{w,\eta} \bmg{\iota }_{m}^{\prime } \\ 
\tau_{x,\eta} \bm{f}_{0}^{\prime }
\end{array}
\right] , \\
\bm{c}_{p_0}^{s} &=&  \left( \bm{I}_{2} - \bm{A} \right)^{-1} \bm{a}_{\gamma}, \\
\bmg{\nu}_{i0}  &=& \sum_{j=0}^{S}\bm{A}^{j} \check{\bm{e}}_{i,-j} =   \sum_{j=0}^{S}\bm{A}^{j} \bmg{\pi }_{v} \check{v}_{i,-j} + \sum_{j=0}^{S}\bm{A}^{j} \bmg{\pi }_{r}\check{r}_{i,-j}   = \bmg{\nu }_{i0}^{v} + \bmg{\nu }_{i0}^{r} 
\end{eqnarray*}
with $ \check{\bm{e}}_{i,-j} = \bmg{\pi }_{v} \check{v}_{i,-j}  + \bmg{\pi }_{r}\check{r}_{i,-j} $ and 
\begin{eqnarray*}
E\left( \check{v}_{i,-j}\right) &=& 0, \quad \Var\left( \check{v}_{i,-j}\right) = \Var\left( v_{i1} \right) = \sigma_{v,i1}^2, \qquad (j=0,...,S), \\
E\left( \check{r}_{i,-j}\right) &=& 0, \quad \Var\left( \check{r}_{i,-j}\right) = \Var\left( r_{i1} \right) = \sigma_{r}^2, \qquad (j=0,...,S), 
\end{eqnarray*}
and the random variables $\bmg{\eta}_i$, $v_{it}$, $r_{it}$, $s_i$, $\check{v}_{i,-j}$ and $\check{r}_{i,-j}$ are mutually independent. In the simulations, we set $\bm{f}_{0} = \bm{f}_{1}$ and $S = 10$. Then, we have $E\left( \bmg{\nu }_{i0}\right) = \bm{0} $ and 
\begin{eqnarray}
\Var\left( \bmg{\nu }_{i0} \right)  
&=&\sigma _{v,i1}^{2}\left( \sum_{j=0}^{S}\bm{A}^{j} \bmg{\pi }_{v} \bmg{\pi }_{v}^{\prime }\bm{A}^{j\prime }\right) +\sigma_{r}^{2}\left( \sum_{j=0}^{S}\bm{A}^{j} \bmg{\pi }_{r} \bmg{\pi }_{r}^{\prime } \bm{A}^{j\prime }\right)  \\
&=&\sigma _{v,i1}^{2} \bmg{\Upsilon }_{v} + \sigma _{r}^{2} \bmg{\Upsilon }_{r}  = \bmg{\Sigma }_{\nu_{0}\nu _{0},i}.
\end{eqnarray}

\subsubsection{Variance and covariances}
To derive the expression of $\bm{H}_{zz,i}(\bmg{\theta})$, note that the equations for $y_{it}$ and $x_{it}$ can be written as
\begin{eqnarray}
\bm{B}_{\alpha }\bm{y}_{i} &=&\bmg{\mu}+\alpha y_{i0}\bm{i}_{T,1}+\beta \bm{x}_{i} + \gamma \bmg{\iota}_T w_i + \bm{F} \bmg{\eta}_{i} + \bmg{\Pi} \bm{v}_{i}, \label{By} \\
\bm{B}_{\rho }\bm{x}_{i} &=& \bmg{\mu}_{x}+\rho x_{i0} \bm{i}_{T,1}+\tau_{x,\eta }\bm{F} \bmg{\eta }_{i} + \tau_{x,v} \bm{v}_{i} + \bm{r}_{i} \label{Bx}
\end{eqnarray}
where $\bm{y}_i=(y_{i1},...,y_{iT})'$, $\bm{x}_i=(x_{i1},...,x_{iT})'$, $\bmg{\mu}=(\mu_{1},...,\mu_{T})'$, $\bmg{\mu}_x=(\mu_{x,1},...,\mu_{x,T})'$, $\bm{i}_{T,1}=(1,0,...,0)'$, $\bm{r}_{i} = \left( r_{i1},...,r_{iT}\right)^{\prime }$ and
\begin{eqnarray*}
\bm{B}_{\alpha} = \left[ 
\begin{array}{cccc}
1 &  &  & \bm{0} \\ 
-\alpha & 1 &  &  \\ 
& \ddots & \ddots &  \\ 
\bm{0} &  & -\alpha & 1
\end{array}
\right], \qquad \bm{B}_{\rho} = \left[ 
\begin{array}{cccc}
1 &  &  & \bm{0} \\ 
-\rho & 1 &  &  \\ 
& \ddots & \ddots &  \\ 
\bm{0} &  & -\rho & 1
\end{array}
\right].
\end{eqnarray*}
From (\ref{Bx}), we have
\begin{equation}
\bm{x}_{i}=\bm{B}_{\rho }^{-1}\bmg{\mu }_{x}+\rho x_{i0}\bm{B}_{\rho }^{-1}\bm{i}_{T,1}+\tau _{x,\eta }\bm{B}_{\rho }^{-1}\bm{F}\bmg{\eta }_{i}+\tau _{x,v}\bm{B}_{\rho }^{-1}\bm{v}_{i}+\bm{B}_{\rho }^{-1}\bm{r}_{i} \label{x2}
\end{equation}
Using (\ref{p0}) and $\rho x_{i0}\bm{B}_{\rho }^{-1}\bm{i}_{T,1}=\left[ \bm{0},  \rho \bm{B}_{\rho }^{-1}\bm{i}_{T,1}\right] \bm{p}_{i0} = \bm{C}_{x}^{\nu _{0}}\bm{p}_{i0} $, we have
\begin{eqnarray}
\bm{x}_{i} &=& \bm{B}_{\rho }^{-1}\bmg{\mu }_{x}+\bm{C}_{x}^{\nu _{0}}\bm{p}_{i0}+\tau _{x,\eta }\bm{B}_{\rho }^{-1}\bm{F}\bmg{\eta }_{i}+\tau _{x,v}\bm{B}_{\rho }^{-1}\bm{v}_{i}+\bm{B}_{\rho }^{-1}\bm{r}_{i} \notag \\
&=&\bm{B}_{\rho }^{-1}\bmg{\mu }_{x}+\bm{C}_{x}^{\nu _{0}}\left( \widetilde{\bmg{\mu}}_{p_0}+ \bm{C}_{p_0}^{\eta} \bmg{\eta }_{i}+\bmg{\nu }_{i0}\right) +\tau _{x,\eta }\bm{B}_{\rho }^{-1}\bm{F}\bmg{\eta }_{i}+\tau _{x,v}\bm{B}_{\rho }^{-1}\bm{v}_{i}+\bm{B}_{\rho }^{-1}\bm{r}_{i} \notag \\
&=&\widetilde{\bmg{\mu}}_{x}+\bm{C}_{x}^{\eta }\bmg{\eta }_{i}+\bm{C}_{x}^{v}\bm{v}_{i}+\bm{C}_{x}^{r}\bm{r}_{i}+\bm{C}_{x}^{\nu _{0}}\bmg{\nu }_{i0} \label{DGP_x_def}
\end{eqnarray}
where%
\begin{eqnarray*}
\widetilde{\bmg{\mu}}_{x} &=&\bm{B}_{\rho }^{-1}\bmg{\mu }_{x}+\bm{C}_{x}^{\nu _{0}}\widetilde{\bmg{\mu}}_{p_0}, \\
\bm{C}_{x}^{\nu _{0}} &=&\left[ 
\begin{array}{ll}
\bm{0} & \rho \bm{B}_{\rho }^{-1}\bm{i}_{T,1}
\end{array}
\right],  \\
\bm{C}_{x}^{\eta } &=&\bm{C}_{x}^{\nu _{0}} \bm{C}_{p_0}^{\eta} + \tau_{x,\eta }\bm{B}_{\rho }^{-1}\bm{F}, \\
\bm{C}_{x}^{v} &=&\tau _{x,v}\bm{B}_{\rho }^{-1}, \\
\bm{C}_{x}^{r} &=&\bm{B}_{\rho }^{-1}.
\end{eqnarray*}
The term $\bm{C}_{x}^{\nu _{0}}\bm{c}_{p_0}^{s} s_i$ does not appear in $\bm{x}_i$, because the second element of $\bm{c}_{p_0}^{s} = ( \bm{I}_{2} - \bm{A} )^{-1} \bm{a}_{\gamma}$ is zero.
Next, from (\ref{By}), we have
\begin{equation}
\bm{y}_{i}=\bm{B}_{\alpha }^{-1}\bmg{\mu}+\alpha y_{i0}\bm{B}_{\alpha }^{-1}\bm{i}_{T,1}+\beta \bm{B}_{\alpha }^{-1}\bm{x}_{i}+\gamma \bm{B}_{\alpha }^{-1}\bmg{\iota }_{T}w_{i}+\bm{B}_{\alpha }^{-1}\bm{F} \bmg{\eta }_{i}+\bm{B}_{\alpha }^{-1}\bmg{\Pi} \bm{v}_{i}. \label{y2}
\end{equation}
Then, by substituting (\ref{x2}) into (\ref{y2}), and using
\begin{eqnarray*}
y_{i0} \alpha \bm{B}_{\alpha }^{-1}\bm{i}_{T,1}+x_{i0} \rho \beta \bm{B}_{\alpha }^{-1}\bm{B}_{\rho }^{-1}\bm{i}_{T,1} &=&\left[ 
\begin{array}{ll}
\alpha \bm{B}_{\alpha }^{-1}\bm{i}_{T,1} & \rho \beta \bm{B}_{\alpha }^{-1}\bm{B}_{\rho }^{-1}\bm{i}_{T,1}
\end{array}
\right] \left[ 
\begin{array}{c}
y_{i0} \\ 
x_{i0}
\end{array}
\right] =\bm{C}_{y}^{\nu _{0}}\bm{p}_{i0} \\
&=&  \bm{C}_{y}^{\nu _{0}}\widetilde{\bmg{\mu}}_{p_{0}} + \bm{C}_{y}^{\nu _{0}} \bm{C}_{p_0}^{\eta}\bmg{\eta }_{i} + \bm{C}_{y}^{\nu _{0}}\bm{c}_{p_0}^{s} s_{i} +\bm{C}_{y}^{\nu _{0}}\bmg{\nu }_{i0}
\end{eqnarray*}
we have%
\begin{eqnarray*}
\bm{y}_{i} &=&\left( \bm{B}_{\alpha }^{-1}\bmg{\mu}+\beta \bm{B}_{\alpha }^{-1}\bm{B}_{\rho }^{-1}\bmg{\mu }_{x}+\gamma \bm{B}_{\alpha }^{-1}\bmg{\iota }_{T}\mu _{w}+\bm{C}_{y}^{\nu _{0}}\widetilde{\bmg{\mu}}_{p_{0}}\right) \\
&& +\left( \tau _{x,\eta }\beta \bm{B}_{\alpha }^{-1}\bm{B}_{\rho }^{-1}\bm{F}+\bm{B}_{\alpha }^{-1}\bm{F} + \tau _{w,\eta } \gamma \bm{B}_{\alpha }^{-1}\bmg{\iota }_{T} \bmg{\iota }_{m}^{\prime }+\bm{C}_{y}^{\nu _{0}} \bm{C}_{p_0}^{\eta} \right) \bmg{\eta }_{i} \\
&&+\left( \tau _{x,v}\beta \bm{B}_{\alpha }^{-1}\bm{B}_{\rho }^{-1}+\bm{B}_{\alpha }^{-1}\bmg{\Pi }\right) \bm{v}_{i}+\beta \bm{B}_{\alpha }^{-1}\bm{B}_{\rho }^{-1}\bm{r}_{i} + \gamma \bm{B}_{\alpha }^{-1}\bmg{\iota }_{T}s_{i} + \bm{C}_{y}^{\nu _{0}}\bm{c}_{p_0}^{s} s_{i} + \bm{C}_{y}^{\nu _{0}}\bmg{\nu }_{i0} \\
&=&\widetilde{\bmg{\mu}}_{y}+\bm{C}_{y}^{\eta }\bmg{\eta }_{i}+\bm{C}_{y}^{v}\bm{v}_{i}+\bm{C}_{y}^{r}\bm{r}_{i}+\bm{c}_{y}^{s} s_{i} + \bm{C}_{y}^{\nu _{0}}\bmg{\nu }_{i0}
\end{eqnarray*}
where
\begin{eqnarray*}
\widetilde{\bmg{\mu}}_{y} &=& \bm{B}_{\alpha }^{-1}\bmg{\mu}+\beta \bm{B}_{\alpha }^{-1}\bm{B}_{\rho }^{-1}\bmg{\mu }_{x}+\gamma \bm{B}_{\alpha }^{-1}\bmg{\iota }_{T}\mu _{w}+\bm{C}_{y}^{\nu _{0}}\widetilde{\bmg{\mu}}_{p_{0}}, \\
\bm{C}_{y}^{\eta } &=& \tau _{x,\eta }\beta \bm{B}_{\alpha }^{-1}\bm{B}_{\rho }^{-1}\bm{F}+\bm{B}_{\alpha }^{-1}\bm{F} + \tau_{w,\eta }\gamma \bm{B}_{\alpha }^{-1}\bmg{\iota }_{T} \bmg{\iota }_{m}^{\prime }+\bm{C}_{y}^{\nu _{0}} \bm{C}_{p_0}^{\eta}, \\
\bm{C}_{y}^{v} &=& \tau _{x,v}\beta \bm{B}_{\alpha }^{-1}\bm{B}_{\rho }^{-1}+\bm{B}_{\alpha }^{-1} \bmg{\Pi }, \\
\bm{C}_{y}^{r} &=& \beta \bm{B}_{\alpha }^{-1}\bm{B}_{\rho }^{-1}, \\
\bm{c}_{y}^{s} &=& \gamma \bm{B}_{\alpha }^{-1}\bmg{\iota }_{T} + \bm{C}_{y}^{\nu _{0}}\bm{c}_{p_0}^{s}, \\
\bm{C}_{y}^{\nu _{0}} &=&\left[ 
\begin{array}{ll}
\alpha \bm{B}_{\alpha }^{-1} \bm{i}_{T,1} & \rho \beta \bm{B}_{\alpha }^{-1}\bm{B}_{\rho }^{-1} \bm{i}_{T,1}
\end{array}
\right]. 
\end{eqnarray*}
Note that, using $\bmg{\nu }_{i0}=\bmg{\nu }_{i0}^{v}+\bmg{\nu }_{i0}^{r}$, we have
\begin{eqnarray*}
\bm{y}_{i} &=&\widetilde{\bmg{\mu}}_{y}+\bm{C}_{y}^{\eta }\bmg{\eta }_{i}+\bm{C}_{y}^{v}\bm{v}_{i}+\bm{C}_{y}^{r}\bm{r}_{i}+\bm{c}_{y}^{s}s_{i}+\left( \bm{C}_{y}^{\nu _{0}}\bmg{\nu }_{i0}^{v}+\bm{C}_{y}^{\nu _{0}}\bmg{\nu }_{i0}^{r} \right)  \\
&=&\widetilde{\bmg{\mu}}_{y}+\bm{C}_{y}^{\eta }\bmg{\eta }_{i}+\left( \bm{C}_{y}^{v}\bm{v}_{i}+\bm{C}_{y}^{\nu _{0}}\bmg{\nu }_{i0}^{v}\right) +\left( \bm{C}_{y}^{r}\bm{r}_{i}+\bm{C}_{y}^{\nu _{0}}\bmg{\nu }_{i0}^{r}\right) + \bm{c}_{y}^{s}s_{i}  \\
&=&\widetilde{\bmg{\mu}}_{y}+\bmg{\xi }_{i}^{\eta }+\bmg{\xi }_{i}^{v}+\bmg{\xi }_{i}^{r}+\bmg{\xi }_{i}^{s}
\end{eqnarray*}
where
\begin{eqnarray*}
\bmg{\xi }_{i}^{\eta } &=&\bm{C}_{y}^{\eta }\bmg{\eta }_{i}, \\
\bmg{\xi }_{i}^{v} &=& \bm{C}_{y}^{v}\bm{v}_{i}+\bm{C}_{y}^{\nu _{0}}\bmg{\nu }_{i0}^{v}, \\
\bmg{\xi }_{i}^{r} &=& \bm{C}_{y}^{r}\bm{r}_{i}+\bm{C}_{y}^{\nu _{0}}\bmg{\nu }_{i0}^{r}, \\
\bmg{\xi }_{i}^{s} &=& \bm{c}_{y}^{s}s_{i}.
\end{eqnarray*}

\bigskip 

Let us derive the model-implied variances and covariances. Using
\begin{eqnarray*}
\Var\left( \bmg{\xi }_{i}^{\eta }\right)  &=& \bm{C}_{y}^{\eta } \bmg{\Sigma }_{\eta \eta }\bm{C}_{y}^{\eta \prime } = \bm{V}_{\eta \eta}, \\
\Var\left( \bmg{\xi }_{i}^{v}\right)  &=& \bm{C}_{y}^{v} \bmg{\Sigma }_{vv,i} \bm{C}_{y}^{v \prime }+\sigma _{v,i1}^{2}\bm{C}_{y}^{\nu _{0}} \bmg{\Upsilon }_{v}\bm{C}_{y}^{\nu _{0}\prime }=\bm{V}_{vv,i}, \\
\Var\left( \bmg{\xi }_{i}^{r}\right)  &=&\sigma _{r}^{2}\left( \bm{C}_{y}^{r}\bm{C}_{y}^{r\prime }+\bm{C}_{y}^{\nu _{0}} \bmg{\Upsilon }_{r} \bm{C}_{y}^{\nu _{0}\prime }\right) =\sigma _{r}^{2}\bm{Q}_{rr}, \\
\Var\left( \bmg{\xi }_{i}^{s}\right)  &=&\sigma _{s}^{2} \bm{c}_{y}^{s} \bm{c}_{y}^{s \prime} = \sigma _{s}^{2}\bm{Q}_{ss}
\end{eqnarray*}
we have
\begin{equation*}
\Var\left( \bm{y}_{i}\right) =\bm{V}_{\eta \eta}+\bm{V}_{vv,i}+\sigma_{r}^{2}\bm{Q}_{rr}+\sigma _{s}^{2}\bm{Q}_{ss}
\end{equation*}
Also, using (\ref{DGP_x_def}), $y_{i0}=\bm{i}_{2,1}^{\prime }\bm{p}_{i0}$ with $\bm{i}_{2,1}=(1,0)'$ and $w_{i}=\tau _{w,\eta }\bmg{\iota }_{m}^{\prime }\bmg{\eta }_{i}+s_{i}$, we have
\begin{alignat*}{2}
\Var\left( \bm{x}_{i}\right)  &= \bmg{\Sigma}_{xx,i}  &&=  \bm{C}_{x}^{\eta }\bmg{\Sigma }_{\eta \eta }\bm{C}_{x}^{\eta \prime }+\bm{C}_{x}^{v}\bmg{\Sigma }_{vv,i}\bm{C}_{x}^{v\prime }+\sigma _{r}^{2}\bm{C}_{x}^{r}\bm{C}_{x}^{r\prime }+\bm{C}_{x}^{\nu _{0}}\bmg{\Sigma }_{\nu _{0}\nu_{0},i}\bm{C}_{x}^{\nu _{0}\prime }, \\
\Var\left( y_{i0}\right) & = {\sigma}_{y_0,i}^2   &&=  \bm{i}_{2,1}^{\prime }\left( \bm{C}_{p_0}^{\eta} \bmg{\Sigma }_{\eta \eta } \bm{C}_{p_0}^{\eta \prime} + \bmg{\Sigma }_{\nu_{0}\nu _{0},i} + \sigma_s^2 \bm{c}_{p_0}^{s} \bm{c}_{p_0}^{s \prime}    \right) \bm{i}_{2,1}, \\
\Var\left( w_{i}\right)  &=  \sigma_{w}^2   &&=   \tau_{w,\eta }^{2}\bmg{\iota }_{m}^{\prime }\bmg{\Sigma }_{\eta \eta }\bmg{\iota }_{m}+\sigma _{s}^{2}, \\
\Cov\left( \bm{x}_{i},y_{i0}\right)  &=  \bmg{\sigma}_{x y_0,i}  && =  \left[ \bm{C}_{x}^{\nu _{0}}\bmg{\Sigma }_{\nu _{0}\nu _{0},i}+\bm{C}_{x}^{\eta }\bmg{\Sigma }_{\eta \eta } \bm{C}_{p_0}^{\eta \prime} \right] \bm{i}_{2,1}, \\
\Cov\left( \bm{x}_{i},\bmg{\eta }_{i}\right) & = \bmg{\Sigma}_{x \eta} &&  =  \bm{C}_{x}^{\eta }\bmg{\Sigma }_{\eta \eta }, \\
\Cov\left( \bm{x}_{i},\bm{v}_{i}\right)  &= \bmg{\Sigma}_{xv,i}  && =  \bm{C}_{x}^{v}\bmg{\Sigma }_{vv,i} \\
\Cov\left( w_{i},\bm{x}_{i}\right)  &= \bmg{\sigma}_{wx}' &&= \tau _{w,\eta }\bmg{\iota }_{m}^{\prime } \bmg{\Sigma }_{\eta \eta } \bm{C}_{x}^{\eta \prime },  \\
\Cov\left( w_{i},y_{i0}\right)  &= \sigma_{wy_0} &&= \left( \tau _{w,\eta }\bmg{\iota }_{m}^{\prime}\bmg{\Sigma }_{\eta \eta } \bm{C}_{p_0}^{\eta \prime} + \sigma_s^2 \bm{c}_{p_0}^{s \prime}  \right)\bm{i}_{2,1}, \\
\Cov\left( y_{i0},\bmg{\eta }_{i}\right)  &= \bmg{\sigma}_{y_0 \eta}' &&= \bm{i}_{2,1}^{\prime } \bm{C}_{p_0}^{\eta} \bmg{\Sigma }_{\eta \eta }, \\
\Cov\left( w_{i},\bmg{\eta }_{i}\right)  &= \bmg{\sigma}_{w \eta}' &&= \tau _{w,\eta }\bmg{\iota }_{m}^{\prime }\bmg{\Sigma }_{\eta \eta }.
\end{alignat*}
Then, $\bm{H}_{zz,i}\left( \bmg{\theta}\right)$ is given by 
\begin{eqnarray}
\bm{H}_{zz,i}\left( \bmg{\theta}\right) &=& \bm{B}(\bmg{\delta})^{-1}\bmg{\Sigma}_{uu,i}\left( \bm{B}(\bmg{\delta})^{-1}\right)^{\prime }, \label{H_zz_i} 
\end{eqnarray}
where 
\begin{eqnarray*}
\bmg{\Sigma}_{uu,i} &=& \left[ 
\begin{array}{ccc}
\bmg{\Sigma}_{\eps \eps,i } &  \bmg{\Sigma}_{z_2\eps,i }'  \\ 
\bmg{\Sigma}_{z_2\eps,i } & \bmg{\Sigma}_{z_2z_2,i}   
\end{array}
\right], \quad \bmg{\Sigma}_{\eps \eps,i } =  \bm{F}\bmg{\Sigma}_{\eta \eta }\bm{F}^{\prime } + \bmg{\Pi} \bmg{\Sigma}_{vv,i}\bmg{\Pi} ' , \notag \\
\bmg{\Sigma}_{z_2 \eps,i} &=& \left[
\begin{array}{c}
\bmg{\sigma}_{y_0 \eta}'\bm{F}^{\prime } \\
\bmg{\Sigma}_{x\eta }\bm{F}^{\prime } +\bmg{\Sigma}_{xv,i}\bmg{\Pi}'  \\
\bmg{\sigma}_{w\eta }'\bm{F}^{\prime } \\
\end{array}
\right], \quad \bmg{\Sigma}_{z_2 z_2,i} =  \left[
\begin{array}{ccc}
\sigma_{y_0,i}^2 & * & * \\
\bmg{\sigma}_{xy_0,i} & \bmg{\Sigma}_{xx,i} & * \\
{\sigma}_{wy_0} & \bmg{\sigma}_{wx}' & {\sigma}_{w}^2 \\
\end{array}
\right]. \notag
\end{eqnarray*}

\bigskip
\noindent Now, let us derive the formula to compute $\sigma_r^2$ and $\sigma_s^2$. For this, let signal-to-noise ratio (SNR) be given by
\begin{eqnarray}
SNR &=& \frac{\frac{1}{NT}\sum_{i=1}^{N}\sum_{t=1}^{T}\left( \Var\left( y_{it}|\bmg{\eta }_{i}\right) -\Var\left( \zeta _{it}\right) \right) }{\frac{1}{NT}\sum_{i=1}^{N}\sum_{t=1}^{T}\Var\left( \zeta_{it}\right) } \notag \\
&=& \frac{\frac{1}{T} \tr \left[ \bm{\bar{V}}_{vv}\right] +\sigma _{r}^{2}\frac{1}{T} \tr \left[ \bm{Q}_{rr}\right] +\sigma _{s}^{2}\frac{1}{T} \tr \left[ \bm{Q}_{ss} \right] - \frac{1}{T} \tr \left[ \bmg{\Pi} \bar{\bmg{\Sigma}}_{vv}\bmg{\Pi }^{\prime }\right] }{\frac{1}{T} \tr \left[ \bmg{\Pi} \bar{\bmg{\Sigma}}_{vv}\bmg{\Pi }^{\prime } \right] } \label{defSNR}
\end{eqnarray}
where $\bm{\bar{V}}_{vv}=N^{-1}\sum_{i=1}^{N}\bm{V}_{vv,i}$ and $\bmg{\bar{\Sigma}}_{vv}=N^{-1}\sum_{i=1}^{N} \bmg{\Sigma }_{vv,i}.$
From this, we have
\begin{equation}
 \sigma _{r}^{2} \tr \left[ \bm{Q}_{rr}\right] +\sigma _{s}^{2} \tr \left[ \bm{Q}_{ss} \right] = \tr \left[ \bmg{\Pi} \bar{\bmg{\Sigma}}_{vv} \bmg{\Pi }^{\prime } \right] \left( SNR + 1 \right) - \tr \left[ \bar{\bm{V}}_{vv} \right]. \label{SNR2}
\end{equation}
Next, define the ratio
\begin{equation*}
RS =\frac{ \sigma _{r}^{2} \tr \left[ \bm{Q}_{rr}\right] }{ \sigma _{r}^{2} \tr \left[\bm{Q}_{rr}\right] + \sigma _{s}^{2}\tr \left[ \bm{Q}_{ss} \right] }. 
\end{equation*}
From this, we have
\begin{equation}
\sigma _{s}^{2} \tr \left[ \bm{Q}_{ss} \right] =\sigma _{r}^{2} \frac{\left(1-RS \right) }{RS } \tr \left[ \bm{Q}_{rr} \right]. \label{sig2_rs}
\end{equation}
Combining (\ref{SNR2}) and (\ref{sig2_rs}), we have
\begin{eqnarray}
\sigma _{r}^{2} &=&RS \frac{ \tr \left[ \bmg{\Pi} \bar{\bmg{\Sigma}}_{vv} \bmg{\Pi }^{\prime } \right] \left( SNR+1 \right) - \tr \left[ \bar{\bm{V}}_{vv} \right] }{ \tr \left[ \bm{Q}_{rr} \right] }, \label{sig2_r} \\
\sigma _{s}^{2} &=&\left( 1-RS \right) \frac{ \tr \left[ \bmg{\Pi} \bar{\bmg{\Sigma}}_{vv} \bmg{\Pi }^{\prime } \right] \left( SNR+1 \right) - \tr \left[ \bar{\bm{V}}_{vv} \right] }{ \tr \left[ \bm{Q}_{ss} \right] }. \label{sig2_s}
\end{eqnarray}

\noindent Next, averaging $\Var\left( \bm{y}_{i}\right) =\bm{V}_{\eta \eta} + \bm{V}_{vv,i} + \sigma _{r}^{2}\bm{Q}_{rr} + \sigma _{s}^{2}\bm{Q}_{ss}$ over $i$ gives
\begin{equation*}
\bar{\bm{V}}_{yy} \equiv \frac{1}{N}\sum_{i=1}^{N}\Var\left( \bm{y}_{i}\right) = \bm{V}_{\eta \eta } + \bm{\bar{V}}_{vv} + \sigma_{r}^{2}\bm{Q}_{rr} + \sigma _{s}^{2} \bm{Q}_{ss}.
\end{equation*}
We define the factor-to-noise ratio as
\begin{equation}
VR = \frac{ \tr \left[ \bm{V}_{\eta \eta }\right] }{ \tr \left[ \bm{\bar{V}}_{vv} \right] + \sigma _{r}^{2} \tr \left[ \bm{Q}_{rr} \right] +\sigma _{s}^{2} \tr \left[ \bm{Q}_{ss} \right]} = \frac{ \tr \left[ \bm{V}_{\eta \eta }\right] }{ \tr \left[ \bmg{\Pi} \bar{\bmg{\Sigma}}_{vv} \bmg{\Pi }^{\prime }\right] \left( SNR+1\right) }  \label{eq:VRdef}
\end{equation}
where we used (\ref{SNR2}). 
If we let $\bmg{\Sigma }_{\eta \eta }=c_{\eta \eta } \bmg{\Omega }_{\eta \eta }$, we have
\begin{equation*}
\bm{V}_{\eta \eta} = \bm{C}_{y}^{\eta } \bmg{\Sigma }_{\eta \eta }\bm{C}_{y}^{\eta \prime } = c_{\eta \eta }\bm{C}_{y}^{\eta } \bmg{\Omega }_{\eta \eta } \bm{C}_{y}^{\eta \prime }=c_{\eta \eta }\bm{Q}_{\eta \eta }
\end{equation*}
where $\bm{Q}_{\eta \eta} = \bm{C}_{y}^{\eta } \bmg{\Omega }_{\eta \eta }\bm{C}_{y}^{\eta \prime }$, and $\bmg{\Omega}_{\eta \eta}$ is the $m \times m$ matrix whose $(j,k)$ element is $0.2^{|j-k|}$. Substituting into (\ref{eq:VRdef}) and solving for $c_{\eta \eta }$ gives
\begin{equation}
c_{\eta \eta }=VR \cdot \left( SNR+1 \right) \cdot \frac{ \tr \left[ \bmg{\Pi} \bar{\bmg{\Sigma}}_{vv} \bmg{\Pi }^{\prime }\right] }{ \tr \left[ \bm{Q}_{\eta \eta}\right] }.  \label{eq:ceta}
\end{equation}

\newpage

\renewcommand{\baselinestretch}{0.8}  %

\subsection{Tables} \label{table_comp}

\begin{table}[htbp]
  \centering
  \caption{Simulation results of the ML estimator for a static model ($T=7$)}
\scriptsize
\begin{tabular}{llllllll}
    \multicolumn{8}{c}{$\beta=1$} \bigstrut[b]\\    \hline
          & \multicolumn{3}{c}{Endogenous} &       & \multicolumn{3}{c}{ Strictly exogenous} \bigstrut\\
\cline{2-4}\cline{6-8}    \multicolumn{1}{c}{$N=$} & \multicolumn{1}{c}{200} & \multicolumn{1}{c}{500} & \multicolumn{1}{c}{1000} &       & \multicolumn{1}{c}{200} & \multicolumn{1}{c}{500} & \multicolumn{1}{c}{1000} \bigstrut\\
    \hline
          & \multicolumn{7}{c}{$(m_{obs}, m_{est})=(1,0)$} \bigstrut\\
    \hline
    \multicolumn{1}{c}{Mean} & \multicolumn{1}{c}{1.001 } & \multicolumn{1}{c}{1.001 } & \multicolumn{1}{c}{1.000 } &       & \multicolumn{1}{c}{0.999 } & \multicolumn{1}{c}{1.000 } & \multicolumn{1}{c}{1.000 } \bigstrut[t]\\
    \multicolumn{1}{c}{SD} & \multicolumn{1}{c}{0.022 } & \multicolumn{1}{c}{0.013 } & \multicolumn{1}{c}{0.009 } &       & \multicolumn{1}{c}{0.014 } & \multicolumn{1}{c}{0.009 } & \multicolumn{1}{c}{0.007 } \\
    \multicolumn{1}{c}{RMSE} & \multicolumn{1}{c}{0.022 } & \multicolumn{1}{c}{0.013 } & \multicolumn{1}{c}{0.009 } &       & \multicolumn{1}{c}{0.014 } & \multicolumn{1}{c}{0.009 } & \multicolumn{1}{c}{0.007 } \\
    \multicolumn{1}{c}{Size} & \multicolumn{1}{c}{8.6 } & \multicolumn{1}{c}{5.7 } & \multicolumn{1}{c}{4.7 } &       & \multicolumn{1}{c}{7.1 } & \multicolumn{1}{c}{5.5 } & \multicolumn{1}{c}{5.5 } \\
\end{tabular}%
  \label{tbl_apdx_static1}
\end{table}%

\begin{table}[htbp]
  \caption{Detailed simulation results for a static model  ($T = 7$, $N=500$,  endogenous) }
\hspace{-15mm}
\scriptsize
    \begin{tabular}{lllllllllllllll}
    \multicolumn{15}{c}{ } \\
    \hline
    \multicolumn{7}{c}{$m_{est}=1$}                       &       & \multicolumn{7}{c}{$m_{est}=2$} \bigstrut\\
\cline{1-7}\cline{9-15}    \multicolumn{1}{c}{Parameter} & \multicolumn{1}{c}{ True} & \multicolumn{1}{c}{Mean} & \multicolumn{1}{c}{SD} & \multicolumn{1}{c}{RMSE} & \multicolumn{1}{c}{Size} & \multicolumn{1}{c}{Size(B)} &       & \multicolumn{1}{c}{Parameter} & \multicolumn{1}{c}{ True} & \multicolumn{1}{c}{Mean} & \multicolumn{1}{c}{SD} & \multicolumn{1}{c}{RMSE} & \multicolumn{1}{c}{Size} & \multicolumn{1}{c}{Size(B)} \bigstrut\\
\cline{1-7}\cline{9-15}    \multicolumn{1}{c}{$\beta$} & \multicolumn{1}{r}{1.00} & \multicolumn{1}{r}{0.999 } & \multicolumn{1}{r}{0.031 } & \multicolumn{1}{r}{0.031 } & \multicolumn{1}{r}{8.3 } & \multicolumn{1}{r}{4.8 } &       & \multicolumn{1}{c}{$\beta$} & \multicolumn{1}{r}{1.00} & \multicolumn{1}{r}{0.998 } & \multicolumn{1}{r}{0.038 } & \multicolumn{1}{r}{0.038 } & \multicolumn{1}{r}{9.8 } & \multicolumn{1}{r}{5.4 } \bigstrut[t]\\
    \multicolumn{1}{c}{$\psi_1$} & \multicolumn{1}{r}{0.30 } & \multicolumn{1}{r}{0.300 } & \multicolumn{1}{r}{0.031 } & \multicolumn{1}{r}{0.031 } & \multicolumn{1}{r}{6.6 } & \multicolumn{1}{r}{5.2 } &       & \multicolumn{1}{c}{$\psi_1$} & \multicolumn{1}{r}{0.30} & \multicolumn{1}{r}{0.302 } & \multicolumn{1}{r}{0.044 } & \multicolumn{1}{r}{0.044 } & \multicolumn{1}{r}{8.2 } & \multicolumn{1}{r}{4.0 } \\
    \multicolumn{1}{c}{$\psi_2$} & \multicolumn{1}{r}{0.20 } & \multicolumn{1}{r}{0.196 } & \multicolumn{1}{r}{0.036 } & \multicolumn{1}{r}{0.036 } & \multicolumn{1}{r}{5.4 } & \multicolumn{1}{r}{4.4 } &       & \multicolumn{1}{c}{$\psi_2$} & \multicolumn{1}{r}{0.20} & \multicolumn{1}{r}{0.197 } & \multicolumn{1}{r}{0.040 } & \multicolumn{1}{r}{0.041 } & \multicolumn{1}{r}{6.5 } & \multicolumn{1}{r}{4.2 } \\
\end{tabular}%
  \label{tbl_apdx_static2}
\end{table}%

\begin{table}[htbp]
\vspace{-5mm}
  \centering
  \caption{Simulation results for the estimation of the number of factors in a static model ($T=7$) }
\scriptsize
    \begin{tabular}{cccccccccccc}
    \multicolumn{12}{c}{Endogenous} \bigstrut[b]\\
    \hline
    Selection & \multicolumn{3}{c}{$\widehat{m}_{est}=0$} &       & \multicolumn{3}{c}{$\widehat{m}_{est}=1$} &       & \multicolumn{3}{c}{$\widehat{m}_{est}=2$} \bigstrut\\
\cline{2-4}\cline{6-8}\cline{10-12}    frequency($\%$) & AIC   & BIC   & HQIC  &       & AIC   & BIC   & HQIC  &       & AIC   & BIC   & HQIC \bigstrut\\
    \hline
    $N$   & \multicolumn{11}{c}{$m_{est}^0=0$ } \bigstrut\\
    \hline
    200   & \textbf{52.8 } & \textbf{99.8 } & \textbf{94.1 } &       & 42.7  & 0.2   & 5.9   &       & 4.5   & 0.0   & 0.0  \bigstrut[t]\\
    500   & \textbf{47.2 } & \textbf{99.7 } & \textbf{95.7 } &       & 45.7  & 0.3   & 4.3   &       & 7.1   & 0.0   & 0.0  \\
    1000  & \textbf{41.2 } & \textbf{99.8 } & \textbf{96.7 } &       & 49.9  & 0.2   & 3.3   &       & 8.9   & 0.0   & 0.0  \bigstrut[b]\\
    \hline
    $N$   & \multicolumn{11}{c}{$m_{est}^0=1$ } \bigstrut\\
\hline
    \end{tabular}%
  \label{tbl_apdx_static5}
\end{table}%

\begin{landscape}
\begin{table}[htbp]
\vspace{-6mm}
  \caption{Simulation results for a dynamic model with an endogenous regressor ($T=7$, \ $(\alpha, \beta, \gamma)=(0.2, 0.8, 0.8)$)}
\hspace{-5mm}
\scriptsize
    \begin{tabular}{llllllllllllllllll}
    \multicolumn{18}{c}{$m_{est}=1$} \bigstrut[b]\\
    \hline
     & \multicolumn{5}{c}{$\alpha$}          &       & \multicolumn{5}{c}{$\beta$}           &       & \multicolumn{5}{c}{$\gamma$} \bigstrut\\
\cline{2-6}\cline{8-12}\cline{14-18}          & \multicolumn{1}{c}{ML} & \multicolumn{1}{c}{GMM1a} & \multicolumn{1}{c}{GMM2a} & \multicolumn{1}{c}{GMM1b} & \multicolumn{1}{c}{GMM2b} &       & \multicolumn{1}{c}{ML} & \multicolumn{1}{c}{GMM1a} & \multicolumn{1}{c}{GMM2a} & \multicolumn{1}{c}{GMM1b} & \multicolumn{1}{c}{GMM2b} &       & \multicolumn{1}{c}{ML} & \multicolumn{1}{c}{GMM1a} & \multicolumn{1}{c}{GMM2a} & \multicolumn{1}{c}{GMM1b} & \multicolumn{1}{c}{GMM2b} \bigstrut\\
    \hline
          & \multicolumn{17}{c}{$N=200$} \bigstrut\\
    \hline
    \multicolumn{1}{c}{Mean} & \multicolumn{1}{c}{0.195 } & \multicolumn{1}{c}{0.174 } & \multicolumn{1}{c}{0.178 } & \multicolumn{1}{c}{0.169 } & \multicolumn{1}{c}{0.174 } &       & \multicolumn{1}{c}{0.807 } & \multicolumn{1}{c}{0.836 } & \multicolumn{1}{c}{0.829 } & \multicolumn{1}{c}{0.844 } & \multicolumn{1}{c}{0.835 } &       & \multicolumn{1}{c}{0.804 } & \multicolumn{1}{c}{0.824 } & \multicolumn{1}{c}{0.822 } & \multicolumn{1}{c}{0.829 } & \multicolumn{1}{c}{0.826 } \bigstrut[t]\\
    \multicolumn{1}{c}{SD} & \multicolumn{1}{c}{0.051 } & \multicolumn{1}{c}{0.071 } & \multicolumn{1}{c}{0.063 } & \multicolumn{1}{c}{0.066 } & \multicolumn{1}{c}{0.060 } &       & \multicolumn{1}{c}{0.077 } & \multicolumn{1}{c}{0.096 } & \multicolumn{1}{c}{0.083 } & \multicolumn{1}{c}{0.090 } & \multicolumn{1}{c}{0.079 } &       & \multicolumn{1}{c}{0.060 } & \multicolumn{1}{c}{0.083 } & \multicolumn{1}{c}{0.071 } & \multicolumn{1}{c}{0.078 } & \multicolumn{1}{c}{0.068 } \\
\end{tabular}%

  \label{tbl_apdx_dynamic1}
\end{table}%

\end{landscape}

\begin{landscape}
\begin{table}[htbp]
\vspace{-6mm}
  \caption{Simulation results for a dynamic model with an endogenous regressor ($T=7$, \ $(\alpha, \beta, \gamma)=(0.8, 0.2, 0.2)$)}
\hspace{-5mm}
\scriptsize
    \begin{tabular}{llllllllllllllllll}
    \multicolumn{18}{c}{$m_{est}=1$} \bigstrut[b]\\
    \hline
     & \multicolumn{5}{c}{$\alpha$}          &       & \multicolumn{5}{c}{$\beta$}           &       & \multicolumn{5}{c}{$\gamma$} \bigstrut\\
\cline{2-6}\cline{8-12}\cline{14-18}          & \multicolumn{1}{c}{ML} & \multicolumn{1}{c}{GMM1a} & \multicolumn{1}{c}{GMM2a} & \multicolumn{1}{c}{GMM1b} & \multicolumn{1}{c}{GMM2b} &       & \multicolumn{1}{c}{ML} & \multicolumn{1}{c}{GMM1a} & \multicolumn{1}{c}{GMM2a} & \multicolumn{1}{c}{GMM1b} & \multicolumn{1}{c}{GMM2b} &       & \multicolumn{1}{c}{ML} & \multicolumn{1}{c}{GMM1a} & \multicolumn{1}{c}{GMM2a} & \multicolumn{1}{c}{GMM1b} & \multicolumn{1}{c}{GMM2b} \bigstrut\\
    \hline
          & \multicolumn{17}{c}{$N=200$} \bigstrut\\
    \hline
    \multicolumn{1}{c}{Mean} & \multicolumn{1}{c}{0.795 } & \multicolumn{1}{c}{0.764 } & \multicolumn{1}{c}{0.773 } & \multicolumn{1}{c}{0.758 } & \multicolumn{1}{c}{0.771 } &       & \multicolumn{1}{c}{0.203 } & \multicolumn{1}{c}{0.233 } & \multicolumn{1}{c}{0.221 } & \multicolumn{1}{c}{0.239 } & \multicolumn{1}{c}{0.225 } &       & \multicolumn{1}{c}{0.206 } & \multicolumn{1}{c}{0.235 } & \multicolumn{1}{c}{0.226 } & \multicolumn{1}{c}{0.241 } & \multicolumn{1}{c}{0.229 } \bigstrut[t]\\
    \multicolumn{1}{c}{SD} & \multicolumn{1}{c}{0.034 } & \multicolumn{1}{c}{0.038 } & \multicolumn{1}{c}{0.038 } & \multicolumn{1}{c}{0.038 } & \multicolumn{1}{c}{0.038 } &       & \multicolumn{1}{c}{0.042 } & \multicolumn{1}{c}{0.042 } & \multicolumn{1}{c}{0.038 } & \multicolumn{1}{c}{0.041 } & \multicolumn{1}{c}{0.038 } &       & \multicolumn{1}{c}{0.043 } & \multicolumn{1}{c}{0.052 } & \multicolumn{1}{c}{0.049 } & \multicolumn{1}{c}{0.052 } & \multicolumn{1}{c}{0.049 } \\
\end{tabular}%

  \label{tbl_apdx_dynamic2}
\end{table}

\end{landscape}

\begin{landscape}
\begin{table}[htbp]
\vspace{-6mm}
  \caption{Simulation results for a dynamic model with a strictly exogenous regressor  ($T=7$, \ $(\alpha, \beta, \gamma)=(0.2, 0.8, 0.8)$)}
\hspace{-5mm}
\scriptsize
    \begin{tabular}{llllllllllllllllll}
    \multicolumn{18}{c}{$m_{est}=1$} \bigstrut[b]\\
    \hline
     & \multicolumn{5}{c}{$\alpha$}          &       & \multicolumn{5}{c}{$\beta$}           &       & \multicolumn{5}{c}{$\gamma$} \bigstrut\\
\cline{2-6}\cline{8-12}\cline{14-18}          & \multicolumn{1}{c}{ML} & \multicolumn{1}{c}{GMM1a} & \multicolumn{1}{c}{GMM2a} & \multicolumn{1}{c}{GMM1b} & \multicolumn{1}{c}{GMM2b} &       & \multicolumn{1}{c}{ML} & \multicolumn{1}{c}{GMM1a} & \multicolumn{1}{c}{GMM2a} & \multicolumn{1}{c}{GMM1b} & \multicolumn{1}{c}{GMM2b} &       & \multicolumn{1}{c}{ML} & \multicolumn{1}{c}{GMM1a} & \multicolumn{1}{c}{GMM2a} & \multicolumn{1}{c}{GMM1b} & \multicolumn{1}{c}{GMM2b} \bigstrut\\
    \hline
          & \multicolumn{17}{c}{$N=200$} \bigstrut\\
    \hline
    \multicolumn{1}{c}{Mean} & \multicolumn{1}{c}{0.199 } & \multicolumn{1}{c}{0.200 } & \multicolumn{1}{c}{0.202 } & \multicolumn{1}{c}{0.201 } & \multicolumn{1}{c}{0.202 } &       & \multicolumn{1}{c}{0.800 } & \multicolumn{1}{c}{0.799 } & \multicolumn{1}{c}{0.794 } & \multicolumn{1}{c}{0.797 } & \multicolumn{1}{c}{0.795 } &       & \multicolumn{1}{c}{0.801 } & \multicolumn{1}{c}{0.800 } & \multicolumn{1}{c}{0.798 } & \multicolumn{1}{c}{0.799 } & \multicolumn{1}{c}{0.797 } \bigstrut[t]\\
    \multicolumn{1}{c}{SD} & \multicolumn{1}{c}{0.030 } & \multicolumn{1}{c}{0.046 } & \multicolumn{1}{c}{0.039 } & \multicolumn{1}{c}{0.045 } & \multicolumn{1}{c}{0.038 } &       & \multicolumn{1}{c}{0.030 } & \multicolumn{1}{c}{0.043 } & \multicolumn{1}{c}{0.036 } & \multicolumn{1}{c}{0.041 } & \multicolumn{1}{c}{0.035 } &       & \multicolumn{1}{c}{0.039 } & \multicolumn{1}{c}{0.058 } & \multicolumn{1}{c}{0.044 } & \multicolumn{1}{c}{0.056 } & \multicolumn{1}{c}{0.044 } \\
\end{tabular}%

  \label{tbl_apdx_dynamic3}
\end{table}%

\end{landscape}

\begin{landscape}
\begin{table}[htbp]
\vspace{-6mm}
  \caption{Simulation results for a dynamic model with a strictly exogenous regressor  ($T=7$, \ $(\alpha, \beta, \gamma)=(0.8, 0.2, 0.2)$)}
\hspace{-5mm}
\scriptsize
    \begin{tabular}{llllllllllllllllll}
    \multicolumn{18}{c}{$m_{est}=1$} \bigstrut[b]\\
    \hline
     & \multicolumn{5}{c}{$\alpha$}          &       & \multicolumn{5}{c}{$\beta$}           &       & \multicolumn{5}{c}{$\gamma$} \bigstrut\\
\cline{2-6}\cline{8-12}\cline{14-18}          & \multicolumn{1}{c}{ML} & \multicolumn{1}{c}{GMM1a} & \multicolumn{1}{c}{GMM2a} & \multicolumn{1}{c}{GMM1b} & \multicolumn{1}{c}{GMM2b} &       & \multicolumn{1}{c}{ML} & \multicolumn{1}{c}{GMM1a} & \multicolumn{1}{c}{GMM2a} & \multicolumn{1}{c}{GMM1b} & \multicolumn{1}{c}{GMM2b} &       & \multicolumn{1}{c}{ML} & \multicolumn{1}{c}{GMM1a} & \multicolumn{1}{c}{GMM2a} & \multicolumn{1}{c}{GMM1b} & \multicolumn{1}{c}{GMM2b} \bigstrut\\
    \hline
          & \multicolumn{17}{c}{$N=200$} \bigstrut\\
    \hline
    \multicolumn{1}{c}{Mean} & \multicolumn{1}{c}{0.796 } & \multicolumn{1}{c}{0.782 } & \multicolumn{1}{c}{0.787 } & \multicolumn{1}{c}{0.776 } & \multicolumn{1}{c}{0.784 } &       & \multicolumn{1}{c}{0.202 } & \multicolumn{1}{c}{0.208 } & \multicolumn{1}{c}{0.202 } & \multicolumn{1}{c}{0.210 } & \multicolumn{1}{c}{0.204 } &       & \multicolumn{1}{c}{0.205 } & \multicolumn{1}{c}{0.217 } & \multicolumn{1}{c}{0.212 } & \multicolumn{1}{c}{0.222 } & \multicolumn{1}{c}{0.214 } \bigstrut[t]\\
    \multicolumn{1}{c}{SD} & \multicolumn{1}{c}{0.028 } & \multicolumn{1}{c}{0.032 } & \multicolumn{1}{c}{0.031 } & \multicolumn{1}{c}{0.031 } & \multicolumn{1}{c}{0.032 } &       & \multicolumn{1}{c}{0.018 } & \multicolumn{1}{c}{0.025 } & \multicolumn{1}{c}{0.021 } & \multicolumn{1}{c}{0.024 } & \multicolumn{1}{c}{0.021 } &       & \multicolumn{1}{c}{0.037 } & \multicolumn{1}{c}{0.047 } & \multicolumn{1}{c}{0.041 } & \multicolumn{1}{c}{0.047 } & \multicolumn{1}{c}{0.042 } \\
\end{tabular}%

  \label{tbl_apdx_dynamic4}
\end{table}

\end{landscape}

\begin{table}[htbp]
  \caption{Detailed simulation results for a dynamic model with an endogenous regressor ($T=7$, $N=500$, $(\alpha, \beta, \gamma)=(0.2, 0.8, 0.8)$)}
\scriptsize
\hspace{-15mm}
    \begin{tabular}{crrrrrcrccccccc}
    \multicolumn{15}{c}{$m_{est}=1$} \bigstrut[b]\\
    \hline
    \multicolumn{1}{c}{Parameter} & \multicolumn{1}{c}{ True} & \multicolumn{1}{c}{Mean} & \multicolumn{1}{c}{SD} & \multicolumn{1}{c}{RMSE} & \multicolumn{1}{c}{Size} & \multicolumn{1}{c}{Size(B)} &       & \multicolumn{1}{c}{Parameter} & \multicolumn{1}{c}{ True} & \multicolumn{1}{c}{Mean} & \multicolumn{1}{c}{SD} & \multicolumn{1}{c}{RMSE} & \multicolumn{1}{c}{Size} & \multicolumn{1}{c}{Size(B)} \bigstrut\\
\cline{1-7}\cline{9-15}    \multicolumn{1}{c}{$\alpha$} & \multicolumn{1}{r}{0.20 } & \multicolumn{1}{r}{0.199 } & \multicolumn{1}{r}{0.030 } & \multicolumn{1}{r}{0.031 } & \multicolumn{1}{r}{7.1 } & \multicolumn{1}{r}{4.0 } &       & \multicolumn{1}{c}{$\Cov(x_{i1}, v_{i1})$} & \multicolumn{1}{r}{0.15 } & \multicolumn{1}{r}{0.144 } & \multicolumn{1}{r}{0.091 } & \multicolumn{1}{r}{0.091 } & \multicolumn{1}{r}{7.0 } & \multicolumn{1}{r}{6.5 } \bigstrut[t]\\
    \multicolumn{1}{c}{$\beta$} & \multicolumn{1}{r}{0.80 } & \multicolumn{1}{r}{0.802 } & \multicolumn{1}{r}{0.046 } & \multicolumn{1}{r}{0.046 } & \multicolumn{1}{r}{8.0 } & \multicolumn{1}{r}{4.0 } &       & \multicolumn{1}{c}{$\Cov(x_{i2}, v_{i2})$} & \multicolumn{1}{r}{0.20 } & \multicolumn{1}{r}{0.198 } & \multicolumn{1}{r}{0.073 } & \multicolumn{1}{r}{0.073 } & \multicolumn{1}{r}{7.5 } & \multicolumn{1}{r}{6.8 } \\
    \multicolumn{1}{c}{$\gamma$} & \multicolumn{1}{r}{0.80 } & \multicolumn{1}{r}{0.801 } & \multicolumn{1}{r}{0.037 } & \multicolumn{1}{r}{0.037 } & \multicolumn{1}{r}{7.0 } & \multicolumn{1}{r}{4.1 } &       & \multicolumn{1}{c}{$\Cov(x_{i3}, v_{i3})$} & \multicolumn{1}{r}{0.25 } & \multicolumn{1}{r}{0.245 } & \multicolumn{1}{r}{0.079 } & \multicolumn{1}{r}{0.079 } & \multicolumn{1}{r}{7.8 } & \multicolumn{1}{r}{7.1 } \\
\end{tabular}%

  \label{tbl_apdx_dynamic5}
\end{table}%

\begin{table}[htbp]
  \caption{Detailed simulation results for a dynamic model with an endogenous regressor ($T=7$, $N=500$, $(\alpha, \beta, \gamma)=(0.8, 0.2, 0.2)$)}
\scriptsize
\hspace{-15mm}
    \begin{tabular}{crrrrrcrccccccc}
    \multicolumn{15}{c}{$m_{est}=1$} \bigstrut[b]\\
    \hline
    \multicolumn{1}{c}{Parameter} & \multicolumn{1}{c}{ True} & \multicolumn{1}{c}{Mean} & \multicolumn{1}{c}{SD} & \multicolumn{1}{c}{RMSE} & \multicolumn{1}{c}{Size} & \multicolumn{1}{c}{Size(B)} &       & \multicolumn{1}{c}{Parameter} & \multicolumn{1}{c}{ True} & \multicolumn{1}{c}{Mean} & \multicolumn{1}{c}{SD} & \multicolumn{1}{c}{RMSE} & \multicolumn{1}{c}{Size} & \multicolumn{1}{c}{Size(B)} \bigstrut\\
\cline{1-7}\cline{9-15}    \multicolumn{1}{c}{$\alpha$} & \multicolumn{1}{r}{0.80 } & \multicolumn{1}{r}{0.798 } & \multicolumn{1}{r}{0.020 } & \multicolumn{1}{r}{0.020 } & \multicolumn{1}{r}{7.4 } & \multicolumn{1}{r}{4.2 } &       & \multicolumn{1}{c}{$\Cov(x_{i1}, v_{i1})$} & \multicolumn{1}{r}{0.15 } & \multicolumn{1}{r}{0.148 } & \multicolumn{1}{r}{0.124 } & \multicolumn{1}{r}{0.124 } & \multicolumn{1}{r}{5.3 } & \multicolumn{1}{r}{5.4 } \bigstrut[t]\\
    \multicolumn{1}{c}{$\beta$} & \multicolumn{1}{r}{0.20 } & \multicolumn{1}{r}{0.202 } & \multicolumn{1}{r}{0.024 } & \multicolumn{1}{r}{0.024 } & \multicolumn{1}{r}{6.2 } & \multicolumn{1}{r}{3.5 } &       & \multicolumn{1}{c}{$\Cov(x_{i2}, v_{i2})$} & \multicolumn{1}{r}{0.20 } & \multicolumn{1}{r}{0.195 } & \multicolumn{1}{r}{0.070 } & \multicolumn{1}{r}{0.070 } & \multicolumn{1}{r}{6.2 } & \multicolumn{1}{r}{6.2 } \\
    \multicolumn{1}{c}{$\gamma$} & \multicolumn{1}{r}{0.20 } & \multicolumn{1}{r}{0.203 } & \multicolumn{1}{r}{0.026 } & \multicolumn{1}{r}{0.026 } & \multicolumn{1}{r}{6.3 } & \multicolumn{1}{r}{4.5 } &       & \multicolumn{1}{c}{$\Cov(x_{i3}, v_{i3})$} & \multicolumn{1}{r}{0.25 } & \multicolumn{1}{r}{0.247 } & \multicolumn{1}{r}{0.075 } & \multicolumn{1}{r}{0.076 } & \multicolumn{1}{r}{6.3 } & \multicolumn{1}{r}{6.8 } \\
\end{tabular}%
  \label{tbl_apdx_dynamic6}
\end{table}%

\begin{table}[htbp]
\vspace{-10mm}
  \centering
  \caption{Simulation results for the estimation of the number of factors in a dynamic model ($T=7$) }
\scriptsize
    \begin{tabular}{cccccccccccc}
    \multicolumn{12}{c}{ Endogenous, \ $\alpha = 0.2$} \bigstrut[b]\\
    \hline
    Selection & \multicolumn{3}{c}{$\widehat{m}_{est}=0$} &       & \multicolumn{3}{c}{$\widehat{m}_{est}=1$} &       & \multicolumn{3}{c}{$\widehat{m}_{est}=2$} \bigstrut\\
\cline{2-4}\cline{6-8}\cline{10-12}    frequency($\%$) & AIC   & BIC   & HQIC  &       & AIC   & BIC   & HQIC  &       & AIC   & BIC   & HQIC \bigstrut\\
    \hline
    $N$   & \multicolumn{11}{c}{$m_{est}^0=0$ } \bigstrut\\
    \hline
    200   & \textbf{38.8 } & \textbf{99.1 } & \textbf{91.7 } &       & 47.3  & 1.0   & 8.0   &       & 14.0  & 0.0   & 0.4  \bigstrut[t]\\
    500   & \textbf{38.5 } & \textbf{99.6 } & \textbf{95.3 } &       & 46.8  & 0.4   & 4.6   &       & 14.8  & 0.0   & 0.1  \\
    1000  & \textbf{38.0 } & \textbf{99.8 } & \textbf{97.0 } &       & 46.9  & 0.3   & 3.0   &       & 15.2  & 0.0   & 0.1  \bigstrut[b]\\
    \hline
    $N$   & \multicolumn{11}{c}{$m_{est}^0=1$ } \bigstrut\\
\hline
    \end{tabular}%
  \label{tbl_apdx_dynamic7}
\end{table}

\newpage 

\clearpage
\renewcommand{\baselinestretch}{0.9}  %

\begin{table}[htbp]
  \centering
  \caption{Simulation results for a dynamic model with serially correlated errors (MA(1))}
\scriptsize
    \begin{tabular}{llllllllllll}
    \multicolumn{12}{c}{} \bigstrut[b]\\
    \hline
     & \multicolumn{3}{c}{$\alpha=0.2$} &       & \multicolumn{3}{c}{$\beta=0.8$} &       & \multicolumn{3}{c}{$\gamma=0.8$} \bigstrut\\
\cline{2-4}\cline{6-8}\cline{10-12}    \multicolumn{1}{c}{$N$} & \multicolumn{1}{c}{200 } & \multicolumn{1}{c}{500 } & \multicolumn{1}{c}{1000 } &       & \multicolumn{1}{c}{200 } & \multicolumn{1}{c}{500 } & \multicolumn{1}{c}{1000 } &       & \multicolumn{1}{c}{200 } & \multicolumn{1}{c}{500 } & \multicolumn{1}{c}{1000 } \bigstrut\\
    \hline
          & \multicolumn{11}{c}{Endogenous, \ $m_{est}=1$} \bigstrut\\
    \hline
    \multicolumn{1}{c}{Mean} & \multicolumn{1}{c}{0.206 } & \multicolumn{1}{c}{0.200 } & \multicolumn{1}{c}{0.200 } &       & \multicolumn{1}{c}{0.791 } & \multicolumn{1}{c}{0.799 } & \multicolumn{1}{c}{0.800 } &       & \multicolumn{1}{c}{0.794 } & \multicolumn{1}{c}{0.801 } & \multicolumn{1}{c}{0.801 } \bigstrut[t]\\
    \multicolumn{1}{c}{SD} & \multicolumn{1}{c}{0.064 } & \multicolumn{1}{c}{0.027 } & \multicolumn{1}{c}{0.018 } &       & \multicolumn{1}{c}{0.108 } & \multicolumn{1}{c}{0.046 } & \multicolumn{1}{c}{0.030 } &       & \multicolumn{1}{c}{0.073 } & \multicolumn{1}{c}{0.036 } & \multicolumn{1}{c}{0.025 } \\
    \multicolumn{1}{c}{RMSE} & \multicolumn{1}{c}{0.064 } & \multicolumn{1}{c}{0.027 } & \multicolumn{1}{c}{0.018 } &       & \multicolumn{1}{c}{0.109 } & \multicolumn{1}{c}{0.046 } & \multicolumn{1}{c}{0.030 } &       & \multicolumn{1}{c}{0.073 } & \multicolumn{1}{c}{0.036 } & \multicolumn{1}{c}{0.025 } \\
    \multicolumn{1}{c}{Size} & \multicolumn{1}{c}{11.6 } & \multicolumn{1}{c}{7.4 } & \multicolumn{1}{c}{5.3 } &       & \multicolumn{1}{c}{16.0 } & \multicolumn{1}{c}{8.5 } & \multicolumn{1}{c}{7.1 } &       & \multicolumn{1}{c}{9.8 } & \multicolumn{1}{c}{6.7 } & \multicolumn{1}{c}{6.0 } \\
\end{tabular}%
\label{tbl_apdx_dynamic_MA1}
\end{table}%

\begin{table}[htbp]
  \centering
  \caption{Simulation results for a dynamic model with serially correlated errors (MA(2))}
\scriptsize
    \begin{tabular}{cccccccccccc}
    \multicolumn{12}{c}{} \bigstrut[b]\\
    \hline
     & \multicolumn{3}{c}{$\alpha=0.2$} &       & \multicolumn{3}{c}{$\beta=0.8$} &       & \multicolumn{3}{c}{$\gamma=0.8$} \bigstrut\\
\cline{2-4}\cline{6-8}\cline{10-12}    $N$   & 200   & 500   & 1000  &       & 200   & 500   & 1000  &       & 200   & 500   & 1000  \bigstrut\\
    \hline
          & \multicolumn{11}{c}{Endogenous, \ $m_{est}=1$} \bigstrut\\
    \hline
    Mean  & 0.232  & 0.206  & 0.201  &       & 0.747  & 0.791  & 0.800  &       & 0.768  & 0.794  & 0.799  \bigstrut[t]\\
    SD    & 0.117  & 0.051  & 0.021  &       & 0.208  & 0.091  & 0.046  &       & 0.124  & 0.057  & 0.027  \\
    RMSE  & 0.121  & 0.052  & 0.021  &       & 0.215  & 0.091  & 0.046  &       & 0.128  & 0.057  & 0.027  \\
    Size  & 18.9  & 9.5   & 6.0   &       & 26.4  & 10.6  & 9.1   &       & 16.7  & 7.9   & 6.4  \\
\hline
    \end{tabular}%
\label{tbl_apdx_dynamic_MA2}
\end{table}%

\clearpage
\renewcommand{\baselinestretch}{1.1}  %

\section{Proofs of main results}

\subsection{Proof of Lemma \ref{lem1}} \label{proof_lemma1}
\paragraph{(a)} The result is easily obtained from (\ref{H_x_eps_E}) and (\ref{def_h}).

\paragraph{(b)} For $t=1,...,T-m$, $\bm{C}_{x_t \eps}(\bmg{\varphi}^{0}) = [ \bm{F}^{0}, \bmg{\pi}_1^{0},...,\bmg{\pi}_t^{0} ]$ given by (\ref{C_sig}) consists of the first $m+t$ columns of the nonsingular matrix in Assumption \ref{assRK2}, and hence has full column rank. For $t=T-m+1,...,T$ and any $\bmg{\varphi}$, $\bm{C}_{x_t \eps}(\bmg{\varphi})$ is a $T \times (m+t)$ matrix with $m+t > T$, so that $\rank [ \bm{C}_{x_t \eps}(\bmg{\varphi}) ] \le T < m+t$.

\paragraph{(c)} By noting that $\bm{C}_{x\eps}(\bmg{\varphi})$ is a block diagonal matrix, we have
\begin{eqnarray*}
\rank [\bm{C}_{x\eps}(\bmg{\varphi})] &=& \sum_{t=1}^T \rank [\bm{C}_{x_t\eps}(\bmg{\varphi})] \\
&=& \sum_{t=1}^{T-m} \rank [\bm{C}_{x_t\eps}(\bmg{\varphi})] + \sum_{t=T-m+1}^T \rank [\bm{C}_{x_t\eps}(\bmg{\varphi})] \le \sum_{t=1}^{T-m} (m+t) + Tm.
\end{eqnarray*}
Also, note that the number of columns of $\bm{C}_{x\eps}(\bmg{\varphi})$ is $\dim(\bmg{\sigma}_{x \eps}) = \sum_{t=1}^{T-m}(m+t) + \sum_{t=T-m+1}^{T}(m+t)$. Since $\sum_{t=T-m+1}^{T}(m+t) - Tm = \sum_{t=T-m+1}^{T}(t-T+m) = m(m+1)/2$, we obtain
\begin{eqnarray*}
\rank [\bm{C}_{x\eps}(\bmg{\varphi})] \le \dim(\bmg{\sigma}_{x \eps}) - \frac{m(m+1)}{2}.
\end{eqnarray*}

\subsection{Proof of Lemma \ref{lem2}} \label{proof_lemma2}

\paragraph{(a)} The result is easily obtained from (\ref{C_xeps_star}), (\ref{H_x_eps_star}) and (\ref{sig_xeps_star}).

\paragraph{(b)} $\bmg{\Gamma}_{x \eps}(\bmg{\varphi}^{0})$ is a block diagonal matrix whose diagonal blocks are $\bm{C}_{x_t \eps}(\bmg{\varphi}^{0})$, $t=1,...,T-m$, which have full column rank by Lemma \ref{lem1}(b), and $\bm{I}_T$ for $t=T-m+1,...,T$. Hence $\bmg{\Gamma}_{x \eps}(\bmg{\varphi}^{0})$ has full column rank.

\subsection{Proof of Lemma \ref{lem3}} \label{proof_lemma3}
\paragraph{(a)} The result is easily obtained from (\ref{H_z2_eps_star}) and Lemma \ref{lem2}(a).

\paragraph{(b)} $\bm{C}_{z_2 \eps}(\bmg{\varphi}^{0})$ is a block diagonal matrix whose diagonal blocks are $\bm{F}^{0}$, $\bmg{\Gamma}_{x \eps}(\bmg{\varphi}^{0})$ and $\bm{F}^{0}$. The columns of $\bm{F}^{0}$ are columns of the nonsingular matrix in Assumption \ref{assRK2} and are therefore linearly independent, and $\bmg{\Gamma}_{x \eps}(\bmg{\varphi}^{0})$ has full column rank by Lemma \ref{lem2}(b). Hence $\bm{C}_{z_2 \eps}(\bmg{\varphi}^{0})$ has full column rank.

\subsection{Proof of Proposition \ref{prop2}} \label{proof_prop2}
From the definition of $\bm{h}_{x_t \eps}(\bmg{\varphi},\bmg{\sigma}_{x_t\eps})$ given in (\ref{def_h}), we have
\begin{eqnarray*}
\bm{h}_{x_t \eps}(\bmg{\varphi},\bmg{\sigma}_{x_t\eps}) - \bm{h}_{x_t \eps}(\bmg{\varphi}, \bmg{\sigma}_{x_t\eps}^{0}) = \bm{C}_{x_t \eps} (\bmg{\varphi}) (\bmg{\sigma}_{x_t\eps} - \bmg{\sigma}_{x_t\eps}^{0})
\end{eqnarray*}
for any $\bmg{\varphi}$ and $\bmg{\sigma}_{x_t\eps}$. Since $\bm{C}_{x_t \eps} (\bmg{\varphi}^{0})$ has full column rank for $t=1,...,T-m$ by Lemma \ref{lem1}(b), the right-hand side with $\bmg{\varphi} = \bmg{\varphi}^{0}$ is not zero for $\bmg{\sigma}_{x_t\eps} \neq \bmg{\sigma}_{x_t\eps}^{0}$. This proves (a). For $t=T-m+1,...,T$, $\bm{C}_{x_t \eps} (\bmg{\varphi})$ does not have full column rank as shown in Lemma \ref{lem1}(b), so that there exists $\bm{a} \neq \bm{0}$ with $\bm{C}_{x_t \eps} (\bmg{\varphi}) \bm{a} = \bm{0}$, and $\bmg{\sigma}_{x_t\eps} = \bmg{\sigma}_{x_t\eps}^{0} + \bm{a}$ satisfies (b).

\subsection{Proof of Proposition \ref{prop3}} \label{proof_prop3}
From Lemma \ref{lem2}(a), we have
\begin{eqnarray*}
\VEC \left[ \bm{H}_{x \eps}^{\star \prime}(\bmg{\varphi}^{0}, \bmg{\omega}_{x \eps}) \right] - \VEC \left[ \bm{H}_{x \eps}^{\star \prime}(\bmg{\varphi}^{0}, \bmg{\omega}_{x \eps}^{0}) \right] = \bmg{\Gamma}_{x \eps}(\bmg{\varphi}^{0}) \left( \bmg{\omega}_{x\eps} - \bmg{\omega}_{x\eps}^{0} \right).
\end{eqnarray*}
Since $\bmg{\Gamma}_{x \eps}(\bmg{\varphi}^{0})$ has full column rank by Lemma \ref{lem2}(b), the right-hand side is not zero for $\bmg{\omega}_{x\eps} \neq \bmg{\omega}_{x\eps}^{0}$, and hence $\bm{H}_{x \eps}^{\star}(\bmg{\varphi}^{0}, \bmg{\omega}_{x \eps}) \neq \bm{H}_{x \eps}^{\star}(\bmg{\varphi}^{0}, \bmg{\omega}_{x \eps}^{0})$.

\subsection{Proof of Proposition \ref{prop4}} \label{proof_prop4}
From Lemma \ref{lem3}(a), we have
\begin{eqnarray*}
\VEC \left[ \bm{H}_{z_2 \eps}^{ \prime}(\bmg{\varphi}^{0}, \bmg{\sigma}_{z_2 \eps}) \right] - \VEC \left[ \bm{H}_{z_2 \eps}^{ \prime}(\bmg{\varphi}^{0}, \bmg{\sigma}_{z_2 \eps}^{0}) \right] = \bm{C}_{z_2 \eps}(\bmg{\varphi}^{0}) \left( \bmg{\sigma}_{z_2\eps} - \bmg{\sigma}_{z_2\eps}^{0} \right).
\end{eqnarray*}
Since $\bm{C}_{z_2 \eps}(\bmg{\varphi}^{0})$ has full column rank by Lemma \ref{lem3}(b), the right-hand side is not zero for $\bmg{\sigma}_{z_2\eps} \neq \bmg{\sigma}_{z_2\eps}^{0}$, and hence $\bm{H}_{z_2 \eps}(\bmg{\varphi}^{0}, \bmg{\sigma}_{z_2 \eps}) \neq \bm{H}_{z_2 \eps}(\bmg{\varphi}^{0}, \bmg{\sigma}_{z_2 \eps}^{0})$.

\subsection{Preliminary results} \label{proof_pre_main}
This subsection gives two lemmas that are used in the proofs of Theorems \ref{thm1} and \ref{thm2}. The first rewrites the equation $\bm{H}_{zz}(\bmg{\theta}) = \bmg{\Sigma}_{zz}^{0}$ as the comparison of the model-implied form and the residual form in Section \ref{sec_main}. The second shows that if a Jacobian matrix has full column rank at a single point, the corresponding equations have no other solution near that point. It does not assert that the map is one-to-one on a neighborhood of the point, and this stronger property is not needed.

\begin{lemmaS} \label{lemI_mom}
For any $\bmg{\theta} = ( \beta, \bmg{\varphi}', \bmg{\sigma}_{\eps \eps}', \bmg{\omega}_{x \eps}^{\prime}, \bmg{\sigma}_{xx}' )'$, $\bm{H}_{zz}(\bmg{\theta}) = \bmg{\Sigma}_{zz}^{0}$ holds if and only if
\begin{eqnarray*}
&& \text{(i)} \ \ \bmg{\Sigma}_{xx} = \bmg{\Sigma}_{xx}^{0}, \\
&& \text{(ii)} \ \ \bm{H}_{x \eps}^{\star}(\bmg{\varphi},\bmg{\omega}_{x\eps}) = \bm{R}_{x \eps}(\beta \, ; \bmg{\sigma}_{zz}^{0}), \\
&& \text{(iii)} \ \ \bm{H}_{\eps \eps}(\bmg{\varphi},\bmg{\sigma}_{\eps\eps}) = \bm{R}_{\eps \eps}(\beta \, ; \bmg{\sigma}_{zz}^{0}).
\end{eqnarray*}
In particular, (i)--(iii) hold at $\bmg{\theta} = \bmg{\theta}^{0}$, where (ii) and (iii) are (\ref{two_forms_agree}).
\end{lemmaS}

\begin{proof}
Let
\begin{eqnarray*}
\bm{B}(\beta) = \left[ \begin{array}{cc} \bm{I}_T & -\beta \bm{I}_T \\ \bm{0} & \bm{I}_T \end{array} \right],
\end{eqnarray*}
which is nonsingular, so that $\bm{H}_{zz}(\bmg{\theta}) = \bmg{\Sigma}_{zz}^{0}$ holds if and only if $\bm{B}(\beta) \bm{H}_{zz}(\bmg{\theta}) \bm{B}(\beta)' = \bm{B}(\beta) \bmg{\Sigma}_{zz}^{0} \bm{B}(\beta)'$. By (\ref{H_zz1}), (\ref{H_yy_star}), (\ref{H_yx_star}) and (\ref{H_xx}), the left-hand side is
\begin{eqnarray*}
\left[ \begin{array}{cc} \bm{H}_{\eps \eps}(\bmg{\varphi},\bmg{\sigma}_{\eps\eps}) & \bm{H}_{x \eps}^{\star \prime}(\bmg{\varphi},\bmg{\omega}_{x\eps}) \\ \bm{H}_{x \eps}^{\star}(\bmg{\varphi},\bmg{\omega}_{x\eps}) & \bmg{\Sigma}_{xx} \end{array} \right].
\end{eqnarray*}
For instance, its upper-left block is $\bm{H}_{yy}^{\star} - \beta \bm{H}_{yx}^{\star} - \beta \bm{H}_{yx}^{\star \prime} + \beta^2 \bm{H}_{xx} = \bm{H}_{\eps \eps}$. Since the first block of $\bm{B}(\beta) \bm{z}_i$ is $\bm{y}_i - \beta \bm{x}_i$, the right-hand side is, by (\ref{R_eps_eps}) and (\ref{R_x_eps}),
\begin{eqnarray*}
\left[ \begin{array}{cc} \bm{R}_{\eps \eps}(\beta \, ; \bmg{\sigma}_{zz}^{0}) & \bm{R}_{x \eps}^{\prime}(\beta \, ; \bmg{\sigma}_{zz}^{0}) \\ \bm{R}_{x \eps}(\beta \, ; \bmg{\sigma}_{zz}^{0}) & \bmg{\Sigma}_{xx}^{0} \end{array} \right].
\end{eqnarray*}
Since the upper-right blocks are the transposes of the lower-left blocks, comparing the other blocks gives (i)--(iii). The last statement follows from $\bm{H}_{zz}(\bmg{\theta}^{0}) = \Var(\bm{z}_i) = \bmg{\Sigma}_{zz}^{0}$, which holds under Assumptions \ref{assERR} and \ref{assX} (Section \ref{sec_cov}).
\end{proof}

\begin{lemmaS} \label{lemI_loc}
Let $\bm{g}:\mathbb{R}^{k} \to \mathbb{R}^{\ell}$ be differentiable at $\bm{a}^{0}$, and suppose that $\bm{K}_0 = \partial \bm{g}(\bm{a}^{0})/\partial \bm{a}'$ has full column rank. Then there is $\varrho>0$ such that $\bm{a}^{0}$ is the only solution of $\bm{g}(\bm{a}) = \bm{g}(\bm{a}^{0})$ with $\| \bm{a} - \bm{a}^{0} \| < \varrho$.
\end{lemmaS}

\begin{proof}
The change in $\bm{g}$ is the sum of a linear part and a remainder, and the proof consists in showing that the linear part is bounded away from zero relative to $\| \bm{a} - \bm{a}^{0} \|$, and that the remainder is smaller than that bound near $\bm{a}^{0}$. Since $\bm{K}_0$ has full column rank, $\bm{K}_0' \bm{K}_0$ is positive definite, so that $\| \bm{K}_0 \bm{u} \| \ge c \| \bm{u} \|$ for every $\bm{u} \in \mathbb{R}^{k}$, where $c>0$ is the square root of the smallest eigenvalue of $\bm{K}_0' \bm{K}_0$. Since $\bm{g}$ is differentiable at $\bm{a}^{0}$, we have
\begin{eqnarray*}
\bm{g}(\bm{a}) - \bm{g}(\bm{a}^{0}) = \bm{K}_0 \left( \bm{a} - \bm{a}^{0} \right) + \bm{e}(\bm{a}), \qquad \frac{\| \bm{e}(\bm{a}) \|}{\| \bm{a} - \bm{a}^{0} \|} \to 0 \quad \text{as } \bm{a} \to \bm{a}^{0}.
\end{eqnarray*}
Hence there is $\varrho>0$ such that $\| \bm{e}(\bm{a}) \| \le (c/2) \| \bm{a} - \bm{a}^{0} \|$ whenever $0 < \| \bm{a} - \bm{a}^{0} \| < \varrho$, and for such $\bm{a}$, the triangle inequality gives
\begin{eqnarray*}
\| \bm{g}(\bm{a}) - \bm{g}(\bm{a}^{0}) \| \ge \| \bm{K}_0 \left( \bm{a} - \bm{a}^{0} \right) \| - \| \bm{e}(\bm{a}) \| \ge c \| \bm{a} - \bm{a}^{0} \| - \frac{c}{2} \| \bm{a} - \bm{a}^{0} \| = \frac{c}{2} \| \bm{a} - \bm{a}^{0} \| > 0,
\end{eqnarray*}
so that $\bm{g}(\bm{a}) \neq \bm{g}(\bm{a}^{0})$.
\end{proof}

\subsection{Proof of Theorem \ref{thm1}} \label{proof_thm1}
By the definition of local identification, it suffices to find a neighborhood $\mathcal{U}$ of $\bmg{\theta}^{0}$ such that $\bm{H}_{zz}(\bmg{\theta}) = \bm{H}_{zz}(\bmg{\theta}^{0})$ and $\bmg{\theta} \in \mathcal{U}$ imply $\bmg{\theta} = \bmg{\theta}^{0}$. Write $\bmg{\theta}_{\eps \eps} = ( \bmg{\varphi}', \bmg{\sigma}_{\eps\eps}' )'$. Let $\varrho>0$ be given by Lemma \ref{lemI_loc} with $\bm{g}(\bmg{\theta}_{\eps \eps}) = \VECH [ \bm{H}_{\eps \eps}(\bmg{\varphi},\bmg{\sigma}_{\eps\eps}) ]$ and $\bm{a}^{0} = \bmg{\theta}_{\eps \eps}^{0}$. This is possible because, under the normalization $\bm{F}_{est}(\bmg{\phi}) = [ \bmg{\Phi}', \bm{I}_{m_{est}} ]'$, $\bm{g}$ is a polynomial in $\bmg{\theta}_{\eps \eps}$, and its Jacobian matrix at $\bmg{\theta}_{\eps \eps}^{0}$ has full column rank by Assumption \ref{assJAC}. Let $\mathcal{N}$ be the neighborhood of Assumption \ref{assIDN-X}, which may be taken to be open, and let $\mathcal{U}$ be the set of $\bmg{\theta}$ in the interior of $\bmg{\Theta}$ such that $( \beta, \bmg{\theta}_{\eps \eps}', \bmg{\omega}_{x\eps}' )' \in \mathcal{N}$ and $\| \bmg{\theta}_{\eps \eps} - \bmg{\theta}_{\eps \eps}^{0} \| < \varrho$. Then $\mathcal{U}$ is an open set containing $\bmg{\theta}^{0}$, because $\bmg{\theta}^{0}$ is an interior point of $\bmg{\Theta}$ (Section \ref{sec_cov}). Let $\bmg{\theta}^{1} = ( \beta^{1}, \bmg{\theta}_{\eps \eps}^{1\prime}, \bmg{\omega}_{x\eps}^{1\prime}, \bmg{\sigma}_{xx}^{1\prime} )' \in \mathcal{U}$ satisfy $\bm{H}_{zz}(\bmg{\theta}^{1}) = \bm{H}_{zz}(\bmg{\theta}^{0}) = \bmg{\Sigma}_{zz}^{0}$. By Lemma \ref{lemI_mom}, (i)--(iii) of that lemma hold at $\bmg{\theta}^{1}$, and we solve them for the four groups of parameters in turn.

First, (i) gives $\bmg{\sigma}_{xx}^{1} = \bmg{\sigma}_{xx}^{0}$. Next, (ii) and (iii) at $\bmg{\theta}^{1}$ are (\ref{IDNX2}) and (\ref{IDNX1}), and $( \beta^{1}, \bmg{\theta}_{\eps \eps}^{1\prime}, \bmg{\omega}_{x\eps}^{1\prime} )' \in \mathcal{N}$ because $\bmg{\theta}^{1} \in \mathcal{U}$. If $\beta^{1} \neq \beta^{0}$, this point would therefore be one whose existence Assumption \ref{assIDN-X} excludes. Hence, we have $\beta^{1} = \beta^{0}$. With $\beta^{1} = \beta^{0}$, (iii) and (\ref{two_forms_agree}) give $\bm{H}_{\eps\eps}(\bmg{\varphi}^{1},\bmg{\sigma}_{\eps\eps}^{1}) = \bm{R}_{\eps\eps}(\beta^{0} \, ; \bmg{\sigma}_{zz}^{0}) = \bm{H}_{\eps\eps}(\bmg{\varphi}^{0},\bmg{\sigma}_{\eps\eps}^{0})$. Since $\bmg{\theta}^{1} \in \mathcal{U}$, we have $\| \bmg{\theta}_{\eps \eps}^{1} - \bmg{\theta}_{\eps \eps}^{0} \| < \varrho$, and Lemma \ref{lemI_loc} gives $\bmg{\theta}_{\eps \eps}^{1} = \bmg{\theta}_{\eps \eps}^{0}$ and, in particular, $\bmg{\varphi}^{1} = \bmg{\varphi}^{0}$. Finally, with $\beta^{1} = \beta^{0}$ and $\bmg{\varphi}^{1} = \bmg{\varphi}^{0}$, (ii) and (\ref{two_forms_agree}) give $\bm{H}_{x \eps}^{\star}(\bmg{\varphi}^{0},\bmg{\omega}_{x\eps}^{1}) = \bm{H}_{x \eps}^{\star}(\bmg{\varphi}^{0},\bmg{\omega}_{x\eps}^{0})$. Transposing, taking $\VEC$ and using Lemma \ref{lem2}(a), we obtain $\bmg{\Gamma}_{x \eps}(\bmg{\varphi}^{0}) ( \bmg{\omega}_{x\eps}^{1} - \bmg{\omega}_{x\eps}^{0} ) = \bm{0}$, and Lemma \ref{lem2}(b) gives $\bmg{\omega}_{x\eps}^{1} = \bmg{\omega}_{x\eps}^{0}$.

Therefore we have $\bmg{\theta}^{1} = \bmg{\theta}^{0}$. Since $\bmg{\theta}^{1}$ was an arbitrary element of $\mathcal{U}$ with $\bm{H}_{zz}(\bmg{\theta}^{1}) = \bm{H}_{zz}(\bmg{\theta}^{0})$, $\bmg{\theta}^{0}$ is locally identified.

\subsection{Proof of Theorem \ref{thm2}} \label{proof_thm2}
The proof follows that of Theorem \ref{thm1}. As shown in Section \ref{sec_cov_dyn}, $\bm{H}_{zz}(\bmg{\theta}) = \bmg{\Sigma}_{zz}^{0}$ holds if and only if $\bmg{\Sigma}_{z_2z_2} = \bmg{\Sigma}_{z_2z_2}^{0}$, $\bm{H}_{z_2 \eps}(\bmg{\varphi},\bmg{\sigma}_{z_2\eps}) = \bm{R}_{z_2 \eps}(\bmg{\delta} \, ; \bmg{\sigma}_{zz}^{0})$ and $\bm{H}_{\eps \eps}(\bmg{\varphi},\bmg{\sigma}_{\eps\eps}) = \bm{R}_{\eps \eps}(\bmg{\delta} \, ; \bmg{\sigma}_{zz}^{0})$, and these equations hold at $\bmg{\theta}^{0}$. Let $\varrho$ be as in the proof of Theorem \ref{thm1}, let $\mathcal{N}$ be the neighborhood of Assumption \ref{assIDN-YXW}, which may be taken to be open, and let $\mathcal{U}$ be the set of $\bmg{\theta}$ in the interior of $\bmg{\Theta}$ such that $( \bmg{\delta}', \bmg{\theta}_{\eps \eps}', \bmg{\sigma}_{z_2\eps}' )' \in \mathcal{N}$ and $\| \bmg{\theta}_{\eps \eps} - \bmg{\theta}_{\eps \eps}^{0} \| < \varrho$. Then $\mathcal{U}$ is an open set containing $\bmg{\theta}^{0}$. Let $\bmg{\theta}^{1} \in \mathcal{U}$ satisfy $\bm{H}_{zz}(\bmg{\theta}^{1}) = \bmg{\Sigma}_{zz}^{0}$. The first equation gives $\bmg{\Sigma}_{z_2z_2}^{1} = \bmg{\Sigma}_{z_2z_2}^{0}$. The other two are (\ref{IDNYXW2}) and (\ref{IDNYXW1}), and Assumption \ref{assIDN-YXW} gives $\bmg{\delta}^{1} = \bmg{\delta}^{0}$. With $\bmg{\delta}^{1} = \bmg{\delta}^{0}$, we have $\bm{H}_{\eps\eps}(\bmg{\varphi}^{1},\bmg{\sigma}_{\eps\eps}^{1}) = \bm{R}_{\eps\eps}(\bmg{\delta}^{0} \, ; \bmg{\sigma}_{zz}^{0}) = \bm{H}_{\eps\eps}(\bmg{\varphi}^{0},\bmg{\sigma}_{\eps\eps}^{0})$, and since $\| \bmg{\theta}_{\eps \eps}^{1} - \bmg{\theta}_{\eps \eps}^{0} \| < \varrho$, Lemma \ref{lemI_loc} gives $\bmg{\theta}_{\eps \eps}^{1} = \bmg{\theta}_{\eps \eps}^{0}$, in particular $\bmg{\varphi}^{1} = \bmg{\varphi}^{0}$. Finally, we have $\bm{H}_{z_2 \eps}(\bmg{\varphi}^{0},\bmg{\sigma}_{z_2\eps}^{1}) = \bm{H}_{z_2 \eps}(\bmg{\varphi}^{0},\bmg{\sigma}_{z_2\eps}^{0})$. Transposing, taking $\VEC$ and using Lemma \ref{lem3}(a), we obtain $\bm{C}_{z_2 \eps}(\bmg{\varphi}^{0}) ( \bmg{\sigma}_{z_2\eps}^{1} - \bmg{\sigma}_{z_2\eps}^{0} ) = \bm{0}$, and Lemma \ref{lem3}(b) gives $\bmg{\sigma}_{z_2\eps}^{1} = \bmg{\sigma}_{z_2\eps}^{0}$. Therefore we have $\bmg{\theta}^{1} = \bmg{\theta}^{0}$, and $\bmg{\theta}^{0}$ is locally identified. Assumption \ref{assW}(ii) is not used separately, because it is implied by Assumption \ref{assIDN-YXW} (Remark \ref{rem_IDNYXW_W}).

\subsection{A representation of the QML estimator of $\beta$} \label{sec_betaFOC}
We derive the representation of $\widehat{\beta}_{ML}$ given in Remark \ref{rem_betaFOC} for the model of Section \ref{sec2}. The idea is to rewrite $F_{ML}(\bmg{\theta})$ so that $\beta$ appears only in a weighted sum of squared residuals, which is a quadratic function of $\beta$. Throughout, the parameters other than $\beta$, namely $\bmg{\varphi}$, $\bmg{\sigma}_{\eps\eps}$, $\bmg{\omega}_{x\eps}$ and $\bmg{\sigma}_{xx}$, are held fixed. For brevity, we write $\bm{H}_{yy}$, $\bm{H}_{yx}$, $\bm{H}_{xx}$, $\bm{H}_{\eps\eps}$ and $\bm{H}_{x\eps}$ for $\bm{H}_{yy}^{\star}$, $\bm{H}_{yx}^{\star}$, $\bm{H}_{xx}(\bmg{\sigma}_{xx})$, $\bm{H}_{\eps\eps}(\bmg{\varphi},\bmg{\sigma}_{\eps\eps})$ and $\bm{H}_{x\eps}^{\star}(\bmg{\varphi},\bmg{\omega}_{x\eps})$ in (\ref{H_yy_star}), (\ref{H_yx_star}), (\ref{H_xx}), (\ref{H_eps_eps_E}) and (\ref{H_x_eps_star}). Of these matrices, only $\bm{H}_{yy}$ and $\bm{H}_{yx}$ depend on $\beta$.

We first write the criterion as a sum of quadratic forms. Let $\widetilde{\bm{z}}_i = \bm{z}_i - \bar{\bm{z}} = ( \widetilde{\bm{y}}_i', \widetilde{\bm{x}}_i' )'$. Since $\bm{S}_N = N^{-1} \sum_{i=1}^{N} \widetilde{\bm{z}}_i \widetilde{\bm{z}}_i'$ and $\tr ( \bm{a} \bm{a}' \bm{A} ) = \bm{a}' \bm{A} \bm{a}$ for a vector $\bm{a}$ and a square matrix $\bm{A}$, the criterion (\ref{eq_MLQ}) can be written as
\begin{equation}
F_{ML}(\bmg{\theta}) = \log \left\vert \bm{H}_{zz} \right\vert + \frac{1}{N} \sum_{i=1}^{N} \widetilde{\bm{z}}_i' \bm{H}_{zz}^{-1} \widetilde{\bm{z}}_i - \log \left\vert \bm{S}_N \right\vert - p. \label{FML_quad}
\end{equation}

Next, we separate the part of each quadratic form that involves $\bm{y}_i$ from the part that involves $\bm{x}_i$ alone. Partition $\bm{H}_{zz}$ conformably with $\bm{z}_i = ( \bm{y}_i', \bm{x}_i' )'$, and define
\begin{equation*}
\bm{P} = \bm{H}_{yx} \bm{H}_{xx}^{-1}, \qquad \bm{V} = \bm{H}_{yy} - \bm{H}_{yx} \bm{H}_{xx}^{-1} \bm{H}_{yx}'.
\end{equation*}
Since $\bm{P} \bm{H}_{xx} = \bm{H}_{yx}$ and $\bm{P} \bm{H}_{xx} \bm{P}' = \bm{H}_{yx} \bm{H}_{xx}^{-1} \bm{H}_{yx}'$, direct multiplication gives
\begin{equation*}
\bm{H}_{zz} = \left[ \begin{array}{cc} \bm{H}_{yy} & \bm{H}_{yx} \\ \bm{H}_{yx}' & \bm{H}_{xx} \end{array} \right] = \left[ \begin{array}{cc} \bm{I}_T & \bm{P} \\ \bm{0} & \bm{I}_T \end{array} \right] \left[ \begin{array}{cc} \bm{V} & \bm{0} \\ \bm{0} & \bm{H}_{xx} \end{array} \right] \left[ \begin{array}{cc} \bm{I}_T & \bm{0} \\ \bm{P}' & \bm{I}_T \end{array} \right].
\end{equation*}
The two outer matrices are triangular with unit diagonal, so that their determinants are one, and the inverse of the left one is obtained by replacing $\bm{P}$ with $-\bm{P}$. Since $\bm{H}_{zz}$ is positive definite, so is $\bm{V}$. Taking determinants and inverses, we obtain
\begin{eqnarray}
\log \left\vert \bm{H}_{zz} \right\vert &=& \log \left\vert \bm{V} \right\vert + \log \left\vert \bm{H}_{xx} \right\vert, \notag \\
\widetilde{\bm{z}}_i' \bm{H}_{zz}^{-1} \widetilde{\bm{z}}_i &=& \left( \widetilde{\bm{y}}_i - \bm{P} \widetilde{\bm{x}}_i \right)' \bm{V}^{-1} \left( \widetilde{\bm{y}}_i - \bm{P} \widetilde{\bm{x}}_i \right) + \widetilde{\bm{x}}_i' \bm{H}_{xx}^{-1} \widetilde{\bm{x}}_i. \label{quad_split}
\end{eqnarray}
If $\bm{z}_i$ were normally distributed, (\ref{quad_split}) would be the factorization of the joint density of $\bm{z}_i$ into the conditional density of $\bm{y}_i$ given $\bm{x}_i$, with conditional mean $\bar{\bm{y}} + \bm{P} \widetilde{\bm{x}}_i$ and conditional variance $\bm{V}$, and the marginal density of $\bm{x}_i$. The derivation above is purely algebraic, however, and does not use normality.

We now examine how $\beta$ enters $\bm{P}$ and $\bm{V}$. By (\ref{H_yx_star}), we have $\bm{H}_{yx} = \beta \bm{H}_{xx} + \bm{H}_{x\eps}'$, so that
\begin{equation*}
\bm{P} = \beta \bm{I}_T + \bm{C}, \qquad \bm{C} = \bm{H}_{x\eps}' \bm{H}_{xx}^{-1}.
\end{equation*}
Using this and (\ref{H_yy_star}), we have
\begin{eqnarray*}
\bm{V} &=& \left( \bm{H}_{\eps\eps} + \beta \bm{H}_{x\eps} + \beta \bm{H}_{x\eps}' + \beta^2 \bm{H}_{xx} \right) - \left( \beta \bm{H}_{xx} + \bm{H}_{x\eps}' \right) \bm{H}_{xx}^{-1} \left( \beta \bm{H}_{xx} + \bm{H}_{x\eps} \right) \\
&=& \left( \bm{H}_{\eps\eps} + \beta \bm{H}_{x\eps} + \beta \bm{H}_{x\eps}' + \beta^2 \bm{H}_{xx} \right) - \left( \beta^2 \bm{H}_{xx} + \beta \bm{H}_{x\eps} + \beta \bm{H}_{x\eps}' + \bm{H}_{x\eps}' \bm{H}_{xx}^{-1} \bm{H}_{x\eps} \right) \\
&=& \bm{H}_{\eps\eps} - \bm{H}_{x\eps}' \bm{H}_{xx}^{-1} \bm{H}_{x\eps}.
\end{eqnarray*}
The terms involving $\beta$ cancel, so that neither $\bm{C}$ nor $\bm{V}$ depends on $\beta$. Substituting (\ref{quad_split}) and $\bm{P} = \beta \bm{I}_T + \bm{C}$ into (\ref{FML_quad}) gives
\begin{equation}
F_{ML}(\bmg{\theta}) = \frac{1}{N} \sum_{i=1}^{N} \left( \widetilde{\bm{y}}_i - \beta \widetilde{\bm{x}}_i - \bm{C} \widetilde{\bm{x}}_i \right)' \bm{V}^{-1} \left( \widetilde{\bm{y}}_i - \beta \widetilde{\bm{x}}_i - \bm{C} \widetilde{\bm{x}}_i \right) + R, \label{FML_beta}
\end{equation}
where
\begin{equation*}
R = \log \left\vert \bm{V} \right\vert + \log \left\vert \bm{H}_{xx} \right\vert + \frac{1}{N} \sum_{i=1}^{N} \widetilde{\bm{x}}_i' \bm{H}_{xx}^{-1} \widetilde{\bm{x}}_i - \log \left\vert \bm{S}_N \right\vert - p
\end{equation*}
does not depend on $\beta$. The first term of (\ref{FML_beta}) is the criterion of a generalized least squares (GLS) regression of $\widetilde{\bm{y}}_i - \bm{C} \widetilde{\bm{x}}_i$ on $\widetilde{\bm{x}}_i$ with weight matrix $\bm{V}^{-1}$.

The representation follows from the first-order condition for $\beta$. For fixed values of the other parameters, (\ref{FML_beta}) is a quadratic function of $\beta$, and its derivative is
\begin{equation*}
\frac{\partial F_{ML}(\bmg{\theta})}{\partial \beta} = -\frac{2}{N} \sum_{i=1}^{N} \widetilde{\bm{x}}_i' \bm{V}^{-1} \left( \widetilde{\bm{y}}_i - \beta \widetilde{\bm{x}}_i - \bm{C} \widetilde{\bm{x}}_i \right).
\end{equation*}
When $\widehat{\bmg{\theta}}_{ML}$ is an interior point of $\mathcal{K}$, which holds with probability approaching one by Theorem \ref{thm3}, the derivative is zero at $\widehat{\bmg{\theta}}_{ML}$, and solving for $\beta$ gives
\begin{equation}
\widehat{\beta}_{ML} = \frac{\sum_{i=1}^{N} \widetilde{\bm{x}}_i' \widehat{\bm{V}}^{-1} \widetilde{\bm{y}}_i}{\sum_{i=1}^{N} \widetilde{\bm{x}}_i' \widehat{\bm{V}}^{-1} \widetilde{\bm{x}}_i} - \frac{\sum_{i=1}^{N} \widetilde{\bm{x}}_i' \widehat{\bm{V}}^{-1} \widehat{\bm{C}} \widetilde{\bm{x}}_i}{\sum_{i=1}^{N} \widetilde{\bm{x}}_i' \widehat{\bm{V}}^{-1} \widetilde{\bm{x}}_i}, \label{beta_rep}
\end{equation}
where $\widehat{\bm{C}}$ and $\widehat{\bm{V}}$ are $\bm{C}$ and $\bm{V}$ evaluated at the QML estimates of the other parameters. Dividing the numerators and the denominators of (\ref{beta_rep}) by $N$ gives the representation in Remark \ref{rem_betaFOC}, where the hats are omitted. The first term of (\ref{beta_rep}), which we denote by $\widetilde{\beta}_{GLS}$, is the GLS estimator of $\beta$ with weight matrix $\widehat{\bm{V}}^{-1}$ that ignores the correlation between $\bm{x}_i$ and $\bmg{\eps}_i$. Hence (\ref{beta_rep}) can be written as
\begin{eqnarray*}
\widehat{\beta}_{ML} &=& \underset{
\begin{array}{c}
\text{{\small Inconsistent GLS estimator}} \\
\text{{\small with weight }} \widehat{\bm{V}}^{-1}
\end{array}
}{\underbrace{\widetilde{\beta}_{GLS}}} - \underset{
\begin{array}{c}
\text{{\small Correction for the correlation}} \\
\text{{\small between }} \bm{x}_i \text{{\small \ and }} \bmg{\eps}_i
\end{array}
}{\underbrace{\frac{\sum_{i=1}^{N} \widetilde{\bm{x}}_i' \widehat{\bm{V}}^{-1} \widehat{\bm{C}} \widetilde{\bm{x}}_i}{\sum_{i=1}^{N} \widetilde{\bm{x}}_i' \widehat{\bm{V}}^{-1} \widetilde{\bm{x}}_i}}} \\
&=& \beta^0 + \left( \widetilde{\beta}_{GLS} - \beta^0 \right) - \frac{N^{-1} \sum_{i=1}^{N} \widetilde{\bm{x}}_i' \widehat{\bm{V}}^{-1} \widehat{\bm{C}} \widetilde{\bm{x}}_i}{N^{-1} \sum_{i=1}^{N} \widetilde{\bm{x}}_i' \widehat{\bm{V}}^{-1} \widetilde{\bm{x}}_i}.
\end{eqnarray*}

It remains to see why the second term of (\ref{beta_rep}) removes the bias of $\widetilde{\beta}_{GLS}$. Substituting $\widetilde{\bm{y}}_i = \beta^{0} \widetilde{\bm{x}}_i + \widetilde{\bmg{\eps}}_i$, which follows from (\ref{eqV1}), into $\widetilde{\beta}_{GLS}$ gives
\begin{equation*}
\widetilde{\beta}_{GLS} - \beta^{0} = \frac{N^{-1} \sum_{i=1}^{N} \widetilde{\bm{x}}_i' \widehat{\bm{V}}^{-1} \widetilde{\bmg{\eps}}_i}{N^{-1} \sum_{i=1}^{N} \widetilde{\bm{x}}_i' \widehat{\bm{V}}^{-1} \widetilde{\bm{x}}_i} \overset{p}{\longrightarrow} \frac{\tr \left( (\bm{V}^{0})^{-1} \bm{H}_{x\eps}^{0\prime} \right)}{\tr \left( (\bm{V}^{0})^{-1} \bm{H}_{xx}^{0} \right)},
\end{equation*}
where $\bm{V}^{0}$, $\bm{H}_{xx}^{0} = \Var(\bm{x}_i)$ and $\bm{H}_{x\eps}^{0} = \Cov(\bm{x}_i, \bmg{\eps}_i)$ are the values at $\bmg{\theta}^{0}$. The limit follows from $\widetilde{\bm{x}}_i' \bm{A} \widetilde{\bmg{\eps}}_i = \tr ( \bm{A} \widetilde{\bmg{\eps}}_i \widetilde{\bm{x}}_i' )$, the law of large numbers and $\widehat{\bm{V}} \overset{p}{\longrightarrow} \bm{V}^{0}$, which holds because the QML estimators of the other parameters are consistent (Theorem \ref{thm3}). It is zero when $\bm{x}_i$ is uncorrelated with $\bmg{\eps}_i$ and in general nonzero otherwise, and it is the asymptotic bias of $\widetilde{\beta}_{GLS}$. In the same way, for the second term of (\ref{beta_rep}), we have
\begin{equation*}
\frac{N^{-1} \sum_{i=1}^{N} \widetilde{\bm{x}}_i' \widehat{\bm{V}}^{-1} \widehat{\bm{C}} \widetilde{\bm{x}}_i}{N^{-1} \sum_{i=1}^{N} \widetilde{\bm{x}}_i' \widehat{\bm{V}}^{-1} \widetilde{\bm{x}}_i} \overset{p}{\longrightarrow} \frac{\tr \left( (\bm{V}^{0})^{-1} \bm{C}^{0} \bm{H}_{xx}^{0} \right)}{\tr \left( (\bm{V}^{0})^{-1} \bm{H}_{xx}^{0} \right)} = \frac{\tr \left( (\bm{V}^{0})^{-1} \bm{H}_{x\eps}^{0\prime} \right)}{\tr \left( (\bm{V}^{0})^{-1} \bm{H}_{xx}^{0} \right)},
\end{equation*}
because $\bm{C}^{0} \bm{H}_{xx}^{0} = \bm{H}_{x\eps}^{0\prime}$ by the definition of $\bm{C}$. The two limits coincide, so that the last two terms in the second line of the display above cancel in the limit. In this sense, the second term of (\ref{beta_rep}) removes the bias of the GLS estimator. 

\newpage

\newpage

\etocdepthtag.toc{mtproofs}
\section{Proofs of the results in the appendix} \label{sec_proof_apdx}
In this section, we often omit the argument of functions for notational simplicity, e.g., we denote $\bm{H}_{zz}(\bmg{\theta})$ as $\bm{H}_{zz}$.

\subsection{Preliminary results} \label{pre_result}
\subsubsection{Matrix identities}

\begin{lemmaS} \label{lemS1} \ 

\begin{itemize}
\setlength{\itemsep}{0.0cm}
\item[(a)] When $\bm{AB}$ and  $\bm{ABC}$ are defined, we have $\VEC \left[ \bm{AB}\right] =\left( \bm{I} \otimes \bm{A}\right) \VEC \left[ \bm{B}\right]$ and $\VEC \left[ \bm{ABC} \right] =\left( \bm{C}^{\prime }\otimes \bm{A}\right) \VEC \left[ \bm{B} \right]$.

\item[(b)] Let us define the symmetrizer matrix $\mathbb{N}_{p}=\frac{1}{2}\left( \bm{I}_{p^{2}}+\mathbb{K}_{p,p}\right)$ such that $\mathbb{N}_{p}\VEC \left[\bm{A}\right] =\frac{1}{2}\VEC \left[ \bm{A}+\bm{A}' \right] $. Then, (i) $\mathbb{N}_{p}=\mathbb{D}_{p}\mathbb{D}_{p}^{+}$, (ii) $\mathbb{D}_{p}^{+}\mathbb{K}_{p,p}=\mathbb{D}_{p}^{+}=\mathbb{D}_{p}^{+}\mathbb{N}_{p}$ and (iii) $\mathbb{N}_{p}\left( \bm{A}\otimes \bm{A}\right) =\left( \bm{A}\otimes \bm{A}\right) \mathbb{N}_{p}$ for a $p \times p$ matrix $\bm{A}$.

\end{itemize}
\end{lemmaS}
\begin{proof}
{\bf (a)} See \citet[][p.282]{Abadir_Magnus_2005}. {\bf (b)} See \citet[][pp.~307--308, 313]{Abadir_Magnus_2005}.
\end{proof}

\subsubsection{Derivation of $\mathbb{Q}_{p_{1},p_{2}}$} \label{apdxA}

We derive the expression (\ref{defRR}) of the permutation matrix $\mathbb{Q}_{p_{1},p_{2}}$ in (\ref{def_vecb}), where $\bm{H}$ is partitioned as in the definition of the $\VECB$ operator at the beginning of the appendix. We have
\begin{eqnarray*}
\VECH \left[ \bm{H} \right] &=&\mathbb{D}_{p}^{+}\VEC \left[ 
\begin{array}{cc}
\bm{H}_{11} & \bm{H}_{12} \\ 
\bm{H}_{12}^{\prime } & \bm{H}_{22}
\end{array}
\right] =\mathbb{D}_{p}^{+}\left[ 
\begin{array}{c}
\VEC \left[ 
\begin{array}{c}
\bm{H}_{11} \\ 
\bm{H}_{12}^{\prime }
\end{array}
\right] \\ 
\VEC \left[ 
\begin{array}{c}
\bm{H}_{12} \\ 
\bm{H}_{22}
\end{array}
\right]
\end{array}
\right] =\mathbb{D}_{p}^{+}\left[ 
\begin{array}{c}
\mathbb{K}_{p_{1},p}\VEC \left[ 
\begin{array}{cc}
\bm{H}_{11} & \bm{H}_{12}
\end{array}
\right] \\ 
\mathbb{K}_{p_{2},p}\VEC \left[ 
\begin{array}{cc}
\bm{H}_{12}^{\prime } & \bm{H}_{22}
\end{array}
\right]
\end{array}
\right] \\
&=&\mathbb{D}_{p}^{+}\left[ 
\begin{array}{cc}
\mathbb{K}_{p_{1},p} & \bm{0} \\ 
\bm{0} & \mathbb{K}_{p_{2},p}
\end{array}
\right] \left[ 
\begin{array}{c}
\left[ 
\begin{array}{c}
\VEC \left[ \bm{H}_{11} \right] \\ 
\VEC \left[ \bm{H}_{12} \right]
\end{array}
\right] \\ 
\left[ 
\begin{array}{c}
\VEC \left[ \bm{H}_{12}^{\prime } \right] \\ 
\VEC \left[ \bm{H}_{22} \right]
\end{array}
\right]
\end{array}
\right] =\mathbb{D}_{p}^{+}\left[ 
\begin{array}{cc}
\mathbb{K}_{p_{1},p} & \bm{0} \\ 
\bm{0} & \mathbb{K}_{p_{2},p}
\end{array}
\right] \left[ 
\begin{array}{c}
\VEC \left[ \bm{H}_{11}\right] \\ 
\VEC \left[ \bm{H}_{12}\right] \\ 
\mathbb{K}_{p_{1},p_{2}} \VEC \left[ \bm{H}_{12}\right] \\ 
\VEC \left[ \bm{H}_{22}\right]
\end{array}
\right] \\
&=&\mathbb{D}_{p}^{+}\left[ 
\begin{array}{cc}
\mathbb{K}_{p_{1},p} & \bm{0} \\ 
\bm{0} & \mathbb{K}_{p_{2},p}
\end{array}
\right] \left[ 
\begin{array}{ccc}
\mathbb{D}_{p_{1}} & \bm{0} & \bm{0} \\ 
\bm{0} & \bm{I}_{p_{1}p_{2}} & \bm{0} \\ 
\bm{0} & \mathbb{K}_{p_{1},p_{2}} & \bm{0} \\ 
\bm{0} & \bm{0} & \mathbb{D}_{p_{2}}
\end{array}
\right] \left[ 
\begin{array}{c}
\VECH \left[ \bm{H}_{11} \right] \\ 
\VEC  \left[ \bm{H}_{12} \right] \\ 
\VECH \left[ \bm{H}_{22} \right]
\end{array}
\right] \\
&=&\mathbb{Q}_{p_{1},p_{2}}\VECB \left[ \bm{H} \right].
\end{eqnarray*}

\newpage

\subsection{Proofs for Section \ref{sec_ZERO} (zero restrictions)}

\subsubsection{Proof of Lemma \ref{lem3_PRE}} \label{proof_lem3_PRE}
\paragraph{(a)}
By applying Lemma \ref{lemS1}(a) to $\bm{H}_{x\eps}^{exo \prime}= \bm{F} \bmg{\Sigma}_{x \eta}'$, we have
\begin{eqnarray*}
\VEC \left[\bm{H}_{x\eps}^{exo \prime} \right] = (\bm{I}_T \otimes \bm{F}) \VEC \left[ \bmg{\Sigma}_{x\eta}' \right] = \left[ 
\begin{array}{ccc}
\bm{F} & & \bm{0} \\
& \ddots & \\
\bm{0} & & \bm{F} 
\end{array}
\right] \left[
\begin{array}{c}
\bmg{\sigma}_{x_1 \eta} \\
\vdots \\
\bmg{\sigma}_{x_T \eta}
\end{array}
\right] = \bm{C}_{x\eps}^{exo} (\bmg{\varphi}) \bmg{\sigma}_{x\eps}^{exo}.
\end{eqnarray*}

\paragraph{(b)}
Noting $\bmg{\Pi}= \left( \bmg{\pi}_1,...,\bmg{\pi}_T \right)$, we have 
\begin{eqnarray}
\bmg{\Pi} \bmg{\sigma}_{x_tv}^{pre} =
\begin{cases}
\sigma _{x_{t}v_{1}} \bmg{\pi }_{1} + \cdots + \sigma_{x_{t}v_{t-1}} \bmg{\pi }_{t-1} = \left[
\begin{array}{ccc}
\bmg{\pi }_{1} & \cdots & \bmg{\pi }_{t-1}
\end{array}
\right] \left[
\begin{array}{c}
\sigma_{x_t v_1} \\
\vdots \\
\sigma_{x_t v_{t-1}}
\end{array}
\right] & (t=2,...,T-r) \\
\sigma _{x_{t}v_{t-(T-r)+1}} \bmg{\pi }_{t-(T-r)+1}+\cdots+\sigma _{x_{t}v_{t-1}} \bmg{\pi }_{t-1} & \\
\qquad = \left[
\begin{array}{ccc}
\bmg{\pi }_{t-(T-r)+1} & \cdots & \bmg{\pi }_{t-1}
\end{array}
\right] \left[
\begin{array}{c}
\sigma_{x_t v_{t-(T-r)+1}} \\
\vdots \\
\sigma_{x_t v_{t-1}}
\end{array}
\right]
 & (t=T-r+1,...,T)
\end{cases} . \label{S151}
\end{eqnarray}  
By applying Lemma \ref{lemS1}(a) to $\bm{H}_{x \eps }^{pre1 \prime} = \bm{F} \bmg{\Sigma}_{x \eta}^{\prime} +  \bmg{\Pi} \bmg{\Sigma}_{x v}^{pre1 \prime}$ and using (\ref{S151}), we have 
\begin{eqnarray*}
\VEC \left[ \bm{H}_{x \eps}^{pre1 \prime} \right]  &=&\left( \bm{I}_{T} \otimes \bm{F} \right) \VEC \left[ \bmg{\Sigma }_{x\eta}^{\prime }\right] +\left( \bm{I}_{T} \otimes \bmg{\Pi} \right) \VEC \left[ \bmg{\Sigma }_{xv}^{pre1 \prime }\right]  \\
&=&\left[ 
\begin{array}{cccc}
\bm{F} & & & \bm{0} \\ 
 & \bm{F} &  \\ 
& & \ddots  &  \\ 
\bm{0} & & & \bm{F}
\end{array}
\right] \left[ 
\begin{array}{c}
\bmg{\sigma }_{x_{1}\eta } \\ 
\bmg{\sigma }_{x_{2}\eta } \\ 
\vdots  \\ 
\bmg{\sigma }_{x_{T}\eta }
\end{array}
\right] +\left[ 
\begin{array}{cccc}
\bmg{\Pi } & & & \bm{0} \\ 
 &\bmg{\Pi } &  &  \\ 
& & \ddots  &  \\ 
\bm{0} & & & \bmg{\Pi }
\end{array}
\right] \left[ 
\begin{array}{c}
\bm{0} \\ 
\bmg{\sigma }_{x_{2}v}^{pre} \\ 
\vdots  \\ 
\bmg{\sigma }_{x_{T}v}^{pre}
\end{array}
\right] \\
 &=& \left[ 
\begin{array}{l}
\bm{F} \bmg{\sigma }_{x_{1}\eta } \\ 
\bm{F} \bmg{\sigma }_{x_{2}\eta }+\bmg{\Pi} \bmg{\sigma }_{x_{2}v}^{pre} \\ 
\qquad \qquad \vdots  \\ 
\bm{F} \bmg{\sigma }_{x_{T}\eta }+\bmg{\Pi} \bmg{\sigma }_{x_{T}v}^{pre}
\end{array}
\right]  \\
&=&\left[ 
\begin{array}{c:ccc:ccc}
\bm{C}_{x_1 \eps}^{pre1} & & &  & &  & \bm{0} \\  \hdashline
& \bm{C}_{x_2 \eps}^{pre1} & & &  &  & \\ 
& & \ddots &  &   & & \\ 
& & & \bm{C}_{x_{T-r} \eps}^{pre1}  &  &  \\ \hdashline
& & & & \bm{C}_{x_{T-r+1} \eps}^{pre1}  &  &  \\ 
& & & & & \ddots  &  \\ 
\bm{0} & & & & &  & \bm{C}_{x_T \eps}^{pre1} 
\end{array}
\right] \left[ 
\begin{array}{c}
\bmg{\sigma}_{x_{1}\eps }^{pre1} \\ \hdashline
\bmg{\sigma}_{x_{2}\eps }^{pre1} \\
\vdots \\
\bmg{\sigma}_{x_{T-r}\eps }^{pre1} \\  \hdashline
\bmg{\sigma}_{x_{T-r+1}\eps }^{pre1} \\
\vdots \\
\bmg{\sigma}_{x_{T}\eps }^{pre1} 
\end{array}
\right] \\
&=& \bm{C}_{x \eps}^{pre1}(\bmg{\varphi}) \bmg{\sigma}_{x \eps}^{pre1}.
\end{eqnarray*}

\paragraph{(c)}
By applying Lemma \ref{lemS1}(a) to $\bm{H}_{x \eps }^{pre2 \prime} = \bm{F}\bmg{\Sigma}_{x \eta}^{pre2 \prime} + \bmg{\Pi} \bmg{\Sigma}_{x v}^{pre2 \prime} + \bmg{\Sigma}_{x \eps}^{pre2 \prime}$ and using the first case of (\ref{S151}), we have
\begin{eqnarray*}
\VEC \left[ \bm{H}_{x \eps}^{pre2 \prime} \right] &=& \left( \bm{I}_T \otimes \bm{F} \right) \VEC \left[\bmg{\Sigma}_{x \eta }^{pre2 \prime} \right] + \left( \bm{I}_{T} \otimes \bmg{\Pi} \right) \VEC \left[ \bmg{\Sigma}_{x v}^{pre2 \prime} \right]  + \VEC \left[ \bmg{\Sigma}_{x \eps }^{pre2 \prime} \right] \\
&=&\left[ 
\begin{array}{ccc}
\bm{F} & & \bm{0} \\ 
&  \ddots  &  \\ 
\bm{0} &  & \bm{F}
\end{array}
\right] \left[ 
\begin{array}{c}
\bmg{\sigma }_{x_{1}\eta } \\ 
\bmg{\sigma }_{x_{2}\eta } \\ 
\vdots \\
\bmg{\sigma }_{x_{T-m+1}\eta } \\  \hdashline
\bm{0} \\ 
\vdots  \\ 
\bm{0}
\end{array}
\right] +\left[ 
\begin{array}{ccc}
\bmg{\Pi } &  & \bm{0} \\ 
&  \ddots  &  \\ 
\bm{0} &  & \bmg{\Pi }
\end{array}
\right] \left[ 
\begin{array}{c}
\bm{0} \\ 
\bmg{\sigma }_{x_{2}v}^{pre} \\ 
\vdots \\
\bmg{\sigma }_{x_{T-m+1}v}^{pre} \\  \hdashline
\bm{0} \\ 
\vdots  \\ 
\bm{0}
\end{array}
\right] +  \left[ 
\begin{array}{c}
\bm{0} \\ 
\bm{0} \\ 
\vdots  \\ 
\bm{0} \\ \hdashline
\bmg{\vartheta}_{x_{T-m+2}\eps} \\ 
\vdots \\
\bmg{\vartheta}_{x_{T}\eps} \\ 
\end{array}
\right] \\
 &=& \left[ 
\begin{array}{c}
\bm{F} \bmg{\sigma }_{x_{1}\eta } \\ 
\bm{F} \bmg{\sigma }_{x_{2}\eta }+ \bmg{\Pi} \bmg{\sigma }_{x_{2}v}^{pre} \\ 
\vdots  \\ 
\bm{F} \bmg{\sigma }_{x_{T-m+1}\eta }+\bmg{\Pi} \bmg{\sigma }_{x_{T-m+1}v}^{pre} \\  \hdashline
\bmg{\vartheta}_{x_{T-m+2}\eps} \\ 
\vdots \\
\bmg{\vartheta}_{x_{T}\eps} \\ 
\end{array}
\right] \\
&=& \left[ 
\begin{array}{c:ccc:ccc}
\bm{C}_{x_1 \eps}^{pre2} & & &  & & & \bm{0} \\  \hdashline
& \bm{C}_{x_2 \eps}^{pre2} & & &  &  &  \\ 
& & \ddots &  &   & & \\ 
& & & \bm{C}_{x_{T-m+1} \eps}^{pre2}  &  &  \\  \hdashline
& & & & \bm{I}_{T}  &  &  \\ 
& & &  & & \ddots  &  \\ 
\bm{0} & & & & &  & \bm{I}_{T} 
\end{array}%
\right] \left[ 
\begin{array}{c}
\bmg{\sigma}_{x_{1}\eps }^{pre2}  \\ \hdashline
\bmg{\sigma}_{x_{2}\eps }^{pre2}  \\
\vdots \\
\bmg{\sigma}_{x_{T-m+1}\eps }^{pre2}  \\ \hdashline
\bmg{\sigma}_{x_{T-m+2}\eps }^{pre2}  \\
\vdots \\
\bmg{\sigma}_{x_{T}\eps }^{pre2}  
\end{array}
\right] \\
&=& \bm{C}_{x \eps}^{pre2}(\bmg{\varphi}) \bmg{\sigma}_{x \eps}^{pre2}.
\end{eqnarray*}

\paragraph{(d)}
Note that 
\begin{eqnarray}
\bmg{\Pi} \bmg{\sigma}_{x_tv}^{endo} =
\begin{cases}
\sigma _{x_{t}v_{1}} \bmg{\pi }_{1}+\cdots+\sigma _{x_{t}v_{t}} \bmg{\pi }_{t} = \left[
\begin{array}{ccc}
\bmg{\pi }_{1} & \cdots & \bmg{\pi }_{t}
\end{array}
\right] \left[
\begin{array}{c}
\sigma_{x_t v_1} \\
\vdots \\
\sigma_{x_t v_t}
\end{array}
\right] & (t=1,...,T-r) \\
\sigma _{x_{t}v_{t-(T-r)+1}} \bmg{\pi }_{t-(T-r)+1}+\cdots+\sigma _{x_{t}v_{t}} \bmg{\pi }_{t} & \\
\qquad = \left[
\begin{array}{ccc}
\bmg{\pi }_{t-(T-r)+1} & \cdots & \bmg{\pi }_{t}
\end{array}
\right] \left[
\begin{array}{c}
\sigma_{x_t v_{t-(T-r)+1}} \\
\vdots \\
\sigma_{x_t v_t}
\end{array}
\right]
 & (t=T-r+1,...,T)
\end{cases} . \label{S152}
\end{eqnarray}
By applying Lemma \ref{lemS1}(a) to $\bm{H}_{x \eps }^{endo1 \prime}  = \bm{F} \bmg{\Sigma}_{x \eta}^{\prime} + \bmg{\Pi} \bmg{\Sigma}_{xv}^{endo1 \prime}$ and using (\ref{S152}), we have 
\begin{eqnarray*}
\VEC \left[ \bm{H}_{x \eps}^{endo1 \prime} \right]  &=&\left( \bm{I}_{T} \otimes \bm{F} \right) \VEC \left[ \bmg{\Sigma }_{x\eta}^{\prime }\right] +\left( \bm{I}_{T} \otimes \bmg{\Pi} \right) \VEC \left[ \bmg{\Sigma }_{xv}^{endo1 \prime }\right]  \\
&=&\left[ 
\begin{array}{cccc}
\bm{F} & & & \bm{0} \\ 
 & \bm{F} &  \\ 
& & \ddots  &  \\ 
\bm{0} & & & \bm{F}
\end{array}
\right] \left[ 
\begin{array}{c}
\bmg{\sigma }_{x_{1}\eta } \\ 
\bmg{\sigma }_{x_{2}\eta } \\ 
\vdots  \\ 
\bmg{\sigma }_{x_{T}\eta }
\end{array}
\right] +\left[ 
\begin{array}{cccc}
\bmg{\Pi } & & & \bm{0} \\ 
 &\bmg{\Pi } &  &  \\ 
& & \ddots  &  \\ 
\bm{0} & & & \bmg{\Pi }
\end{array}
\right] \left[ 
\begin{array}{c}
\bmg{\sigma }_{x_{1}v}^{endo} \\ 
\bmg{\sigma }_{x_{2}v}^{endo} \\ 
\vdots  \\ 
\bmg{\sigma }_{x_{T}v}^{endo}
\end{array}
\right] \\ 
&=& \left[ 
\begin{array}{l}
\bm{F} \bmg{\sigma }_{x_{1}\eta }+ \bmg{\Pi} \bmg{\sigma }_{x_{1}v}^{endo} \\ 
\bm{F} \bmg{\sigma }_{x_{2}\eta }+\bmg{\Pi} \bmg{\sigma }_{x_{2}v}^{endo} \\ 
\qquad \qquad \vdots  \\ 
\bm{F} \bmg{\sigma }_{x_{T}\eta }+\bmg{\Pi} \bmg{\sigma }_{x_{T}v}^{endo}
\end{array}
\right]  \\
&=&\left[ 
\begin{array}{ccc:ccc}
\bm{C}_{x_1 \eps}^{endo1} & & &  &  & \bm{0} \\ 
 & \ddots &  &   & & \\ 
& & \bm{C}_{x_{T-r} \eps}^{endo1}  &  &  \\  \hdashline
& & & \bm{C}_{x_{T-r+1} \eps}^{endo1}  &  &  \\ 
& & & & \ddots  &  \\ 
\bm{0} & & & &  & \bm{C}_{x_T \eps}^{endo1} 
\end{array}%
\right] \left[ 
\begin{array}{c}
\bmg{\sigma}_{x_{1}\eps }^{endo1} \\
\vdots \\
\bmg{\sigma}_{x_{T-r}\eps }^{endo1} \\ \hdashline
\bmg{\sigma}_{x_{T-r+1}\eps }^{endo1} \\
\vdots \\
\bmg{\sigma}_{x_{T}\eps }^{endo1} 
\end{array}
\right] \\
 &=& \bm{C}_{x \eps}^{endo1}(\bmg{\varphi}) \bmg{\sigma}_{x \eps}^{endo1}.
\end{eqnarray*}

\paragraph{(e)}
By applying Lemma \ref{lemS1}(a) to $\bm{H}_{x \eps }^{endo2 \prime}  = \bm{F} \bmg{\Sigma}_{x \eta}^{ endo2 \prime} + \bmg{\Pi} \bmg{\Sigma}_{xv}^{endo2 \prime}   + \bmg{\Sigma}_{x \eps}^{endo2 \prime}$ and using the first case of (\ref{S152}), we have
\begin{eqnarray*}
\VEC \left[ \bm{H}_{x \eps}^{endo2 \prime} \right] &=& \left( \bm{I}_T \otimes \bm{F} \right) \VEC \left[\bmg{\Sigma}_{x \eta }^{endo2 \prime} \right] + \left( \bm{I}_{T} \otimes \bmg{\Pi} \right) \VEC \left[ \bmg{\Sigma}_{x v}^{endo2 \prime} \right]  + \VEC \left[ \bmg{\Sigma}_{x \eps }^{endo2 \prime} \right] \\
&=&\left[ 
\begin{array}{ccc}
\bm{F} & & \bm{0} \\ 
&  \ddots  &  \\ 
\bm{0} &  & \bm{F}
\end{array}
\right] \left[ 
\begin{array}{c}
\bmg{\sigma }_{x_{1}\eta } \\ 
\vdots \\
\bmg{\sigma }_{x_{T-m}\eta } \\  \hdashline
\bm{0} \\ 
\vdots  \\ 
\bm{0}
\end{array}
\right] +\left[ 
\begin{array}{ccc}
\bmg{\Pi } &  & \bm{0} \\ 
&  \ddots  &  \\ 
\bm{0} &  & \bmg{\Pi }
\end{array}
\right] \left[ 
\begin{array}{c}
\bmg{\sigma }_{x_{1}v}^{endo} \\ 
\vdots \\
\bmg{\sigma }_{x_{T-m}v}^{endo} \\  \hdashline
\bm{0} \\ 
\vdots  \\ 
\bm{0}
\end{array}
\right] +  \left[ 
\begin{array}{c}
\bm{0} \\ 
\vdots  \\ 
\bm{0} \\ \hdashline
\bmg{\vartheta}_{x_{T-m+1}\eps} \\ 
\vdots \\
\bmg{\vartheta}_{x_{T}\eps} \\ 
\end{array}
\right] \\
 &=& \left[ 
\begin{array}{c}
\bm{F} \bmg{\sigma }_{x_{1}\eta }+ \bmg{\Pi} \bmg{\sigma }_{x_{1}v}^{endo} \\ 
\qquad \qquad \vdots  \\ 
\bm{F} \bmg{\sigma }_{x_{T-m}\eta }+\bmg{\Pi} \bmg{\sigma }_{x_{T-m}v}^{endo} \\ \hdashline
\bmg{\vartheta}_{x_{T-m+1}\eps} \\ 
\vdots \\
\bmg{\vartheta}_{x_{T}\eps} \\ 
\end{array}
\right]  = \left[ 
\begin{array}{ccc:ccc}
\bm{C}_{x_1 \eps}^{endo2} & & &  &  & \bm{0} \\ 
 & \ddots &  &   & & \\ 
& & \bm{C}_{x_{T-m} \eps}^{endo2}  &  &  \\  \hdashline
& & & \bm{I}_{T}  &  &  \\ 
& & & & \ddots  &  \\ 
\bm{0} & & & &  & \bm{I}_{T} 
\end{array}%
\right] \left[ 
\begin{array}{c}
\bmg{\sigma}_{x_{1}\eps }^{endo2}  \\
\vdots \\
\bmg{\sigma}_{x_{T-m}\eps }^{endo2}  \\ \hdashline
\bmg{\sigma}_{x_{T-m+1}\eps }^{endo2}  \\
\vdots \\
\bmg{\sigma}_{x_{T}\eps }^{endo2}  
\end{array}
\right] \\
&=& \bm{C}_{x \eps}^{endo2}(\bmg{\varphi}) \bmg{\sigma}_{x \eps}^{endo2}.
\end{eqnarray*}

\subsubsection{Proof of Lemma \ref{lem4_PRE}} \label{proof_lem4_PRE}
In the proofs below, we denote $\bm{C}_{x \eps}^j(\bmg{\varphi})$ as $\bm{C}_{x \eps}^j,(j=exo,pre1,pre2,endo1,endo2)$ for notational simplicity. Also, since $\bm{C}_{x\eps}^j = \diag \left[\bm{C}_{x_1 \eps}^j,...,\bm{C}_{x_T \eps}^j  \right]$ is a block diagonal matrix, we have $\rank \left[ \bm{C}_{x\eps}^j \right] = \sum_{t=1}^T \rank \left[ \bm{C}_{x_t \eps}^j \right]$. Hence, $\bm{C}_{x \eps}^j$ has full column rank if $\bm{C}_{x_t \eps}^j$ has full column rank for $t=1,...,T$.

\paragraph{(a)}
Since $\bm{C}_{x_t \eps}^{exo} = \bm{F}$ has full column rank with $\rank \left[ \bm{C}_{x_t \eps}^{exo} \right]=m$ under Assumption \ref{assRKXEG}(a) for $t=1,...,T$, we can show that $\bm{C}_{x \eps}^{exo}$ has full column rank with $\rank \left[ \bm{C}_{x\eps}^{exo} \right] = mT$. 

\paragraph{(b)}
For (i) $m=1$ and $0 \le r \le T-2$ or (ii) $m \ge 2$ and $m-1 \le r \le T-2$, $\bm{C}_{x_t \eps}^{pre1}$ can be categorized according to $t$ as follows:
\begin{eqnarray*}
\bm{C}_{x_t \eps}^{pre1} = 
\begin{cases}
\underset{(T \times m)}{\bm{F}} & (t=1) \\
\underset{(T \times (m+t-1))}{\left[ \bm{F}, \bmg{\pi}_1,...,\bmg{\pi}_{t-1} \right]} & (t=2,...,T-r) \\
\underset{(T \times (m+T-r-1))}{\left[ \bm{F}, \bmg{\pi}_{t-(T-r)+1},...,\bmg{\pi}_{t-1} \right]} & (t=T-r+1,...,T) \\
\end{cases}.
\end{eqnarray*}
Note that the last group is empty when $r=0$. Under Assumption \ref{assRKXEG}(b)(i), $\bm{C}_{x_t \eps}^{pre1}$ has full column rank for $t=2,...,T-r$. Since $T-r \ge 2$, this also implies that $\bm{C}_{x_1 \eps}^{pre1} = \bm{F}$, which consists of the first $m$ columns of $\bm{C}_{x_2 \eps}^{pre1}$, has full column rank. Also,  $\bm{C}_{x_t \eps}^{pre1}$ has full column rank for $t=T-r+1,...,T$ under Assumption \ref{assRKXEG}(b)(ii). Hence, we can show that $\bm{C}_{x \eps}^{pre1}$ has full column rank. 

\paragraph{(c)}
For $m \ge 2$ and $r \le m-2$, $\bm{C}_{x_t \eps}^{pre1}$ can be categorized according to $t$ as follows:
\begin{eqnarray*}
\bm{C}_{x_t \eps}^{pre1} = 
\begin{cases}
\underset{(T \times m)}{\bm{F}} & (t=1) \\
\underset{(T \times (m+t-1))}{\left[ \bm{F}, \bmg{\pi}_1,...,\bmg{\pi}_{t-1} \right]} & (t=2,...,T-m+1) \\
\underset{(T \times (m+t-1))}{\left[ \bm{F}, \bmg{\pi}_1,...,\bmg{\pi}_{t-1} \right]} & (t=T-m+2,...,T-r) \\
\underset{(T \times  (m+T-r-1))}{\left[ \bm{F}, \bmg{\pi}_{t-(T-r)+1},...,\bmg{\pi}_{t-1} \right]} & (t=T-r+1,...,T)  \\
\end{cases}.
\end{eqnarray*}
Note that the last group is empty when $r=0$. For any $\bmg{\varphi}$, the rank of each block does not exceed its number of columns, so that $\rank [ \bm{C}_{x_1 \eps}^{pre1} ] \le m$ and $\rank [ \bm{C}_{x_t \eps}^{pre1} ] \le m+t-1$ for $t=2,...,T-m+1$. Moreover, for $t=T-m+2,...,T$, the number of rows of $\bm{C}_{x_t \eps}^{pre1}$ is smaller than the number of columns, so that it does not have full column rank and $\rank [ \bm{C}_{x_t \eps}^{pre1} ] \le T$. Then, we have 
\begin{eqnarray}
\rank\left[ \bm{C}_{x \eps}^{pre1} \right] &=&  \rank\left[ \bm{C}_{x_1 \eps}^{pre1} \right]  + \sum_{t=2}^{T-m+1} \rank\left[ \bm{C}_{x_t \eps}^{pre1} \right]  + \sum_{t=T-m+2}^{T-r} \rank\left[ \bm{C}_{x_t \eps}^{pre1} \right]  + \sum_{t=T-r+1}^T \rank \left[ \bm{C}_{x_t \eps}^{pre1} \right] \notag \\
& \le & m + \sum_{t=2}^{T-m+1} (m+t-1)  + \sum_{t=T-m+2}^{T-r} T  + \sum_{t=T-r+1}^T T \notag \\
& = & m + \sum_{t=2}^{T-m+1} (m+t-1)  +  (m-1)T. \label{rk_pre}
\end{eqnarray}
Next, counting the parameters in the same groups, we have
\begin{eqnarray}
\dim (\bmg{\sigma}_{x \eps}^{pre1}) &=& \dim (\bmg{\sigma}_{x_1 \eps}^{pre1}) + \sum_{t=2}^{T-m+1} \dim (\bmg{\sigma}_{x_t \eps}^{pre1}) + \sum_{t=T-m+2}^{T-r} \dim (\bmg{\sigma}_{x_t \eps}^{pre1})  + \sum_{t=T-r+1}^T \dim (\bmg{\sigma}_{x_t \eps}^{pre1}) \notag \\
&=& m + \sum_{t=2}^{T-m+1} (m+t-1)  + \sum_{t=T-m+2}^{T-r} (m+t-1)  + \sum_{t=T-r+1}^T (m+T-r-1) \notag \\
&=& m + \sum_{t=2}^{T-m+1} (m+t-1) + \frac{(m+r)(m-r-1)}{2} + (m-1)T. \label{dim_pre}
\end{eqnarray}
Hence, from (\ref{rk_pre}) and (\ref{dim_pre}), we have
\begin{eqnarray*}
\rank\left[ \bm{C}_{x \eps}^{pre1} \right] \le \dim (\bmg{\sigma}_{x \eps}^{pre1}) - \frac{(m+r)(m-r-1)}{2}
= \dim (\bmg{\sigma}_{x \eps}^{pre1}) - \left( \frac{m(m-1)}{2} - \frac{r(r+1)}{2} \right).
\end{eqnarray*}

\paragraph{(d)}
For $t=1,...,T-m+1$, $\bm{C}_{x_t \eps}^{pre2} = [ \bm{F}, \bmg{\pi}_1,...,\bmg{\pi}_{t-1} ]$ consists of the first $m+t-1$ columns of the $T \times T$ matrix in Assumption \ref{assRKXEG}(c), so that it has full column rank with $\rank [ \bm{C}_{x_t \eps}^{pre2} ] = m+t-1$ under Assumption \ref{assRKXEG}(c). For $t=T-m+2,...,T$, $\bm{C}_{x_t \eps}^{pre2} = \bm{I}_T$ has full rank. Thus, since $\bm{C}_{x_t \eps}^{pre2}$ has full column rank for $t=1,...,T$, $\bm{C}_{x \eps}^{pre2}$ has full column rank.

\paragraph{(e)}
For $r \ge m$, let us categorize $\bm{C}_{x_t \eps}^{endo1}$ as follows:
\begin{eqnarray*}
\bm{C}_{x_t \eps}^{endo1} = 
\begin{cases}
\underset{(T \times (m+t))}{\left[ \bm{F}, \bmg{\pi}_1,...,\bmg{\pi}_t \right]} & (t=1,...,T-r) \\
\underset{(T \times (m+T-r))}{\left[ \bm{F}, \bmg{\pi}_{t-(T-r)+1},...,\bmg{\pi}_t \right]} & (t=T-r+1,...,T) \\
\end{cases}.
\end{eqnarray*}
Under Assumption \ref{assRKXEG}(d), $\bm{C}_{x_t \eps}^{endo1}$ has full column rank for $t=1,...,T$. Thus, $\bm{C}_{x \eps}^{endo1}$ has full column rank.

\paragraph{(f)}
For $r \le m-1$, let us categorize $\bm{C}_{x_t \eps}^{endo1}$ as follows:
\begin{eqnarray*}
\bm{C}_{x_t \eps}^{endo1} = 
\begin{cases}
\underset{(T \times (m+t))}{\left[ \bm{F}, \bmg{\pi}_1,...,\bmg{\pi}_t \right]} & (t=1,...,T-m) \\
\underset{(T \times (m+t))}{\left[ \bm{F}, \bmg{\pi}_1,...,\bmg{\pi}_t \right]} & (t=T-m+1,...,T-r) \\
\underset{(T \times (m+T-r))}{\left[ \bm{F}, \bmg{\pi}_{t-(T-r)+1},...,\bmg{\pi}_t \right]} & (t=T-r+1,...,T)  \\
\end{cases}.
\end{eqnarray*}
Note that the last group is empty when $r=0$. 
For any $\bmg{\varphi}$, we have $\rank [ \bm{C}_{x_t \eps}^{endo1} ] \le m+t$ for $t=1,...,T-m$, since the rank of a matrix does not exceed its number of columns. Moreover, for $t=T-m+1,...,T$, the number of rows of $\bm{C}_{x_t \eps}^{endo1}$ is smaller than the number of columns, so that it does not have full column rank and $\rank [ \bm{C}_{x_t \eps}^{endo1} ] \le T$. Then, we have 
\begin{eqnarray}
\rank\left[ \bm{C}_{x \eps}^{endo1} \right] &=& \sum_{t=1}^{T-m} \rank\left[ \bm{C}_{x_t \eps}^{endo1} \right]  + \sum_{t=T-m+1}^{T-r} \rank\left[ \bm{C}_{x_t \eps}^{endo1} \right]  + \sum_{t=T-r+1}^T \rank \left[ \bm{C}_{x_t \eps}^{endo1} \right] \notag \\
&\le&  \sum_{t=1}^{T-m} (m+t)  + \sum_{t=T-m+1}^{T-r} T  + \sum_{t=T-r+1}^T T =  \sum_{t=1}^{T-m} (m+t)  +  mT. \label{rk_endo}
\end{eqnarray}
Next, counting the parameters in the same groups, we have
\begin{eqnarray}
\dim (\bmg{\sigma}_{x \eps}^{endo1}) &=&  \sum_{t=1}^{T-m} \dim (\bmg{\sigma}_{x_t \eps}^{endo1 }) + \sum_{t=T-m+1}^{T-r} \dim (\bmg{\sigma}_{x_t \eps}^{endo1 })  + \sum_{t=T-r+1}^T \dim (\bmg{\sigma}_{x_t \eps}^{endo1 }) \notag \\
&=& \sum_{t=1}^{T-m} (m+t)  + \sum_{t=T-m+1}^{T-r} (m+t)  + \sum_{t=T-r+1}^T (m+T-r) \notag \\
&=& \sum_{t=1}^{T-m} (m+t) + \frac{(m-r)(m+r+1)}{2} + mT. \label{dim_endo}
\end{eqnarray}
Hence, from (\ref{rk_endo}) and (\ref{dim_endo}),  we have
\begin{eqnarray*}
\rank\left[ \bm{C}_{x \eps}^{endo1} \right] \le \dim (\bmg{\sigma}_{x \eps}^{endo1}) - \frac{(m-r)(m+r+1)}{2}
= \dim (\bmg{\sigma}_{x \eps}^{endo1}) - \left( \frac{m(m+1)}{2} - \frac{r(r+1)}{2} \right). 
\end{eqnarray*}

\paragraph{(g)}
For $t=1,...,T-m$, $\bm{C}_{x_t \eps}^{endo2} = [ \bm{F}, \bmg{\pi}_1,...,\bmg{\pi}_{t} ]$ consists of the first $m+t$ columns of the $T \times T$ matrix in Assumption \ref{assRKXEG}(e), so that it has full column rank with $\rank [ \bm{C}_{x_t \eps}^{endo2} ] = m+t$ under Assumption \ref{assRKXEG}(e). For $t=T-m+1,...,T$, $\bm{C}_{x_t \eps}^{endo2} = \bm{I}_T$ has full rank. Thus, since $\bm{C}_{x_t \eps}^{endo2}$ has full column rank for $t=1,...,T$, $\bm{C}_{x \eps}^{endo2}$ has full column rank.

\subsubsection{Proof of Theorem \ref{thm1_PRE}} \label{proof_thm1_PRE}
The proofs of (a), (b), (d), (e) and (g) follow that of Theorem \ref{thm1} and are hence omitted. Lemma \ref{lemI_mom} holds with $\bm{H}_{x\eps}^{\star}(\bmg{\varphi},\bmg{\omega}_{x\eps})$ replaced by $\bm{H}_{x\eps}^{j}(\bmg{\varphi},\bmg{\sigma}_{x\eps}^{j})$, with the same proof, and Lemma \ref{lem2}(a) and (b) are replaced by the corresponding parts of Lemmas \ref{lem3_PRE} and \ref{lem4_PRE}. 
For the proof of (c), note that $\bm{H}_{zz}^{pre1}(\bmg{\theta}^{pre1})$ depends on $\bmg{\sigma}_{x\eps}^{pre1}$ only through $\bm{H}_{x\eps}^{pre1}(\bmg{\varphi},\bmg{\sigma}_{x\eps}^{pre1})$, and that $\VEC[\bm{H}_{x\eps}^{pre1\prime}(\bmg{\varphi},\bmg{\sigma}_{x\eps}^{pre1})] = \bm{C}_{x\eps}^{pre1}(\bmg{\varphi})\bmg{\sigma}_{x\eps}^{pre1}$ by Lemma \ref{lem3_PRE}(b). By Lemma \ref{lem4_PRE}(c), $\bm{C}_{x\eps}^{pre1}(\bmg{\varphi}^{0})$ does not have full column rank, so that there exists $\bm{d} \neq \bm{0}$ such that $\bm{C}_{x\eps}^{pre1}(\bmg{\varphi}^{0})\bm{d} = \bm{0}$. For a scalar $\tau$, let $\bmg{\theta}^{pre1}(\tau)$ be the vector obtained from $\bmg{\theta}^{pre1,0}$ by replacing $\bmg{\sigma}_{x\eps}^{pre1,0}$ with $\bmg{\sigma}_{x\eps}^{pre1,0} + \tau\bm{d}$. Then, we have $\bm{H}_{zz}^{pre1}(\bmg{\theta}^{pre1}(\tau)) = \bm{H}_{zz}^{pre1}(\bmg{\theta}^{pre1,0})$ for every $\tau$. Since $\bmg{\theta}^{pre1}(\tau) \neq \bmg{\theta}^{pre1,0}$ for $\tau \neq 0$ and $\bmg{\theta}^{pre1}(\tau) \to \bmg{\theta}^{pre1,0}$ as $\tau \to 0$, every neighborhood of $\bmg{\theta}^{pre1,0}$ contains a point other than $\bmg{\theta}^{pre1,0}$ that gives the same model-implied covariance matrix. Hence, $\bmg{\theta}^{pre1,0}$ is not locally identified. The proof of (f) is the same, with Lemmas \ref{lem3_PRE}(d) and \ref{lem4_PRE}(f) in place of Lemmas \ref{lem3_PRE}(b) and \ref{lem4_PRE}(c). 

\newpage

\subsection{Proofs for Section \ref{sec_ERR} (specification of the error term)}

\subsubsection{Proof of Proposition \ref{prop2_GEN}}   \label{proof_prop2_GEN}
We derive the expressions of $\bm{h}_{\eps \eps}=\VECH \left[ \bm{H}_{\eps \eps} \right] = \mathbb{D}_T^+ \VEC \left[ \bm{H}_{\eps \eps} \right]$ for the case $\eps_{it} = \eps_{it}^G$ since $\eps_{it}^G$ is the most general expression.  
Note that $\bmg{\Sigma}_{vv}$ can be written as
\begin{eqnarray*}
\bmg{\Sigma}_{vv}=\diag(\sigma_{vv,1},...,\sigma_{vv,T}) = \sigma_{vv,1} \bm{i}_1 \bm{i}_1' +  \cdots + \sigma_{vv,T} \bm{i}_T \bm{i}_T'  
\end{eqnarray*}
where $\bm{i}_t$ is the $t$th column of $\bm{I}_T$. Then, we have
\begin{eqnarray*}
\VEC \left[ \bmg{\Sigma}_{vv} \right] &=& \sigma_{vv,1} \left( \bm{i}_1 \otimes \bm{i}_1 \right) + \cdots + \sigma_{vv,T} \left( \bm{i}_T \otimes \bm{i}_T \right) \\
&=&  \left[
\begin{array}{ccc}
\left( \bm{i}_1 \otimes \bm{i}_1 \right)  &  \cdots & \left( \bm{i}_T \otimes \bm{i}_T \right)
\end{array}
\right] \left[
\begin{array}{c}
\sigma_{vv,1} \\
\vdots \\
\sigma_{vv,T}
\end{array}
\right] = \mathbb{V}_T \bmg{\sigma}_{vv}
\end{eqnarray*}
where $\mathbb{V}_T$ can also be written as $\mathbb{V}_T=\diag(\bm{i}_1, \bm{i}_2,...,\bm{i}_T)$. Then, $\bm{h}_{\eps \eps}$ can be written as
\begin{eqnarray}
\bm{h}_{\eps \eps } &=&  \mathbb{D}_{T}^{+}\VEC \left[ \bm{F}_{obs} \bmg{\Sigma}_{\kappa\kappa }\bm{F}_{obs}^{\prime } \right] + \mathbb{D}_{T}^{+}\VEC \left[ \bm{F}_{est} \bmg{\Sigma}_{\lambda \lambda }\bm{F}_{est}^{\prime } \right] +\mathbb{D}_{T}^+ \VEC \left[ \bmg{\Pi} \bmg{\Sigma }_{vv} \bmg{\Pi}' \right] \notag \\
 &=&  \mathbb{D}_{T}^{+}\left( \bm{F}_{obs} \otimes \bm{F}_{obs} \right) \mathbb{D}_{m_{obs}}\VECH \left[ \bmg{\Sigma }_{\kappa \kappa } \right] + \mathbb{D}_{T}^{+}\left( \bm{F}_{est} \otimes \bm{F}_{est} \right) \mathbb{D}_{m_{est}}\VECH \left[ \bmg{\Sigma }_{\lambda \lambda }\right] \notag \\
&&  +\mathbb{D}_{T}^+ \left( \bmg{\Pi} \otimes \bmg{\Pi} \right) \VEC \left[ \bmg{\Sigma}_{vv} \right] \notag \\
&=& \mathbb{D}_{T}^{+}  \left[ 
\begin{array}{ccc}
\left( \bmg{\Pi} \otimes \bmg{\Pi} \right) \mathbb{V}_T  &  \left( \bm{F}_{obs} \otimes \bm{F}_{obs} \right) \mathbb{D}_{m_{obs}} & \left( \bm{F}_{est} \otimes \bm{F}_{est} \right) \mathbb{D}_{m_{est}}
\end{array}
\right] \left[ 
\begin{array}{c}
\bmg{\sigma }_{vv} \\ 
\bmg{\sigma }_{\kappa \kappa } \\
\bmg{\sigma }_{\lambda \lambda }
\end{array}
\right] \notag \\
&=&  \bm{C}_{\eps \eps } \left( \bmg{\varphi} \right) \bmg{\sigma}_{\eps \eps }. \label{sig_epseps}
\end{eqnarray}
Results associated with the remaining cases $\eps_{it}^A,...,\eps_{it}^F$ can be easily obtained from this.

\subsubsection{Preliminary lemmas} \label{sec_prelim_MA}

This subsection gives three lemmas. Lemmas \ref{lemS_MA} and \ref{lemS_A} are used in the proof of Theorem \ref{thm1_GEN} in Section \ref{proof_thm1_GEN}. Lemma \ref{lemS_MA} concerns the moving average part of $\bm{H}_{\eps \eps}$, and Lemma \ref{lemS_A} concerns its common component. Lemma \ref{lemS_VAR} shows that Assumptions \ref{assAR} and \ref{assOBS} are sufficient for Assumption \ref{assVARID}, and it is used in Section \ref{sec_varid} and in the proof of Corollary \ref{cor_cases} in Section \ref{proof_cor_cases}. Throughout, the derivatives are evaluated at the true value $\bmg{\theta}_{\eps \eps}^{0}$, and, for an increment $\dif \bmg{\theta}_{\eps \eps}$, $\dif \bm{H}_{\eps \eps}$ denotes the differential defined in (\ref{dHdef}). It is built from the differentials of the components of $\bm{H}_{\eps \eps}$, namely the symmetric matrices $\dif \bmg{\Sigma}_{\kappa \kappa}$ and $\dif \bmg{\Sigma}_{\lambda \lambda}$, $\dif \bm{F}_{est} = \left[ (\dif \bmg{\Phi})', \bm{0} \right]'$, $\dif \bmg{\Sigma}_{vv} = \diag(\dif \bmg{\sigma}_{vv})$ and $\dif \bmg{\Pi} = \sum_{k=1}^{T-1} \left( \dif \psi_k \right) \bm{J}_k$. Here $\bm{J}_k$ denotes the $T \times T$ matrix whose $(t,s)$ element is one if $t-s=k$ and zero otherwise, that is, the matrix with ones on the $k$th subdiagonal and zeros elsewhere. Thus we have $\bm{J}_0 = \bm{I}_T$, $\bm{J}_k = \bm{J}_1^{k}$ for $k=1,...,T-1$, and $\bm{J}_1^{k} = \bm{0}$ for $k \ge T$. A matrix of the form $\sum_{k=0}^{T-1} c_k \bm{J}_k$, that is, a lower triangular Toeplitz matrix, is a polynomial in $\bm{J}_1$. Two such matrices therefore commute, and their product is of the same form.

\bigskip

\begin{lemmaS} \label{lemS_MA}
Let $\psi_0^{0}=1$ and let $\psi_k^{0}$, $(k=1,...,T-1)$, be the true values of the moving average coefficients, so that $\Pz = \sum_{k=0}^{T-1} \psi_k^{0} \bm{J}_k$. Then:
\begin{itemize}
\item[(a)] $(\Pz)^{-1} = \sum_{k=0}^{T-1} a_k \bm{J}_k$, where $a_0,a_1,...,a_{T-1}$ are defined by
\begin{eqnarray}
a_0 = 1, \qquad a_k = - \sum_{j=1}^{k} \psi_j^{0} a_{k-j}, \qquad (k=1,...,T-1). \label{ainv}
\end{eqnarray}
\item[(b)] $\dif \bmg{\Gamma} := (\Pz)^{-1} \left( \dif \bmg{\Pi} \right) = \sum_{k=1}^{T-1} \left( \dif \gamma_k \right) \bm{J}_k$, where
\begin{eqnarray*}
\dif \gamma_k = \sum_{j=1}^{k} a_{k-j} \dif \psi_j = \dif \psi_k + \sum_{j=1}^{k-1} a_{k-j} \dif \psi_j, \qquad (k=1,...,T-1).
\end{eqnarray*}
\item[(c)] $\dif \bmg{\gamma} = \bm{A} \dif \bmg{\psi}$, where
\begin{eqnarray*}
\underset{((T-1) \times (T-1))}{\bm{A}} = \left[  \begin{array}{ccccc}
  1 &  &  &  &   \bm{0} \\
  a_{1} & 1 &  &  &    \\
  a_{2} & a_1 & 1 &  &  \\
  \vdots & \ddots  &  \ddots & \ddots  &  \\
  a_{T-2} &   \cdots  & a_{2} & a_1 & 1
  \end{array}
\right] .
\end{eqnarray*}
Since $\bm{A}$ is lower triangular with ones on the diagonal, it is nonsingular, and $\dif \bmg{\gamma} = \bm{0}$ if and only if $\dif \bmg{\psi} = \bm{0}$.
\end{itemize}
\end{lemmaS}

\begin{proof}
(a) Let $\bm{A}^{\ast} = \sum_{j=0}^{T-1} a_j \bm{J}_j$ and recall that $\bm{J}_k = \bm{J}_1^{k}$, so that $\bm{J}_i \bm{J}_j = \bm{J}_1^{i+j}$, which is $\bm{J}_{i+j}$ when $i+j \le T-1$ and $\bm{0}$ when $i+j \ge T$. Then, we have 
\begin{eqnarray*}
\Pz \bm{A}^{\ast} = \left( \sum_{i=0}^{T-1} \psi_i^{0} \bm{J}_i \right) \left( \sum_{j=0}^{T-1} a_j \bm{J}_j \right) = \sum_{i=0}^{T-1} \sum_{j=0}^{T-1} \psi_i^{0} a_j \bm{J}_1^{i+j} = \sum_{k=0}^{T-1} c_k \bm{J}_k,
\end{eqnarray*}
where the last equality collects the pairs $(i,j)$ with $i+j=k$ and drops those with $i+j \ge T$, so that
\begin{eqnarray*}
c_k = \sum_{j=0}^{k} \psi_{k-j}^{0} a_j, \qquad (k=0,1,...,T-1).
\end{eqnarray*}
For $k=0$, $c_0 = \psi_0^{0} a_0 = 1$ because $\psi_0^{0}=1$ and $a_0=1$. For $k \ge 1$, separating the term with $j=k$ and writing $i=k-j$ in the remaining sum, we have
\begin{eqnarray*}
c_k = \psi_0^{0} a_k + \sum_{j=0}^{k-1} \psi_{k-j}^{0} a_j = a_k + \sum_{i=1}^{k} \psi_i^{0} a_{k-i} = 0
\end{eqnarray*}
by the recursion (\ref{ainv}). Hence we have $\Pz \bm{A}^{\ast} = c_0 \bm{J}_0 = \bm{I}_T$. Since $\Pz$ and $\bm{A}^{\ast}$ are square matrices, this gives $\bm{A}^{\ast} = (\Pz)^{-1}$.

(b) By noting that the diagonal elements of $\dif \bmg{\Pi} = \sum_{j=1}^{T-1} \left( \dif \psi_j \right) \bm{J}_j$ are zero, we have
\begin{eqnarray*}
\dif \bmg{\Gamma} = (\Pz)^{-1} \left( \dif \bmg{\Pi} \right) = \left( \sum_{i=0}^{T-1} a_i \bm{J}_i \right) \left( \sum_{j=1}^{T-1} \left( \dif \psi_j \right) \bm{J}_j \right) = \sum_{i=0}^{T-1} \sum_{j=1}^{T-1} a_i \left( \dif \psi_j \right) \bm{J}_1^{i+j} .
\end{eqnarray*}
Collecting the pairs with $i+j=k$ and dropping those with $i+j \ge T$ gives $\dif \bmg{\Gamma} = \sum_{k=1}^{T-1} \left( \dif \gamma_k \right) \bm{J}_k$ with
\begin{eqnarray*}
\dif \gamma_k = \sum_{j=1}^{k} a_{k-j} \dif \psi_j = a_0 \dif \psi_k + \sum_{j=1}^{k-1} a_{k-j} \dif \psi_j = \dif \psi_k + \sum_{j=1}^{k-1} a_{k-j} \dif \psi_j.
\end{eqnarray*}

(c) The expression for $\dif \gamma_k$ in (b) says that the $k$th element of $\dif \bmg{\gamma}$ is $\dif \psi_k$ plus a linear combination of $\dif \psi_1,...,\dif \psi_{k-1}$ with coefficients $a_{k-1},...,a_{1}$, which is the $k$th element of $\bm{A} \dif \bmg{\psi}$ for the matrix $\bm{A}$ displayed in the statement. Being lower triangular with ones on the diagonal, $\bm{A}$ has determinant one and is nonsingular, so that $\dif \bmg{\gamma} = \bm{A} \dif \bmg{\psi} = \bm{0}$ holds if and only if $\dif \bmg{\psi} = \bm{0}$.
\end{proof}

\begin{lemmaS} \label{lemS_A}
If $\bm{F}^{0}=\left[ \bm{F}_{obs}, \bm{F}_{est}^{0} \right]$ has full column rank, where $\bm{F}_{est}^{0} = \bm{F}_{est}(\bmg{\phi}^{0})$, then $\dif \bm{H}_{cc}=\bm{0}$ implies $\dif \bmg{\phi} = \bm{0}$, $\dif \bmg{\sigma}_{\kappa \kappa} = \bm{0}$,  and $\dif \bmg{\sigma}_{\lambda \lambda} = \bm{0}$.
\end{lemmaS}

\begin{proof}
Under the normalization $\bm{F}_{est}(\bmg{\phi}) = \left[ \bmg{\Phi}^{\prime}, \bm{I}_{m_{est}} \right]^{\prime}$, where $\bmg{\Phi}$ is $(T-m_{est}) \times m_{est}$ and $\bmg{\phi} = \VEC \left[ \bmg{\Phi} \right]$, we have $\bm{F}_{est}^{0} = \left[ \bmg{\Phi}^{0 \prime}, \bm{I}_{m_{est}} \right]^{\prime}$ and $\dif \bm{F}_{est} = \left[ \left( \dif \bmg{\Phi} \right)^{\prime}, \bm{0} \right]^{\prime}$. The equation to be solved is (\ref{dG}) with $\dif \bm{H}_{cc} = \bm{0}$, that is,
\begin{align}
\dif \bm{H}_{cc} &= \bm{F}_{obs} \left( \dif \bmg{\Sigma }_{\kappa \kappa } \right) \bm{F}_{obs}^{\prime} + \left( \dif \bm{F}_{est} \right) \bmg{\Sigma}_{\lambda \lambda}^{0} \bm{F}_{est}^{0 \prime} + \bm{F}_{est}^{0} \bmg{\Sigma}_{\lambda \lambda}^{0} \left( \dif \bm{F}_{est} \right)^{\prime} \notag \\
&\phantom{{}={}} + \bm{F}_{est}^{0} \left( \dif \bmg{\Sigma}_{\lambda \lambda} \right) \bm{F}_{est}^{0 \prime} = \bm{0}. \label{dGzero}
\end{align}
We first remove the second, third and fourth terms to isolate the first term. For this, let us define
\begin{eqnarray*}
\underset{T \times (T-m_{est})}{\bm{M}} = \left[ \bm{I}_{T-m_{est}}, \, -\bmg{\Phi}^{0} \right]^{\prime} ,
\end{eqnarray*}
which satisfies $\bm{M}^{\prime} \bm{F}_{est}^{0} = \bmg{\Phi}^{0} - \bmg{\Phi}^{0} = \bm{0}$. Premultiplying (\ref{dGzero}) by $\bm{M}^{\prime}$ and postmultiplying it by $\bm{M}$, we have
\begin{eqnarray*}
\bm{B} \left( \dif \bmg{\Sigma}_{\kappa \kappa} \right) \bm{B}^{\prime} = \bm{0}, \qquad \text{ where } \qquad  \underset{(T-m_{est}) \times m_{obs}}{\bm{B}} = \bm{M}^{\prime} \bm{F}_{obs} .
\end{eqnarray*}
If $\bm{B}$ has full column rank, premultiplying $\bm{B} \left( \dif \bmg{\Sigma}_{\kappa \kappa} \right) \bm{B}^{\prime} = \bm{0}$ by $\left( \bm{B}^{\prime} \bm{B} \right)^{-1} \bm{B}^{\prime}$ and postmultiplying it by $\bm{B} \left( \bm{B}^{\prime} \bm{B} \right)^{-1}$ gives $\dif \bmg{\Sigma}_{\kappa \kappa} = \bm{0}$, that is, $\dif \bmg{\sigma}_{\kappa \kappa} = \bm{0}$.

We now demonstrate that the matrix $\bm{B}$ has full column rank. To see this, let $\bm{B} \bm{a} = \bm{0}$ for some $m_{obs} \times 1$ vector $\bm{a}$, and partition the $T \times 1$ vector $\bm{F}_{obs} \bm{a}$ as $\left( \bm{u}_1^{\prime}, \bm{u}_2^{\prime} \right)^{\prime}$, where $\bm{u}_1$ has $T-m_{est}$ elements and $\bm{u}_2$ has $m_{est}$ elements. Then we have
\begin{eqnarray*}
\bm{0} = \bm{B} \bm{a} = \bm{M}^{\prime} \bm{F}_{obs} \bm{a} = \left[ \bm{I}_{T-m_{est}}, \, -\bmg{\Phi}^{0} \right] \left[ \begin{array}{c} \bm{u}_1 \\ \bm{u}_2 \end{array} \right] = \bm{u}_1 - \bmg{\Phi}^{0} \bm{u}_2,
\end{eqnarray*}
so that $\bm{u}_1 = \bmg{\Phi}^{0} \bm{u}_2$ and
\begin{eqnarray*}
\bm{F}_{obs} \bm{a} = \left[ \begin{array}{c} \bmg{\Phi}^{0} \bm{u}_2 \\ \bm{u}_2 \end{array} \right] = \left[ \begin{array}{c} \bmg{\Phi}^{0} \\ \bm{I}_{m_{est}} \end{array} \right] \bm{u}_2 = \bm{F}_{est}^{0} \bm{u}_2 .
\end{eqnarray*}
Hence we have $\bm{F}_{obs} \bm{a} - \bm{F}_{est}^{0} \bm{u}_2 = \bm{F}^{0} \left( \bm{a}^{\prime}, -\bm{u}_2^{\prime} \right)^{\prime} = \bm{0}$, and the full column rank of $\bm{F}^{0}$ gives $\bm{a} = \bm{0}$ (and $\bm{u}_2 = \bm{0}$). 

With $\dif \bmg{\Sigma}_{\kappa \kappa} = \bm{0}$, equation (\ref{dGzero}) reduces to its last three terms. Substituting $\bm{F}_{est}^{0} = \left[ \bmg{\Phi}^{0 \prime}, \bm{I}_{m_{est}} \right]^{\prime}$ and $\dif \bm{F}_{est} = \left[ \left( \dif \bmg{\Phi} \right)^{\prime}, \bm{0} \right]^{\prime}$ and partitioning the rows and the columns into the first $T-m_{est}$ and the last $m_{est}$, it reads
\begin{eqnarray*}
\dif \bm{H}_{cc} = \left[
\begin{array}{cc}
\ast & \left( \dif \bmg{\Phi} \right) \bmg{\Sigma}_{\lambda \lambda}^{0} + \bmg{\Phi}^{0} \left( \dif \bmg{\Sigma}_{\lambda \lambda} \right) \\
\ast & \dif \bmg{\Sigma}_{\lambda \lambda}
\end{array}
\right] = \bm{0},
\end{eqnarray*}
where the entries with $\ast$ are not needed. The block in the lower right corner gives $\dif \bmg{\Sigma}_{\lambda \lambda} = \bm{0}$, that is, $\dif \bmg{\sigma}_{\lambda \lambda} = \bm{0}$. The block in the upper right corner then reduces to $\left( \dif \bmg{\Phi} \right) \bmg{\Sigma}_{\lambda \lambda}^{0} = \bm{0}$, and  because $\bmg{\Sigma}_{\lambda \lambda}^{0}$ is positive definite, we have $\dif \bmg{\Phi} = \bm{0}$ and hence $\dif \bmg{\phi} = \VEC \left[ \dif \bmg{\Phi} \right] = \bm{0}$.
\end{proof}

\begin{lemmaS} \label{lemS_VAR}
(a) Assumption \ref{assAR} implies Assumption \ref{assVARID} and the full column rank of $\bm{F}^{0}$. (b) For $\eps_{it}=\eps_{it}^{j},(j=A,B,C)$, Assumption \ref{assOBS} implies Assumption \ref{assVARID}. For $\eps_{it}=\eps_{it}^{A}$, Assumption \ref{assOBS} holds whenever $T \ge 2$.
\end{lemmaS}

\begin{proof}
(a) We first write $\dif \bm{C}$ in terms of $\Ft$ of (\ref{Ftdef}), in a form that treats the observed and the estimated factors alike. Premultiplying (\ref{dG}) by $(\Pz)^{-1}$ and postmultiplying by $(\Pz)^{-1 \prime}$, we obtain
\begin{eqnarray}
\dif \bm{C} = \Ft_{obs} \left( \dif \bmg{\Sigma }_{\kappa \kappa } \right) \Ft_{obs}^{\prime} + \left( \dif \Ft_{est} \right) \bmg{\Sigma}_{\lambda \lambda}^{0} \Ft_{est}^{\prime} + \Ft_{est} \bmg{\Sigma}_{\lambda \lambda}^{0} \left( \dif \Ft_{est} \right)^{\prime} + \Ft_{est} \left( \dif \bmg{\Sigma}_{\lambda \lambda} \right) \Ft_{est}^{\prime}, \label{dCfull}
\end{eqnarray}
where $\dif \Ft_{est} = (\Pz)^{-1} \left( \dif \bm{F}_{est} \right)$. Let us define
\begin{eqnarray*}
\bm{Z} = \left[ \frac{1}{2} \Ft_{obs} \left( \dif \bmg{\Sigma}_{\kappa \kappa} \right), \ \left( \dif \Ft_{est} \right) \bmg{\Sigma}_{\lambda \lambda}^{0} + \frac{1}{2} \Ft_{est} \left( \dif \bmg{\Sigma}_{\lambda \lambda} \right) \right] \qquad (T \times m),
\end{eqnarray*}
whose $t$th row is denoted by $\bm{z}_t'$. Then,  (\ref{dCfull}) can be written as $\dif \bm{C} = \bm{Z} \Ft' + \Ft \bm{Z}'$, that is,
\begin{eqnarray}
\dif C_{ts} = \bm{z}_t' \ft_s + \ft_t' \bm{z}_s, \qquad t,s = 1,...,T. \label{dCZ}
\end{eqnarray}
Suppose that $\dif \bm{C}$ is diagonal, that is, that $\dif C_{ts}=0$ for all $s \neq t$. We show that $\dif C_{tt}=0$ for every $t$. Fix $t$, and let $\mathcal{A}=\mathcal{A}_t$ and $\mathcal{B}=\mathcal{B}_t$ be the two sets of rows of Assumption \ref{assAR}, which do not contain $t$. Each of $\mathcal{A}$ and $\mathcal{B}$ consists of $m$ rows, and for a set of rows $\mathcal{S}$ we write $\bm{Z}_{\mathcal{S}}$ and $\Ft_{\mathcal{S}}$ for the submatrices of $\bm{Z}$ and $\Ft$ formed from these rows. Since $\bm{Z}$ and $\Ft$ are $T \times m$, the four matrices $\bm{Z}_{\mathcal{A}}$, $\bm{Z}_{\mathcal{B}}$, $\Ft_{\mathcal{A}}$ and $\Ft_{\mathcal{B}}$ are all $m \times m$, and $\Ft_{\mathcal{A}}$ and $\Ft_{\mathcal{B}}$ are nonsingular by Assumption \ref{assAR}. We use three groups of the vanishing elements of $\dif \bm{C}$, all of which lie off the diagonal because $\mathcal{A}$, $\mathcal{B}$ and $\{ t \}$ are disjoint. Since $\dif C_{tt} = 2 \bm{z}_t' \ft_t$ by (\ref{dCZ}), the aim is to solve these equations for the unknown row $\bm{z}_t'$. We first solve the equations between $\mathcal{A}$ and $\mathcal{B}$ for $\bm{Z}_{\mathcal{A}}$ and $\bm{Z}_{\mathcal{B}}$ in terms of a single $m \times m$ matrix $\bm{Q}$, then solve the equations between $t$ and $\mathcal{B}$ and those between $t$ and $\mathcal{A}$ for $\bm{z}_t'$, and finally compare the two solutions.

Consider first the elements $\dif C_{ab}$ with $a \in \mathcal{A}$ and $b \in \mathcal{B}$. By (\ref{dCZ}) these equations read $\bm{Z}_{\mathcal{A}} \Ft_{\mathcal{B}}' + \Ft_{\mathcal{A}} \bm{Z}_{\mathcal{B}}' = \bm{0}$. Define the $m \times m$ matrix $\bm{Q} = ( \Ft_{\mathcal{A}} )^{-1} \bm{Z}_{\mathcal{A}}$, so that $\bm{Z}_{\mathcal{A}} = \Ft_{\mathcal{A}} \bm{Q}$. Substituting this gives $\Ft_{\mathcal{A}} \bm{Z}_{\mathcal{B}}' = - \Ft_{\mathcal{A}} \bm{Q} \Ft_{\mathcal{B}}'$, and solving for $\bm{Z}_{\mathcal{B}}$, which is possible because $\Ft_{\mathcal{A}}$ is nonsingular, gives $\bm{Z}_{\mathcal{B}}' = - \bm{Q} \Ft_{\mathcal{B}}'$. Thus we have
\begin{eqnarray*}
\bm{Z}_{\mathcal{A}} = \Ft_{\mathcal{A}} \bm{Q}, \qquad \bm{Z}_{\mathcal{B}} = - \Ft_{\mathcal{B}} \bm{Q}'.
\end{eqnarray*}

Next, the elements $\dif C_{tb}$ with $b \in \mathcal{B}$ read $\bm{z}_t' \Ft_{\mathcal{B}}' + \ft_t' \bm{Z}_{\mathcal{B}}' = \bm{0}$. Substituting $\bm{Z}_{\mathcal{B}}$ from above gives $\left( \bm{z}_t' - \ft_t' \bm{Q} \right) \Ft_{\mathcal{B}}' = \bm{0}$, and solving for $\bm{z}_t'$, which is possible because $\Ft_{\mathcal{B}}$ is nonsingular, gives $\bm{z}_t' = \ft_t' \bm{Q}$.

In the same way, the elements $\dif C_{ta}$ with $a \in \mathcal{A}$ read $\bm{z}_t' \Ft_{\mathcal{A}}' + \ft_t' \bm{Z}_{\mathcal{A}}' = \bm{0}$, and substituting $\bm{Z}_{\mathcal{A}}$ from above gives $\left( \bm{z}_t' + \ft_t' \bm{Q}' \right) \Ft_{\mathcal{A}}' = \bm{0}$. Solving for $\bm{z}_t'$, which is possible because $\Ft_{\mathcal{A}}$ is nonsingular, gives $\bm{z}_t' = - \ft_t' \bm{Q}'$.

We have thus obtained two expressions for the same row $\bm{z}_t'$, and equating them gives $\ft_t' \left( \bm{Q} + \bm{Q}' \right) = \bm{0}'$. Finally, by (\ref{dCZ}) with $s=t$ and the first of the two expressions, the diagonal element is
\begin{eqnarray*}
\dif C_{tt} = 2 \bm{z}_t' \ft_t = 2 \ft_t' \bm{Q} \ft_t = \ft_t' \left( \bm{Q} + \bm{Q}' \right) \ft_t = 0,
\end{eqnarray*}
where the third equality holds because the scalar $\ft_t' \bm{Q} \ft_t$ is equal to its transpose $\ft_t' \bm{Q}' \ft_t$.

Since $t$ is arbitrary, we have $\dif \bm{C}=\bm{0}$, which is Assumption \ref{assVARID}. Finally, $\Ft_{\mathcal{A}_t}$ is a nonsingular $m \times m$ submatrix of $\Ft$, so that $\Ft$, and hence $\bm{F} = \Pz \Ft$, has full column rank.

(b) There is no estimated factor, so that $\dif \bm{C} = \Ft_{obs} \left( \dif \bmg{\Sigma}_{\kappa \kappa} \right) \Ft_{obs}'$ by (\ref{dCfull}). Suppose that $\dif \bm{C}$ is diagonal and that $\dif C_{ss} \neq 0$ for some $s$. We derive a contradiction. Postmultiplying $\dif \bm{C}$ by $\bm{i}_s$, the $s$th column of $\bm{I}_T$, picks out the $s$th column of $\dif \bm{C}$, which is $\left( \dif C_{ss} \right) \bm{i}_s$ because $\dif \bm{C}$ is diagonal. Hence we have
\begin{eqnarray*}
\bm{i}_s = \left( \dif C_{ss} \right)^{-1} \left( \dif \bm{C} \right) \bm{i}_s = \Ft_{obs} \bm{c}, \qquad \bm{c} = \left( \dif C_{ss} \right)^{-1} \left( \dif \bmg{\Sigma}_{\kappa \kappa} \right) \Ft_{obs}' \bm{i}_s.
\end{eqnarray*}
Premultiplying $\bm{i}_s = \Ft_{obs} \bm{c}$ by $\Pz$ and using $\Ft_{obs} = (\Pz)^{-1} \bm{F}_{obs}$ gives $\bmg{\pi}_s^{0} = \Pz \bm{i}_s = \bm{F}_{obs} \bm{c}$, where $\bmg{\pi}_s^{0}$ is the $s$th column of $\Pz$. Then we have $\left[ \bm{F}_{obs}, \bmg{\pi}_s^{0} \right] \left( \bm{c}', -1 \right)' = \bm{0}$, so that this matrix does not have full column rank, which contradicts Assumption \ref{assOBS}. Therefore we have $\dif C_{ss} = 0$ for every $s$ and $\dif \bm{C} = \bm{0}$, which is Assumption \ref{assVARID}. For $\eps_{it}=\eps_{it}^{A}$ we have $\bm{F}_{obs} = \bmg{\iota}_T$ and $\Pz = \bm{I}_T$, so that $\bmg{\pi}_s^{0} = \bm{i}_s$ and $\left[ \bmg{\iota}_T, \bm{i}_s \right]$ has full column rank whenever $T \ge 2$.
\end{proof}

\subsubsection{Proof of Theorem \ref{thm1_GEN}} \label{proof_thm1_GEN}

Suppose first that Assumptions \ref{assMAID} and \ref{assVARID} hold. By Statement 1, it suffices to show that $\dif \bm{H}_{\eps \eps} = \bm{0}$ implies $\dif \bmg{\theta}_{\eps \eps} = \bm{0}$. Let $\dif \bm{H}_{\eps \eps} = \bm{0}$. Since $\Pz$ is nonsingular, this is equivalent to $\dif \bm{C} + \dif \bmg{\Omega} = \bm{0}$.

Below the diagonal, this equation is (\ref{eqC_ts}), so that Assumption \ref{assMAID} gives $\dif \bmg{\gamma} = \bm{0}$, and Lemma \ref{lemS_MA}(c) gives $\dif \bmg{\psi} = \bm{0}$. Then we have $\dif \bmg{\Omega} = \dif \bmg{\Sigma}_{vv}$ by (\ref{dOmega}), and the equation becomes $\dif \bm{C} + \dif \bmg{\Sigma}_{vv} = \bm{0}$. Since $\dif \bmg{\Sigma}_{vv}$ is diagonal, $\dif \bm{C}$ must be diagonal, and Assumption \ref{assVARID} gives $\dif \bm{C} = \bm{0}$. The diagonal elements then give $\dif \bmg{\sigma}_{vv} = \bm{0}$. Finally, $\dif \bm{C} = \bm{0}$ implies $\dif \bm{H}_{cc} = \bm{0}$ by (\ref{dC}), and Lemma \ref{lemS_A}, which applies because $\bm{F}^{0}$ has full column rank, gives $\dif \bmg{\phi} = \bm{0}$, $\dif \bmg{\sigma}_{\kappa \kappa} = \bm{0}$ and $\dif \bmg{\sigma}_{\lambda \lambda} = \bm{0}$. Hence we have $\dif \bmg{\theta}_{\eps \eps} = \bm{0}$.

Conversely, suppose that $\bm{D}_{\eps \eps}^{{\theta}_{\eps \eps}^{0}}$ has full column rank, so that Statement 1 holds. Note that $\dif \bmg{\sigma}_{vv}$ enters $\dif \bm{C} + \dif \bmg{\Omega}$ only through its diagonal, where $\dif \Omega_{tt} = \dif \sigma_{vv,t}$ by (\ref{dOmega}), and affects neither $\dif \bm{C}$ nor $\dif \bmg{\gamma}$. If Assumption \ref{assMAID} failed, there would be an increment with $\dif \bmg{\gamma} \neq \bm{0}$ whose elements of $\dif \bm{C} + \dif \bmg{\Omega}$ below the diagonal are zero. By symmetry, so are those above the diagonal, and replacing its $\dif \sigma_{vv,t}$ by $-\dif C_{tt}$ for every $t$ gives $\dif \bm{C} + \dif \bmg{\Omega} = \bm{0}$, that is, $\dif \bm{H}_{\eps \eps} = \bm{0}$, while $\dif \bmg{\psi} \neq \bm{0}$ by Lemma \ref{lemS_MA}(c). If Assumption \ref{assVARID} failed, there would be an increment with $\dif \bm{C}$ diagonal and different from $\bm{0}$. Setting $\dif \bmg{\psi} = \bm{0}$ and $\dif \sigma_{vv,t} = -\dif C_{tt}$ for every $t$ gives $\dif \bm{C} + \dif \bmg{\Omega} = \dif \bm{C} + \dif \bmg{\Sigma}_{vv} = \bm{0}$, while $\left( \dif \bmg{\phi}', \dif \bmg{\sigma}_{\kappa \kappa}', \dif \bmg{\sigma}_{\lambda \lambda}' \right)' \neq \bm{0}$ because $\dif \bm{C} \neq \bm{0}$. Either case contradicts Statement 1.

\subsubsection{Proof of Corollary \ref{cor_cases}} \label{proof_cor_cases}

Each specification is obtained from $\eps_{it}^{G}$ by removing some of the parameters, and $\dif \bm{H}_{\eps \eps}$ is then given by (\ref{dHdef}) without the increments of the removed parameters. The argument for the sufficiency part of Theorem \ref{thm1_GEN} applies to the remaining increments with two simplifications. First, when the idiosyncratic errors are serially uncorrelated ($\eps_{it}^{A}$, $\eps_{it}^{B}$, $\eps_{it}^{D}$ and $\eps_{it}^{F}$), we have $\bmg{\Pi} = \Pz = \bm{I}_T$ and $\dif \bmg{\Omega} = \dif \bmg{\Sigma}_{vv}$ from the outset, so that the step using Assumption \ref{assMAID} is not needed. Second, with the absent blocks of $\bm{F}^{0}$ removed, the full column rank of $\bm{F}^{0}$ and Assumption \ref{assVARID} follow from the conditions listed in the corollary, so that Lemma \ref{lemS_A} applies. When there are estimated factors ($\eps_{it}^{D}$, $\eps_{it}^{E}$, $\eps_{it}^{F}$ and $\eps_{it}^{G}$), both follow from Assumption \ref{assAR} by Lemma \ref{lemS_VAR}(a), with $\Ft = (\Pz)^{-1} \bm{F}^{0}$ reduced to the columns of the factors that are present. When there are none ($\eps_{it}^{A}$, $\eps_{it}^{B}$ and $\eps_{it}^{C}$), Assumption \ref{assOBS} implies both Assumption \ref{assVARID}, by Lemma \ref{lemS_VAR}(b), and the full column rank of $\bm{F} = \bm{F}_{obs}$. For $\eps_{it}^{A}$, Assumption \ref{assOBS} holds whenever $T \ge 2$. Under the conditions listed in (a)--(g), the argument therefore gives $\dif \bmg{\theta}_{\eps \eps} = \bm{0}$ whenever $\dif \bm{H}_{\eps \eps} = \bm{0}$, that is, Statement 1.

\newpage

\subsection{Proofs for Section \ref{sec_GEN} (general model)}

\subsubsection{Proof of Proposition \ref{prop1_GEN}}   \label{proof_prop1_GEN}
Since $\bm{B}_{11}(\bmg{\alpha})$ is lower triangular with ones on the diagonal, $\bm{B}(\bmg{\delta})$ is nonsingular, and (\ref{Bz2}) gives $\bm{z}_i = \bm{B}(\bmg{\delta}^{0})^{-1} ( \bmg{\mu}_z^{0} + \bm{u}_i )$. Hence, we have $\Var(\bm{z}_i) = \bm{B}(\bmg{\delta}^{0})^{-1} \Var(\bm{u}_i) ( \bm{B}(\bmg{\delta}^{0})^{-1} )'$. Under Assumptions \ref{assERRG}, \ref{assXK}, \ref{assYINIG}, \ref{assXINIG} and \ref{assWG}(i), we have $\Var(\bm{u}_i) = \bm{H}_{uu}(\bmg{\theta}_{uu}^{0})$, where the reparametrized rows take the values $\bmg{\vartheta}_{x_t\eps}^{(k)0} = ( \Cov(x_{it}^{(k)},\eps_{i1}),...,\Cov(x_{it}^{(k)},\eps_{iT}) )'$. The model-implied form $\bm{H}_{zz}(\bmg{\theta})$ is obtained by replacing the true values in $\bm{B}(\bmg{\delta}^{0})^{-1} \bm{H}_{uu}(\bmg{\theta}_{uu}^{0}) ( \bm{B}(\bmg{\delta}^{0})^{-1} )'$ with generic parameter values. The expression of $\bm{B}(\bmg{\delta})^{-1}$ follows from the block upper triangular form of $\bm{B}(\bmg{\delta})$, and (\ref{Hyy_10})--(\ref{Hz2z2_10}) are obtained by multiplying out the blocks.

\subsubsection{Proof of Theorem \ref{thm3_GEN}} \label{proof_thm3_GEN}
The proof follows that of Theorem \ref{thm2} in Section \ref{proof_thm2}, with two modifications. First, since $\bm{B}_{11}(\bmg{\alpha})$ is lower triangular with ones on the diagonal, $\bm{B}(\bmg{\delta})$ in (\ref{defB}) is nonsingular for any $\bmg{\delta}$. Hence, by Proposition \ref{prop1_GEN}, $\bm{H}_{zz}(\bmg{\theta}) = \bmg{\Sigma}_{zz}^{0}$ holds if and only if $\bm{H}_{uu}(\bmg{\theta}_{uu}) = \bm{B}(\bmg{\delta}) \bmg{\Sigma}_{zz}^{0} \bm{B}(\bmg{\delta})'$, that is, if and only if $\bmg{\Sigma}_{z_2z_2} = \bmg{\Sigma}_{z_2z_2}^{0}$, $\bm{H}_{z_2 \eps}(\bmg{\varphi},\bmg{\sigma}_{z_2\eps}) = \bm{R}_{z_2 \eps}(\bmg{\delta} \, ; \bmg{\sigma}_{zz}^{0})$ and $\bm{H}_{\eps \eps}(\bmg{\varphi},\bmg{\sigma}_{\eps\eps}) = \bm{R}_{\eps \eps}(\bmg{\delta} \, ; \bmg{\sigma}_{zz}^{0})$, where $\bm{R}_{\eps \eps}$ and $\bm{R}_{z_2 \eps}$ are given in (\ref{R_GEN}). Second, Lemma \ref{lem3}(a) is replaced by $\VEC [ \bm{H}_{z_2\eps}'(\bmg{\varphi},\bmg{\sigma}_{z_2\eps}) ] = \bm{C}_{z_2\eps}(\bmg{\varphi}) \bmg{\sigma}_{z_2\eps}$, where $\bm{C}_{z_2\eps}(\bmg{\varphi})$ is given in (\ref{C_z2eps}) and derived in Section \ref{proof_C_z2eps}, and Lemma \ref{lem3}(b) is replaced by the full column rank of $\bm{C}_{z_2\eps}(\bmg{\varphi}^{0})$, so that $\bmg{\sigma}_{z_2\eps}$ is determined from $\bm{H}_{z_2\eps}$ once $\bmg{\varphi}$ is known. Indeed, its blocks $\bm{C}_{x\eps}^{(k)}(\bmg{\varphi}^{0})$, $(k=1,...,K_x)$, have full column rank by Assumption \ref{assRKXEGG} and Lemma \ref{lem4_PRE}, and its blocks of the form $\bm{I} \otimes \bm{F}^{0}$ have full column rank because $\bm{F}^{0}$ has full column rank under Assumption \ref{assRKXEGG}, which is imposed on each of the $K_x \ge 1$ time-varying regressors. The remaining steps are the same as in the proof of Theorem \ref{thm2}.

\bigskip \newpage

\subsection{Proofs for Section \ref{sec_JAC} (linear expression and Jacobian matrix)}

\subsubsection{Proof of Proposition \ref{prop1_main}} \label{proof_prop1_main}
For notational simplicity, we omit the argument of functions and write, say, $\bm{H}_{zz}(\bmg{\theta})$ as $\bm{H}_{zz}$. Using (\ref{def_vecb}),  $\VECH \left[ \bm{H}_{zz} \right] $ can be written as
\begin{eqnarray*}
\bm{h}_{zz}  = \VECH \left[ \bm{H}_{zz}  \right] = \mathbb{Q}_{T,T} \VECB \left[ \bm{H}_{zz} \right]  =\mathbb{Q}_{T,T} \check{\bm{h}}_{zz}  =  \mathbb{Q}_{T,T}\left[ 
\begin{array}{c}
\VECH \left[ \bm{H}_{yy}^{\star} \right] \\ 
\VEC \left[ \bm{H}_{yx}^{\star} \right] \\ 
\VECH \left[ \bm{H}_{xx} \right]
\end{array}
\right]
\end{eqnarray*}
where $\bm{H}_{yy}^{\star}$, $\bm{H}_{yx}^{\star}$ and $\bm{H}_{xx}$ are defined in (\ref{H_yy_star}), (\ref{H_yx_star}) and (\ref{H_xx}), respectively. Note that $\VECH \left[ \bm{H}_{yy}^{\star} \right]$ and $\VEC \left[ \bm{H}_{yx}^{\star} \right]$ can be written as
\begin{eqnarray*}
\VECH \left[ \bm{H}_{yy}^{\star} \right] &=&  \VECH \left[ \bm{H}_{\eps \eps } \right] +\beta \mathbb{D}_{T}^{+}\VEC \left[  \bm{H}_{x\eps }^{\star \prime}   \right]  + \beta \mathbb{D}_{T}^{+} \mathbb{K}_{T,T} \VEC \left[  \bm{H}_{x\eps }^{\star \prime}  \right] + \beta^2 \VECH\left[ \bm{H}_{xx}  \right] \notag \\
&=& \bm{h}_{\eps \eps} +2 \beta \mathbb{D}_{T}^{+} \bm{h}_{x\eps}^{\star} + \beta^2  \bm{h}_{xx}, \\
\VEC \left[ \bm{H}_{yx}^{\star} \right] &=& \VEC\left[  \bm{H}_{x\eps }^{\star \prime} \right] + \beta \VEC\left[ \bm{H}_{xx} \right] = \bm{h}_{x\eps }^{\star} + \beta \VEC \left[ \bm{H}_{xx} \right] 
\end{eqnarray*}
where 
$\bm{h}_{\eps \eps}= \VECH \left[ \bm{H}_{\eps \eps} \right]$, $ \bm{h}_{x\eps }^{\star} = \VEC \left[ \bm{H}_{x \eps}^{\star \prime} \right]$, $\bm{h}_{xx}= \VECH \left[ \bm{H}_{xx} \right]$, and $\bm{H}_{\eps \eps}$ and $\bm{H}_{x \eps}^{\star}$ are defined in (\ref{H_eps_eps_E}) and (\ref{H_x_eps_star}), respectively. Here and below, we use $\mathbb{D}_{T}^{+}\mathbb{K}_{T,T} = \mathbb{D}_{T}^{+}$ (Lemma \ref{lemS1}(b)(ii)) and $\VEC [ \bm{H}_{xx} ] = \mathbb{D}_{T} \bm{h}_{xx}$. Then, we obtain
\begin{eqnarray*}
\check{\bm{h}}_{zz}\left( \bmg{\theta }\right) =\left[ 
\begin{array}{c}
\VECH \left[ \bm{H}_{yy}^{\star} \right] \\ 
\VEC \left[ \bm{H}_{yx}^{\star} \right] \\ 
\VECH \left[ \bm{H}_{xx} \right]
\end{array}
\right] = \left[ 
\begin{array}{ccc}
\bm{I}_{T^*} & 2 \beta \mathbb{D}_{T}^{+} & \beta^2 \bm{I}_{T^*} \\ 
\bm{0} &  \bm{I}_{T^2} & \beta \mathbb{D}_{T} \\ 
\bm{0} & \bm{0} & \bm{I}_{T^*}
\end{array}
\right] \left[ 
\begin{array}{c}
\bm{h}_{\eps \eps } \\ 
\bm{h}_{x\eps}^{\star} \\ 
\bm{h}_{xx}
\end{array}
\right] = \bmg{\Upsilon} \left( \beta \right)  \left[ 
\begin{array}{c}
\bm{h}_{\eps \eps } \\ 
\bm{h}_{x\eps}^{\star} \\ 
\bm{h}_{xx}
\end{array}
\right].
\end{eqnarray*}
Since $\bm{h}_{\eps \eps }= \bm{C}_{\eps \eps}(\bmg{\varphi}) \bmg{\sigma}_{\eps \eps}$ from Proposition \ref{prop2_GEN} with $\eps_{it}=\eps_{it}^G$, and  $\bm{h}_{x\eps}^{\star}= \VEC \left[ \bm{H}_{x \eps}^{\star \prime }(\bmg{\varphi}, \bmg{\omega}_{x \eps}) \right] = \bmg{\Gamma}_{x \eps}(\bmg{\varphi}) \bmg{\omega}_{x \eps}$ from Lemma \ref{lem2}(a),  we have
\begin{eqnarray*}
\left[
\begin{array}{c}
\bm{h}_{\eps \eps } \\ 
\bm{h}_{x\eps}^{\star} \\ 
\bm{h}_{xx}
\end{array}
\right] = \left[
\begin{array}{ccc}
\bm{C}_{\eps \eps} \left( \bmg{\varphi} \right)  & \bm{0} & \bm{0} \\
\bm{0} & \bmg{\Gamma}_{x \eps} \left( \bmg{\varphi} \right)  & \bm{0} \\
\bm{0} & \bm{0} & \bm{I}_{T^*} 
\end{array}
\right] \left[
\begin{array}{c}
\bmg{\sigma}_{\eps \eps} \\
\bmg{\omega}_{x \eps} \\
\bmg{\sigma}_{xx} \\
\end{array}
\right] = \bm{C}_{uu}(\bmg{\varphi}) \bmg{\theta}_2.
\end{eqnarray*}
Thus, we obtain $\bm{h}_{zz} = \mathbb{Q}_{T,T} \check{\bm{h}}_{zz} = \mathbb{Q}_{T,T} \bmg{\Upsilon} \left( \beta \right) \bm{C}_{uu}(\bmg{\varphi}) \bmg{\theta}_2$. 

\subsubsection{Proof of Proposition \ref{prop2_main}} \label{proof_prop2_main}
As in the proof of Proposition \ref{prop1_main}, $\bm{h}_{zz} = \mathbb{Q}_{T,T} ( \bm{h}_{yy}^{\star\prime}, \bm{h}_{yx}^{\star\prime}, \bm{h}_{xx}' )'$ with $\bm{h}_{xx} = \VECH [ \bm{H}_{xx} ] = \bmg{\sigma}_{xx}$, where $\bm{H}_{yy}^{\star}$ and $\bm{H}_{yx}^{\star}$ are defined in (\ref{H_yy_star}) and (\ref{H_yx_star}). The first two subvectors are given by
\begin{eqnarray*}
\bm{h}_{yy}^{\star} \left( \beta ,\bmg{\varphi},\bmg{\sigma}_{\eps\eps }, \bmg{\omega}_{x\eps }, \bmg{\sigma}_{xx} \right) &=& \VECH \left[ \bm{H}_{yy}^{\star} \right] =  \VECH \left[ \bm{H}_{\eps \eps }\left( \bmg{\varphi},\bmg{\sigma}_{\eps \eps }\right) \right]+2\beta \mathbb{D}_{T}^{+} \VEC \left[ \bm{H}_{x\eps}^{\star \prime} \left( \bmg{\varphi},\bmg{\omega}_{x\eps }\right) \right] +\beta ^{2}\bmg{\sigma}_{xx}, \\ 
\bm{h}_{yx}^{\star} \left( \beta ,\bmg{\varphi},\bmg{\omega}_{x\eps}, \bmg{\sigma}_{xx} \right) &=&  \VEC \left[ \bm{H}_{yx}^{\star} \right] =\VEC \left[ \bm{H}_{x\eps }^{\star \prime } \left( \bmg{\varphi},\bmg{\omega}_{x\eps }\right) \right] +\beta \VEC \left[ \bmg{\Sigma}_{xx} \right].
\end{eqnarray*}
From these, we have 
\begin{align*}
\dfrac{\partial \bm{h}_{yy}^{\star}}{\partial \beta } &= 2\mathbb{D}_{T}^{+} \bm{h}_{x\eps }^{\star} \left( \bmg{\varphi}, \bmg{\omega}_{x\eps} \right) + 2\beta \bmg{\sigma}_{xx}, & \dfrac{\partial \bm{h}_{yx}^{\star}}{\partial \beta } &= \VEC \left[ \bmg{\Sigma}_{xx} \right] \\
\dfrac{\partial \bm{h}_{yy}^{\star}}{\partial \bmg{\varphi}^{\prime }} & = \bm{D}_{\eps \eps }^{\varphi }(\bmg{\theta}_{\eps \eps}) + 2\beta \mathbb{D}_{T}^{+}\bm{D}_{x\eps }^{\varphi }(\bmg{\theta}_{x \eps}), & \dfrac{\partial \bm{h}_{yx}^{\star}}{\partial \bmg{\varphi}^{\prime }} &= \bm{D}_{x\eps }^{\varphi }(\bmg{\theta}_{x \eps}) \\
\dfrac{\partial \bm{h}_{yy}^{\star}}{\partial \bmg{\sigma}_{\eps \eps }^{\prime }} &= \bm{D}_{\eps \eps }^{\sigma _{\eps \eps }}(\bmg{\theta}_{\eps \eps}), & \dfrac{\partial \bm{h}_{yx}^{\star}}{\partial \bmg{\sigma}_{\eps \eps}^{\prime }} &=\bm{0} \\
 \dfrac{\partial \bm{h}_{yy}^{\star}}{\partial \bmg{\omega}_{x\eps}^{\prime }} &=2\beta \mathbb{D}_{T}^{+} \bmg{\Gamma}_{x\eps }\left( \bmg{\varphi}\right), & \dfrac{\partial \bm{h}_{yx}^{\star}}{\partial \bmg{\omega}_{x\eps }^{\prime }} &= \bmg{\Gamma}_{x\eps }\left( \bmg{\varphi}\right) \\
 \dfrac{\partial \bm{h}_{yy}^{\star}}{\partial \bmg{\sigma}_{xx}^{\prime }} &= \beta^2 \bm{I}_{T^*}, & \dfrac{\partial \bm{h}_{yx}^{\star}}{\partial \bmg{\sigma}_{xx}^{\prime }} &= \beta \mathbb{D}_T
\end{align*}
where $T^*=T(T+1)/2$. Then, we have
\begin{eqnarray*}
\frac{\partial \bm{h}_{zz} \left( \bmg{\theta} \right) }{\partial \bmg{\theta}^{\prime }} &=& \mathbb{Q}_{T,T} \left[ 
\begin{array}{ccccc}
\dfrac{\partial \bm{h}_{yy}^{\star}}{\partial \beta } & \dfrac{\partial \bm{h}_{yy}^{\star}}{\partial \bmg{\varphi}^{\prime }} & \dfrac{\partial \bm{h}_{yy}^{\star}}{\partial \bmg{\sigma}_{\eps \eps }^{\prime }} & \dfrac{\partial \bm{h}_{yy}^{\star}}{\partial \bmg{\omega}_{x\eps }^{\prime }} & \dfrac{\partial \bm{h}_{yy}^{\star}}{\partial \bmg{\sigma}_{xx}^{\prime }} \\ 
\dfrac{\partial \bm{h}_{yx}^{\star}}{\partial \beta } & \dfrac{\partial \bm{h}_{yx}^{\star}}{\partial \bmg{\varphi}^{\prime }} & \bm{0} & \dfrac{\partial \bm{h}_{yx}^{\star}}{\partial \bmg{\omega}_{x\eps }^{\prime }} & \dfrac{\partial \bm{h}_{yx}^{\star}}{\partial \bmg{\sigma}_{xx}^{\prime }} \\ 
\bm{0} & \bm{0} & \bm{0} & \bm{0} & \dfrac{\partial \bm{h}_{xx}}{\partial \bmg{\sigma}_{xx}^{\prime }}
\end{array}
\right] \\
&=& \mathbb{Q}_{T,T} \left[ 
\begin{array}{ccccc}
2\mathbb{D}_{T}^{+} \bm{h}_{x\eps }^{\star}   + 2\beta \bmg{\sigma}_{xx} & \bm{D}_{\eps \eps }^{\varphi }+2\beta \mathbb{D}_{T}^{+}\bm{D}_{x\eps }^{\varphi } & \bm{D}_{\eps \eps }^{\sigma _{\eps \eps }} & 2\beta \mathbb{D}_{T}^{+}\bmg{\Gamma}_{x\eps }  & \beta ^{2}\bm{I}_{T^*} \\ 
\VEC \left[ \bmg{\Sigma}_{xx} \right] & \bm{D}_{x\eps }^{\varphi } & \bm{0} & \bmg{\Gamma}_{x\eps}  & \beta \mathbb{D}_{T} \\ 
\bm{0} & \bm{0} & \bm{0} & \bm{0} & \bm{I}_{T^*}
\end{array}
\right] \\
&=& \mathbb{Q}_{T,T} \left[ 
\begin{array}{ccc}
\bm{I}_{T^*} & 2\beta \mathbb{D}_{T}^{+} & \beta ^{2}\bm{I}_{T^*} \\ 
\bm{0} & \bm{I}_{T^{2}} & \beta \mathbb{D}_{T} \\ 
\bm{0} & \bm{0} & \bm{I}_{T^*}
\end{array}
\right] \left[ 
\begin{array}{c:cc:c:c}
2\mathbb{D}_{T}^{+} \bm{h}_{x\eps }^{\star}  &  \bm{D}_{\eps \eps }^{\varphi } &  \bm{D}_{\eps \eps }^{\sigma _{\eps \eps }} & \bm{0}& \bm{0} \\ 
\VEC \left[ \bmg{\Sigma}_{xx} \right] & \bm{D}_{x\eps }^{\varphi } & \bm{0} & \bmg{\Gamma}_{x\eps } & \bm{0} \\ 
\bm{0} & \bm{0} & \bm{0} & \bm{0} & \bm{I}_{T^*}
\end{array}
\right] \\
&=&\mathbb{Q}_{T,T} \bmg{\Upsilon}(\beta) \bm{D}(\bmg{\theta})
\end{eqnarray*}

\subsubsection{Proof of Proposition \ref{prop3_GEN}}   \label{proof_prop3_GEN}
By using (\ref{def_vecb}),  $\VECH \left[ \bm{H}_{zz} \right] $ can be written as
\begin{eqnarray*}
\bm{h}_{zz}  = \VECH \left[ \bm{H}_{zz}  \right] = \mathbb{Q}_{T,p_{2}} \VECB \left[ \bm{H}_{zz} \right]  =\mathbb{Q}_{T,p_{2}} \check{\bm{h}}_{zz}  =  \mathbb{Q}_{T,p_{2}}\left[ 
\begin{array}{c}
\VECH \left[ \bm{H}_{yy} \right] \\ 
\VEC \left[ \bm{H}_{y z_{2}} \right] \\ 
\VECH \left[ \bm{H}_{z_{2}z_{2}} \right]
\end{array}
\right]
\end{eqnarray*}
where $\bm{H}_{yy}$, $\bm{H}_{yz_2 }$ and $\bm{H}_{z_2z_2}$ are defined in (\ref{Hyy_10}), (\ref{Hyz2_10}) and (\ref{Hz2z2_10}), respectively. Using Lemma \ref{lemS1}(a), and combining the two middle terms of $\VECH [ \bm{H}_{yy} ]$ by $\mathbb{D}_{T}^{+}\mathbb{K}_{T,T} = \mathbb{D}_{T}^{+}$ (Lemma \ref{lemS1}(b)(ii)), $\VECH \left[ \bm{H}_{yy} \right]$ and $\VEC \left[ \bm{H}_{yz_2} \right]$ can be written as
\begin{eqnarray*}
\VECH \left[ \bm{H}_{yy} \right] &=& \mathbb{D}_{T}^{+} \VEC \left[ \bm{B}_{11}^{-1} \bm{H}_{\eps \eps }\left( \bm{B}_{11}^{-1}\right)^{\prime }\right] - \mathbb{D}_{T}^{+}\VEC \left[ \bm{B}_{11}^{-1} \bm{H}_{z_{2}\eps }' \bm{B}_{12}^{\prime }\left( \bm{B}_{11}^{-1}\right)^{\prime }  \right]  \notag \\
&& \quad - \mathbb{D}_{T}^{+} \mathbb{K}_{T,T} \VEC \left[ \bm{B}_{11}^{-1} \bm{H}_{z_{2}\eps }' \bm{B}_{12}^{\prime }\left( \bm{B}_{11}^{-1}\right)^{\prime }  \right] + \mathbb{D}_{T}^{+}\VEC\left[ \bm{B}_{11}^{-1}\bm{B}_{12}\bm{H}_{z_{2}z_{2}}\bm{B}_{12}^{\prime }\left( \bm{B}_{11}^{-1}\right)^{\prime } \right] \notag \\
&=&\mathbb{D}_{T}^{+}\left( \bm{B}_{11}^{-1}\otimes \bm{B}_{11}^{-1}\right) \mathbb{D}_{T} \bm{h}_{\eps \eps}-2\mathbb{D}_{T}^{+}\left( \bm{B}_{11}^{-1}\bm{B}_{12} \otimes \bm{B}_{11}^{-1} \right) \bm{h}_{z_{2}\eps}  \notag \\
&& +\mathbb{D}_{T}^{+}\left( \bm{B}_{11}^{-1}\bm{B}_{12}\otimes \bm{B}_{11}^{-1}\bm{B}_{12}\right) \mathbb{D}_{p_{2}} \bm{h}_{z_{2}z_{2}},  \\
\VEC \left[ \bm{H}_{y z_2} \right] &=& \VEC\left[  \bm{B}_{11}^{-1} \bm{H}_{z_{2}\eps }' \right] - \VEC\left[ \bm{B}_{11}^{-1} \bm{B}_{12} \bm{H}_{z_{2}z_{2}} \right] \notag \\
&=& \left( \bm{I}_{p_{2}} \otimes \bm{B}_{11}^{-1} \right)\VEC \left[ \bm{H}_{z_{2}\eps }'\right] - \left( \bm{I}_{p_{2}} \otimes \bm{B}_{11}^{-1}\bm{B}_{12} \right) \VEC \left[ \bm{H}_{z_{2}z_{2}} \right] \\
&=& \left( \bm{I}_{p_{2}} \otimes  \bm{B}_{11}^{-1} \right) \bm{h}_{z_{2}\eps } -  \left( \bm{I}_{p_{2}} \otimes \bm{B}_{11}^{-1}\bm{B}_{12} \right) \mathbb{D}_{p_{2}} \bm{h}_{z_{2}z_{2}} 
\end{eqnarray*}
where 
$\bm{h}_{\eps \eps}= \VECH \left[ \bm{H}_{\eps \eps}(\bmg{\theta}_{\eps \eps}) \right]$, $ \bm{h}_{z_{2}\eps }= \VEC \left[ \bm{H}_{z_2 \eps}'(\bmg{\theta}_{z_2 \eps}) \right]$ and $\bm{h}_{z_{2}z_{2}}= \VECH \left[ \bm{H}_{z_2 z_2}(\bmg{\sigma}_{z_2 z_2}) \right]$. Here $\bm{H}_{\eps \eps}(\bmg{\theta}_{\eps \eps})$ is given in (\ref{eps_var}) and $\bm{H}_{z_2 \eps}(\bmg{\theta}_{z_2 \eps})$ is given in (\ref{def_Hz2eps}).

Then, we obtain
\begin{eqnarray}
&& \check{\bm{h}}_{zz}\left( \bmg{\theta }\right) =\left[ 
\begin{array}{c}
\VECH \left[ \bm{H}_{yy} \right] \\ 
\VEC \left[ \bm{H}_{y z_{2}} \right] \\ 
\VECH \left[ \bm{H}_{z_{2}z_{2}} \right]
\end{array}
\right] \notag \\
&=&\left[ 
\begin{array}{ccc}
\mathbb{D}_{T}^{+}\left( \bm{B}_{11}^{-1}\otimes \bm{B}_{11}^{-1}\right) \mathbb{D}_{T} & -2\mathbb{D}_{T}^{+}\left( \bm{B}_{11}^{-1}\bm{B}_{12} \otimes \bm{B}_{11}^{-1} \right) & \mathbb{D}_{T}^{+}\left( \bm{B}_{11}^{-1}\bm{B}_{12}\otimes \bm{B}_{11}^{-1}\bm{B}_{12}\right) \mathbb{D}_{p_{2}} \\ 
\bm{0} & \left( \bm{I}_{p_{2}} \otimes \bm{B}_{11}^{-1} \right) & -\left( \bm{I}_{p_{2}} \otimes \bm{B}_{11}^{-1}\bm{B}_{12} \right) \mathbb{D}_{p_{2}} \\ 
\bm{0} & \bm{0} & \bm{I}_{p_2^*}
\end{array}
\right] \left[ 
\begin{array}{c}
\bm{h}_{\eps \eps } \\ 
\bm{h}_{z_{2}\eps} \\ 
\bm{h}_{z_{2}z_{2}}
\end{array}
\right]  \notag \\
&=& \bmg{\Upsilon} \left( \bmg{\delta }\right) \VECB \left[ \bm{H}_{uu} \right] \label{eq73}
\end{eqnarray}
where $\bm{H}_{uu}$ is defined in (\ref{Sig_uu_10}).

By Proposition \ref{prop2_GEN} with $\eps_{it}=\eps_{it}^G$, we have $\bm{h}_{\eps \eps} = \bm{C}_{\eps \eps}(\bmg{\varphi}) \bmg{\sigma}_{\eps \eps}$. In addition, we have $\bm{h}_{z_2 z_2}=\bmg{\sigma}_{z_2 z_2}$, and $\bm{h}_{z_{2}\eps }= \VEC \left[ \bm{H}_{z_2 \eps}^{\prime }(\bmg{\theta}_{z_2 \eps}) \right] = \bm{C}_{z_2 \eps}(\bmg{\varphi}) \bmg{\sigma}_{z_2 \eps}$ by (\ref{C_z2eps}). Hence, we have
\begin{eqnarray}
\VECB \left[ \bm{H}_{uu} \right] = \left[
\begin{array}{c}
\bm{h}_{\eps \eps } \\ 
\bm{h}_{z_{2}\eps} \\ 
\bm{h}_{z_{2}z_{2}}
\end{array}
\right] = \left[
\begin{array}{ccc}
\bm{C}_{\eps \eps} \left( \bmg{\varphi} \right)  & \bm{0} & \bm{0} \\
\bm{0} & \bm{C}_{z_2 \eps} \left( \bmg{\varphi} \right)  & \bm{0} \\
\bm{0} & \bm{0} & \bm{I}_{p_2^*} 
\end{array}
\right] \left[
\begin{array}{c}
\bmg{\sigma}_{\eps \eps} \\
\bmg{\sigma}_{z_2 \eps} \\
\bmg{\sigma}_{z_2 z_2} \\
\end{array}
\right] = \bm{C}_{uu}(\bmg{\varphi}) \bmg{\theta}_2  \label{eqS85} 
\end{eqnarray}
Substituting (\ref{eqS85}) into (\ref{eq73}) gives
\begin{eqnarray}
\check{\bm{h}}_{zz}\left( \bmg{\theta }\right) = \bmg{\Upsilon} \left( \bmg{\delta }\right) \bm{C}_{uu}(\bmg{\varphi}) \bmg{\theta}_2. \label{h_check}
\end{eqnarray}
Premultiplying (\ref{h_check}) by $\mathbb{Q}_{T,p_2}$ gives the result, since $\bm{h}_{zz} = \mathbb{Q}_{T,p_2} \check{\bm{h}}_{zz}$.

\subsubsection{Derivation of (\ref{C_z2eps})} \label{proof_C_z2eps}
For notational simplicity, we omit the arguments of functions. For matrices $\bm{A}_1, ..., \bm{A}_n$ with the same number of rows, we have
\begin{equation*}
\VEC [ \bm{A}_1, ..., \bm{A}_n ] = ( \VEC [ \bm{A}_1 ]', ..., \VEC [ \bm{A}_n ]' )'.
\end{equation*}
Hence, (\ref{def_Hz2eps}) gives
\begin{eqnarray*}
\VEC \left[ \bm{H}_{z_2 \eps}' \right] = \left[
\begin{array}{c}
\VEC [ \bm{H}_{y_{ini}\eps}' ] \\
\VEC [ \bm{H}_{\widetilde{x}\eps}^{(1)\prime} ] \\
\vdots \\
\VEC [ \bm{H}_{\widetilde{x}\eps}^{(K_x)\prime} ] \\
\VEC [ \bm{H}_{w\eps}' ]
\end{array}
\right].
\end{eqnarray*}
Since $\bm{H}_{y_{ini}\eps}' = \bm{F} \bmg{\Sigma}_{y_{ini}\eta}'$ and $\VEC [ \bm{A} \bm{B} ] = ( \bm{I} \otimes \bm{A} ) \VEC [ \bm{B} ]$, we have $\VEC [ \bm{H}_{y_{ini}\eps}' ] = ( \bm{I}_{L_y} \otimes \bm{F} ) \bmg{\sigma}_{y_{ini}\eta}$. In the same way, we have $\VEC [ \bm{H}_{w\eps}' ] = ( \bm{I}_{K_w} \otimes \bm{F} ) \bmg{\sigma}_{w\eta}$. When $L_k = 0$, Lemma \ref{lem3_PRE} gives $\VEC [ \bm{H}_{\widetilde{x}\eps}^{(k)\prime} ] = \VEC [ \bm{H}_{x\eps}^{(k)\prime} ] = \bm{C}_{x\eps}^{(k)} \bmg{\sigma}_{x\eps}^{(k)}$. When $L_k \ge 1$, we have $\bm{H}_{\widetilde{x}\eps}^{(k)\prime} = [ \bm{F} \bmg{\Sigma}_{x_{ini}\eta}^{(k)\prime}, \bm{H}_{x\eps}^{(k)\prime} ]$, so that
\begin{eqnarray*}
\VEC [ \bm{H}_{\widetilde{x}\eps}^{(k)\prime} ] = \left[
\begin{array}{c}
( \bm{I}_{L_k} \otimes \bm{F} ) \bmg{\sigma}_{x_{ini}\eta}^{(k)} \\
\bm{C}_{x\eps}^{(k)} \bmg{\sigma}_{x\eps}^{(k)}
\end{array}
\right] = \bm{C}_{\widetilde{x}\eps}^{(k)} \bmg{\sigma}_{\widetilde{x}\eps}^{(k)}.
\end{eqnarray*}
Stacking these expressions in the order of $\bmg{\sigma}_{z_2\eps} = ( \bmg{\sigma}_{y_{ini}\eta}', \bmg{\sigma}_{\widetilde{x}\eps}^{(1)\prime}, ..., \bmg{\sigma}_{\widetilde{x}\eps}^{(K_x)\prime}, \bmg{\sigma}_{w\eta}' )'$ gives $\VEC [ \bm{H}_{z_2\eps}' ] = \bm{C}_{z_2\eps} \bmg{\sigma}_{z_2\eps}$ with $\bm{C}_{z_2\eps}$ in (\ref{C_z2eps}).

\newpage

\subsubsection{Proof of Proposition \ref{prop4_GEN}} \label{proof_prop4_GEN}
Note that the Jacobian of $\bm{h}_{zz}(\bmg{\theta})$ with respect to $\bmg{\theta}$ is given by
\begin{eqnarray*}
\bm{G} \left( \bmg{\theta} \right) = \frac{\partial \bm{h}_{zz} \left( \bmg{\theta} \right) }{\partial \bmg{\theta}^{\prime }} =  \mathbb{Q}_{T,p_2} \frac{\partial \check{\bm{h}}_{zz} \left( \bmg{\theta} \right) }{\partial \bmg{\theta}^{\prime }} = \mathbb{Q}_{T,p_2} \left[ 
\begin{array}{cccc}
\dfrac{\partial \check{\bm{h}}_{zz} \left(  \bmg{\theta} \right) }{\partial \bmg{\delta }^{\prime }} & \dfrac{\partial \check{\bm{h}}_{zz} \left(  \bmg{\theta} \right) }{\partial \bmg{\psi}^{\prime }} & \dfrac{\partial \check{\bm{h}}_{zz} \left(  \bmg{\theta} \right) }{\partial \bmg{\phi }^{\prime }} & \dfrac{\partial \check{\bm{h}}_{zz} \left(  \bmg{\theta} \right) }{\partial  \bmg{\theta}_{2}^{\prime }}
\end{array}
\right]
\end{eqnarray*}
where $\check{\bm{h}}_{zz}(\bmg{\theta})=\left[ \VECH \left[\bm{H}_{yy}(\bmg{\theta}) \right]',\VEC \left[\bm{H}_{yz_2}(\bmg{\theta}) \right]', \VECH \left[\bm{H}_{z_2z_2}(\bmg{\sigma}_{z_2 z_2}) \right]' \right]'$. 

First, recall that $\bm{B}(\bmg{\delta})=\left[ \bm{B}_1(\bmg{\delta})', \bm{B}_2' \right]'$ is defined in (\ref{defB}) and that only $\bm{B}_1(\bmg{\delta})$ depends on $\bmg{\delta}$, while $\bm{H}_{uu}$ does not. Hence, $\dif \bm{B}$ has $\dif \bm{B}_1$ in its first $T$ rows and zeros elsewhere. Since the first block column of $\bm{B}^{-1}$ in Proposition \ref{prop1_GEN} consists of $\bm{B}_{11}^{-1}$ and $\bm{0}$, $\bm{B}^{-1} (\dif \bm{B})$ has $\bm{B}_{11}^{-1} (\dif \bm{B}_1)$ in its first $T$ rows and zeros elsewhere. Using this and $\bm{B}^{-1} \bm{H}_{uu} ( \bm{B}^{-1} )' = \bm{H}_{zz}$, the differential of $\bm{H}_{zz}$ with respect to $\bmg{\delta }$ is given by
\begin{eqnarray*}
\dif \bm{H}_{zz} &=& \left( \dif \bm{B}^{-1}\right) \bm{H}_{uu}\left( \bm{B}^{-1}\right)^{\prime }+\left( \bm{B}^{-1}\right) \bm{H}_{uu}\left( \dif \bm{B}^{-1}\right)^{\prime } \\
&=&-\bm{B}^{-1}\left( \dif \bm{B}\right) \bm{B}^{-1}\bm{H}_{uu}\left( \bm{B}^{-1}\right)^{\prime } - \bm{B}^{-1} \bm{H}_{uu} \left( \bm{B}^{-1 }\right)^{\prime} \left( \dif \bm{B}^{\prime}\right) \left( \bm{B}^{-1}\right)^{\prime } \\
&=&-\left[ 
\begin{array}{c}
\bm{B}_{11}^{-1}\left( \dif \bm{B}_{1}\right) \\ 
\bm{0} 
\end{array}
\right]  \left[ 
\begin{array}{cc}
\bm{H}_{zy} & \bm{H}_{zz_{2}}
\end{array}
\right] -\left[ 
\begin{array}{c}
\bm{H}_{zy}^{\prime } \\ 
\bm{H}_{zz_{2}}^{\prime }
\end{array}
\right] \left[ 
\begin{array}{cc}
\left( \dif \bm{B}_{1}\right)^{\prime } \left( \bm{B}_{11}^{-1}\right)^{\prime } & \bm{0}  
\end{array}
\right]  \\
&=&\left[ 
\begin{array}{cc}
-\bm{B}_{11}^{-1}\left( \dif \bm{B}_{1}\right) \bm{H}_{zy}-\left\{ \bm{B}_{11}^{-1}\left( \dif \bm{B}_{1}\right) \bm{H}_{zy}\right\}^{\prime } & -\bm{B}_{11}^{-1}\left( \dif \bm{B}_{1}\right) \bm{H}_{zz_{2}} \\ 
-\left\{ \bm{B}_{11}^{-1}\left( \dif \bm{B}_{1}\right) \bm{H}_{zz_{2}}\right\}^{\prime } & \bm{0}
\end{array}
\right] = \left[ 
\begin{array}{cc}
\dif \bm{H}_{yy} & \dif \bm{H}_{yz_{2}} \\ 
\dif \bm{H}_{z_{2}y} & \dif \bm{H}_{z_{2}z_{2}} 
\end{array}
\right]. 
\end{eqnarray*}
Since $\bm{H}_{zz} = [ \bm{H}_{zy}, \bm{H}_{zz_2} ]$ and $\bm{B}_1(\bmg{\delta}) = [ \bm{B}_{11}(\bmg{\alpha}), \bm{B}_{12}(\bmg{\delta}) ]$, the definition $\bm{H}_{z\eps}(\bmg{\theta}) = \bm{H}_{zz}(\bmg{\theta}) \bm{B}_1'(\bmg{\delta})$ in Proposition \ref{prop4_GEN} gives $\bm{H}_{zy}\bm{B}_{11}^{\prime }+\bm{H}_{zz_{2}}\bm{B}_{12}^{\prime }=\bm{H}_{z\eps }$. This is an identity between model-implied covariance matrices, and it holds for every $\bmg{\theta}$. Using it, we have
\begin{eqnarray*}
 \VECH \left[ \dif \bm{H}_{yy} \right]  &=&\mathbb{D}_{T}^{+} \VEC \left[ \dif \bm{H}_{yy} \right] =-\mathbb{D}_{T}^{+}\left( \bm{I}_{T^2}+\mathbb{K}_{T,T}\right)  \VEC \left[ \bm{B}_{11}^{-1}\left( \dif \bm{B}_{1}\right) \bm{H}_{zy}\right]  \\
&=&-2\mathbb{D}_{T}^{+} \VEC \left[ \bm{B}_{11}^{-1}\left( \dif \bm{B}_{1}\right) \bm{H}_{zy}\bm{B}_{11}^{\prime }\left( \bm{B}_{11}^{-1}\right)^{\prime }\right]  \\
&=&-2\mathbb{D}_{T}^{+} \VEC \left[ \bm{B}_{11}^{-1}\left( \dif \bm{B}_{1}\right) \left( \bm{H}_{z\eps }-\bm{H}_{zz_{2}}\bm{B}_{12}^{\prime }\right) \left( \bm{B}_{11}^{-1}\right)^{\prime
}\right]  \\
&=&-2\mathbb{D}_{T}^{+} \VEC \left[ \bm{B}_{11}^{-1}\left( \dif \bm{B}_{1}\right) \bm{H}_{z\eps }\left( \bm{B}_{11}^{-1}\right)^{\prime }-\bm{B}_{11}^{-1}\left( \dif \bm{B}_{1}\right) \bm{H}_{zz_{2}}\bm{B}_{12}^{\prime }\left( \bm{B}_{11}^{-1}\right)^{\prime }\right]  \\
&=&-2\mathbb{D}_{T}^{+}\left( \bm{B}_{11}^{-1}\otimes \bm{B}_{11}^{-1}\right)  \VEC \left[ \left( \dif \bm{B}_{1}\right) \bm{H}_{z\eps }\right] + 2\mathbb{D}_{T}^{+}\left( \bm{B}_{11}^{-1}\bm{B}_{12}\otimes \bm{B}_{11}^{-1}\right)  \VEC \left[ \left( \dif \bm{B}_{1}\right) \bm{H}_{zz_{2}}\right]. 
\end{eqnarray*}
The first term is now rewritten so that the first diagonal block $\mathbb{D}_{T}^{+}( \bm{B}_{11}^{-1}\otimes \bm{B}_{11}^{-1}) \mathbb{D}_{T}$ of $\bmg{\Upsilon}(\bmg{\delta})$ appears. Using Lemma \ref{lemS1}(b)(ii), (iii) and (i) in turn, we have
\begin{eqnarray*}
-2\mathbb{D}_{T}^{+}\left( \bm{B}_{11}^{-1}\otimes \bm{B}_{11}^{-1}\right)  \VEC \left[ \left( \dif \bm{B}_{1}\right) \bm{H}_{z\eps }\right]  &=&-2\mathbb{D}_{T}^{+}\mathbb{N}_{T}\left( \bm{B}_{11}^{-1}\otimes \bm{B}_{11}^{-1}\right)  \VEC \left[ \left( \dif \bm{B}_{1}\right) \bm{H}_{z\eps }\right] \notag \\
&=&-2\mathbb{D}_{T}^{+}\left( \bm{B}_{11}^{-1}\otimes \bm{B}_{11}^{-1}\right) \mathbb{N}_{T} \VEC \left[ \left( \dif \bm{B}_{1}\right) \bm{H}_{z\eps }\right]  \notag \\
&=&-2\mathbb{D}_{T}^{+}\left( \bm{B}_{11}^{-1}\otimes \bm{B}_{11}^{-1}\right) \mathbb{D}_{T}\mathbb{D}_{T}^{+} \VEC \left[ \left( \dif \bm{B}_{1}\right) \bm{H}_{z\eps }\right]. \notag 
\end{eqnarray*}
Hence, we have 
\begin{eqnarray}
 \VECH \left[ \dif \bm{H}_{yy} \right] &=& -2\mathbb{D}_{T}^{+}\left( \bm{B}_{11}^{-1}\otimes \bm{B}_{11}^{-1}\right) \mathbb{D}_{T}\mathbb{D}_{T}^{+} \VEC \left[ \left( \dif \bm{B}_{1}\right) \bm{H}_{z\eps }\right] \notag  \\
&& \qquad + 2\mathbb{D}_{T}^{+}\left( \bm{B}_{11}^{-1}\bm{B}_{12}\otimes \bm{B}_{11}^{-1}\right)  \VEC \left[ \left( \dif \bm{B}_{1}\right) \bm{H}_{zz_{2}}\right].  \label{der_delta1}
\end{eqnarray}
We also have
\begin{eqnarray}
 \VEC \left[ \dif \bm{H}_{y z_{2}} \right]  = - \VEC \left[ \bm{B}_{11}^{-1}\left( \dif \bm{B}_{1}\right) \bm{H}_{zz_{2}}\right]  = - \left( \bm{I}_{p_2}\otimes \bm{B}_{11}^{-1}\right)  \VEC \left[ \left( \dif \bm{B}_{1}\right) \bm{H}_{zz_{2}}\right]. \label{der_delta2}
\end{eqnarray}
Hence, from (\ref{der_delta1}) and (\ref{der_delta2}), the differential of $\check{\bm{h}}_{zz}$ with respect to $\bmg{\delta}$ is given by 
\begin{eqnarray*}
\dif \check{\bm{h}}_{zz} \left(  \bmg{\theta} \right)  &=&\left[ 
\begin{array}{c}
 \VECH \left[ \dif \bm{H}_{yy} \right]  \\ 
 \VEC \left[ \dif \bm{H}_{yz_{2}} \right]  \\ 
 \VECH \left[ \dif \bm{H}_{z_{2}z_{2}} \right] 
\end{array}
\right] = \bmg{\Upsilon}(\bmg{\delta})  \left[ 
\begin{array}{c}
-2\mathbb{D}_{T}^{+} \VEC \left[ \left( \dif \bm{B}_{1}\right) \bm{H}_{z\eps }\right]  \\ 
- \VEC \left[ \left( \dif \bm{B}_{1}\right) \bm{H}_{zz_{2}}\right]  \\ 
\bm{0}
\end{array}
\right] 
\end{eqnarray*}
and hence, we obtain
\begin{eqnarray}
\frac{\partial \check{\bm{h}}_{zz}(\bmg{\theta})}{\partial \bmg{\delta}'} &=& \bmg{\Upsilon}(\bmg{\delta}) \left[
\begin{array}{ccc}
-2\mathbb{D}_{T}^{+} \VEC \left[ \left( \dfrac{ \partial   \bm{B}_{1}(\bmg{\delta}) }{\partial \delta_1} \right) \bm{H}_{z\eps }(\bmg{\theta}) \right] & \cdots & -2\mathbb{D}_{T}^{+} \VEC \left[ \left( \dfrac{ \partial   \bm{B}_{1}(\bmg{\delta}) }{\partial \delta_{K_{\mathcal{X}}} } \right) \bm{H}_{z\eps }(\bmg{\theta}) \right] \\
-  \VEC \left[ \left( \dfrac{ \partial   \bm{B}_{1}(\bmg{\delta}) }{\partial \delta_1} \right) \bm{H}_{zz_2 }(\bmg{\theta}) \right] & \cdots & -  \VEC \left[ \left( \dfrac{ \partial   \bm{B}_{1}(\bmg{\delta}) }{\partial \delta_{K_{\mathcal{X}}} } \right) \bm{H}_{zz_2 }(\bmg{\theta}) \right]  \\
\bm{0}  & \cdots & \bm{0}
\end{array}
\right] \notag \\
&=&    \bmg{\Upsilon}(\bmg{\delta}) \left[
\begin{array}{c}
\bm{D}_{\eps \eps}^{\delta}(\bmg{\theta})  \\
\bm{D}_{z_2 \eps}^{\delta}(\bmg{\theta})  \\
\bm{0}
\end{array}
\right].   \label{der_delta10}  
\end{eqnarray}

\bigskip 

Next, we derive the derivatives with respect to $\bmg{\varphi} = ( \bmg{\psi}', \bmg{\phi}' )'$. Since $\bmg{\Upsilon}(\bmg{\delta})$ does not depend on $\bmg{\varphi}$, (\ref{eq73}) gives $\dif \check{\bm{h}}_{zz} (\bmg{\theta}) = \bmg{\Upsilon}(\bmg{\delta}) \VECB [ \dif \bm{H}_{uu} ]$. Since $\bm{H}_{z_2 z_2}$ does not depend on $\bmg{\varphi}$, the derivatives with respect to $\bmg{\psi}$ and $\bmg{\phi}$ are given by
\begin{eqnarray}
\frac{\partial \check{\bm{h}}_{zz}(\bmg{\theta})}{\partial \bmg{\psi}'} &=& \bmg{\Upsilon}(\bmg{\delta}) \left[
\begin{array}{c}
\dfrac{\partial  \VECH \left[  \bm{H}_{\eps \eps} \right]}{\partial \bmg{\psi}'} \\
\dfrac{\partial \VEC \left[  \bm{H}_{z_2 \eps}'\right]}{\partial \bmg{\psi}'}  \\
\bm{0}
\end{array}
\right] =   \bmg{\Upsilon}(\bmg{\delta}) \left[
\begin{array}{c}
\bm{D}_{\eps \eps}^{\psi} \\
\bm{D}_{z_2 \eps}^{\psi} \\
\bm{0}
\end{array}
\right],  \label{der_psi10} \\
\frac{\partial \check{\bm{h}}_{zz}(\bmg{\theta})}{\partial \bmg{\phi}'} &=& \bmg{\Upsilon}(\bmg{\delta}) \left[
\begin{array}{c}
\dfrac{\partial  \VECH \left[  \bm{H}_{\eps \eps} \right]}{\partial \bmg{\phi}'} \\
\dfrac{\partial \VEC \left[  \bm{H}_{z_2 \eps}'\right]}{\partial \bmg{\phi}'}  \\
\bm{0}
\end{array}
\right] =   \bmg{\Upsilon}(\bmg{\delta}) \left[
\begin{array}{c}
\bm{D}_{\eps \eps}^{\phi} \\
\bm{D}_{z_2 \eps}^{\phi} \\
\bm{0}
\end{array}
\right]. \label{der_phi10}
\end{eqnarray}
Finally, from (\ref{h_check}), we have
\begin{eqnarray}
\frac{\partial \check{\bm{h}}_{zz}(\bmg{\theta})}{\partial \bmg{\theta}_2'} =   \frac{\partial \bmg{\Upsilon} (\bmg{\delta}) \bm{C}_{uu}(\bmg{\varphi}) \bmg{\theta}_2 }{\partial \bmg{\theta}_2'}  = \bmg{\Upsilon} (\bmg{\delta}) \bm{C}_{uu}(\bmg{\varphi}) = \bmg{\Upsilon} (\bmg{\delta})\left[ 
\begin{array}{ccc}
\bm{C}_{\eps \eps }\left( \bmg{\varphi} \right)  & \bm{0} & \bm{0} \\ 
\bm{0} & \bm{C}_{z_{2}\eps }\left( \bmg{\varphi} \right)  & \bm{0} \\ 
\bm{0} & \bm{0} & \bm{I}_{p_2^*}
\end{array}
\right]. \notag \\  \label{der_theta2}
\end{eqnarray}
 By collecting (\ref{der_delta10}), (\ref{der_psi10}), (\ref{der_phi10}) and (\ref{der_theta2}), and noting that $\bm{D}_{\eps \eps}^{\sigma_{\eps \eps}}(\bmg{\theta}_{\eps \eps}) = \partial \bm{h}_{\eps \eps} / \partial \bmg{\sigma}_{\eps \eps}' = \bm{C}_{\eps \eps}(\bmg{\varphi})$ by Proposition \ref{prop2_GEN} and that $\bm{H}_{z_2 \eps}$ does not depend on $\bmg{\sigma}_{\eps \eps}$, we obtain 
\begin{eqnarray*}
\frac{\partial \check{\bm{h}}_{zz}(\bmg{\theta})}{\partial \bmg{\theta}'} &=& \bmg{\Upsilon} (\bmg{\delta}) \left[ 
\begin{array}{c:ccc:cc}
\bm{D}_{\eps \eps }^{\delta }\left(  \bmg{\theta} \right) & \bm{D}_{\eps \eps }^{\psi }\left(  \bmg{\theta}_{\eps \eps} \right) & \bm{D}_{\eps \eps }^{\phi }\left(  \bmg{\theta}_{\eps \eps} \right) & \bm{C}_{\eps \eps }\left(  \bmg{\varphi} \right) & \bm{0} & 
\bm{0} \\ 
\bm{D}_{z_2 \eps }^{\delta }\left(  \bmg{\theta} \right) & \bm{D}_{z_{2}\eps}^{\psi }\left(  \bmg{\theta}_{z_2 \eps} \right) & \bm{D}_{z_{2}\eps}^{\phi }\left(  \bmg{\theta}_{z_2 \eps} \right) & \bm{0} & \bm{C}_{z_{2}\eps }\left(  \bmg{\varphi} \right) & \bm{0} \\ 
\bm{0} & \bm{0} & \bm{0} & \bm{0} & \bm{0} & \bm{I}_{p_2^*}
\end{array}
\right] \\
&=&  \bmg{\Upsilon} (\bmg{\delta})  \left[ 
\begin{array}{c:c:cc}
\bm{D}_{\eps \eps }^{\delta }\left(  \bmg{\theta} \right) & \bm{D}_{\eps \eps }^{\theta_{\eps \eps} }\left(  \bmg{\theta}_{\eps \eps} \right) &   \bm{0} & \bm{0} \\ 
\bm{D}_{z_2 \eps }^{\delta }\left(  \bmg{\theta} \right) & \bm{D}_{z_{2}\eps}^{\theta_{\eps \eps} }\left(  \bmg{\theta}_{z_2 \eps} \right)  & \bm{C}_{z_{2}\eps }\left(  \bmg{\varphi} \right) & \bm{0} \\ 
\bm{0} & \bm{0} & \bm{0}  & \bm{I}_{p_2^*}
\end{array}
\right] =  \bmg{\Upsilon} (\bmg{\delta}) \bm{D}\left(  \bmg{\theta} \right) .
\end{eqnarray*}

\newpage

\subsection{Proof for Section \ref{sec_practical} (practical issues)}

\subsubsection{Proof of Lemma \ref{lem_conc}} \label{proof_lem_conc}
Throughout, $(\bmg{\delta},\bmg{\varphi})$ is fixed, and $\bm{S}_{\eps\eps}$, $\bm{S}_{z_2\eps}$ and $\bm{S}_{z_2z_2}$ denote the sample moments in (\ref{A_S_blocks}).

\paragraph{(a)} We first express the determinant and the inverse of $\bm{H}_{uu}$ in (\ref{A_H_uu}) in terms of $\bm{W}$ and $\bmg{\Xi}$ in (\ref{A_W_Ups}). By the definition of $\bm{W}$, we have $\bm{H}_{z_{2}\eps }^{\prime } = \bm{H}_{\eps \eps } \bm{W}$ and $\bm{H}_{z_{2}\eps } = \bm{W}^{\prime } \bm{H}_{\eps \eps }$, so that $\bm{H}_{z_{2}\eps } \bm{H}_{\eps \eps }^{-1} \bm{H}_{z_{2}\eps }^{\prime } = \bm{W}^{\prime } \bm{H}_{\eps \eps } \bm{W}$ and $\bmg{\Xi}^{-1} = \bm{H}_{z_{2}z_{2}} - \bm{W}^{\prime } \bm{H}_{\eps \eps } \bm{W}$. Throughout, $\bmg{\sigma}_{z_{2}z_{2}}$ is restricted to values for which $\bm{H}_{uu}$ is positive definite, so that its Schur complement $\bmg{\Xi}^{-1}$ is also positive definite. Direct multiplication then gives
\begin{equation*}
\bm{H}_{uu} = \left[ \begin{array}{cc} \bm{H}_{\eps \eps } & \bm{H}_{z_{2}\eps }^{\prime } \\ \bm{H}_{z_{2}\eps } & \bm{H}_{z_{2}z_{2}} \end{array} \right] = \left[ \begin{array}{cc} \bm{I}_{T} & \bm{0} \\ \bm{W}^{\prime } & \bm{I}_{p_{2}} \end{array} \right] \left[ \begin{array}{cc} \bm{H}_{\eps \eps } & \bm{0} \\ \bm{0} & \bmg{\Xi}^{-1} \end{array} \right] \left[ \begin{array}{cc} \bm{I}_{T} & \bm{W} \\ \bm{0} & \bm{I}_{p_{2}} \end{array} \right].
\end{equation*}
The two outer matrices are triangular with unit diagonal, so that their determinants are one, and their inverses are obtained by replacing $\bm{W}$ with $-\bm{W}$. Hence we have
\begin{equation*}
\bm{H}_{uu}^{-1} = \left[ \begin{array}{cc} \bm{I}_{T} & -\bm{W} \\ \bm{0} & \bm{I}_{p_{2}} \end{array} \right] \left[ \begin{array}{cc} \bm{H}_{\eps \eps }^{-1} & \bm{0} \\ \bm{0} & \bmg{\Xi} \end{array} \right] \left[ \begin{array}{cc} \bm{I}_{T} & \bm{0} \\ -\bm{W}^{\prime } & \bm{I}_{p_{2}} \end{array} \right],
\end{equation*}
and hence we obtain
\begin{equation}
\left\vert \bm{H}_{uu}\right\vert =\left\vert \bm{H}_{\eps \eps }\right\vert \left\vert \bmg{\Xi }\right\vert ^{-1},\text{ \ \ \ \ \ }\bm{H}_{uu}^{-1}=\left[
\begin{array}{cc}
\bm{H}_{\eps \eps }^{-1}+\bm{W}\bmg{\Xi }\bm{W}^{\prime } & -\bm{W}\bmg{\Xi } \\
-\bmg{\Xi }\bm{W}^{\prime } & \bmg{\Xi }%
\end{array}%
\right] .
\label{A_block}
\end{equation}%
For the trace term $\tr [ \bm{S}_{uu}( \bmg{\delta }) \bm{H}_{uu}^{-1} ] $ in (\ref{A_FML_u}), partitioning $\bm{S}_{uu}\left( \bmg{\delta }\right) $ as in (\ref{A_S_blocks}) and $\bm{H}_{uu}^{-1}$ as in (\ref{A_block}), we have
\begin{equation*}
\tr \left[ \bm{S}_{uu}\bm{H}_{uu}^{-1}\right] =\underbrace{\tr \left[ \bm{S}_{\eps \eps }\left( \bm{H}_{\eps \eps }^{-1}+\bm{W}\bmg{\Xi }\bm{W}^{\prime }\right) \right] }_{\left( 1,1\right) }+\underbrace{\tr \left[ \bm{S}_{z_{2}\eps }^{\prime }\left( -\bmg{\Xi }\bm{W}^{\prime }\right) \right] }_{\left( 1,2\right) }+\underbrace{\tr \left[ \bm{S}_{z_{2}\eps }\left( -\bm{W}\bmg{\Xi }\right) \right] }_{\left( 2,1\right) }+\underbrace{\tr \left[ \bm{S}_{z_{2}z_{2}}\bmg{\Xi }\right] }_{\left( 2,2\right) }.
\end{equation*}%
The four terms on the right-hand side can be written as
\begin{eqnarray*}
\left( 1,1\right)  &=&\tr \left[ \bm{H}_{\eps \eps }^{-1}\bm{S}_{\eps \eps }\right] +\tr \left[ \bmg{\Xi }\bm{W}^{\prime }\bm{S}_{\eps \eps }\bm{W}\right] , \\
\left( 1,2\right)  &=&-\tr \left[ \bmg{\Xi }\bm{W}^{\prime }\bm{S}_{z_{2}\eps }^{\prime }\right] ,\text{ \ \ \ }\left( 2,1\right) =-\tr \left[ \bmg{\Xi }\bm{S}_{z_{2}\eps }\bm{W}\right] ,\text{ \ \ \ }\left( 2,2\right) =\tr \left[ \bmg{\Xi }\bm{S}_{z_{2}z_{2}}\right] ,
\end{eqnarray*}%
and adding them gives
\begin{eqnarray}
\tr \left[ \bm{S}_{uu}\bm{H}_{uu}^{-1}\right]  &=&\tr \left[ \bm{H}_{\eps \eps }^{-1}\bm{S}_{\eps \eps }\right] +\tr \left[ \bmg{\Xi }\left( \bm{S}_{z_{2}z_{2}}-\bm{S}_{z_{2}\eps }\bm{W}-\bm{W}^{\prime }\bm{S}_{z_{2}\eps }^{\prime }+\bm{W}^{\prime }\bm{S}_{\eps \eps }\bm{W}\right) \right]   \NN \\
&=&\tr \left[ \bm{H}_{\eps \eps }^{-1}\bm{S}_{\eps \eps }\right] +\tr \left[ \bmg{\Xi }\bm{S}_{rr}\right] ,
\label{A_trace_split}
\end{eqnarray}%
where the last line uses the definition of $\bm{S}_{rr}$ in (\ref{A_Q}). Substituting the determinant from (\ref{A_block}) and the trace from (\ref{A_trace_split}) into (\ref{A_FML_u}), we obtain
\begin{equation}
F_{ML}=\log \left\vert \bm{H}_{\eps \eps }\right\vert -\log \left\vert \bmg{\Xi }\right\vert +\tr \left[ \bm{H}_{\eps \eps }^{-1}\bm{S}_{\eps \eps }\right] +\tr \left[ \bmg{\Xi }\bm{S}_{rr}\right] +\text{const}.
\label{A_FML_Ups}
\end{equation}%
Here $\bmg{\sigma }_{z_{2}z_{2}}$ appears only through $\bmg{\Xi },$ and only in the second and fourth terms. Using $\dif \log \left\vert \bmg{\Xi }\right\vert =\tr [ \bmg{\Xi }^{-1}\dif \bmg{\Xi } ] $, the differential of $F_{ML}$ with respect to $\bmg{\Xi }$ is given by
\begin{equation*}
\dif F_{ML}=-\tr \left[ \bmg{\Xi }^{-1}\dif \bmg{\Xi }\right] +\tr \left[ \bm{S}_{rr}\,\dif \bmg{\Xi }\right] =\tr \left[ \left( \bm{S}_{rr}-\bmg{\Xi }^{-1}\right) \dif \bmg{\Xi }\right] ,
\end{equation*}%
which is zero for every symmetric $\dif \bmg{\Xi }$ if and only if
\begin{equation*}
\bmg{\Xi }^{-1}=\bm{S}_{rr}.
\end{equation*}%
Since $\bm{S}_{N}$ is positive definite, so is $\bm{S}_{uu}(\bmg{\delta}) = \bm{B}(\bmg{\delta}) \bm{S}_{N} \bm{B}(\bmg{\delta})'$. Partitioning $\bm{S}_{uu}(\bmg{\delta})$ into the blocks in (\ref{A_S_blocks}), we can write (\ref{A_Q}) as
\begin{equation*}
\bm{S}_{rr} = \left[ -\bm{W}', \bm{I}_{p_2} \right] \bm{S}_{uu}(\bmg{\delta}) \left[ -\bm{W}', \bm{I}_{p_2} \right]'.
\end{equation*}
The $p_2 \times p$ matrix $\left[ -\bm{W}', \bm{I}_{p_2} \right]$ has full row rank because of its identity block, so that $\bm{S}_{rr}$ is positive definite. Since $-\log \vert \bmg{\Xi} \vert + \tr [ \bmg{\Xi }\bm{S}_{rr} ]$ is strictly convex in $\bmg{\Xi}$, and $\bmg{\Xi}$ ranges over all positive definite matrices as $\bmg{\sigma}_{z_2z_2}$ varies, this stationary point is the minimum.
Substituting this back into (\ref{A_FML_Ups}) gives $-\log \left\vert \bmg{\Xi }\right\vert =\log \left\vert \bm{S}_{rr}\right\vert $ and $\tr [ \bmg{\Xi }\bm{S}_{rr} ] =\tr [ \bm{I}_{p_{2}} ] =p_{2},$ a constant, so that the concentrated criterion is
\begin{equation*}
F_{ML}^{c}\left( \bmg{\delta },\bmg{\varphi },\bmg{\sigma }_{\eps \eps },\bmg{\sigma }_{z_{2}\eps }\right) =\log \left\vert \bm{H}_{\eps \eps }\right\vert +\tr \left[ \bm{H}_{\eps \eps }^{-1}\bm{S}_{\eps \eps }\left( \bmg{\delta }\right) \right] +\log \left\vert \bm{S}_{rr}\right\vert +\text{const},
\end{equation*}%
and the concentrated-out parameter vector $\bmg{\sigma }_{z_{2}z_{2}}$ is recovered from $\bmg{\Xi }^{-1}=\bm{S}_{rr}$ and (\ref{A_W_Ups}) as
\begin{equation*}
\bm{H}_{z_{2}z_{2}}=\bm{S}_{rr}+\bm{H}_{z_{2}\eps }\bm{H}_{\eps \eps }^{-1}\bm{H}_{z_{2}\eps }^{\prime },\text{ \ \ \ \ \ }\bmg{\sigma }_{z_{2}z_{2}}=\VECH \left[ \bm{H}_{z_{2}z_{2}}\right] .
\end{equation*}

\paragraph{(b)} We derive (\ref{A_sigma_z2eps}) and (\ref{A_sigma_epseps}) from the first-order conditions of $F_{ML}^{c}$ in (\ref{A_FML_c}) with respect to $\bmg{\sigma }_{z_{2}\eps }$ and $\bmg{\sigma }_{\eps \eps }$. Since $( \bmg{\delta },\bmg{\varphi }) $ is fixed, the sample matrices $\bm{S}_{\eps \eps }( \bmg{\delta }) $, $\bm{S}_{z_{2}\eps }( \bmg{\delta }) $ and $\bm{S}_{z_{2}z_{2}}$ in (\ref{A_S_blocks}) are constants, and, by (\ref{A_C}), $\bm{H}_{\eps \eps }$ depends only on $\bmg{\sigma }_{\eps \eps }$ and $\bm{H}_{z_{2}\eps }$ only on $\bmg{\sigma }_{z_{2}\eps }$. The first two terms of (\ref{A_FML_c}), $\log \vert \bm{H}_{\eps \eps }\vert $ and $\tr [ \bm{H}_{\eps \eps }^{-1}\bm{S}_{\eps \eps } ] $, therefore depend only on $\bmg{\sigma }_{\eps \eps }$. The third term, $\log \vert \bm{S}_{rr}\vert $, depends on both $\bmg{\sigma }_{z_{2}\eps }$ and $\bmg{\sigma }_{\eps \eps }$, because $\bm{S}_{rr}$ in (\ref{A_Q}) depends on the parameters only through $\bm{W}=\bm{H}_{\eps \eps }^{-1}\bm{H}_{z_{2}\eps }^{\prime }$ in (\ref{A_W_Ups}). Throughout, we use the identities
\begin{equation}
\dif \log \left\vert \bm{X}\right\vert =\tr \left[ \bm{X}^{-1}\dif \bm{X}\right] ,\text{ \ \ \ }\tr \left[ \bm{A}\,\dif \bm{X}\right] =\VEC \left[ \bm{A}^{\prime }\right] ^{\prime }\VEC \left[ \dif \bm{X}\right] ,\text{ \ \ \ }\VEC \left[ \bm{AXB}\right] =\left( \bm{B}^{\prime }\otimes \bm{A}\right) \VEC \left[ \bm{X}\right] ,
\label{A_identities}
\end{equation}%
together with $\dif \bm{X}^{-1}=-\bm{X}^{-1}( \dif \bm{X} ) \bm{X}^{-1}$ and (\ref{A_C}).

\paragraph{The differential of the third term.} We first derive the differential of $\log \vert \bm{S}_{rr}\vert $ for a general change $\dif \bm{W}$, which is used for both $\bmg{\sigma }_{z_{2}\eps }$ and $\bmg{\sigma }_{\eps \eps }$. Differentiating (\ref{A_Q}) with the sample matrices held fixed and using the definition of $\bm{S}_{r\eps }$ in (\ref{A_S_r_eps}), we obtain
\begin{eqnarray*}
\dif \bm{S}_{rr} &=&-\bm{S}_{z_{2}\eps }\,\dif \bm{W}-\dif \bm{W}^{\prime }\bm{S}_{z_{2}\eps }^{\prime }+\dif \bm{W}^{\prime }\bm{S}_{\eps \eps }\bm{W}+\bm{W}^{\prime }\bm{S}_{\eps \eps }\,\dif \bm{W} \\
&=&-\left( \bm{S}_{z_{2}\eps }-\bm{W}^{\prime }\bm{S}_{\eps \eps }\right) \dif \bm{W}-\dif \bm{W}^{\prime }\left( \bm{S}_{z_{2}\eps }^{\prime }-\bm{S}_{\eps \eps }\bm{W}\right)  \\
&=&-\bm{S}_{r\eps }\,\dif \bm{W}-\dif \bm{W}^{\prime }\bm{S}_{r\eps }^{\prime }.
\end{eqnarray*}%
By the first identity in (\ref{A_identities}), we have
\begin{equation*}
\dif \log \left\vert \bm{S}_{rr}\right\vert =\tr \left[ \bm{S}_{rr}^{-1}\dif \bm{S}_{rr}\right] =-\tr \left[ \bm{S}_{rr}^{-1}\bm{S}_{r\eps }\,\dif \bm{W}\right] -\tr \left[ \bm{S}_{rr}^{-1}\dif \bm{W}^{\prime }\bm{S}_{r\eps }^{\prime }\right] .
\end{equation*}%
The two traces on the right-hand side are equal, since the matrix in the second one is the transpose of $\bm{S}_{r\eps }\,\dif \bm{W}\,\bm{S}_{rr}^{-1}$, whose trace equals $\tr [ \bm{S}_{rr}^{-1}\bm{S}_{r\eps }\,\dif \bm{W} ] $. Therefore we have
\begin{equation}
\dif \log \left\vert \bm{S}_{rr}\right\vert =-2\tr \left[ \bm{S}_{rr}^{-1}\bm{S}_{r\eps }\,\dif \bm{W}\right] .
\label{A_dQ}
\end{equation}%
The derivations for $\bmg{\sigma }_{z_{2}\eps }$ and $\bmg{\sigma }_{\eps \eps }$ differ only in how $\dif \bm{W}$ depends on the change in the parameters.

\paragraph{The parameter vector $\bmg{\sigma }_{z_{2}\eps }$.} Only the third term of (\ref{A_FML_c}) depends on $\bmg{\sigma }_{z_{2}\eps }$. Since $\bm{H}_{\eps \eps }$ is held fixed, we have $\dif \bm{W}=\bm{H}_{\eps \eps }^{-1}\dif \bm{H}_{z_{2}\eps }^{\prime }$, and (\ref{A_dQ}) gives
\begin{equation*}
\dif F_{ML}^{c}=-2\tr \left[ \bm{S}_{rr}^{-1}\bm{S}_{r\eps }\bm{H}_{\eps \eps }^{-1}\dif \bm{H}_{z_{2}\eps }^{\prime }\right] =-2\VEC \left[ \bm{H}_{\eps \eps }^{-1}\bm{S}_{r\eps }^{\prime }\bm{S}_{rr}^{-1}\right] ^{\prime }\bm{C}_{z_{2}\eps }\,\dif \bmg{\sigma }_{z_{2}\eps },
\end{equation*}%
where the second equality follows from the second identity in (\ref{A_identities}) and $\VEC [ \dif \bm{H}_{z_{2}\eps }^{\prime } ] =\bm{C}_{z_{2}\eps }\,\dif \bmg{\sigma }_{z_{2}\eps }$ by (\ref{A_C}). Hence the first-order condition is
\begin{equation}
\bm{C}_{z_{2}\eps }^{\prime }\VEC \left[ \bm{H}_{\eps \eps }^{-1}\bm{S}_{r\eps }^{\prime }\bm{S}_{rr}^{-1}\right] =\bm{0}.
\label{A_foc_z2eps}
\end{equation}%
To write (\ref{A_foc_z2eps}) in the form of (\ref{A_sigma_z2eps}), we substitute $\bm{S}_{r\eps }^{\prime }=\bm{S}_{z_{2}\eps }^{\prime }-\bm{S}_{\eps \eps }\bm{H}_{\eps \eps }^{-1}\bm{H}_{z_{2}\eps }^{\prime }$, which follows from (\ref{A_S_r_eps}) and (\ref{A_W_Ups}). Applying the third identity in (\ref{A_identities}) to each of the two resulting terms and using $\VEC [ \bm{H}_{z_{2}\eps }^{\prime } ] =\bm{C}_{z_{2}\eps }\bmg{\sigma }_{z_{2}\eps }$, we obtain
\begin{equation*}
\VEC \left[ \bm{H}_{\eps \eps }^{-1}\bm{S}_{r\eps }^{\prime }\bm{S}_{rr}^{-1}\right] =\left( \bm{S}_{rr}^{-1}\otimes \bm{H}_{\eps \eps }^{-1}\right) \VEC \left[ \bm{S}_{z_{2}\eps }^{\prime }\right] -\left( \bm{S}_{rr}^{-1}\otimes \bm{H}_{\eps \eps }^{-1}\bm{S}_{\eps \eps }\bm{H}_{\eps \eps }^{-1}\right) \bm{C}_{z_{2}\eps }\bmg{\sigma }_{z_{2}\eps },
\end{equation*}%
so that (\ref{A_foc_z2eps}) becomes
\begin{equation*}
\bm{C}_{z_{2}\eps }^{\prime }\left( \bm{S}_{rr}^{-1}\otimes \bm{H}_{\eps \eps }^{-1}\bm{S}_{\eps \eps }\bm{H}_{\eps \eps }^{-1}\right) \bm{C}_{z_{2}\eps }\bmg{\sigma }_{z_{2}\eps }=\bm{C}_{z_{2}\eps }^{\prime }\left( \bm{S}_{rr}^{-1}\otimes \bm{H}_{\eps \eps }^{-1}\right) \VEC \left[ \bm{S}_{z_{2}\eps }^{\prime }\right] .
\end{equation*}%
The coefficient matrix on the left-hand side is nonsingular, because $\bm{C}_{z_{2}\eps }$ has full column rank and $\bm{S}_{rr}^{-1}\otimes \bm{H}_{\eps \eps }^{-1}\bm{S}_{\eps \eps }\bm{H}_{\eps \eps }^{-1}$ is positive definite. The latter follows from the positive definiteness of $\bm{S}_{rr}$, shown in (a), and of $\bm{S}_{\eps \eps }(\bmg{\delta}) = \bm{B}_1(\bmg{\delta}) \bm{S}_N \bm{B}_1(\bmg{\delta})'$, which holds because $\bm{S}_N$ is positive definite and $\bm{B}_1(\bmg{\delta})$ has full row rank. Premultiplying by the inverse of the coefficient matrix gives (\ref{A_sigma_z2eps}). Since $\bm{S}_{rr}$ depends on $\bmg{\sigma }_{z_{2}\eps }$ through $\bm{W}$, (\ref{A_sigma_z2eps}) is not a closed-form solution but a fixed-point equation, which is solved by iteration as described in Section \ref{sec_algo}.

\paragraph{The parameter vector $\bmg{\sigma }_{\eps \eps }$.} All three terms of (\ref{A_FML_c}) depend on $\bmg{\sigma }_{\eps \eps }$. We write the differential of each term in the form $\tr [ \bm{H}_{\eps \eps }^{-1}\bm{A}\bm{H}_{\eps \eps }^{-1}\dif \bm{H}_{\eps \eps } ] $ with a symmetric matrix $\bm{A}$, so that the three can be added. By the first identity in (\ref{A_identities}), the differential of the first term of (\ref{A_FML_c}) is
\begin{equation*}
\dif \log \left\vert \bm{H}_{\eps \eps }\right\vert =\tr \left[ \bm{H}_{\eps \eps }^{-1}\dif \bm{H}_{\eps \eps }\right] =\tr \left[ \bm{H}_{\eps \eps }^{-1}\bm{H}_{\eps \eps }\bm{H}_{\eps \eps }^{-1}\dif \bm{H}_{\eps \eps }\right] ,
\end{equation*}%
so that $\bm{A}=\bm{H}_{\eps \eps }$. For the second term, since $\bm{S}_{\eps \eps }( \bmg{\delta }) $ is constant, $\dif \bm{X}^{-1}=-\bm{X}^{-1}( \dif \bm{X} ) \bm{X}^{-1}$ gives $\dif \tr [ \bm{H}_{\eps \eps }^{-1}\bm{S}_{\eps \eps } ] =-\tr [ \bm{H}_{\eps \eps }^{-1}\bm{S}_{\eps \eps }\bm{H}_{\eps \eps }^{-1}\dif \bm{H}_{\eps \eps } ] $, so that $\bm{A}=-\bm{S}_{\eps \eps }$. For the third term, since $\bm{H}_{z_{2}\eps }$ is held fixed, $\bm{W}=\bm{H}_{\eps \eps }^{-1}\bm{H}_{z_{2}\eps }^{\prime }$ changes only through $\bm{H}_{\eps \eps }^{-1}$, and
\begin{equation*}
\dif \bm{W}=\left( \dif \bm{H}_{\eps \eps }^{-1}\right) \bm{H}_{z_{2}\eps }^{\prime }=-\bm{H}_{\eps \eps }^{-1}\left( \dif \bm{H}_{\eps \eps }\right) \bm{H}_{\eps \eps }^{-1}\bm{H}_{z_{2}\eps }^{\prime }=-\bm{H}_{\eps \eps }^{-1}\left( \dif \bm{H}_{\eps \eps }\right) \bm{W}.
\end{equation*}%
Substituting this into (\ref{A_dQ}) gives
\begin{equation*}
\dif \log \left\vert \bm{S}_{rr}\right\vert =2\tr \left[ \bm{S}_{rr}^{-1}\bm{S}_{r\eps }\bm{H}_{\eps \eps }^{-1}\left( \dif \bm{H}_{\eps \eps }\right) \bm{W}\right] =2\tr \left[ \bm{K}\,\dif \bm{H}_{\eps \eps }\right] ,
\end{equation*}%
where $\bm{K}=\bm{W}\bm{S}_{rr}^{-1}\bm{S}_{r\eps }\bm{H}_{\eps \eps }^{-1}=\bm{H}_{\eps \eps }^{-1}\bm{H}_{z_{2}\eps }^{\prime }\bm{S}_{rr}^{-1}\bm{S}_{r\eps }\bm{H}_{\eps \eps }^{-1}$. The matrix $\bm{K}$ is not symmetric. Since $\dif \bm{H}_{\eps \eps }$ is symmetric, however, we have $\tr [ \bm{K}\,\dif \bm{H}_{\eps \eps } ] =\tr [ \bm{K}^{\prime }\dif \bm{H}_{\eps \eps } ] $, so that $2\tr [ \bm{K}\,\dif \bm{H}_{\eps \eps } ] =\tr [ ( \bm{K}+\bm{K}^{\prime } ) \dif \bm{H}_{\eps \eps } ] $. By the definition of $\bm{M}$ in (\ref{A_M}), we have $\bm{K}+\bm{K}^{\prime }=\bm{H}_{\eps \eps }^{-1}\bm{M}\bm{H}_{\eps \eps }^{-1}$, and hence $\dif \log \vert \bm{S}_{rr}\vert =\tr [ \bm{H}_{\eps \eps }^{-1}\bm{M}\bm{H}_{\eps \eps }^{-1}\dif \bm{H}_{\eps \eps } ] $, so that $\bm{A}=\bm{M}$. Adding the differentials of the three terms, we obtain
\begin{equation*}
\dif F_{ML}^{c}=\tr \left[ \bm{H}_{\eps \eps }^{-1}\left( \bm{H}_{\eps \eps }-\bm{S}_{\eps \eps }+\bm{M}\right) \bm{H}_{\eps \eps }^{-1}\dif \bm{H}_{\eps \eps }\right] =\VEC \left[ \bm{H}_{\eps \eps }^{-1}\left( \bm{H}_{\eps \eps }-\bm{S}_{\eps \eps }+\bm{M}\right) \bm{H}_{\eps \eps }^{-1}\right] ^{\prime }\bar{\bm{C}}_{\eps \eps }\,\dif \bmg{\sigma }_{\eps \eps },
\end{equation*}%
by the second identity in (\ref{A_identities}) and (\ref{A_C}). The first-order condition is therefore
\begin{equation*}
\bar{\bm{C}}_{\eps \eps }^{\prime }\VEC \left[ \bm{H}_{\eps \eps }^{-1}\left( \bm{H}_{\eps \eps }-\bm{S}_{\eps \eps }+\bm{M}\right) \bm{H}_{\eps \eps }^{-1}\right] =\bm{0}.
\end{equation*}%
By the third identity in (\ref{A_identities}), $\VEC [ \bm{H}_{\eps \eps }^{-1}\bm{X}\bm{H}_{\eps \eps }^{-1} ] =( \bm{H}_{\eps \eps }^{-1}\otimes \bm{H}_{\eps \eps }^{-1}) \VEC [ \bm{X} ] $ for any $T\times T$ matrix $\bm{X}$. Applying this to $\bm{X}=\bm{H}_{\eps \eps }$ and to $\bm{X}=\bm{S}_{\eps \eps }-\bm{M}$, and using $\VEC [ \bm{H}_{\eps \eps } ] =\bar{\bm{C}}_{\eps \eps }\bmg{\sigma }_{\eps \eps }$, we obtain
\begin{equation*}
\bar{\bm{C}}_{\eps \eps }^{\prime }\left( \bm{H}_{\eps \eps }^{-1}\otimes \bm{H}_{\eps \eps }^{-1}\right) \bar{\bm{C}}_{\eps \eps }\bmg{\sigma }_{\eps \eps }=\bar{\bm{C}}_{\eps \eps }^{\prime }\left( \bm{H}_{\eps \eps }^{-1}\otimes \bm{H}_{\eps \eps }^{-1}\right) \VEC \left[ \bm{S}_{\eps \eps }-\bm{M}\right] .
\end{equation*}%
The coefficient matrix on the left-hand side is nonsingular, because $\bar{\bm{C}}_{\eps \eps }$ has full column rank and $\bm{H}_{\eps \eps }^{-1}\otimes \bm{H}_{\eps \eps }^{-1}$ is positive definite. Premultiplying by its inverse gives (\ref{A_sigma_epseps}). As with (\ref{A_sigma_z2eps}), $\bm{H}_{\eps \eps }$ and $\bm{M}$ in (\ref{A_sigma_epseps}) depend on $\bmg{\sigma }_{\eps \eps }$, so that (\ref{A_sigma_epseps}) is also a fixed-point equation.

\newpage

\subsection{Proofs for Section \ref{sec_REM} (remarks on the assumptions)} \label{sec_proof_H}

\subsubsection{Proof of Proposition \ref{prop_exo}} \label{proof_prop_exo}
Let $\bmg{\theta}$ satisfy $\bm{H}_{zz}(\bmg{\theta}) = \bm{H}_{zz}(\bmg{\theta}^{0})$. As in Lemma \ref{lemI_mom}, this holds if and only if $\bmg{\Sigma}_{xx} = \bmg{\Sigma}_{xx}^{0}$, (\ref{IDNX2}) holds with $\bm{H}_{x\eps}^{\star}$ replaced by $\bmg{\Sigma}_{x\kappa} \bm{F}_{obs}'$, and (\ref{IDNX1}) holds with $\bm{H}_{\eps\eps}$ replaced by $\bmg{\Omega}_{\eps\eps}$. Since (\ref{IDNX2}) holds at both $\bmg{\theta}$ and $\bmg{\theta}^{0}$, subtracting the two equations gives $-(\beta - \beta^{0}) \bmg{\Sigma}_{xx}^{0} = ( \bmg{\Sigma}_{x\kappa} - \bmg{\Sigma}_{x\kappa}^{0} ) \bm{F}_{obs}'$. Postmultiplying both sides by $\bm{M}_{F}$ and using $\bm{F}_{obs}' \bm{M}_{F} = \bm{0}$, we obtain $(\beta - \beta^{0}) \bmg{\Sigma}_{xx}^{0} \bm{M}_{F} = \bm{0}$. Since $\bmg{\Sigma}_{xx}^{0}$ is positive definite and $\bm{M}_{F} \neq \bm{0}$ when $m_{obs} < T$, the matrix $\bmg{\Sigma}_{xx}^{0} \bm{M}_{F}$ is not zero, and hence we have $\beta = \beta^{0}$. The equation above then reduces to $( \bmg{\Sigma}_{x\kappa} - \bmg{\Sigma}_{x\kappa}^{0} ) \bm{F}_{obs}' = \bm{0}$. Since $\bm{F}_{obs}$ has full column rank, we have $\bmg{\Sigma}_{x\kappa} = \bmg{\Sigma}_{x\kappa}^{0}$. Finally, with $\beta = \beta^{0}$, (\ref{IDNX1}) gives $\bmg{\Omega}_{\eps\eps} = \bm{R}_{\eps\eps}(\beta^{0} \, ; \bmg{\sigma}_{zz}^{0}) = \bmg{\Omega}_{\eps\eps}^{0}$. Hence we have $\bmg{\theta} = \bmg{\theta}^{0}$.

\subsubsection{Proof of Proposition \ref{prop_obs}} \label{proof_prop_obs}
(a) By Lemma \ref{lemI_mom}, (\ref{IDNX2}) holds at $\bmg{\theta}^{0}$, so that $(\beta^{0}, \bmg{\omega}_{x\eps}^{0\prime})'$ is a solution of (\ref{K_obs}). Let $(\beta, \bmg{\omega}_{x\eps}')'$ be any solution of (\ref{K_obs}). Subtracting the equation for $(\beta^{0}, \bmg{\omega}_{x\eps}^{0\prime})'$ from that for $(\beta, \bmg{\omega}_{x\eps}')'$, we obtain $\bm{G}_{x\eps} \bm{a} = \bm{0}$ with $\bm{a} = ( \beta - \beta^{0}, ( \bmg{\omega}_{x\eps} - \bmg{\omega}_{x\eps}^{0} )' )'$. Since $\bm{G}_{x\eps}$ has full column rank, we have $\bm{a} = \bm{0}$, that is, $\beta = \beta^{0}$ and $\bmg{\omega}_{x\eps} = \bmg{\omega}_{x\eps}^{0}$.

\noindent (b) As shown in the derivation of (\ref{K_obs}), a point satisfies (\ref{IDNX2}) if and only if its $\beta$ and $\bmg{\omega}_{x\eps}$ solve (\ref{K_obs}). By (a), every point that satisfies (\ref{IDNX2}) therefore has $\beta = \beta^{0}$. Since this holds in the whole parameter space, and not only near the true value, Assumption \ref{assIDN-X} holds with $\mathcal{N}$ equal to the whole parameter space. For Assumption \ref{assRK2}, note that the columns of $\bmg{\Gamma}_{x \eps}$ are columns of $\bm{G}_{x\eps}$, so that $\bmg{\Gamma}_{x \eps}$ has full column rank. Since $\bmg{\Gamma}_{x \eps}$ is block diagonal, each of its diagonal blocks also has full column rank. The block for $t = T-m$ is the $T \times T$ matrix $\left[ \bm{F}_{obs}, \bm{i}_1, ..., \bm{i}_{T-m} \right]$, which is the matrix in Assumption \ref{assRK2} with $\bm{F}^{0} = \bm{F}_{obs}$ and $\bmg{\pi}_t^{0} = \bm{i}_t$. Hence Assumption \ref{assRK2} holds.

\noindent (c) Let $\bmg{\theta}$ satisfy $\bm{H}_{zz}(\bmg{\theta}) = \bmg{\Sigma}_{zz}^{0}$. Then (i)--(iii) of Lemma \ref{lemI_mom} hold at $\bmg{\theta}$, and we use them in turn. First, (i) gives $\bmg{\sigma}_{xx} = \bmg{\sigma}_{xx}^{0}$. Second, (ii) is (\ref{IDNX2}), and (a) gives $\beta = \beta^{0}$ and $\bmg{\omega}_{x\eps} = \bmg{\omega}_{x\eps}^{0}$. Third, with $\beta = \beta^{0}$, (iii) and (\ref{two_forms_agree}) give $\bm{H}_{\eps\eps}(\bmg{\sigma}_{\eps\eps}) = \bm{H}_{\eps\eps}(\bmg{\sigma}_{\eps\eps}^{0})$. Proposition \ref{prop2_GEN} gives $\VECH [ \bm{H}_{\eps\eps}(\bmg{\sigma}_{\eps\eps}) ] = \bm{C}_{\eps\eps} \bmg{\sigma}_{\eps\eps}$ with a known matrix $\bm{C}_{\eps\eps}$, so that $\bm{C}_{\eps\eps} ( \bmg{\sigma}_{\eps\eps} - \bmg{\sigma}_{\eps\eps}^{0} ) = \bm{0}$. Under the additional condition that $\left[ \bm{F}_{obs}, \bm{i}_t \right]$ has full column rank for $t=1,...,T$, Corollary \ref{cor_cases}(b) shows that $\bm{C}_{\eps\eps}$ has full column rank, and hence we have $\bmg{\sigma}_{\eps\eps} = \bmg{\sigma}_{\eps\eps}^{0}$. We have thus shown that $\bmg{\theta} = \bmg{\theta}^{0}$. Since no neighborhood of $\bmg{\theta}^{0}$ has been used in this argument, the identification is global.

\subsubsection{Proof of Proposition \ref{prop_CSA}} \label{proof_prop_CSA}
(a) We use the matrix $\bm{B}(\beta)$ of the proof of Lemma \ref{lemI_mom}, and let $\bm{E}(\bmg{\theta}) = \bm{B}(\beta) [ \bm{H}_{zz}(\bmg{\theta}) - \bmg{\Sigma}_{zz}^{0} ] \bm{B}(\beta)'$. The computation in that proof gives
\begin{eqnarray*}
\bm{E}(\bmg{\theta}) = \left[ \begin{array}{cc} \bm{H}_{\eps\eps}(\bmg{\varphi},\bmg{\sigma}_{\eps\eps}) - \bm{R}_{\eps\eps}(\beta \, ; \bmg{\sigma}_{zz}^{0}) & \bm{H}_{x\eps}^{\star\prime}(\bmg{\varphi},\bmg{\omega}_{x\eps}) - \bm{R}_{x\eps}^{\prime}(\beta \, ; \bmg{\sigma}_{zz}^{0}) \\ \bm{H}_{x\eps}^{\star}(\bmg{\varphi},\bmg{\omega}_{x\eps}) - \bm{R}_{x\eps}(\beta \, ; \bmg{\sigma}_{zz}^{0}) & \bmg{\Sigma}_{xx} - \bmg{\Sigma}_{xx}^{0} \end{array} \right].
\end{eqnarray*}
A symmetric $2T \times 2T$ matrix is zero if and only if the $\VECH$ of its upper-left block, the $\VEC$ of its upper-right block and the $\VECH$ of its lower-right block are zero, and for $\bm{E}(\bmg{\theta})$ these are $\bm{f}(\bmg{\theta}_{\mathrm{IDN}})$ and $\bmg{\sigma}_{xx} - \bmg{\sigma}_{xx}^{0}$. Consider an increment $\dif \bmg{\theta} = ( \dif \bmg{\theta}_{\mathrm{IDN}}', \dif \bmg{\sigma}_{xx}' )'$ from $\bmg{\theta}^{0}$, and let $\dif \bm{M}$ denote the differential at $\bmg{\theta}^{0}$ of a matrix-valued function $\bm{M}(\bmg{\theta})$. Since $\VECH$ and $\VEC$ are linear, the $\VECH$ of the upper-left block, the $\VEC$ of the upper-right block and the $\VECH$ of the lower-right block of $\dif \bm{E}$ are $\dif \bm{f} = \bm{D}_{\mathrm{IDN},0} \, \dif \bmg{\theta}_{\mathrm{IDN}}$ and $\dif \bmg{\sigma}_{xx}$. Hence $\dif \bm{E} = \bm{0}$ holds if and only if $\bm{D}_{\mathrm{IDN},0} \, \dif \bmg{\theta}_{\mathrm{IDN}} = \bm{0}$ and $\dif \bmg{\sigma}_{xx} = \bm{0}$. On the other hand, by the product rule, we have
\begin{eqnarray*}
\dif \bm{E} &=& ( \dif \bm{B} ) \left[ \bm{H}_{zz}(\bmg{\theta}^{0}) - \bmg{\Sigma}_{zz}^{0} \right] \bm{B}(\beta^{0})' + \bm{B}(\beta^{0}) ( \dif \bm{H}_{zz} ) \bm{B}(\beta^{0})' \\
&& + \bm{B}(\beta^{0}) \left[ \bm{H}_{zz}(\bmg{\theta}^{0}) - \bmg{\Sigma}_{zz}^{0} \right] ( \dif \bm{B} )' \\
&=& \bm{B}(\beta^{0}) ( \dif \bm{H}_{zz} ) \bm{B}(\beta^{0})',
\end{eqnarray*}
because $\bm{H}_{zz}(\bmg{\theta}^{0}) = \bmg{\Sigma}_{zz}^{0}$. Since $\bm{B}(\beta^{0})$ is nonsingular, $\dif \bm{E} = \bm{0}$ holds if and only if $\dif \bm{H}_{zz} = \bm{0}$, that is, if and only if $\bm{G}_0 \, \dif \bmg{\theta} = \VECH [ \dif \bm{H}_{zz} ] = \bm{0}$. Combining the two equivalences, $\bm{G}_0 \, \dif \bmg{\theta} = \bm{0}$ holds if and only if $\bm{D}_{\mathrm{IDN},0} \, \dif \bmg{\theta}_{\mathrm{IDN}} = \bm{0}$ and $\dif \bmg{\sigma}_{xx} = \bm{0}$. Hence $\bm{G}_0$ has a nonzero null vector if and only if $\bm{D}_{\mathrm{IDN},0}$ does, which proves (a). The same conclusion follows from Proposition \ref{prop2_main}, since $\mathbb{Q}_{T,T} \bmg{\Upsilon}(\beta^{0})$ is nonsingular and $\bm{D}(\bmg{\theta}^{0}) = \diag [ \bm{D}_{\mathrm{IDN},0}, \bm{I}_{T^{*}} ]$.

\noindent (b) Let $\bm{u}_{\mathrm{IDN}} = ( u_{\beta}, \bm{a}', \bm{b}' )'$ be a vector partitioned conformably with $\bmg{\theta}_{\mathrm{IDN}} = ( \beta, \bmg{\theta}_{\eps\eps}', \bmg{\omega}_{x\eps}' )'$, and write $\bm{a} = ( \bm{a}_{\varphi}', \bm{a}_{\sigma}' )'$. By (\ref{J0_static}), $\bm{D}_{\mathrm{IDN},0} \bm{u}_{\mathrm{IDN}} = \bm{0}$ reads
\begin{eqnarray}
2 \mathbb{D}_{T}^{+} \bm{h}_{x\eps}^{\star 0} u_{\beta} + \bm{D}_{\eps\eps}^{\theta_{\eps\eps}}(\bmg{\theta}_{\eps\eps}^{0}) \bm{a} = \bm{0}, \qquad \VEC [ \bmg{\Sigma}_{xx}^{0} ] u_{\beta} + \bm{D}_{x\eps}^{\varphi}(\bmg{\theta}_{x\eps}^{0}) \bm{a}_{\varphi} + \bmg{\Gamma}_{x\eps}(\bmg{\varphi}^{0}) \bm{b} = \bm{0}. \label{eq_J0u}
\end{eqnarray}
The matrix $\bm{D}_{\mathrm{IDN},0}$ fails to have full column rank if and only if (\ref{eq_J0u}) has a solution $\bm{u}_{\mathrm{IDN}} \neq \bm{0}$. We first show that such a solution must have $u_{\beta} \neq 0$. Suppose that $u_{\beta} = 0$. Then the first equation is $\bm{D}_{\eps\eps}^{\theta_{\eps\eps}}(\bmg{\theta}_{\eps\eps}^{0}) \bm{a} = \bm{0}$, which gives $\bm{a} = \bm{0}$ by Assumption \ref{assJAC}. The second equation is then $\bmg{\Gamma}_{x\eps}(\bmg{\varphi}^{0}) \bm{b} = \bm{0}$, which gives $\bm{b} = \bm{0}$ because $\bmg{\Gamma}_{x\eps}(\bmg{\varphi}^{0})$ has full column rank by Lemma \ref{lem2}(b) under Assumption \ref{assRK2}. Thus $u_{\beta} = 0$ implies $\bm{u}_{\mathrm{IDN}} = \bm{0}$. Next, since (\ref{eq_J0u}) is linear in $\bm{u}_{\mathrm{IDN}}$, a solution with $u_{\beta} \neq 0$ remains a solution when divided by $u_{\beta}$, and the result has $u_{\beta} = 1$. Setting $u_{\beta} = 1$ in (\ref{eq_J0u}) gives (\ref{eq_CSA_b}). Conversely, a solution $( \bm{a}, \bm{b} )$ of (\ref{eq_CSA_b}) gives the nonzero solution $\bm{u}_{\mathrm{IDN}} = ( 1, \bm{a}', \bm{b}' )'$ of (\ref{eq_J0u}). Hence $\bm{D}_{\mathrm{IDN},0}$ fails to have full column rank if and only if (\ref{eq_CSA_b}) has a solution, which proves (b).

\noindent (c) Under the normalization $\bm{F}_{est}(\bmg{\phi}) = [ \bmg{\Phi}', \bm{I}_{m_{est}} ]'$, each element of $\bm{f}(\bmg{\theta}_{\mathrm{IDN}})$ is a polynomial in the elements of $\bmg{\theta}_{\mathrm{IDN}}$, so that $\bm{f}$ is differentiable. Since $\bm{f}(\bmg{\theta}_{\mathrm{IDN}}^{0}) = \bm{0}$ and $\bm{D}_{\mathrm{IDN},0}$ has full column rank, Lemma \ref{lemI_loc} shows that $\bm{f}(\bmg{\theta}_{\mathrm{IDN}}) \neq \bm{0}$ for every $\bmg{\theta}_{\mathrm{IDN}} \neq \bmg{\theta}_{\mathrm{IDN}}^{0}$ near $\bmg{\theta}_{\mathrm{IDN}}^{0}$. In particular, no point near the true value with $\beta \neq \beta^{0}$ satisfies (\ref{IDNX1}) and (\ref{IDNX2}), which is Assumption \ref{assIDN-X}. Moreover, the columns of $\bm{D}_{\mathrm{IDN},0}$ for $\bmg{\omega}_{x\eps}$ are $[ \bm{0}, \bmg{\Gamma}_{x\eps}'(\bmg{\varphi}^{0}) ]'$, so that $\bmg{\Gamma}_{x\eps}(\bmg{\varphi}^{0})$ has full column rank, and so does each of its diagonal blocks. One of them is the $T \times T$ block $\bm{C}_{x_{T-m}\eps}(\bmg{\varphi}^{0}) = [ \bm{F}^{0}, \bmg{\pi}_1^{0},...,\bmg{\pi}_{T-m}^{0} ]$, and its full rank is Assumption \ref{assRK2}.

\noindent (d) In this case there is no $\bmg{\varphi}$. Proposition \ref{prop2_GEN} gives $\VECH [ \bm{H}_{\eps\eps}(\bmg{\sigma}_{\eps\eps}) ] = \bm{C}_{\eps\eps} \bmg{\sigma}_{\eps\eps}$ with a known matrix $\bm{C}_{\eps\eps}$, which is the Jacobian matrix of Assumption \ref{assJAC} and has full column rank by Corollary \ref{cor_cases}(b), so that Assumption \ref{assJAC} holds. Assumption \ref{assRK2} holds by Proposition \ref{prop_obs}(b). Since there is no $\bmg{\varphi}$, the second equation of (\ref{eq_CSA_b}) reads $\VEC [ \bmg{\Sigma}_{xx}^{0} ] + \bmg{\Gamma}_{x\eps} \bm{b} = \bm{0}$, that is, $\bm{G}_{x\eps} ( 1, \bm{b}' )' = \bm{0}$, which is impossible because $\bm{G}_{x\eps}$ has full column rank. By (b), $\bm{D}_{\mathrm{IDN},0}$ has full column rank, and by (a) so does $\bm{G}_0$.

\subsubsection{Proof of Proposition \ref{prop_CSA_dyn}} \label{proof_prop_CSA_dyn}
Parts (a)--(c) are proved as in Proposition \ref{prop_CSA}, with $\bm{B}(\bmg{\delta})$ in place of $\bm{B}(\beta)$, $\bm{H}_{z_2\eps}$, $\bm{R}_{z_2\eps}$ and $\bmg{\Sigma}_{z_2z_2}$ in place of $\bm{H}_{x\eps}^{\star}$, $\bm{R}_{x\eps}$ and $\bmg{\Sigma}_{xx}$, and Lemma \ref{lem3}(b) in place of Lemma \ref{lem2}(b). In (b), the component $u_{\beta}$ of the null vector is replaced by the vector $\bm{d}$, which cannot be normalized to one. The argument shows that $\bm{a} = \bm{0}$ and $\bm{b} = \bm{0}$ whenever $\bm{d} = \bm{0}$, so that $\bm{D}_{\mathrm{IDN},0}$ has a nonzero null vector if and only if the equations in (b) have a solution with $\bm{d} \neq \bm{0}$. In (c), the full column rank of $\bm{C}_{z_2\eps}(\bmg{\varphi}^{0})$ implies that of its diagonal block $\bmg{\Gamma}_{x\eps}(\bmg{\varphi}^{0})$, and hence Assumption \ref{assRK2}. For (d), Assumption \ref{assJAC} holds by Corollary \ref{cor_cases}(b) as in Proposition \ref{prop_CSA}(d). Since the columns of $\bm{C}_{z_2\eps}$ are columns of $\bm{G}_{z_2 \eps}$, which has full column rank, $\bm{C}_{z_2\eps}$ also has full column rank, and Assumption \ref{assRK2} follows as in (c). Since there is no $\bmg{\varphi}$, the second equation in (b) reads $\bm{L}_{z_2}^{0} \bm{d} + \bm{C}_{z_2\eps} \bm{b} = \bm{0}$, that is, $\bm{G}_{z_2 \eps} ( \bm{d}', \bm{b}' )' = \bm{0}$, which implies $\bm{d} = \bm{0}$ because $\bm{G}_{z_2 \eps}$ has full column rank. By (b), $\bm{D}_{\mathrm{IDN},0}$ has full column rank, and by (a) so does $\bm{G}_0$.

\renewcommand{\baselinestretch}{0.90}

\end{document}